# Self-consistent measurement of nanoscale interaction forces

Omur E. Dagdeviren[1,*], Nuray Basaran[1], and Bugrahan Guner[2,3,*]

[1]Department of Mechanical Engineering, École de technologie supérieure, University of Quebec, Montreal, Quebec H3C 1K3, Canada. [2]Department of Mechanical Engineering, Yale University, New Haven, Connecticut 06520, USA. [3]Department of Mechanical Engineering, Bilkent University, 06800 Ankara, Turkey.

*Corresponding authors’ e-mail: omur.dagdeviren@etsmtl.ca, bugrahanguner@bilkent.edu.tr

Frequency-modulation atomic force microscopy aims to measure forces with piconewton resolution, but the formulas that convert frequency shifts into forces are approximate. Used as correctors in an iteration closed by a virtual microscope, the Sader-Jarvis, hybrid, and matrix inversions converge to one force that reproduces the data to the noise level. Across emulated published work, experiments, and models, self-consistency improves by orders of magnitude, advancing quantitative force measurements from chemistry to condensed matter physics.

Frequency-modulation atomic force microscopy (FM-AFM) measures the forces that act on single atoms and molecules. It has quantified short-range chemical bonding forces[1], identified individual surface atoms[2], determined the force needed to move an atom on a surface[3] and mapped force fields in three dimensions[4]. Each of these results rests on converting the measured shift $\Delta f$ of the cantilever’s resonance frequency[5,6] into a force. To first order in the interaction, $\Delta f$ is a weighted average of the force over one oscillation cycle[7],

$$\Delta f(d) = -\frac{f_0}{\pi k A} \int_{-1}^{1} F\left(d + A(1 + u)\right) \frac{u}{\sqrt{1 - u^2}} \, \mathrm{d}u, \qquad (1)$$

where $d = z - A$ is the closest approach of the unperturbed oscillation, $z$ the unperturbed cantilever position, $A$ the zero-to-peak amplitude, $k$ the stiffness and $f_0$ the free resonance frequency; $F$ is the tip-sample force and $u$ the tip displacement from $z$ in units of $A$ (notation in Supplementary Table 1). Several formulas invert equation (1), including[8]: the Sader-Jarvis (SJ) formula[9], the matrix method[10,11] and a hybrid formulation[12]. Each rests on approximations; some force laws evade reconstruction altogether[13,14], and the formulas disagree near contact and wherever the force changes abruptly[8]. How large the resulting errors are in published measurements, and how they can be removed, has remained open[8].

A reconstructed force can be checked by feeding it into a virtual FM-AFM, a simulated cantilever under frequency-modulation control[15,16], and comparing the computed $\Delta f$ with the measurement. Fitting the force until an oscillator model reproduces the data removes the inconsistency by construction[17], but this route needs a good initial guess and many model runs[8]. Our approach, illustrated here with experimental data, combines the two routes in a defect-correction iteration[18] (Fig. 1). A direct method $\mathcal{M}$, for example, SJ, hybrid or matrix, gives the first force, $F_0 = \mathcal{M}[\Delta f_{\mathrm{t}}]$, from the measured, optionally de-noised target curve $\Delta f_{\mathrm{t}}$. A virtual FM-AFM $G$, a damped harmonic oscillator integrated in time with an ideal phase-locked loop and amplitude controller, turns the force $F_n$ after $n$ iterations into a model frequency shift and into the true closest approach $d(z)$ of the deflected tip. The same method converts the residual $r_n = \Delta f_{\mathrm{t}} - G(F_n)$ into a force correction,

$$F_{n+1} = F_n + \alpha_n\{\mathcal{M}[\Delta f_{\mathrm{t}}] - \mathcal{M}[G(F_n)]\}, \qquad (2)$$

applied on $d(z)$ with a step length $\alpha_n$ and accelerated by Anderson mixing[19]. The loop stops when the closure residual, $\mathrm{rms}(r_n)$, reaches the (experimental) noise level $\sigma$. Its fixed point $F^*$ satisfies $G(F^*) = \Delta f_{\mathrm{t}}$ whatever $\mathcal{M}$ is; $\mathcal{M}$ only sets the speed, because to first order the error $e_n = F_n - F^*$ contracts as $e_{n+1} = (I - \alpha_n \mathcal{M} G)e_n$, and an inversion accurate to a few per cent removes most of the error in every step. Anderson mixing uses the last (at most five) force steps to correct for what the direct method misses, such as the change in the static deflection that each force correction causes. Each technique keeps its own method in every iteration, and $\mathcal{M}$ is discretized by product integration, without which SJ stalls (see Methods).

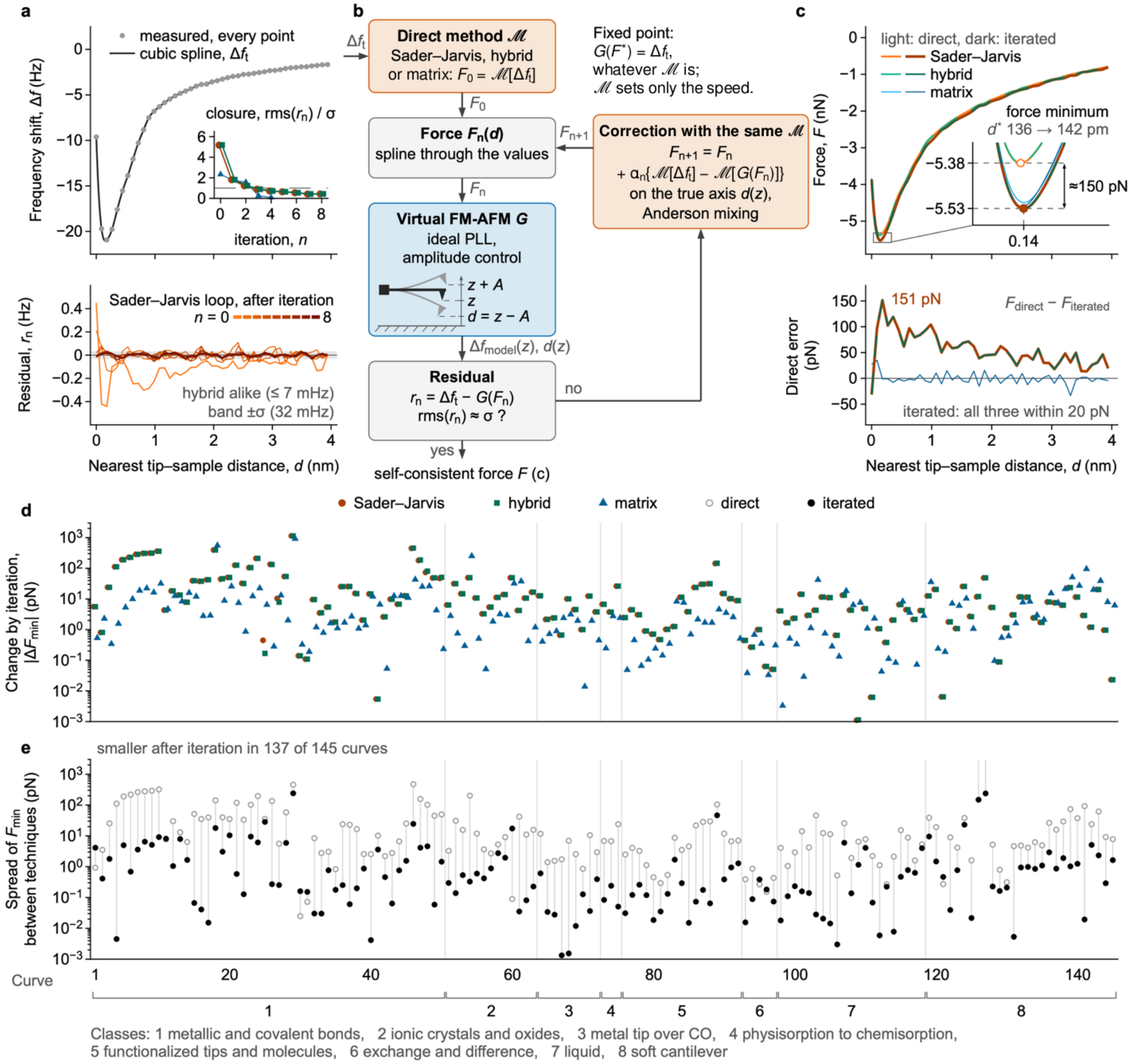

**Fig. 1 | Self-consistent force reconstruction of measured frequency-shift curves.** **a**, Frequency shift $\Delta f$ of one approach over triangulene molecules on Au(111) (qPlus sensor, $k$ = 2,000 N $m^{-1}$, $A$ = 341 pm) versus the nearest tip-sample distance $d = z - A$ ($z$, rest position of the tip; $d$ is zero at the closest point of the curve). Grey dots, every measured point; black line, the cubic spline through them, which is the target $\Delta f_t$. Inset, closure rms($r_n$)/σ after iteration $n$ (σ = 32 mHz). Bottom, residual $r_n = \Delta f_t - G(F_n)$ of the Sader-Jarvis loop, $n$ = 0 (direct) to 8 (light to dark); grey band, ±σ. **b**, The loop. A direct method $\mathcal{M}$ gives the first force; a virtual FM-AFM $G$ returns the model frequency shift $\Delta f_{model}$ and the true closest approach $d(z)$; the same $\mathcal{M}$ turns the residual into a force correction until rms($r_n$) ≈ σ. The fixed point, where $G(F^*) = \Delta f_t$, does not depend on $\mathcal{M}$. **c**, Forces of the three techniques used directly (light) and iterated (dark). Inset, the force minimum, at position $d^*$, deepens by ≈150 pN, from −5.38 to −5.53 nN, for Sader-Jarvis and hybrid and from −5.51 to −5.52 nN for matrix. Bottom, direct minus iterated force, $F_{direct} - F_{iterated}$. **d**, Change of the force minimum by the iteration, $|\Delta F_{min}|$, for 145 measured $\Delta f(z)$ curves (131 digitized from 48 publications; curves 1-14 from our laboratory), grouped by interaction class (key below **e**). **e**, Spread of $F_{min}$ between the three techniques, direct (open grey circles) and iterated (filled black circles), smaller after iteration for 137 of 145 curves. For two curves (see Supplementary Note 5.7 and the repository document for details), the matrix value in **d** and the direct spread in **e** (15.1-21.1 nN) lie above the axes. Sader-Jarvis, orange circles; hybrid, green squares; matrix, blue triangles.

To find out what the iteration changes in practice, we applied it to measured frequency-shift curves (Supplementary Note 5). We collected 131 curves from the published literature and added 14 raw curves recorded in our laboratory on Au(111) with different oscillation amplitudes and experimental conditions.

The 145 curves cover eight classes of interaction: metallic and covalent bonds, ionic crystals and oxides, metal tips over CO, physisorption-to-chemisorption double wells, functionalized tips and molecules, magnetic exchange and difference forces, hydration layers in liquid and soft cantilevers at large amplitude. Without a known force, the benchmark asks how much the reported force depends on the formula and whether it reproduces the data. Used directly, the three techniques give three different forces for the same curve, and when fed into the virtual FM-AFM, the direct forces miss the curves they were computed from by a median of 3.64, 3.64 and 1.15 times the noise level. After iteration, the three techniques agree to 0.38 pN and reproduce the data to within the noise (0.84, 0.84 and 0.77 times the noise level; Fig. 1a and Supplementary Fig. 8b,c), in every class of interaction (Supplementary Fig. 8) and for the raw curves of our laboratory (curves 1-14 in Fig. 1d,e). The reconstructed force thus becomes a direct outcome of the data rather than of the reconstruction algorithm. This removes the formula dependence that impedes the repeatability and reproducibility of quantitative materials characterization by force measurements, so forces measured by different groups, with different sensors and amplitudes, can be compared within their calibration and tested against theory.

How much this matters depends on the strength of the interaction, because the bias of the direct formulas scales with the force[20]. We show that the iterated force misses force values reported in the literature by up to 7% (repository document; Supplementary Note 5.7). Where the true force is known, a correction of this size is a removed error. For 136 results from the published literature, emulated with an exact-orbit simulator that is independent of our code (Supplementary Notes 5.1 and 5.3), the iteration makes a correction of similar relative size to the change on the measured curves (Supplementary Figs. 9a and 11a). For chemical bonds, the error is comparable to the forces that distinguish bonding states: at the published sensor parameters, SJ would deepen the −363 pN chemisorption minimum of a CO tip over an Fe adatom by an estimated 21.8 pN at 50 pm (repository document; Supplementary Note 5.7), more than twice the −8 pN physisorption minimum of the same tip[21]. In liquid, where hydration layers produce force oscillations of about 100 pN[22], the median SJ error of the emulated force minima falls from 13.0 to 0.025 pN (Supplementary Note 5.3). Weak forces are a different case: for magnetic exchange, the iteration changes the force minimum by only 0.27 pN, a twentieth of the 5.4 pN contrast between opposite spins on NiO(001)[23], and the direct force already reproduces the data (Supplementary Table 3); where a formula suffices, the closure residual shows it. The iteration removes the bias of the formula, not the noise (Supplementary Fig. 9b).

Repeated measurements in our laboratory show what this means for repeatability and reproducibility (Supplementary Note 14). For eight approaches of a metal tip towards Au(111) at an amplitude of 3.6 nm, the direct SJ and hybrid forces miss the measured $\Delta f$ by up to $11\sigma$, whereas the iterated forces of all three techniques, like the direct matrix force, reproduce it to the noise level. Iteration weakens the SJ and hybrid attraction at the closest approach by up to 2.3% (361 pN), the same correction at a given distance in every approach and 5-6 times the scatter between approaches (Supplementary Fig. 22). The bias is therefore systematic: repeating the measurement does not reveal it, yet the choice of formula changes the force by several times the measurement scatter, which impedes reproducibility between laboratories. With a CO-terminated tip at 335 pm, approach and retract were analysed separately. On the approach the iterated forces reach the noise level ($1.20\sigma \rightarrow 0.97\sigma$) with a 9 pN correction inside the 95% noise interval (Supplementary Fig. 23). On the retract the amplitude controller lets the amplitude vary by 23%. All reconstructions take the amplitude as constant; when the forward model of the loop is fed with the measured amplitude, which no inversion formula can use, the approach-retract difference halves, from 17 to 8 pN r.m.s. near the surface (Supplementary Note 14.7 and Supplementary Figs. 23c and 24c), which improves repeatability within a single measurement.

The same holds over molecules. In ten approaches over triangulene molecules on Au(111), recorded with a qPlus sensor at amplitudes of 568 and 341 pm (Fig. 1a and Supplementary Note 14), the direct SJ and hybrid forces miss the measured frequency shift by 1.7-6.4 times the noise level and the direct matrix force by up to 2.8 times, whereas the iterated forces of all three techniques reproduce it to within the noise (Supplementary Table 6). The SJ and hybrid correction is again systematic: at 568 pm, it grows from about 20 pN to about 100 pN as the tip approaches the molecules, up to twice the scatter between approaches (Supplementary Fig. 25f). At 341 pm, where the attraction reaches −5.48 to −5.95 nN, iteration deepens the SJ and hybrid force minimum by 143 pN (2.6%) in the approach of Fig. 1c, and the three techniques then agree to within 29 pN (0.5% of the force minimum) along every curve (Supplementary Fig. 26). In two approaches, the frequency shift and the phase jumped just before the closest point, yet the iteration still closed (Supplementary Note 14.9): a closure residual at the noise level shows that the force is consistent with the data, not that the junction stayed unchanged, which repeated measurements on the same spot imply.

The error due to direct formulation is largest where the cantilever departs from equation (1). For a soft cantilever ($k = 2$ N m$^{-1}$, $f_0 = 70$ kHz, $A = 1$ nm, 0.5 Hz noise) probing a Morse bond on an exponential background, the static deflection reaches −27 pm, and the oscillator differs from equation (1) by up to 0.85 kHz in the attractive regime and 3.0 kHz at the repulsive wall (Supplementary Fig. 1f). The SJ force places the minimum at 0.28 nm (−0.85 nN) instead of 0.26 nm (−0.68 nN), and its $\Delta f$ misses the data by 333 Hz r.m.s. Each iteration moves the force towards the true force (Fig. 2a) while the residual collapses to the noise (Fig. 2b). After 15 iterations, the closure residual equals the noise (0.63 Hz for the noise level estimated from the data, $\sigma = 0.60$ Hz), and the force error has dropped from 161 to 0.39 pN r.m.s. (Fig. 2c). Applied to $d$ instead of $d(z)$, the same correction stalls at 309 Hz. Starting from the hybrid or the matrix force, the loop takes a different path to the same force: the iterated forces differ by 0.03 pN r.m.s. For a stiff qPlus sensor, the residual reaches the noise in three iterations (one for the matrix method), and the force error falls to 0.5 pN r.m.s.; steering by $\mathcal{M}$ is what makes the virtual microscope affordable: on noise-free data the loop needs four oscillator runs, whereas a Gauss-Newton fit that learns the response of $\Delta f$ to every force value needs 133 runs before its first step (Supplementary Fig. 15).

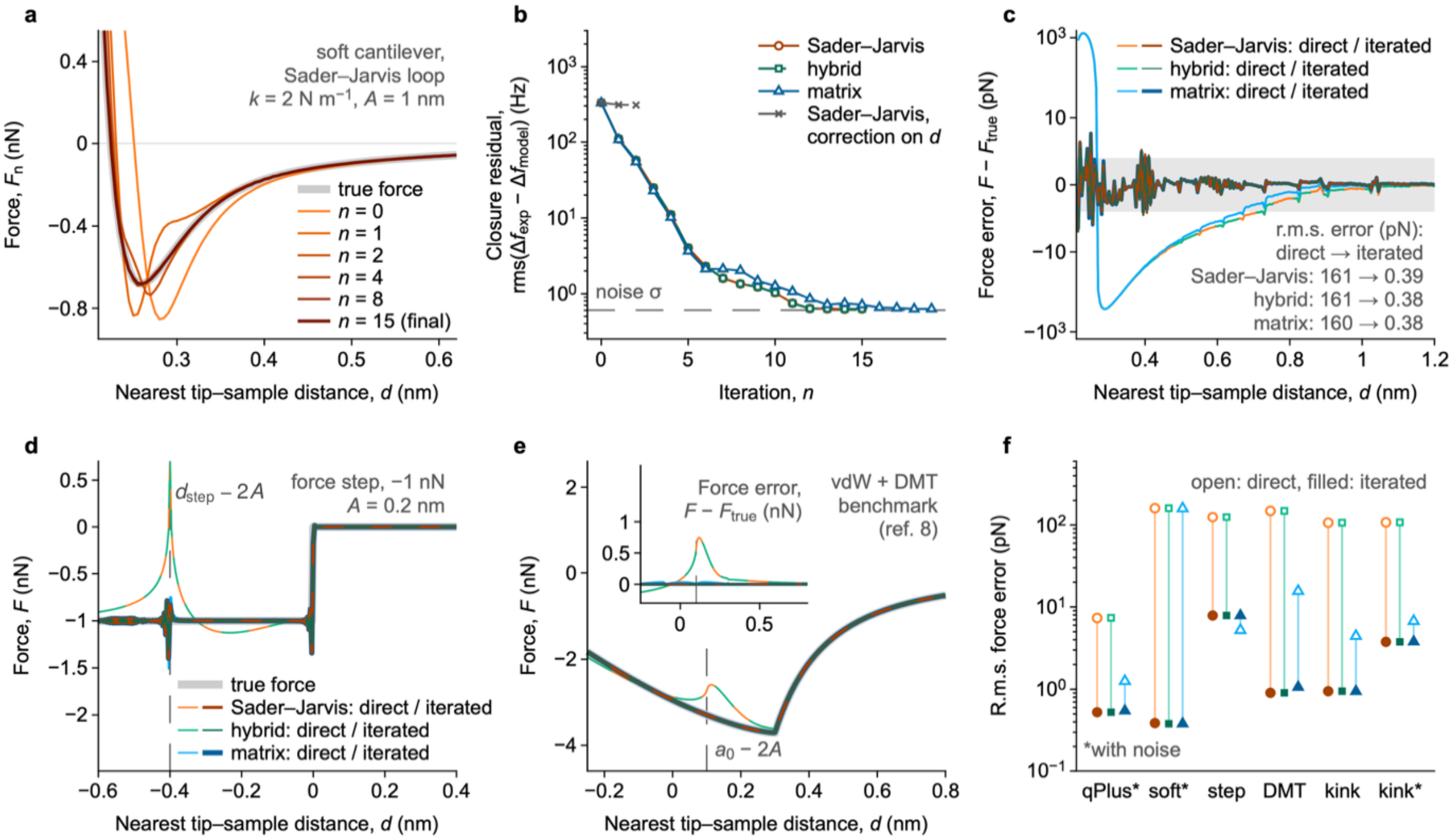

**Fig. 2 | Soft cantilever or non-smooth forces. a-c,** Soft cantilever ($k = 2$ N m$^{-1}$, $f_0 = 70$ kHz, $A = 1$ nm, quality factor $Q = 10^4$, noise 0.5 Hz) and a Morse bond on an exponential background. **a**, Force $F_n$ after $n$ iterations of the Sader-Jarvis loop (light to dark) and true force (grey). **b**, Closure residual versus iteration for the three techniques, each iterated with its own method, and for the Sader-Jarvis correction applied on $d = z - A$ instead of the true closest approach $d(z)$ (crosses); dashed line, noise level $\sigma$. **c**, Force errors of the direct (light, thin) and iterated (full colour) forces on a symmetric-logarithmic axis; grey band, ±1 pN. **d**, Reconstruction of a −1 nN force step at $d_{step} = 0$ ($k = 1{,}800$ N m$^{-1}$, $f_0 = 25$ kHz, $A = 0.2$ nm, $Q = 3 \times 10^4$): direct forces with the spike at $d_{step} - 2A$, iterated forces and true force (grey). **e**, Standardized FM benchmark[8] (van der Waals attraction and Hertz contact with adhesion; $f_0 = 22$ kHz, $k = 2{,}000$ N m$^{-1}$, $A = 100$ pm, $Q = 3 \times 10^4$); inset, force errors; dashed line, $a_0 - 2A$ ($a_0$, contact distance). **f**, R.m.s. force errors of the direct (open symbols) and iterated (filled symbols) forces of the three techniques for all test cases: stiff qPlus sensor and soft cantilever with noise, step, standardized benchmark[8] (Derjaguin-Muller-Toporov, DMT) and a V-shaped kink at 0.3 nm (same probe as in **e**) without and with 0.05 Hz of noise (asterisks: with noise). In all panels, Sader-Jarvis is orange, hybrid green (dashed) and matrix blue.

Non-smooth forces are where the formulas differ most[8]. For a force step at $d_{step}$, SJ and hybrid add a 1.8 nN spike at $d_{step} - 2A$, where $\Delta f$ has a vertical tangent, and err by 125 pN r.m.s.; after iteration, all three techniques agree with the step to 7.9 pN r.m.s. outside ±20 pm of its edges, a limit set by the 4 pm data grid (Fig. 2d). On the standardized benchmark[8], van der Waals attraction and Hertz contact, whose slope jumps by 25 N m$^{-1}$, SJ errs by 149 pN r.m.s. with a 0.75 nN bump near $a_0 - 2A$, where $a_0$ is the contact distance, and the iteration recovers the force to 0.9 pN r.m.s. (Fig. 2e). In every test case, including a V-shaped kink, the iteration brings the three techniques to the same accuracy (Fig. 2f). Where the force changes abruptly, the approximations behind the formulas fail, so the iteration is a necessity rather than a refinement. It also remains accurate where the inversion is ill-posed: in Fig. 2d,e, the iterated forces follow the true force through the ill-posed regions, and over a range of oscillation amplitudes, their error there is comparable to that in well-posed regions in most cases (Supplementary Fig. 29). In practice, ill-posedness therefore no longer limits the reconstruction of such forces.

The iteration removes inversion and discretization errors and inconsistencies with the forward model; it cannot add information that the data do not contain. In the benchmark, a curve that ends before $\Delta f$ has decayed leaves an error of −7.5 pN, and a 57 pm grid limits the force minimum to −23 pN, for every technique alike (Supplementary Note 5.6). Close to the stability limit of constant-amplitude FM-AFM, $kA = |F_{\text{min}}|$, where $F_{\text{min}}$ is the force minimum, the loop may not converge (at $kA = 2|F_{\text{min}}|$ for a soft cantilever). Calibration errors in $k$, $A$ and $f_0$, the subtraction of long-range background forces and tip relaxation lie outside the inversion and are left unchanged. The loop, like the formulas, takes the calibrated amplitude as constant unless the amplitude was recorded; an amplitude error changes the force, yet the loop still reproduces the data and the three techniques still agree, so neither check can reveal it (Supplementary Note 15). Constant force components remain invisible to $\Delta f$ (Supplementary Note 10), and force laws that evade dynamic measurement[13,14,24] are still flagged by the inflection-point test (Supplementary Note 11), although ill-posedness no longer limits their reconstruction (Fig. 2d,e). A dissipation channel or finite controller bandwidths can be added to $G$ without changing the loop.

Used as correctors rather than as final answers, inversion formulas make FM-AFM force reconstruction self-consistent at the cost of a few runs of a virtual microscope. The data, not the reconstruction technique, then determine the force: whatever approximations a formula makes, the loop converges to a force that reproduces the measured frequency shift, and in every test case of Fig. 2, it recovers the true force to within the noise and the data grid, even for the step, the V-shaped kink and the ill-posed regions. We suggest reporting the closure residual between the measured and modelled frequency shifts, $\text{rms}(\Delta f_{\text{exp}} - \Delta f_{\text{model}})$, with every reconstructed force: it should equal the noise of the data. Our open-source MATLAB implementation reports it together with the physical locations of the force, diagnostic warnings and noise intervals, and makes this check routine.

# Methods

**Direct methods.** All three methods are evaluated on the measured grid, extended by an exponential tail where $\Delta f$ has not decayed into the noise. SJ is discretized by product integration: $\Omega = \Delta f/f_0$ is taken piecewise linear and every interval of the SJ integral, including its integrable singularity, is integrated exactly, which gives a matrix $\mathbf{H}$ with $F = (2k/f_0)\mathbf{H}\Delta f$ on any grid, without numerical derivatives or end-point corrections (Supplementary Note 2). The usual central-difference form of SJ cannot see alternating residuals and stalls inside the loop (Supplementary Fig. 14). The hybrid method adds $k\int_d^{\infty}\Omega^2\mathrm{d}\xi$, an integral over the distance $\xi$, to the SJ force[12]. The matrix method solves Giessibl’s discretization of equation (1) by back substitution on an equidistant grid with an integer ratio $A/\Delta d$ of at least 100, raised until the grid step $\Delta d$ is at most 1 pm unless one back substitution would exceed $4 \times 10^8$ operations[10,11]. In equation (2), the hybrid correction is evaluated as the difference of the two hybrid forces; for SJ and matrix it reduces to $\mathcal{M}[r_n]$.

**Virtual FM-AFM.** The cantilever obeys $m_{\mathrm{eff}}\ddot{q} + (m_{\mathrm{eff}}\omega_0/Q)\dot{q} + kq = \chi(t)(m_{\mathrm{eff}}\omega_0/Q)\dot{q} + F(z + q)$ with $m_{\mathrm{eff}} = k/\omega_0^2$. Here $q$ is the cantilever deflection, $\omega_0 = 2\pi f_0$ the angular resonance frequency, $Q$ the quality factor and $m_{\mathrm{eff}}$ the effective mass. The excitation is proportional to the velocity, so it stays 90° ahead of the deflection, as with an ideal phase-locked loop, and the gain $\chi$ is updated at every lower turning point so that the amplitude error halves per cycle. All distances are integrated simultaneously with a fixed-step fourth-order Runge-Kutta scheme (128-1,024 steps per cycle, chosen from the grid spacing; 512 for the standardized benchmark[8]). Each oscillator starts at its upper turning point, shifted by the expected static deflection; after 20 settling cycles, the upper turning points of 40 cycles are timed by cubic Hermite interpolation, and $\Delta f$ is taken relative to a force-free oscillator integrated with the same step, which cancels the integrator bias. In steady state, the excitation replaces the energy lost to damping, so $Q$ drops out for conservative forces ($\Delta f$ for $Q = 300$ and $3 \times 10^4$ agree to $8 \times 10^{-12}$ Hz). The model adds the static deflection, anharmonic motion and all orders in $F/kA$ to equation (1) and returns the true closest approach $d(z)$ (Supplementary Note 3 and Supplementary Fig. 1).

**Iteration.** The force is represented by a cubic spline through its values on the data grid, extrapolated linearly below the data, decaying exponentially above them and tabulated on a fine uniform grid; nodes are added below the first data point when the deflected tip reaches below it. The correction of equation (2) is computed on $d(z)$ by rebuilding $\mathcal{M}$ on that axis; for soft cantilevers, a correction on the piezo axis $d = z - A$ stalls. Anderson (multisecant) mixing over the last (at most five) force steps[19] handles the change in the static deflection that a force correction causes, and $\alpha_n$ is halved when a step does not lower the residual. The loop stops at the tolerance $\max(10^{-5}\ \mathrm{rms}\ \Delta f, 0.1\sigma)$, when an iteration improves the residual by less than 0.1%, or below $\sigma$ when it improves by less than 2%. Supplementary Note 4 explains the iteration step by step, the complete algorithm (flowchart in Supplementary Fig. 4) and a worked example that shows every step for the soft cantilever.

**Noise handling.** $\sigma$ is estimated robustly from second differences. For noisy data, the target $\Delta f_t$ comes from point-wise adaptive Savitzky-Golay fits whose window is chosen by the intersection-of-confidence-intervals rule: short on the steep repulsive branch, long in the flat tail.

**Test cases.** Synthetic measurements were generated with the virtual FM-AFM at a finer time step (512-1,024 steps per cycle, 30 settling and 60 measurement cycles) on an independent force table of 200,000 points, with white noise where stated. For a step $F = F_{\mathrm{step}}$ ($d < d_{\mathrm{step}}$), equation (1) gives $\Delta f = (f_0 F_{\mathrm{step}}/\pi k A)[1 - ((d - d_{\mathrm{step}} + A)/A)^2]^{1/2}$ for $d_{\mathrm{step}} - 2A < d < d_{\mathrm{step}}$ and zero otherwise (Supplementary Note 1 and Supplementary Fig. 16). The forces, probes and grids are listed in Supplementary Table 4. Force errors are r.m.s. values over the data grid (the uniformly sampled part for the standardized benchmark[8]; outside ±20 pm of the edges for the step).

**Benchmark against published experiments.** From the published literature on FM-AFM force spectroscopy, 131 frequency-shift curves were digitized from the figures of 48 publications, together with the sensor parameters reported in each, and 14 raw curves recorded in our laboratory on Au(111) were added. The 145 curves span eight classes of interaction (Supplementary Note 5). Their true force is unknown, so they are compared through the change of the force minimum by the iteration, the spread of the force minima of the three techniques and the closure residual. To test the reconstruction against a known force, 136 experiments from the published literature were emulated (Supplementary Note 5.3). Each experiment was reproduced with its published $k$, $f_0$, $Q$, $A$ and grid step and with an analytic force law of the same interaction class (for example Morse, Lennard-Jones, double-well, exponential, oscillatory hydration or van der Waals plus contact forces) scaled to the reported force minimum, decay length or well depth; the system, the sensor parameters and the true force of every experiment are given in the repository document (also see, Supplementary Note 5.7). The frequency shifts were computed with an exact-orbit simulator of an ideal constant-amplitude FM-AFM loop that is independent of our software and includes the static deflection, the nonlinear frequency relation and anharmonic motion. White Gaussian noise with $\sigma = 0.5\%$ of the depth of the attractive $\Delta f$ dip was added in 16 realizations per experiment (8 for six large-amplitude experiments), the same for the three techniques, which used the default smoothing. The error of the force minimum is $\Delta F_{\mathrm{min}} = F_{\mathrm{min}} - F_{\mathrm{min,true}}$, the position errors are the shifts of the force minimum and of the zero-force point, and with noise the total error is the r.m.s. value over the realizations, $(\text{bias}^2 + \text{s.d.}^2)^{1/2}$; for monotonic force laws the force at the closest point replaces $F_{\text{min}}$. Medians are over the 145 measured curves or the 136 emulated experiments.

**Measured curves.** Frequency-shift curves were recorded on a 200-nm Au(111) film on mica, cleaned by $Ar^+$ sputtering and annealing, in a low-temperature (about 9 K) ultrahigh-vacuum microscope (Infinity, Scienta Omicron) with qPlus sensors (resonance frequency about 23.3 kHz, nominal $k = 2,000\ \text{N m}^{-1}$). Three data sets were analyzed: approaches of an etched tungsten tip conditioned on the Au surface (Supplementary Note 14.1), an approach-retract ramp with a CO-terminated tip (Supplementary Note 14.4) and ten approaches over triangulene molecules deposited on the Au(111) surface (Supplementary Note 14.8). Supplementary Note 14 gives the resonance frequency, quality factor, amplitude and sample bias of each data set; the amplitude was read from the calibrated amplitude channel at the far end of each approach. After subtraction of the far-end value of $\Delta f$, the tungsten-tip approaches were reconstructed with the default settings except for the time step of the virtual FM-AFM, 1,024 steps per cycle with 40 settling and 80 measurement cycles: at their large amplitudes the automatic step leaves a numerical jitter of up to 1.7 mHz in the model $\Delta f$, which the iteration turns into force fluctuations of up to 121 pN where the force is weak (Supplementary Note 14.3). The CO-tip ramp was split into its approach and its retract, which were analysed separately with the default settings of the app, each with its own amplitude and offset. For the comparison of the two, the forward model was first-order theory with the measured amplitude at every point, the closest approach being shifted by $-(A - A_0)$, with $A_0$ the amplitude at the far end, because the piezo sets the rest position (Supplementary Note 14.7). The triangulene approaches were reconstructed over their entire range without de-noising, with 1,024 steps per cycle and 40 settling and 80 measurement cycles (Supplementary Note 14.8).

**Implementation.** The method is implemented in MATLAB: a function library, a script and a graphical app, which run in MATLAB R2016b or newer. With the Parallel Computing Toolbox, the oscillator runs are distributed over a parallel pool, with results identical to those of serial runs. Each technique of a run that iterates all three is identical to a run that starts with that method alone (Supplementary Note 12). Besides the force, the software reports the closure residual and the physical locations of the force (minimum, zero-force point, steepest point and energy minimum; Supplementary Note 13). It warns when the grid is too coarse for the force minimum, when $\Delta f$ has not decayed at the end of the curve, near the stability limit $kA \approx |F_{\text{min}}|$, for strongly nonlinear dynamics and when the loop has not converged. On request, it gives 95% intervals from noise replicas of the measurement (Supplementary Note 13), and it applies the inflection-point test[13,14,24] to the reconstructed force. All results of this work, including the benchmark, were computed with this code in MATLAB.

**Use of large language models.** We wrote the first versions of the manuscript and the code and used Claude Opus 5.5 by Anthropic to polish the text and to improve the performance of the code. We reviewed all changes and take full responsibility for the manuscript and the code.

## Author contributions

O.E.D. conceived the method and co-supervised the work with B.G. N.B., B.G., and O.E.D. conducted measurements. O.E.D. and B.G. performed the calculations, analyzed the data, and prepared the figures. All authors participated in the interpretation of the data and wrote the manuscript.

## Acknowledgements

This work was supported by Le Fonds de Recherche du Québec - Nature et Technologies, the Canada Economic Development Fund, and the Natural Sciences and Engineering Research Council of Canada. O.E.D. and B.G. also gratefully acknowledge funds provided by the École de technologie supérieure, University of Quebec, and by Bilkent University, respectively.

## Data availability

The synthetic data, the emulated measurements of the benchmark, the digitized frequency-shift curves of the published literature, the measured Au(111) curves, the MATLAB scripts that produce every result and the source data of all figures are available at [repository and DOI to be added].

## Code availability

The MATLAB implementation (with the graphical app) is available at [repository and DOI to be added] under [licence].

## Competing interests

The authors declare no competing interests.

## References

1 Lantz, M. A. *et al.* Quantitative measurement of short-range chemical bonding forces. *Science* **291**, 2580-2583, (2001).

2 Sugimoto, Y. *et al.* Chemical identification of individual surface atoms by atomic force microscopy. *Nature* **446**, 64-67, (2007).

3 Ternes, M., Lutz, C. P., Hirjibehedin, C. F., Giessibl, F. J. & Heinrich, A. J. The Force Needed to Move an Atom on a Surface. *Science* **319**, 1066-1069, (2008).

4 Albers, B. J. *et al.* Three-dimensional imaging of short-range chemical forces with picometre resolution. *Nature Nanotechnology* **4**, 307-310, (2009).

5 Albrecht, T. R., Grütter, P., Horne, D. & Rugar, D. Frequency modulation detection using high-Q cantilevers for enhanced force microscope sensitivity. *Journal of Applied Physics* **69**, 668-673, (1991).

6 Giessibl, F. J. Advances in atomic force microscopy. *Reviews of Modern Physics* **75**, 949-983, (2003).

7 Giessibl, F. J. Forces and frequency shifts in atomic-resolution dynamic-force microscopy. *Physical Review B* **56**, 16010-16015, (1997).

8 Laflamme, S., Guner, B. & Dagdeviren, O. E. Standardizing Force Reconstruction in Dynamic Atomic Force Microscopy. *The Journal of Physical Chemistry Letters* **16**, 12661-12667, (2025).

9 Sader, J. E. & Jarvis, S. P. Accurate formulas for interaction force and energy in frequency modulation force spectroscopy. *Applied Physics Letters* **84**, 1801-1803, (2004).

10 Giessibl, F. J. A direct method to calculate tip–sample forces from frequency shifts in frequency-modulation atomic force microscopy. *Applied Physics Letters* **78**, 123-125, (2001).

11 Welker, J., Illek, E. & Giessibl, F. J. Analysis of force-deconvolution methods in frequency-modulation atomic force microscopy. *Beilstein Journal of Nanotechnology* **3**, 238-248, (2012).

12 Dagdeviren, O. E. Confronting interatomic force measurements. *Review of Scientific Instruments* **92**, 063703, (2021).

13 Sader, J. E., Hughes, B. D., Huber, F. & Giessibl, F. J. Interatomic force laws that evade dynamic measurement. *Nature Nanotechnology* **13**, 1088-1091, (2018).

14 Huber, F. & Giessibl, F. J. Experimental use of the inflection point test for force deconvolution in frequency-modulation atomic force microscopy to turn an ill-posed situation into a well-posed one by proper choice of amplitude. *Journal of Applied Physics* **127**, 184301, (2020).

15 Polesel-Maris, J. & Gauthier, S. A virtual dynamic atomic force microscope for image calculations. *Journal of Applied Physics* **97**, 044902, (2005).

16 Nony, L. *et al.* Noncontact atomic force microscopy simulator with phase-locked-loop controlled frequency detection and excitation. *Physical Review B* **74**, 235439, (2006).

17 Gotsmann, B., Anczykowski, B., Seidel, C. & Fuchs, H. Determination of tip–sample interaction forces from measured dynamic force spectroscopy curves. *Applied Surface Science* **140**, 314-319, (1999).

18 Stetter, H. J. The defect correction principle and discretization methods. *Numerische Mathematik* **29**, 425-443, (1978).

19 Walker, H. F. & Ni, P. Anderson Acceleration for Fixed-Point Iterations. *SIAM Journal on Numerical Analysis* **49**, 1715-1735, (2011).

20 Dagdeviren, O. E. & Schwarz, U. D. Accuracy of tip-sample interaction measurements using dynamic atomic force microscopy techniques: Dependence on oscillation amplitude, interaction strength, and tip-sample distance. *Review of Scientific Instruments* **90**, 033707, (2019).

21 Berwanger, J., Polesya, S., Mankovsky, S., Ebert, H. & Giessibl, F. J. Atomically Resolved Chemical Reactivity of Small Fe Clusters. *Physical Review Letters* **124**, 096001, (2020).

22 Higgins, M. J. *et al.* Structured Water Layers Adjacent to Biological Membranes. *Biophysical Journal* **91**, 2532-2542, (2006).

23 Pielmeier, F. & Giessibl, F. J. Spin Resolution and Evidence for Superexchange on NiO(001) Observed by Force Microscopy. *Physical Review Letters* **110**, 266101, (2013).

24 Sader, J. E. The automation of robust interatomic-force measurements. *Review of Scientific Instruments* **91**, 103702, (2020).

# Supplementary Information

# Self-consistent measurement of nanoscale interaction forces

Omur E. Dagdeviren[1,*], Nuray Basaran[1], and Bugrahan Guner[2,3,*]

[1]Department of Mechanical Engineering, École de technologie supérieure, University of Quebec, Montreal, Quebec H3C 1K3, Canada. [2]Department of Mechanical Engineering, Yale University, New Haven, Connecticut 06520, USA. [3]Department of Mechanical Engineering, Bilkent University, 06800 Ankara, Turkey.

*Corresponding authors’ e-mail: omur.dagdeviren@etsmtl.ca, bugrahanguner@bilkent.edu.tr

## Contents

**Supplementary Table 1 | Notation and default values.** Distances are measured from the surface, increasing away from it. “Default” is the value used when the user sets nothing. The first block gives the notation used throughout and the default settings; each further block gives the symbols introduced in one Supplementary Note, with the values used there.

| Symbol | Meaning | Default or typical value |
| --- | --- | --- |
| **General notation and default settings** | | |
| $z$ | set point: rest position of the tip (unperturbed cantilever position) | data grid, spacing $\Delta z$ |
| $d=z-A$, $d(z)$ | closest approach of the unperturbed oscillation (nearest tip-sample distance); true closest approach of the tip, including the static deflection | returned by the forward model |
| $A$, $k$, $f_0$, $Q$ | zero-to-peak amplitude, stiffness, free resonance frequency, quality factor | user input |
| $\Omega = \Delta f/f_0$ | normalized frequency shift | - |
| $\Delta f_{\text{exp}}$, $\Delta f_{\text{t}}$ | measured curve; target curve (de-noised data plus tail) | - |
| $\sigma$ | noise level of $\Delta f$ | $1.4826\,\text{MAD}(\Delta^2 \Delta f)/\sqrt{6}$ |
| $G$ | forward model: force law → model frequency shift and $d(z)$ | virtual FM-AFM |
| $\mathcal{M}$, $\mathcal{M}_{d(z)}$ | direct method (Sader-Jarvis, hybrid or matrix), built on the axis $d$ or $d(z)$ | chosen technique |
| $F_n$, $r_n$ | force after $n$ iterations; residual $\Delta f_{\text{t}} - G(F_n)$ | $F_0 = \mathcal{M}[\Delta f_{\text{t}}]$ |
| $\text{err}_n$ | rms($r_n$) over the data points (closure against the target) | - |
| tol | closure tolerance | $\max(10^{-5}\,\text{rms}\,\Delta f,\ 0.1\sigma)$ |
| $\alpha_n$ | step length | 1, halved after a rejected trial |
| - | Anderson memory (number of stored steps) | 5 |
| - | maximum number of iterations | 20 |
| $\lambda_{\text{tail}}$ | decay length of the exponential tail | fitted |
| $N_{\text{c}}$ | time steps per oscillation cycle | $\lfloor \min(\max(50/\sqrt{6\Delta z/A}, 128), 1024) \rfloor$ |
| $K_p$ | gain of the amplitude controller | $0.5\,Q/\pi$ |
| - | settling / measured cycles of the virtual FM-AFM | 20 / 40 |
| $N_q$ | Gauss-Chebyshev nodes of the first-order model | 600 |
| $\alpha_{\text{M}} = A/\Delta d$ | grid parameter of the matrix method | $\text{round}(A/\Delta z)$, limited to 100-1,000, then raised until $\Delta d \leq 1$ pm (cost-limited) |
| **Supplementary Note 1** | | |
| $F$ | tip-sample force (force law) as a function of distance; primes denote derivatives with respect to distance, and $F^{(4)}$ is the fourth derivative | - |
| $u$, $u^*$ | position in the cycle, $u = \cos \omega t$, so that the tip is at $d + A(1 + u)$; $u^*$ is the value of $u$ at which the tip reaches a force step | - |
| $\omega$, $t$ | angular frequency of the oscillation and time | - |

| Symbol | Meaning | Default or typical value |
| --- | --- | --- |
| $d_{\text{step}}$, $F_{\text{step}}$ | position and height of a force step (also Supplementary Note 8) | - |
| $\xi$ | integration variable along the distance axis (also Supplementary Notes 2, 6, 13 and 15) | - |
| **Supplementary Note 2** | | |
| $d_1, \ldots, d_N$ | points of the extended grid (data plus tail) in increasing order | - |
| $N$ | number of points of the extended grid | - |
| $i$, $j$ | indices of grid points, set points, nodes and terms of sums | - |
| $\Omega_i$, $\Delta f_i$, $F_j$ | values of $\Omega$, $\Delta f$ and $F$ at the grid points $d_i$ and $d_j$ (likewise $F_N$ at $d_N$) | - |
| $\xi$, $\xi_i$ | integration variable along the distance axis and ends $\xi_i$ and $\xi_{i+1}$ of a grid interval | - |
| $\rho$, $\rho_0$, $\rho_1$, $\Delta\xi$ | distance $\rho = \xi - d_j$ from the point $d_j$ at which the force is computed, its values $\rho_0$ and $\rho_1$ at the ends of a grid interval and the interval width $\Delta\xi = \rho_1 - \rho_0$ | - |
| $P_0$, $P_1$ | integrals of $\rho^{-1/2}$ and $(\rho - \rho_0)\rho^{-1/2}$ over a grid interval (equation (SE4)) | - |
| $c_{1/2}$, $c_{3/2}$ | coefficients $A^{1/2}/(8\sqrt{\pi})$ and $A^{3/2}/\sqrt{2}$ of the Sader-Jarvis formula (equation (SE5)) | - |
| $\mathbf{H}_{ji}$ | matrix of the Sader-Jarvis formula after product integration (equation (SE6)); $\mathbf{H}(D_n)$ is the same matrix built on the axis $D_n(z)$ | - |
| $k_{\text{ts}}$ | tip-sample force gradient, $k_{\text{ts}} = k[(1 + \Omega)^2 - 1]$ | - |
| $F_{\text{SJ}}$, $F_{\text{hyb}}$ | forces from the Sader-Jarvis formula and from the hybrid method (equation (SE7)) | - |
| $\zeta_j$, $\Delta d$ | nodes and step of the uniform grid of the matrix method, $\zeta_j = d_1 + (j - 1)\Delta d$ and $\Delta d = A/\alpha_{\text{M}}$ | $\Delta d$ at most 1 pm (cost-limited) |
| $l$, $W_l$, $b_1$, $b_2$ | summation index, weights and arguments of the weights of the matrix method (equation (SE8)) | - |
| $L$ | length of the curve | - |
| $h_0$ | noise gain of the smoothing filter | - |
| $C$, $d_s$, $\beta$ | prefactor, offset and exponent of a power-law force (a tail option; also Supplementary Notes 15 and 16), $-C/(d - d_s)^{\beta}$ | $\beta = 2$ |
| **Supplementary Note 3** | | |
| $\Delta f_{\text{model}}$ | frequency shift computed by the forward model | - |
| $z_i$, $d_i$ | rest position and closest approach at set point $i$ ($z_1$ is the first set point) | - |

| **Symbol** | **Meaning** | **Default or typical value** |
| --- | --- | --- |
| $u_i$ | Gauss-Chebyshev nodes, $u_i = \cos[(2i-1)\pi/2N_q]$ | - |
| $\omega_0$, $m_{\mathrm{eff}}$ | angular resonance frequency, $\omega_0 = 2\pi f_0$, and effective mass of the cantilever, $m_{\mathrm{eff}} = k/\omega_0^2$ | - |
| $q$, $\dot{q}$, $\ddot{q}$ | deflection of the cantilever from its rest position $z$ (the tip is at $z + q$) and its first and second time derivatives | - |
| $q_{\mathrm{s}}(z)$ | static deflection, $q_{\mathrm{s}}(z) = d(z) - d$, the shift of the closest approach caused by the force (also Supplementary Note 9) | - |
| $\chi$ | gain of the excitation, which is proportional to the velocity (equations (SE10) and (SE12)) | - |
| $\tau$, $X$ | dimensionless time, $\tau = \omega_0 t$, and deflection, $X = q/A$; primes on $X$ denote derivatives with respect to $\tau$ (equation (SE11)) | - |
| $h$ | time step of the Runge-Kutta integration, $h = 2\pi/N_{\mathrm{c}}$ | - |
| $X_{\mathrm{max}}$, $X_{\mathrm{min}}$, $a$ | largest and smallest $X$ in a cycle and the amplitude in units of $A$, $a = (X_{\mathrm{max}} - X_{\mathrm{min}})/2$ | - |
| $\psi$ | factor of the controller gain, $K_p = \psi Q/\pi$ (equation (SE12)) | 0.5 |
| $\tau_1, \ldots, \tau_{41}$ | times of 41 consecutive upper turning points (equation (SE13)) | - |
| $\nu$, $\nu_{\mathrm{ref}}$ | frequency of the oscillator and of its force-free twin in units of $f_0$ (equations (SE13) and (SE14)) | - |
| **Supplementary Note 4** | | |
| $y$, $y_{\mathrm{t}}$ | signal and its measured value in the scalar example | - |
| $g$, $m$ | response and approximate inverse in the scalar example | - |
| $\alpha$, $\mu$ | step length and $\mu = m'(y_{\mathrm{t}})g'(F^*)$ in the scalar example (equations (SE16) and (SE17)); for a force curve, the eigenvalues of $\mathcal{M}G$ take the place of $\mu$ (Supplementary Note 4.3) | - |
| $F^*$, $e_n$ | fixed point of the iteration (the exact solution) and error of iterate $n$, $e_n = F_n - F^*$ | - |
| $I$, $E$ | identity operator and error operator of the direct method | - |
| $\delta F$, $d_c$ | small force bump and its position | - |
| $\Delta\mathbf{F}$, $\Delta\mathbf{R}$ | matrices whose columns are the last force steps $F_n - F_{n-1}$ and the residual changes $r_n - r_{n-1}$ they caused (Anderson mixing) | - |
| $\gamma$ | coefficients of the Anderson mixing (equation (SE20)) | - |
| $\bar{F}_n$, $\bar{r}_n$ | force and residual after Anderson mixing (equation (SE20)) | - |
| $\Delta^2$, MAD | second difference, $\Delta^2 \Delta f_i = \Delta f_{i+1} - 2\Delta f_i + \Delta f_{i-1}$, and median absolute deviation | - |

| Symbol | Meaning | Default or typical value |
| --- | --- | --- |
| $D_0(z)$, $D_n(z)$ | closest approach returned by the forward model for $F_0$ and for $F_n$ | - |
| $c_n$, $c_0$ | force correction in iteration $n$, computed with the direct method on the axis $D_n(z)$ (step 9); $c_0$ is the first correction in the example with the soft cantilever | - |
| $F_{\mathrm{try}}$, $\mathrm{err}_{\mathrm{try}}$ | trial force $F_{\mathrm{try}} = \bar{F}_n + \alpha_n c_n$ and its residual $\mathrm{err}_{\mathrm{try}}$; the trial is accepted if $\mathrm{err}_{\mathrm{try}} < \mathrm{err}_n$ (steps 10 and 11) | - |
| gain | relative decrease of the residual in an accepted step, $1 - \mathrm{err}_{\mathrm{try}}/\mathrm{err}_n$ (step 12) | stop below 0.1% (2% once $\mathrm{err}_n < \sigma$) |
| $F_{\mathrm{iterated}}$, $F_{\mathrm{direct}}$ | iterated force and direct force (a single inversion) | - |
| $F_{\mathrm{min}}$, $d^*$ | value and position of the force minimum | - |
| $\mathcal{M}_{\mathrm{hyb}}$ | hybrid method used as an operator | - |
| **Supplementary Note 5** | | |
| $\Delta F_{\mathrm{min}}$ | change of the force minimum by the iteration, $F_{\mathrm{min,iterated}} - F_{\mathrm{min,direct}}$ (measured curves), or its error, $F_{\mathrm{min}} - F_{\mathrm{min,true}}$ (known forces) | - |
| $d_0$ | zero-force point (onset of repulsion; also Supplementary Note 13) | - |
| $\Delta d^*$, $\Delta d_0$, $\Delta d_{\mathrm{ip}}$ | shifts of the force minimum, the zero-force point and the steepest point on the attractive side; a positive shift places the point farther from the surface | - |
| $\Delta U_{\mathrm{min}}$ | error of the minimum of the potential | - |
| $\Delta f_{\mathrm{dip}}$ | depth of the attractive dip of $\Delta f$ | - |
| $P$ | P value of the Mann-Whitney test | - |
| **Supplementary Note 7** | | |
| $J$ | response matrix $J = \partial \Delta f / \partial F$ of the Gauss-Newton iteration | - |
| **Supplementary Note 8** | | |
| $E_0$, $\kappa$, $r_{\mathrm{m}}$ | energy, inverse decay length and equilibrium distance of the Morse force | 0.25 eV, $\kappa^{-1}$ = 45 pm, 0.23 nm |
| $F_b$, $\lambda_b$ | amplitude and decay length of the exponential background of the Morse force | 0.3 nN, 0.25 nm |
| $A_{\mathrm{H}}$, $R_{\mathrm{t}}$ | Hamaker constant and tip radius (also Supplementary Notes 10 and 16.1) | 0.2 aJ, 10 nm |
| $a_0$ | contact distance of the van der Waals-DMT force (also Supplementary Note 16.1) | 0.3 nm |
| $E^*$ | combined elastic modulus of tip and sample, $1/E^* = (1 - \nu_{\mathrm{t}}^2)/E_{\mathrm{t}} + (1 - \nu_{\mathrm{s}}^2)/E_{\mathrm{s}}$ | 1.09 GPa |

| Symbol | Meaning | Default or typical value |
| --- | --- | --- |
| $E_{\mathrm{t}}$, $E_{\mathrm{s}}$, $\nu_{\mathrm{t}}$, $\nu_{\mathrm{s}}$ | Young’s moduli and Poisson ratios of tip and sample | 130 GPa, 1 GPa, 0.3, 0.3 |
| $d_k$, $B$, $\lambda$ | position of the kink, slope of the force below it (also Supplementary Note 16) and decay length above it | 0.3 nm, 10 N $\mathrm{m}^{-1}$, 0.15 nm |
| **Supplementary Note 10** | | |
| $F_{\mathrm{off}}$ | constant force offset | −1 nN |
| $F_{\mathrm{Hertz}}$, $F_{\mathrm{rec}}$ | Hertz contact force and reconstructed force | - |
| **Supplementary Note 11** | | |
| $d_{\mathrm{infl}}$, $\delta_{\mathrm{infl}}$ | inflection point of the force; its distance from the closest point of the curve, $\delta_{\mathrm{infl}} = d_{\mathrm{infl}} - d_1$ | - |
| $S$, $L_{\mathrm{infl}}$ | criterion $S = \delta_{\mathrm{infl}}^2 F'''/(4F')$ of the inflection-point test and length $L_{\mathrm{infl}} = \sqrt{-F'/F'''}$; for $S < -1$ the inversion may be ill-posed at amplitudes between $L_{\mathrm{infl}}$ and $\delta_{\mathrm{infl}}/2$ | - |
| **Supplementary Note 13** | | |
| $d_{\mathrm{ip}}$ | steepest point on the attractive side, the largest $F'$ beyond $d^*$ where $F < F_{\mathrm{min}}/4$ | - |
| $l_{\mathrm{c}}$ | curvature length at the force minimum, $l_{\mathrm{c}} = (\lvert F_{\mathrm{min}}\rvert/F'')^{1/2}$ | - |
| $U$, $U_{\mathrm{min}}$ | energy $U(d)$, the integral of $F$ from $d$ to infinity, and its minimum | - |
| $N_{\mathrm{rep}}$ | number of noise replicas | - |
| **Supplementary Note 14** | | |
| $A_0$ | amplitude of each part of a ramp, taken far from the surface (also Supplementary Note 15.11) | - |
| **Supplementary Note 15** | | |
| $\varepsilon$, $\Delta A$ | relative amplitude error, $\varepsilon = \Delta A/A$, and amplitude error | - |
| $F_\varepsilon$, $\hat{F}_\varepsilon$ | force reconstructed with the amplitude $A(1 + \varepsilon)$ and its spectrum | - |
| $p$, $\lambda$ | inverse decay length of an exponential force component and its decay length (also Supplementary Notes 5 and 8), $\lambda = 1/p$ | - |
| $x$ | amplitude in units of the decay length, $x = pA$ | - |
| $I_0$, $I_1$, $\varphi$ | modified Bessel functions of the first kind of order 0 and 1, and the integration variable of their integral representation | - |
| $T$, $\Phi$, $\Phi_{\mathrm{SJ}}$ | transfer factor, $T(x) = e^{-x} I_1(x)$, and inversion factors of the exact inversion, $\Phi(x) = x/T(x)$, and of the Sader-Jarvis formula (equations (SE23) and (SE26)) | - |

| Symbol | Meaning | Default or typical value |
| --- | --- | --- |
| $\hat{F}$, $\hat{\Omega}$ | spectra of $F$ and $\Omega$ over the inverse decay length $p$ (Laplace transforms) | - |
| $\Gamma$ | gamma function | - |
| $R$ | ratio of the reconstructed and true components of the force, $R(x, \varepsilon) = \Phi((1 + \varepsilon)x)/\Phi(x)$ (equation (SE27)) | - |
| $s$, $\bar{s}$ | exponent of the error law for one exponential, $s(x)$, and for a force, $\bar{s}(d)$, with $\Delta F/F = \bar{s}\varepsilon$ (equations (SE28) and (SE30)) | - |
| $O$ | $O(\varepsilon^2)$ stands for terms of second order in $\varepsilon$ | - |
| $w_d$ | weight of the inverse decay length $p$ in the force at $d$, $w_d(p) = \hat{F}(p)e^{-pd}/F(d)$ | - |
| $\lambda_{\text{max}}$, $\lambda_{\text{min}}$ | largest and smallest decay length of the force components (equation (SE34)) | - |
| $\bar{s}_\beta$, $\eta$ | exponent of the error law for a power law with exponent $\beta$ and its argument, $\eta = A/(d - d_s)$ (equation (SE35)) | - |
| $\theta$ | integration variable of equation (SE35), $\theta = p(d - d_s)$, so that $\eta\theta = pA$ | - |
| $F_{\text{SJ},0}$, $F_{\text{SJ},1/2}$, $F_{\text{SJ},3/2}$ | terms of the Sader-Jarvis formula proportional to $A^0$, $A^{1/2}$ and $A^{3/2}$ | - |
| $s_{\text{SJ}}$ | exponent of the direct Sader-Jarvis and hybrid forces (equation (SE40)) | - |
| $\Delta F$ | change of the force caused by the amplitude error; $\Delta F\vert_d$ is the change at a fixed tip height (equation (SE41)) | - |
| $u_A$, $u_{\text{noise}}$, $u_F$ | relative standard uncertainty of the amplitude, statistical uncertainty of the force from the noise replicas and combined uncertainty of the force (equation (SE42)) | - |
| $F_+$, $F_-$, $\delta$ | forces reconstructed with the amplitudes $A(1 \pm \delta)$ | - |
| **Supplementary Note 16** | | |
| $A_i$ | amplitude at point $i$ of a curve, with closest approach $d = z - A_i$ | - |
| $F_{\text{true}}$, $F_{\text{min,true}}$ | true force and its minimum (also Supplementary Notes 4 and 5) | - |
| $B$, $d_{\text{max}}$ | slope (as in Supplementary Note 8) and outer end of the ramp and triangle forces (equations (SE44)-(SE46)) | 1 nN $nm^{-1}$, 1 nm |
| $E_0$, $r_{\text{m}}$ | well depth and position of the energy minimum of the Lennard-Jones force (equation (SE47)) | 4.188 eV, 0.3007 nm |

# Supplementary Note 1. First-order theory and the response to a force step

Let $d$ be the closest approach of the unperturbed oscillation (the rest position $z$ of the tip minus the amplitude $A$), $k$ the stiffness, $f_0$ the free resonance frequency and $\Omega = \Delta f/f_0$. To first order in the interaction[SR1,SR2] the frequency shift is the average of the force over one cycle, weighted with the deflection,

$$\Delta f(d) = -\frac{f_0}{\pi k A}\int_{-1}^{1} F\left(d + A(1+u)\right)\frac{u}{\sqrt{1-u^2}}\,\mathrm{d}u, \tag{SE1}$$

where $u = \cos\omega t$ and the tip position is $z + Au = d + A(1+u)$. The virtual FM-AFM of Supplementary Note 3 contains equation (SE1) as its first-order limit.

For a force step with $F(d) = F_{\mathrm{step}}$ for $d < d_{\mathrm{step}}$ and $F = 0$ beyond, only the part of the cycle with $d + A(1+u) < d_{\mathrm{step}}$, that is $u < u^* = \left(d_{\mathrm{step}} - d - A\right)/A$, contributes. With $\int_{-1}^{u^*} u\,(1-u^2)^{-1/2}\,\mathrm{d}u = -\sqrt{1-u^{*2}}$,

$$\Delta f(d) = \frac{f_0 F_{\mathrm{step}}}{\pi k A}\sqrt{1 - \left(\frac{d - d_{\mathrm{step}} + A}{A}\right)^2} \quad \left(d_{\mathrm{step}} - 2A < d < d_{\mathrm{step}}\right),$$

$$\Delta f = 0 \text{ otherwise}, \tag{SE2}$$

a half-ellipse of width $2A$ and depth $f_0 F_{\mathrm{step}}/\pi k A$. For $d < d_{\mathrm{step}} - 2A$ the tip feels the constant force $F_{\mathrm{step}}$ during the whole cycle; the integral over the full cycle vanishes and so does $\Delta f$ (Supplementary Note 10). Because every force is a superposition of steps, $F(d) = -\int_d^{\infty} F'(\xi)\,\mathrm{d}\xi$, equation (SE2) is the weight function of FM-AFM[SR3]. Its vertical tangents at $d = d_{\mathrm{step}}$ and $d = d_{\mathrm{step}} - 2A$ are the origin of the edge artefacts of the direct methods (Fig. 2d). The virtual FM-AFM reproduces equation (SE2) to 0.03 Hz r.m.s. (0.3 Hz at most, at the edges) for $F_{\mathrm{step}} = -1$ nN, $A = 0.2$ nm and $k = 1{,}800$ N m$^{-1}$ (Supplementary Note 8); the remaining difference is the static deflection $F_{\mathrm{step}}/k = -0.56$ pm.

# Supplementary Note 2. Direct methods

All three methods act on the target curve $\Delta f_{\mathrm{t}}$ on the extended grid $d_1 < d_2 < \cdots < d_N$ (data plus exponential tail, Supplementary Note 2.4). They are used in two roles: once to give the first force, and in every iteration to turn a frequency-shift residual into a force correction (Supplementary Note 4).

## 2.1 Sader-Jarvis formula by product integration

The Sader-Jarvis formula[SR4] is

$$F(d) = 2k \int_d^{\infty} \left[ \left( 1 + \frac{A^{1/2}}{8\sqrt{\pi(\xi - d)}} \right) \Omega(\xi) - \frac{A^{3/2}}{\sqrt{2(\xi - d)}} \frac{\mathrm{d}\Omega}{\mathrm{d}\xi} \right] \mathrm{d}\xi. \tag{SE3}$$

We take $\Omega$ piecewise linear between the grid points and integrate every interval exactly. For the force at $d_j$ and an interval $[\xi_i, \xi_{i+1}]$ with $\rho_0 = \xi_i - d_j$, $\rho_1 = \xi_{i+1} - d_j$ and $\Delta\xi = \rho_1 - \rho_0$, define

$$P_0 = 2\left(\sqrt{\rho_1} - \sqrt{\rho_0}\right), \qquad P_1 = 2/3 \left(\rho_1^{3/2} - \rho_0^{3/2}\right) - \rho_0 P_0, \tag{SE4}$$

the integrals of $\rho^{-1/2}$ and $(\rho - \rho_0)\rho^{-1/2}$ over the interval. With $c_{1/2} = A^{1/2}/(8\sqrt{\pi})$ and $c_{3/2} = A^{3/2}/\sqrt{2}$, the interval contributes

$$\left[ 1/2\, \Delta\xi + c_{1/2} \left( P_0 - \frac{P_1}{\Delta\xi} \right) + c_{3/2} \frac{P_0}{\Delta\xi} \right] \Omega_i + \left[ 1/2\, \Delta\xi + c_{1/2} \frac{P_1}{\Delta\xi} - c_{3/2} \frac{P_0}{\Delta\xi} \right] \Omega_{i+1} \tag{SE5}$$

to the integral in equation (SE3). Summing over $i \geq j$ gives a matrix $\mathbf{H}$ with

$$F_j = \frac{2k}{f_0} \sum_i \mathbf{H}_{ji}\, \Delta f_i. \tag{SE6}$$

The first interval ($\rho_0 = 0$), which contains the integrable singularity, is integrated exactly like the others, so no end-point corrections are needed, and no derivative of $\Omega$ is ever formed numerically. The construction works on any grid, including the true-axis grid $d(z)$ of Supplementary Note 4.6 (step 9) and the non-uniform grids of extended data. The classic discretization (trapezoidal rule, central-difference $\mathrm{d}\Omega/\mathrm{d}\xi$ and analytic corrections for the first interval) and why it fails inside the loop are discussed in Supplementary Note 6.

## 2.2 Hybrid method

The hybrid method[SR5] replaces the small-amplitude term of the Sader-Jarvis formula by the exact harmonic relation between frequency and force gradient, $k_{\mathrm{ts}} = k[(1 + \Omega)^2 - 1] = k(2\Omega + \Omega^2)$, which gives

$$F_{\mathrm{hyb}}(d) = F_{\mathrm{SJ}}(d) + k \int_d^{\infty} \Omega\,(\xi)^2\, \mathrm{d}\xi. \tag{SE7}$$

With $\Omega$ piecewise linear the additional integral is exact: an interval contributes $\Delta\xi(\Omega_i^2 + \Omega_i\Omega_{i+1} + \Omega_{i+1}^2)/3$. Because the hybrid method is non-linear in $\Delta f$, its correction in the loop is the difference of two hybrid forces (Supplementary Note 4.8).

## 2.3 Matrix method

The matrix method[SR3,SR6] discretizes equation (SE1) on an equidistant grid $\zeta_j = d_1 + (j - 1)\Delta d$ with $\Delta d = A/\alpha_{\mathrm{M}}$ and an integer $\alpha_{\mathrm{M}}$. Then

$$\Delta f_j = \frac{f_0}{\pi k A} \sum_{l=0}^{2\alpha_{\mathrm{M}}} W_l\, F_{j+l}, \qquad W_l = \sqrt{1 - b_1^2} - \sqrt{1 - b_2^2}, \tag{SE8}$$

with $b_2 = 1 - 2l/(2\alpha_{\mathrm{M}} + 1)$ and $b_1 = 1 - 2(l + 1)/(2\alpha_{\mathrm{M}} + 1)$, and $F = 0$ beyond the end of the grid. The band matrix is upper triangular and is solved by back substitution from the far end. The data are interpolated onto the grid with a not-a-knot cubic spline, and the result is interpolated back onto the data grid. Following ref.[SR6] we use integer $A/\Delta d$. By default $\alpha_{\mathrm{M}} = \mathrm{round}(A/\Delta z)$ is limited to 100-1,000 and then raised until the grid step $\Delta d = A/\alpha_{\mathrm{M}}$ is at most 1 pm, as long as one back substitution, $2\alpha_{\mathrm{M}} L/\Delta d$ multiply-adds for a curve of length $L$, stays below $4 \times 10^8$. This gives $\alpha_{\mathrm{M}} = 100$ for the stiff sensor ($\Delta d = 0.5$ pm), the benchmark and the kink ($\Delta d = 1$ pm), 200 for the step and 1,000 for the soft cantilever ($\Delta d = 1$ pm). The matrix method is linear, so its correction in the loop is $\mathcal{M}[r_n]$.

## 2.4 Tail extension

All three inversions integrate $\Delta f$ to infinite distance. If the lightly smoothed curve has not decayed below $3\sigma\sqrt{h_0}$ over the last 5% of the points ($h_0$ is the noise gain of the smoothing filter), an exponential is fitted to the last quarter of the data and the curve is extended by $2A + 8\lambda_{\mathrm{tail}}$ beyond the last data point, with step sizes growing geometrically by 15% up to $\max(\Delta z, \lambda_{\mathrm{tail}}/3, L/300)$. If the curve does not decay cleanly (for example, because of a frequency offset) no tail is added and a warning is issued. The fitted decay length is limited to the length of the curve, because a longer decay is not determined by the data. Power-law tails, such as van der Waals attraction, are better covered by measuring further out; for the benchmark, the data therefore extend to 20 nm on a coarser grid (Supplementary Note 8). For curves that end too early, the software warns when the mean $|\Delta f|$ of the last points exceeds $\max(3\sigma, 0.5\%\ \mathrm{of}\ \max|\Delta f|)$. It can also extend such curves with the first-order $\Delta f$ of a power-law force $-C/(d - d_s)^{\beta}$ ($\beta = 2$ by default) fitted to the last quarter of the data ('Tail', 'power'; see the repository document, Section R2.3).

# Supplementary Note 3. Forward models: what the loop compares with the data

A direct method (Supplementary Note 2) turns a frequency-shift curve into a force. A forward model does the opposite: it takes a force law and predicts the frequency-shift curve that the microscope would record. In the self-consistent iteration (Supplementary Note 4), the forward model acts as the referee: a force is accepted when the forward model maps it onto the measured curve.

## 3.1 What a forward model must deliver

The inputs are the current force law $F(d)$, which can be evaluated at any tip-sample distance $d$ (Supplementary Note 4.5, step 5), the set points $d_1 < \cdots < d_N$ (closest approach of the free oscillation, including the points of the tail), and the probe parameters $f_0$, $k$, $A$ and $Q$.

The outputs are the model frequency shift $\Delta f_{\mathrm{model}}(d_i)$ at every set point and, optionally, the true closest approach $d(z_i)$ of the tip. The two distances differ when the force pulls or pushes the cantilever (static deflection).

Nothing else in the loop depends on the model, so any model with this interface can be used. Supplementary Table 2 summarizes the three models used in this work.

**Supplementary Table 2 | Forward models at a glance.** Cost: one run over the noise-free test curves of Supplementary Note 8 (soft lever: 398 points, 288 steps per cycle; stiff sensor: 358 points, 128 steps per cycle) in MATLAB without a parallel pool.

| Model | Physics included | Gives $d(z)$ | Linear | Cost per run (soft / stiff) | Use when |
|---|---|---|---|---|---|
| First order (built in) | first-order perturbation theory, equation (SE1) | no ($d = z - A$) | yes | 13 ms / 13 ms | small $F/kA$ and negligible deflection; analytic test data |
| First order + static deflection (example of a user model, Supplementary Note 3.5) | equation (SE1) at the quasi-statically deflected position | yes | no | 0.34 s / 0.31 s | illustration of the interface; adequate for stiff sensors only |
| Virtual FM-AFM (built in, default) | nonlinear oscillator with ideal phase-locked loop and amplitude control: anharmonic motion, static deflection, all orders in $F/kA$ | yes | no | 5.2 s / 2.4 s | default; needed for soft cantilevers and whenever $F/kA$ is not small |

## 3.2 The first-order model

To first order in $F/kA$ , the oscillation stays harmonic, and its frequency shift is the force averaged over one cycle with the weight $u/\sqrt{1 - u^2}$ [equation (SE1)], where $u = \cos\omega t$ runs from $-1$ (closest approach) to $+1$ (far turning point). The weight is negative on the half of the cycle closer to the surface and positive on the far half. It diverges at both turning points, where the tip moves slowly and spends most of its time (Supplementary Fig. 1b). An attractive force acting near the closest approach ($F < 0$ where the weight is negative) therefore lowers the frequency.

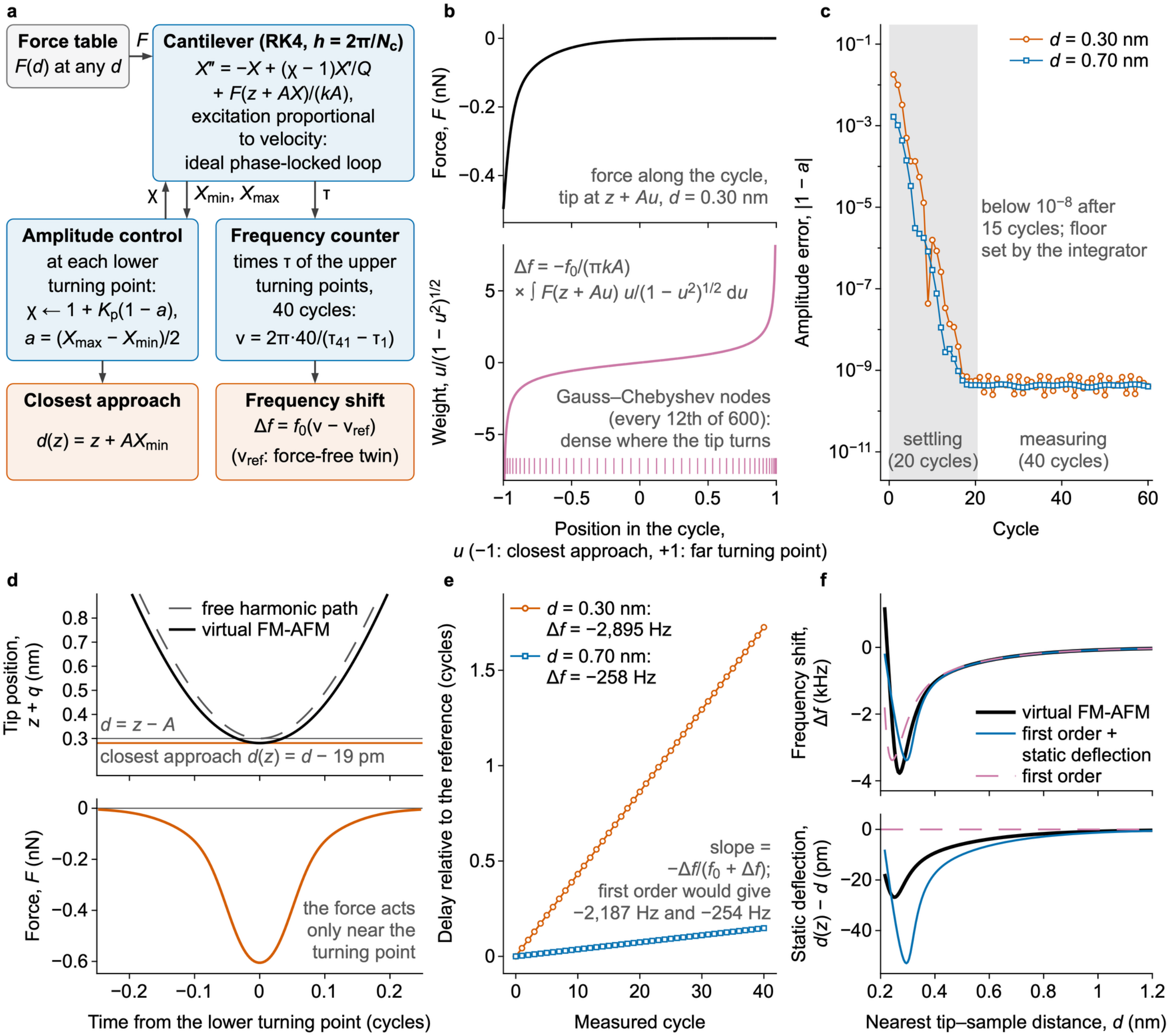

**Supplementary Fig. 1 | The forward model operation.** Soft cantilever ($k = 2$ N m$^{-1}$, $f_0 = 70$ kHz, $A = 1$ nm, $Q = 10^4$) and the true Morse force with background (Supplementary Note 8). **a**, The virtual FM-AFM: one oscillator per set point, driven in phase with its velocity (ideal phase-locked loop), with an amplitude controller acting at every lower turning point, a frequency counter timing the upper turning points, and a force-free twin as a frequency reference. **b**, First-order model at $d = 0.30$ nm: the force met along the cycle (top) is averaged with the weight $u/\sqrt{1 - u^2}$ (bottom), evaluated at Gauss-Chebyshev nodes that crowd towards the turning points (every 12th of the 600 nodes shown). **c**, Amplitude error $|1 - a|$, $a = 1/2\,(X_{\max} - X_{\min})$, after each cycle for two set points: below $10^{-8}$ within 15 of the 20 settling cycles. **d**, Half a measured cycle around the lower turning point at $d = 0.30$ nm: the tip comes 19 pm closer than the free harmonic path (dashed), and the force acts only within about ±0.1 cycle of the turning point. **e**, Frequency measurement: delay of the upper turning points relative to the twin; the slope gives $\Delta f$. **f**, The three models of Supplementary Table 2 applied to the same (true) force: frequency shift (top) and static deflection $d(z) - d$ (bottom). The quasi-static model of Supplementary Note 3.5 overestimates the deflection twofold.

Numerically, the integral is evaluated by Gauss-Chebyshev quadrature with $N_q = 600$ nodes $u_i = \cos[(2i - 1)\pi/2N_q]$. All quadrature weights are equal ($\pi/N_q$), because the factor $1/\sqrt{1 - u^2}$ is built into the node distribution:

$$\Delta f(d) \approx -\frac{f_0}{kAN_q} \sum_{i=1}^{N_q} F\left(d + A(1 + u_i)\right) u_i. \tag{SE9}$$

The nodes crowd towards the turning points, exactly where short-range forces act: the node closest to the surface lies only $A(\pi/2N_q)^2/2 \approx 3.4 \times 10^{-6}A$ above the closest approach.

The model is linear in $F$ (doubling the force doubles $\Delta f$). It has no static deflection, so it returns $d(z) = z - A$, and no anharmonic motion. One run costs 600 force evaluations per set point. All three direct methods are inversions of equation (SE1). The direct methods are therefore almost exact inverses of this model, and with it the loop converges in two or three iterations (Supplementary Note 4.7).

### 3.3 The virtual FM-AFM

The cantilever is a damped harmonic oscillator with effective mass $m_{\mathrm{eff}} = k/\omega_0^2$, driven by an excitation proportional to its velocity:

$$m_{\mathrm{eff}}\ddot{q} + \frac{m_{\mathrm{eff}}\omega_0}{Q}\dot{q} + kq = \chi(t)\,\frac{m_{\mathrm{eff}}\omega_0}{Q}\dot{q} + F(z + q). \tag{SE10}$$

Here $q$ is the deflection from the rest position $z$, so the tip is at $z + q$. In dimensionless time $\tau = \omega_0 t$ and with $X = q/A$,

$$X'' = -X + \frac{\chi - 1}{Q}\,X' + \frac{F(z + AX)}{kA}. \tag{SE11}$$

Because the excitation is proportional to the velocity, it stays exactly 90° ahead of the deflection, as with an ideal phase-locked loop, and the oscillator always runs at its instantaneous resonance frequency.

Supplementary Fig. 1a shows the virtual instrument as a block diagram, and Supplementary Fig. 1c-e follows one oscillator of the soft cantilever ($k = 2$ N $m^{-1}$, $f_0 = 70$ kHz, $A = 1$ nm, $Q = 10^4$; Morse force of Supplementary Note 8) at $d = 0.30$ nm. Every set point gets its own oscillator, and the steps are:

(i) The oscillator is built with its rest position at $z$, and the force is read from the force table (Supplementary Note 4.5, step 5) with one index computation and one cubic polynomial per call.

(ii) The oscillator starts close to the steady state, at its upper turning point with zero velocity and gain $\chi = 1$. The start is shifted by the expected static deflection: $X(0) = 1 + \langle F \rangle/kA$, where $\langle F \rangle$ is the force averaged over the unperturbed cycle (256 Chebyshev nodes). At $d = 0.30$ nm, $X(0) = 0.966$, that is, 34 pm below the free turning point.

(iii) Equation (SE11) is integrated with the classical fourth-order Runge-Kutta scheme at a fixed step $h = 2\pi/N_{\mathrm{c}}$. The number of steps per cycle is chosen from the grid spacing, $N_{\mathrm{c}} = \lfloor \min(\max(50/\sqrt{6\Delta z/A}, 128), 1024) \rfloor$, so that near the turning points the tip moves much less than one grid spacing per step. Here this gives 288 steps per cycle. $N_{\mathrm{c}}$ can also be set by hand; the benchmark of Supplementary Note 8 uses 512, because the Hertz contact has an infinite curvature at $a_0$, and with the automatic 128 steps its loop stalls at about 0.04 Hz.

(iv) To hold the amplitude, the gain is updated at every lower turning point,

$$\chi \leftarrow 1 + K_p[1 - 1/2\,(X_{\max} - X_{\min})], \qquad K_p = \psi\,\frac{Q}{\pi}, \tag{SE12}$$

where $X_{\max}$ and $X_{\min}$ are the last upper and lower turning points. Each turning point is located between two time steps as the root of the cubic Hermite interpolant of the velocity, which uses the velocities and accelerations at both ends of the step. Over one cycle the excitation changes the amplitude by about $\pi(\chi - 1)/Q$, so $\psi = 0.5$ roughly halves the amplitude error per cycle. At $d$ = 0.30 nm the amplitude error is 1.8% after the first half cycle and falls below $10^{-8}$ within 15 cycles. The gain goes from 29.6 to 16.9, 6.2, 1.8 and 0.79 in the first cycles and then settles at 1 to within $10^{-6}$ (Supplementary Fig. 1c). For a conservative force the steady-state gain is exactly 1, because the excitation only has to replace the energy lost to damping.

(v) After 20 settling cycles, the times $\tau_1, \ldots, \tau_{41}$ of the next 41 upper turning points are recorded (Hermite roots), and

$$\nu = \frac{2\pi \cdot 40}{\tau_{41} - \tau_1}. \tag{SE13}$$

(vi) A force-free twin oscillator is integrated with the same step as a reference, and

$$\Delta f = f_0 \, (\nu - \nu_{\mathrm{ref}}). \tag{SE14}$$

With 288 steps per cycle the twin runs at $\nu_{\mathrm{ref}} = 1 - 1.9 \times 10^{-9}$; this is the frequency error of the integrator, and the subtraction cancels it. Supplementary Fig. 1e shows the measurement as a drift. The turning points of the oscillator fall behind those of its twin by 0.043 cycle per cycle at $d$ = 0.30 nm ($\Delta f$ = −2,894.8 Hz) and by 0.0037 cycle per cycle at 0.70 nm (−258.0 Hz). First-order theory gives −2,187.3 Hz and −254.2 Hz.

(vii) The last lower turning point gives

$$d(z) = z + A \, X_{\mathrm{min}}, \tag{SE15}$$

the closest approach including the static deflection $q_{\mathrm{s}}(z) = d(z) - d$. At $d$ = 0.30 nm, $d(z)$ = 0.2810 nm, 19.0 pm closer to the surface than the free oscillation would come (Supplementary Fig. 1d). Over the whole curve $q_{\mathrm{s}}$ reaches −26.8 pm (Supplementary Fig. 1f), comparable to the 45 pm decay length of the bond.

Every oscillator is measured over exactly the same number of cycles, so the result for one set point does not depend on the others. The curve can therefore be split into chunks that are simulated in parallel, with results identical to a serial run (Supplementary Note 12).

### 3.4 Damping, accuracy and limits

In steady state the excitation exactly replaces the energy lost to damping, so $Q$ drops out of $\Delta f$ for conservative forces. For the stiff sensor and the Morse force, $\Delta f$ for $Q = 300$ and $Q = 3 \times 10^4$ agree to $8 \times 10^{-12}$ Hz out of 52 Hz. Compared with equation (SE1), the model adds the static deflection, anharmonic motion and all orders in $F/kA$. The difference reaches 1.2 Hz out of 52 Hz for the stiff sensor and 1.1 Hz out of 67 Hz for the benchmark. For the soft cantilever, it reaches 3.0 kHz at the repulsive wall and 0.85 kHz in the attractive regime, out of 3.8 kHz (Supplementary Fig. 1f). If an oscillator does not complete the required number of cycles (for example, because the oscillation collapses at the wall), the first-order value is used at that distance, and a warning is issued. Dissipative forces and finite controller bandwidths are not included. They can be added to equation (SE10) without changing the iteration (Supplementary Note 3.5).

### 3.5 Generalized forward model

Any function with the interface of Supplementary Note 3.1 can replace the built-in models. The repository document (Section R5.3) explains how such a function is passed to the software and tests an example, a quasi-static model that adds the static deflection to first-order theory: for the stiff sensor it captures most of what first-order theory misses, whereas for the soft cantilever the quasi-static picture fails.

### 3.6 How different are the models?

For the true force of the soft cantilever, first-order theory differs from the virtual FM-AFM by up to 3.0 kHz (341 Hz r.m.s. over the curve). The quasi-static model halves the r.m.s. difference to 178 Hz but is still off by up to 1.4 kHz near the wall (Supplementary Fig. 1f). For the stiff sensor the differences are 1.2 Hz (0.11 Hz r.m.s.) for first-order theory and 0.19 Hz (0.013 Hz r.m.s.) for the quasi-static model. The static deflection is only −0.30 pm there, but the force gradient near the wall is large enough to make it count. These differences set the size of the error that a wrong model leaves in the reconstructed force (Supplementary Note 4.7).

# Supplementary Note 4. The self-consistent iteration, step by step

## 4.1 The idea, with a single unknown

Suppose the force were a single number $F$ and the instrument returned a signal $y = g(F)$. The response $g$ can be evaluated for any trial value (it plays the role of the forward model), but it cannot be inverted in closed form. What is available is an approximate inverse $m \approx g^{-1}$ (it plays the role of a direct method). The direct estimate $F_0 = m(y_{\mathrm{t}})$ of the measured value $y_{\mathrm{t}}$ is wrong whenever $m$ is not the exact inverse of $g$. The iteration

$$F_{n+1} = F_n + \alpha \left[ m(y_{\mathrm{t}}) - m\big(g(F_n)\big) \right] \tag{SE16}$$

repairs this in four moves: (i) run the model on the current guess, $g(F_n)$; (ii) compare it with the measurement; (iii) translate the mismatch into a force correction with the approximate inverse; (iv) take the step.

Supplementary Fig. 2a draws these moves for $g(F) = F - 0.2F^2$, $y_{\mathrm{t}} = 0.8$ (so that $F^* = 1$) and $m_1(y) = y$. The direct result $F_0 = 0.8$ is 20% too small. Each model run is a vertical move from the guess down to the true response, and each correction is a move back up to the measured level along a line whose slope is set by the inverse. The walk ends where the true response crosses the measured level: there $g(F^*) = y_{\mathrm{t}}$, the correction vanishes and $F$ stops changing.

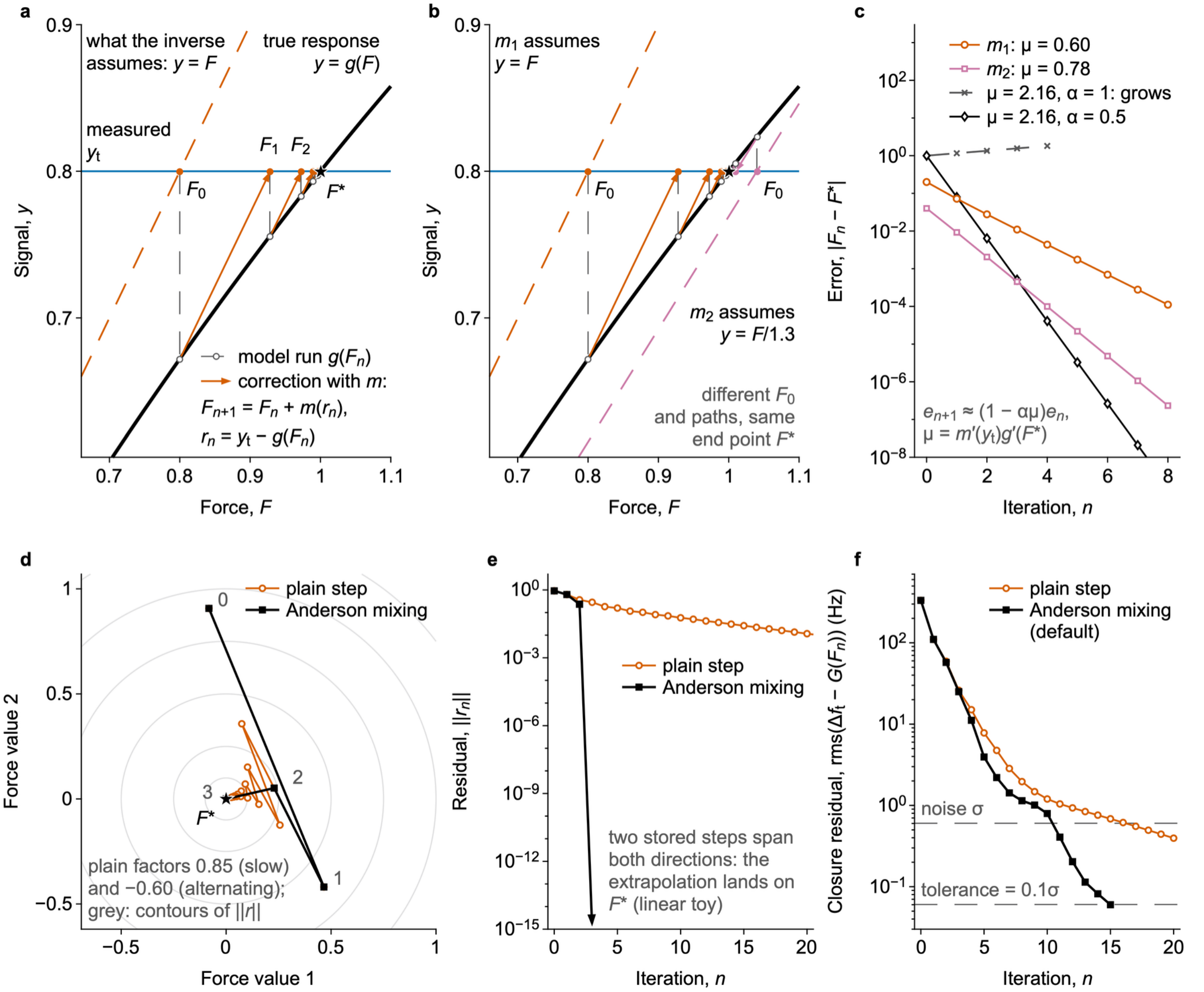

**Supplementary Fig. 2 | The iteration on problems.** **a**, One unknown: true response $y = g(F) = F - 0.2F^2$ (black), measured value $y_t$ (blue) and the response assumed by the approximate inverse $m_1(y) = y$ (dashed). Each model run (grey, down to the curve) is followed by a correction along the inverse’s slope (arrow, up to $y_t$); the walk ends at $F^*$, where $g(F^*) = y_t$. **b**, A second inverse, $m_2(y) = 1.3y$: other first guess, other path, same end point. **c**, Error against iteration and the factor $1 - \alpha\mu$ of equation (SE17); an over-correcting inverse ($\mu = 2.16$) diverges with $\alpha = 1$ and converges with $\alpha = 0.5$. **d**, Two unknowns with plain-step factors 0.85 and −0.60: the plain iteration zig-zags and creeps; Anderson mixing lands on the solution in three steps. **e**, Residuals of **d**. **f**, The same comparison in the real problem (soft cantilever, Sader-Jarvis technique, virtual FM-AFM).

The inverse decides the path, not the destination. At a fixed point $m\big(g(F^*)\big) = m(y_t)$, so $g(F^*) = y_t$ for any inverse that does not map two different signals onto the same force. Supplementary Fig. 2b repeats the walk with a second inverse, $m_2(y) = 1.3y$. Its first guess (1.04) and its path differ, but it ends at the same $F^*$.

The speed of the iteration follows from its behaviour near the fixed point, where the error $e_n = F_n - F^*$ obeys

$$e_{n+1} \approx (1 - \alpha\mu)\, e_n, \qquad \mu = m'(y_t)\, g'(F^*), \tag{SE17}$$

where $\mu$ compares the response that the inverse assumes with the true response. A perfect inverse ($\mu = 1$) finishes in one step. With $\alpha = 1$ the error shrinks for $0 < \mu < 2$, it shrinks fastest when $\mu$ is close to 1, and it grows with alternating sign when $\mu > 2$. In the example, $\mu = 0.6$ for $m_1(y) = y$ (the error falls by a factor of 0.4 per step) and $\mu = 0.78$ for $m_2(y) = 1.3y$ (factor 0.22). An inverse that overestimates the response more than twofold ($\mu = 2.16$ in Supplementary Fig. 2c) makes the error grow by a factor of 1.16 per step. Halving the step ($\alpha = 0.5$) turns this into a reduction by a factor of 0.08 per step. This is why the software halves $\alpha_n$ whenever a step makes things worse (Supplementary Note 4.3).

### 4.2 From one number to a force curve

In the real problem $F$ is a set of force values on the distance grid (typically 400-1,000 numbers), $y$ is the frequency-shift curve, $g$ is the forward model $G$ (Supplementary Note 3) and $m$ is a direct method $\mathcal{M}$ (Supplementary Note 2). Equation (SE16) becomes

$$F_0 = \mathcal{M}[\Delta f_{\mathrm{t}}], \qquad F_{n+1} = F_n + \alpha_n\{\mathcal{M}[\Delta f_{\mathrm{t}}] - \mathcal{M}[G(F_n)]\}, \tag{SE18}$$

an instance of the defect-correction principle[SR7]. As for one number, a fixed point $F^*$ satisfies $\mathcal{M}[G(F^*)] = \mathcal{M}[\Delta f_{\mathrm{t}}]$, and therefore $G(F^*) = \Delta f_{\mathrm{t}}$ wherever $\mathcal{M}$ is injective. The result is the force that the forward model maps onto the data, independent of $\mathcal{M}$. Linearizing $G$ around $F^*$ and writing $\mathcal{M}$ for the linear(ized) inversion, the scalar factor of equation (SE17) becomes an operator,

$$e_{n+1} = (I - \alpha_n \mathcal{M}G)\, e_n. \tag{SE19}$$

If $\mathcal{M}$ is a good approximate inverse, $\mathcal{M}G = I + E$ with a small error operator $E$, and each step multiplies the error by about $\| E \|$. The method therefore sets the speed of the iteration but not its result.

Supplementary Fig. 3 makes $\mathcal{M}G$ visible. A small force bump $\delta F$ is added to the converged force. It is sent through the linearized virtual FM-AFM, which gives its frequency-shift signature $G\,\delta F$, and back through each direct method, which gives $\mathcal{M}G\,\delta F$. For a perfect inverse the bump would come back unchanged. The linearization $G$ was obtained by perturbing each force node in turn (one model run per node; relative step $10^{-4}$, accurate to $5 \times 10^{-6}$ for the stiff sensor and $1 \times 10^{-2}$ for the soft lever).

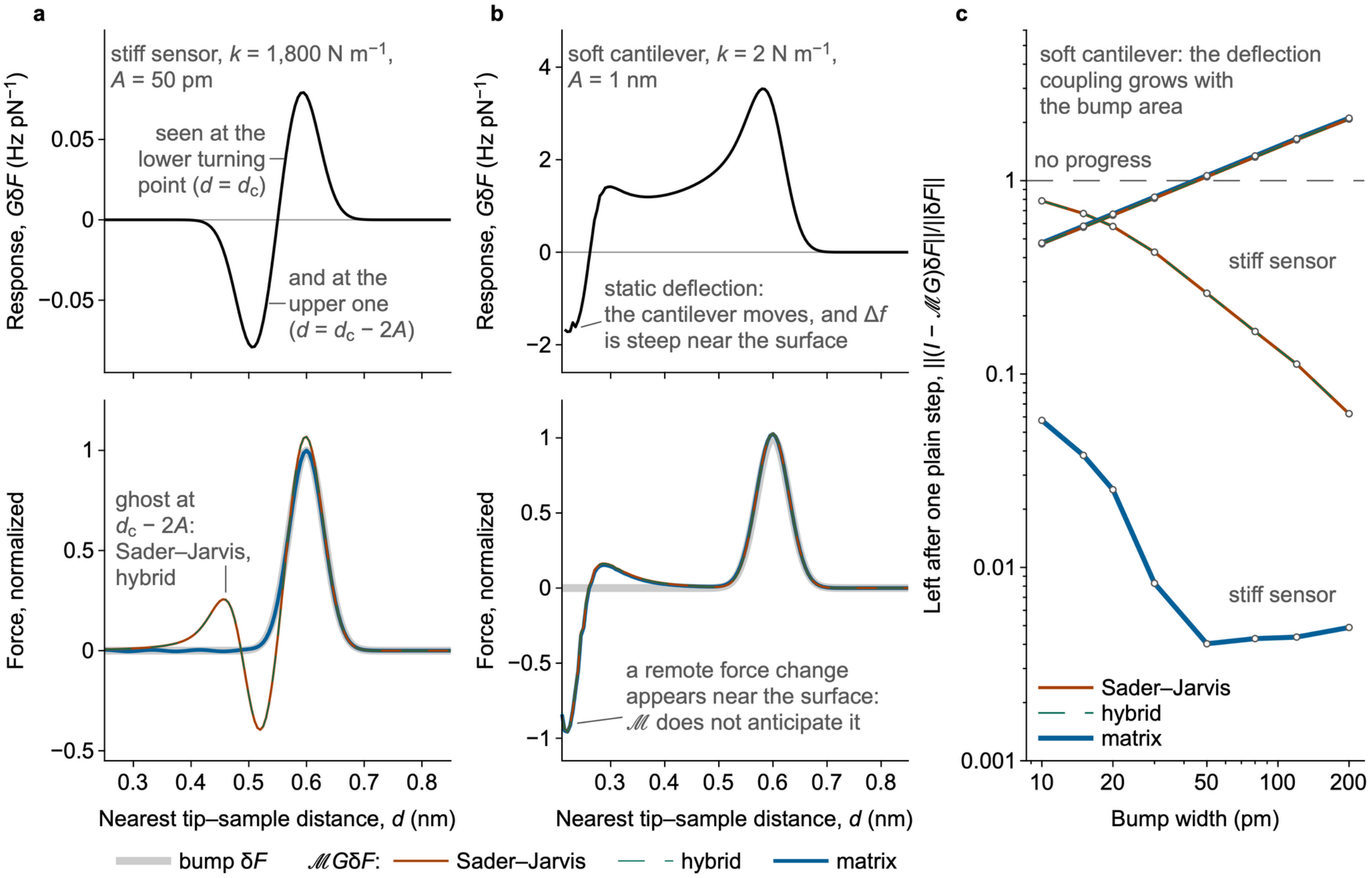

**Supplementary Fig. 3 | What one plain step does to a small force feature.** A force bump $\delta F$ (Gaussian with a standard deviation, or width, of 30 pm, centred at $d_c$ = 0.6 nm) is added to the converged force, sent through the linearized virtual FM-AFM ($G\,\delta F$, top) and back through each direct method ($\mathcal{M}G\,\delta F$, bottom). **a**, Stiff sensor: the signature has one lobe at the closest approach and one at the far turning point; the matrix method returns the bump almost exactly, while Sader-Jarvis and hybrid add a ghost at $d_c - 2A$. **b**, Soft cantilever: the bump returns, but the static deflection couples it to the first data points, which the direct methods do not anticipate. **c**, Fraction of the bump left after one plain step, $\| (I - \mathcal{M}G)\delta F \| / \| \delta F \|$, against the bump width; values above 1 mean that a plain step would make this component worse, which is what the step control and Anderson mixing guard against.

- For the stiff sensor, a bump at $d_c$ is felt twice per cycle, at the closest approach ($d = d_c$) and at the far turning point ($d = d_c - 2A$), which gives the two-lobed signature (Supplementary Fig. 3a, top). The matrix method returns the bump almost unchanged: one plain step leaves 0.8% of a 30 pm wide bump. Sader-Jarvis and the hybrid method return it with a ghost at $d_c - 2A$ and leave 43%. Wider features are inverted better: Sader-Jarvis leaves 6% of a 200 pm bump and 79% of a 10 pm bump (Supplementary Fig. 3c). The ghost is the same edge artefact that the direct methods produce at a force step (Fig. 2d and Supplementary Note 1), and the loop removes it because $G$ sees it.
- For the soft cantilever, the bump itself comes back well, but the inverse also produces a large spurious response at the first data points, whatever the position of the bump (Supplementary Fig. 3b). The cause is the static deflection. A force change anywhere within reach of the oscillation changes the cycle-averaged force, the cantilever moves (here by about 0.05-0.1 pm for a 4 pN bump), and close to the surface, where $\Delta f$ changes by kilohertz over a fraction of a nanometre, this small shift changes $\Delta f$ as much as the bump does. First-order theory, and hence $\mathcal{M}$, knows nothing about this coupling. One plain step therefore leaves 47-210% of a bump, depending on its width.

The linearized operator also predicts the first iteration of the real loop. Starting from the Sader-Jarvis force, one plain step should leave 2.2% of the force error for the stiff sensor and 40% for the soft lever.

The actual nonlinear loop leaves 2.2% (7.11 → 0.157 pN, noise-free data) and 38% (161 → 61.8 pN, noisy data). This is why the stiff sensor needs three iterations and the soft lever about fifteen.

Force components that $G$ does not see are not determined by the data. Examples are constant offsets (Supplementary Note 10) and the directions that make the inversion ill-posed for particular amplitudes (Supplementary Note 11). These components are inherited from $F_0$ and from the way $\mathcal{M}$ treats them, so the three techniques could in principle differ there. In all our test cases the iterated forces of the three techniques agree to 0.35 pN r.m.s. or better (Supplementary Note 8).

### 4.3 Anderson mixing and step control

The key idea is to remember the last few steps and use them to learn how the residual responds to a force change, and never to accept a step that makes the residual worse.

Plain steps are not always enough. With a matrix $\mathcal{M}G$ instead of a number $\mu$, some error components can have $\mu$ close to 0 (slow modes) and others $\mu$ close to 2 (alternating modes). Supplementary Fig. 2d shows a two-number with $\mu = 0.15$ and 1.6, that is, plain-step factors of 0.85 and −0.60. The plain iteration zig-zags across the valley while it creeps along it, and after 20 steps the residual has fallen only by a factor of about 80 (Supplementary Fig. 2e).

Anderson (multisecant) mixing[SR8,SR9] keeps the last (at most five) force steps $F_n - F_{n-1}$ and the residual changes $r_n - r_{n-1}$ they caused, as the columns of the matrices $\Delta\mathbf{F}$ and $\Delta\mathbf{R}$. It finds the combination of past steps that best cancels the current residual,

$$\gamma = \underset{\gamma}{\operatorname{argmin}} \parallel r_n - \Delta\mathbf{R}\,\gamma \parallel, \qquad \bar{F}_n = F_n - \Delta\mathbf{F}\gamma, \qquad \bar{r}_n = r_n - \Delta\mathbf{R}\gamma, \tag{SE20}$$

solved by a truncated singular-value decomposition (relative cut-off $10^{-10}$). The correction is then computed from the extrapolated residual $\bar{r}_n$ and added to the extrapolated force $\bar{F}_n$. The memory learns, from the steps already taken, how the residual responds to force changes in the directions explored so far, including the deflection coupling that $\mathcal{M}$ ignores. In the linear two-number, two stored steps describe the response completely and the third step lands on $F^*$ (Supplementary Fig. 2d,e).

In the real problem (soft lever; Supplementary Fig. 2f) the plain iteration reaches 0.40 Hz against the target after the maximum of 20 iterations. Anderson mixing reaches the tolerance (0.060 Hz) after 15. Started from the same force, the Anderson step leaves on average less of the residual than the plain step: for example 35% instead of 57% in iteration 5 and 51% instead of 88% in iteration 11 (Supplementary Note 4.6, step 8). The final forces agree (0.39 and 0.40 pN r.m.s. error). Anderson mixing shortens the loop; it does not change the answer.

The step control accepts a trial only if it lowers the residual. If the Anderson trial fails, the memory is cleared and the plain step is tried from the current force. If that fails too, $\alpha_n$ is halved, up to five trials per iteration in total. After a step accepted at the first try, $\alpha_n$ is doubled again for the next iteration, up to its initial value of 1. In the soft-lever example every trial was accepted at the first try. Supplementary Note 4.6 (step 11) shows two cases in which the control acted, both at residuals far below the noise level.

## 4.4 The algorithm

Supplementary Fig. 4 shows the algorithm as a flowchart, and Supplementary Table 1 explains the symbols. The step numbers are used throughout Supplementary Notes 4.5 and 4.6 and in Supplementary Figs. 4-6.

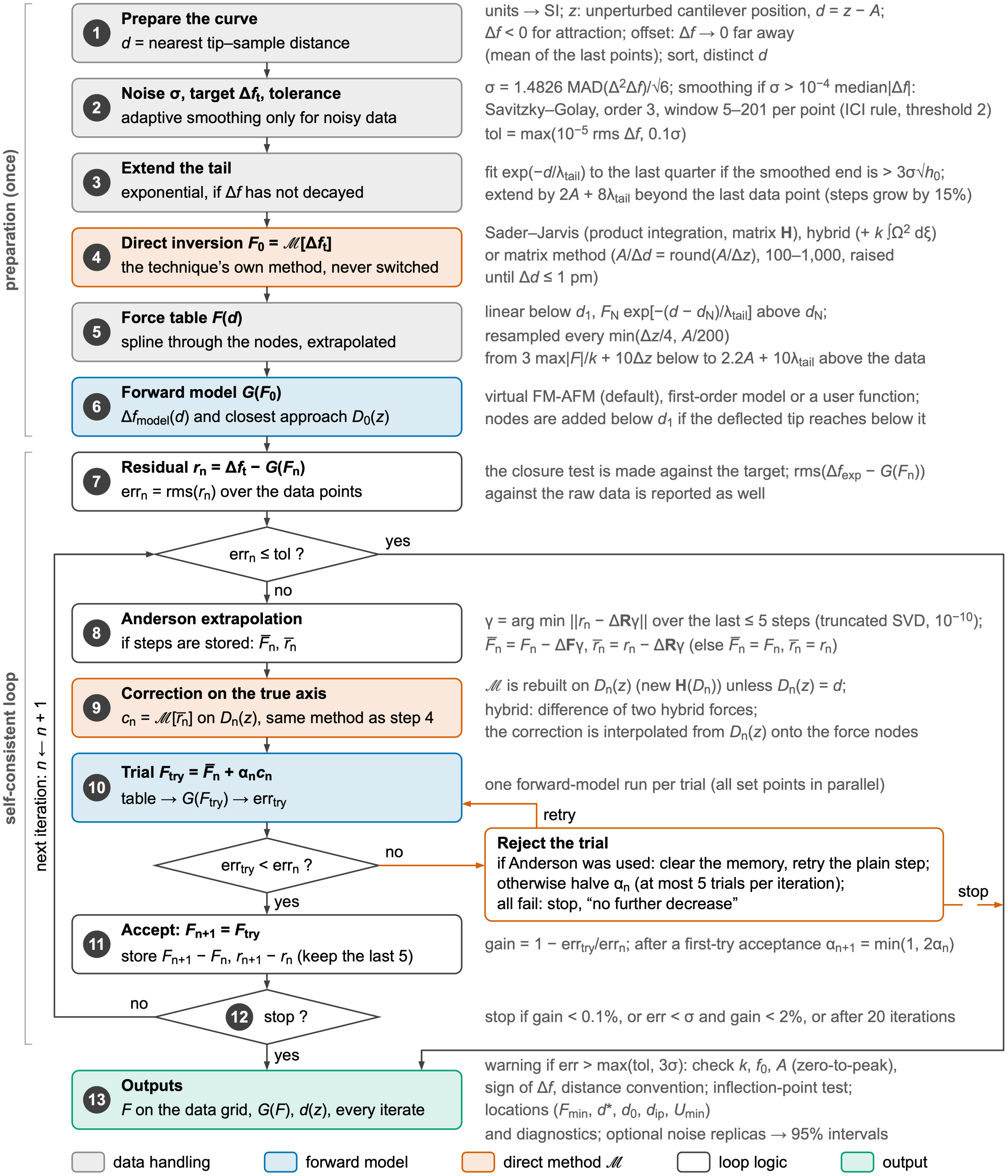

**Supplementary Fig. 4 | Algorithm as a flowchart.** Steps 1-6 run once. Steps 7-12 form the loop: residual and closure test (7), Anderson extrapolation (8), correction with the technique’s own method on the true axis (9), trial with one forward-model run (10), acceptance or rejection with retry and step halving (11), and the stopping tests (12). Step 13 delivers the results. The colour of each box shows what it involves: data handling, the forward model, the direct method $\mathcal{M}$, the loop logic, or the output. Right column: the default settings of each step.

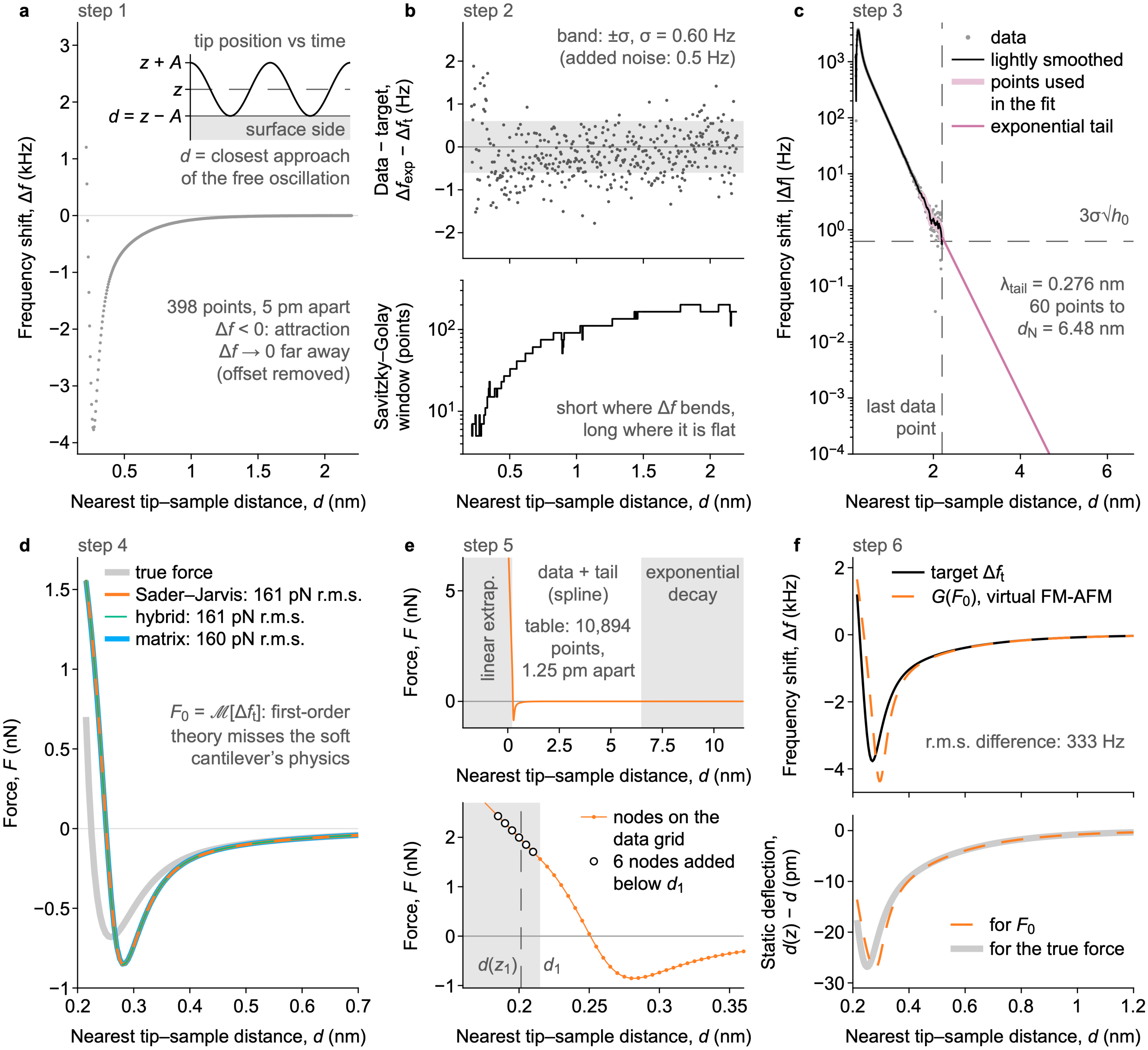

**Supplementary Fig. 5 | Worked example, part 1: preparing the loop.** Soft cantilever, Sader-Jarvis technique, virtual FM-AFM; each panel is labelled with its step of algorithm. **a**, Step 1: the measured curve. Inset: the distance convention; $d$ is the closest approach of the free oscillation. **b**, Step 2: data minus target with the estimated noise band $\pm\sigma$ (top), and the Savitzky-Golay window chosen at each point (bottom). **c**, Step 3: decision and fit for the exponential tail. **d**, Step 4: direct forces of the three techniques against the true force. **e**, Step 5: the force table over its whole range (top) and near the surface (bottom), with the nodes added below $d_1$ because the deflected tip reaches $d(z_1) < d_1$. **f**, Step 6: forward model of the first guess against the target (top), and the static deflection it predicts, compared with that of the true force (bottom).

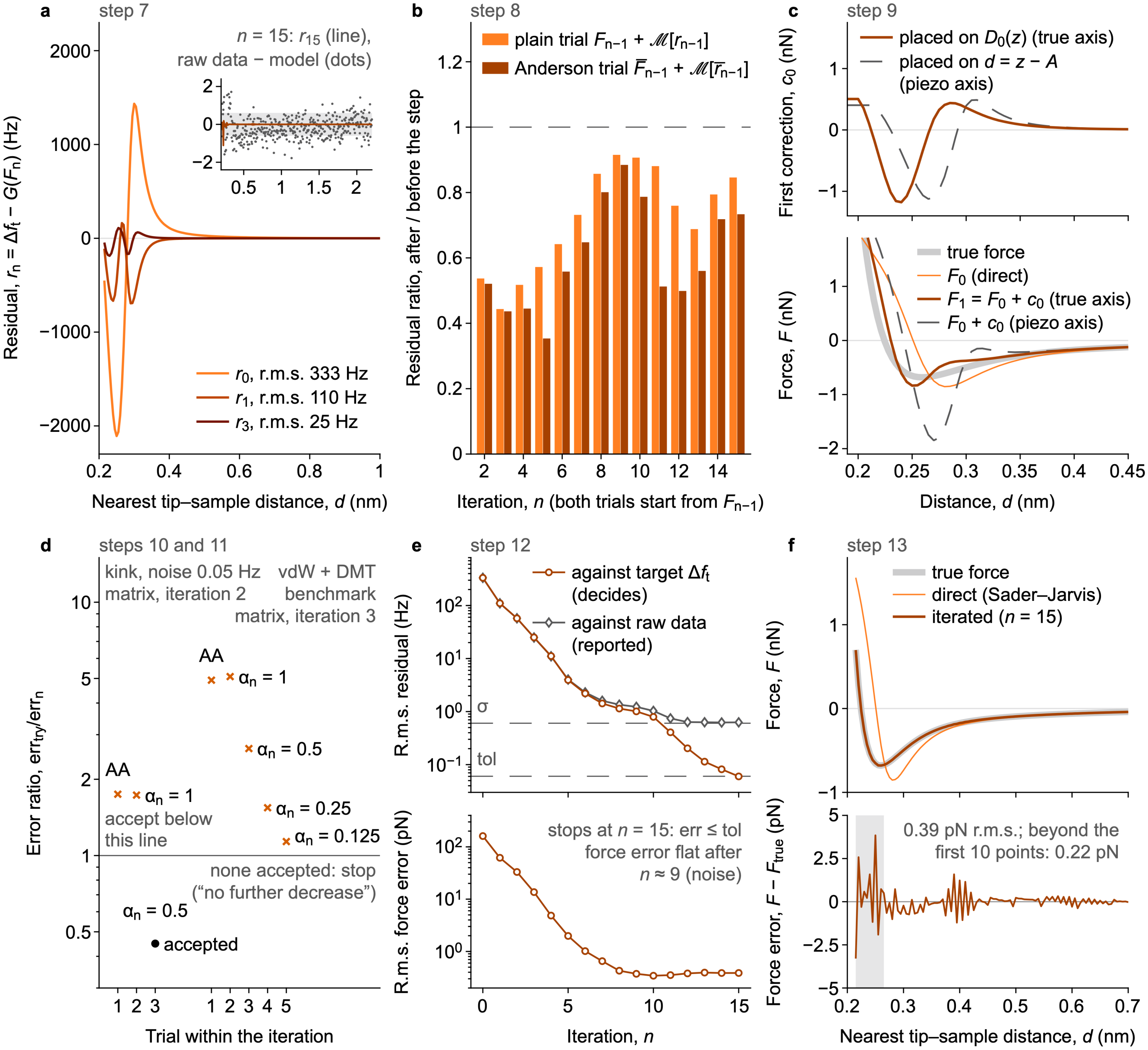

**Supplementary Fig. 6 | Worked example, part 2: inside the loop.** Same reconstruction as Supplementary Fig. 5. **a**, Step 7: residuals after 0, 1 and 3 iterations. Inset: after 15 iterations, against the target (line) and against the raw data (dots), with the band $\pm\sigma$. **b**, Step 8: fraction of the residual left by one step, for the plain step and for the Anderson step from the same force. **c**, Step 9: the first correction placed on the true axis $D_0(z)$ and on the piezo axis $d = z - A$ (top), and the resulting forces (bottom). **d**, Steps 10 and 11: trials in two iterations in which the step control acted (crosses, rejected; dot, accepted; AA, Anderson trial). **e**, Step 12: residual against the target (decides) and against the raw data (reported), with $\sigma$ and the tolerance (top), and the force error (bottom). **f**, Step 13: final force (top) and its error (bottom); grey, the first ten points.

## 4.5 Worked example, part 1: preparing the loop (steps 1-6)

The example is the soft cantilever of Fig. 2a-c ($k = 2$ N m$^{-1}$, $f_0 = 70$ kHz, $A = 1$ nm, $Q = 10^4$, Morse force with background, white noise of 0.5 Hz), reconstructed with the Sader-Jarvis technique and the virtual FM-AFM. Supplementary Fig. 5 shows steps 1-6.

Step 1 concerns the curve and its conventions (Supplementary Fig. 5a). The data are 398 points from 0.215 to 2.2 nm, 5 pm apart, with $\Delta f$ from +1.20 kHz at the first point (repulsion) to a minimum of −3.77 kHz at 0.270 nm. The distance must be the closest approach $d$ of the *free* oscillation, that is, the rest position $z$ of the tip minus $A$; if a data file gives the centre of the oscillation, $A$ is subtracted first. $\Delta f$ must be negative for attraction and must vanish far from the surface. A frequency offset can be removed by setting the mean of the last points to zero (`df_offset = 'far'` in the loading functions). $A$ is the zero-to-peak amplitude.

Step 2 determines the noise level, the target curve and the tolerance (Supplementary Fig. 5b). For a smooth curve the second differences $\Delta^2 \Delta f_i = \Delta f_{i+1} - 2\Delta f_i + \Delta f_{i-1}$ are almost pure noise, with variance $6\sigma^2$, so a robust estimate is

$$\sigma = 1.4826\,\mathrm{MAD}(\Delta^2 \Delta f)/\sqrt{6}. \tag{SE21}$$

Here $\sigma$ = 0.603 Hz (the added noise was 0.5 Hz). The noise exceeds $10^{-4}$ times the median of $|\Delta f|$ (0.0033 Hz), so the default setting smooths the curve adaptively. Cubic Savitzky-Golay fits[SR10] with 19 window lengths from 5 to 201 points are computed at every point, and the intersection-of-confidence-intervals rule[SR11] (threshold 2) picks, point by point, the largest window whose confidence interval still overlaps those of all smaller windows. The window is 5-9 points on the steep repulsive branch and up to 201 points in the flat tail (median 111). The result is the target $\Delta f_{\mathrm{t}}$. The tolerance is $\max(10^{-5}\,\mathrm{rms}(\Delta f), 0.1\sigma)$ = 0.060 Hz. Smoothing is the regularization of the problem: without it the loop would fit the noise, so the closure residual against the raw data should approach $\sigma$ but not fall far below it.

Step 3 concerns the tail (Supplementary Fig. 5c; rule of Supplementary Note 2.4). The decision uses a lightly smoothed copy of the data (second-order Savitzky-Golay, 19 points). If its mean over the last 5% of the points still exceeds $3\sigma\sqrt{h_0}$ = 0.62 Hz, where $h_0$ is the noise gain of the filter, an exponential is fitted to the last quarter of the data and the curve is extended. Here the fit uses 98 of the last 99 points and gives $\lambda_{\mathrm{tail}}$ = 0.276 nm. Sixty points, with spacings growing by 15% per step, extend the grid by $2A + 8\lambda_{\mathrm{tail}}$ beyond the last data point, to $d_N$ = 6.48 nm.

Step 4 is the direct inversion (Supplementary Fig. 5d). The technique’s method is applied once to the target on the extended grid. All three direct forces miss the true force by about the same amount: 161 pN r.m.s. (Sader-Jarvis and hybrid) and 160 pN (matrix method, on a grid with $A/\Delta d$ = 1,000, that is, $\Delta d$ = 1 pm). The Sader-Jarvis minimum is −0.85 nN at 0.281 nm, against −0.68 nN at 0.259 nm for the true force. The direct methods are inversions of first-order theory, which ignores the deflection and the anharmonicity of the soft cantilever. From here on, the same method is used for every correction (Supplementary Note 4.8).

Step 5 builds the force table (Supplementary Fig. 5e). The forward model needs the force at any tip position the oscillator visits, including positions below the first data point (the deflected tip) and far above the last one (the upper turning point). The force values on the grid are joined by a not-a-knot cubic spline. Below $d_1$ the spline is continued linearly with its end slope, and above the end of the tail the force decays as $F_N\, e^{-(d-d_N)/\lambda_{\mathrm{tail}}}$. The whole function is resampled on a uniform grid with spacing $\min(\Delta z/4, A/200)$, from $3\max|F|/k + 10\Delta z$ below the data to $2.2A + 10\lambda_{\mathrm{tail}}$ above them, and stored as cubic coefficients. Here this gives 10,894 points, 1.25 pm apart, from −2.18 to 11.44 nm. Each force evaluation then costs one index computation and one cubic polynomial.

Step 6 is the first model run (Supplementary Fig. 5f). The virtual FM-AFM (288 steps per cycle) gives $G(F_0)$ and $D_0(z)$. $G(F_0)$ misses the target by 333 Hz r.m.s. and by 2.1 kHz at most. The model also reports that the deflected tip reaches 13.6 pm below the first set point. Six force nodes, 5 pm apart, are therefore added below $d_1$, $\lceil (d_1 - \min d(z))/\Delta z \rceil + 3$ in general, so that the force is a free variable wherever the tip goes.

## 4.6 Worked example, part 2: inside the loop (steps 7-13)

Supplementary Fig. 6 shows the loop. Step 7 computes the residual and applies the closure test (Supplementary Fig. 6a). The residual $r_n = \Delta f_{\mathrm{t}} - G(F_n)$ is what the model still misses. Its r.m.s. value over the data points, $\mathrm{err}_n$, is compared with the tolerance. It falls from 333 Hz ($n = 0$) to 110 Hz ($n = 1$), 25 Hz ($n = 3$) and 0.060 Hz ($n = 15$). The decision is made against the target. The residual against the raw data is reported as well; it levels off at 0.63 Hz, close to $\sigma = 0.60$ Hz, as it should.

Step 8 is the Anderson extrapolation (Supplementary Fig. 6b). From iteration 2 on, the stored steps are combined with equation (SE20); the memory is full (five steps) from iteration 6 on. In every iteration the Anderson trial lowered the residual more than the plain step from the same force would have (Supplementary Note 4.3).

Step 9 computes the correction on the true axis (Supplementary Fig. 6c). The direct methods relate $\Delta f(d)$ to the force at the closest approach. The model reports where that closest approach actually is, $D_n(z)$, so the correction is computed on that axis. For Sader-Jarvis a new matrix $\mathbf{H}(D_n)$ is built (Supplementary Note 2.1); for the matrix method the residual is interpolated onto its uniform grid in $d$. The correction is then interpolated from $D_n(z)$ onto the force nodes. For stiff sensors $d(z) \approx d$ and the precomputed operator is reused. The first correction of the soft lever, $c_0$, moves the repulsive wall and the minimum by about 25-30 pm towards the surface. Placing the same correction on the piezo axis $d = z - A$ instead puts it 20-30 pm too far out. That loop stalls at 309 Hz after two accepted iterations (force error 160 pN), against 0.63 Hz on $d(z)$ (Fig. 2b). For the hybrid technique the correction is the difference of two hybrid forces (Supplementary Note 4.8).

Step 10 is the trial. The trial force $F_{\mathrm{try}} = \bar{F}_n + \alpha_n c_n$ is tabulated and run through the forward model: one run of all oscillators, in parallel (Supplementary Note 12).

Step 11 accepts or rejects the trial (Supplementary Fig. 6d). In the soft-lever example all 15 iterations were accepted at the first trial with $\alpha_n = 1$. The step control acts when the residual is so small that the numerical noise of the oscillator model matters. For the kink with noise (matrix technique, iteration 2), the Anderson trial and the plain step both raised the residual from 7.2 to 12.4-12.5 mHz; the half step lowered it to 3.2 mHz and was accepted, after which the tolerance (5.6 mHz) was met. For the benchmark (matrix technique, iteration 3) none of the five trials (Anderson, plain, and $\alpha_n$ = 0.5, 0.25, 0.125) lowered the residual of 1.9 mHz, and the loop stopped with “no further decrease” after two accepted iterations.

Step 12 decides when to stop (Supplementary Fig. 6e). The loop stops when the residual against the target falls below the tolerance, when an iteration improves it by less than 0.1%, when it is already below $\sigma$ and improves by less than 2%, or after the maximum number of iterations (20 by default). Here it stops at $n = 15$ with $\mathrm{err}_{15} = 0.0600$ Hz $\leq$ tol = 0.0603 Hz. The force error stops improving after about nine iterations, at 0.35-0.39 pN. The last iterations fit the target more closely but cannot remove the noise that remains in the target.

Step 13 returns the outputs (Supplementary Fig. 6f). The software returns the force on the data grid ($F_{\mathrm{iterated}}$), its model frequency shift, the closest approach $d(z)$, every iterate and both residual histories. If the final residual were above $\max(\mathrm{tol}, 3\sigma)$, it would warn that $k$, $f_0$, $A$ (zero-to-peak), the sign of $\Delta f$ or the distance convention may be wrong. It also returns the physical locations of the force and the diagnostics (Supplementary Note 13). For this example it notes that $kA = 2.9|F_{\mathrm{min}}|$ is close to the stability limit of constant-amplitude FM-AFM (the loop converged) and that $|\Delta f|/f_0$ reaches 0.054, which means strongly nonlinear dynamics. Here the force error is 0.39 pN r.m.s. (3.8 pN at most). The minimum is −0.681 nN at 0.258 nm, against −0.681 nN at 0.259 nm for the true force. The largest errors sit at the first ten points, where the tip, pulled up to 27 pm towards the surface, probes forces below the first data point that the data constrain only weakly; beyond them the error is 0.22 pN. On noise-free data the same loop reaches 0.32 pN, again concentrated at the first ten points (0.026 pN beyond), and a 3.6 times finer time step (1,024 instead of 288 steps per cycle) changes this by less than 1%. The inflection-point test (Supplementary Note 11) finds an inflection point at 0.290 nm with $S = -1.13$; the critical amplitudes (35-38 pm) are far from $A$ = 1 nm, so the force is classified as well-posed.

## 4.7 Which force does the loop converge to? The forward model decides

The key idea is that the loop finds the force that makes the forward model reproduce the data; it can only be as right as the model.

Equation (SE18) converges to the force for which $G(F) = \Delta f_{\mathrm{t}}$. If $G$ describes the instrument, this is the true force. If it does not, the loop still closes, but on the wrong force. Supplementary Fig. 7 tests this with noise-free data generated either by first-order theory or by the virtual FM-AFM, each reconstructed with three forward models (the Sader-Jarvis technique throughout).

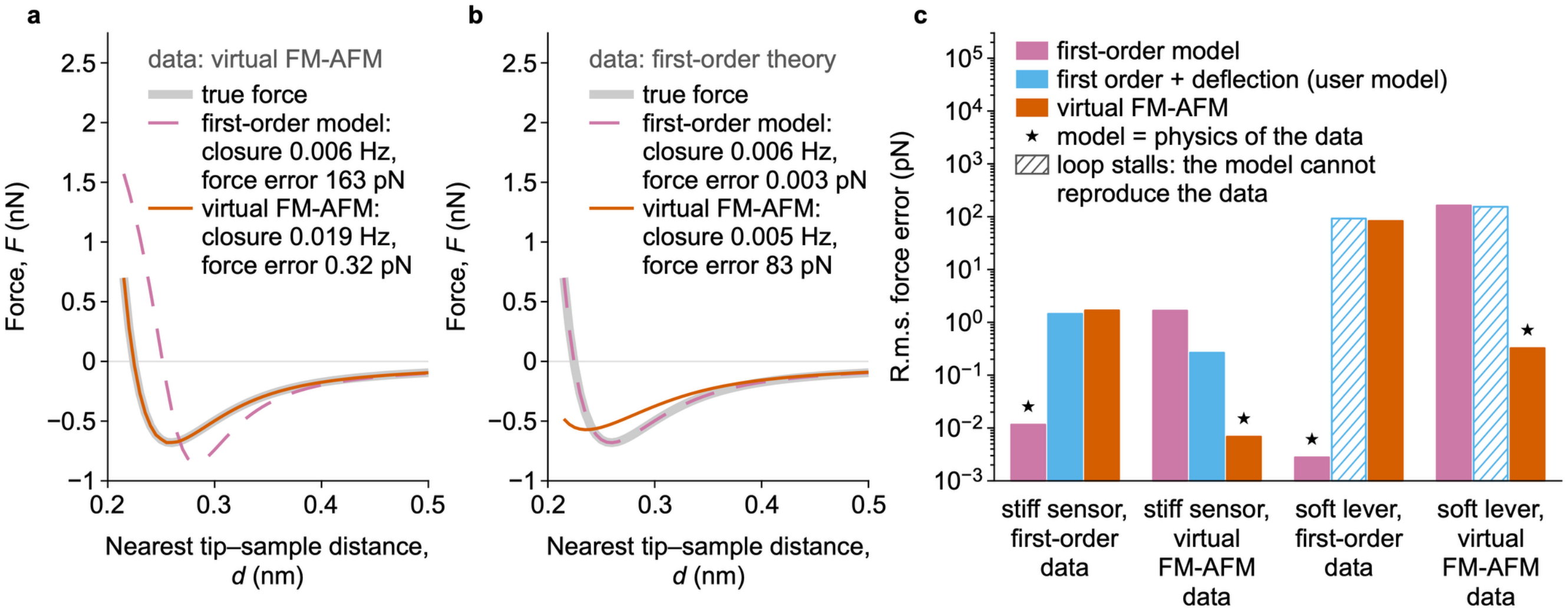

**Supplementary Fig. 7 | The fixed point belongs to the model. a**, Soft cantilever, data generated with the virtual FM-AFM and reconstructed with the first-order model (dashed) or with the virtual FM-AFM (solid). Both loops close to a few millihertz, but only the matching model returns the true force (grey). **b**, The same with data from first-order theory: now the first-order model is right and the oscillator model is wrong. **c**, Force errors after the loop for every combination of data and model.

- With a matched model, the force is recovered to 0.003-0.012 pN when data and model are both first order, to 0.007 pN for the stiff sensor with the oscillator, and to 0.32 pN for the soft lever with the oscillator (limited by the first ten points; Supplementary Note 4.6, step 13).
- With a mismatched model and the stiff sensor, the two physics differ by 1.2 Hz out of 52 Hz, and the wrong model leaves 1.7 pN, smaller than the 6-7 pN of the direct method.
- With a mismatched model and the soft lever, the closure is perfect, 0.005-0.006 Hz, but the force is wrong by 83 pN (oscillator model on first-order data) or 163 pN (first-order model on oscillator data). The latter is no better than the direct method (161 pN), because the first-order model and the direct method describe the same, wrong physics.
- A model that cannot reproduce the data (the quasi-static model of Supplementary Note 3.5 on soft-lever data) stalls at 157-254 Hz, far above the noise, and the software warns.

A closure residual at the noise level is therefore necessary but not sufficient. It shows that the data are consistent with the force *through the model*. Whether the model describes the instrument (cantilever dynamics, controllers, dissipation) has to be decided from the physics of the experiment. This is why the default model is the full oscillator, and why user models can be supplied (Supplementary Note 3.5). The force can also be wrong at a closure residual equal to the noise if $k$, $A$ or $f_0$ is miscalibrated, because the loop then reproduces the data with a correspondingly wrong force (Supplementary Note 15 gives its size for $A$), if the amplitude lies in a range where the inversion is ill-posed (Supplementary Note 11), and in its constant components, which leave no trace in $\Delta f$ (Supplementary Note 10).

### 4.8 One technique, one method

A technique is defined by its direct method, which is used both for $F_0$ and in every correction; methods are never mixed during an iteration. For Sader-Jarvis and the matrix method, which are linear in $\Delta f$, the correction reduces to $\mathcal{M}[r_n]$ with $r_n = \Delta f_{\mathrm{t}} - G(F_n)$. For the hybrid method it is evaluated as $\mathcal{M}_{\mathrm{hyb}}[\Delta f_{\mathrm{t}}] - \mathcal{M}_{\mathrm{hyb}}[\Delta f_{\mathrm{t}} - r_n]$, which contains $(2k/f_0)\mathbf{H}r_n$ plus the difference of the two $\Omega^2$ integrals. When the software iterates all three techniques (“iterate all three methods”), the two additional iterations are started from their own direct forces and use their own methods, with the same data, forward model and settings. Each is identical to a separate run with that method (Supplementary Note 12).

# Supplementary Note 5. Benchmark against published experiments

This Note and the repository document (Sections R3 and R4) benchmark the three techniques of this work (Sader-Jarvis, hybrid and matrix, each used directly and iterated with its own method) against published experiments. All errors are given in absolute units: piconewtons (pN) for forces, picometres (pm) for positions and millielectronvolts (meV) for energies. The whole benchmark was computed in MATLAB; reconstructions that do not converge (Supplementary Note 5.4) end at forces that depend on round-off.

The benchmark uses measured frequency-shift curves, $\Delta f(z)$, and emulated experiments, for which the true force is known. The measured set has 145 curves in the statistics, 131 digitized from the figures of 48 publications and 14 raw curves recorded in our laboratory on Au(111) (Supplementary Note 5.2); the emulated set has 136 results from the published literature (Supplementary Note 5.3). The repository document draws every curve (Section R3) and every experiment (Section R4) with its frequency shift and its forces.

## 5.1 Approach and definitions

The measured frequency-shift curves were digitized from the published figures: 59 by us and 72 by a second, independent digitization of the citing literature; papers digitized twice were kept once. Each curve keeps its provenance (figure, axis calibration, digitized points). Sensor parameters were taken from the paper: the stiffness given there was used, whether calibrated, nominal, typical or estimated by the authors; where the paper gives a range for the stiffness of a cantilever, a value within that range was used; where the paper gives none, the nominal stiffness commonly quoted for qPlus sensors, 1,800 N $m^{-1}$, was used and any other sensor was not used. The amplitude was taken as zero-to-peak where the convention is not stated. Our own 14 curves are raw data: the ramp with the CO-terminated tip (approach and retract, 136 and 135 points) and twelve ramps at 3.6 and 7.3 nm (approach branch, 293-380 points each; Supplementary Note 14).

Every curve was reconstructed with the software of this work and its default settings: the three techniques used directly and iterated with their own method, the virtual FM-AFM as forward model. With no true force, the benchmark measures what the iteration changes and whether the result agrees with the data: the change of the force minimum, $|\Delta F_{\min}| = |F_{\min,\text{iterated}} - F_{\min,\text{direct}}|$; the spread of $F_{\min}$ between Sader-Jarvis, hybrid and matrix; and the closure residual $\text{rms}(\Delta f_{\text{exp}} - \Delta f_{\text{model}})$ in units of the noise $\sigma$ of the curve. Because digitized curves are resampled on a uniform grid, which hides part of the point-to-point scatter, $\sigma$ is a robust estimate from the third differences of every first to fourth point (the largest of the four robust standard deviations), which is insensitive to the interpolation and to the curvature of the curve. The 14 curves of our laboratory are treated like the digitized curves (default settings and this estimate of $\sigma$), so that all 145 curves are compared in the same way. Supplementary Note 14 analyses the same curves on their own, with the noise estimate of the software (second differences; Supplementary Note 4.5) and, for the tungsten-tip curves, with 1,024 steps per cycle (Supplementary Note 14.3). The closure residuals of these curves in units of $\sigma$ therefore differ between the two analyses (for example $1.06\sigma \rightarrow 0.86\sigma$ in the benchmark and $1.20\sigma \rightarrow 0.97\sigma$ in Supplementary Note 14.5 for the approach with the CO-terminated tip), whereas the forces at the closest approach differ by at most 10 pN (Supplementary Note 14.3). Curves with a gap in the digitized trace or whose $\Delta f$ has not decayed at the end of the range (34) are shown in the repository document (Section R3.9) but are left out of the statistics.

In the emulation, each experiment is reproduced with its published sensor parameters (a value within the stated range where a publication gives a range for the stiffness of the cantilever, and the nominal 1,800 N $m^{-1}$ of a qPlus sensor where none is given), amplitude and grid step, and an analytic force law of the same interaction class scaled to the reported force minimum, decay length or well depth, so the true force is known. Frequency shifts come from an exact-orbit simulator of an ideal FM-AFM loop at constant amplitude (static deflection, nonlinear frequency relation and anharmonic motion included), independent of the package. The repository document (Section R4) gives the system and the parameters of every emulation.

In the text, three numbers separated by slashes are the results of Sader-Jarvis (SJ) / hybrid / matrix, either used directly (“direct”) or iterated, each technique iterated with itself as seed and inverse. In all figures each technique keeps one colour, marker and line style (Sader-Jarvis orange, circle, solid line; hybrid bluish green, square, dashed line; matrix blue, triangle, solid line); open markers and light thin lines are the direct reconstructions, filled markers and full-colour lines the iterated ones. Where curves of different techniques coincide they are drawn with nested widths (matrix widest, Sader-Jarvis intermediate, hybrid narrowest, dashed and on top), so that all three remain visible.

The quantities are defined as follows: $\Delta F_{\text{min}} = F_{\text{min}} - F_{\text{min,true}}$, in pN; $\Delta F_{\text{min}} > 0$ means the attraction is under-estimated. $\Delta d^*$, $\Delta d_0$ and $\Delta d_{\text{ip}}$ are the shifts of the position of the force minimum, of the zero-force point (repulsive onset) and of the steepest point on the attractive side (maximum force gradient), in pm; a positive shift places the feature farther from the surface. $\Delta U_{\text{min}}$ is the error of the potential minimum (meV), integrated from the end of the curve. "rms" and "max" are the root-mean-square and the largest absolute force error over the curve (pN). For monotonic laws the force at the closest point replaces $F_{\text{min}}$.

The noise is white Gaussian noise on $\Delta f$ with $\sigma = 0.5\%$ of the depth $\Delta f_{\text{dip}}$ of the attractive $\Delta f$ dip (SNR 200), with 16 realizations per experiment (8 for six large-amplitude experiments), paired across methods; the package default smoothing is applied. Bias = mean error, s.d. = standard deviation, RMSE = $\sqrt{(\text{bias}^2 + \text{s.d.}^2)}$.

## 5.2 Measured frequency-shift curves

Over the 145 measured curves, the iteration changed the force minimum by a median of 7.89 / 7.84 / 2.39 pN (Sader-Jarvis / hybrid / matrix; interquartile ranges 2.15-24.3 / 2.15-24.3 / 0.49-10.0 pN), that is by 0.017 / 0.017 / 0.0042 of $|F_{\text{min}}|$. The three direct techniques disagree with each other: the spread of their force minima was 8.68 pN (median; interquartile range 2.75-35.1 pN). After the iteration it was 0.38 pN (0.072-1.71 pN), 22.5 times smaller, and it decreased in 137 of the 145 curves. The iterated forces of the three techniques agree, whichever technique started them; the direct forces do not.

The direct forces also fail to reproduce the curves they were computed from. Fed into the virtual FM-AFM, they leave a closure residual of 3.64 / 3.64 / 1.15 $\sigma$ (median); the iterated forces leave 0.84 / 0.84 / 0.77 $\sigma$, that is, they reproduce the data to within the noise. The residual decreased in 142 / 142 / 142 of the curves. The correction is therefore systematic, not a fit to noise: it is 20.5 times larger than the remaining disagreement between the iterated techniques (Sader-Jarvis, medians). The curves of our laboratory show the same behaviour on raw data (Fig. 1d,e); in most of the few curves in which the iteration did not reduce the spread or the closure, the noise exceeds the difference between the direct techniques.

The change made by the iteration depends on the interaction (Supplementary Fig. 8, Supplementary Table 3). It is largest in the class "metallic and covalent bonds" (median Sader-Jarvis change 28.9 pN) and smallest in "exchange and difference" (0.27 pN). In every class the iterated techniques agree better than the direct ones and the iterated closure is close to the noise, so the conclusion does not rest on one kind of experiment. The classes are those of the main text.

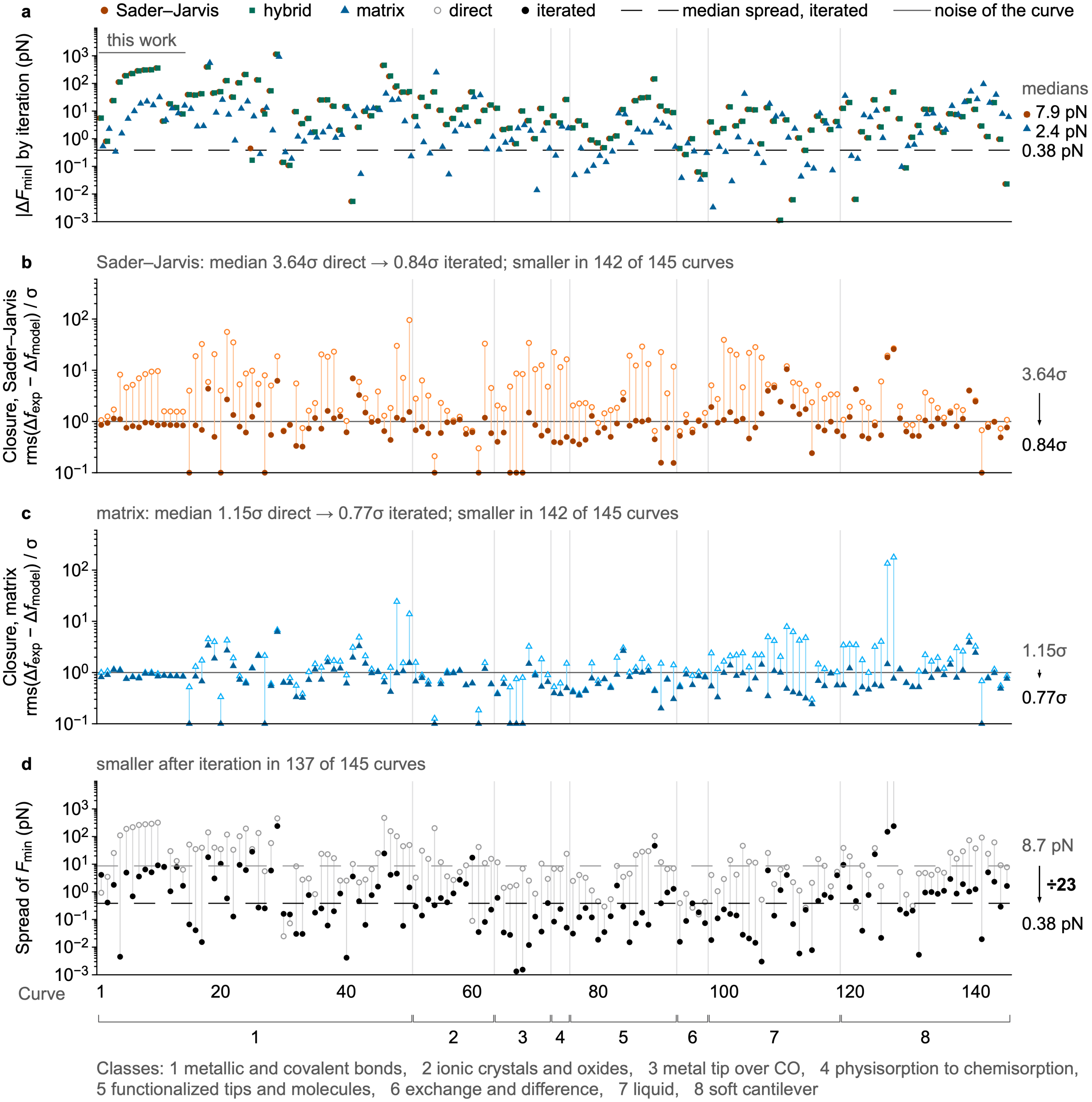

**Supplementary Fig. 8 | Benchmark on measured frequency-shift curves, by interaction class.** The 145 curves of Fig. 1d,e in the same order (14 raw curves of our laboratory first). **a**, Change of the force minimum by the iteration, $|\Delta F_{\min}|$, for Sader-Jarvis (circles), hybrid (squares) and matrix (triangles); dashed line: median spread of the iterated force minima. **b,c**, Closure residual $\mathrm{rms}(\Delta f_{\exp} - \Delta f_{\mathrm{model}})$ in units of the noise of the curve for Sader-Jarvis (b) and matrix (c), direct (open) and iterated (filled); line: noise level. **d**, Spread of the force minima of the three techniques, direct (open) and iterated (filled). Medians at the right. Logarithmic axes; values below the axis are drawn on it.

**Supplementary Table 3 | The measured curves by interaction class (medians).** Change of the force minimum by the iteration (Sader-Jarvis / matrix), spread of the force minima of the three techniques and closure residual in units of the noise, direct → iterated.

| Interaction class | Curves | $\lvert\Delta F_{\min}\rvert$ SJ / matrix (pN) | Spread (pN) | Closure SJ ($\sigma$) | Closure matrix ($\sigma$) |
| --- | --- | --- | --- | --- | --- |
| metallic and covalent bonds | 50 | 28.9 / 6.52 | 34.2 → 0.96 | 5.38 → 0.86 | 1.09 → 0.86 |
| ionic crystals and oxides | 13 | 11.2 / 1.84 | 11.0 → 0.42 | 1.61 → 0.62 | 0.67 → 0.62 |
| metal tip over CO | 9 | 3.78 / 0.89 | 2.55 → 0.034 | 8.43 → 0.53 | 0.79 → 0.53 |
| physisorption to chemisorption | 3 | 6.70 / 2.40 | 6.86 → 0.084 | 16.4 → 0.4 | 0.62 → 0.4 |
| functionalized tips and molecules | 17 | 4.42 / 0.7 | 4.54 → 0.13 | 2.29 → 0.75 | 1.01 → 0.73 |
| exchange and difference | 5 | 0.27 / 0.31 | 0.39 → 0.088 | 1.06 → 0.83 | 0.87 → 0.8 |
| liquid | 21 | 4.06 / 0.75 | 4.21 → 0.14 | 5.18 → 1.13 | 2.18 → 0.56 |
| soft cantilever | 27 | 5.30 / 7.77 | 9.17 → 0.98 | 1.84 → 0.84 | 1.80 → 0.77 |

The correction is not confined to the force minimum. Over the whole distance range the iterated force differs from the direct one by 5.96 / 5.95 / 1.99 pN (r.m.s., medians); the zero-force point moves by 4.00 / 3.99 / 0.6 pm (curves that cross zero) and the minimum of the tip-sample energy by 11.0 / 11.0 / 1.90 meV. The iterated energy minimum is deeper than the direct one in 118 / 118 / 107 of the 145 curves: used directly, Sader-Jarvis and hybrid underestimate the attraction on most measured curves, as they do on the emulated ones (Supplementary Note 5.3).

## 5.3 Emulated force curves: the benchmark with a known force

The measured curves of Supplementary Note 5.2 show what the iteration changes on real data, but not whether the change is right, because the true force is unknown. Emulated curves answer that question: each is a frequency-shift curve computed from a known force and reconstructed like a measurement (Supplementary Note 5.1), so its error against the true force is known.

The set has 136 experiments from the published literature. The experiments are grouped by the classes of the measured curves, plus a class of simulated benchmark data (Supplementary Fig. 9).

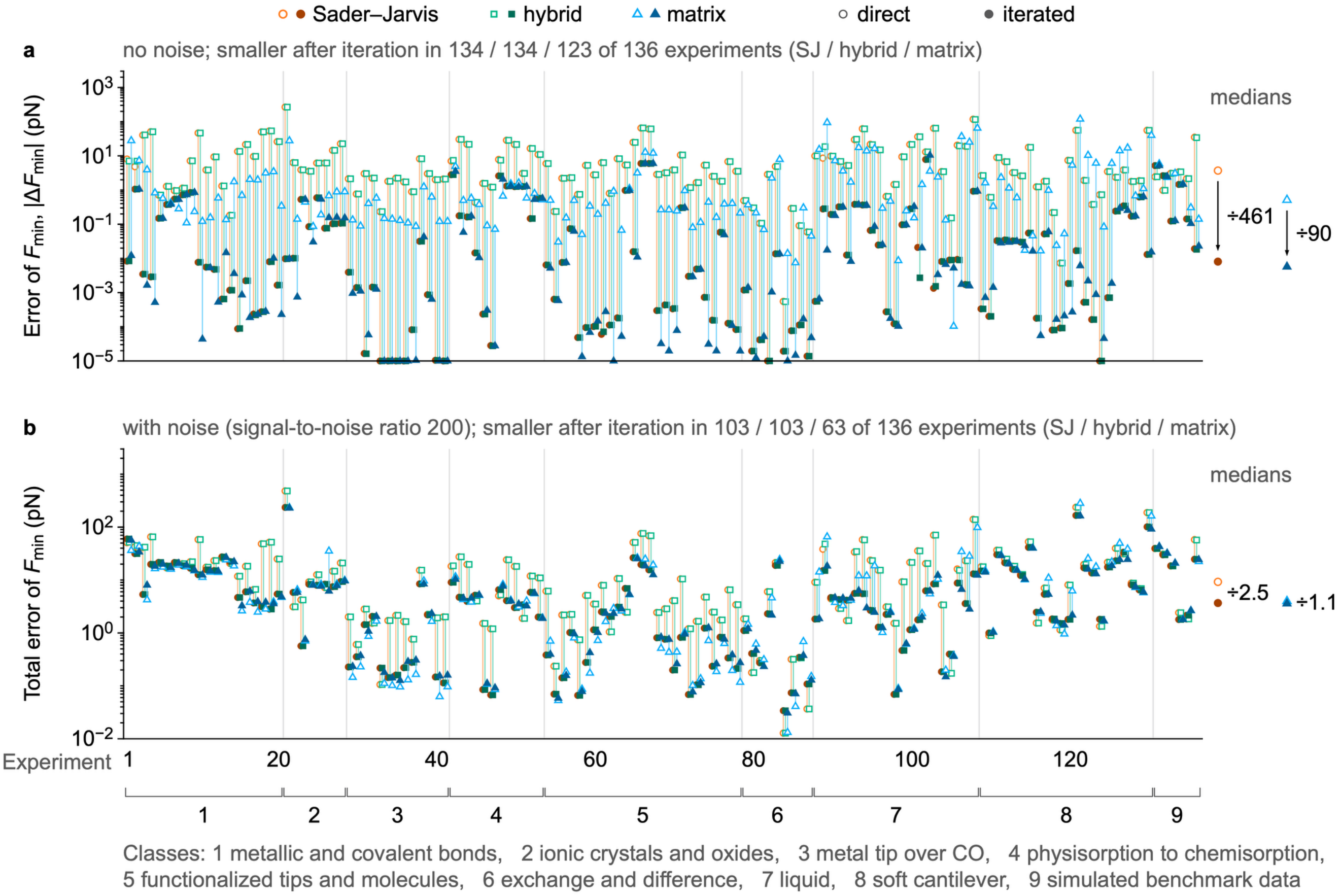

**Supplementary Fig. 9 | Emulated force curves: error of the force minimum against the true force, by class.** The 136 emulated experiments for Sader-Jarvis (circles), hybrid (squares) and matrix (triangles), used directly (open) and iterated (filled). **a**, Without noise, $|\Delta F_{\min}|$. **b**, With noise (signal-to-noise ratio 200), total error over the realizations. Medians and their ratio at the right; logarithmic axes; values below the axis are drawn on it. Classes below the axis; per-experiment figures: repository document, Section R4.

Without noise, iterating each technique lowered the median error of the force minimum from 3.71 / 3.71 / 0.51 pN (Sader-Jarvis / hybrid / matrix used directly) to 0.008 / 0.0078 / 0.0057 pN, and the error decreased in 134 / 134 / 123 of the 136 experiments (Supplementary Fig. 9a). Where the iteration did not lower the matrix error, the direct matrix error was already small; the largest direct errors (up to 267 pN for Sader-Jarvis) occur for short decay lengths at large amplitude. By class, the median Sader-Jarvis error ranges from 0.29 pN (exchange and difference) to 13.0 pN (liquid) used directly and from $1.7 \times 10^{-5}$ pN (metal tip over CO) to 0.8 pN (simulated benchmark data) iterated; in liquid it falls from 13.0 to 0.025 pN.

With noise, the median total error of the force minimum fell from 9.15 / 9.13 / 3.94 pN to 3.64 / 3.64 / 3.55 pN and decreased in 103 / 103 / 63 of the experiments (Supplementary Fig. 9b). For Sader-Jarvis and hybrid the systematic error of the direct method dominates and the iteration removes it; for the matrix method the direct error is already close to the noise-induced spread, and the gain is small.

The classes cover single minima of a few tens of picometres (metal tips, CO), long-range tails (soft cantilevers at large amplitude) and oscillatory solvation profiles (liquids; Supplementary Fig. 10).

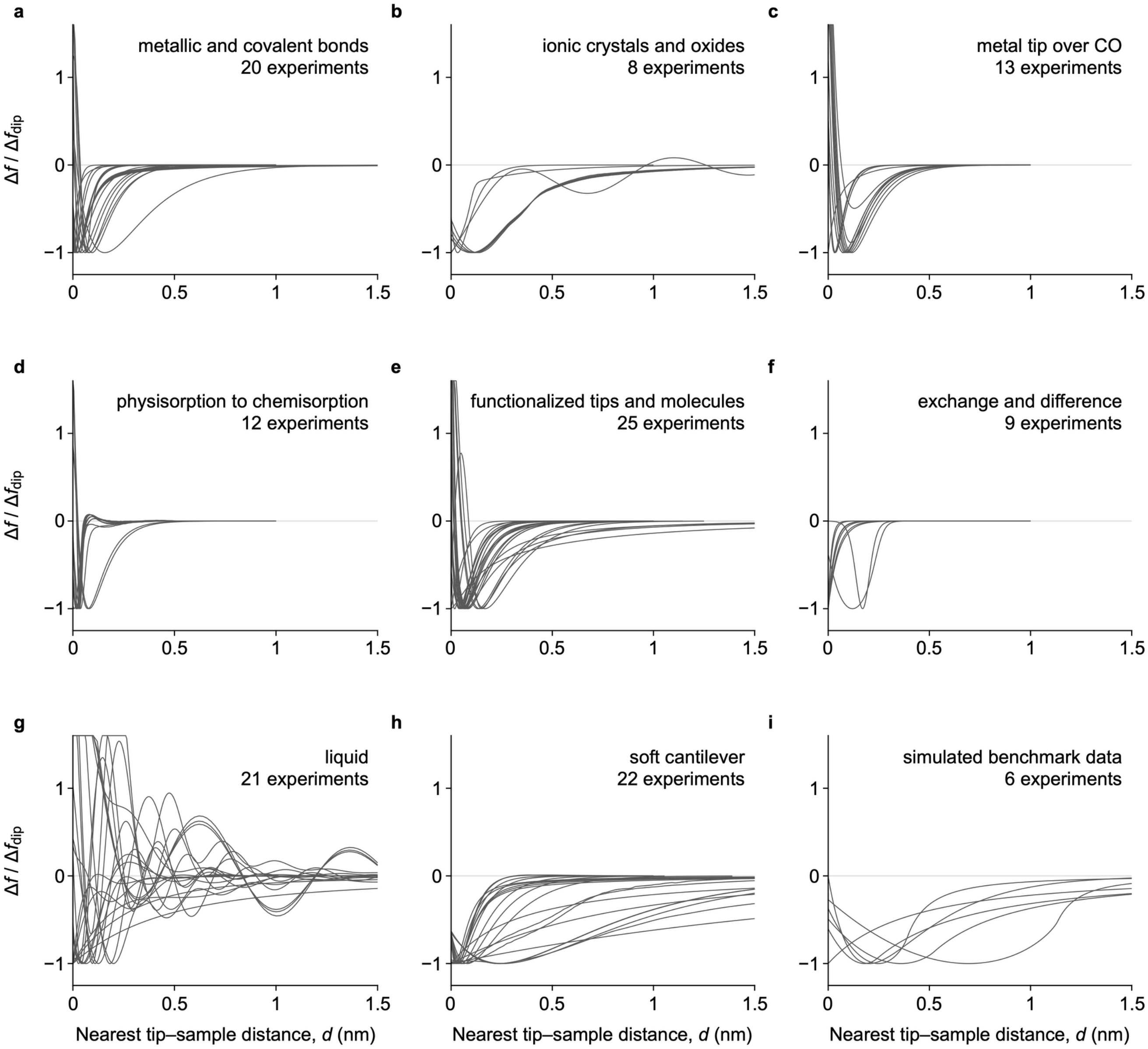

**Supplementary Fig. 10 | The emulated experiments as frequency-shift curves. a-i**, The noise-free frequency shift of every emulated experiment of one class, $\Delta f/\Delta f_{\mathrm{dip}}$, against the nearest tip-sample distance $d$, counted from the closest point of the curve (values beyond the axis limits are drawn at the limits).

The change that the iteration makes on the measured curves has the size of the error that it removes from the emulated curves. Relative to $|F_{\min}|$, it is 0.017 (measured) against 0.016 (emulated) for Sader-Jarvis, indistinguishable ($P = 0.88$, Mann-Whitney), and 0.0042 against 0.003 for the matrix method ($P = 0.0027$; Supplementary Fig. 11a). The technique spread and the closure behave as expected from the noise: on the noise-free emulations the iterated techniques agree to a few parts per million and the closure falls by orders of magnitude, whereas on the measured curves both stop at the noise (Supplementary Fig. 11b,c). The emulations thus calibrate the measured benchmark: where the truth is known, a correction of this size is a removed error.

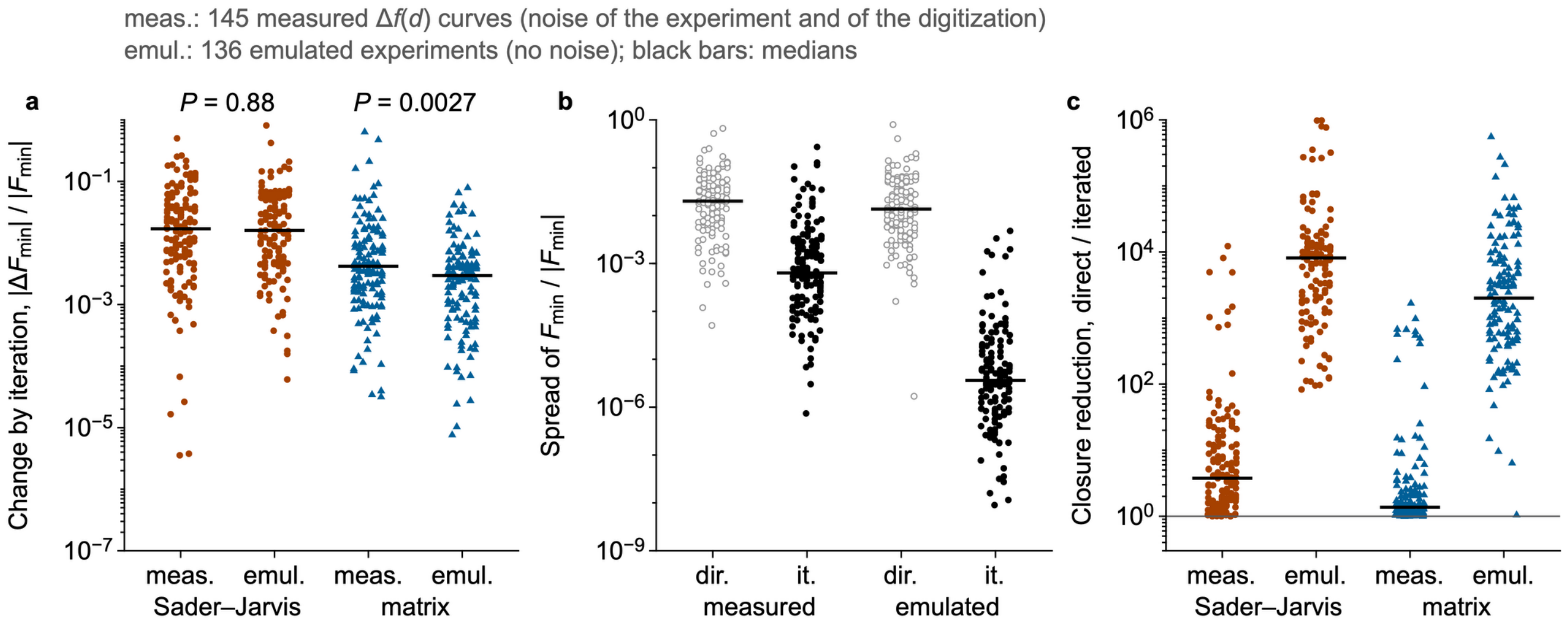

**Supplementary Fig. 11 | Measured and emulated curves compared.** meas., measured frequency-shift curves of Supplementary Note 5; emul., emulated experiments without noise. **a**, Change of the force minimum by the iteration relative to $|F_{\min}|$ (Sader-Jarvis and matrix), with the Mann-Whitney $P$ value. **b**, Spread of the force minima of the three techniques relative to $|F_{\min}|$, direct and iterated. **c**, Reduction of the closure residual, direct over iterated. Black bars: medians.

## 5.4 Published synthetic benchmarks and error landscape

Two published synthetic benchmarks were replicated (Supplementary Fig. 12). For the Morse and Lennard-Jones laws[SR6] (first-order physics), Sader-Jarvis / hybrid / matrix used directly miss the force minimum by up to 56.4 / 56.5 / 3.63 pN (Morse, $F_{\min} = -788$ pN) and 265 / 278 / 18.9 pN (Lennard-Jones, $F_{\min} = -4{,}247$ pN); iterated, they miss it by at most 0.0025 pN and 0.13 pN. For the van der Waals + DMT law[SR20] ($F_{\min} = -3{,}708$ pN, exact dynamics), the r.m.s. error reaches 400 / 400 / 18.7 pN used directly and 9.80 / 9.80 / 17.2 pN iterated; the iterated maximum of the matrix technique occurs at $A = 10$ pm, and for $A \geq 50$ pm the three iterated results agree to within 0.29 pN r.m.s.

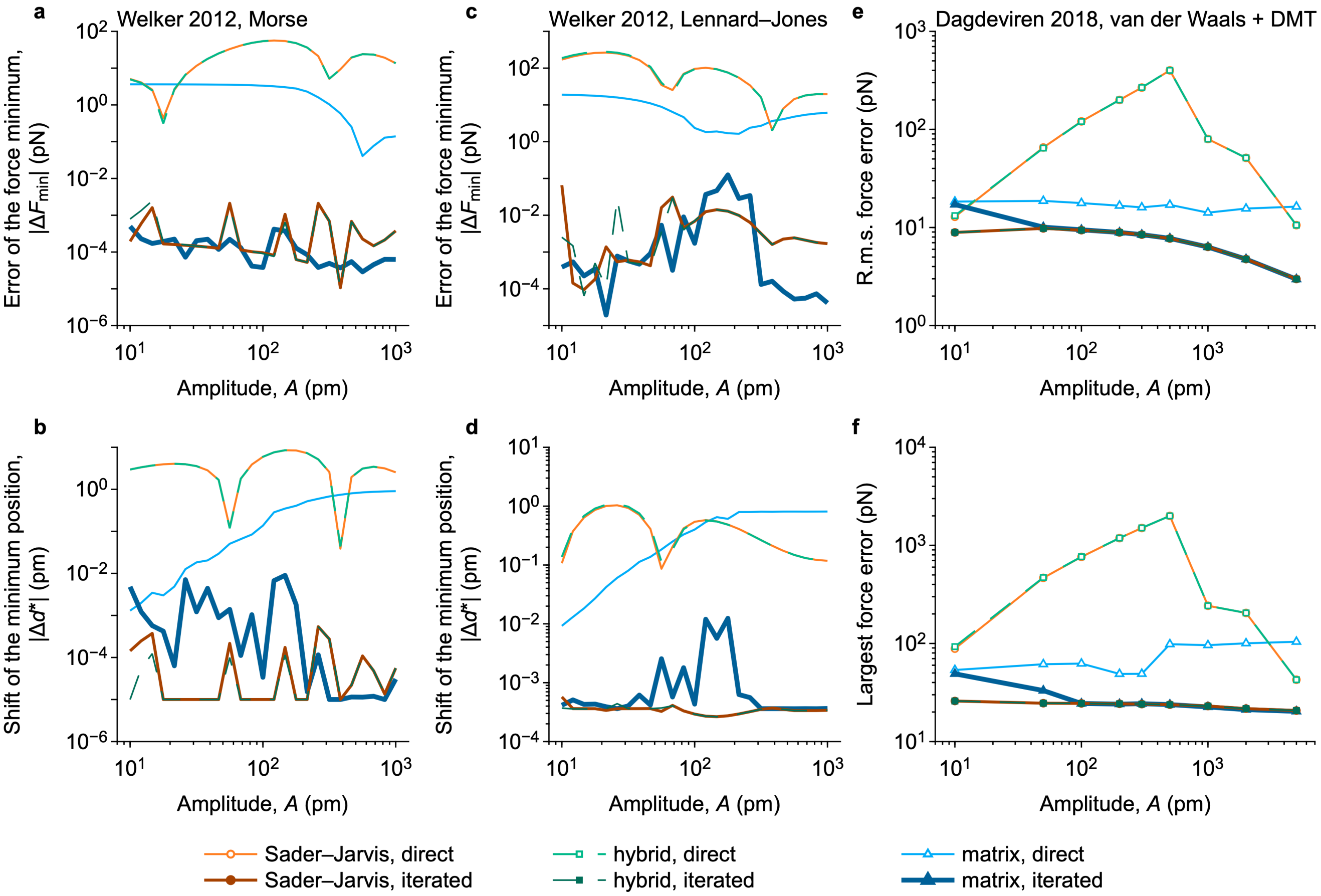

**Supplementary Fig. 12 | Replication of published synthetic benchmarks.** **a-d**, Morse (**a**,**b**) and Lennard-Jones (**c**,**d**) force laws[SR6] ($k = 1{,}800$ N m$^{-1}$, $f_0 = 32.768$ kHz, first-order physics): absolute error of the force minimum (**a**,**c**) and of its position (**b**,**d**) versus amplitude; values below $10^{-5}$ are drawn at $10^{-5}$. **e**,**f**, van der Waals plus DMT force[SR20] ($k = 2{,}000$ N m$^{-1}$, $f_0 = 22$ kHz, exact dynamics): r.m.s. (**e**) and largest (**f**) force error versus amplitude. Light thin lines (open symbols in **e**,**f**), direct; full-colour lines (filled symbols), iterated; coinciding iterated curves are drawn with nested widths.

The error landscape (Supplementary Fig. 13) was computed for a Morse force with $F_{min} = -500$ pN and $\lambda = 50$ pm, with exact dynamics; points with $kA < |F_{min}|$ are omitted. For stiff sensors the direct error depends on $A/\lambda$ only: 34.0 / 34.1 / 2.60 pN (SJ / hybrid / matrix) at $A/\lambda = 0.5$ and 17.3 / 17.3 / 0.32 pN at $A/\lambda = 3$ (qPlus), with the minimum shifted by 1.54 / 1.54 / 0.23 pm at $A/\lambda = 0.5$. Soft sensors add the static deflection and the nonlinear frequency relation: $k = 30$ N m$^{-1}$ gives 62.2 / 71.7 / 35.2 pN and 17.5 / 17.9 / 16.2 pm at $A/\lambda = 0.5$; $k = 2$ N m$^{-1}$ gives 207 / 207 / 201 pN at $A/\lambda = 10$ and 60.8 / 60.8 / 58.2 pN at $A/\lambda = 30$. Iteration brings $k = 30$ N m$^{-1}$ to $\leq$ 0.24 / 0.4 / 0.1 pN and $k = 2$ N m$^{-1}$ at $A/\lambda = 30$ to 0.013 / 0.013 / 0.009 pN. At $k = 2$ N m$^{-1}$ and $A/\lambda = 10$ ($kA = 2|F_{min}|$) none of the three iterations converged: they stopped after 11 / 5 / 8 iterations with an r.m.s. $\Delta f$ residual of 193 / 248 / 257 Hz and force-minimum errors of −2.07 / −44.6 / −5.75 pN; without convergence these end points depend on round-off and are not reproducible.

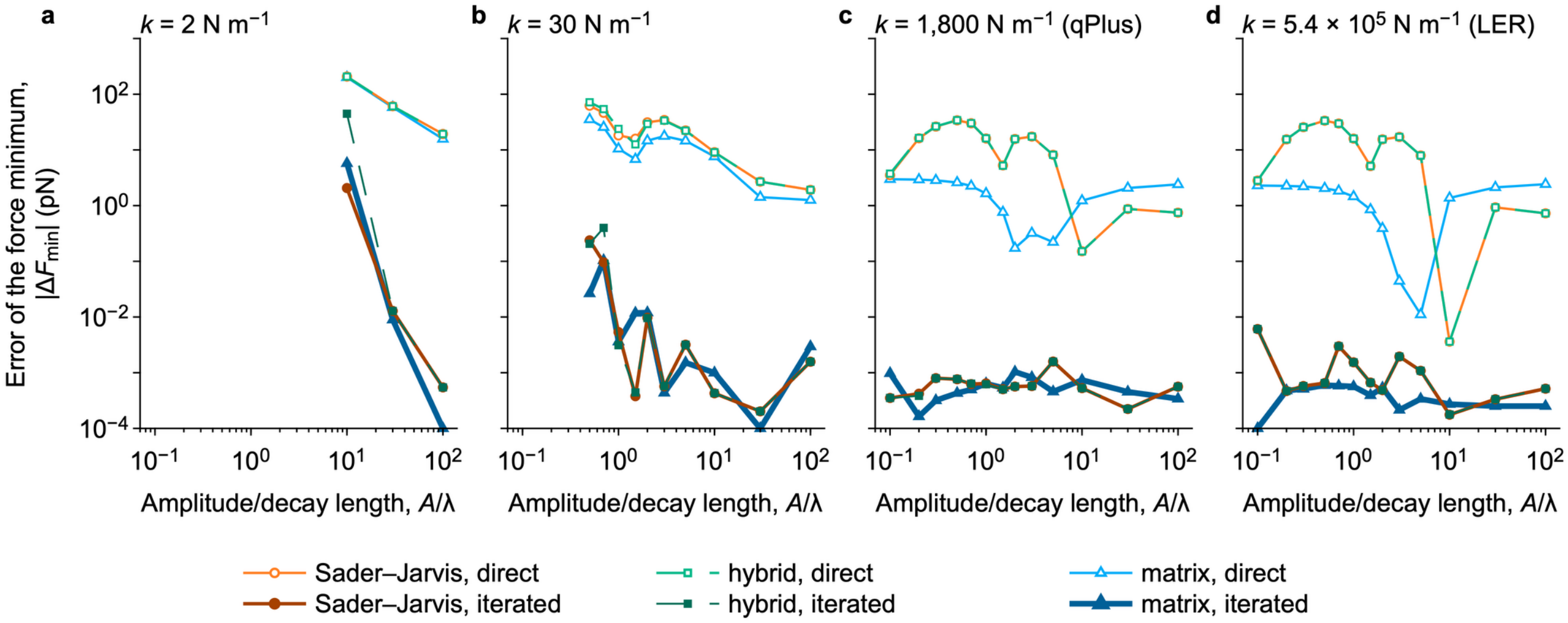

**Supplementary Fig. 13 | Error landscape: amplitude, decay length and stiffness.** Absolute error of the force minimum of a Morse force ($F_{min}$ = −500 pN, $\lambda$ = 50 pm, exact dynamics) versus $A/\lambda$ for $k$ = 2 N m$^{-1}$ (**a**), 30 N m$^{-1}$ (**b**), 1,800 N m$^{-1}$ (**c**, qPlus) and 5.4 × 10$^5$ N m$^{-1}$ (**d**, length-extension resonator), for the three techniques used directly and iterated (lines and symbols as in Supplementary Fig. 12). Cases without a stable orbit and cases beyond the stability limit ($kA < |F_{min}|$) are omitted; values below $10^{-4}$ pN are drawn at $10^{-4}$ pN. At $k$ = 2 N m$^{-1}$ and $A/\lambda = 10$ ($kA = 2|F_{min}|$) the iterations did not converge (Supplementary Note 5.4).

## 5.5 Noise level and smoothing

While the direct bias exceeds the noise-induced spread, iteration lowers the total error strongly (emulated experiment[SR24] at SNR 2,000: 82.5 / 83.8 / 9.82 pN directly → 1.76 / 1.76 / 1.95 pN iterated, SJ / hybrid / matrix). At SNR 50 without smoothing every iterated minimum is biased towards stronger attraction (bias −80.7 / −80.7 / −147 pN, RMSE 95.2 / 95.3 / 150 pN): the iterated SJ and hybrid results are then worse than the direct ones (RMSE 73.1 / 74.2 pN, biased the other way), and the direct matrix result is itself biased towards stronger attraction (−140 pN, RMSE 163 pN). With the default smoothing the iterated SJ and hybrid results stay better than their direct results (34.3 / 34.3 pN against 80.9 / 82.3 pN), whereas the iterated matrix result (48.1 pN) is worse than the direct matrix result (37.1 pN). Without smoothing the iterated matrix result has the largest RMSE of the three iterated results at every SNR in the emulated experiments[SR24-SR26], but not in the emulated experiment[SR27], where the iterated SJ and hybrid results are the more noise-sensitive. The repository document compares the smoothed target with the raw-data target for emulated experiments with noise (Section R2.2) and shows, for every emulated experiment, the spread of the iterated forces with noise (Section R4).

## 5.6 Where iteration does not help

- When the $z$ range is truncated, as with the published 0.78 nm range[SR27], the direct techniques err by −5.38 / −5.38 / −7.52 pN and the iterated ones by −7.52 / −7.52 / −7.56 pN (SJ / hybrid / matrix; $F_{min}$ = −102 pN); on a curve long enough for $\Delta f$ to decay the same force gives +0.54 / +0.54 / +0.021 pN directly and −0.052 / −0.052 / −0.053 pN iterated.
- When the $z$ grid is coarse (a sampling limit), as with 57 pm steps[SR28], the iterated forces of all three techniques miss the minimum by −22.8 / −22.8 / −22.8 pN, the zero-force point by +2.71 / +2.71 / +2.71 pm and the steepest point by −23.9 / −23.9 / −23.9 pm. This is not a failure of the iteration: the exact force sampled at the same nodes and joined by the same spline misses the minimum by −28.4 pN, the zero-force point by +2.60 pm and the steepest point by −26.3 pm, and iterating on a 2-, 4- or 8-fold refined force grid changes the force-minimum error only to −20.0, −19.8 and −19.7 pN (repository document, Section R2.1). The direct matrix method misses the minimum by −35.7 pN on this grid, and its r.m.s. error over the curve is 25.6 pN, against 1.39 / 1.39 / 1.39 pN for the iterated results.

- When the direct bias is small, that is, where the direct error is comparable to or smaller than the noise-induced spread and the smoothing bias, the iterated RMSE is equal or larger: for SJ and hybrid in 33 of the 136 emulated experiments each, for the matrix method, whose direct error is smallest, in 73 of 136 (Supplementary Note 5.3).
- Near the stability limit, at $k = 2$ N m$^{-1}$ and $kA = 2|F_{\min}|$, none of the three iterations converged (−2.07 / −44.6 / −5.75 pN; Supplementary Note 5.4).
- At an amplitude that the inflection-point test (Supplementary Note 11) flags as possibly ill-posed, the noise-induced spread of the iterated force is larger but stays at the piconewton level: for a double well at $A = 50$ pm the iterated spread was 3.39 / 3.39 / 3.31 pN, against 1.31 / 1.31 / 1.53 and 1.94 / 1.94 / 1.92 pN at $A = 10$ and 30 pm. Ill-posedness therefore does not limit the reconstruction (Supplementary Note 16); the test is reported as a diagnostic.
- Errors outside the inversion, such as long-range background subtraction (20-40% overestimate of the short-range force[SR21]), calibration of $k$ and $A$, inclined oscillation (> 5% at 12.5°[SR22]), tip relaxation and drift, are not changed by iteration.

### 5.7 Results for every curve and every experiment

The repository document reports the benchmark curve by curve (Section R3) and experiment by experiment (Section R4), grouped by interaction class. For every measured curve it gives the frequency shift, the forces of the three techniques used directly and iterated and the closure residual; for every emulated experiment, the publication, the system and the parameters of the emulation, the true force, the errors of the three techniques used directly and iterated without noise, and the spread of the iterated forces with noise.

# Supplementary Note 6. Why the Sader-Jarvis formula must be discretized by product integration

Common implementations of equation (SE3) apply the trapezoidal rule, take $\mathrm{d}\Omega/\mathrm{d}\xi$ by central differences and add analytic corrections for the singular first interval. Central differences return zero for an alternating (odd-even) pattern, $(\Omega_{i+1} - \Omega_{i-1})/2\Delta z = 0$ for $\Omega_i \propto (-1)^i$, so residual components of this form are almost invisible to the classic matrix and are never corrected.

Supplementary Fig. 14 shows the consequence for noise-free data from the stiff sensor (Supplementary Table 4, no noise). With the classic matrix the plain iteration (no Anderson mixing) drops from 1.12 Hz to 32 mHz in two iterations and then crawls to 7.6 mHz after 30 iterations; more than 99% of the remaining residual energy lies above three quarters of the Nyquist frequency, that is, in the odd-even pattern (Supplementary Fig. 14b). With product integration the residual contracts by factors of 57, 55 and 29 in the first three iterations, reaches 3.7 μHz after three iterations and $8 \times 10^{-9}$ Hz after 17, where the numerical floor of the oscillator model is reached; Anderson mixing gives the same floor ($2 \times 10^{-9}$ Hz). The final force error is 0.47 pN with the classic matrix and 0.006 pN with product integration. The direct force improves as well: on first-order data of the same force the Sader-Jarvis error is 16.4 pN r.m.s. with the classic discretization and 5.7 pN with product integration.

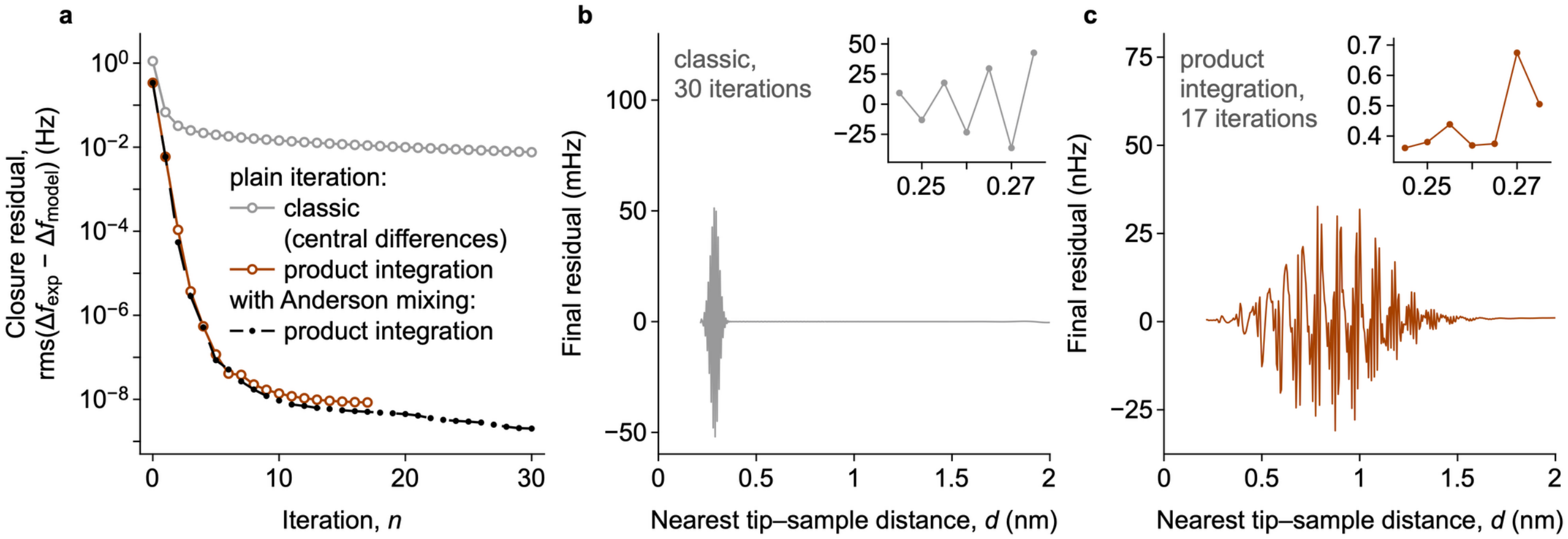

**Supplementary Fig. 14 | Discretization of the Sader-Jarvis formula inside the loop.** Noise-free data, stiff sensor ($k$ = 1,800 N $m^{-1}$, $f_0$ = 25 kHz, $A$ = 50 pm), virtual FM-AFM as forward model. **a**, Closure residual versus iteration for the classic discretization (central differences, plain iteration), for product integration (plain iteration) and for product integration with Anderson mixing. **b,c**, Final residual of the classic (**b**, after 30 iterations) and of the product-integration loop (**c**); insets, zoom showing the alternating pattern left by the classic form.

**Supplementary Table 4 | Test cases.** Grid: range and spacing of $d$ (closest approach of the unperturbed oscillation). Steps per cycle: data generation / reconstruction.

| Case | Force | $f_0$ (kHz) | $k$ (N $m^{-1}$) | $A$ | $Q$ | Grid | Noise | Steps per cycle |
| --- | --- | --- | --- | --- | --- | --- | --- | --- |
| qPlus | Morse + background | 25 | 1,800 | 50 pm | $2×10^4$ | 0.215-2.0 nm, 5 pm (358) | 0.02 Hz | 512 / 128 |
| soft lever | Morse + background | 70 | 2 | 1 nm | $10^4$ | 0.215-2.2 nm, 5 pm (398) | 0.5 Hz | 1,024 / 288 |
| step | −1 nN for $d < 0$ | 25 | 1,800 | 0.2 nm | $3×10^4$ | −0.6-0.4 nm, 4 pm (251) | none | 1,024 / 144 |
| benchmark (ref.[SR13]) | vdW + DMT contact | 22 | 2,000 | 100 pm | $3×10^4$ | −0.6-2.0 nm at 4 pm, to 5 nm at 20 pm, to 20 nm at 100 pm (951) | none | 1,024 / 512 |
| kink | V-shaped minimum at 0.3 nm | 22 | 2,000 | 100 pm | $3×10^4$ | 0-2.0 nm, 4 pm (501) | none; 0.05 Hz | 1,024 / 128 |
| offset (Supplementary Note 10) | Hertz contact − 1 nN | 25 | 1,800 | 50 pm | $2×10^4$ | −0.3-0.5 nm, 4 pm (201) | none | 512 / 128 |
| inflection-point test (Supplementary Note 11) | Morse + background | 25 | 1,800 | 50 pm; 36 pm | $2×10^4$ | 0.215-2.0 nm, 5 pm (358) | 0.02 Hz | 512 / 128 |

# Supplementary Note 7. Cost: comparison with an oscillator-only Gauss-Newton iteration

Recursive fitting of the force to an oscillator model[SR12] needs to know how $\Delta f$ responds to the force. Without an approximate inverse, a Newton-type iteration has to learn this response by perturbing each force value in turn, at one model run per value. We implemented such a scheme for the noise-free stiff-sensor data: the force is represented by its values on 132 nodes spread uniformly over the data range (13.6 pm apart, interpolated by a cubic spline), the response matrix $J = \partial \Delta f / \partial F$ is obtained by forward differences (relative step $10^{-3}$; 132 + 1 runs), and Gauss-Newton steps are computed with a truncated singular-value decomposition, each step costing one run. Both schemes start from the Sader-Jarvis force and use the same virtual FM-AFM.

The Gauss-Newton iteration needs 133 runs before its first step; that step brings the residual from 0.40 Hz to 5.4 mHz and the force error from 7.8 to 0.52 pN, after which no further step lowers the residual, because the coarser node grid used to keep the number of runs affordable cannot represent the force more accurately. The condition number of $J$ is $1.1 \times 10^2$ for these nodes. The loop of equation (SE18) needs one run for the start (0.34 Hz, 7.1 pN), and reaches 5.9 mHz and 0.16 pN after two runs, 55 μHz and 0.007 pN after three, and 2.9 μHz and 0.006 pN after four (Supplementary Fig. 15). Steering by $\mathcal{M}$ is what makes a time-domain oscillator model affordable as the arbiter of the reconstruction.

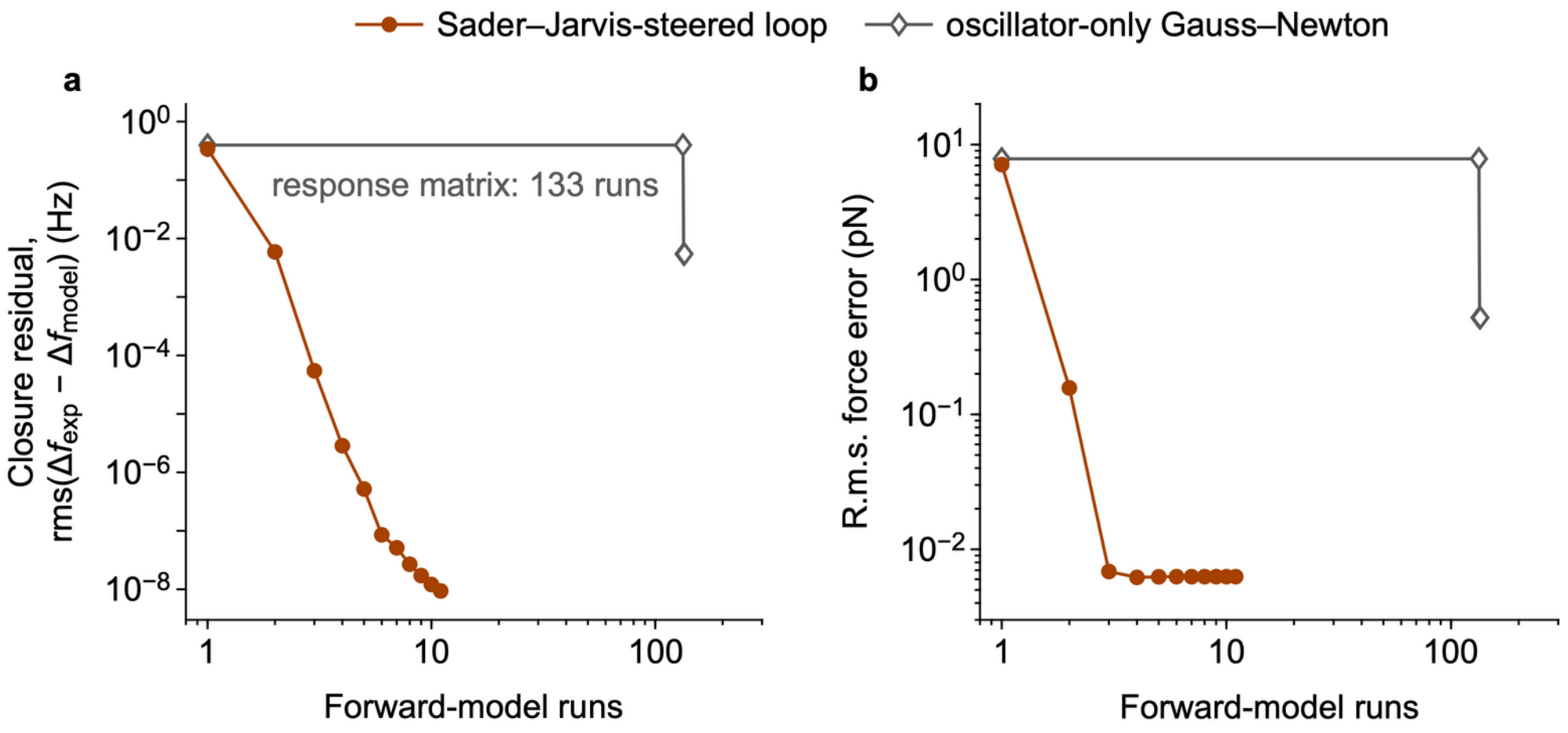

**Supplementary Fig. 15 | Cost of the reconstruction.** Closure residual (**a**) and r.m.s. force error (**b**) versus the number of forward-model runs, for the Sader-Jarvis-steered loop and for an oscillator-only Gauss-Newton iteration that first builds its response matrix from 133 runs. Noise-free stiff-sensor data.

## Supplementary Note 8. Test cases and summary of results

The synthetic measurements were generated with the virtual FM-AFM at a finer time step than used in the reconstruction (512 or 1,024 steps per cycle, 30 settling and 60 measurement cycles), from a force table of 200,000 points that is independent of the reconstruction grid, with white Gaussian noise where stated. Supplementary Table 4 lists the forces and probes, Supplementary Table 5 the results.

**Supplementary Table 5 | Results for every technique.** Each technique is iterated with its own method. Closure residual: $\mathrm{rms}(\Delta f_{\mathrm{exp}} - \Delta f_{\mathrm{model}})$ against the raw data. Force errors are r.m.s. values over the data grid. [a]Outside ±20 pm of the jump and of $d_{\mathrm{step}} - 2A$. [b]Uniformly sampled part ($d \leq 2$ nm).

| Case | Technique | Iterations | Closure residual (Hz): direct → iterated | Force error r.m.s. (pN): direct → iterated | Max. error, iterated (pN) |
| --- | --- | ---: | --- | --- | ---: |
| qPlus, $\sigma$ = 0.02 Hz | Sader-Jarvis | 3 | 0.338 → 0.021 | 7.34 → 0.525 | 2.53 |
| | hybrid | 3 | 0.340 → 0.021 | 7.37 → 0.525 | 2.53 |
| | matrix | 1 | 0.045 → 0.021 | 1.25 → 0.546 | 2.95 |
| soft lever, $\sigma$ = 0.5 Hz | Sader-Jarvis | 15 | 333 → 0.627 | 161 → 0.387 | 3.84 |
| | hybrid | 15 | 333 → 0.627 | 161 → 0.380 | 3.73 |
| | matrix | 19 | 330 → 0.627 | 160 → 0.381 | 4.07 |
| step[a] | Sader-Jarvis | 8 | 4.11 → 7.4e-05 | 125 → 7.88 | 28.2 |
| | hybrid | 8 | 4.11 → 7.4e-05 | 125 → 7.88 | 28.2 |
| | matrix | 6 | 0.0865 → 1.1e-04 | 5.22 → 7.87 | 28.2 |
| benchmark[b] | Sader-Jarvis | 13 | 4.38 → 1.5e-04 | 149 → 0.905 | 7.52 |
| | hybrid | 13 | 4.39 → 1.5e-04 | 149 → 0.905 | 7.52 |
| | matrix | 2 | 0.198 → 1.9e-03 | 15.6 → 1.06 | 8.13 |
| kink | Sader-Jarvis | 4 | 3.35 → 5.0e-03 | 106 → 0.946 | 19.4 |
| | hybrid | 4 | 3.35 → 5.0e-03 | 107 → 0.946 | 19.4 |
| | matrix | 2 | 0.121 → 5.1e-03 | 4.43 → 0.944 | 19.4 |
| kink, $\sigma$ = 0.05 Hz | Sader-Jarvis | 3 | 3.36 → 0.054 | 108 → 3.77 | 36.7 |
| | hybrid | 3 | 3.36 → 0.054 | 108 → 3.77 | 36.7 |
| | matrix | 2 | 0.133 → 0.054 | 6.74 → 3.79 | 36.5 |

The Morse bond with background is $F(d) = 2\kappa E_0\{\exp[-2\kappa(d - r_{\mathrm{m}})] - \exp[-\kappa(d - r_{\mathrm{m}})]\} - F_b \exp[-(d - 0.2\,\mathrm{nm})/\lambda_b]$ with $E_0$ = 0.25 eV, $\kappa^{-1}$ = 45 pm, $r_{\mathrm{m}}$ = 0.23 nm, $F_b$ = 0.3 nN and $\lambda_b$ = 0.25 nm (minimum −0.681 nN at 0.259 nm). The benchmark of ref.[SR13] is van der Waals attraction, $F = -A_{\mathrm{H}} R_{\mathrm{t}}/6d^2$ for $d \geq a_0$, and Derjaguin-Muller-Toporov contact[SR14,SR15], $F = -A_{\mathrm{H}} R_{\mathrm{t}}/6a_0^2 + 4/3\, E^* \sqrt{R_{\mathrm{t}}}\,(a_0 - d)^{3/2}$ for $d < a_0$, with $R_{\mathrm{t}}$ = 10 nm, $A_{\mathrm{H}}$ = 0.2 aJ, $a_0$ = 0.3 nm and $E^* = [(1 - \nu_{\mathrm{t}}^2)/E_{\mathrm{t}} + (1 - \nu_{\mathrm{s}}^2)/E_{\mathrm{s}}]^{-1}$ = 1.09 GPa ($E_{\mathrm{t}}$ = 130 GPa, $E_{\mathrm{s}}$ = 1 GPa, $\nu_{\mathrm{t}} = \nu_{\mathrm{s}} = 0.3$); its minimum is −3.704 nN at $a_0$, where the slope jumps by $A_{\mathrm{H}} R_{\mathrm{t}}/3a_0^3$ = 24.7 N $\mathrm{m}^{-1}$. The kink is $F = F_{\mathrm{min}} - B(d - d_k)$ for $d < d_k$ and $F = F_{\min}\exp[-(d - d_k)/\lambda]$ beyond, with $F_{\min} = -2$ nN, $d_k = 0.3$ nm, $B = 10$ N m$^{-1}$ and $\lambda = 0.15$ nm (slope +13.3 N m$^{-1}$ above the kink).

Across the six cases the direct forces of the three techniques differ from each other by up to 1.8 nN (the Sader-Jarvis spike of the step), the iterated forces by at most 0.35 pN r.m.s. The matrix method is the most accurate direct method for the stiff sensor, the step, the benchmark and the kink, and its loop converges in one or two iterations (six for the step). For the soft cantilever all three direct methods fail similarly (160-161 pN), and all three loops reach the noise level, in 15-19 iterations, with the same force (0.38-0.39 pN error). For the step, the iterated force rings within about ±20 pm of the jump and of $d_{\text{step}} - 2A$ (maximum 28 pN outside ±20 pm; Fig. 2d): the jump cannot be represented by a spline on a 4 pm grid, and the vertical tangent of $\Delta f$ at $d_{\text{step}} - 2A$ makes the inversion poorly conditioned there. Supplementary Fig. 16 shows the frequency shift of the step, which the virtual FM-AFM reproduces as the half-ellipse of equation (SE2), and the reconstruction of the kink.

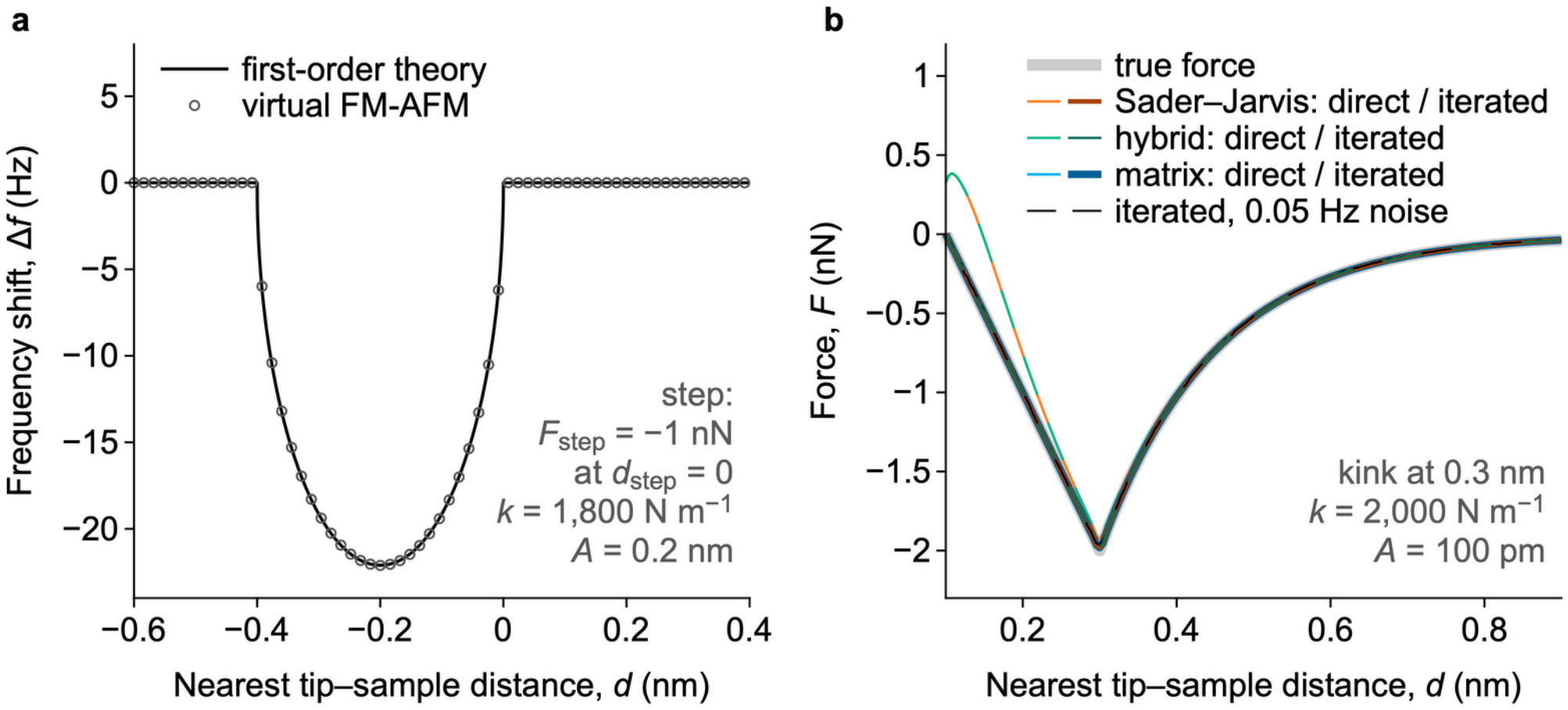

**Supplementary Fig. 16 | Force step and V-shaped kink. a**, Frequency shift of a −1 nN force step at $d_{\text{step}} = 0$ ($k$ = 1,800 N m$^{-1}$, $f_0$ = 25 kHz, $A$ = 0.2 nm, $Q = 3 \times 10^4$): virtual FM-AFM (circles) and the half-ellipse of first-order theory, equation (SE2) (line). **b**, V-shaped kink at 0.3 nm ($k$ = 2,000 N m$^{-1}$, $f_0$ = 22 kHz, $A$ = 100 pm): true force (grey), direct (light, thin) and iterated (full colour) forces of the three techniques, and the iterated force for 0.05 Hz of noise (dashed).

# Supplementary Note 9. Soft cantilever, stiff sensor and convergence of every technique

Supplementary Figs. 17 and 18 show two test cases of Supplementary Note 8 in more detail, the soft cantilever and the stiff sensor, and Supplementary Fig. 19 shows how every technique converges in every test case. For the soft cantilever, the oscillator differs from first-order theory by up to 0.85 kHz in the attractive regime, because first-order theory neglects the static deflection (Supplementary Fig. 17b) and the anharmonic motion of the cantilever. All three direct methods rest on first-order theory and therefore fail alike, with force errors of 160-161 pN r.m.s. (Supplementary Table 5). With the virtual FM-AFM in the loop, all three techniques reach the noise level in 15-19 iterations and return the same force, with an error of 0.38-0.39 pN r.m.s. (Supplementary Fig. 17c). Even for the stiff sensor, the direct Sader-Jarvis force misses the data by 0.34 Hz r.m.s., far above the estimated noise level of 0.021 Hz; after three iterations the residual equals the noise, and the force error has fallen from 7.34 to 0.525 pN r.m.s. (Supplementary Fig. 18). Supplementary Fig. 19 shows that, except for the soft cantilever, the matrix technique, whose direct force is the closest to the data, converges in one or two iterations (six for the step), while the Sader-Jarvis and hybrid techniques need 3-13 iterations; where noise was added, the closure residual of every technique levels off at the estimated noise level.

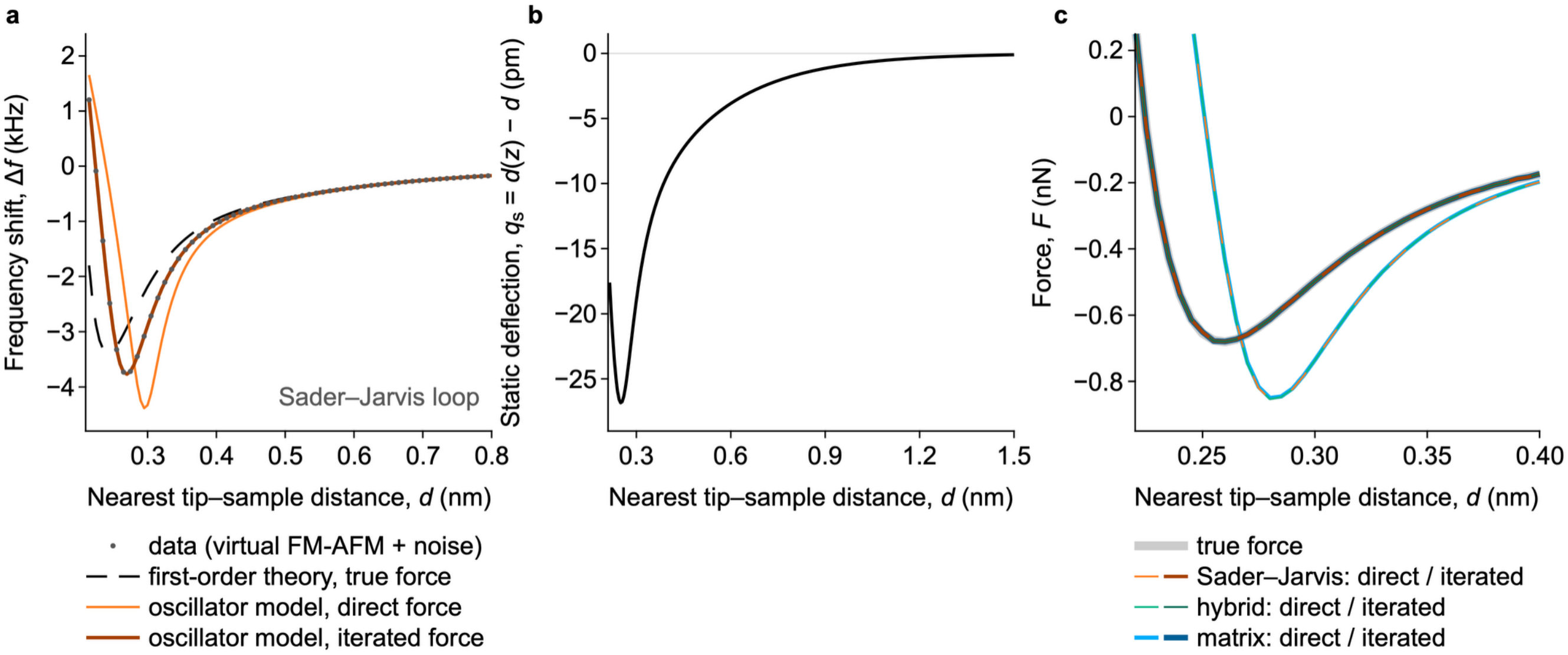

**Supplementary Fig. 17 | Soft cantilever** ($k = 2$ N m$^{-1}$, $f_0 = 70$ kHz, $A = 1$ nm, $Q = 10^4$, noise 0.5 Hz). **a**, Data (dots), first-order theory for the true force (dashed), and the virtual FM-AFM for the direct Sader-Jarvis force (light) and for the iterated force. The oscillator differs from first-order theory by up to 0.85 kHz in the attractive regime; the direct Sader-Jarvis force misses the data by 333 Hz r.m.s. (2.1 kHz at most). **b**, Static deflection $q_s = d(z) - d$ from the virtual FM-AFM for the true force. **c**, Forces near the minimum: direct (light, thin) and iterated (full colour) forces of the three techniques.

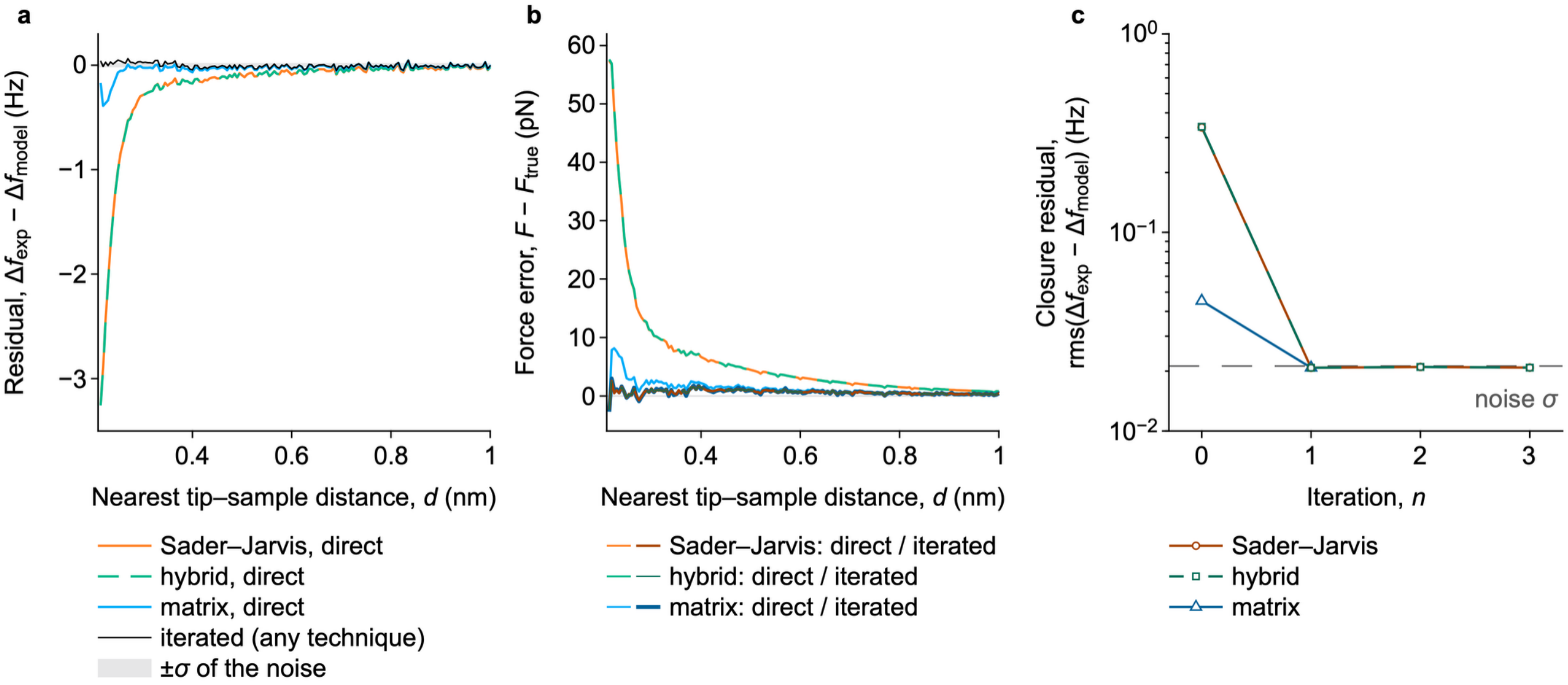

**Supplementary Fig. 18 | Stiff sensor** ($k$ = 1,800 N m$^{-1}$, $f_0$ = 25 kHz, $A$ = 50 pm, $Q = 2×10^4$, noise 0.02 Hz). **a**, Residual $\Delta f_{\mathrm{exp}} - \Delta f_{\mathrm{model}}$ for the direct forces of the three techniques and for the iterated force; grey band, $\pm\sigma$. The direct Sader-Jarvis force misses the data by 0.34 Hz r.m.s. and by 3.2 Hz near the surface; after three iterations the residual equals the noise (0.021 Hz for $\sigma$ = 0.021 Hz). **b**, Force errors of the direct (light, thin) and iterated (full colour) forces. **c**, Convergence of the three techniques.

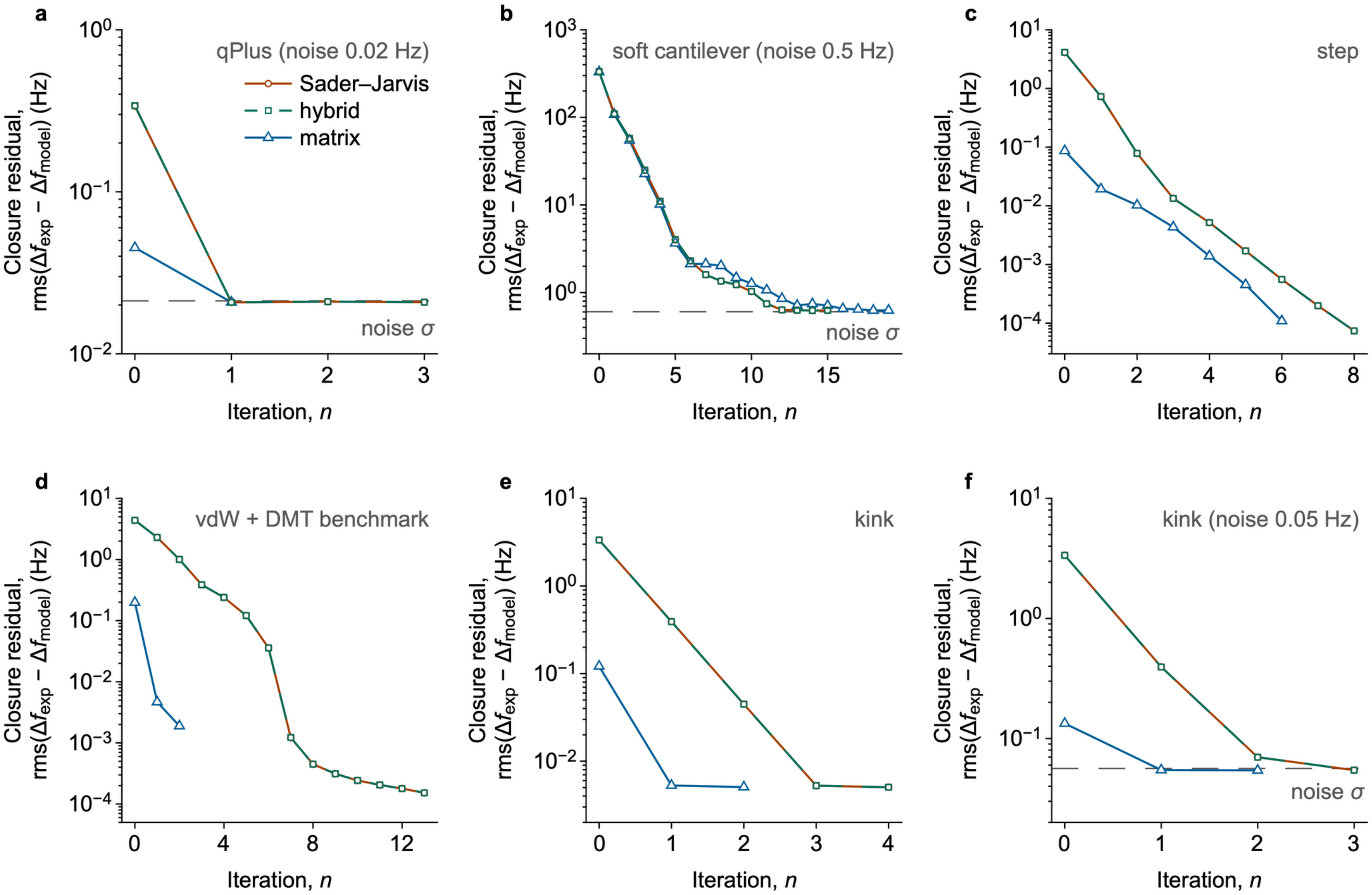

**Supplementary Fig. 19 | Convergence of every technique in every test case.** Closure residual versus iteration for the Sader-Jarvis, hybrid and matrix techniques, each iterated with its own method; dashed lines, estimated noise level where noise was added.

# Supplementary Note 10. Constant force components

Equation (SE2) shows that a force that is constant over $[d, d + 2A]$ leaves no trace in $\Delta f$. A constant offset $F_{\text{off}}$ added to the whole force law changes $\Delta f$ only through the static deflection $F_{\text{off}}/k$. We added $F_{\text{off}} = -1$ nN to a Hertz contact ($R_{\text{t}}$ = 10 nm, $E^*$ = 1.09 GPa, contact at $d = 0$) probed with the stiff sensor: the offset shifts the tip by −0.56 pm and changes $\Delta f$ by at most 0.083 Hz. The reconstruction returns the contact force shifted by exactly this deflection, $F_{\text{rec}}(d) = F_{\text{Hertz}}(d + F_{\text{off}}/k)$ to 0.008 pN r.m.s., and tends to zero instead of −1 nN far from the surface (Supplementary Fig. 20). Every inversion, iterated or not, fixes the missing constant by assuming $F \rightarrow 0$ at large distance.

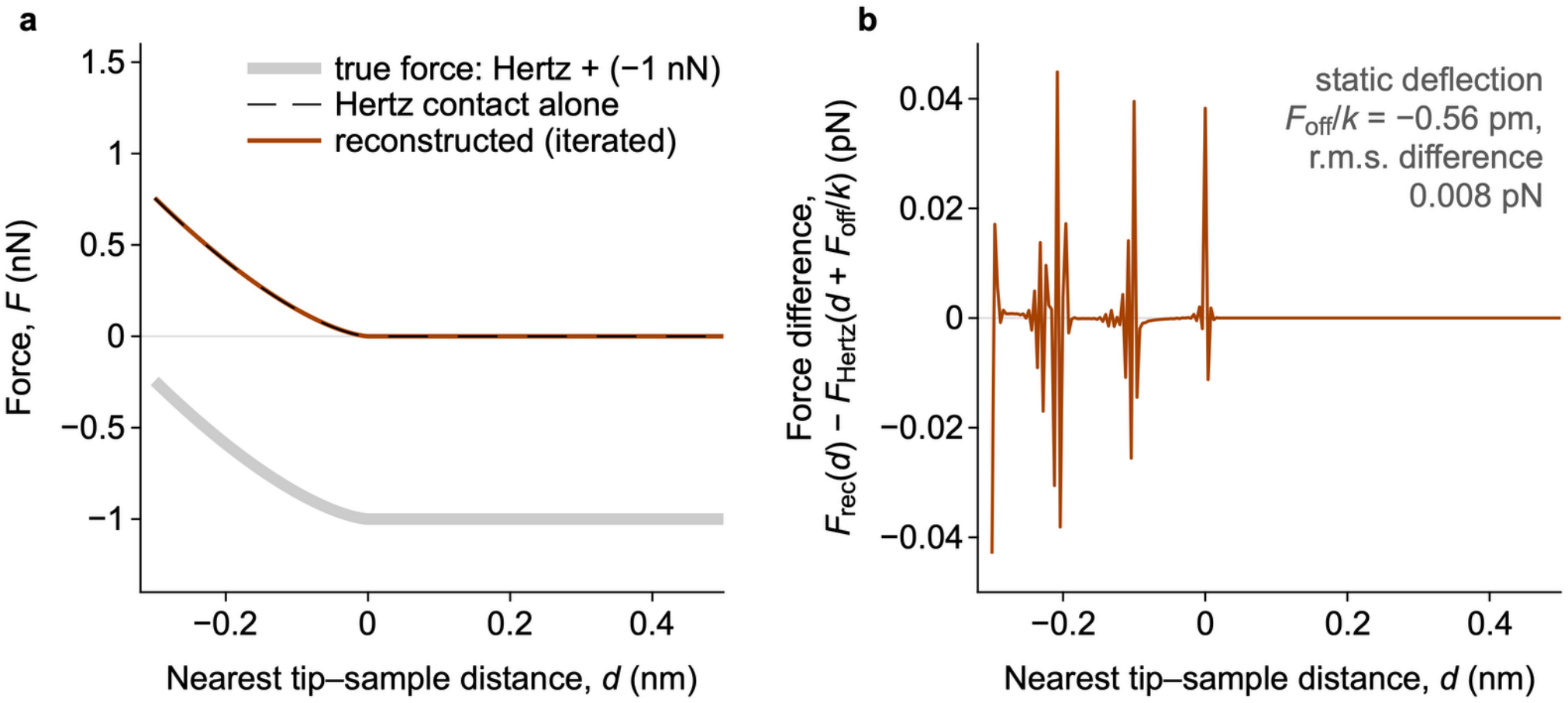

**Supplementary Fig. 20 | Constant offsets are invisible.** **a**, True force (Hertz contact plus a −1 nN offset), Hertz contact alone, and reconstructed force. **b**, Difference between the reconstruction and the Hertz contact shifted by the static deflection $F_{\text{off}}/k$.

# Supplementary Note 11. The inflection-point test

Some force laws cannot be recovered from $\Delta f$ for particular amplitudes[SR16-SR18]. It was shown[SR16] that the inversion may be ill-posed when the force has an inflection point $d_{\text{infl}}$ at which $S = \delta_{\text{infl}}^2 F'''/(4F') < -1$, for amplitudes between $L_{\text{infl}} = \sqrt{-F'/F'''}$ and $\delta_{\text{infl}}/2$, where $\delta_{\text{infl}} = d_{\text{infl}} - d_1$ is the distance of the inflection point from the closest point $d_1$ of the curve. The software applies this test to the reconstructed force: the force is fitted with a cubic smoothing spline on the normalized distance axis (de Boor’s algorithm[SR19], smoothing parameter chosen so that the spline kernel spans about 1.5 data spacings), $F'''$ is obtained from a second spline fitted to $F'$, and every sign change of $F''$ up to the extrema of $F'$ is examined. If $A$ lies inside a forbidden range, the force is flagged as possibly ill-posed for $d < d_{\text{infl}} - 2A$.

For the Morse force with background, the reconstructed force has an inflection point at 0.290 nm ($\delta_{\text{infl}}$ = 75 pm) with $S = -1.25$, so amplitudes between 33.6 and 37.5 pm may be ill-posed (Supplementary Fig. 21). The curve measured with $A$ = 50 pm passes the test; the same force measured with $A$ = 36 pm is flagged (forbidden range 34.3-37.5 pm from its own reconstruction). The test complements the closure residual: a reconstruction can reproduce the data to the noise level and still be one of several forces that do so. In the tests of Supplementary Note 16, however, the iterated forces remain accurate at the flagged amplitudes, so ill-posedness does not limit the reconstruction and the test is reported as a diagnostic.

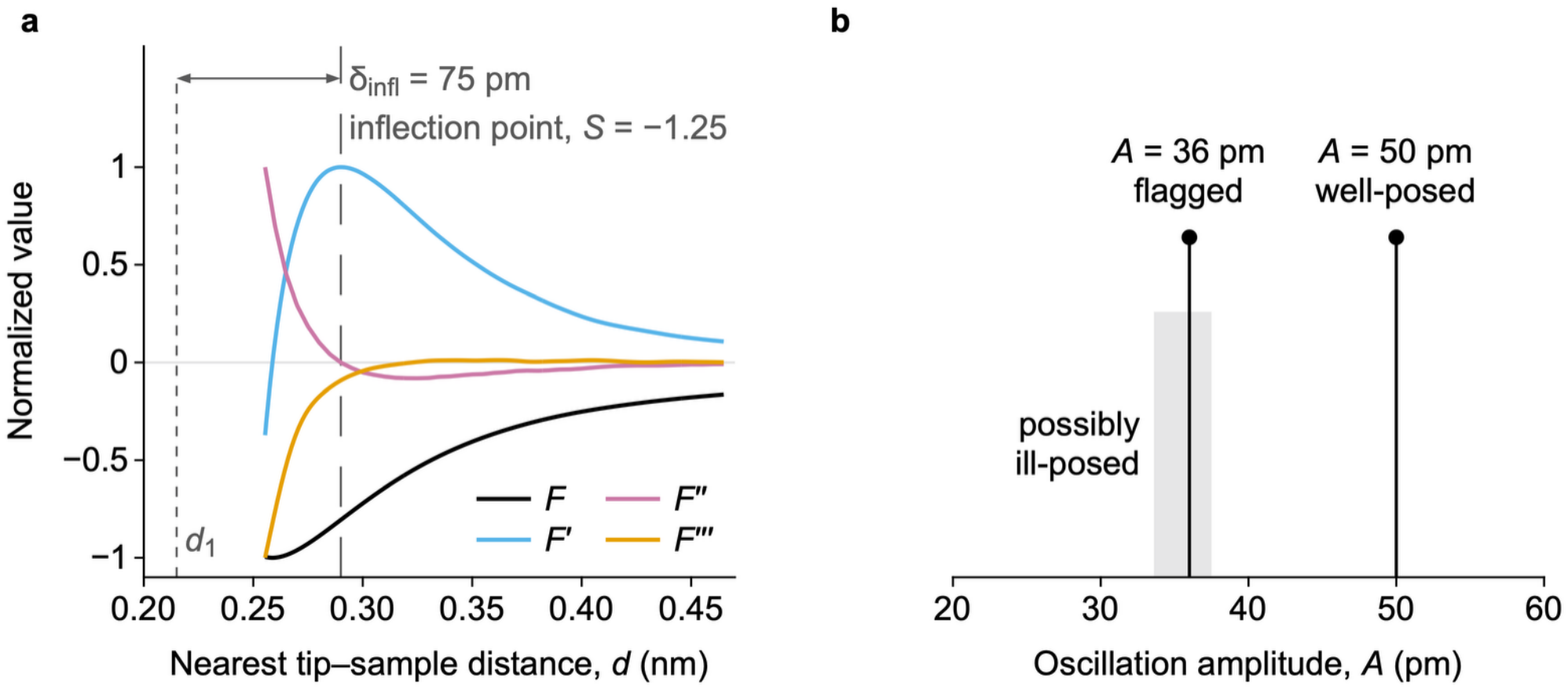

**Supplementary Fig. 21 | Inflection-point test. a**, Reconstructed force and its first three derivatives (normalized) near the inflection point, for the qPlus curve with $A$ = 50 pm; arrow, distance $\delta_{\text{infl}}$ of the inflection point from the closest point $d_1$ of the curve. **b**, Forbidden amplitude range; $A$ = 36 pm lies inside it and is flagged, $A$ = 50 pm is well-posed.

# Supplementary Note 12. Implementation, parallel computing and validation

The method is implemented in MATLAB as the function library ncafm_iterative_force.m and the app NCAFM_ForceApp. The repository document (Sections R5.1 and R5.4) describes the implementation, the analysis scripts and the benchmark code that produced the results of this work and parallel computing, and documents the app and common problems with their remedies. Without a parallel pool, the reconstructions of the test cases of Supplementary Note 8, with all three techniques iterated, took between 17 s and 6 min; a parallel pool shares the forward-model runs among its workers.

Three checks validate the software:

- Techniques are not mixed: every technique of a run that iterates all three is identical, bit for bit, to a run that starts with that method alone.
- An independent second implementation of every algorithm of the software agrees with the library to a relative difference of $9 \times 10^{-13}$ or less, including the noise replicas. The comparison covers eight configurations of the options of the software. The fitted power-law tail is the exception, at $9 \times 10^{-10}$, because its origin is found by a golden-section search.
- The step-by-step replica of the algorithm (Supplementary Fig. 4) used for the worked example reproduces the library call bit for bit, and so does the replica of the virtual FM-AFM used for Supplementary Fig. 1.

## Supplementary Note 13. Physical locations, diagnostics and uncertainty

The software also returns the quantities that are usually read from a force curve, checks the measurement for its most common limitations and, on request, estimates the uncertainty of the result.

For the physical locations, the software evaluates a cubic spline of the iterated force on a grid eight times finer than the data. From it, it takes the force minimum $F_{\min}$ and its position $d^*$ (with parabolic refinement), the zero-force point $d_0$ (the onset of repulsion below $d^*$), the steepest point $d_{\mathrm{ip}}$ (the largest $F'$ beyond $d^*$ where $F < F_{\min}/4$), and the curvature length $l_{\mathrm{c}} = (|F_{\min}|/F'')^{1/2}$ at the minimum. It also gives the energy $U(d) = \int_d^{\infty} F \, \mathrm{d}\xi$, which beyond the data uses the reconstructed tail, and its minimum $U_{\min}$.

The software warns when the grid step exceeds half the curvature length at the force minimum, $\Delta z > l_{\mathrm{c}}/2$, when $\Delta f$ has not decayed at the end of the curve (Supplementary Note 2.4), when $kA < 3|F_{\min}|$, close to the stability limit $kA = |F_{\min}|$ of constant-amplitude FM-AFM, when $|\Delta f|/f_0 > 0.05$, which means strongly nonlinear dynamics, and when the loop has not converged. On request it reconstructs $N_{\mathrm{rep}}$ noise replicas of the measurement with the same settings, each the model $\Delta f$ of the result plus new noise (white Gaussian noise of the estimated $\sigma$, or a block bootstrap of the residuals), and reports 95% intervals, value $\pm\ 1.96\ (\mathrm{s.d.}^2 + \mathrm{bias}^2)^{1/2}$, for the force and for every location. The repository document tests the diagnostics, the options and the intervals on the test cases of Supplementary Note 8 (Section R5.2) and on emulated experiments (Section R2).

# Supplementary Note 14. Measured frequency-shift curves: metal tip, CO-terminated tip and triangulene molecules on Au(111)

## 14.1 Metal tip: measurement and analysis

To test the method on measured data, we reconstructed frequency-shift curves recorded on Au(111) with a metal tip. The sample was a 200-nm-thick Au(111) film on mica (Scienta Omicron), cleaned in ultrahigh vacuum by $Ar^+$ sputtering (20 min, 1 kV) and annealing (30 min, 640 K). The curves were measured in a low-temperature (about 9 K) ultrahigh-vacuum scanning probe microscope (Infinity, Scienta Omicron; base pressure $2 \times 10^{-11}$ mbar) with a qPlus sensor ($f_0$ = 23,307.363 Hz, $Q$ = 38,494.7, nominal stiffness $k$ = 2,000 N $m^{-1}$) and an electrochemically etched tungsten tip conditioned by voltage pulses and gentle indentation into the Au surface, at a sample bias of 1.35 V. In each ramp, the piezo moved the sensor from its starting position 1.5 nm away from the surface and then towards it, to 0.5-2.8 nm below the starting position (the depth of the approach); the approach branch, 293-380 points with a step of 7-11 pm, is analyzed. Eight approaches were recorded with an amplitude of 3.63 nm (zero-to-peak) and four with 7.27 nm. The amplitude was read from the amplitude channel (0.88 mV $Å^{-1}$) and averaged over the 20 points farthest from the surface; along each approach it stayed constant to within 4.0% at 3.6 nm and 0.5% at 7.3 nm (nine-point running mean). In Supplementary Note 14, distances are given as the nearest tip-sample distance $d = z - A$ (Supplementary Table 1); because the piezo gives the rest position $z$ only relative to the start of a ramp, $d$ is counted from the closest point of the deepest curve of each data set and amplitude.

Each curve was prepared as in the app: the far-end value of $\Delta f$ was subtracted (−0.68 to −0.69 Hz at 3.6 nm, +0.11 Hz at 7.3 nm), so the forces are referenced to the far end of the ramp and do not contain the long-range background beyond it; this reference is the same for the three techniques. The curves were reconstructed with the software of this work and its default settings (Sader-Jarvis, hybrid and matrix used directly and iterated with their own method, adaptive smoothing, exponential tail), except for the time step of the virtual FM-AFM, 1,024 steps per cycle with 40 settling and 80 measurement cycles instead of the automatic 365-556 steps and 20 + 40 cycles (Supplementary Note 14.3).

## 14.2 Metal tip: results

Supplementary Fig. 22a,b shows the deepest approach (depth 2.8 nm, $\Delta f$ down to −10.7 Hz, noise $\sigma$ = 7.0 mHz). Fed into the virtual FM-AFM, the direct Sader-Jarvis and hybrid forces miss the measured curve systematically: the residual grows towards the surface to 0.23 Hz (2% of $\Delta f$), and its r.m.s. value is $11\sigma$. The direct matrix force reproduces the data to the noise ($1.1\sigma$). After one iteration all three techniques reproduce the data to the noise ($0.97\sigma$), and at the closest approach their forces agree to within 9 pN (Supplementary Fig. 22c).

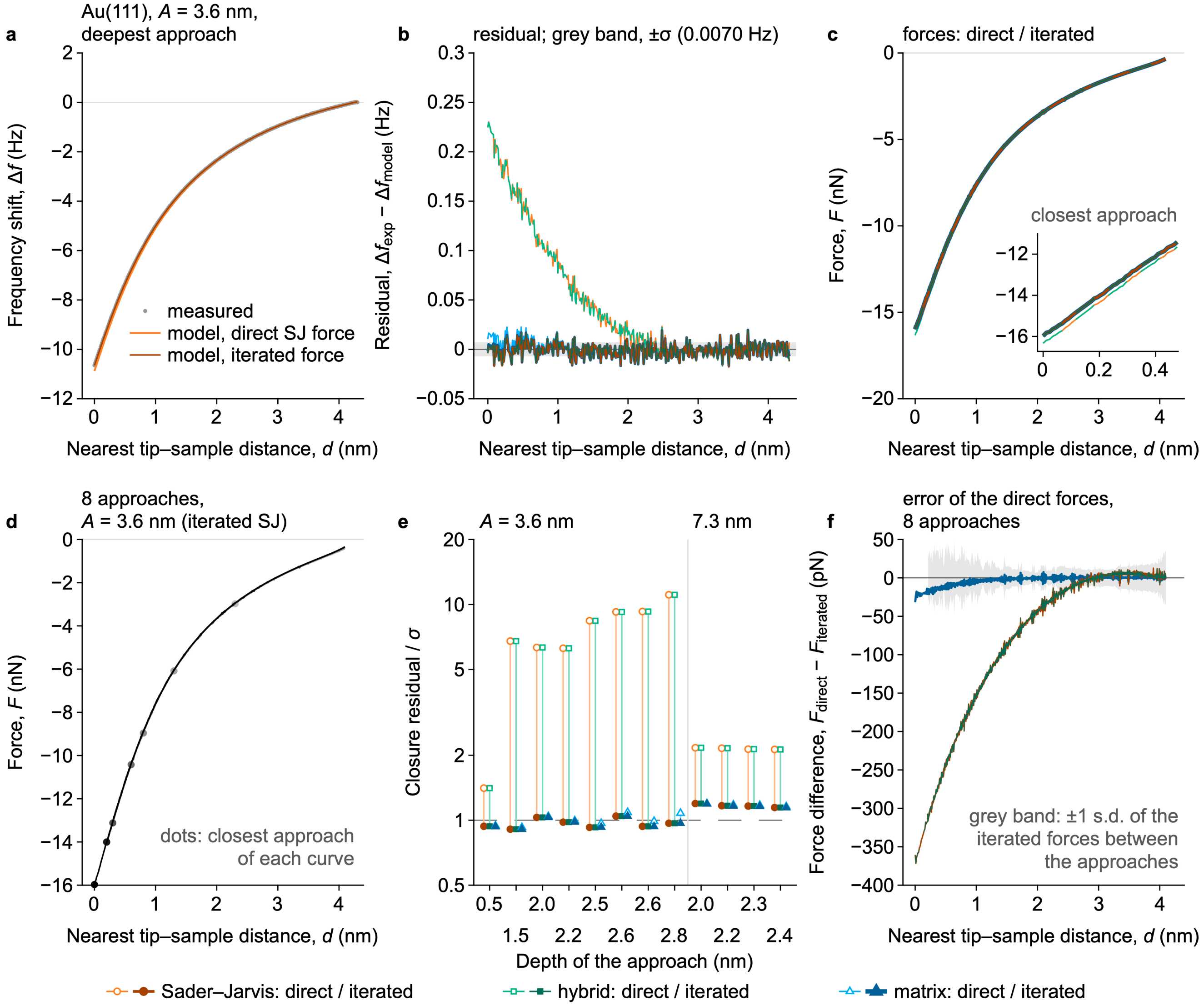

**Supplementary Fig. 22 | Metal tip on Au(111): measured frequency-shift curves.** **a**, Deepest approach ($A$ = 3.6 nm, depth 2.8 nm): measured $\Delta f$ (grey dots) and the virtual FM-AFM fed with the direct (light) and the iterated (full colour) Sader-Jarvis force. **b**, Residual $\Delta f_{\text{exp}} - \Delta f_{\text{model}}$ for the three techniques used directly (light, thin) and iterated (full colour); grey band, $\pm\sigma$. **c**, Forces of the three techniques used directly and iterated; inset, close to the closest approach. **d**, Iterated Sader-Jarvis forces of the eight approaches with $A$ = 3.6 nm, light to dark with increasing depth (dots, closest approach of each curve). **e**, Closure residual rms($\Delta f_{\text{exp}} - \Delta f_{\text{model}}$) in units of $\sigma$ for all twelve curves, direct (open symbols) and iterated (filled symbols); labels, depth of each approach; dashed line, $\sigma$. **f**, Error of the direct forces, direct − iterated (same technique), of the eight approaches with $A$ = 3.6 nm; grey band, ±1 s.d. of the iterated Sader-Jarvis forces between the approaches. The nearest tip-sample distance $d$ is zero at the closest point of the deepest curve; forces are referenced to the far end of each ramp and drawn up to $d$ = 4.1 nm. Metal tip, qPlus sensor, nominal $k$ = 2,000 N $m^{-1}$; virtual FM-AFM with 1,024 steps per cycle (Supplementary Note 14.1). Sader-Jarvis orange, hybrid green (dashed), matrix blue.

The same holds for all eight approaches with $A$ = 3.6 nm (Supplementary Fig. 22e). Used directly, Sader-Jarvis and hybrid miss the data by 6.3-11.1$\sigma$ when the approach is at least 1.5 nm deep and by 1.4$\sigma$ for the shortest approach (0.5 nm deep); the direct matrix force misses them by 0.93-1.09$\sigma$. Iterated, every technique reaches 0.91-1.04$\sigma$ in one or two iterations, and the three iterated forces agree to within 9 pN everywhere below $d$ = 2.8 nm, the closest approach included.

At the closest approach the direct Sader-Jarvis and hybrid forces are more attractive than the iterated forces, by 25 pN (0.8%) for the shortest approach and by 112-361 pN (1.8-2.3%) for the other seven; the direct matrix force is more attractive by at most 32 pN (0.2%). This error belongs to the formula, not to the noise: at a given distance it is the same in every approach: −111 to −112 pN at $d$ = 1.3 nm (7 approaches) and −58 to −61 pN at $d$ = 1.8 nm (7 approaches; Supplementary Fig. 22f), whereas the iterated forces of these approaches scatter by only 21 and 10 pN (s.d.; 0.3% and 0.2%; Supplementary Fig. 22d,f). The correction made by the iteration is therefore 5-6 times larger than the scatter between approaches.

At $A$ = 7.3 nm the direct Sader-Jarvis and hybrid forces miss the data by only 2.1-2.2$\sigma$, the iteration changes the force at the closest approach by at most 26 pN (0.18%), and the closure residual falls to 1.14-1.19$\sigma$ for all three techniques. This is expected: the Sader-Jarvis formula becomes exact for amplitudes much larger than the decay length of the force, and doubling the amplitude moves the measurement towards that limit.

## 14.3 Metal tip: time step of the virtual FM-AFM

The automatic time step of the virtual FM-AFM (365-556 steps per cycle for these curves) is chosen to resolve the short time the tip spends near the surface. At amplitudes of several nanometres it leaves a numerical jitter in the model $\Delta f$: for the same force, the model curves computed with the automatic step and with 1,024 steps per cycle differ from point to point by 0.5-1.7 mHz r.m.s. at 3.6 nm and 0.9-1.2 mHz at 7.3 nm where the force is weak (0.3-1.2 nm above the starting position), a fraction of $\sigma$. The jitter leaves the closure residual unchanged (to 0.01$\sigma$), but the inversion turns it into point-to-point fluctuations of the iterated forces there: 21-55 pN r.m.s. at 3.6 nm and 93-121 pN at 7.3 nm. With 1,024 steps per cycle and 40 + 80 cycles the iterated forces fluctuate about as much as the direct forces, which are computed from the smoothed data (0.3-9.5 against 0.2-7.7 pN at 3.6 nm, 5-17 against 1-12 pN at 7.3 nm), and the force at the closest approach changes by at most 10 pN. For amplitudes of several nanometres we therefore recommend 1,024 steps per cycle, the finest step of the automatic rule (option 'ModelOptions' of the library).

## 14.4 CO-terminated tip: measurement and analysis

The second data set is a single ramp recorded on Au(111) with a CO-terminated tip, in the same microscope with a qPlus sensor of $f_0$ = 23,280.508 Hz and $Q$ = 148,995.3, and nominal $k$ = 2,000 N $m^{-1}$, at a sample bias of 200 mV. The piezo moved the sensor from its starting position 2.0 nm away from the surface, 2.23 nm towards it to 0.23 nm below the starting position, back to 2.0 nm and to the start, at 30 ms per point and about 4 s per leg; at the turning point the tunnelling current reached 1.1 nA. The approach (part 1, 136 points) and the retract (part 2, 135 points) both span $d$ = 0 to 2.23 nm with a step of 16.5 pm; the two shorter legs do not reach the surface and were not used.

Along the approach, the amplitude stays within −2% and +2.4% of its far-end value down to $d$ = 0.08 nm and drops by 7.3% in the last 80 pm. After the turning point it is 16.3% below its far-end value; on the retract it then overshoots by 7.1% (largest at $d$ = 1.40 nm) while the phase deviates by up to −2.6°: the amplitude controller recovers on a time scale of seconds, comparable to the amplitude time constant of the sensor itself, $Q/\pi f_0$ = 2 s. We therefore analyzed the two parts separately, each with its own amplitude (mean of its 20 points farthest from the surface: 335.0 and 352.6 pm), its own far-end $\Delta f$ offset and its own reconstruction, with the app (default settings: virtual FM-AFM with the automatic time step, adaptive smoothing; Sader-Jarvis, hybrid and matrix used directly and iterated with their own method; 100 noise replicas). Each figure uses the $d$ of its own part, zero at the turning point of the ramp.

## 14.5 CO-terminated tip, part 1: approach

Used directly, Sader-Jarvis and hybrid miss the data by 1.20$\sigma$ ($\sigma$ = 21.8 mHz) and the matrix method by 1.13$\sigma$; the models of the direct Sader-Jarvis and hybrid forces lie up to 34 mHz above the self-consistent model over $d$ = 0.23-0.63 nm (Supplementary Fig. 23b), a misfit of 0.71$\sigma$ r.m.s. beyond the noise. After six (Sader-Jarvis, hybrid) and two (matrix) iterations the closure residual is 0.97$\sigma$ and 0.92$\sigma$, and the three iterated forces agree to 4.1 pN at the closest approach, where the force is −311.6 pN (95% interval of the lowest force of the curve, −318.3 to −304.8 pN; the force minimum is not reached). The iteration makes the attraction 9.2 pN (2.9%) stronger there, which is inside the pointwise 95% interval of the noise replicas at that point, where the interval is widest (Supplementary Fig. 23d); along the curve the correction stays within the pointwise interval except at 2.9% of the points. With the amplitude 7.3% lower or higher, the force at the closest approach would be −299.3 or −325.0 pN.

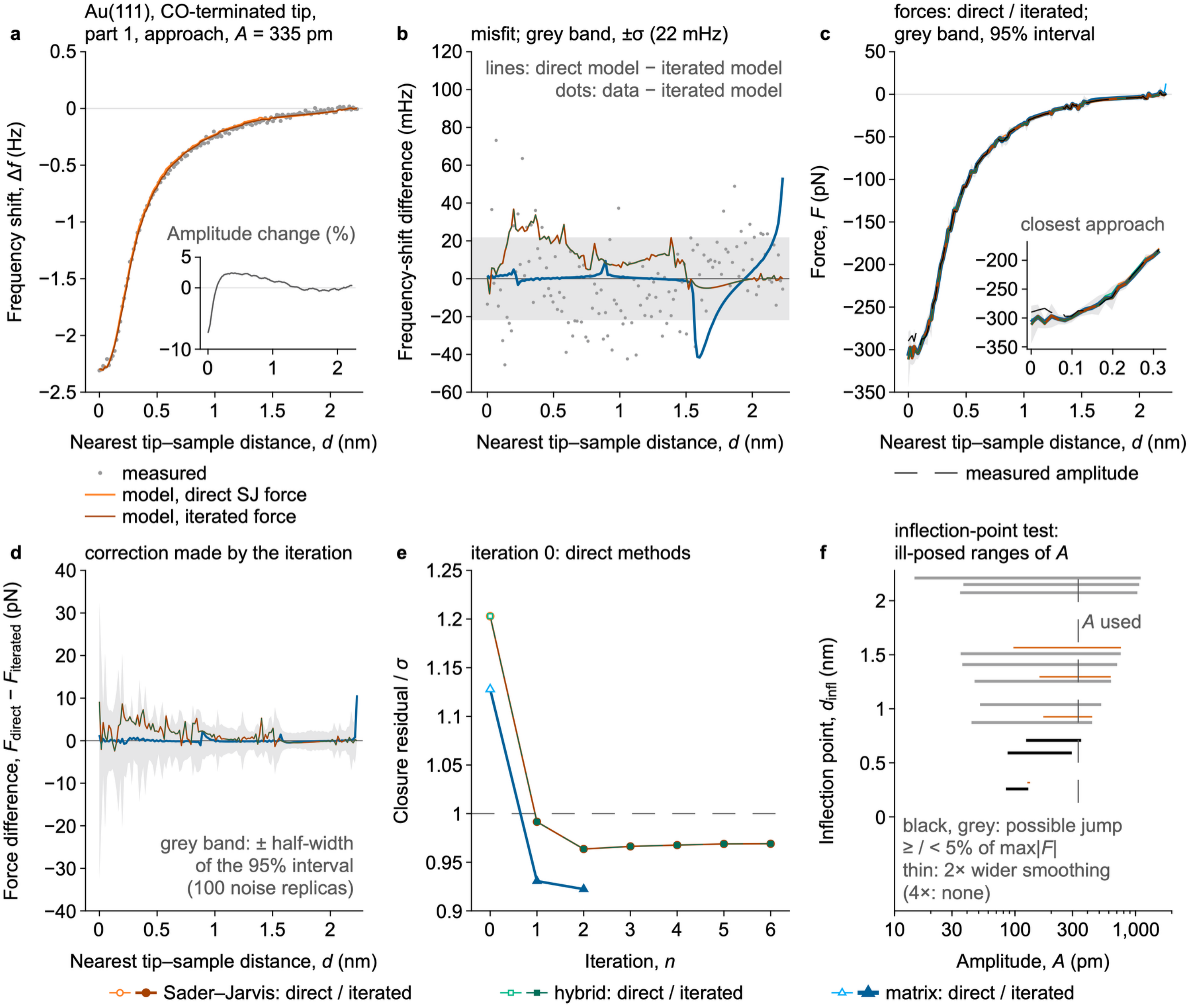

**Supplementary Fig. 23 | CO-terminated tip on Au(111), part 1: approach. a**, Measured $\Delta f$ (grey dots) and the virtual FM-AFM fed with the direct (light) and the iterated (full colour) Sader-Jarvis force; inset, amplitude along the approach relative to its far-end value ($A_0$ = 335 pm). **b**, Misfit removed by the iteration: model of the direct force − model of the iterated force (lines, same technique); grey dots, data − model of the iterated Sader-Jarvis force; grey band, $\pm\sigma$. **c**, Forces of the three techniques used directly (light, thin) and iterated (full colour); grey band, 95% interval of the iterated Sader-Jarvis force (100 noise replicas); black dashed, iterated Sader-Jarvis force with the measured amplitude in the forward model (Supplementary Note 14.7); inset, close to the closest approach. **d**, Correction made by the iteration (direct − iterated, same technique) against the half-width of the 95% interval (grey band). **e**, Closure residual in units of $\sigma$ versus iteration (iteration 0: direct methods); dashed line, $\sigma$. **f**, Inflection-point test: amplitude ranges in which the inversion may be ill-posed, for every inflection point with $S < -1$, at its position (black, possible jump ≥ 5% of max|$F$|; grey, < 5%; thin orange, two-times wider smoothing); dashed line, amplitude used. The nearest tip-sample distance $d$ is zero at the turning point of the ramp. Reconstructed with the app (default settings); nominal $k$ = 2,000 N m$^{-1}$. Sader-Jarvis orange, hybrid green (dashed), matrix blue.

With the default smoothing, the inflection-point test reports a possibly ill-posed reconstruction because of nine inflection points in the weak tail ($d \geq 0.71$ nm, $|F| \leq 60$ pN) whose possible jumps are at most 6.0% of max$|F|$; with four-times wider smoothing none remains. The inflection point closest to the surface ($d = 0.26$ nm, $S = -2.35$) is ill-posed only for 84-129 pm, below the amplitude used (Supplementary Fig. 23f).

## 14.6 CO-terminated tip, part 2: retract

Used directly, Sader-Jarvis and hybrid miss the data by $1.43\sigma$ ($\sigma = 16.9$ mHz) and the matrix method by $1.21\sigma$. Iteration lowers the closure residual to $1.07\sigma$ and $1.03\sigma$ in five and two iterations, but not to $\sigma$: no constant-amplitude model reproduces a curve along which the amplitude changes by 23% (peak to peak). The iterated force has a minimum of $-328.3$ pN at $d = 0.12$ nm (95% interval $-335.7$ to $-321.0$ pN) and turns up towards the turning point; at the closest approach the direct Sader-Jarvis force is 11.3 pN (3.9%) more attractive than the iterated one, and the three iterated forces agree to 5.4 pN. The correction exceeds the pointwise 95% interval at 7.4% of the points (Supplementary Fig. 24d). The inflection-point test finds the reconstruction well-posed: its only inflection point with $S < -1$ ($d = 0.21$ nm) is ill-posed only for 71-106 pm.

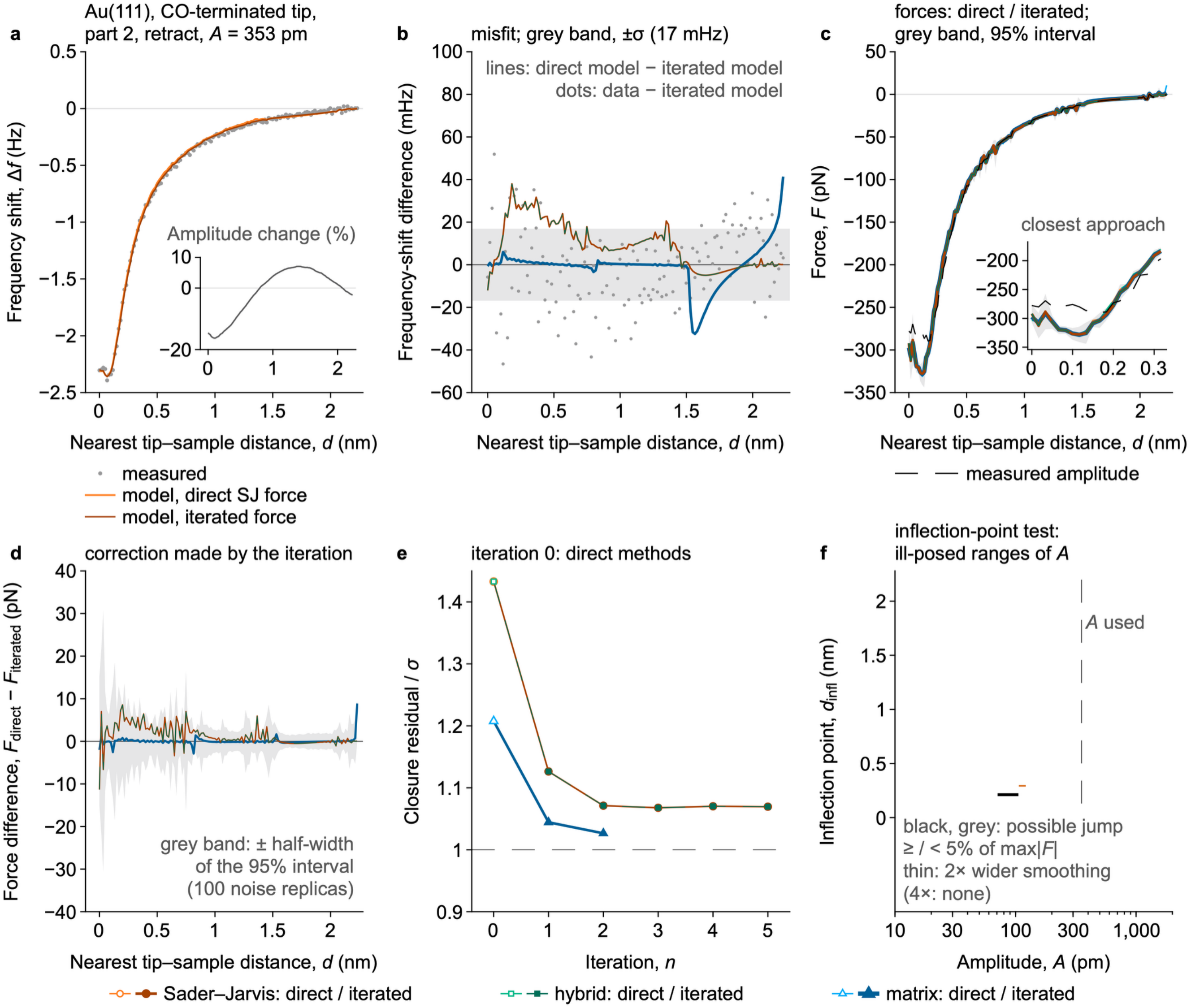

**Supplementary Fig. 24 | CO-terminated tip on Au(111), part 2: retract.** The retract of the same ramp, analysed on its own ($A_0$ = 353 pm), drawn as in Supplementary Fig. 23: **a**, measured $\Delta f$ and the models of the direct and iterated Sader-Jarvis force; inset, amplitude along the retract relative to its far-end value. **b**, Misfit removed by the iteration. **c**, Forces, 95% interval and the iterated force with the measured amplitude in the forward model (black dashed). **d**, Correction made by the iteration against the 95% interval. **e**, Closure residual versus iteration. **f**, Inflection-point test.

## 14.7 CO-terminated tip, approach and retract compared: the amplitude transient

Each part’s $d$ is the closest approach for its own amplitude, so the two axes are offset by $A_0$(part 2) − $A_0$(part 1) = 17.6 pm. On a common axis (the $d$ of Supplementary Fig. 23, with the retract shifted by −17.6 pm; from $d$ = 0.03 to 2.01 nm, without the last 0.2 nm of the ramps), the iterated forces of the two parts differ by 6.9 pN r.m.s., by 16.6 pN r.m.s. within 0.3 nm of the closest common point and by up to 33 pN.

Unlike the inversion formulas, the self-consistent loop can use the measured amplitude: in its forward model every point gets its measured amplitude, and the tip’s closest approach moves by $-(A - A_0)$ because the piezo sets the rest position. We used first-order theory, which gives the same iterated force as the virtual FM-AFM to 0.4 pN (approach) and 3.0 pN (retract) at the closest approach. With the measured amplitude the difference between approach and retract halves, to 3.4 pN r.m.s., 7.9 pN within 0.3 nm of the closest common point and at most 21 pN, and both parts show a shallow force minimum, −297 and −290 pN, 66 pm apart. The difference between the two branches is therefore mostly the amplitude transient of the controller, an experimental effect, not a change of the tip or of the interaction. The closure residual hardly distinguishes the two descriptions ($0.96\sigma$ against $0.97\sigma$ for the approach, $1.06\sigma$ against $1.07\sigma$ for the retract): the recorded amplitude decides, and it should be stored with every spectrum. All other reconstructions of the measured curves in this work take the amplitude as constant, at its far-end value.

## 14.8 Triangulene molecules: measurement and analysis

As a further test on measured data, we reconstructed frequency-shift curves recorded with a qPlus sensor over triangulene molecules deposited on Au(111). The sensor has $f_0$ = 23,286 Hz and $Q$ = 53,225; its stiffness is the nominal $k$ = 2,000 N $m^{-1}$, as in Supplementary Notes 14.1 and 14.4. Ten ramps were analysed (bias −500 mV, 0.15-0.5 s per point); their approaches are numbered 1-10 as in Supplementary Table 6. In the two longer ramps (approaches 1 and 2, 1,024 points) the piezo moved the sensor from its starting position 8.0 and 8.15 nm away from the surface, then towards it to a depth of 0.70 and 2.05 nm below the starting position, and back to the start. The other eight (256 points; 512 for approaches 5 and 6) first moved towards the surface, to a depth of 4.35-4.50 nm (approaches 3-7) and 6.0 nm (approaches 8-10), then to 5.5 nm away from it, and back to the start. Only the approach is analysed, over its entire range: for the eight shorter ramps it is the end of the file (from the far end to the start) joined to its beginning (from the start to the closest point). The approaches have 128-513 points with steps of 17-90 pm (Supplementary Table 6). The amplitude (zero-to-peak) was read from the amplitude channel (0.88 mV $Å^{-1}$) and averaged over the 20 points of each approach farthest from the surface: 568.1-568.5 pm for approaches 1-7 and 340.9-341.0 pm for approaches 8-10.

**Supplementary Table 6 | Triangulene molecules on Au(111): closure residuals and forces at the closest approach.** For every approach (numbered as in Supplementary Figs. 25 and 26; entire approach, every point, no de-noising): amplitude $A$ (zero-to-peak), depth of the approach, noise $\sigma$ of $\Delta f$ and, for each technique used directly and iterated with its own method, the closure residual rms($\Delta f_{\mathrm{exp}} - \Delta f_{\mathrm{model}}$) in units of $\sigma$, the number of iterations, the force $F$ at the closest approach and the difference direct − iterated. Points and step of approaches 1-10, in this order: 513, 17.0 pm; 512, 20.0 pm; 128, 77.5 pm; 129, 77.5 pm; 257, 39.0 pm; 256, 39.0 pm; 129, 77.5 pm; 129, 89.6 pm; 129, 89.6 pm; 129, 89.6 pm. $f_0$ = 23,286 Hz, $Q$ = 53,225, nominal $k$ = 2,000 N $m^{-1}$; virtual FM-AFM with 1,024 steps per cycle. The last 7 and 3 points of approaches 1 and 2 were recorded after a jump of $\Delta f$ (Supplementary Note 14.9).

| No. | $A$ (pm) | Depth (nm) | $\sigma$ (mHz) | Technique | Closure / $\sigma$, direct | Closure / $\sigma$, iterated | Iterations | $F$, direct (pN) | $F$, iterated (pN) | Direct − iterated (pN) |
|---|---|---|---|---|---|---|---|---|---|---|
| 1 | 568.4 | 0.70 | 18.3 | Sader-Jarvis | 2.44 | 0.19 | 16 | 233 | 367 | −134 |
| | | | | hybrid | 2.44 | 0.19 | 16 | 233 | 367 | −134 |
| | | | | matrix | 1.01 | 0.08 | 11 | 257 | 369 | −112 |
| 2 | 568.5 | 2.05 | 16.9 | Sader-Jarvis | 6.41 | 0.09 | 17 | 2,633 | 5,138 | −2,505 |
| | | | | hybrid | 6.41 | 0.09 | 17 | 2,633 | 5,138 | −2,505 |
| | | | | matrix | 2.46 | 0.93 | 3 | 3,836 | 4,946 | −1,110 |
| 3 | 568.1 | 4.35 | 56.0 | Sader-Jarvis | 1.70 | 0.16 | 17 | −4,291 | −4,381 | +90 |
| | | | | hybrid | 1.71 | 0.16 | 17 | −4,290 | −4,381 | +90 |
| | | | | matrix | 1.36 | 0.10 | 6 | −4,353 | −4,392 | +39 |
| 4 | 568.2 | 4.40 | 43.7 | Sader-Jarvis | 2.10 | 0.09 | 11 | −4,263 | −4,256 | −7 |
| | | | | hybrid | 2.10 | 0.09 | 11 | −4,263 | −4,256 | −7 |
| | | | | matrix | 0.61 | 0.10 | 5 | −4,254 | −4,243 | −10 |
| 5 | 568.3 | 4.50 | 19.7 | Sader-Jarvis | 5.17 | 0.70 | 4 | −7,545 | −7,874 | +329 |
| | | | | hybrid | 5.18 | 0.70 | 4 | −7,545 | −7,874 | +329 |
| | | | | matrix | 1.16 | 0.74 | 3 | −7,967 | −7,920 | −48 |
| 6 | 568.1 | 4.45 | 21.8 | Sader-Jarvis | 3.88 | 0.36 | 9 | −4,797 | −5,083 | +286 |
| | | | | hybrid | 3.88 | 0.36 | 9 | −4,797 | −5,083 | +287 |
| | | | | matrix | 0.46 | 0.39 | 3 | −5,056 | −5,040 | −15 |
| 7 | 568.2 | 4.40 | 25.4 | Sader-Jarvis | 3.58 | 0.38 | 8 | −4,929 | −5,074 | +144 |
| | | | | hybrid | 3.59 | 0.38 | 8 | −4,929 | −5,074 | +145 |
| | | | | matrix | 2.81 | 0.09 | 7 | −5,035 | −5,072 | +37 |
| 8 | 340.9 | 6.00 | 32.4 | Sader-Jarvis | 3.17 | 0.43 | 8 | −3,895 | −3,863 | −31 |
| | | | | hybrid | 3.18 | 0.43 | 8 | −3,894 | −3,863 | −30 |
| | | | | matrix | 2.71 | 0.08 | 4 | −3,828 | −3,855 | +27 |
| 9 | 341.0 | 6.00 | 31.0 | Sader-Jarvis | 6.41 | 0.17 | 20 | −3,174 | −2,798 | −377 |
| | | | | hybrid | 6.41 | 0.17 | 20 | −3,173 | −2,798 | −376 |
| | | | | matrix | 2.05 | 0.10 | 4 | −2,779 | −2,790 | +11 |
| 10 | 340.9 | 6.00 | 42.3 | Sader-Jarvis | 3.54 | 0.35 | 8 | −3,823 | −3,579 | −244 |
| | | | | hybrid | 3.54 | 0.35 | 8 | −3,822 | −3,579 | −243 |
| | | | | matrix | 1.16 | 0.10 | 4 | −3,547 | −3,563 | +16 |

Each curve was prepared as in the app, except that nothing was smoothed. The far-end value of $\Delta f$ was subtracted (+0.055 and −0.013 Hz for approaches 1 and 2, −0.47 to −0.50 Hz for approaches 3-7 and −0.35 to −0.37 Hz for approaches 8-10), which puts the long range of every curve at zero and references the forces to the far end of the ramp. Every point of the approach was used: no point was removed because of the phase, the amplitude or the current, and the loop was closed on the measured $\Delta f$ itself, without de-noising (option ‘Smooth’, 0). The curves were reconstructed with the software of this work: Sader-Jarvis, hybrid and matrix used directly and iterated with their own method, the virtual FM-AFM with 1,024 steps per cycle and 40 + 80 cycles as in Supplementary Note 14.3, and all other settings at their defaults (Supplementary Table 1).

## 14.9 Triangulene molecules: approaches with $A$ = 568 pm

Supplementary Fig. 25a shows the seven approaches with $A$ = 568 pm. The five approaches of the shorter ramps (approaches 3-7) are 4.35-4.50 nm deep and reach $\Delta f$ = −12.9 to −18.8 Hz, with noise $\sigma$ = 20-56 mHz; Supplementary Fig. 25b,c shows the deepest, approach 5. Used directly, the Sader-Jarvis and hybrid forces miss the measured curves by 1.7-5.2$\sigma$ and the matrix force by 0.46-2.8$\sigma$ (Supplementary Fig. 25e and Supplementary Table 6). After 4-17 (Sader-Jarvis, hybrid) and 3-7 (matrix) iterations all three reproduce the data to 0.09-0.74$\sigma$; a closure residual below $\sigma$ means that, without de-noising, the model also follows part of the noise. At the closest approach the iterated forces are −4.24 to −7.92 nN, and the three techniques agree there to within 46 pN.

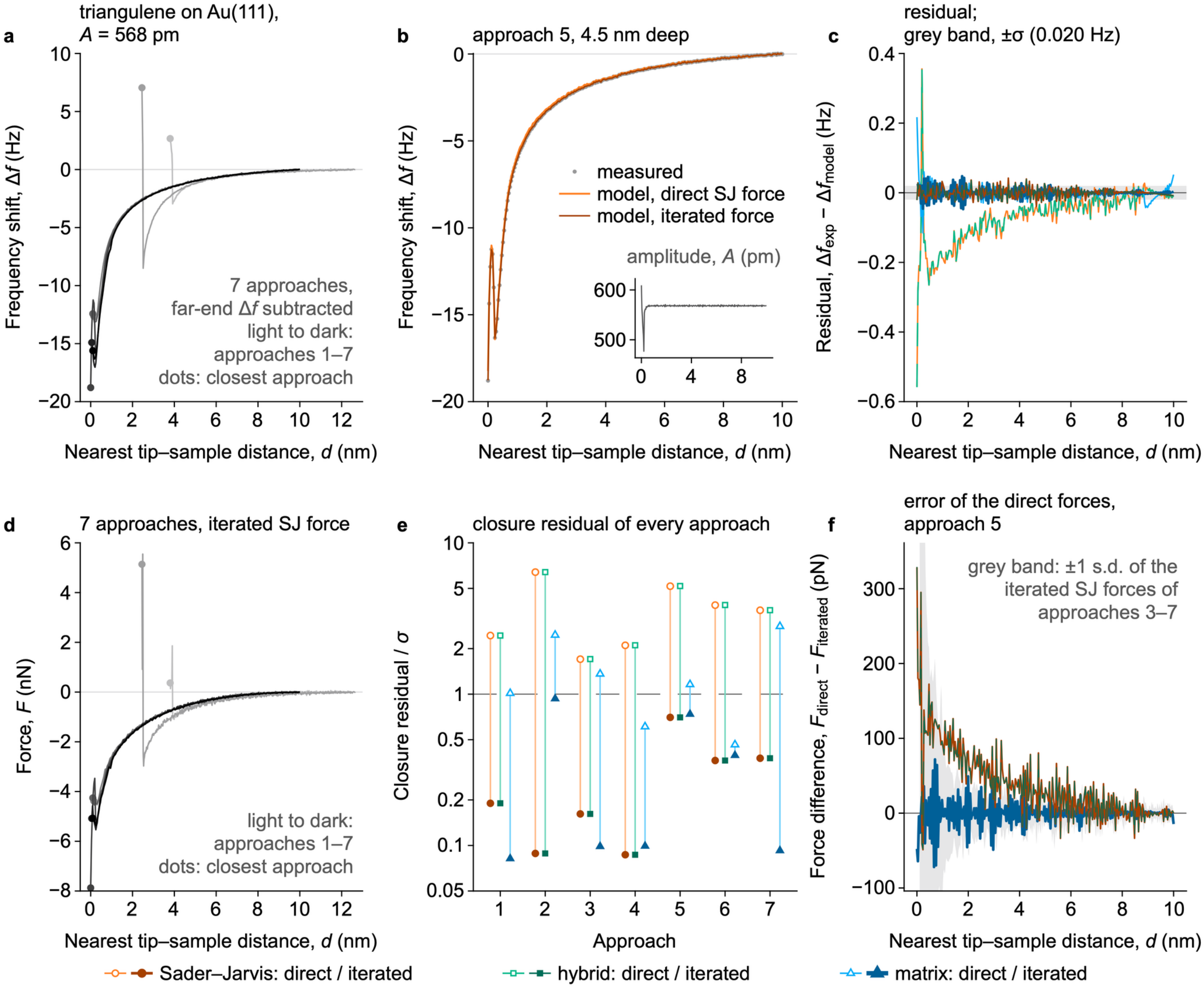

**Supplementary Fig. 25 | Triangulene molecules on Au(111): approach curves at $A$ = 568 pm.** **a**, Measured $\Delta f$ of the seven approaches (approaches 1-7 of Supplementary Table 6; light to dark), far-end value subtracted; dots, closest approach of each curve. **b**, Deepest approach (approach 5, 4.5 nm deep): measured $\Delta f$ (grey dots) and the virtual FM-AFM fed with the direct (light) and the iterated (full colour) Sader-Jarvis force; inset, amplitude along the approach. **c**, Residual $\Delta f_{\mathrm{exp}} - \Delta f_{\mathrm{model}}$ for the three techniques used directly (light, thin) and iterated (full colour); grey band, $\pm\sigma$. **d**, Iterated Sader-Jarvis forces of the seven approaches (dots, closest approach). **e**, Closure residual $\mathrm{rms}(\Delta f_{\mathrm{exp}} - \Delta f_{\mathrm{model}})$ in units of $\sigma$ of every approach, direct (open symbols) and iterated (filled symbols); dashed line, $\sigma$. **f**, Error of the direct forces of approach 5, $F_{\mathrm{direct}} - F_{\mathrm{iterated}}$ (same technique); grey band, ±1 s.d. of the iterated Sader-Jarvis forces of approaches 3-7. The nearest tip-sample distance $d$ is zero at the closest point of approach 5; forces are referenced to the far end of each ramp. Every point of each approach is used and shown, without de-noising; the last 7 and 3 points of approaches 1 and 2 were recorded after a jump of $\Delta f$ (Supplementary Note 14.9). qPlus sensor, $f_0$ = 23,286 Hz, $Q$ = 53,225, nominal $k$ = 2,000 N $m^{-1}$; virtual FM-AFM with 1,024 steps per cycle. Sader-Jarvis orange, hybrid green (dashed), matrix blue.

The correction made by the iteration is systematic. Averaged over windows of $d$, the direct Sader-Jarvis and hybrid forces of the five approaches are less attractive than the iterated forces by 100-105 pN between $d$ = 0.5 and 1.5 nm, 66-71 pN between 1.5 and 2.5 nm, 47-51 pN between 2.5 and 3.5 nm, 29-35 pN between 3.5 and 4.5 nm and 19-24 pN between 4.5 and 5.5 nm, while the direct matrix force differs from its iterated force by at most 5 pN in these windows (Supplementary Fig. 25f). In the same windows the iterated Sader-Jarvis forces of the five approaches differ from each other by 102, 38, 24, 17 and 12 pN (s.d.): the correction is comparable to this scatter between 0.5 and 1.5 nm and 1.6-2.0 times larger above.

Point by point the difference $F_{\text{direct}} - F_{\text{iterated}}$ scatters by tens of piconewtons, because the data were not smoothed.

The two longer ramps differ. Approaches 1 and 2 are only 0.70 and 2.05 nm deep (closest point at $d$ = 3.80 and 2.45 nm), and just before their closest point $\Delta f$ jumps up, by 3.36 Hz at $d$ = 3.90 nm (approach 1) and by 10.74 Hz at $d$ = 2.49 nm (approach 2), while the phase changes from +1.3° to −10.0° and from +6.0° to −29.6°. Their last 7 and 3 points were recorded after the jump. These points were kept, like every other point. They give the positive forces at the end of the two curves (iterated Sader-Jarvis force +0.37 and +5.14 nN; Supplementary Fig. 25a,d), and there the direct and iterated forces differ most (Sader-Jarvis: up to 458 and 2,505 pN; matrix: 231 and 1,110 pN). The iteration still closes on both curves, from $2.4\sigma$ and $6.4\sigma$ (Sader-Jarvis, hybrid) and $1.0\sigma$ and $2.5\sigma$ (matrix) to 0.08-0.93$\sigma$. Before the jump, their iterated forces are more attractive than those of approaches 3-7 at the same $d$: −0.98 and −0.96 nN against −0.65 to −0.70 nN at $d$ = 4.0 nm. Their far end lies farther from the surface (8.0 and 8.15 nm instead of 5.5 nm), but their force at $d$ = 10.0 nm, the far end of the shorter ramps, is only −6 and −37 pN, so the different reference explains little of this difference.

## 14.10 Triangulene molecules: approaches with $A$ = 341 pm

The three approaches with $A$ = 341 pm (approaches 8-10, Supplementary Fig. 26) are all 6.0 nm deep. Here $\Delta f$ passes through its minimum, −20.9 to −23.3 Hz at $d$ = 0.09-0.18 nm, and rises again to −5.8 to −10.3 Hz at the closest point ($\sigma$ = 31-42 mHz). Used directly, Sader-Jarvis and hybrid miss the data by 3.2-6.4$\sigma$ and the matrix method by 1.2-2.7$\sigma$. Iterated, Sader-Jarvis and hybrid reach 0.17-0.43$\sigma$ after 8-20 iterations (approach 9 stopped at the limit of 20 iterations, at $0.17\sigma$), and the matrix method 0.08-0.10$\sigma$ after 4. The iterated Sader-Jarvis force has its minimum at the second- or third-last point, −5.48 to −5.95 nN at $d$ = 0.09-0.18 nm, and the three techniques agree to within 29 pN along every curve.

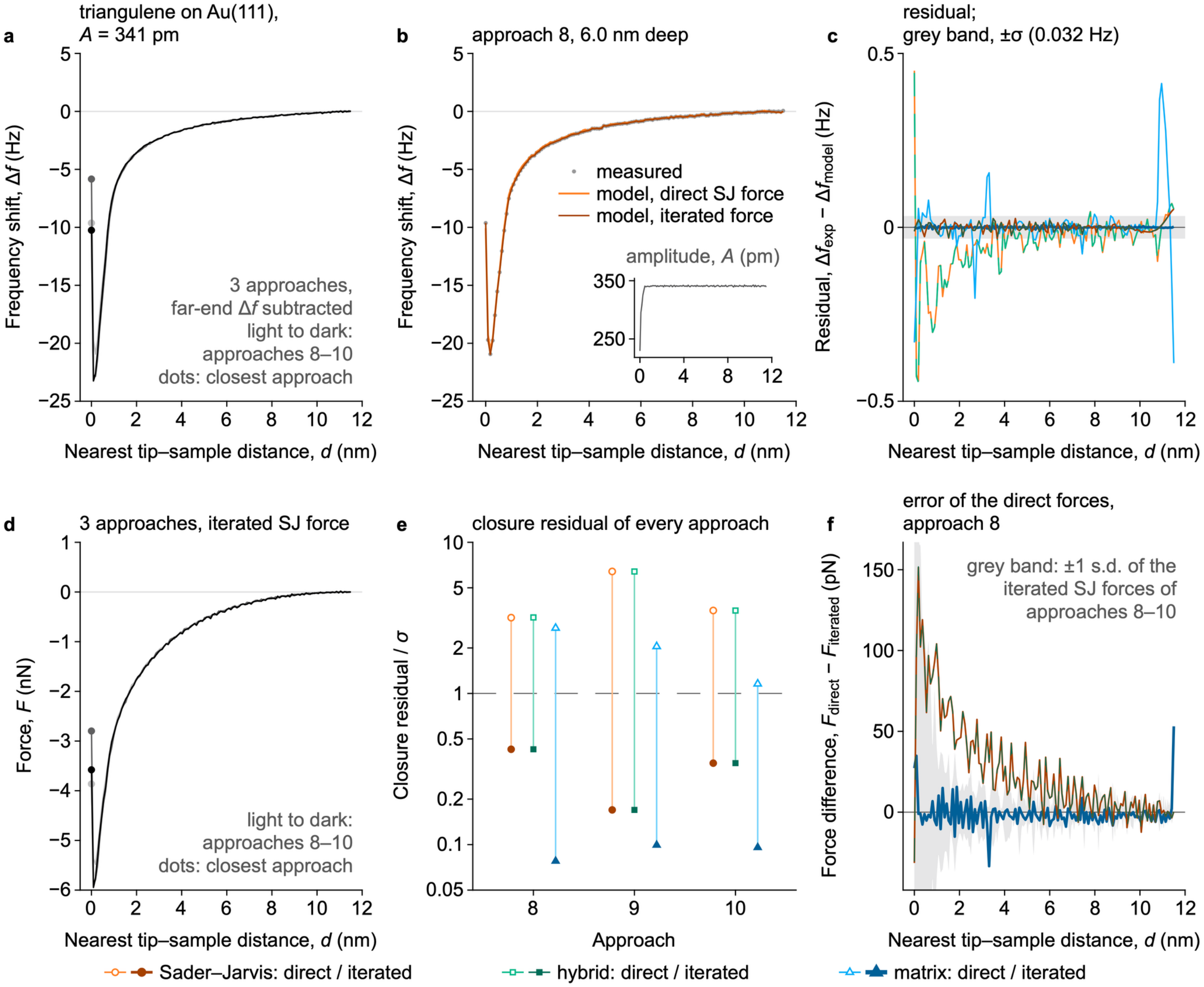

**Supplementary Fig. 26 | Triangulene molecules on Au(111): approach curves at $A$ = 341 pm.** The three approaches (approaches 8-10 of Supplementary Table 6; each 6.0 nm deep, with $d = 0$ at their closest point), drawn as in Supplementary Fig. 25: **a**, measured $\Delta f$, far-end value subtracted; **b**, approach 8: measured $\Delta f$ and the models of the direct and iterated Sader-Jarvis force; inset, amplitude along the approach, which falls to 229 pm at the closest point; **c**, residuals; grey band, $\pm\sigma$; **d**, iterated Sader-Jarvis forces; **e**, closure residuals; **f**, error of the direct forces of approach 8; grey band, ±1 s.d. of the iterated Sader-Jarvis forces of the three approaches.

Again the direct Sader-Jarvis and hybrid forces are less attractive than the iterated ones, by 86-90 pN between $d$ = 0.5 and 1 nm, 59-62 pN between 1 and 2 nm, 41-43 pN between 2 and 3 nm, 27-31 pN between 3 and 4 nm, 22-24 pN between 4 and 5 nm and 15-16 pN between 5 and 6 nm, in all three approaches; the direct matrix force differs from its iterated force by at most 5 pN in these windows (Supplementary Fig. 26f). The iterated Sader-Jarvis forces of the three approaches differ from each other by 71, 24, 12, 9, 9 and 8 pN (s.d.) in the same windows, so the correction is 1.2-3.3 times the scatter between approaches. At the closest point, where the amplitude has fallen to 229-240 pm, the direct Sader-Jarvis force is 31-377 pN more attractive than the iterated force.

# Supplementary Note 15. Propagation of an amplitude-calibration error into the force, for any force law

Every reconstruction needs the oscillation amplitude $A$, and $A$ comes from a calibration. If the calibration is off, so is the force, and the closure residual does not show it: for any assumed amplitude there is a force that reproduces the data (Supplementary Note 4.7). This Note derives, step by step, how a relative amplitude error propagates into the reconstructed force. The derivation uses only the first-order relation (SE1), so the result holds for any force law. The central result is equation (SE30): a relative amplitude error $\varepsilon = \Delta A/A$ changes the force by the fraction $\bar{s}\,\varepsilon$, where the exponent $\bar{s}$ depends only on the amplitude in units of the decay lengths of the force and lies between 0 and 3/2 for any force of one sign. Supplementary Fig. 27 tests each step against reconstructions of synthetic curves.

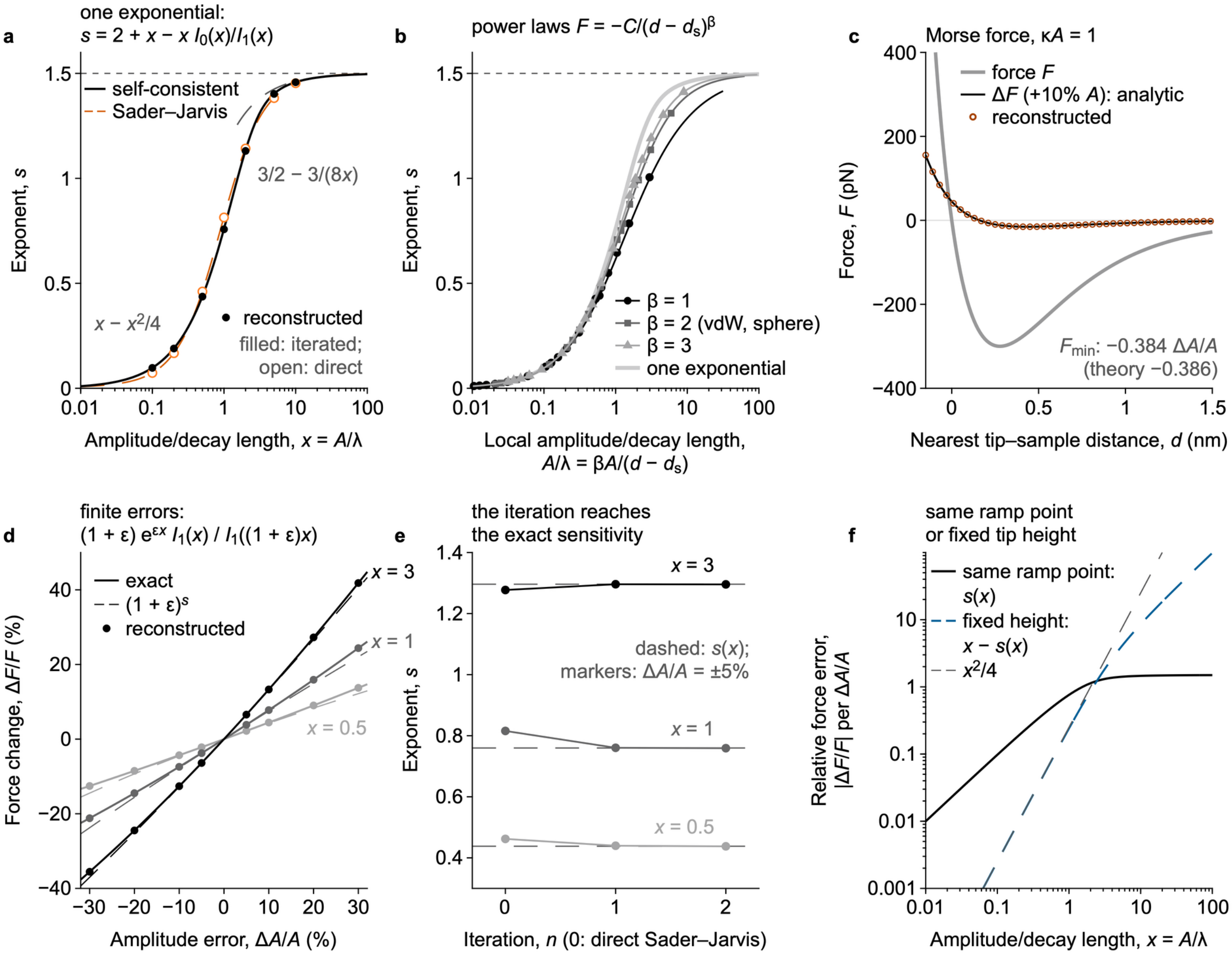

**Supplementary Fig. 27 | Propagation of an amplitude error into the force: the general law tested on synthetic forces.** Lines, the analytic results of Supplementary Note 15; markers, reconstructions of noise-free synthetic curves by the software (first-order model in the loop, no smoothing, Sader-Jarvis technique; $k$ = 2,000 N $m^{-1}$, $f_0$ = 23,280.508 Hz). **a**, Exponent $s$ of one exponential component versus $x = A/\lambda$: exact law (black, equation (SE28)) and Sader-Jarvis formula (orange, equation (SE40)); dashed, the small- and large-amplitude forms (SE31); markers, iterated (filled) and direct (open) reconstructions of an exponential force with $\lambda$ = 0.42 nm, from reconstructions with $0.9A$ and $1.1A$. **b**, Power laws $F = -C/(d - d_s)^\beta$ ($d_s$ = −0.5 nm; $A$ = 0.1, 1 and 5 nm): $\bar{s}_\beta$ from equation (SE35) (lines) and from reconstructions with $0.95A$ and $1.05A$ (markers) versus the local $A/\lambda = \beta A/(d - d_s)$; thick line, one exponential. **c**, Morse force ($\kappa^{-1}$ = 0.4 nm, $F_{\min}$ = −300 pN, $A$ = 0.4 nm): force (grey) and its change for an amplitude error of +10% from equation (SE36) (black) and from reconstructions with $0.95A$ and $1.05A$ (circles); note, change of the force minimum, reconstructed and from equation (SE37). **d**, Finite errors for $x$ = 0.5, 1 and 3: exact factor $R - 1$ (equation (SE27), lines), the power law $(1 + \varepsilon)^s - 1$ (dashed) and reconstructions (markers). **e**, Exponent after each iteration (0: direct Sader-Jarvis) for the same three forces, from reconstructions with ±5% amplitude errors; dashed, $s(x)$. **f**, Relative force error per relative amplitude error at the same point of the curve, $s(x)$, and at the same tip height, $x - s(x)$ (equation (SE41)); dashed, $x^2/4$.

## 15.1 The question and the assumptions

The measurement gives the normalized frequency shift $\Omega(d) = \Delta f(d)/f_0$ on a grid of closest approaches $d$ (Supplementary Table 1). Suppose that the true amplitude is $A$ but that the reconstruction uses $A(1 + \varepsilon)$, with the relative calibration error $\varepsilon = \Delta A/A$. How does the reconstructed force $F_\varepsilon(d)$ differ from the true force $F(d)$ at the same point $d$ of the curve? Supplementary Note 15.9 gives the comparison at a fixed absolute tip height instead.

We make the two assumptions behind equation (SE1): the interaction is a small perturbation of the oscillation, $|\Delta f| \ll f_0$ and $|F| \ll kA$, and the force is conservative. For the CO-tip curves of Supplementary Notes 14.4-14.7, $|\Delta f|/f_0 \approx 10^{-4}$ and $|F|/kA \approx 5 \times 10^{-4}$. Otherwise the force is arbitrary: attractive, repulsive or both, short- or long-ranged. The reconstruction is assumed to invert equation (SE1) exactly; Supplementary Note 15.8 shows which methods do, and what the direct formulas do instead.

## 15.2 Step 1: what the measurement does to one exponential

Take a force that decays exponentially with the decay length $\lambda = 1/p$, $F(d) = e^{-pd}$. In equation (SE1) the tip position is $d + A(1 + u)$, so $F = e^{-pd}\, e^{-pA}\, e^{-pAu}$, and only the last factor changes during the cycle. Its weighted average over the cycle is a modified Bessel function of the first kind[SR23],

$$\int_{-1}^{1} e^{-xu} \frac{u}{\sqrt{1 - u^2}} \, \mathrm{d}u = -\pi I_1(x), \tag{SE22}$$

where $I_1(x) = (1/\pi) \int_0^{\pi} e^{x \cos \varphi} \cos \varphi \, \mathrm{d}\varphi$ (substitute $u = \cos \varphi$ and use $I_1(-x) = -I_1(x)$). With $x = pA$, equation (SE1) becomes

$$\Omega(d) = \frac{T(pA)}{kA} \, e^{-pd}, \qquad T(x) = e^{-x} I_1(x). \tag{SE23}$$

An exponential force thus produces a frequency shift with the same decay length; averaging over the cycle only multiplies it by the transfer factor $T(pA)/kA$. This had to be so: moving the whole curve along the distance axis multiplies an exponential force by a constant factor, and the linear average (SE1) passes this constant on to $\Omega$. The amplitude enters only through $x = pA = A/\lambda$, the amplitude in units of the decay length.

## 15.3 Step 2: any force as a sum of exponentials

Every force law used in AFM can be written as a superposition of exponentials, with a spectrum $\hat{F}(p)$ of inverse decay lengths (a Laplace transform):

$$F(d) = \int_0^{\infty} \hat{F}(p) \, e^{-pd} \, \mathrm{d}p \, . \tag{SE24}$$

One exponential is a single line in this spectrum, a Morse force consists of two lines of opposite sign, and a power law $-C/(d - d_s)^{\beta}$ has the broad spectrum $\hat{F}(p) = -Cp^{\beta-1} e^{pd_s}/\Gamma(\beta)$. The spectrum changes sign where attraction and repulsion coexist. Because equation (SE1) is linear in $F$, every component is transferred as in Step 1:

$$\Omega(d) = \frac{1}{kA} \int_0^{\infty} T(pA) \, \hat{F}(p) \, e^{-pd} \, \mathrm{d}p \, . \tag{SE25}$$

The measurement acts on every decay length separately, like a filter that weights each component with $T(pA)$. If the frequency shift is written in the same way, $\Omega(d) = \int_0^{\infty} \hat{\Omega}(p) \, e^{-pd} \, \mathrm{d}p$, the inversion becomes a division for each component:

$$\hat{F}(p) = \frac{k}{p} \, \Phi(pA) \, \hat{\Omega}(p), \qquad \Phi(x) = \frac{x}{T(x)} = \frac{x \, e^x}{I_1(x)}. \tag{SE26}$$

$\Phi$ is the exact inversion factor of first-order theory. It grows from $2(1 + x)$ at small $x$ to $\sqrt{2\pi} \, x^{3/2}$ at large $x$, and the amplitude enters the inversion only through $\Phi(pA)$.

## 15.4 Step 3: the same data, inverted with the wrong amplitude

Now invert the same data with the amplitude $A(1 + \varepsilon)$. The spectrum $\hat{\Omega}(p)$ is fixed by the data and only $\Phi$ changes, so every component of the force is multiplied by the ratio of the two inversion factors:

$$\hat{F}_{\varepsilon}(p) = R(pA, \varepsilon)\, \hat{F}(p), \qquad R(x, \varepsilon) = \frac{\Phi((1 + \varepsilon)x)}{\Phi(x)} = (1 + \varepsilon)\, e^{\varepsilon x}\, \frac{I_1(x)}{I_1((1 + \varepsilon)x)}. \tag{SE27}$$

The reconstructed force is $F_{\varepsilon}(d) = \int_0^{\infty} R(pA, \varepsilon)\, \hat{F}(p)\, e^{-pd}\, \mathrm{d}p$. Within first-order theory this result is exact, for any force and for any size of the error. For one exponential the whole curve is scaled by one factor, $F_{\varepsilon} = R(A/\lambda, \varepsilon)\, F$; reconstructions of exponential forces follow it to within $10^{-5}$ for errors up to ±30% (Supplementary Fig. 27d).

## 15.5 Step 4: the linear error law

For small errors, $R = 1 + s(x)\, \varepsilon + O(\varepsilon^2)$. The exponent $s$ is the slope of the inversion factor on logarithmic axes, and with the identity[SR23] $I_1{}'(x) = I_0(x) - I_1(x)/x$,

$$s(x) = \frac{\mathrm{d} \ln \Phi}{\mathrm{d} \ln x} = 1 + x - \frac{x\, I_1{}'(x)}{I_1(x)} = 2 + x - x\, \frac{I_0(x)}{I_1(x)}. \tag{SE28}$$

Summing over the components gives the error of any force,

$$\Delta F(d) = F_{\varepsilon}(d) - F(d) = \varepsilon \int_0^{\infty} s(pA)\, \hat{F}(p)\, e^{-pd}\, \mathrm{d}p = \varepsilon \left[ s \left( -A \frac{\partial}{\partial d} \right) F \right] (d). \tag{SE29}$$

The second form follows from $-(\partial / \partial d)\, e^{-pd} = p\, e^{-pd}$: the amplitude error acts on the force through the operator $s(-A\, \partial / \partial d)$, and the spectrum is no longer needed. Dividing by $F$ gives the central result of this Note,

$$\frac{\Delta F(d)}{F(d)} = \bar{s}(d)\, \frac{\Delta A}{A}, \qquad \bar{s}(d) = \int_0^{\infty} s(pA)\, w_d(p)\, \mathrm{d}p\,, \qquad w_d(p) = \frac{\hat{F}(p)\, e^{-pd}}{F(d)}. \tag{SE30}$$

The relative force error is the relative amplitude error times the exponent $\bar{s}$, which is $s(A/\lambda)$ averaged over the decay lengths that make up the force at $d$; the weights $w_d$ add up to 1. Equivalently, at fixed data the reconstructed force scales with the assumed amplitude as $F \propto A^{\bar{s}}$.

## 15.6 What the exponent means: limits and bounds

$s(x)$ rises monotonically from 0 to 3/2 (Supplementary Fig. 27a and Supplementary Table 7), with

$$s(x) = x - \frac{x^2}{4} + \frac{x^4}{96} - \cdots \quad (x \ll 1), \qquad s(x) = \frac{3}{2} - \frac{3}{8x} + \cdots \quad (x \gg 1). \tag{SE31}$$

**Supplementary Table 7 | Exponent of one exponential force component and the force error caused by an amplitude error.** $x = A/\lambda$; $s$, exact law, equation (SE28) (iterated force, matrix method); $s_{\mathrm{SJ}}$, direct Sader-Jarvis and hybrid forces, equation (SE40). Last six columns: relative change of the force in %, $R(x, \varepsilon) - 1$ from equation (SE27), for the amplitude error $\Delta A/A$ in the heading; positive values mean a stronger force. For a measured curve, $x$ is the amplitude over the local decay length of $\Delta f$ (Supplementary Note 15.12).

| $x = A/\lambda$ | $s$ | $s_{\mathrm{SJ}}$ | $\Delta A/A$ = −20% | −10% | −5% | +5% | +10% | +20% |
|---|---|---|---|---|---|---|---|---|
| 0.1 | 0.098 | 0.073 | −1.9 | −1.0 | −0.5 | +0.5 | +1.0 | +2.0 |
| 0.2 | 0.190 | 0.168 | −3.7 | −1.9 | −0.9 | +1.0 | +1.9 | +3.9 |
| 0.5 | 0.438 | 0.463 | −8.5 | −4.3 | −2.2 | +2.2 | +4.4 | +9.0 |
| 0.8 | 0.644 | 0.698 | −12.3 | −6.3 | −3.2 | +3.3 | +6.6 | +13.4 |
| 1 | 0.760 | 0.817 | −14.5 | −7.4 | −3.8 | +3.8 | +7.8 | +15.9 |
| 2 | 1.134 | 1.145 | −21.4 | −11.0 | −5.6 | +5.7 | +11.7 | +23.9 |
| 3 | 1.296 | 1.278 | −24.5 | −12.6 | −6.4 | +6.6 | +13.3 | +27.3 |
| 5 | 1.403 | 1.384 | −26.6 | −13.7 | −6.9 | +7.1 | +14.4 | +29.4 |
| 10 | 1.458 | 1.454 | −27.7 | −14.2 | −7.2 | +7.4 | +14.9 | +30.5 |
| ∞ | 1.500 | 1.500 | −28.4 | −14.6 | −7.4 | +7.6 | +15.4 | +31.5 |

Both limits have a simple physical meaning. For $A \ll \lambda$ the frequency shift measures the force gradient at the rest position of the tip, $\Omega = -F'(z)/2k$, which does not depend on $A$. A wrong amplitude only assigns this gradient to the wrong closest approach, and the force curve is shifted along $d$ by $\Delta A$. Translating $s$ back into derivatives with $p \leftrightarrow (-\partial/\partial d)$ shows this:

$$\Delta F(d) = -\Delta A \left[ F'(d) + \frac{A}{4} F''(d) - \frac{A^3}{96} F^{(4)}(d) + \cdots \right] \qquad (A \ll \lambda). \tag{SE32}$$

The first term is the shift; for an exponential it changes the force by the fraction $\Delta A/\lambda$, that is, $s \approx x$. For $A \gg \lambda$ the tip feels the force only during a fraction of order $\sqrt{\lambda/A}$ of each cycle. The frequency shift then falls as $A^{-3/2}$, the reconstructed force grows as $A^{3/2}$ and $s \to 3/2$; with $p^{-1} \leftrightarrow \int_d^\infty \mathrm{d}\xi$,

$$\Delta F(d) = \varepsilon \left[ \frac{3}{2} F(d) - \frac{3}{8A} U(d) + \cdots \right] \qquad (A \gg \lambda), \qquad U(d) = \int_d^\infty F(\xi)\,\mathrm{d}\xi\,, \tag{SE33}$$

where $U$ is the interaction energy.

If all components of the force have the same sign, as for any sum of attractive exponentials and power laws, the weights $w_d$ are positive, and $\bar{s}$ lies between the values of $s$ for the longest and the shortest decay length present:

$$0 \le s\left(\frac{A}{\lambda_{\max}}\right) \le \bar{s}(d) \le s\left(\frac{A}{\lambda_{\min}}\right) \le \frac{3}{2}. \tag{SE34}$$

An amplitude error can therefore never change such a force by more than 3/2 times its relative size: an amplitude 10% too large makes the force at most 15.4% too strong (Supplementary Table 7). If attraction and repulsion coexist, only the absolute bound $|\Delta F(d)| \le (3/2)\,|\varepsilon| \int_0^\infty |\hat{F}(p)|\, e^{-pd}\, \mathrm{d}p$ holds, and near a zero of $F$ the relative error loses its meaning.

## 15.7 Common force laws

For an exponential force, $F \propto e^{-d/\lambda}$, $\bar{s} = s(A/\lambda)$ at every $d$, and $R(A/\lambda, \varepsilon)$ gives the exact finite error. The simple power law $(1 + \varepsilon)^s$ agrees with $R$ to 0.3% for $|\varepsilon| \le 10\%$ and to 3.5% for $|\varepsilon| \le 30\%$ (Supplementary Fig. 27d). Reconstructions of exponential forces give $s$ to within 0.003 for $A/\lambda$ = 0.1-10, both iterated (exact law) and direct (equation (SE40) below; Supplementary Fig. 27a).

For a power law, $F = -C/(d - d_s)^\beta$ ($\beta = 2$ for the van der Waals attraction of a sphere, $\beta = 1$ for a cone, $\beta = 3$ for two planes), the weights $w_d$ form a Gamma distribution, and

$$\bar{s}_\beta(\eta) = \frac{1}{\Gamma(\beta)} \int_0^\infty s(\eta\theta)\, \theta^{\beta-1} e^{-\theta}\, \mathrm{d}\theta\,, \qquad \eta = \frac{A}{d - d_s}, \tag{SE35}$$

with $\bar{s}_\beta \approx \beta\eta - \beta(\beta + 1)\eta^2/4$ for small $\eta$ and $\bar{s}_\beta \approx 3/2 - 3/[8(\beta - 1)\eta]$ for large $\eta$ ($\beta > 1$). The spectrum of a power law is broad, so it is less sensitive than one exponential with the same local decay length $(d - d_s)/\beta$, by up to 0.30 ($\beta = 1$), 0.17 ($\beta = 2$) and 0.12 ($\beta = 3$). Reconstructions agree with equation (SE35) to 0.025, 0.009 and 0.004 (Supplementary Fig. 27b).

For a sum of force laws, the force errors of the individual laws add up, each with its own exponent. A Morse force, written as in Supplementary Note 8 but without the background, $F(d) = 2\kappa E_0\{e^{-2\kappa(d-r_\mathrm{m})} - e^{-\kappa(d-r_\mathrm{m})}\}$, has a repulsive line at $p = 2\kappa$ and an attractive one at $p = \kappa$, so that

$$\Delta F(d) = 2\kappa E_0\, \varepsilon \left[ s(2\kappa A)\, e^{-2\kappa(d-r_\mathrm{m})} - s(\kappa A)\, e^{-\kappa(d-r_\mathrm{m})} \right]. \tag{SE36}$$

At the force minimum, $F_\mathrm{min} = -\kappa E_0/2$, the gradient vanishes, so the shift of its position does not contribute to first order, and

$$\frac{\Delta F_\mathrm{min}}{F_\mathrm{min}} = [2s(\kappa A) - s(2\kappa A)]\varepsilon. \tag{SE37}$$

For $\kappa A = 1$ the bracket is 0.386, much smaller than $s$ of either component (0.760 and 1.134): the larger change of the repulsion partly cancels the change of the attraction. The bracket vanishes for small $\kappa A$ and tends to 3/2 for large $\kappa A$. Reconstructions give 0.384, and $\Delta F/\varepsilon$ agrees with equation (SE36) to 0.2 pN out of 1,554 pN (Supplementary Fig. 27c).

## 15.8 Direct methods and the iteration

Which reconstructions follow equations (SE27)-(SE30)? The matrix method[SR3,SR6] discretizes equation (SE1) itself (Supplementary Note 2.3) and follows them without iteration. The self-consistent iteration converges to the solution of its forward model, which contains equation (SE1) as its first-order limit (Supplementary Note 3), so the iterated force follows them as well. The Sader-Jarvis formula[SR4] (SE3) is an approximate inverse with its own law. It is the sum of three terms proportional to $A^0$, $A^{1/2}$ and $A^{3/2}$, $F_\mathrm{SJ} = F_{\mathrm{SJ},0} + F_{\mathrm{SJ},1/2} + F_{\mathrm{SJ},3/2}$, with $F_{\mathrm{SJ},0} = 2k \int_d^\infty \Omega\, \mathrm{d}\xi$ and

$$F_{\mathrm{SJ},1/2} = \frac{kA^{1/2}}{4\sqrt{\pi}} \int_d^\infty \frac{\Omega(\xi)}{\sqrt{\xi - d}}\, \mathrm{d}\xi\,, \qquad F_{\mathrm{SJ},3/2} = -\sqrt{2}\, kA^{3/2} \int_d^\infty \frac{\Omega'(\xi)}{\sqrt{\xi - d}}\, \mathrm{d}\xi\,. \tag{SE38}$$

Changing the amplitude changes only the prefactors, so the amplitude law of the direct force is exact and follows from the measured $\Omega$ alone:

$$\begin{gathered} F_\mathrm{SJ}(A(1 + \varepsilon)) = F_{\mathrm{SJ},0} + (1 + \varepsilon)^{1/2} F_{\mathrm{SJ},1/2} + (1 + \varepsilon)^{3/2} F_{\mathrm{SJ},3/2}, \\ s_\mathrm{SJ}(d) = \frac{F_{\mathrm{SJ},1/2}/2 + 3F_{\mathrm{SJ},3/2}/2}{F_\mathrm{SJ}}. \end{gathered} \tag{SE39}$$

For one exponential, the formula replaces the exact inversion factor (SE26) by $\Phi_\mathrm{SJ}(x) = 2(1 + x^{1/2}/8 + \sqrt{\pi/2}\, x^{3/2})$, which is exact in both limits but not in between. Its exponent,

$$s_\mathrm{SJ}(x) = \frac{\mathrm{d} \ln \Phi_\mathrm{SJ}}{\mathrm{d} \ln x} = \frac{x^{1/2}/16 + \frac{3}{2}\sqrt{\pi/2}\, x^{3/2}}{1 + x^{1/2}/8 + \sqrt{\pi/2}\, x^{3/2}}, \tag{SE40}$$

differs from $s(x)$ by −0.026 to +0.057, most where $A \approx \lambda$ (at $x = 0.8$: 0.698 against 0.644; Supplementary Fig. 27a). The hybrid method adds a term that does not depend on $A$ (equation (SE7)) and has practically the same exponent as Sader-Jarvis.

Iteration does not remove an amplitude error, but it changes the law the error follows. The loop starts from the direct force (iteration 0, exponent $s_{\mathrm{SJ}}$) and converges to the exact law: for exponential forces with $A/\lambda$ = 0.5, 1 and 3 the exponent reaches $s(x)$ within one or two iterations (Supplementary Fig. 27e). The closure residual cannot reveal the error, because for every assumed amplitude the loop finds a force that reproduces the data equally well (Supplementary Note 15.11).

### 15.9 Same point of the curve or same tip height

Equations (SE27)-(SE30) compare the two forces at the same point of the curve. The piezo, however, sets the rest position of the tip, $z$, so assuming the amplitude $A(1 + \varepsilon)$ also places the closest approach of every point $\Delta A$ closer to the surface. This uniform shift leaves all relative distances unchanged. If forces are compared at the same absolute tip height, it adds $\Delta A\, F'$:

$$\Delta F|_d = \varepsilon \left[ s\left(-A\frac{\partial}{\partial d}\right) + A\frac{\partial}{\partial d} \right] F, \qquad \text{one exponential: } \frac{\Delta F|_d}{F} = [s(x) - x]\varepsilon. \tag{SE41}$$

For $A \ll \lambda$ the two contributions cancel, $x - s(x) \approx x^2/4$: the amplitude error is then a pure shift of the curve and invisible at fixed height. For $A \gg \lambda$ the shift dominates (Supplementary Fig. 27f). Quantities read from one curve, such as the depth of a minimum, follow equation (SE30); comparisons at absolute tip heights, which need an independent height reference, follow equation (SE41).

### 15.10 Uncertainty budget

For an amplitude calibrated with the relative standard uncertainty $u_A$, equation (SE30) gives the relative uncertainty $|\bar{s}|\, u_A$ of the force. It adds in quadrature to the statistical uncertainty $u_{\mathrm{noise}}$ from the noise replicas (Supplementary Note 13):

$$u_F(d) = [u_{\mathrm{noise}}^2(d) + (\bar{s}(d)\, F(d)\, u_A)^2]^{1/2}. \tag{SE42}$$

The calibration dominates once $u_A > u_{\mathrm{noise}}/|\bar{s}F|$.

### 15.11 Worked example: CO-terminated tip on Au(111)

We reconstructed each part of the CO-tip ramp of Supplementary Note 14.4 with nine amplitudes, $A$ = (0.80, 0.85, …, 1.20) $A_0$, otherwise exactly as in Supplementary Note 14.4; with $A_0$ the published reconstructions are reproduced exactly (Supplementary Fig. 28).

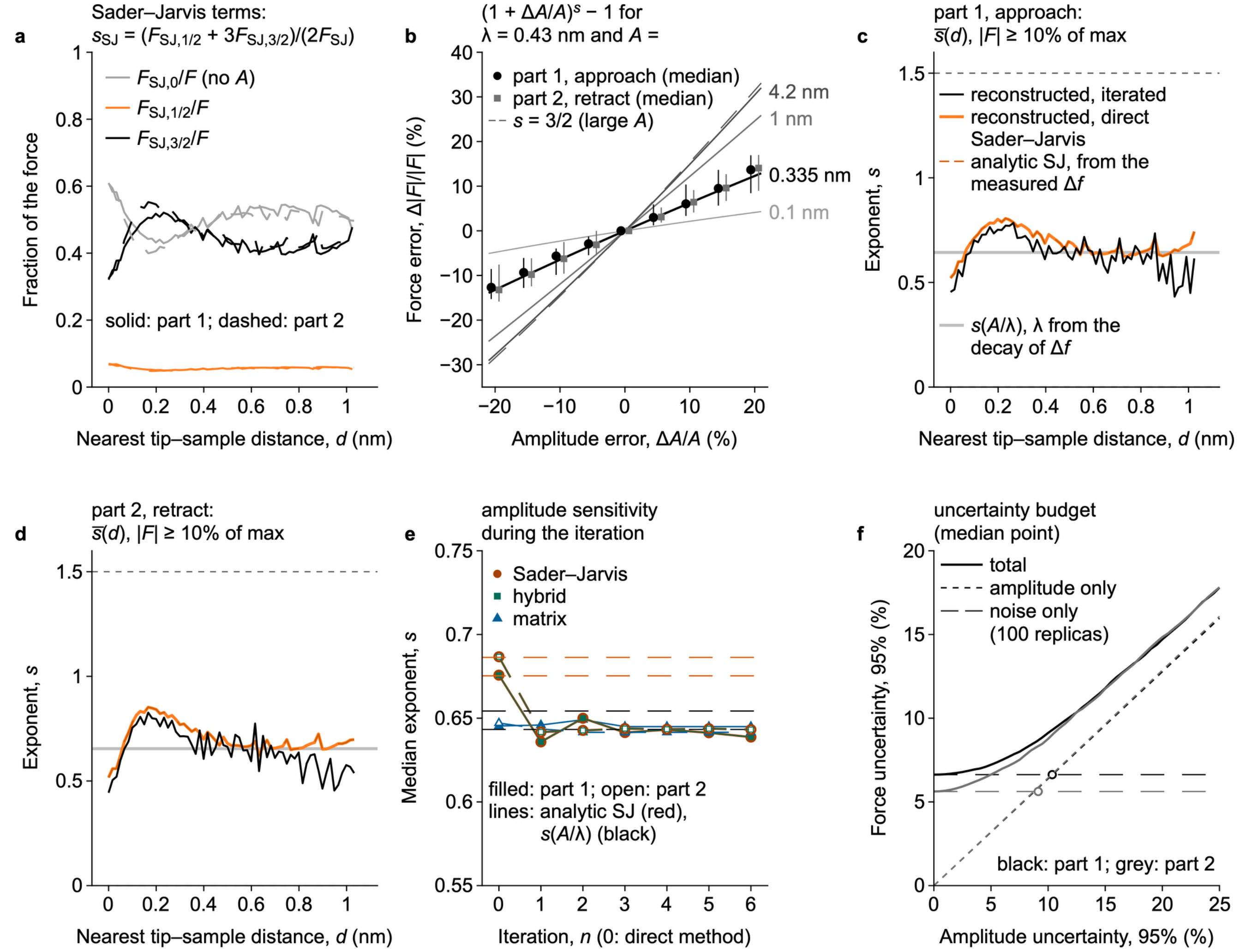

**Supplementary Fig. 28 | The amplitude error of the CO-tip curves of Supplementary Notes 14.4-14.7.** Each part was reconstructed with $A$ = (0.80, 0.85, …, 1.20) $A_0$, otherwise as in Supplementary Note 14.4 (app defaults). **a**, The three terms of the Sader-Jarvis force as fractions of the force: $F_{\mathrm{SJ},0}/F$ (independent of $A$), $F_{\mathrm{SJ},1/2}/F$ and $F_{\mathrm{SJ},3/2}/F$ (equation (SE38); solid, part 1; dashed, part 2); the exponent of the direct force is $s_{\mathrm{SJ}} = (F_{\mathrm{SJ},1/2} + 3F_{\mathrm{SJ},3/2})/(2F_{\mathrm{SJ}})$ (equation (SE39)). **b**, Change of $|F|$ versus the amplitude error: markers, median over the points with $|F| \geq 10\%$ of its maximum (bars, 10th to 90th percentile) for part 1 (circles) and part 2 (squares); lines, $(1 + \Delta A/A)^s - 1$ with $s = s(A/\lambda)$ for $\lambda$ = 0.43 nm and $A$ = 0.1, 0.335, 1 and 4.2 nm; dashed, $s = 3/2$. **c,d**, Exponent along part 1 (**c**) and part 2 (**d**): iterated (black) and direct Sader-Jarvis (light orange) reconstructions, equation (SE39) applied to the measured $\Delta f$ (orange, dashed) and $s(A/\lambda)$ with $\lambda$ from the decay of $\Delta f$ (grey). **e**, Median exponent after each iteration (0: direct method) for the three techniques (filled, part 1; open, part 2); dashed lines, equation (SE39) (red) and $s(A/\lambda)$ (black). **f**, Uncertainty budget at the median point: 95% uncertainty of the force (solid) and its amplitude part (short dashes) versus the 95% uncertainty of the amplitude, and the noise part from 100 noise replicas (long dashes); black, part 1; grey, part 2; circles, where the amplitude and noise parts are equal. The distance axes of **a**, **c** and **d** show the nearest tip-sample distance of Supplementary Figs. 23 and 24.

Equation (SE28) predicts the result without any reconstruction. Over $d$ = 0.23-1.03 nm the measured $\Delta f$ decays with $\lambda$ = 419 pm (approach) and 432 pm (retract); with $A_0/\lambda$ = 0.80 and 0.82, $s$ = 0.643 and 0.654.

The reconstructions confirm it. Over the points with $|F| \geq 10\%$ of its maximum, the slope of $\ln|F|$ against $\ln A$ has the median 0.639 (approach) and 0.643 (retract) for the iterated Sader-Jarvis force. Along the curve the exponent varies from about 0.45 at the closest approach to about 0.8 near $d$ = 0.23 nm, as the local decay length of the force changes (Supplementary Fig. 28c,d). A 10% amplitude error therefore changes the force by about 6%: lowering $A$ by 10% weakens the force by 5.7% (approach) and 6.3% (retract), and raising it by 10% strengthens it by 6.0% and 6.4% (medians; Supplementary Fig. 28b). Near $d$ = 0.23 nm and at the force minimum of the retract the change reaches about 9%, that is, 17-23 pN at $d$ = 0.23 nm.

The direct Sader-Jarvis forces have $s_{\mathrm{SJ}}$ = 0.676 and 0.687, and equation (SE39) applied to the measured $\Delta f$ gives 0.675 and 0.686 without any reconstruction. One iteration brings the exponent to the exact law, where the direct matrix method starts (0.645 and 0.647; Supplementary Fig. 28e). The three Sader-Jarvis terms make up 51%, 6% and 43% of the force (approach; Supplementary Fig. 28a).

The fit to the data cannot reveal the error: over $A$ = (0.8-1.2) $A_0$ the closure residual of the iterated Sader-Jarvis force stays between $0.957\sigma$ and $0.976\sigma$ (approach) and between $1.063\sigma$ and $1.083\sigma$ (retract). The correction made by the iteration (3-4 pN r.m.s.) and the agreement of the three techniques (at most 1.3 pN r.m.s.) do not depend on the amplitude either. The closest approach of every point moves by $-\Delta A$, $\mp 33.5$ and $\mp 35.3$ pm for ±10%; at a fixed absolute height the force error would be $(s - A/\lambda)\varepsilon \approx -0.17\,\varepsilon$ to $-0.20\,\varepsilon$ (equation (SE41)).

Compared with the noise, the median half-width of the pointwise 95% interval in the strong part of the curve is 6.2 and 5.8 pN, 6.6% and 5.6% of $|F|$. An amplitude error of 10.4% (approach) or 9.1% (retract) changes the force by as much. For the noise, not the calibration, to set the uncertainty of the force, the amplitude must therefore be known to better than about ±10% (95% interval; Supplementary Fig. 28f).

## 15.12 How to use the result

For a measured curve and a known calibration uncertainty:

1. Estimate the decay length $\lambda$ of $\Delta f$ where the force matters, set $x = A/\lambda$ and read $s(x)$ from equation (SE28) or Supplementary Table 7.
2. The relative force error is $s$ times the relative amplitude error. For errors above about 10%, use $R(x, \varepsilon)$, equation (SE27), or Supplementary Table 7.
3. For long-range power laws use equation (SE35); for forces with a minimum, equations (SE36) and (SE37) or the sum over the components.
4. Without a force model, reconstruct the curve with two amplitudes $A(1 \pm \delta)$ and take $\bar{s} = \ln(F_+/F_-)/\ln[(1 + \delta)/(1 - \delta)]$ point by point; for the direct Sader-Jarvis force, equation (SE39) gives $s_{\mathrm{SJ}}$ from the measured $\Delta f$ alone.
5. Combine the result with the noise using equation (SE42), and decide whether forces are compared at the same point of the curve, equation (SE30), or at the same tip height, equation (SE41).

For example, $A$ = 0.4 nm and $\lambda$ = 0.42 nm give $x$ = 0.95 and $s$ = 0.73: an amplitude calibrated 10% too high or too low makes the force 7.3% too strong or too weak (+7.5% and −7.2% with $R$).

# Supplementary Note 16. Force laws with kinks and inflection points, at every amplitude

Force laws with kinks, points where the force gradient jumps, are the hardest case for the inversion: the direct formulas spread the jump over the oscillation, and the inflection-point test (Supplementary Note 11) calls most of these reconstructions possibly ill-posed. Supplementary Note 8 treats a force step and a V-shaped kink at a single amplitude (Supplementary Fig. 16). A previous study[SR5] introduced four force fields with kinks, together with a smooth Lennard-Jones force as reference, and computed their frequency shifts over nearly three orders of magnitude of amplitude. This Note reconstructs every one of these curves with the software of this work.

## 16.1 Force laws and parameters

The force laws are given here in the form, and with the parameters, that reproduce the stored frequency shifts; $d$ is the tip-sample distance. The Hertz-offset force combines the van der Waals attraction of a sphere with a contact force in Maugis’ approximation of the Derjaguin-Muller-Toporov model (DMT-M):

$$
\begin{gathered}
F(d) = -\frac{A_{\mathrm{H}} R_{\mathrm{t}}}{6d^2} \quad \text{for } d \ge a_0, \\
F(d) = \frac{4}{3} E^* \sqrt{R_{\mathrm{t}}}\,(a_0 - d)^{3/2} - \frac{A_{\mathrm{H}} R_{\mathrm{t}}}{6a_0^2} \quad \text{for } d < a_0,
\end{gathered}
\tag{SE43}
$$

with the Hamaker constant $A_{\mathrm{H}}$ = 0.2 aJ, the tip radius $R_{\mathrm{t}}$ = 10 nm, the contact distance $a_0$ = 0.3 nm and the combined modulus $1/E^* = (1 - \nu_{\mathrm{t}}^2)/E_{\mathrm{t}} + (1 - \nu_{\mathrm{s}}^2)/E_{\mathrm{s}}$, with $E_{\mathrm{t}}$ = 130 GPa, $E_{\mathrm{s}}$ = 1 GPa and $\nu_{\mathrm{t}} = \nu_{\mathrm{s}}$ = 0.3, that is $E^*$ = 1.09 GPa. The ramp and the two triangles are piecewise linear:

$$
\begin{gathered}
F(d) = B\,(d - d_{\max}) \quad \text{for } d \le d_{\max}, \\
F(d) = 0 \quad \text{for } d > d_{\max},
\end{gathered}
\tag{SE44}
$$

$$
\begin{gathered}
F(d) = -Bd \;\; (d \le d_{\max}/2), \\
F(d) = B\,(d - d_{\max}) \;\; (d_{\max}/2 < d \le d_{\max}), \\
F(d) = 0 \;\; (d > d_{\max}),
\end{gathered}
\tag{SE45}
$$

$$
\begin{gathered}
F(d) = 0 \;\; (d \le d_{\max}/2), \\
F(d) = -B\,(d - d_{\max}/2) \;\; (d_{\max}/2 < d \le 3d_{\max}/4), \\
F(d) = B\,(d - d_{\max}) \;\; (3d_{\max}/4 < d \le d_{\max}), \\
F(d) = 0 \;\; (d > d_{\max}),
\end{gathered}
\tag{SE46}
$$

with $d_{\max}$ = 1 nm and $B$ = 1 nN $\mathrm{nm}^{-1}$. They have kinks at $d_{\max}$ (ramp), at $d_{\max}/2$ and $d_{\max}$ (triangle with two inflection points) and at $d_{\max}/2$, $3d_{\max}/4$ and $d_{\max}$ (triangle with three inflection points). The Lennard-Jones force is

$$
F(d) = \frac{12E_0}{r_{\mathrm{m}}} \left[ \left( \frac{r_{\mathrm{m}}}{d} \right)^{13} - \left( \frac{r_{\mathrm{m}}}{d} \right)^{7} \right],
\tag{SE47}
$$

with the well depth $E_0$ = 4.188 eV and $r_{\mathrm{m}}$ = 0.3007 nm, the distance of the energy minimum; the force minimum is −6.00 nN at $d = (13/7)^{1/6} r_{\mathrm{m}}$ = 0.333 nm.

Three points differ from what is printed in ref.[SR5], and the values given here are the correct ones for these data. The stored frequency shifts fix only $f_0/k$ = 11.0 Hz m $\mathrm{N}^{-1}$; with the stated $f_0$ = 22 kHz the stiffness is therefore $k$ = 2,000 N $\mathrm{m}^{-1}$, not 1,800 N $\mathrm{m}^{-1}$ (equivalently, 1,800 N $\mathrm{m}^{-1}$ with $f_0$ = 19.8 kHz; the reconstructed forces are the same). The Lennard-Jones well is 4.188 eV deep, 6.25 times the printed 670 meV, at the printed distance of 3.0 Å; with a depth of 670 meV no $r_{\mathrm{m}}$ reproduces the data. As printed, the contact branch of the Hertz-offset law has the adhesion term $-A_{\mathrm{H}} R_{\mathrm{t}}/6d^2$, and the branches of the two triangle laws do not join at $d_{\mathrm{max}}/2$ and $3d_{\mathrm{max}}/4$; the data follow the continuous forms (SE43), (SE45) and (SE46), with the constant adhesion term $-A_{\mathrm{H}}R_{\mathrm{t}}/6a_0^2$.

## 16.2 The frequency shifts

The frequency shifts were computed with first-order theory, equation (SE1), at $f_0$ = 22 kHz and $k$ = 2,000 N $m^{-1}$, for $A$ = 10, 20, 30, 50, 100, 200, 300 and 500 pm and 1, 2, 3 and 5 nm (Lennard-Jones up to 500 pm), each curve on 1,024 points. The stored distance is the rest position $z$ of the cantilever; the closest approach of each point is $d = z - A_i$ with its own amplitude $A_i$, because the generator of the data lets the amplitude depart from its set value where the force is strong. Each curve was used from its far end down to the first point where $A_i$ departs from the median amplitude by more than $0.02A$ or $|\Delta f|$ exceeds $0.05f_0$. This removes points only at the Lennard-Jones wall: those curves keep 807-987 points and start at $d$ = 0.24-0.31 nm. The grid steps are 6.8-11.7 pm (Hertz-offset), 2.0-6.8 pm (ramp and triangles) and 1.4-2.4 pm (Lennard-Jones). The stored frequency shifts carry a constant offset of the generator, +0.019 Hz (Hertz-offset: +0.034 Hz), which was estimated against equation (SE1) on the 50 farthest points of each curve and subtracted. The analytic forces then reproduce the data to an r.m.s. misfit of $3.2 \times 10^{-5}$ to 0.0081 Hz (ramp and triangles), 0.016 to 0.04 Hz (Hertz-offset) and 0.33 to 0.68 Hz (Lennard-Jones), while the largest $|\Delta f|$ of a curve is 0.042-5.5 Hz (ramp and triangles), 48-123 Hz (Hertz-offset) and 407-441 Hz (Lennard-Jones).

## 16.3 Reconstruction settings

Every curve was reconstructed with the function ncafm_iterative_force, with $f_0$, $k$ and $A$ as above and the three techniques of Supplementary Note 2, each used directly and iterated with its own method as described in Supplementary Note 4 (Supplementary Fig. 4). The loop was closed with the first-order forward model of the software, equation (SE9) with $N_q$ = 600 nodes, because the data follow first-order theory; the virtual FM-AFM adds the static deflection of the cantilever (6 pm at the Hertz contact) and would converge to a slightly different force (Supplementary Note 4.7). The quality factor, 14,382 (the sensor of ref.[SR5]), enters neither this model nor the inversions. The tail beyond the data was exponential, and a power law with $\beta$ = 2 for the van der Waals tail of the Hertz-offset force. All other settings were the defaults of Supplementary Table 1: at most 20 iterations, Anderson memory 5, step length 1, halved after a rejected trial, the tolerance $\max(10^{-5}\,\mathrm{rms}\,\Delta f,\ 0.1\sigma)$, the automatic grid of the matrix method (step of at most 1 pm) and the automatic de-noising, which left 47 of the 56 curves unchanged and smoothed 9 (adaptive Savitzky-Golay; Hertz-offset at $A$ = 500 pm-3 nm, triangle with three inflection points at $A$ = 500 pm-5 nm). The inflection-point test (Supplementary Note 11) was applied to every iterated Sader-Jarvis force with its default smoothing.

## 16.4 Errors

The force error, $F - F_{\mathrm{true}}$, was evaluated on the grid points of a window that every amplitude of a field covers and that contains its force minimum: $d$ = 0-3 nm (Hertz-offset), 0-1.8 nm (ramp and triangles) and 0.325-1.5 nm (Lennard-Jones). The r.m.s. error is taken over these points and the largest error is the largest $|F - F_{\mathrm{true}}|$ among them. The error of the force minimum is the smallest force on these points minus the smallest true force on the same points; it is not defined for the ramp, which has no minimum.

## 16.5 Results

Used directly, Sader-Jarvis and hybrid make their largest errors where the amplitude is comparable to the width of the force features, 30-300 pm: they round the kinks and add bumps and spikes next to them and at the contact (Supplementary Fig. 29a,d,g,j,m). Their r.m.s. error reaches 115 pN for the Hertz-offset force ($A$ = 100 pm), 36 pN for the ramp, 51 and 41 pN for the two triangles ($A$ = 300 pm) and 68 pN for the Lennard-Jones force ($A$ = 30 pm), and single points are off by up to 720, 96, 182, 121 and 412 pN. Iterated, the three techniques return nearly the same force at every amplitude, with r.m.s. errors of 0.9-1.2 pN (ramp), 0.5-1.6 and 0.2-1.3 pN (triangles), 1.7-5.1 pN (Lennard-Jones) and 10-31 pN (Hertz-offset; Supplementary Fig. 29b,e,h,k,n, Supplementary Table 8). The matrix method used directly is already close (0.3-29 pN) and ends at the same level when iterated. This level is set by how precisely the stored frequency shifts follow their own force law (Supplementary Note 16.2), not by the inversion. For the Hertz-offset force it rises at the largest amplitudes, because the force per hertz of frequency shift grows as $A^{3/2}$; at $A$ = 2 and 3 nm the direct and iterated forces have the same error (19-31 pN r.m.s.).

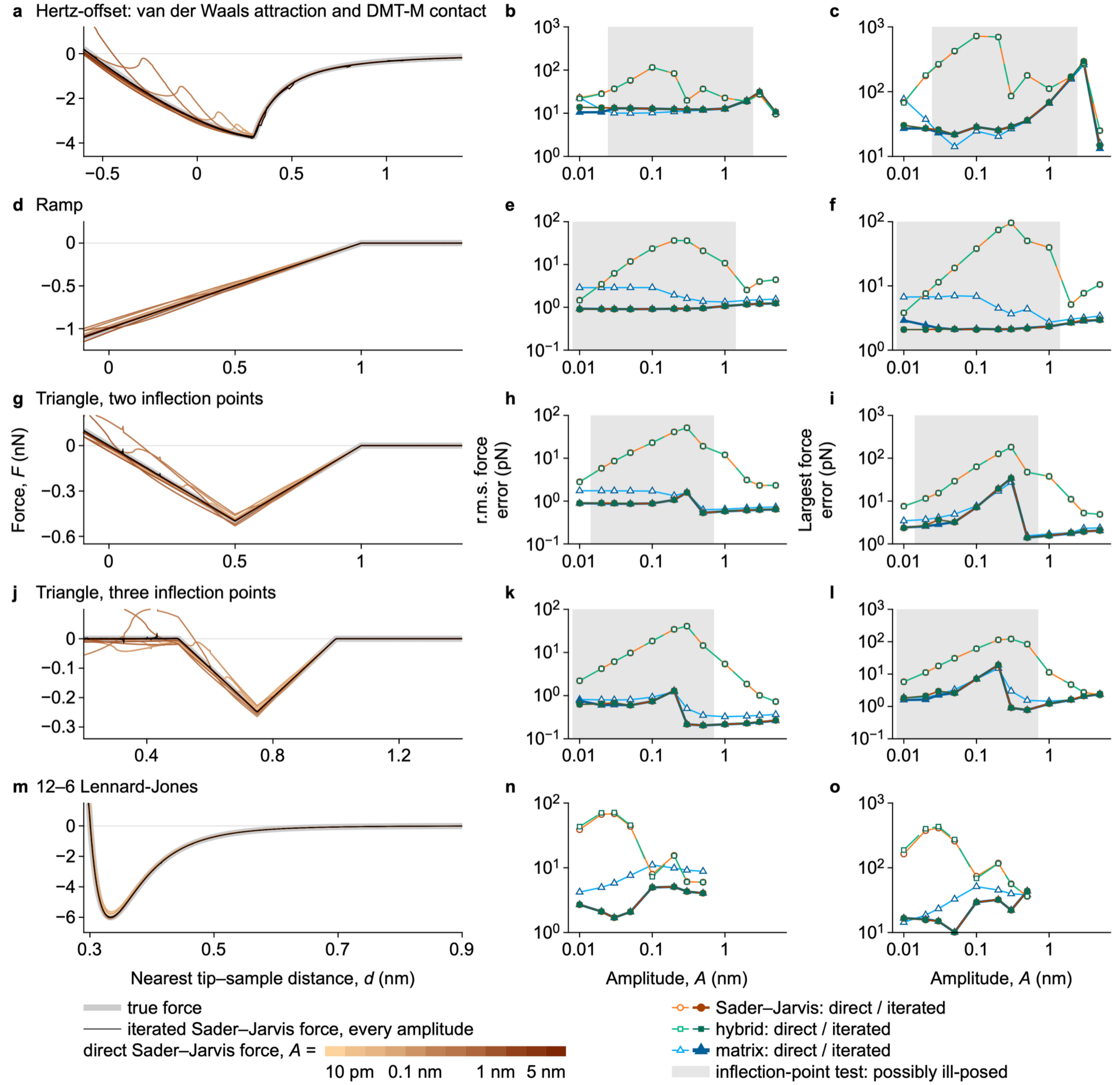

**Supplementary Fig. 29 | Force laws with kinks and inflection points, reconstructed at every amplitude.** The five theoretical force fields[SR5], one per row: Hertz-offset (van der Waals attraction and DMT-M contact), ramp, triangle with two and with three inflection points, and 12-6 Lennard-Jones, equations (SE43)-(SE47); frequency shifts from first-order theory at 12 amplitudes from 10 pm to 5 nm (Lennard-Jones: 8, from 10 to 500 pm), $f_0$ = 22 kHz, $k$ = 2,000 N $m^{-1}$ (parameters in Supplementary Notes 16.1-16.3). **a,d,g,j,m**, True force (grey band), direct Sader-Jarvis force at every amplitude (light to dark, 10 pm to 5 nm) and iterated Sader-Jarvis force at every amplitude (thin black; the iterated hybrid and matrix forces coincide with it). **b,e,h,k,n**, r.m.s. and **c,f,i,l,o**, largest force error against the amplitude, on the window $d$ = 0-3 nm (Hertz-offset), 0-1.8 nm (ramp, triangles) and 0.325-1.5 nm (Lennard-Jones), for the three techniques used directly (open symbols) and iterated (filled symbols). Grey bands: amplitudes for which the inflection-point test (Supplementary Note 11) calls the iterated Sader-Jarvis reconstruction possibly ill-posed. The loop was closed with the first-order forward model, which generated the data.

**Supplementary Table 8 | Force fields[SR5]: force errors (pN) on the windows of Supplementary Note 16.4.** r.m.s. errors: range over the amplitudes, Sader-Jarvis / hybrid / matrix. Largest error and error of the force minimum, $F_{\mathrm{min}} - F_{\mathrm{min,true}}$: Sader-Jarvis, direct → iterated, at the amplitude (in brackets) where the direct error is largest. Last column: amplitudes for which the inflection-point test calls the reconstruction possibly ill-posed.

| Force field | Amplitudes | r.m.s., direct | r.m.s., iterated | Largest error, SJ | Error of $F_{\mathrm{min}}$, SJ | Possibly ill-posed |
| --- | --- | --- | --- | --- | --- | --- |
| Hertz-offset | 10 pm-5 nm | 9.5-115 / 9.5-116 / 10-29 | 11-31 / 11-31 / 10-31 | 720 → 28 (100 pm) | 96 → −13 (50 pm) | 30 pm-2 nm |
| Ramp | 10 pm-5 nm | 1.5-36 / 1.5-36 / 1.3-2.9 | 0.9-1.2 / 0.9-1.2 / 0.9-1.2 | 96 → 2.1 (300 pm) | - (no minimum) | 10 pm-1 nm |
| Triangle, two inflection points | 10 pm-5 nm | 2.3-51 / 2.3-51 / 0.6-1.8 | 0.5-1.6 / 0.5-1.6 / 0.5-1.6 | 182 → 34 (300 pm) | 45 → 0.8 (200 pm) | 20-500 pm |
| Triangle, three inflection points | 10 pm-5 nm | 0.7-41 / 0.7-41 / 0.3-1.2 | 0.2-1.3 / 0.2-1.3 / 0.2-1.3 | 121 → 0.9 (300 pm) | 23 → 0.7 (100 pm) | 10-500 pm |
| 12-6 Lennard-Jones | 10-500 pm | 6.0-68 / 6.0-71 / 4.2-11 | 1.7-5.1 / 1.7-5.1 / 1.7-5.1 | 412 → 15 (30 pm) | 363 → −12 (30 pm) | none |

The inflection-point test calls most of these reconstructions possibly ill-posed: the ramp for $A$ = 10 pm-1 nm, the triangles for 20-500 pm and 10-500 pm and the Hertz-offset force for 30 pm-2 nm (grey bands in Supplementary Fig. 29); the Lennard-Jones force is well-posed at every amplitude. For these noise-free data the iterated forces remain accurate inside the flagged ranges: their r.m.s. error there is at most 1.6 pN for the ramp and the triangles, although single points next to a kink are off by up to 34 pN (triangle with two inflection points, $A$ = 300 pm). At the smallest amplitudes the kinked forces converge slowly: the Sader-Jarvis loop reached its limit of 20 iterations for $A \leq 50$ pm (ramp and triangles) and $A \leq 300$ pm (Hertz-offset), with its error already at the level above. In these force fields the iterated error at the flagged amplitudes is comparable to that at the other amplitudes (Supplementary Table 8), so ill-posedness does not limit the reconstruction; the inflection-point test is reported as a diagnostic.

# Supplementary References

SR1 Giessibl, F. J. Forces and frequency shifts in atomic-resolution dynamic-force microscopy. *Phys. Rev. B* **56**, 16010-16015 (1997).

SR2 Albrecht, T. R., Grütter, P., Horne, D. & Rugar, D. Frequency modulation detection using high-*Q* cantilevers for enhanced force microscope sensitivity. *J. Appl. Phys.* **69**, 668-673 (1991).

SR3 Giessibl, F. J. A direct method to calculate tip-sample forces from frequency shifts in frequency-modulation atomic force microscopy. *Appl. Phys. Lett.* **78**, 123-125 (2001).

SR4 Sader, J. E. & Jarvis, S. P. Accurate formulas for interaction force and energy in frequency modulation force spectroscopy. *Appl. Phys. Lett.* **84**, 1801-1803 (2004).

SR5 Dagdeviren, O. E. Confronting interatomic force measurements. *Rev. Sci. Instrum.* **92**, 063703 (2021).

SR6 Welker, J., Illek, E. & Giessibl, F. J. Analysis of force-deconvolution methods in frequency-modulation atomic force microscopy. *Beilstein J. Nanotechnol.* **3**, 238-248 (2012).

SR7 Stetter, H. J. The defect correction principle and discretization methods. *Numer. Math.* **29**, 425-443 (1978).

SR8 Anderson, D. G. Iterative procedures for nonlinear integral equations. *J. ACM* **12**, 547-560 (1965).

SR9 Walker, H. F. & Ni, P. Anderson acceleration for fixed-point iterations. *SIAM J. Numer. Anal.* **49**, 1715-1735 (2011).

SR10 Savitzky, A. & Golay, M. J. E. Smoothing and differentiation of data by simplified least squares procedures. *Anal. Chem.* **36**, 1627-1639 (1964).

SR11 Katkovnik, V. A new method for varying adaptive bandwidth selection. *IEEE Trans. Signal Process.* **47**, 2567-2571 (1999).

SR12 Gotsmann, B., Anczykowski, B., Seidel, C. & Fuchs, H. Determination of tip-sample interaction forces from measured dynamic force spectroscopy curves. *Appl. Surf. Sci.* **140**, 314-319 (1999).

SR13 Laflamme, S., Guner, B. & Dagdeviren, O. E. Standardizing force reconstruction in dynamic atomic force microscopy. *J. Phys. Chem. Lett.* **16**, 12661-12667 (2025).

SR14 Derjaguin, B. V., Muller, V. M. & Toporov, Y. P. Effect of contact deformations on the adhesion of particles. *J. Colloid Interface Sci.* **53**, 314-326 (1975).

SR15 Hölscher, H. & Schwarz, U. D. Theory of amplitude modulation atomic force microscopy with and without Q-Control. *Int. J. Non-Linear Mech.* **42**, 608-625 (2007).

SR16 Sader, J. E., Hughes, B. D., Huber, F. & Giessibl, F. J. Interatomic force laws that evade dynamic measurement. *Nat. Nanotechnol.* **13**, 1088-1091 (2018).

SR17 Huber, F. & Giessibl, F. J. Experimental use of the inflection point test for force deconvolution in frequency-modulation atomic force microscopy to turn an ill-posed situation into a well-posed one by proper choice of amplitude. *J. Appl. Phys.* **127**, 184301 (2020).

SR18 Sader, J. E. The automation of robust interatomic-force measurements. *Rev. Sci. Instrum.* **91**, 103702 (2020).

SR19 de Boor, C. *A Practical Guide to Splines* (Springer, 1978).

SR20 Dagdeviren, O. E., Zhou, C., Altman, E. I. & Schwarz, U. D. Quantifying tip-sample interactions in vacuum using cantilever-based sensors: an analysis. *Phys. Rev. Appl.* **9**, 044040 (2018).

SR21 Sweetman, A. & Stannard, A. Uncertainties in forces extracted from non-contact atomic force microscopy measurements by fitting of long-range background forces. *Beilstein J. Nanotechnol.* **5**, 386-393 (2014).

SR22 Rahe, P., Heile, D., Olbrich, R. & Reichling, M. Quantitative dynamic force microscopy with inclined tip oscillation. *Beilstein J. Nanotechnol.* **13**, 610-619 (2022).

SR23 Olver, F. W. J., Lozier, D. W., Boisvert, R. F. & Clark, C. W. (eds) *NIST Handbook of Mathematical Functions* (Cambridge Univ. Press, 2010).

SR24 Ternes, M., Lutz, C. P., Hirjibehedin, C. F., Giessibl, F. J. & Heinrich, A. J. The force needed to move an atom on a surface. *Science* **319**, 1066-1069 (2008).

SR25 Welker, J. & Giessibl, F. J. Revealing the angular symmetry of chemical bonds by atomic force microscopy. *Science* **336**, 444-449 (2012).

SR26 Kawai, S. et al. Van der Waals interactions and the limits of isolated atom models at interfaces. *Nat. Commun.* **7**, 11559 (2016).

SR27 Fukuma, T., Ueda, Y., Yoshioka, S. & Asakawa, H. Atomic-scale distribution of water molecules at the mica-water interface visualized by three-dimensional scanning force microscopy. *Phys. Rev. Lett.* **104**, 016101 (2010).

SR28 Dagdeviren, O. E., Acikgoz, O., Grütter, P. & Baykara, M. Z. Direct imaging, three-dimensional interaction spectroscopy, and friction anisotropy of atomic-scale ripples on $MoS_2$. *npj 2D Mater. Appl.* **4**, 30 (2020).

# Benchmark outputs and software documentation

## Self-consistent measurement of nanoscale interaction forces

Omur E. Dagdeviren[1,*], Nuray Basaran[1], and Bugrahan Guner[2,3,*]

[1]Department of Mechanical Engineering, École de technologie supérieure, University of Quebec, Montreal, Quebec H3C 1K3, Canada. [2]Department of Mechanical Engineering, Yale University, New Haven, Connecticut 06520, USA. [3]Department of Mechanical Engineering, Bilkent University, 06800 Ankara, Turkey.

*Corresponding authors’ e-mail: omur.dagdeviren@etsmtl.ca, bugrahanguner@bilkent.edu.tr

This document accompanies the article “Self-consistent measurement of nanoscale interaction forces” and its Supplementary Information. It collects the material that is too repetitive or too detailed for the Supplementary Information, and it is prepared for deposit in a permanent public repository so that it can be cited with its own DOI. The theoretical derivations and the validation of the method remain in the Supplementary Information.

Section R1 says where the effect of the noise level and of the smoothing is documented. Section R2 examines six diagnostics and options of the software in detail. Section R3 draws every measured frequency-shift curve of the benchmark of main-text Fig. 1, curve by curve, and Section R4 every emulated experiment of Supplementary Note 5.3, experiment by experiment; each figure and its caption cite the publication the curve was digitized from or the experiment was emulated from (the curves of our laboratory: this work). Section R5 documents the software: its implementation, analysis scripts and validation checks, its diagnostics and options, the interface for a forward model of one’s own, and troubleshooting.

Sections, figures, tables and references of this document carry the prefix R, and its pages carry the prefix CR (code repository). Sections, figures and tables of the Supplementary Information keep the word Supplementary, its equations keep the prefix SE, and figures and equations without a prefix are those of the main text. Notation and default settings are those of Supplementary Table 1. The three techniques are the Sader-Jarvis (SJ) formula[R1], a hybrid formulation[R2] and the matrix method[R3], each used directly or iterated with its own method; the references are listed at the end of this document.

# Section R1. Noise Level and Smoothing

The dependence of the total error of the force minimum on the noise level, with and without smoothing, is described in Supplementary Note 5.5 and is not repeated here. This document adds the material behind it. Section R2.2 compares the smoothed target with the raw-data target for emulated experiments with noise (Fig. R1), and Section R2.6 calibrates the intervals of the uncertainty module against the true force (Fig. R4). In Section R4, panel a of every figure shows one noisy realization of the frequency shift at a signal-to-noise ratio of 200, and panel c shows the force error without noise together with the spread (mean ± 2 s.d.) of the iterated forces with noise.

# Section R2. Analysis of Six Diagnostics and Options (a)-(f)

This section analyses six diagnostics and options of the software: (a) the warning for a coarsely sampled force minimum, (b) the estimate of the smoothing bias and the raw-data target, (c) the truncation warning and the power-law tail, (d) the warnings near the stability limit and for strongly nonlinear dynamics, (e) the grid of the matrix method and (f) the uncertainty module. The tests use the emulated experiments listed in Fig. R1, together with the two limit cases of Supplementary Note 5.6: a curve that ends before $\Delta f$ has decayed (the published 0.78 nm range of ref.[R7]; ‘truncated range’ in Fig. R3b) and a curve sampled with 57 pm steps (ref.[R8]; last row of Fig. R1). The numbers of this section refer to these emulations; the experiments emulated from the same publications for the benchmark are drawn in Section R4.

## R2.1 (a) Coarse Sampling of the Force Minimum

Iterating on a refined force grid does not help when the data step is comparable to the decay length of the force. The error of the limit case with 57 pm steps[R8] (Supplementary Note 5.6) is a sampling limit, not a failure of the iteration: the exact force, sampled at the same 57 pm nodes and joined by the same cubic spline, already misses the minimum by −28.4 pN, the position of the minimum by +0.85 pm, the zero-force point by +2.60 pm and the steepest point by −26.3 pm. The iterated results of the three techniques ($\Delta F_{min}$ = −22.8 / −22.8 / −22.8 pN, $\Delta d^*$ = +1.86 / +1.86 / +1.88 pm, $\Delta d_0$ = +2.71 / +2.71 / +2.71 pm and $\Delta d_{ip}$ = −23.9 / −23.9 / −23.9 pm, SJ / hybrid / matrix) are at this floor, and iterating on a force grid refined 2, 4 and 8 times ($\Delta f$ interpolated, SJ) changes the force-minimum error only to −20.0, −19.8, −19.7 pN: 106 frequency shifts cannot determine the shape of a minimum that is narrower than the step. In all other experiments of this section the floor is below 0.014 pN.

The software therefore implements (a) as a diagnostic. The curvature length $l_c = \sqrt{(|F_{min}|/F''(d^*))}$ of the reconstructed force at its minimum is compared with the z step; for a Morse minimum the splined exact force errs by about 0.2 % of $F_{min}$ at $\Delta z = l_c/2$, 1 % at 0.75 $l_c$, 3 % at $l_c$ and 8 % at 1.5 $l_c$. When $\Delta z > l_c/2$ a warning reports how much $F_{min}$ and $d^*$ change when every second point is dropped (the sampling error is typically 10-30 % of that change) and that a finer z step, not a finer iteration grid, is needed. Among the experiments of this section the warning fires only for [R8] ($\Delta z/l_c = 1$; half-grid change −93.3 pN and −40.4 pm, so 10-30 % of it is 9.33-28.0 pN against the actual −28.4 pN); all other experiments have $\Delta z/l_c$ = 0.045-0.24. The diagnostic is computed from the reconstructed force and is the same for the three techniques whenever they converge to the same force.

## R2.2 (b) Smoothing Bias and the Raw-Data Target

With noise, the package de-noises $\Delta f$ with an adaptive Savitzky-Golay filter[R9] and iterates until the model reproduces the smoothed curve. The smoothing distorts curved parts of $\Delta f$, and because the inversion integrates $\Delta f$, this bias is coherent in the force while the noise averages out: at SNR 200 the iterated $F_{min}$ had a median |bias| of 1.20 / 1.19 / 1.20 pN against a median s.d. of 0.72 / 0.72 / 1.15 pN (SJ / hybrid / matrix). The software reports an estimate of this bias (the smoother applied to the noise-free model $\Delta f$ of the result, minus that model, and its force through the Sader-Jarvis matrix), and offers Target = raw: the residual is taken against the raw data, smoothed (adaptively) before the inverse, and the iteration stops at the noise level, $\mathrm{rms}(\Delta f_{exp} - \Delta f_{model}) \leq \sigma\sqrt{(1 - \bar{h})}$, where $\bar{h}$ is the mean leverage of the smoother (discrepancy principle for a linear smoother).

On the emulated experiments of Fig. R1 with noise (the same noise for the three techniques), the raw-data target lowered the median |bias| of $F_{min}$ from 1.20 / 1.19 / 1.20 to 0.37 / 0.37 / 0.58 pN and its median

RMSE from 1.58 / 1.58 / 1.53 to 1.16 / 1.16 / 1.14 pN (lower in 86 / 84 / 76 % of the experiments); the median s.d. changed from 0.72 / 0.72 / 1.15 to 1.20 / 1.20 / 1.09 pN. Positions change less: median RMSE of $d^*$ 2.60 / 2.60 / 2.82 → 2.58 / 2.58 / 2.38 pm (lower in 69 / 69 / 51 %), of $d_0$ 0.16 / 0.16 / 0.18 → 0.14 / 0.14 / 0.13 pm (54 / 63 / 60 %); the energy minimum 1.95 / 1.95 / 1.89 → 2.06 / 2.07 / 1.29 meV (62 / 65 / 89 %), so the raw target improves the median energy error only for the matrix technique. The median number of iterations fell from 4.25 / 4.25 / 2.50 to 2.00 / 2.13 / 2.13. The raw target is worse where the error is not set by smoothing: the coarse grid of [R8] (bias −33.1 / −33.1 / −32.1 → −45.5 / −45.5 / −48.6 pN) and the truncated [R7] curve (−6.94 / −6.94 / −6.97 → −9.31 / −9.31 / −8.77 pN). The bias estimate of the smoothed run had the sign of the observed bias in 86 / 86 / 84 % of the experiments and typically half to the full magnitude (it is computed on the smoother model curve). The default stays 'smoothed'; 'raw' is recommended for white-noise data on a well-sampled, complete curve, with any of the three techniques.

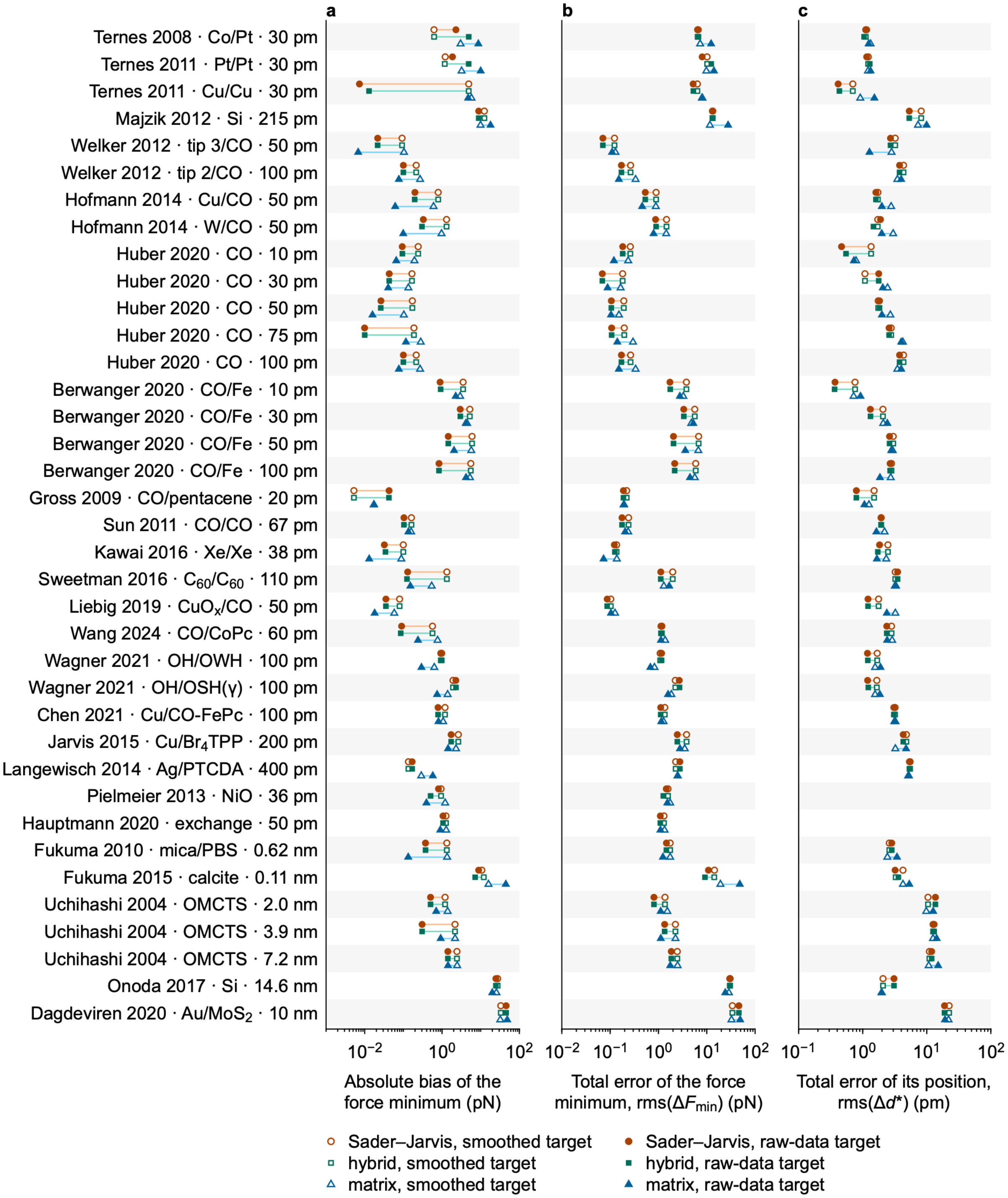

**Fig. R1 | Raw-data target against smoothed target.** With noise (signal-to-noise ratio 200; the three techniques iterated): absolute bias (**a**) and total error (**b**) of the force minimum and total error of its position (**c**), for the smoothed target (open symbols, the default) and the raw-data target (filled symbols); one row per emulated experiment.

## R2.3 (c) Truncated Curves and the Power-Law Tail

The software warns when the smoothed $\Delta f$ has not decayed at the end of the curve: mean $|\Delta f|$ of the last points above $\max(3\sigma, 0.5\ \%\ \text{of}\ \max|\Delta f|)$. Among the experiments of this section the warning fires for [R8] ·

Au/MoS2 · 10 nm and [R7] · truncated range and for none of the complete curves. The option Tail = power extrapolates with the first-order Δf of a force $F = -C/(d - d_s)^{\beta}$ ($\beta = 2$ for a sphere-plane van der Waals force), with C from a linear fit and the origin $d_s$ searched between 1.02 and 4 curve lengths below the last point; the exponential decay length is limited to the curve length (a longer decay is not determined by the data). The tail is fitted to the data and is the same for the three techniques. The test uses van der Waals-containing laws cut short ([R10] to 1.6 and 2.5 nm, [R8] to 3.3 nm, a qPlus Morse + van der Waals case with A = 100 pm to 1.2 and 2.0 nm, and the same case complete to 6 nm); $U_{min}$ is compared with the absolute energy (zero at infinity), which includes the energy beyond the last data point (the integral of the fitted tail law, see below).

Without noise the power tail removes most of the truncation error for all three techniques: $\Delta F_{min}$ +5.13 / +5.13 / +5.13 → +0.52 / +0.52 / +0.49 pN and $\Delta U_{min}$ +193 / +193 / +193 → +16.7 / +16.7 / +16.4 meV ([R10] to 1.6 nm), +20.3 / +20.3 / +20.2 → +1.11 / +1.11 / +1.05 pN and +455 / +455 / +455 → +21.0 / +21.0 / +20.8 meV (qPlus + vdW to 1.2 nm); even the complete 6 nm curve gains (+0.97 / +0.97 / +0.96 → +0.009 / +0.0091 / +0.0063 pN, +106 / +106 / +106 → +0.35 / +0.35 / +0.34 meV), because a van der Waals tail is not exponential. [R8] stays at its sampling floor (−23.1 / −23.1 / −23.1 pN) but its energy improves (+89.5 / +89.5 / +89.5 → +15.0 / +15.0 / +14.8 meV). With noise (SNR 200, 10 realizations) the tail shape is less well determined: the power tail lowers the rms force error in 4 / 4 / 4 of five truncated cases and the energy error in 4 / 4 / 4 (e.g. rms 15.3 / 15.3 / 15.2 → 9.58 / 9.58 / 9.53 pN), but the force minimum can be biased by a few pN (qPlus + vdW to 1.2 nm: +5.66 / +5.66 / +6.93 → −14.6 / −14.6 / −13.3 pN), and when Δf at the end is within the noise no tail is fitted at all (the complete 6 nm curve).

U(d) and $U_{min}$ include the energy beyond the last data point. If this energy is instead integrated from the reconstructed force over the tail grid, it is unreliable. On the noisy [R8] curve cut at 3.3 nm (A = 10 nm) the energy minimum of the iterated matrix technique then scattered strongly: $\Delta U_{min}$ = −1082 ± 1797 meV with the power tail and +6.93 ± 230 meV with the exponential tail (mean ± s.d.), against −49.4 ± 142 and +102 ± 80.7 meV for SJ, while its force over the data range was as accurate as the SJ force (rms 28.6 against 29.5 pN). Replaying single realizations showed the cause: the direct matrix inversion reproduces the tail force, but the matrix correction steps of the iteration change the force on the far tail nodes (by up to 28 pN at the last node, 46-180 nm beyond the data), because at the end of the matrix grid the Δf residual of the last node is assigned to that node alone, through the small self-weight of the matrix. The software therefore takes the energy beyond the last data point from the fitted tail law, which is the same for every technique: $F_e\lambda_{tail}$ for the exponential tail, where $F_e$ is the force whose first-order Δf equals the fitted Δf at the last point and $\lambda_{tail}$ is the decay length (limited to the curve length), and $F(d_{end})(d_{end} - d_s)/(\beta - 1)$ for the power-law tail. The forces do not depend on this choice (identical bit for bit in all cases, techniques and tails of this section, with and without noise). With the tail law, the matrix energies of the [R8] curve are −76.3 ± 161 meV (power) and +101 ± 29.9 meV (exponential), close to SJ (−81.7 ± 160 and +114 ± 67.9 meV). Without noise, the energy of the power-tail law beyond the last point is within 0.02 % of the true value for the curves cut at 2.0, 2.5, 3.3 and 6 nm, and 3.43 % and 6.22 % below it for the cuts at 1.2 and 1.6 nm, where the force is not yet a pure van der Waals force; the reconstructed tail nodes give 11-12 % (SJ, hybrid) and 3-12 % (matrix) less. $\Delta U_{min}$ with the power tail is therefore +40.2 / +40.2 / +24.5 meV with the tail nodes and +16.7 / +16.7 / +16.4 meV with the tail law ([R10] to 1.6 nm), +70.4 / +70.4 / +60.4 and +21.0 / +21.0 / +20.8 meV (qPlus + vdW to 1.2 nm) and +31.8 / +31.8 / +28.3 and +0.92 / +0.92 / +0.81 meV (qPlus + vdW to 2.0 nm); the exponential-tail energies differ by at most 0.31 meV, except for the matrix technique on the [R8] curve (+84.5 and +89.5 meV). With noise, exponential fits whose decay length exceeds the curve length then do not carry that decay into the energy (qPlus + vdW to 2.0 nm: −226 ± 2226 meV with the tail nodes and +239 ± 756 meV with the tail law, for SJ), and with the power tail the energy follows the noisy fit for every technique: for SJ and hybrid the mean $\Delta U_{min}$ differs by −4.75 to −63.4 meV and its s.d. is larger by 8-13 %. Fig. R2 gives these energies.

Most of the energy error of the exponential tail is energy missing beyond the last point: there its law gives only 17-54 % of the true value (an exponential decays too fast for a van der Waals tail), which makes up 68-82 % of its $\Delta U_{min}$ without noise. The default stays 'exp'; 'power' is recommended for van der Waals-dominated curves that end while Δf is clearly above the noise, together with the uncertainty module.

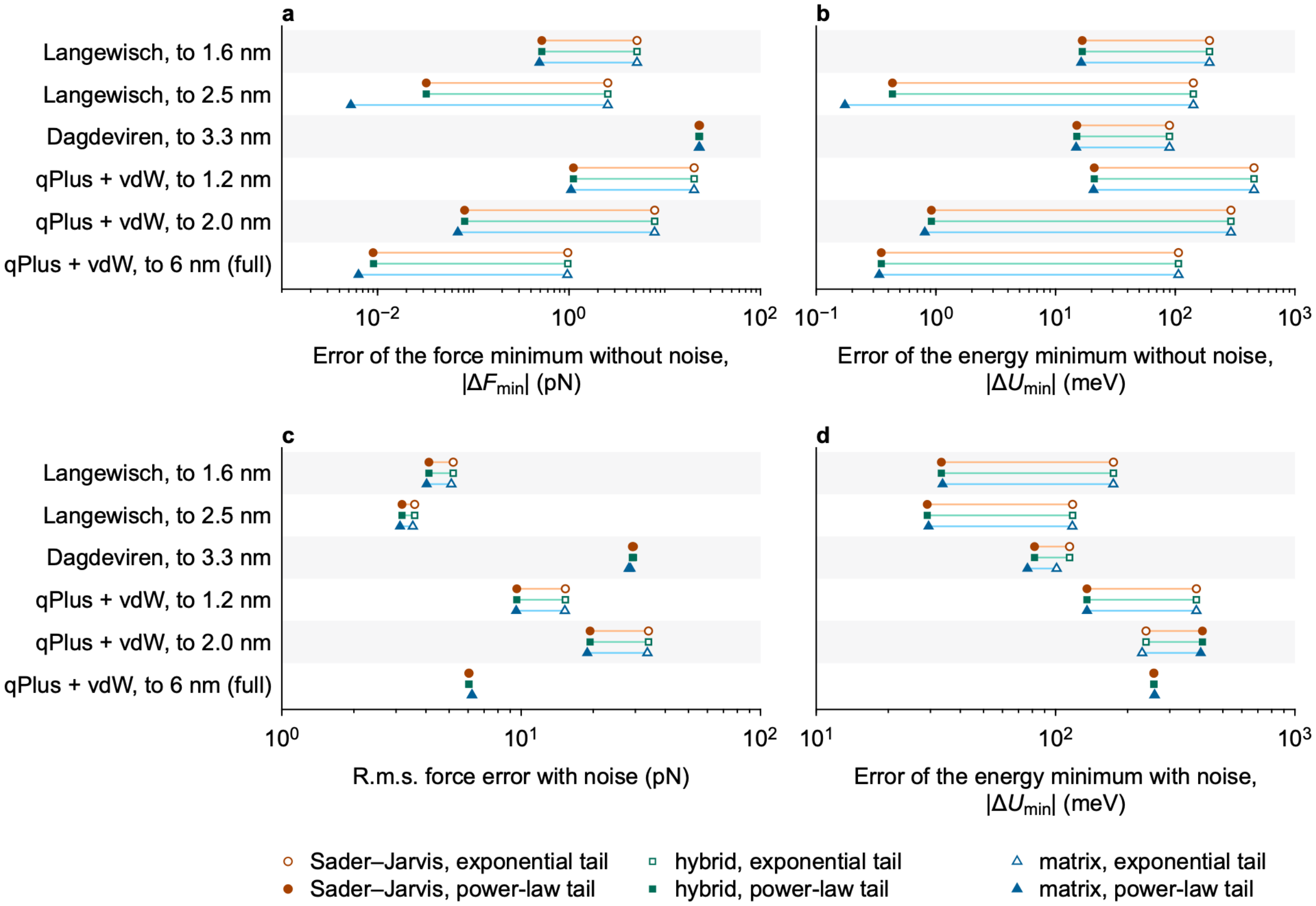

**Fig. R2 | Truncated curves: exponential against power-law tail.** Curves cut off before Δ*f* has decayed, reconstructed by the three techniques iterated with the exponential tail (open symbols, default) and with the power-law tail (filled symbols): error of the force minimum (**a**) and of the energy minimum (**b**) without noise; r.m.s. force error (**c**) and error of the energy minimum (**d**) with noise (signal-to-noise ratio 200, mean of 10 realizations). The energy beyond the last data point is taken from the fitted tail law.

## R2.4 (d) Stability Limit and Strongly Nonlinear Dynamics

The software computes $k \cdot A/|F_{min}|$ from the reconstructed force, the largest $|\Delta f|/f_0$ and whether the iteration converged (final rms residual ≤ max(tol, 3σ)), and warns when $k \cdot A < 3|F_{min}|$ (below the stability limit of constant-amplitude FM-AFM when $k \cdot A < |F_{min}|$), when $|\Delta f|/f_0 > 0.05$ and when the iteration did not converge. On the error-map cases near the limit (Morse, $F_{min} = -500$ pN, $\lambda = 50$ pm, exact dynamics), reconstructed with each of the three techniques, every case with $k \cdot A < 3|F_{min}|$ was flagged; the failures ($|\Delta F_{min}| > 10$ pN: 2 / 3 / 2 cases, 44.7-176 pN / 22.4 pN-876 nN / 41.2-270 pN) were all reported as not

converged, as were cases at k = 30 N/m that still gave the force minimum within 0.4 pN (the warning is conservative there) and the SJ and matrix reconstructions at k = 2 N/m and $A/\lambda = 10$, which did not converge but happened to end within 2.1 and 5.8 pN of the true force minimum. No stability warning appeared in the experiments of this section ($k \cdot A/|F_{min}| \geq 9.09$); the nonlinearity warning appeared for [R11] ($|\Delta f|/f_0$ up to 0.082).

## R2.5 (e) Matrix-Method Grid

The matrix method assigns the force of each grid cell to its lower edge, which shifts its result by about $-0.35\ \Delta d$ ($\Delta d = A/\alpha_M$, the internal step). With the option MatrixStep = 0 the grid is $\alpha_M = \text{round}(A/\Delta z)$, limited to 100-1000, so large amplitudes or coarse steps give $\Delta d$ = 5-20 pm. The default rule raises $\alpha_M$ until $\Delta d \leq 1$ pm (option MatrixStep, default 1 pm) as far as one solve stays below $4 \cdot 10^8$ multiply-adds (the grid stays below $2 \cdot 10^5$ points). This affects only the matrix technique (SJ and hybrid results do not depend on it) and matters only where $\Delta d$ would otherwise be larger than 1 pm (the experiments of Fig. R3b). Without noise the offset of the direct matrix result shrinks accordingly (Fig. R3): $\Delta d^*$ $-8.42 \rightarrow -0.92$ pm ([R12], A = 2 nm), $-6.15 \rightarrow -0.34$ pm ([R13]), $-1.79 \rightarrow -0.39$ pm ([R10]), and the rms force error of [R13] falls from 73.1 to 4.80 pN. The iterated matrix technique of [R13], which with MatrixStep = 0 stops at $\Delta d^* = +3.07$ pm and $\Delta F_{min} = +3.96$ pN, converges with the default grid to the same force as the other techniques ($-0.0012$ pm, $+8.6 \times 10^{-4}$ pN), and the truncated [R7] curve needs 2 instead of 20 matrix iterations. The exception is the coarse grid of [R8]: the fine internal grid must interpolate $\Delta f$ between points 57 pm apart, which moves the direct matrix minimum ($\Delta F_{min}$ $-2.06 \rightarrow -35.7$ pN) although its rms error over the curve improves ($39.5 \rightarrow 25.6$ pN); the iterated results there are unchanged (sampling limit, Section R2.1). The largest computing time among the experiments of this section was 28.7 s for the noise-free run with all three techniques iterated ([R13], $\alpha_M = 9712$).

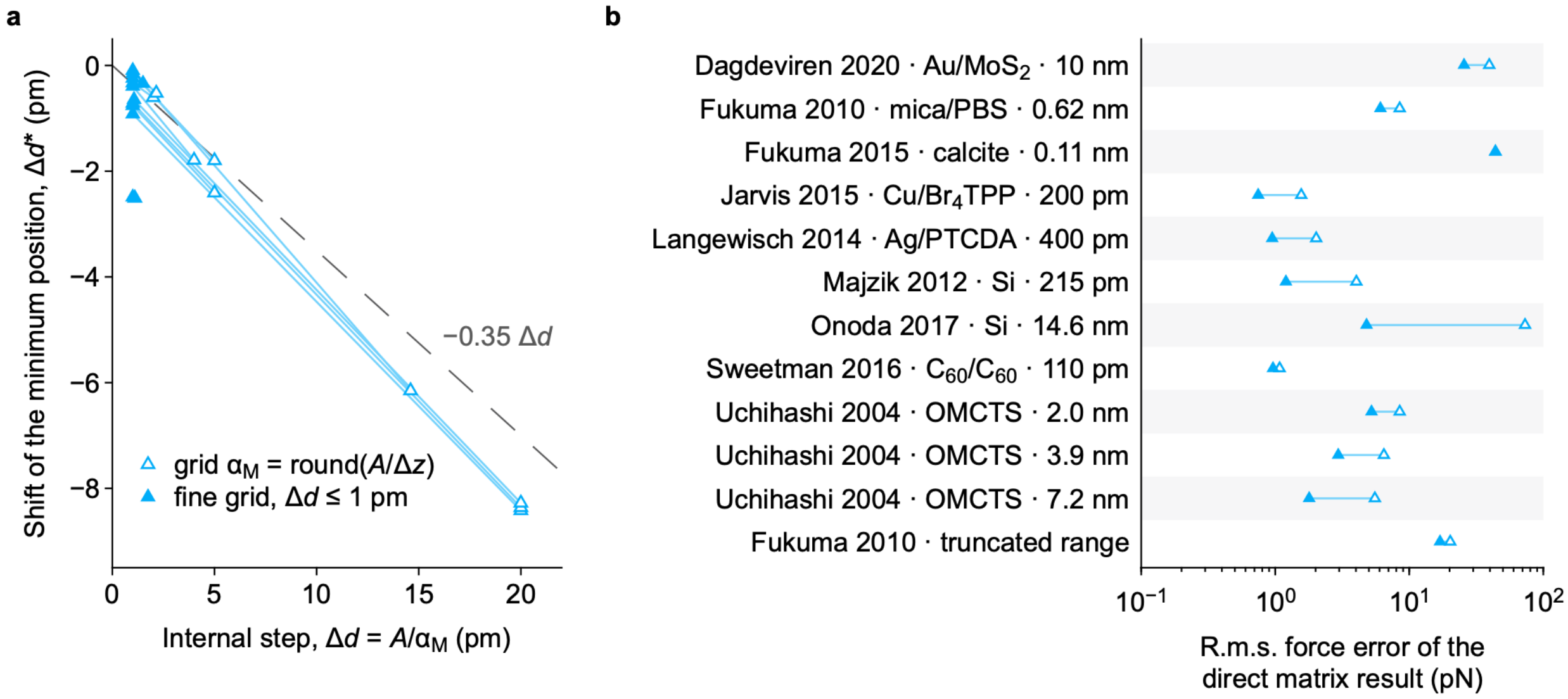

**Fig. R3 | Grid of the matrix method. a**, Position error of the force minimum of the direct matrix result versus its internal step $\Delta d = A/\alpha_M$, for the grid $\alpha_M = \text{round}(A/\Delta z)$ (open triangles) and the fine grid ($\Delta d \leq 1$ pm, filled triangles); dashed line, $-0.35\Delta d$. **b**, R.m.s. force error of the direct matrix result, grid $\alpha_M = \text{round}(A/\Delta z)$ (open) and fine grid (filled), for every experiment in which the two grids differ; experiments labelled with the publication ([R7], [R12], [R14], [R13], [R15], [R10], [R16], [R11] and [R8]), the system and the amplitude. Without noise.

## R2.6 (f) Uncertainty Module

Option Uncertainty = N reconstructs N replicas of the measurement with the same settings: the model $\Delta f$ of the result plus white Gaussian noise of the estimated $\sigma$ (parametric) or plus moving-block resampled residuals (bootstrap, blocks as long as the cube root of the number of data points, residuals scaled by $1/\sqrt{(1 - \text{leverage})}$). It reports for $F(d)$ and for $F_{min}$, $d^*$, $d_0$, $d_{ip}$ and $U_{min}$ the s.d. of the replicas, their bias (mean of the replicas minus the value), the bias-corrected value and three 95 % intervals: the reported total-error interval value $\pm\ 1.96\ \sqrt{(\text{s.d.}^2 + \text{bias}^2)}$, the basic bootstrap interval $[2v - q_{97.5}, 2v - q_{2.5}]$ and the percentile interval $[q_{2.5}, q_{97.5}]$. The replicas use a seeded generator (mulberry32), so they are reproducible; with a parallel pool MATLAB runs them in parfor. Each replica costs about one reconstruction with the chosen technique.

The calibration with SJ used 8 experiments × 5 noisy data sets (SNR 200), 20 parametric replicas each, compared with the true force. The basic bootstrap interval contained the true $F_{min}$ in 65 % of the data sets but $d^*$ in only 57 %, and the percentile interval failed the other way ($F_{min}$ 35 %, $d^*$ 100 %). The replicas reproduce the noise spread and the size of the estimator bias, but not always its direction: they are built on the already smoothed model curve, so for positions the replica bias is not the bias of the measurement. The reported interval therefore uses only the size of the bias, value $\pm\ 1.96\ \sqrt{(\text{s.d.}^2 + \text{bias}^2)}$. It contained the true $F_{min}$ in 88 %, $d^*$ in 100 %, $d_0$ in 93 % and $U_{min}$ in 83 % of the data sets, and the true force at 85 % of the points of the core region (basic 65 %, percentile 43 %). The median error was 1.21 s.d. for $F_{min}$ and 0.68 s.d. for $d^*$. Subtracting the estimated bias is not a reliable correction: the median $|\Delta F_{min}|$ changed from 1.08 to 1.22 pN, while its rms fell from 5.55 to 5.02 pN. The median $|\Delta U_{min}|$ fell from 2.20 to 1.79 meV, but the position errors grew ($d^*$ 1.27 → 2.55 pm, $d_0$ 0.11 → 0.13 pm). The bias-corrected value is therefore stored (res.uncertainty.features.*.corrected) but not reported or recommended. The replica bias enters only through the width of the interval.

The same calibration with the hybrid and matrix techniques (same experiments, noise and replica seeds; 40 / 40 / 40 parametric data sets and 16 / 16 / 16 bootstrap data sets for SJ / hybrid / matrix) gives the reported parametric interval a coverage of 88 % / 88 % / 93 % for $F_{min}$, 100 % / 100 % / 100 % for $d^*$, 93 % / 93 % / 93 % for $d_0$ and 83 % / 83 % / 78 % for $U_{min}$, and 85 % / 85 % / 87 % pointwise for $F(d)$; with bootstrap replicas 81 % / 81 % / 88 %, 100 % / 100 % / 100 %, 100 % / 100 % / 100 %, 100 % / 100 % / 94 % and 98 % / 98 % / 97 %. The median s.d. of $F_{min}$ was 1.51 / 1.50 / 1.55 pN and the median $|\Delta F_{min}|$ 1.08 / 1.08 / 1.14 pN. The module therefore behaves in the same way for the three techniques.

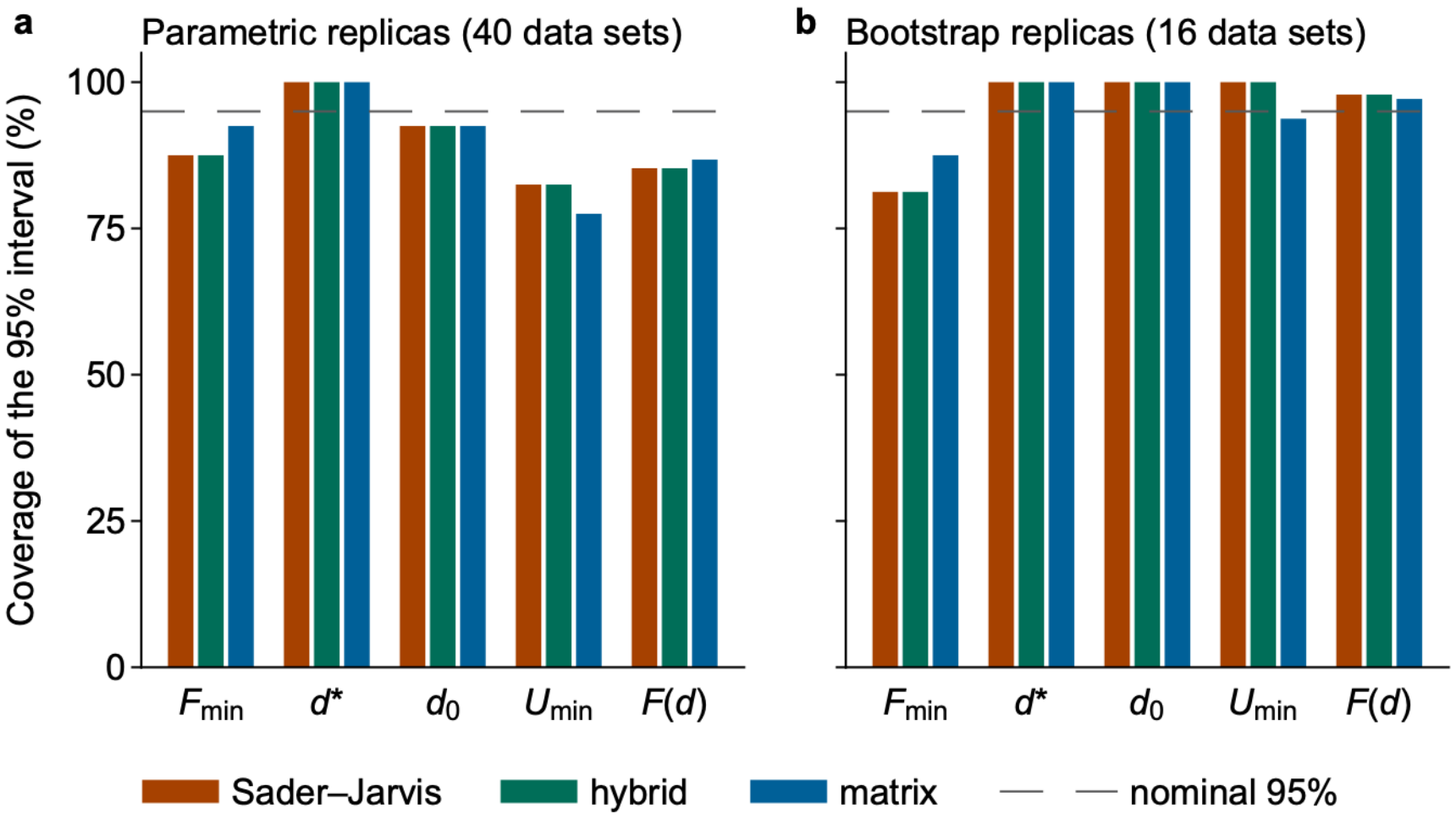

**Fig. R4 | Coverage of the reported 95% interval.** Fraction of the noisy data sets for which the interval value $\pm 1.96(\text{s.d.}^2 + \text{bias}^2)^{1/2}$ of the uncertainty module contains the true $F_{min}$, $d^*$, $d_0$ and $U_{min}$, and fraction of the points of the force curve inside the pointwise band ($F(d)$), for the three techniques with parametric (**a**) and block-bootstrap (**b**) replicas; dashed line, nominal 95%.

# Section R3. Benchmark on Measured Frequency-Shift Curves: Curve by Curve

This section draws every measured frequency-shift curve of the benchmark: the 145 curves of main-text Fig. 1d,e and Supplementary Fig. 8, in the same order (curve $i$ of Fig. 1d,e is Fig. R$(i + 4)$), and then the 34 curves left out of the statistics (gaps in the digitized trace, or $\Delta f$ not decayed at the end of the range). 14 curves are raw data of our laboratory (this work); the others were digitized from the figures of the publications cited in each figure and caption and were reconstructed with the sensor parameters given there. For the 14 curves of our laboratory (Figs. R5-R18) the data hold the displacement of the piezo from its starting position, which fixes the nearest tip-sample distance $d$ only up to a constant; as in Supplementary Note 14, $d = 0$ is the closest approach of the deepest curve of each series: 0.23 nm below the starting position for the CO-terminated tip (the turning point of the ramp, both parts), and 2.8 nm ($A = 3.6$ nm) and 2.4 nm ($A = 7.3$ nm) below the starting position for the Au-conditioned W tip. For the published curves the distance axis is that of the publication, with its origin, so $d$ is again known only up to a constant and is negative in some figures. Where a publication gives no stiffness for its qPlus sensor, the nominal stiffness commonly quoted for qPlus sensors, $k = 1{,}800$ N $m^{-1}$, was used (marked ‘assumed’ in the figures); where a publication gives a range for the stiffness of its cantilever, a value within that range was used. Every curve was reconstructed with the default settings. The 14 curves of our laboratory are those of Supplementary Note 14 (136 and 135 points for the approach and the retract with the CO-terminated tip; 293-380 points for each approach with the W tip). Here they are reconstructed like the published curves, with the default settings and the noise estimate of Supplementary Note 5.1, so their closure residuals in units of $\sigma$ differ from those of Supplementary Note 14, which uses the noise estimate of the software and, for the W tip, 1,024 steps per cycle. The approaches over triangulene molecules (Supplementary Notes 14.8-14.10) are not part of the benchmark. Each figure shows a, the measured frequency shift (for published curves, the digitized data) and the frequency shift of the iterated forces through the virtual FM-AFM; b, the forces of Sader-Jarvis, hybrid and matrix used directly (light, thin) and iterated (full colour), with an inset that enlarges the six curves around the force minimum (square) where they coincide at the scale of the panel; c, the closure residual $\Delta f_{\text{exp}} - \Delta f_{\text{model}}$ of the direct and iterated forces (running mean) with the noise of that mean.

# R3.1 Metallic and Covalent Bonds

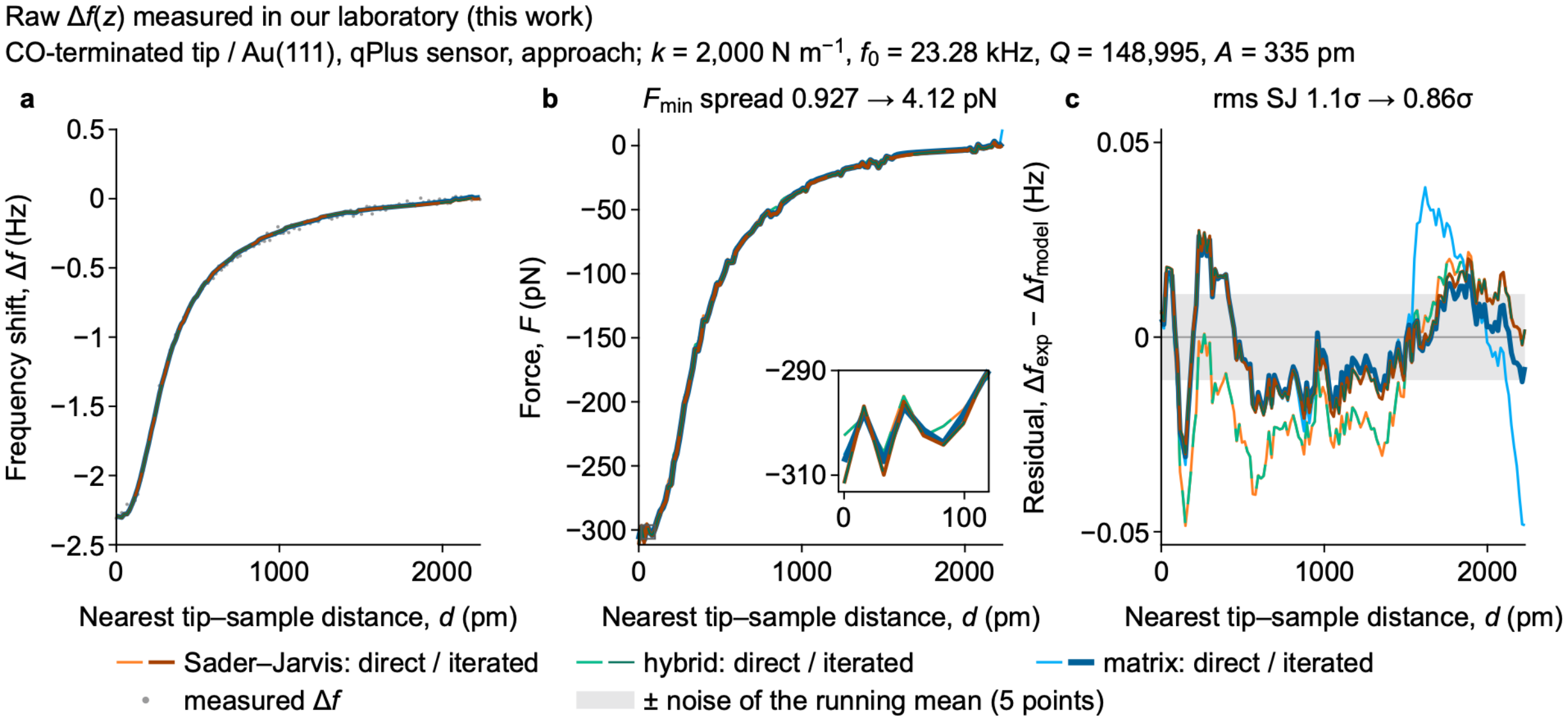

**Fig. R5 | CO-terminated tip / Au(111), qPlus sensor, approach.** a, Measured frequency shift (grey dots; for published curves, the digitized data) and the frequency shift of the iterated forces through the virtual FM-AFM (full colour). b, Forces of Sader-Jarvis, hybrid and matrix used directly (light, thin) and iterated (full colour); inset (drawn where the six curves coincide at the scale of the panel), the curves enlarged around the force minimum, which a square marks in the panel. c, Closure residual $\Delta f_{\mathrm{exp}} - \Delta f_{\mathrm{model}}$ (running mean) of the direct (light) and iterated (full colour) forces; grey band: noise of the running mean. Raw frequency-shift curve measured in our laboratory (this work); $k$ = 2,000 N m$^{-1}$, $f_0$ = 23.28 kHz, $Q$ = 148,995, $A$ = 335 pm. Spread of the three force minima 0.93 → 4.12 pN; Sader-Jarvis closure residual $\mathrm{rms}(\Delta f_{\mathrm{exp}} - \Delta f_{\mathrm{model}})$ 1.06 → 0.86 $\sigma$.

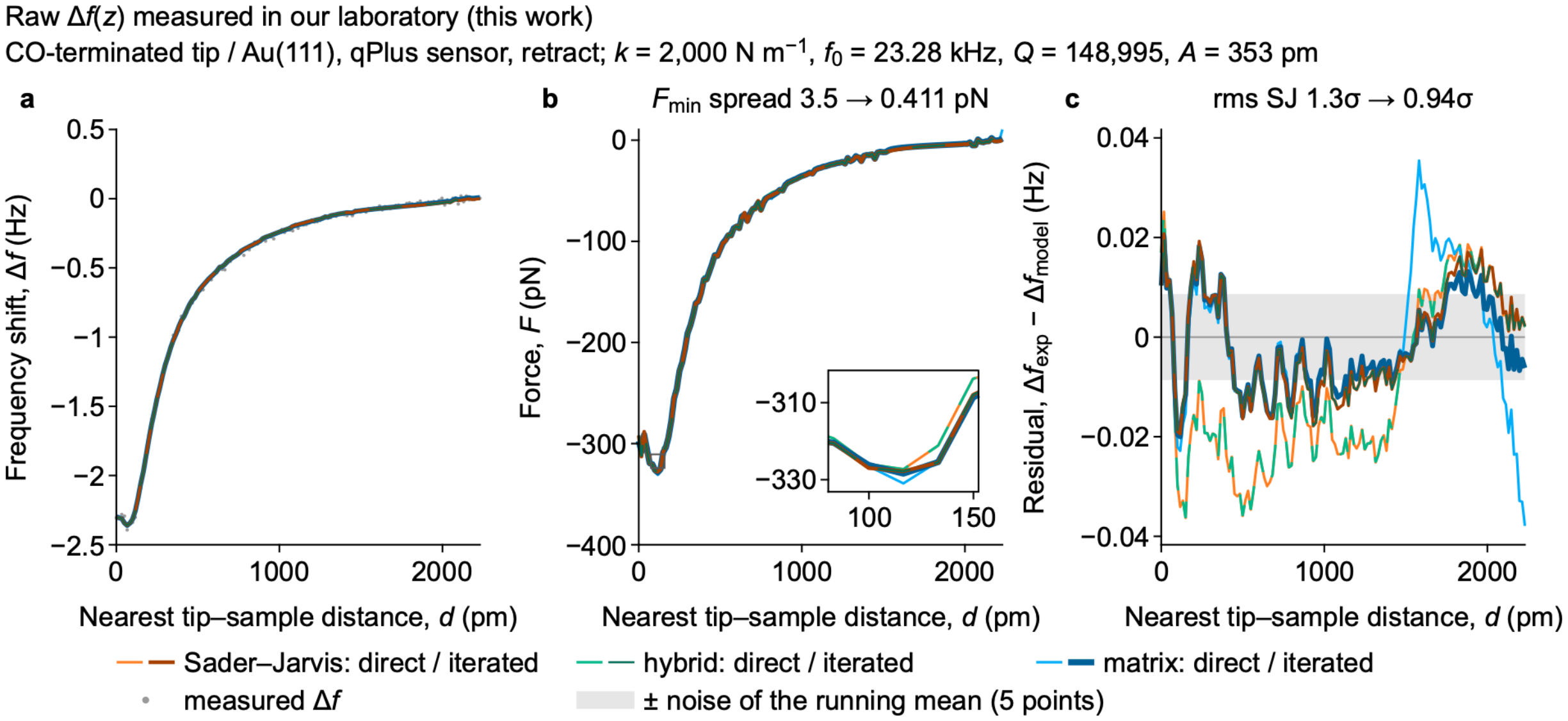

**Fig. R6 | CO-terminated tip / Au(111), qPlus sensor, retract.** Panels as in Fig. R5. Raw frequency-shift curve measured in our laboratory (this work); $k$ = 2,000 N m$^{-1}$, $f_0$ = 23.28 kHz, $Q$ = 148,995, $A$ = 353 pm. Spread of the three force minima 3.50 → 0.41 pN; Sader-Jarvis closure 1.26 → 0.94 $\sigma$.

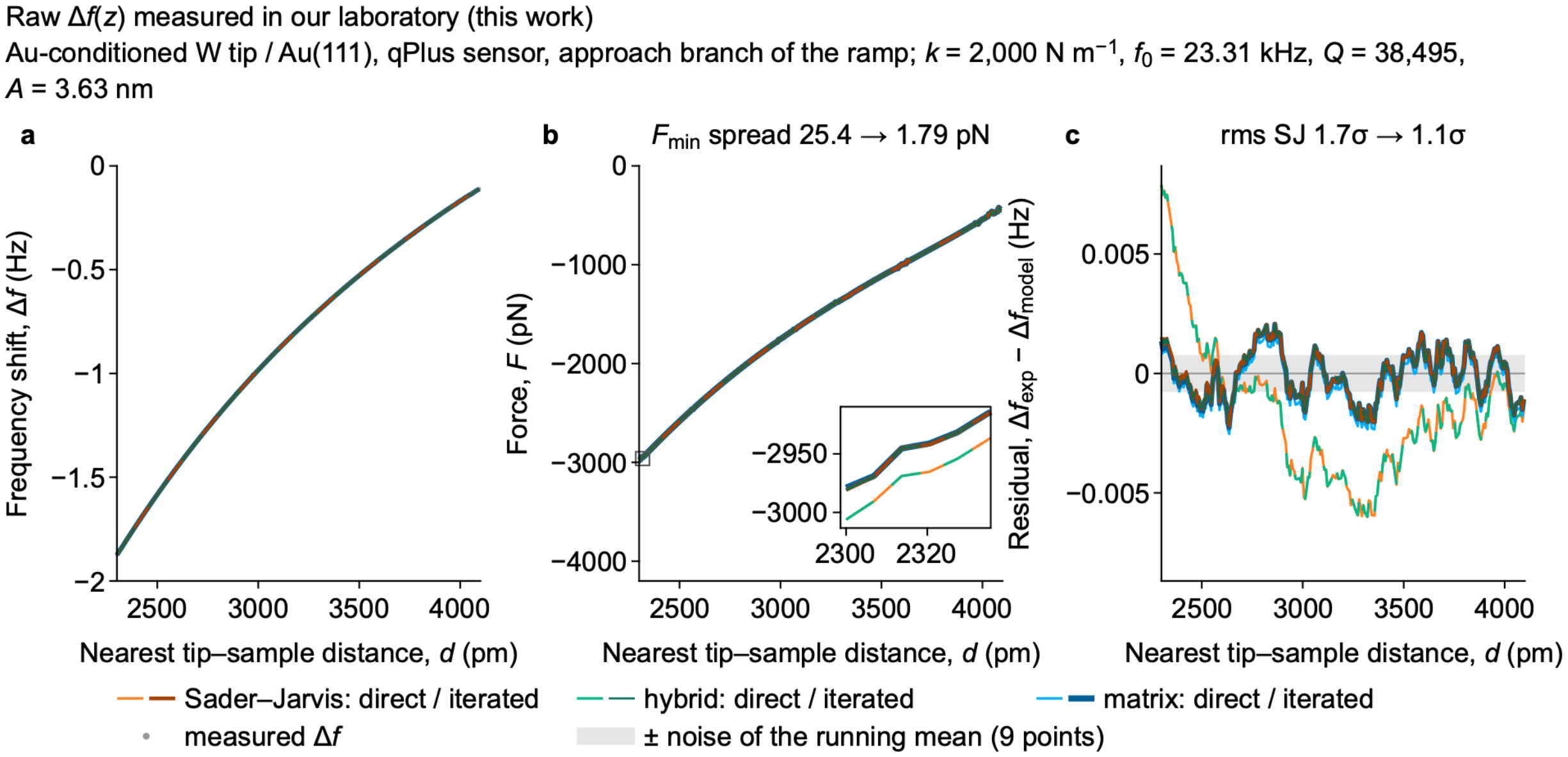

**Fig. R7 | Au-conditioned W tip / Au(111), qPlus sensor, approach branch of the ramp.** Panels as in Fig. R5. Raw frequency-shift curve measured in our laboratory (this work); $k$ = 2,000 N m$^{-1}$, $f_0$ = 23.31 kHz, $Q$ = 38,495, $A$ = 3.63 nm. Spread of the three force minima 25.4 → 1.79 pN; Sader-Jarvis closure 1.71 → 1.14 $\sigma$.

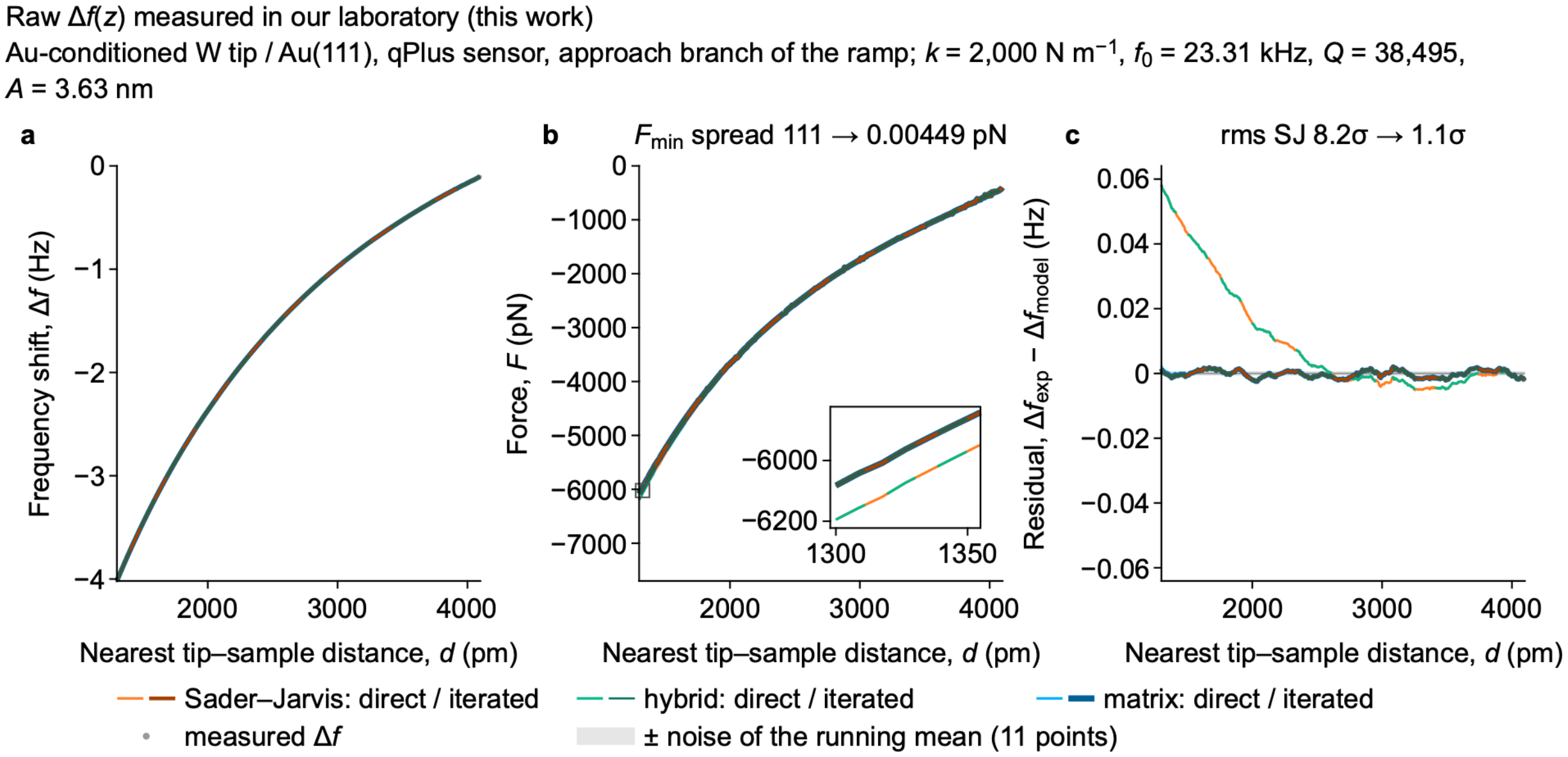

**Fig. R8 | Au-conditioned W tip / Au(111), qPlus sensor, approach branch of the ramp.** Panels as in Fig. R5. Raw frequency-shift curve measured in our laboratory (this work); $k$ = 2,000 N m$^{-1}$, $f_0$ = 23.31 kHz, $Q$ = 38,495, $A$ = 3.63 nm. Spread of the three force minima 111 → 0.0045 pN; Sader-Jarvis closure 8.23 → 1.11 $\sigma$.

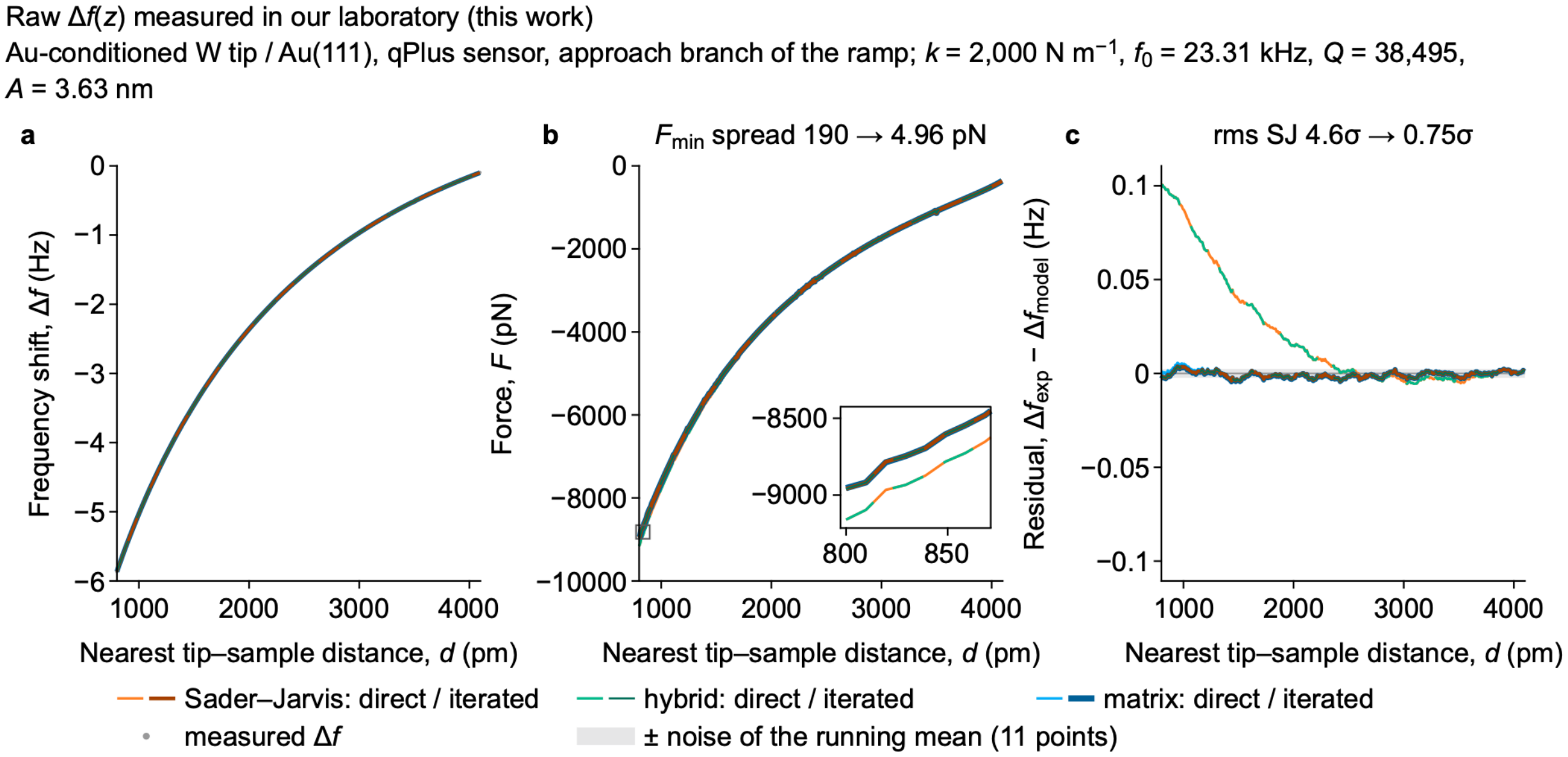

**Fig. R9 | Au-conditioned W tip / Au(111), qPlus sensor, approach branch of the ramp.** Panels as in Fig. R5. Raw frequency-shift curve measured in our laboratory (this work); $k$ = 2,000 N m$^{-1}$, $f_0$ = 23.31 kHz, $Q$ = 38,495, $A$ = 3.63 nm. Spread of the three force minima 190 → 4.96 pN; Sader-Jarvis closure 4.61 → 0.75 $\sigma$.

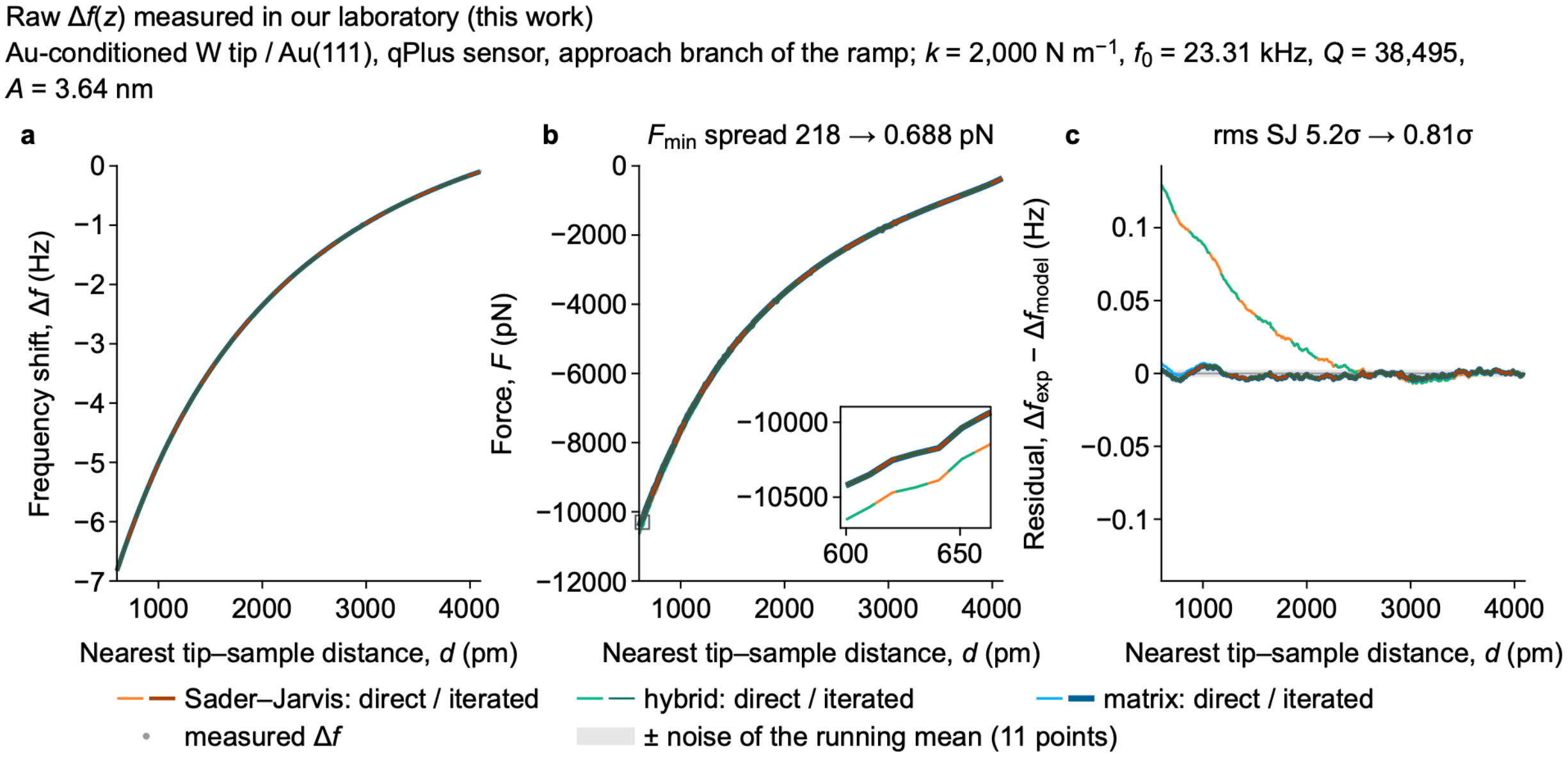

**Fig. R10 | Au-conditioned W tip / Au(111), qPlus sensor, approach branch of the ramp.** Panels as in Fig. R5. Raw frequency-shift curve measured in our laboratory (this work); $k$ = 2,000 N m$^{-1}$, $f_0$ = 23.31 kHz, $Q$ = 38,495, $A$ = 3.64 nm. Spread of the three force minima 218 → 0.69 pN; Sader-Jarvis closure 5.20 → 0.81 $\sigma$.

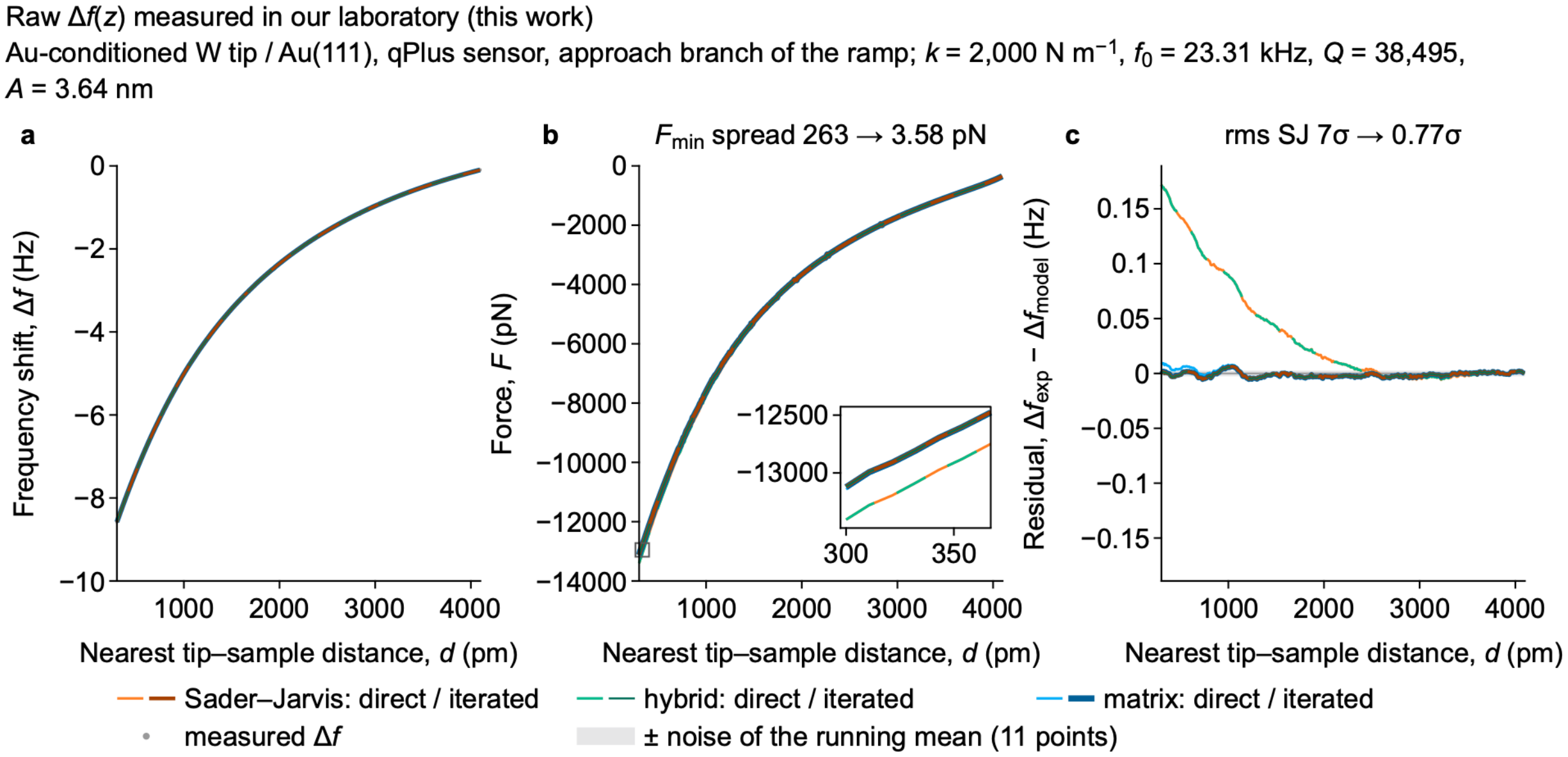

**Fig. R11 | Au-conditioned W tip / Au(111), qPlus sensor, approach branch of the ramp.** Panels as in Fig. R5. Raw frequency-shift curve measured in our laboratory (this work); $k$ = 2,000 N m$^{-1}$, $f_0$ = 23.31 kHz, $Q$ = 38,495, $A$ = 3.64 nm. Spread of the three force minima 263 → 3.58 pN; Sader-Jarvis closure 6.97 → 0.77 $\sigma$.

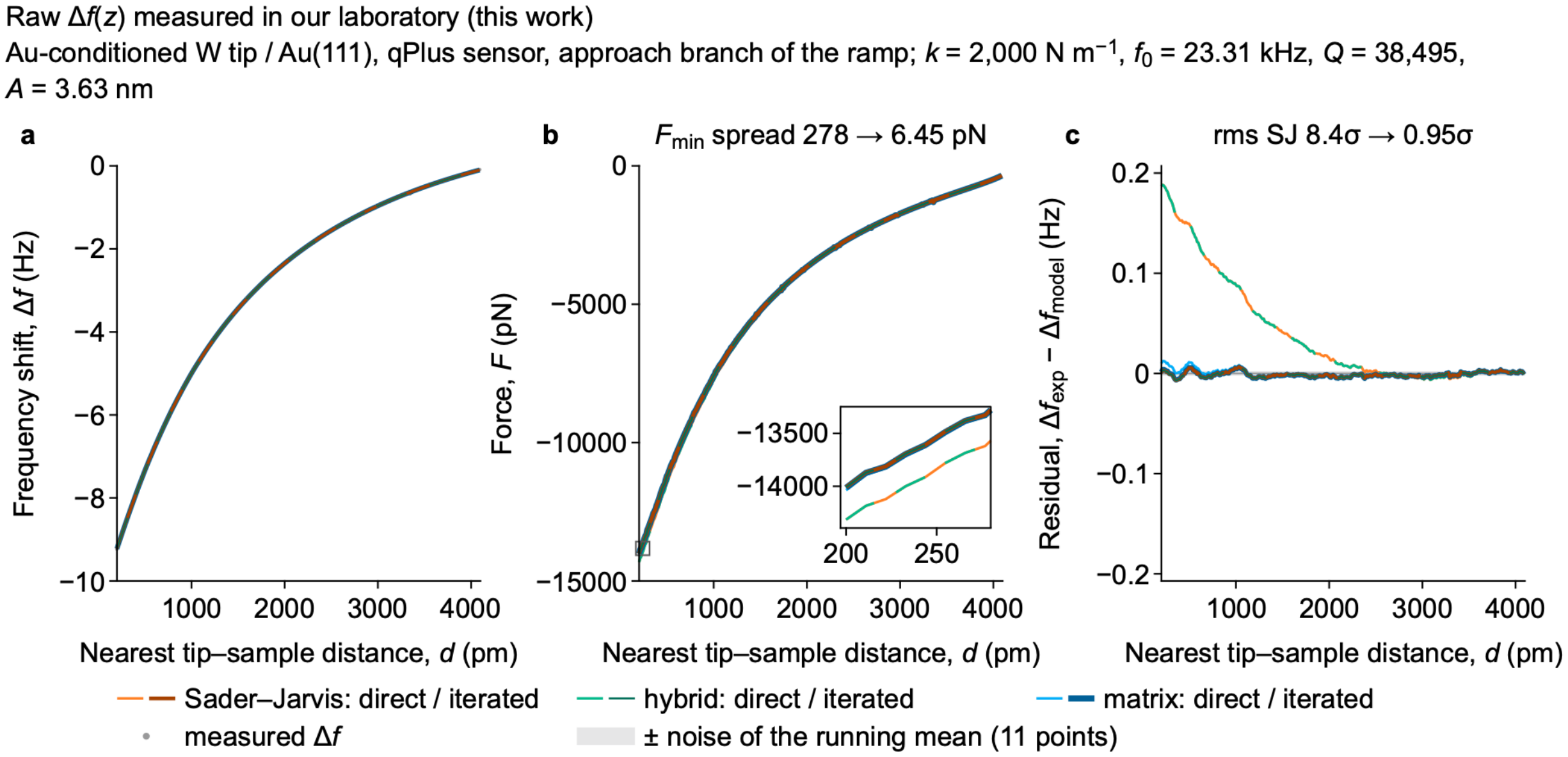

**Fig. R12 | Au-conditioned W tip / Au(111), qPlus sensor, approach branch of the ramp.** Panels as in Fig. R5. Raw frequency-shift curve measured in our laboratory (this work); $k$ = 2,000 N m$^{-1}$, $f_0$ = 23.31 kHz, $Q$ = 38,495, $A$ = 3.63 nm. Spread of the three force minima 278 → 6.45 pN; Sader-Jarvis closure 8.43 → 0.95 $\sigma$.

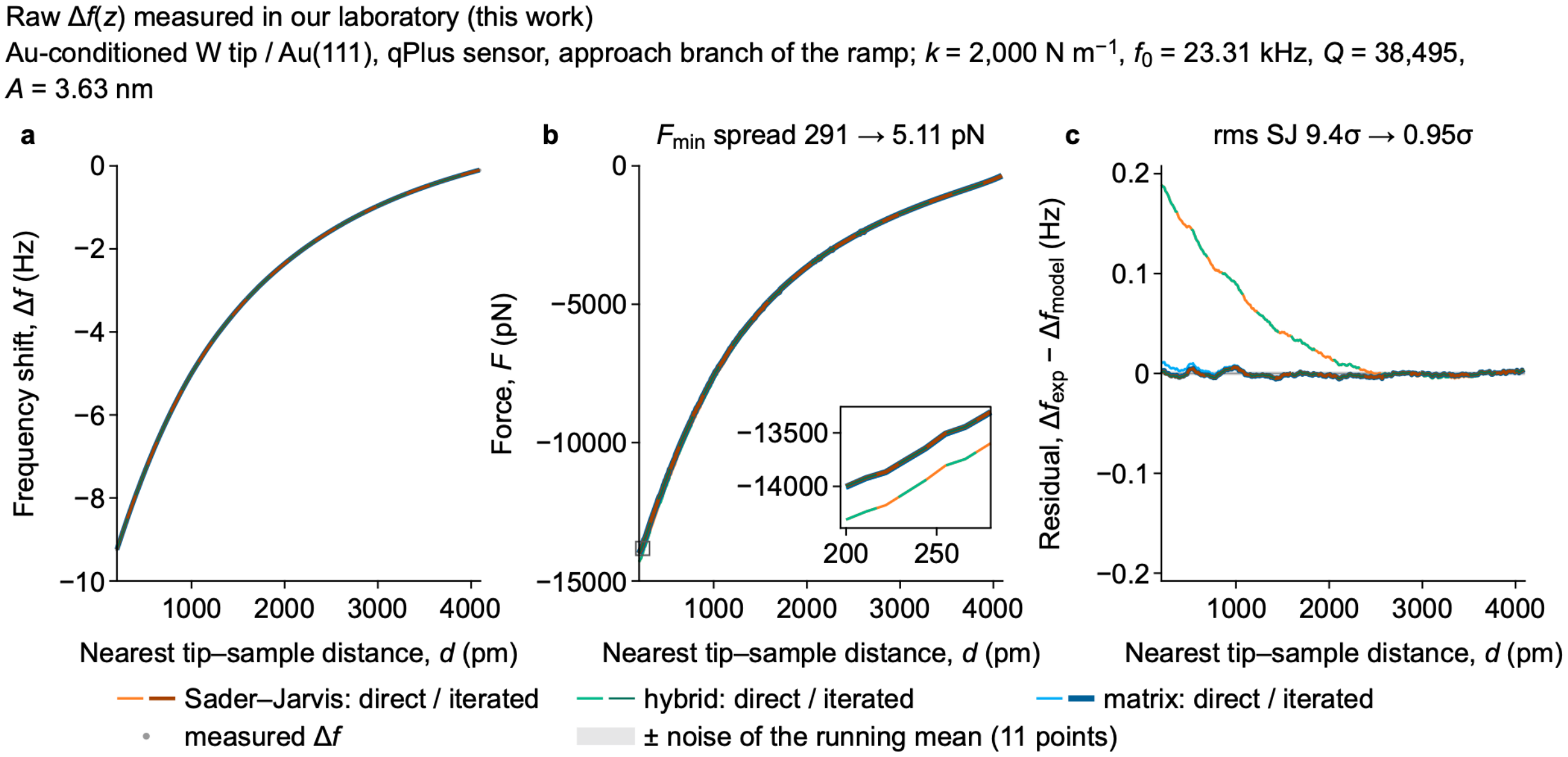

**Fig. R13 | Au-conditioned W tip / Au(111), qPlus sensor, approach branch of the ramp.** Panels as in Fig. R5. Raw frequency-shift curve measured in our laboratory (this work); $k$ = 2,000 N m$^{-1}$, $f_0$ = 23.31 kHz, $Q$ = 38,495, $A$ = 3.63 nm. Spread of the three force minima 291 → 5.11 pN; Sader-Jarvis closure 9.40 → 0.95 $\sigma$.

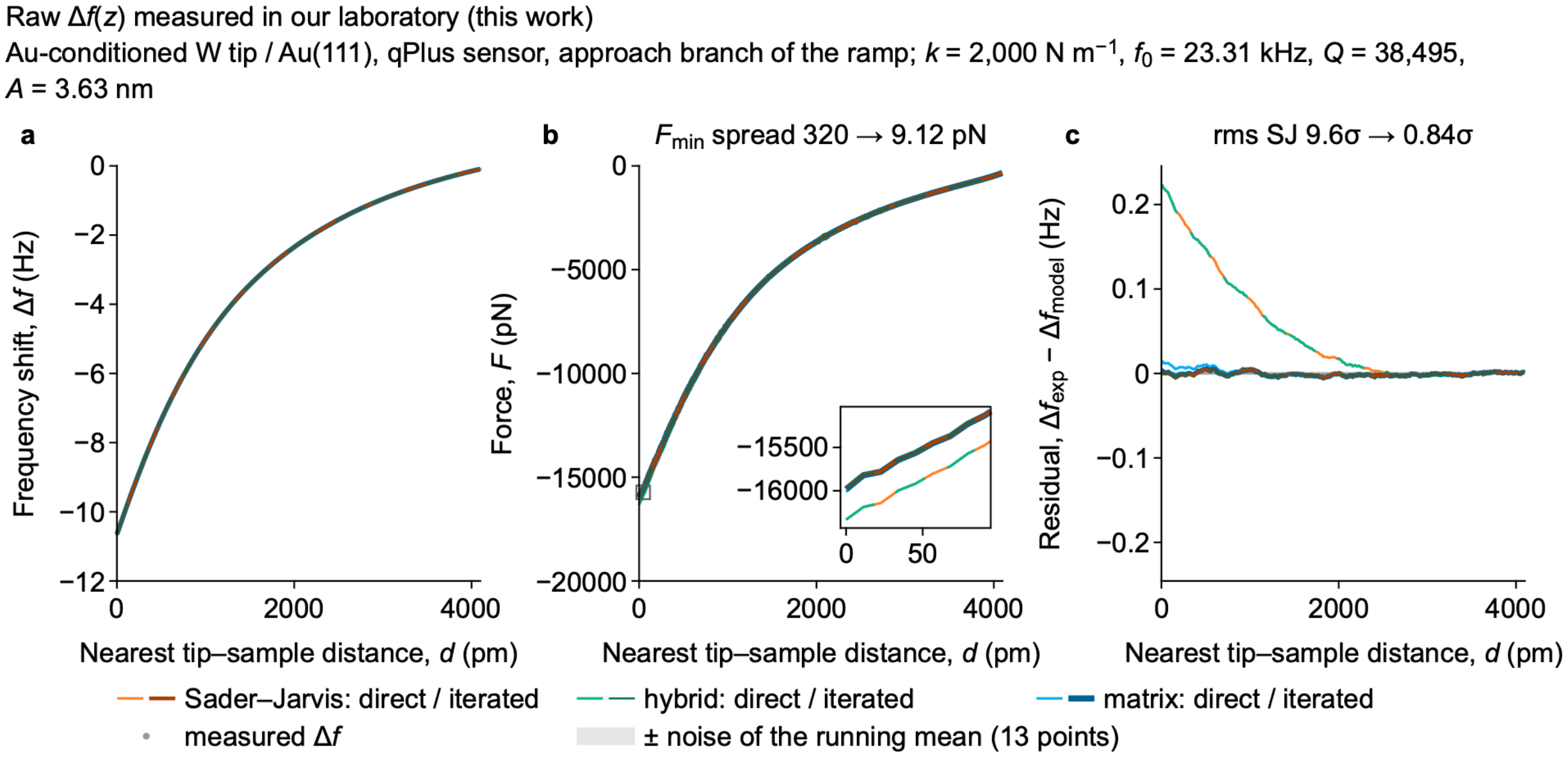

**Fig. R14 | Au-conditioned W tip / Au(111), qPlus sensor, approach branch of the ramp.** Panels as in Fig. R5. Raw frequency-shift curve measured in our laboratory (this work); $k$ = 2,000 N m$^{-1}$, $f_0$ = 23.31 kHz, $Q$ = 38,495, $A$ = 3.63 nm. Spread of the three force minima 320 → 9.12 pN; Sader-Jarvis closure 9.64 → 0.84 $\sigma$.

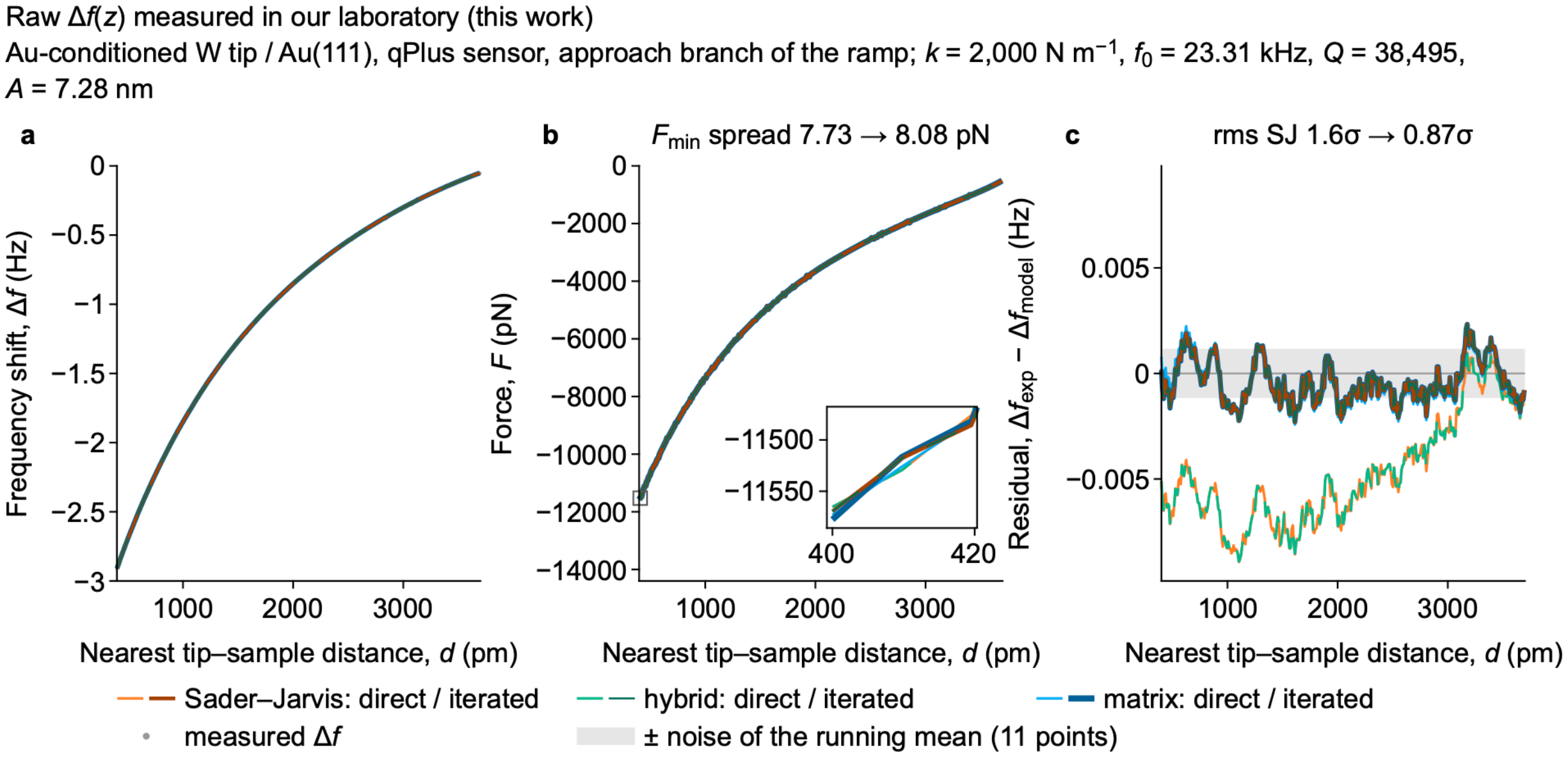

**Fig. R15 | Au-conditioned W tip / Au(111), qPlus sensor, approach branch of the ramp.** Panels as in Fig. R5. Raw frequency-shift curve measured in our laboratory (this work); $k$ = 2,000 N $m^{-1}$, $f_0$ = 23.31 kHz, $Q$ = 38,495, $A$ = 7.28 nm. Spread of the three force minima 7.73 → 8.08 pN; Sader-Jarvis closure 1.58 → 0.87 $\sigma$.

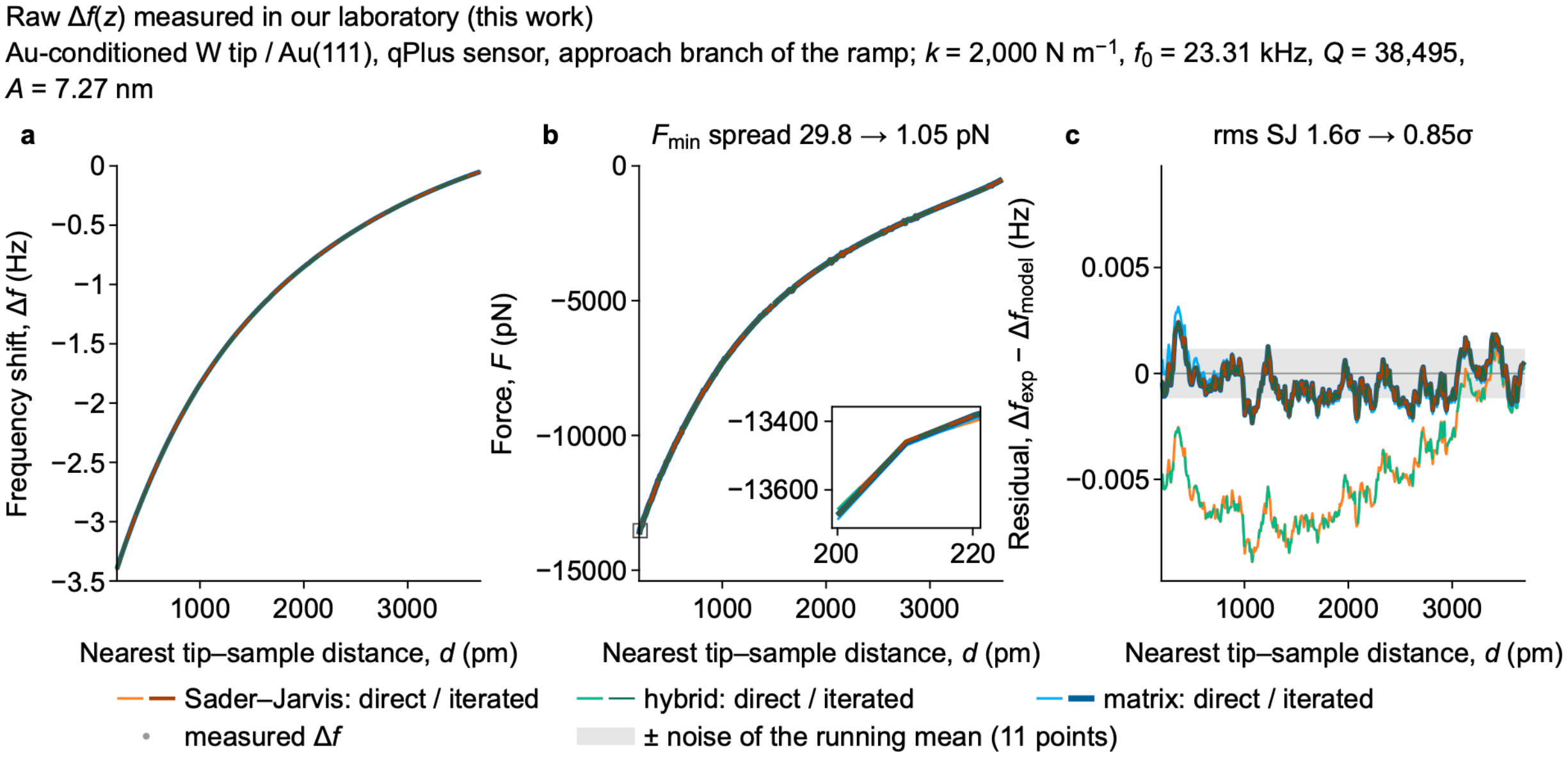

**Fig. R16 | Au-conditioned W tip / Au(111), qPlus sensor, approach branch of the ramp.** Panels as in Fig. R5. Raw frequency-shift curve measured in our laboratory (this work); $k$ = 2,000 N $m^{-1}$, $f_0$ = 23.31 kHz, $Q$ = 38,495, $A$ = 7.27 nm. Spread of the three force minima 29.8 → 1.05 pN; Sader-Jarvis closure 1.57 → 0.85 $\sigma$.

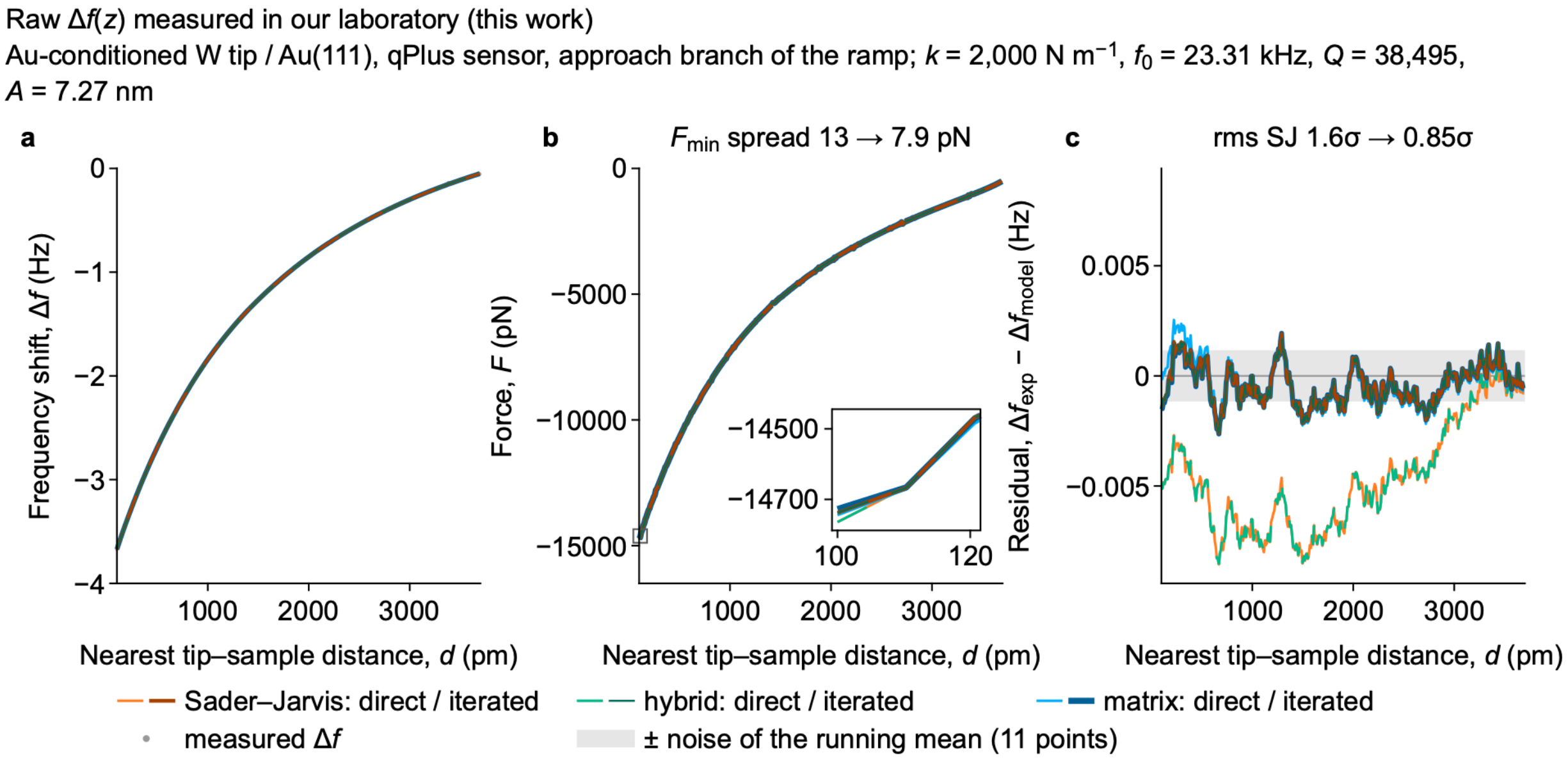

**Fig. R17 | Au-conditioned W tip / Au(111), qPlus sensor, approach branch of the ramp.** Panels as in Fig. R5. Raw frequency-shift curve measured in our laboratory (this work); $k$ = 2,000 N m$^{-1}$, $f_0$ = 23.31 kHz, $Q$ = 38,495, $A$ = 7.27 nm. Spread of the three force minima 13.0 → 7.90 pN; Sader-Jarvis closure 1.56 → 0.85 $\sigma$.

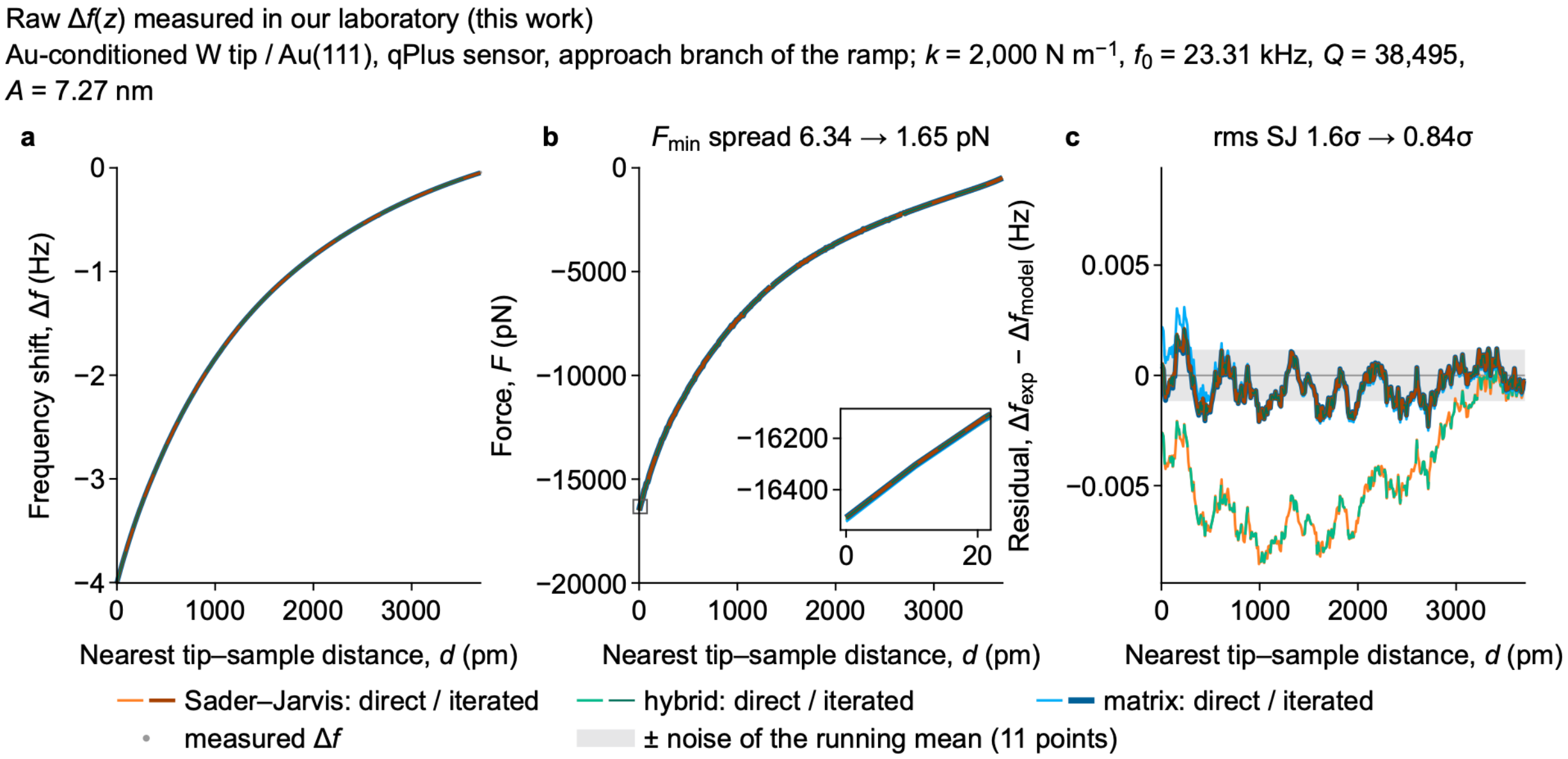

**Fig. R18 | Au-conditioned W tip / Au(111), qPlus sensor, approach branch of the ramp.** Panels as in Fig. R5. Raw frequency-shift curve measured in our laboratory (this work); $k$ = 2,000 N m$^{-1}$, $f_0$ = 23.31 kHz, $Q$ = 38,495, $A$ = 7.27 nm. Spread of the three force minima 6.34 → 1.65 pN; Sader-Jarvis closure 1.55 → 0.84 $\sigma$.

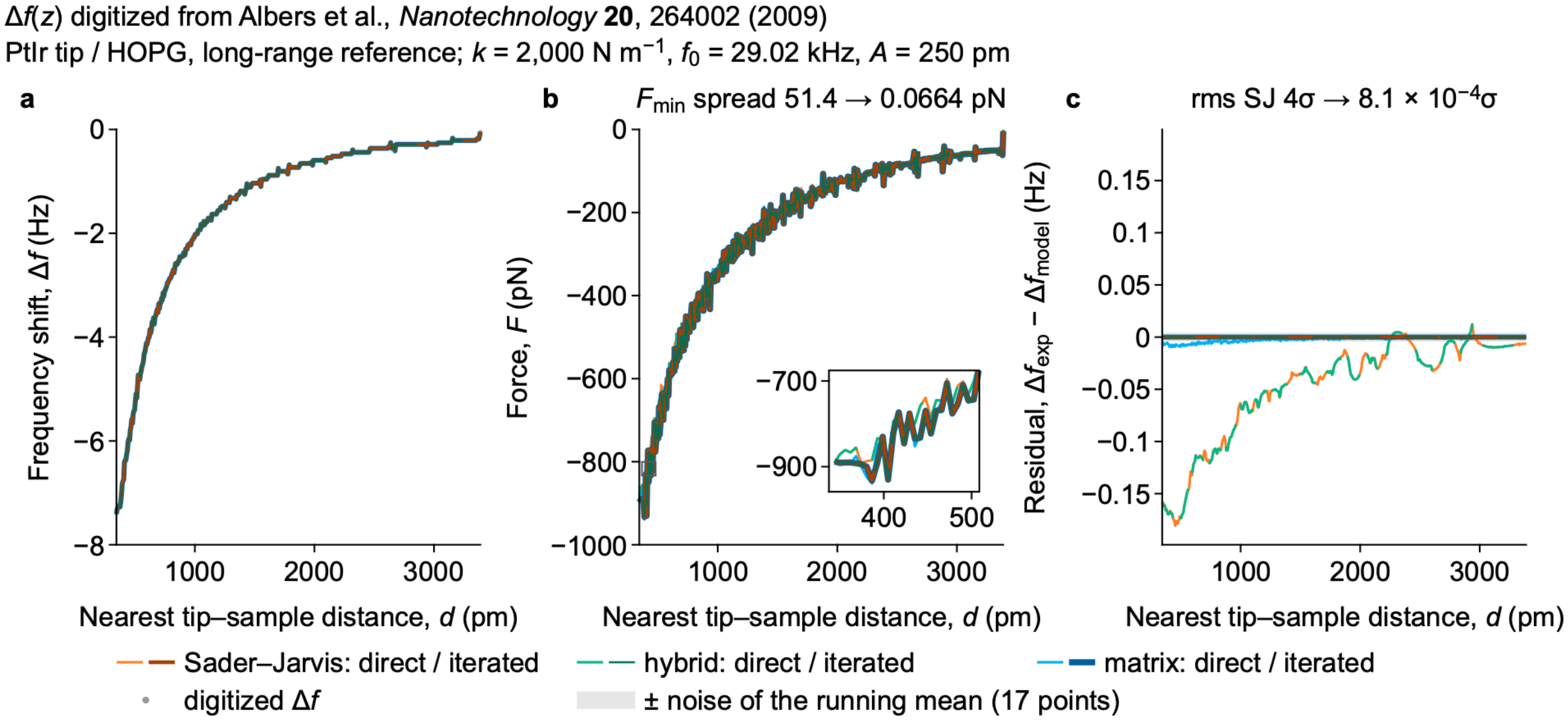

**Fig. R19 | PtIr tip / HOPG, long-range reference.** Panels as in Fig. R5. Frequency-shift curve digitized from Fig. 6 of [R17]; $k = 2{,}000$ N m$^{-1}$, $f_0 = 29.02$ kHz, $A = 250$ pm. Spread of the three force minima 51.4 → 0.066 pN; Sader-Jarvis closure 4.00 → $8.1 \times 10^{-4}$ $\sigma$.

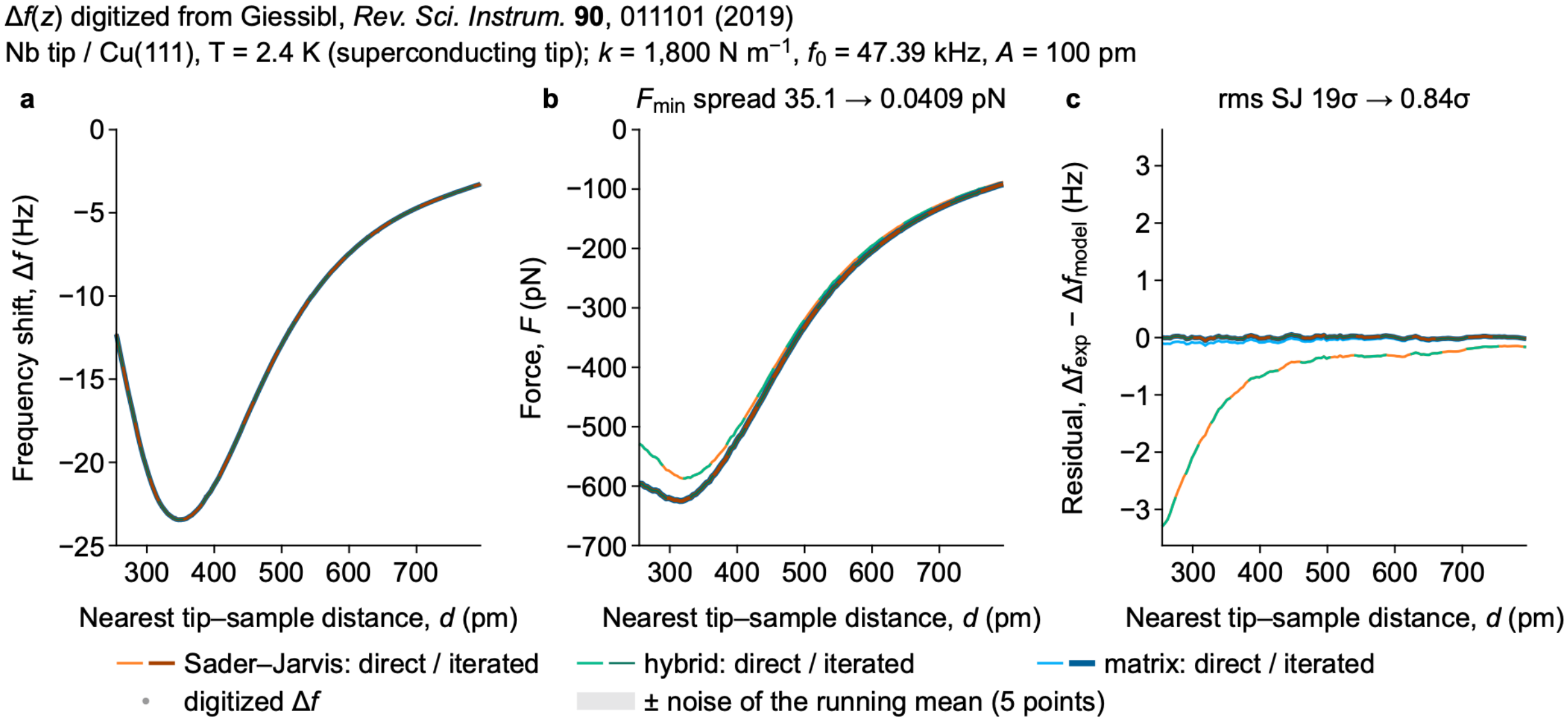

**Fig. R20 | Nb tip / Cu(111), T = 2.4 K (superconducting tip).** Panels as in Fig. R5. Frequency-shift curve digitized from Fig. 63 of [R18]; $k = 1{,}800$ N m$^{-1}$, $f_0 = 47.39$ kHz, $A = 100$ pm. Spread of the three force minima 35.1 → 0.041 pN; Sader-Jarvis closure 18.8 → 0.84 $\sigma$.

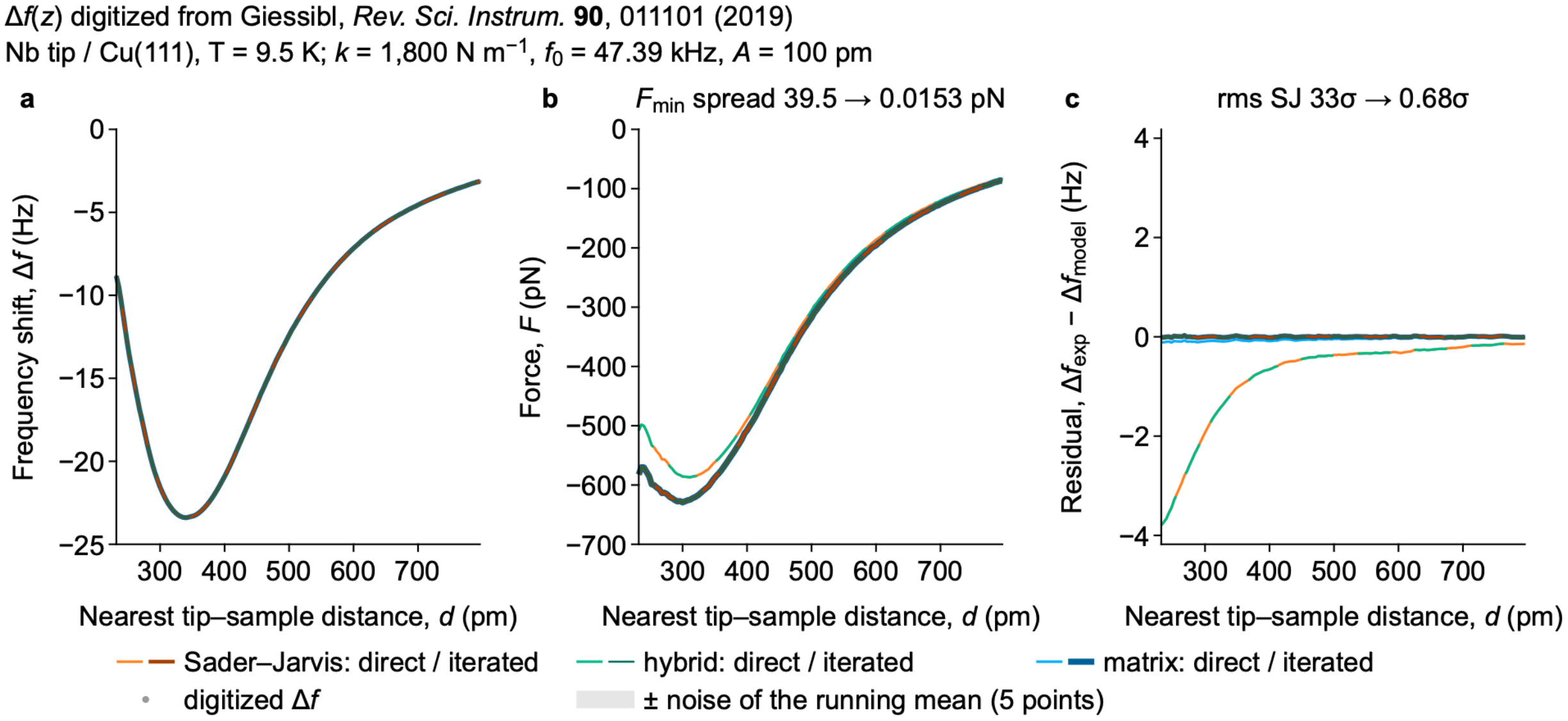

**Fig. R21 | Nb tip / Cu(111), T = 9.5 K.** Panels as in Fig. R5. Frequency-shift curve digitized from Fig. 63 of [R18]; $k$ = 1,800 N $m^{-1}$, $f_0$ = 47.39 kHz, $A$ = 100 pm. Spread of the three force minima 39.5 → 0.015 pN; Sader-Jarvis closure 32.5 → 0.68 $\sigma$.

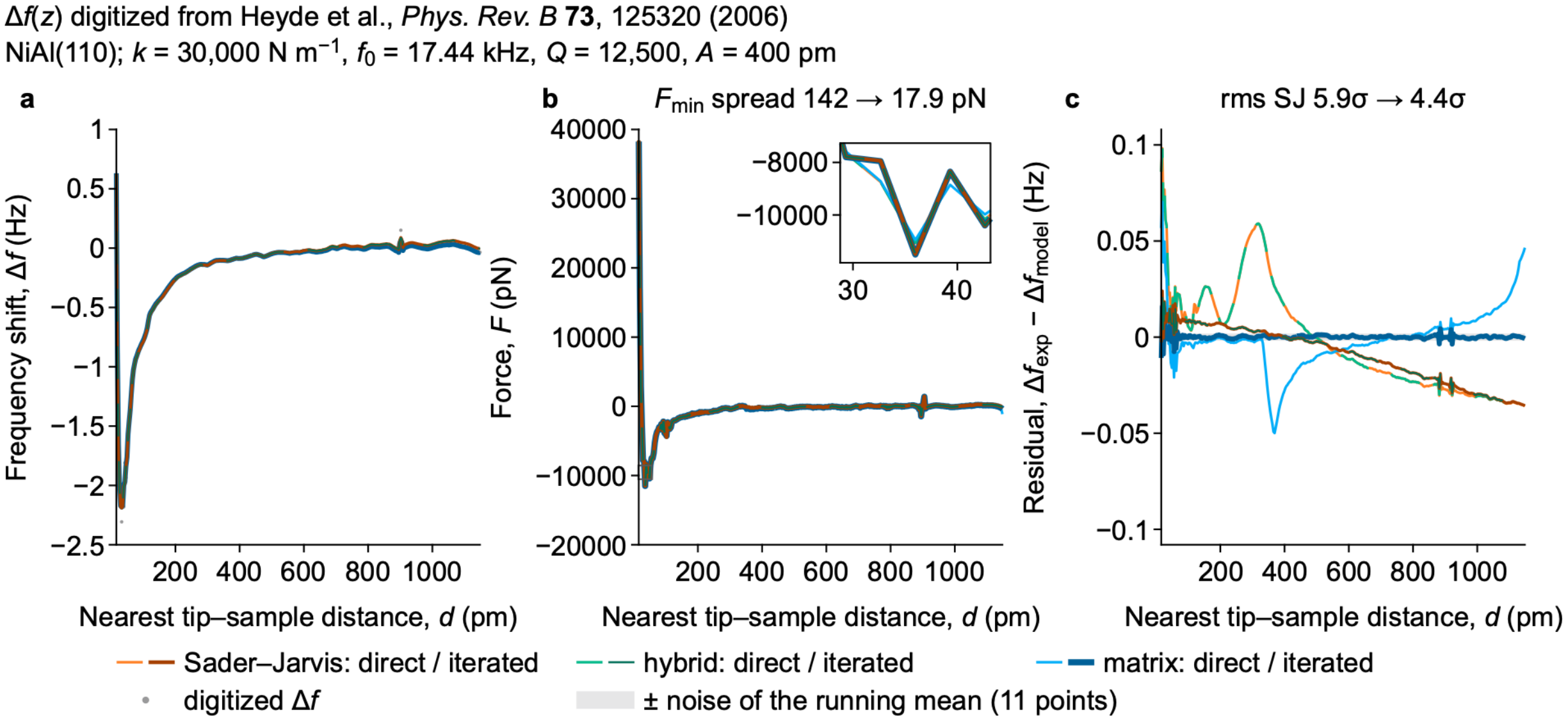

**Fig. R22 | NiAl(110).** Panels as in Fig. R5. Frequency-shift curve digitized from Fig. 3 of [R19]; $k$ = 30,000 N $m^{-1}$, $f_0$ = 17.44 kHz, $Q$ = 12,500, $A$ = 400 pm. Spread of the three force minima 142 → 17.9 pN; Sader-Jarvis closure 5.91 → 4.37 $\sigma$.

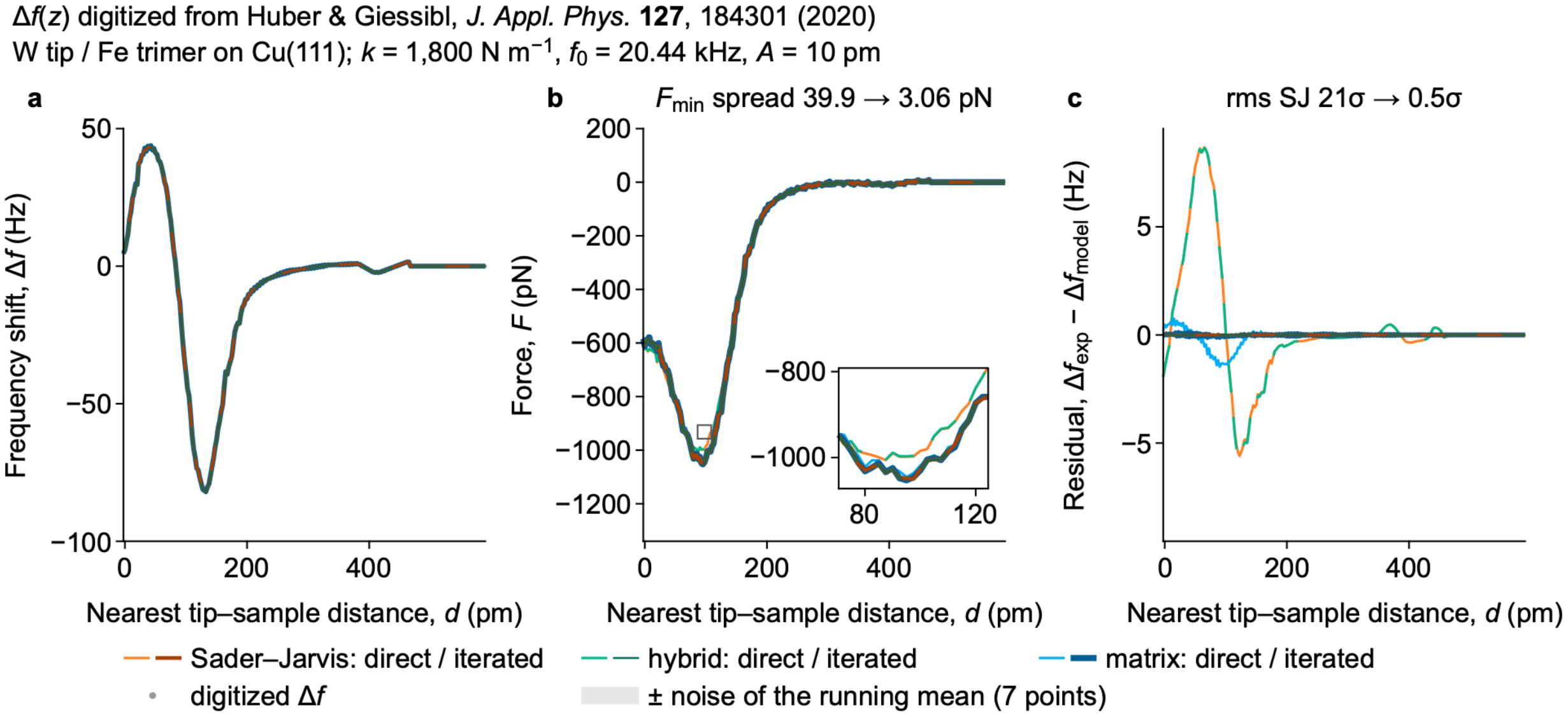

**Fig. R23 | W tip / Fe trimer on Cu(111).** Panels as in Fig. R5. Frequency-shift curve digitized from Fig. 3 of [R20]; $k$ = 1,800 N m$^{-1}$, $f_0$ = 20.44 kHz, $A$ = 10 pm. Spread of the three force minima 39.9 → 3.06 pN; Sader-Jarvis closure 20.6 → 0.5 $\sigma$.

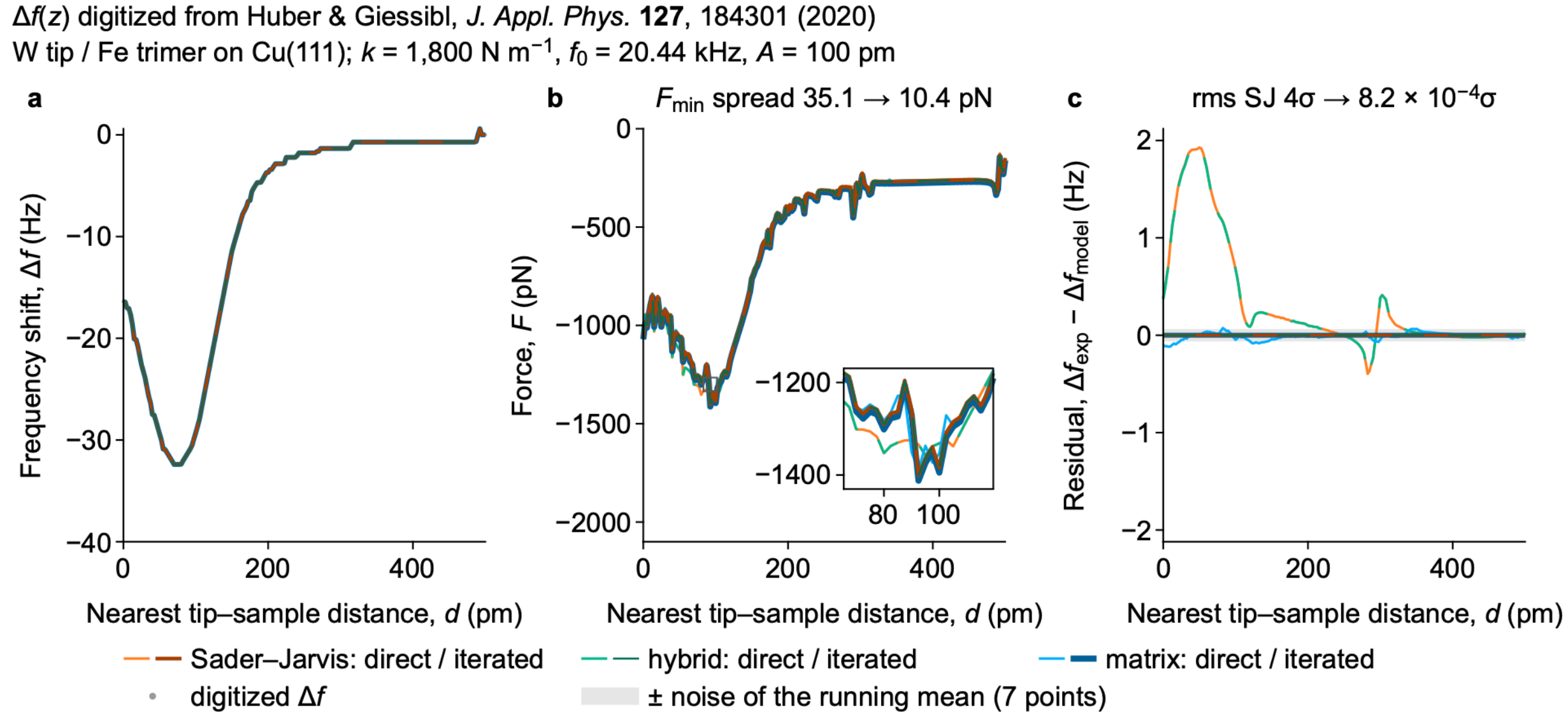

**Fig. R24 | W tip / Fe trimer on Cu(111).** Panels as in Fig. R5. Frequency-shift curve digitized from Fig. 3 of [R20]; $k$ = 1,800 N m$^{-1}$, $f_0$ = 20.44 kHz, $A$ = 100 pm. Spread of the three force minima 35.1 → 10.4 pN; Sader-Jarvis closure 4.03 → $8.2 \times 10^{-4}$ $\sigma$.

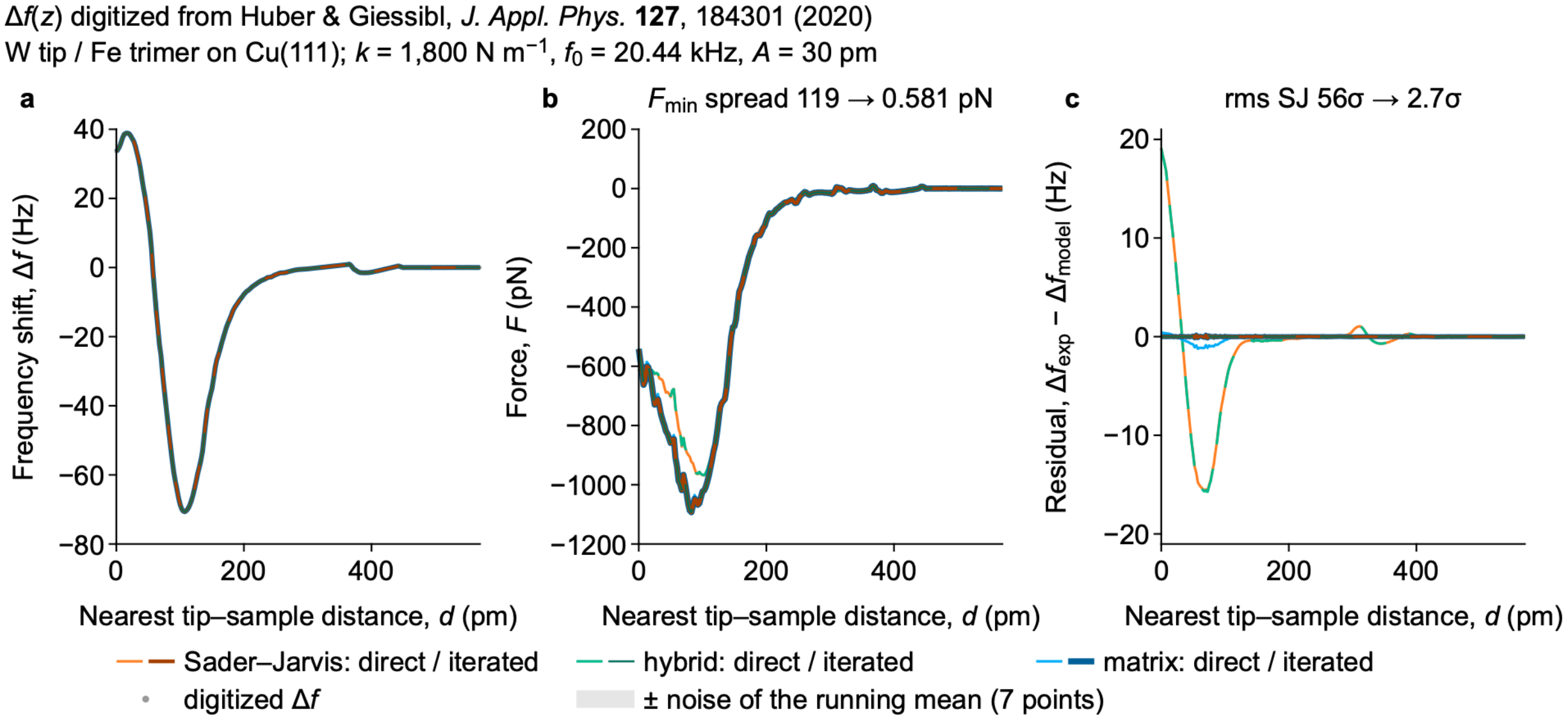

**Fig. R25 | W tip / Fe trimer on Cu(111).** Panels as in Fig. R5. Frequency-shift curve digitized from Fig. 3 of [R20]; $k$ = 1,800 N $m^{-1}$, $f_0$ = 20.44 kHz, $A$ = 30 pm. Spread of the three force minima 119 → 0.58 pN; Sader-Jarvis closure 56.1 → 2.69 $\sigma$.

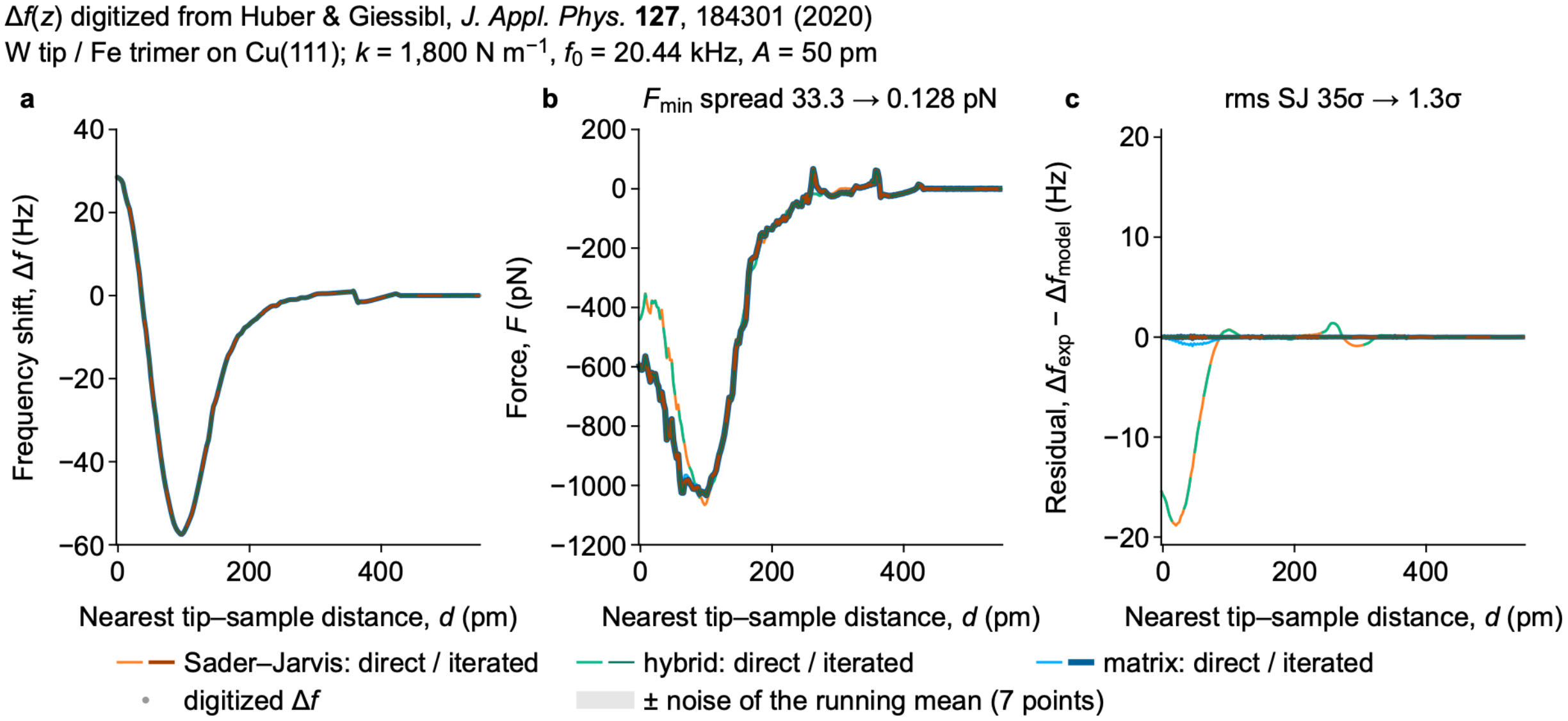

**Fig. R26 | W tip / Fe trimer on Cu(111).** Panels as in Fig. R5. Frequency-shift curve digitized from Fig. 3 of [R20]; $k$ = 1,800 N $m^{-1}$, $f_0$ = 20.44 kHz, $A$ = 50 pm. Spread of the three force minima 33.3 → 0.13 pN; Sader-Jarvis closure 35.0 → 1.34 $\sigma$.

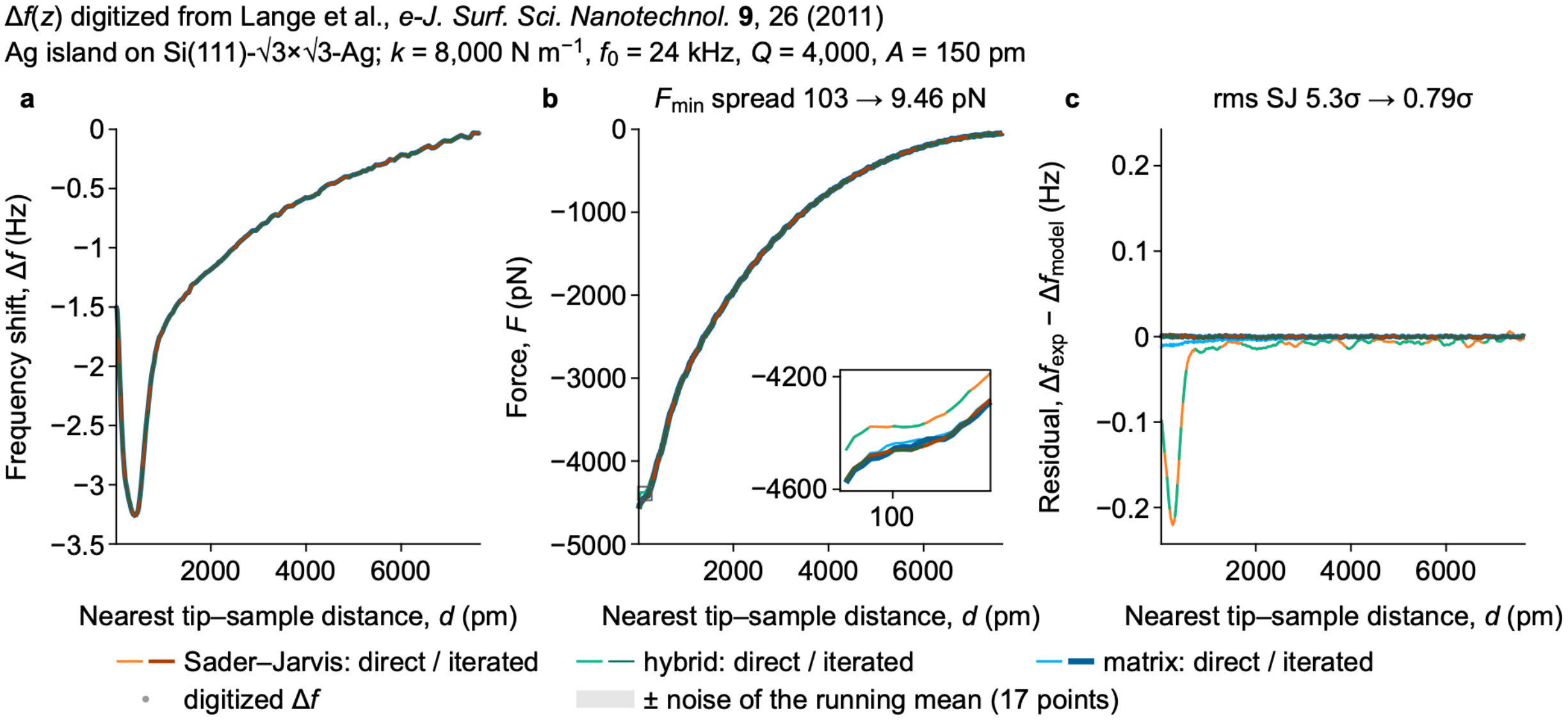

**Fig. R27 | Ag island on Si(111)-√3×√3-Ag.** Panels as in Fig. R5. Frequency-shift curve digitized from Fig. 2 of [R21]; $k$ = 8,000 N $m^{-1}$, $f_0$ = 24 kHz, $Q$ = 4,000, $A$ = 150 pm. Spread of the three force minima 103 → 9.46 pN; Sader-Jarvis closure 5.30 → 0.79 $\sigma$.

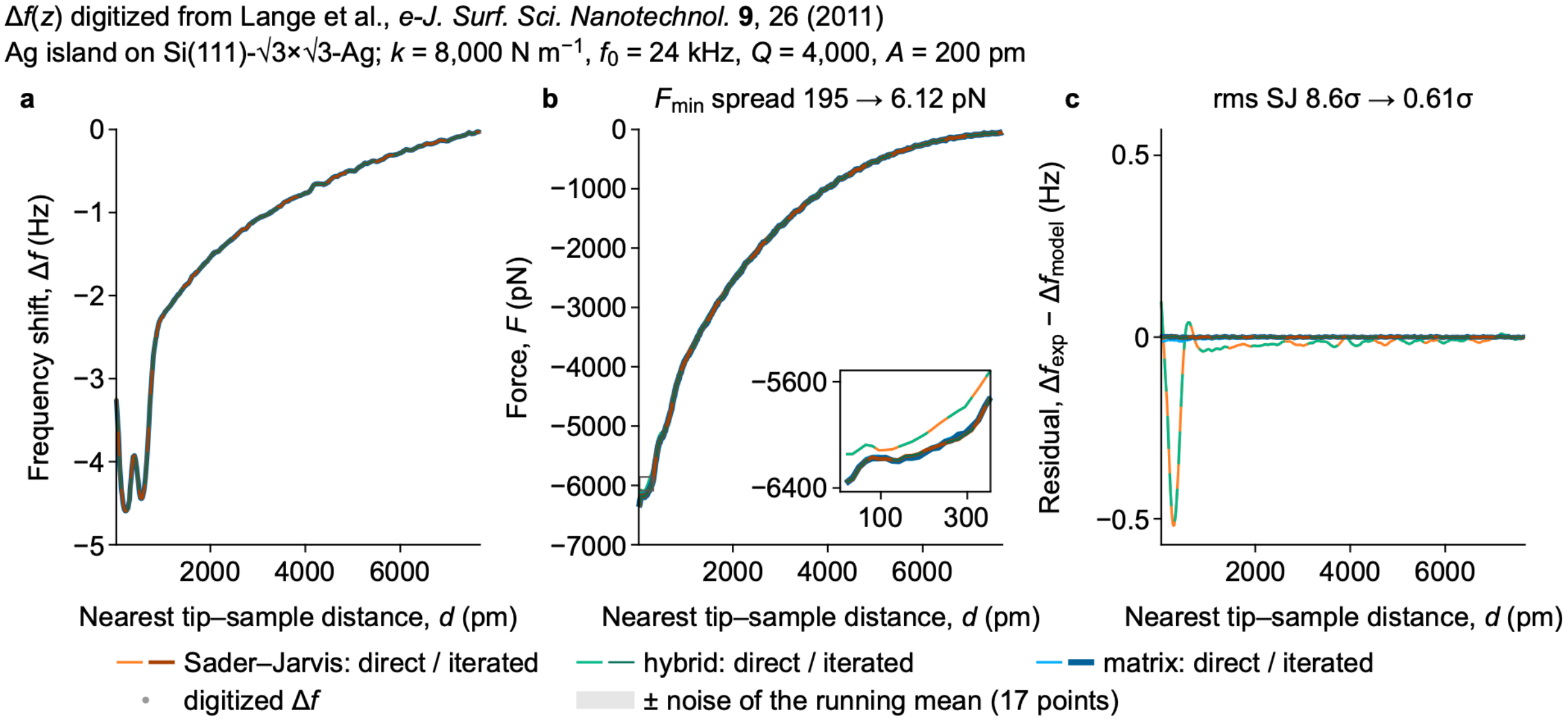

**Fig. R28 | Ag island on Si(111)-√3×√3-Ag.** Panels as in Fig. R5. Frequency-shift curve digitized from Fig. 3 of [R21]; $k$ = 8,000 N $m^{-1}$, $f_0$ = 24 kHz, $Q$ = 4,000, $A$ = 200 pm. Spread of the three force minima 195 → 6.12 pN; Sader-Jarvis closure 8.63 → 0.61 $\sigma$.

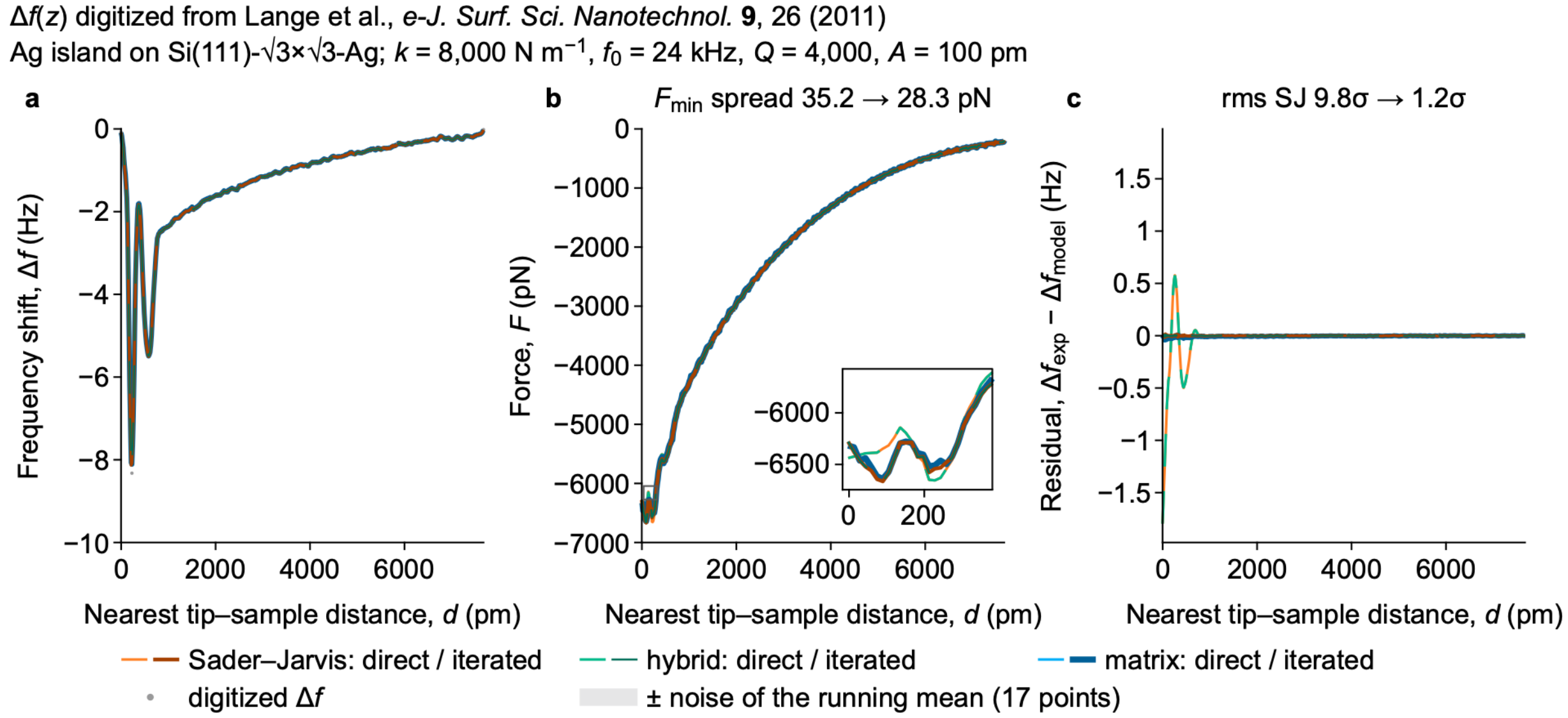

**Fig. R29 | Ag island on Si(111)-√3×√3-Ag.** Panels as in Fig. R5. Frequency-shift curve digitized from Fig. 3 of [R21]; $k = 8,000$ N m$^{-1}$, $f_0 = 24$ kHz, $Q = 4,000$, $A = 100$ pm. Spread of the three force minima 35.2 → 28.3 pN; Sader-Jarvis closure 9.81 → 1.23 $\sigma$.

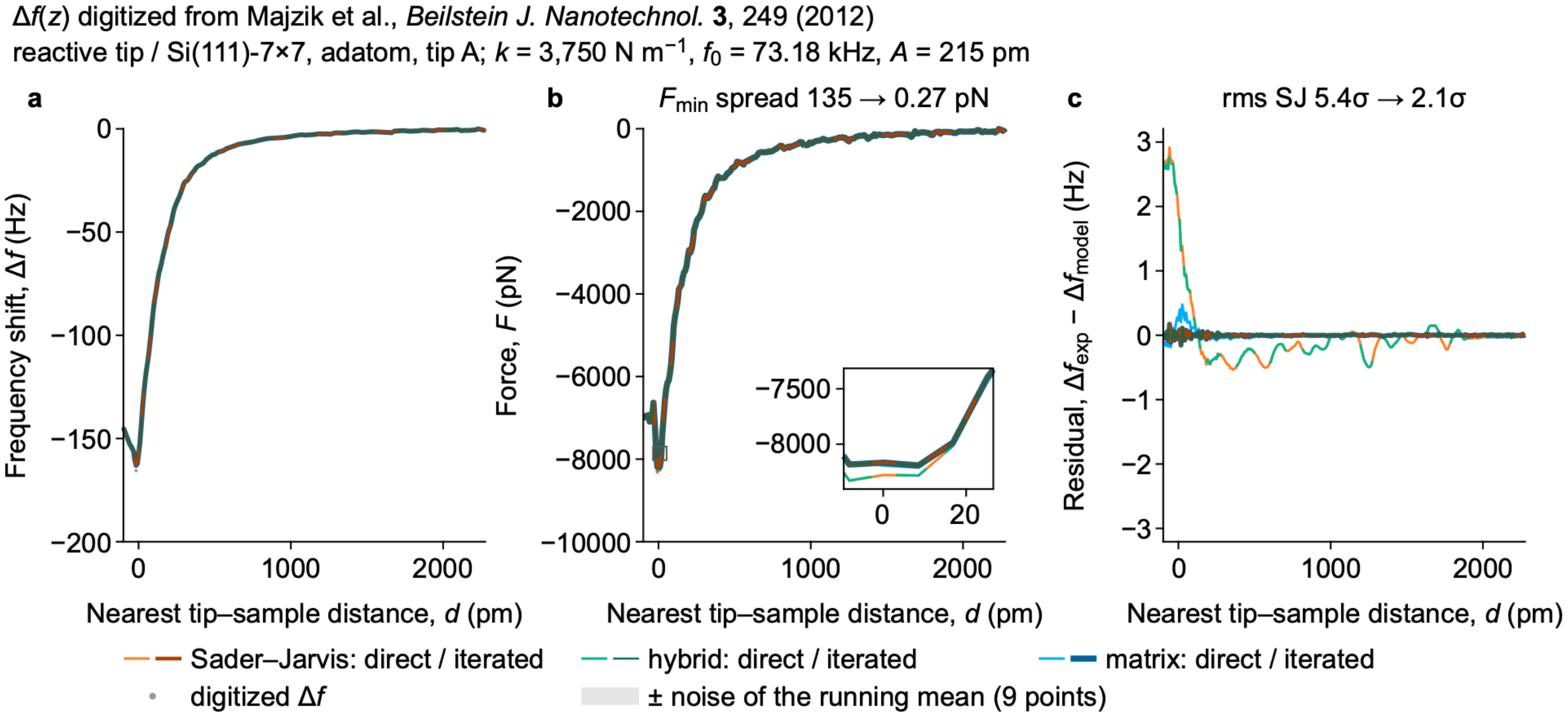

**Fig. R30 | Reactive tip / Si(111)-7×7, adatom, tip A.** Panels as in Fig. R5. Frequency-shift curve digitized from Fig. 10 of [R15]; $k = 3,750$ N m$^{-1}$, $f_0 = 73.18$ kHz, $A = 215$ pm. Spread of the three force minima 135 → 0.27 pN; Sader-Jarvis closure 5.45 → 2.12 $\sigma$.

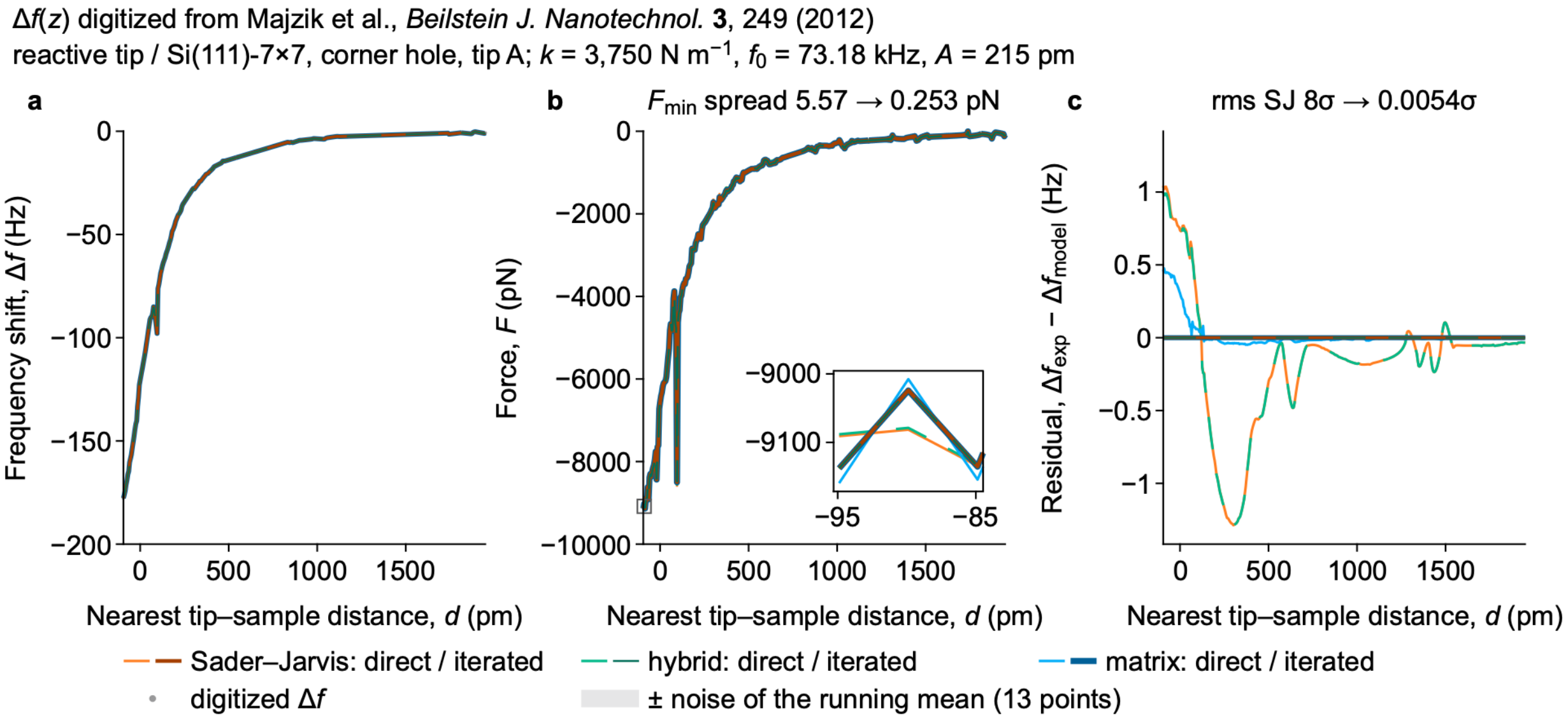

**Fig. R31 | Reactive tip / Si(111)-7×7, corner hole, tip A.** Panels as in Fig. R5. Frequency-shift curve digitized from Fig. 10 of [R15]; $k = 3{,}750$ N m$^{-1}$, $f_0 = 73.18$ kHz, $A = 215$ pm. Spread of the three force minima 5.57 → 0.25 pN; Sader-Jarvis closure 7.96 → 0.0054 $\sigma$.

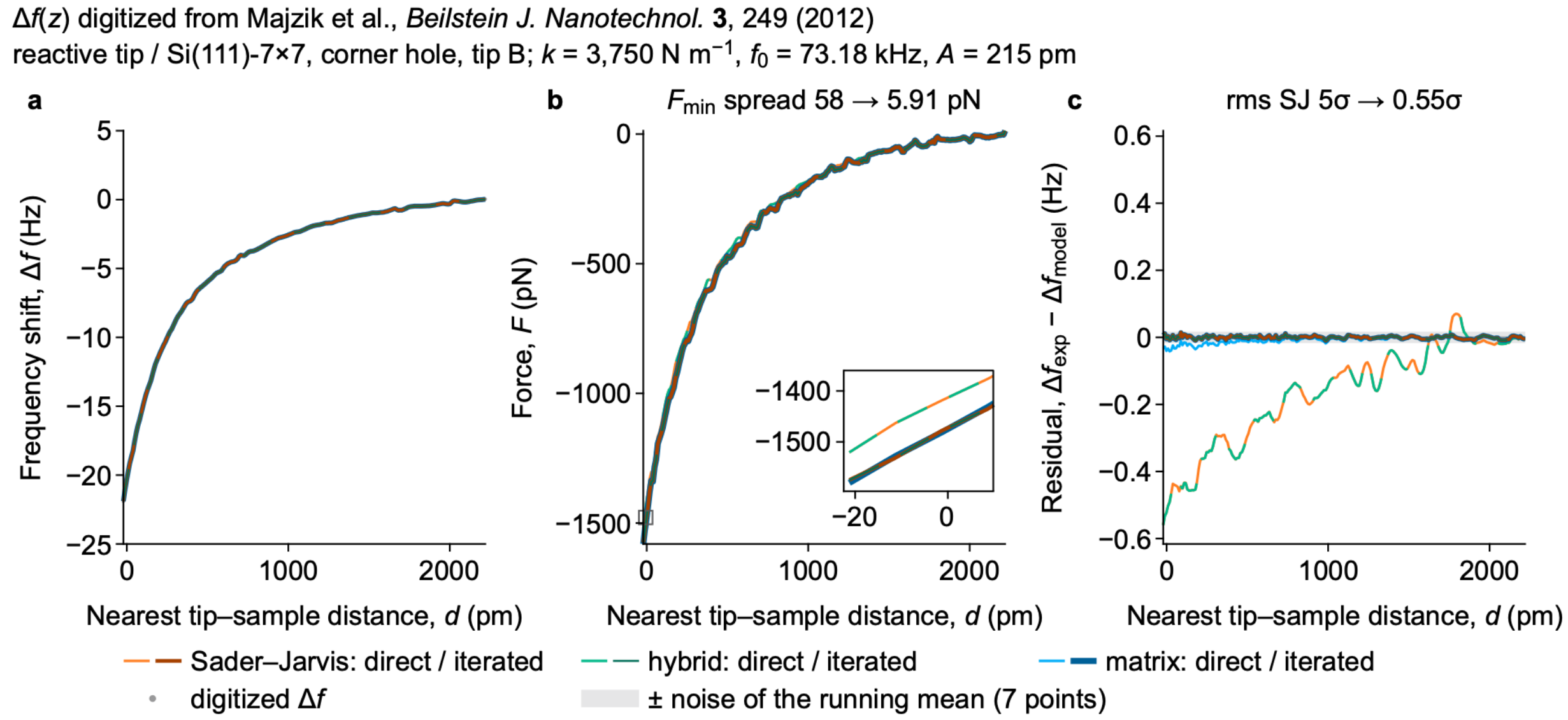

**Fig. R32 | Reactive tip / Si(111)-7×7, corner hole, tip B.** Panels as in Fig. R5. Frequency-shift curve digitized from Fig. 10 of [R15]; $k = 3{,}750$ N m$^{-1}$, $f_0 = 73.18$ kHz, $A = 215$ pm. Spread of the three force minima 58.0 → 5.91 pN; Sader-Jarvis closure 5.04 → 0.55 $\sigma$.

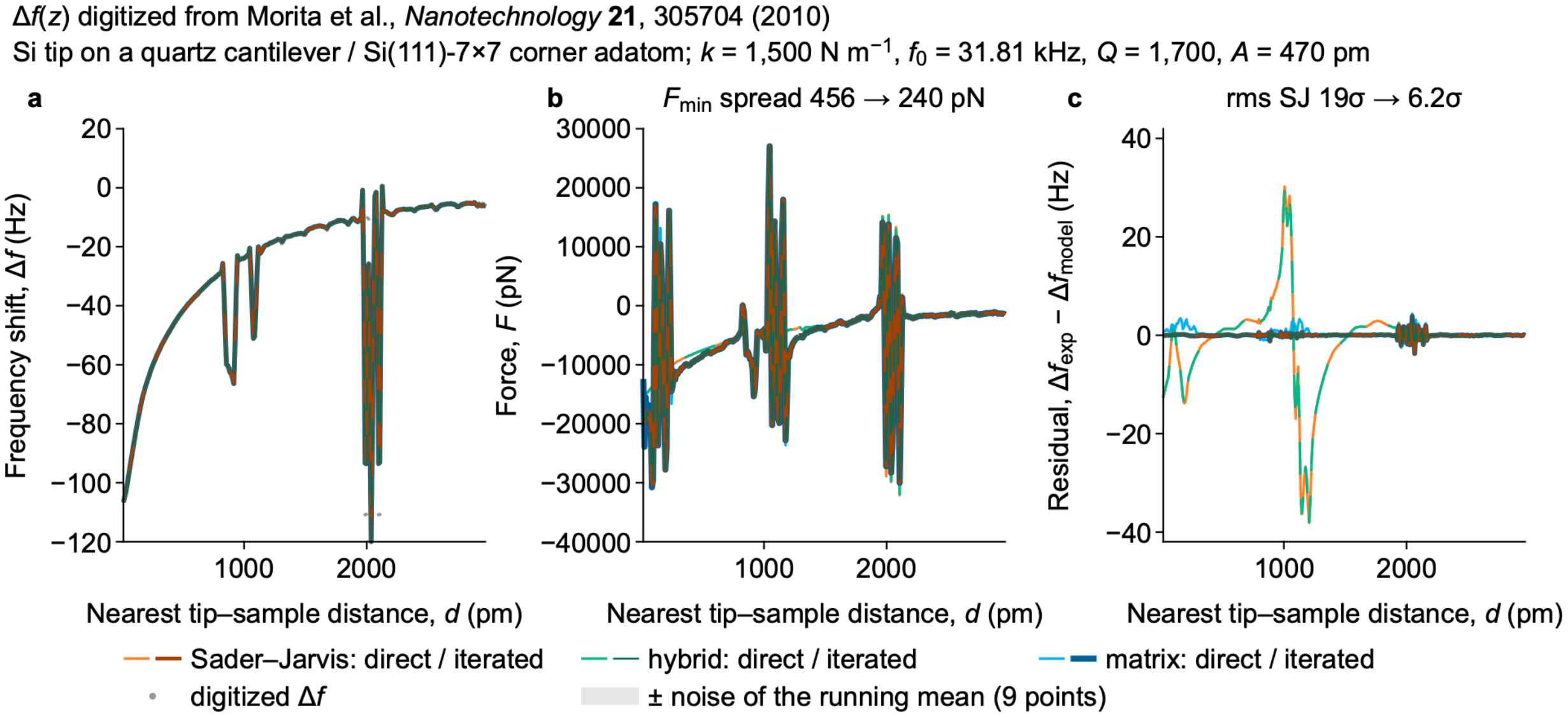

**Fig. R33 | Si tip on a quartz cantilever / Si(111)-7×7 corner adatom.** Panels as in Fig. R5. Frequency-shift curve digitized from Fig. 3 of [R22]; $k = 1,500$ N $m^{-1}$, $f_0 = 31.81$ kHz, $Q = 1,700$, $A = 470$ pm. Spread of the three force minima 456 → 240 pN; Sader-Jarvis closure 18.7 → 6.23 $\sigma$.

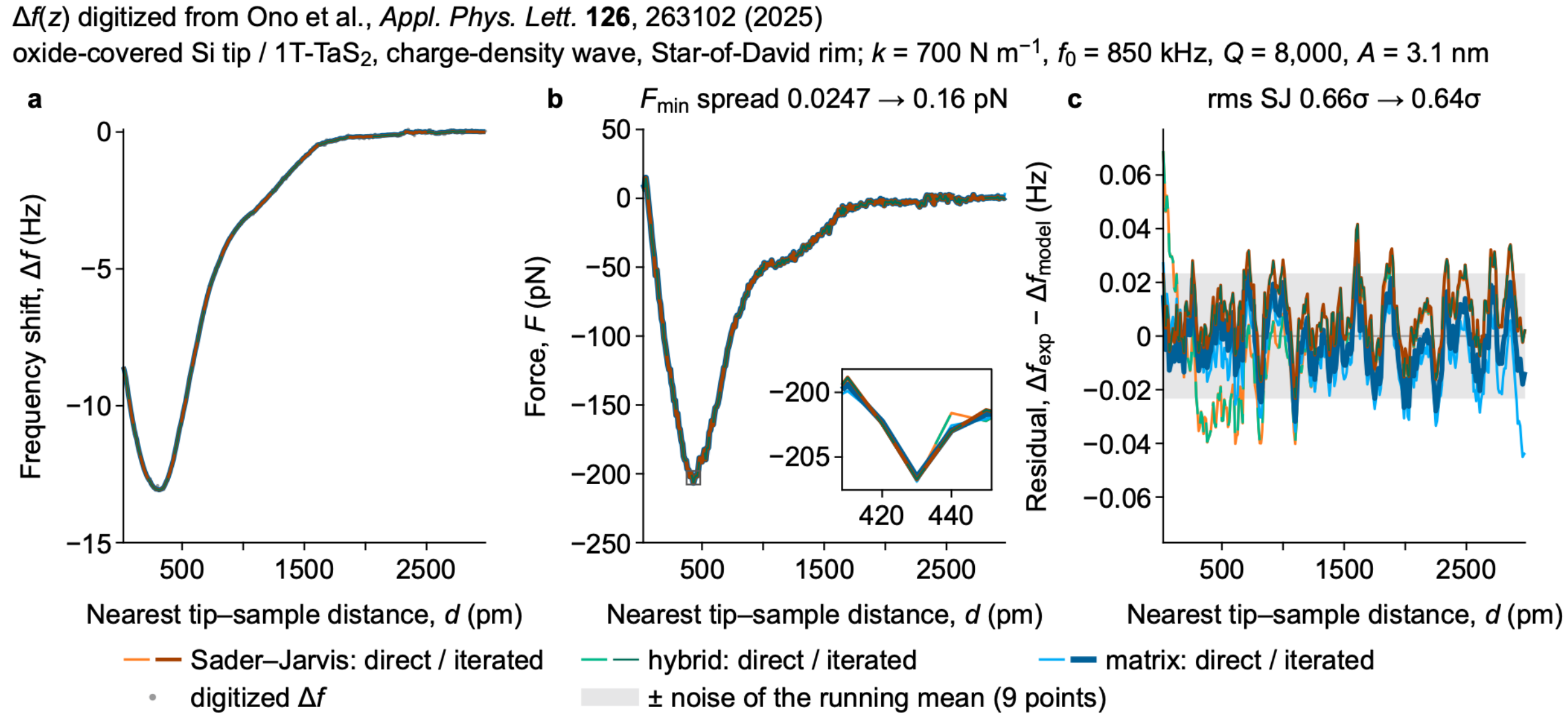

**Fig. R34 | Oxide-covered Si tip / 1T-$TaS_2$, charge-density wave, Star-of-David rim.** Panels as in Fig. R5. Frequency-shift curve digitized from Fig. 3 of [R23]; $k = 700$ N $m^{-1}$, $f_0 = 850$ kHz, $Q = 8,000$, $A = 3.1$ nm. Spread of the three force minima 0.025 → 0.16 pN; Sader-Jarvis closure 0.66 → 0.64 $\sigma$.

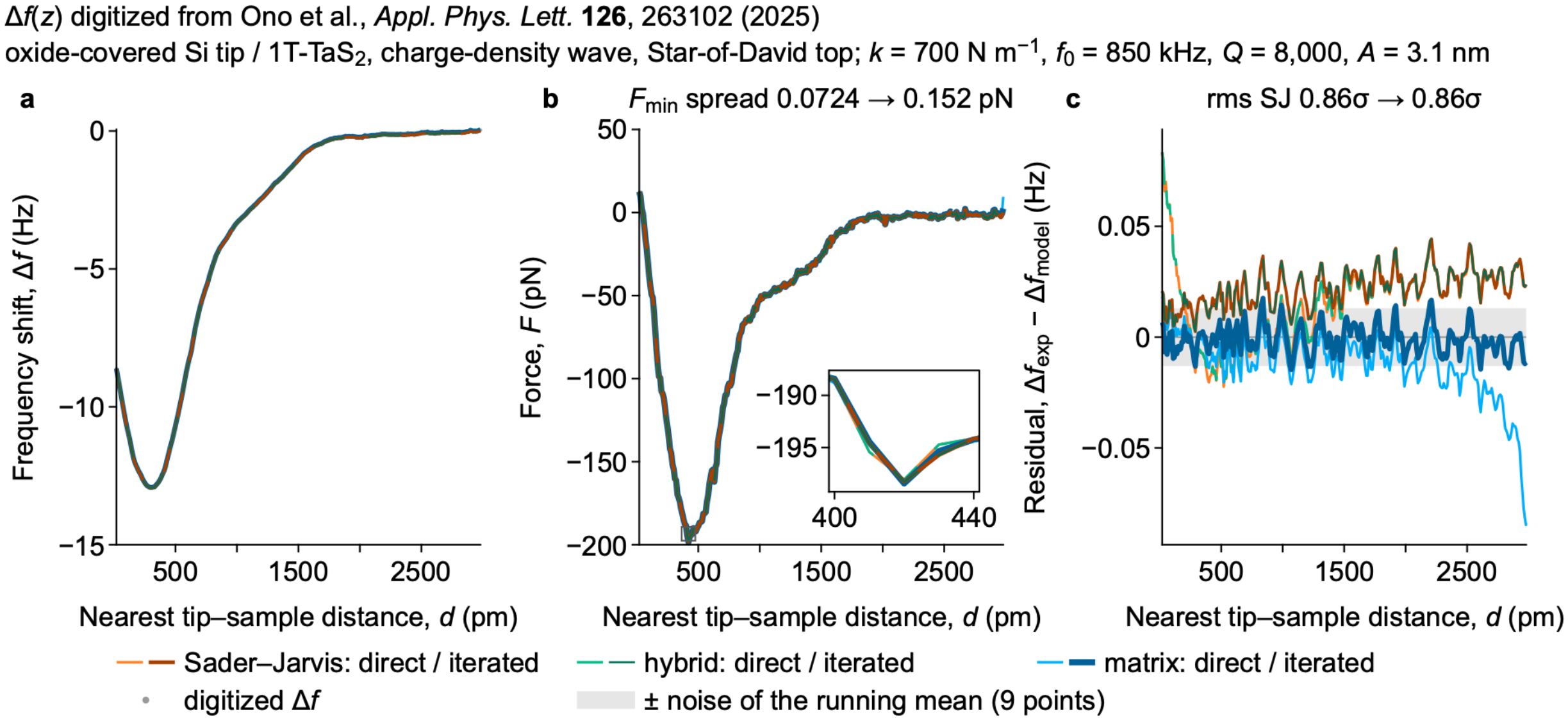

**Fig. R35 | Oxide-covered Si tip / 1T-$TaS_2$, charge-density wave, Star-of-David top.** Panels as in Fig. R5. Frequency-shift curve digitized from Fig. 3 of [R23]; $k = 700$ N $m^{-1}$, $f_0 = 850$ kHz, $Q = 8,000$, $A = 3.1$ nm. Spread of the three force minima 0.072 → 0.15 pN; Sader-Jarvis closure 0.86 → 0.86 $\sigma$.

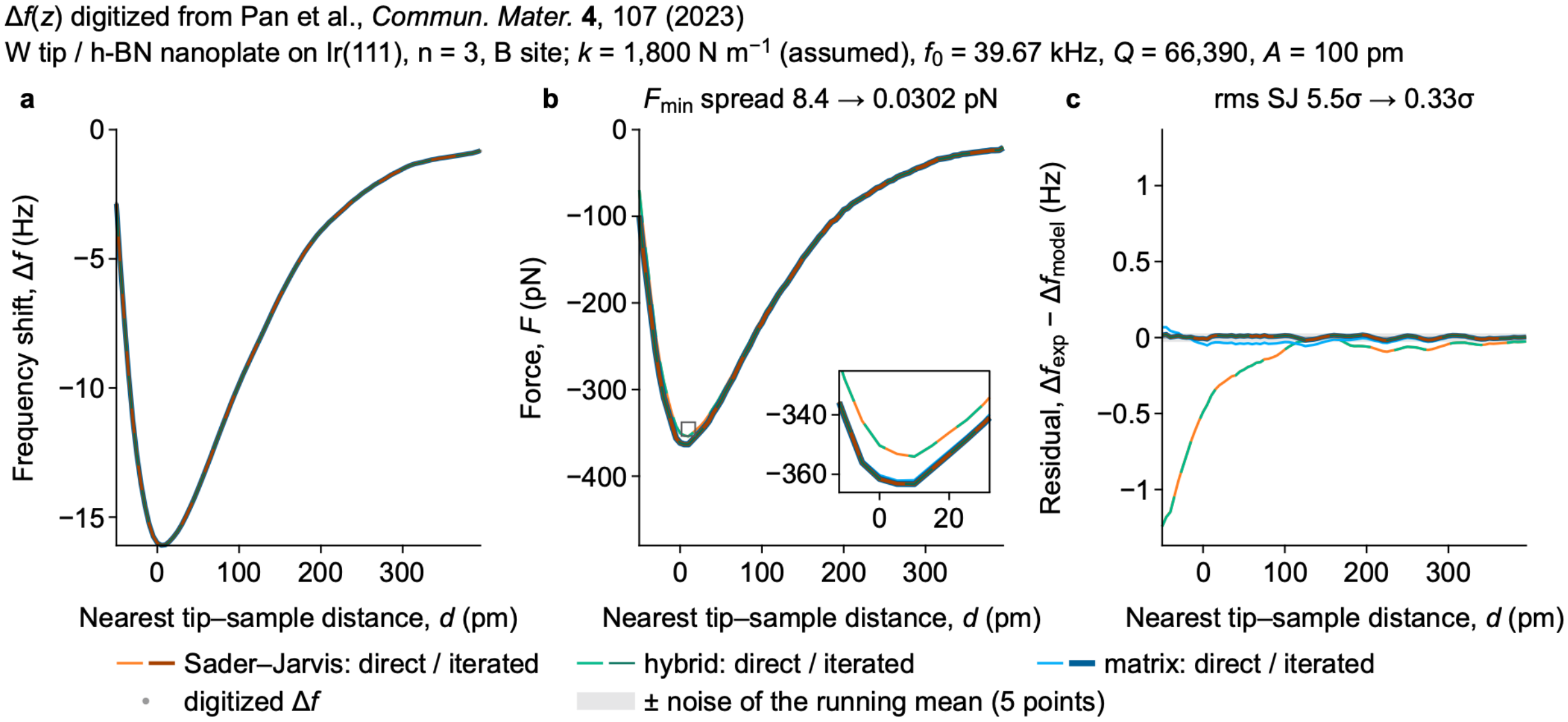

**Fig. R36 | W tip / h-BN nanoplate on Ir(111), n = 3, B site.** Panels as in Fig. R5. Frequency-shift curve digitized from Fig. 3a of [R24]; $k = 1,800$ N $m^{-1}$ (assumed), $f_0 = 39.67$ kHz, $Q = 66,390$, $A = 100$ pm. Spread of the three force minima 8.40 → 0.03 pN; Sader-Jarvis closure 5.53 → 0.33 $\sigma$.

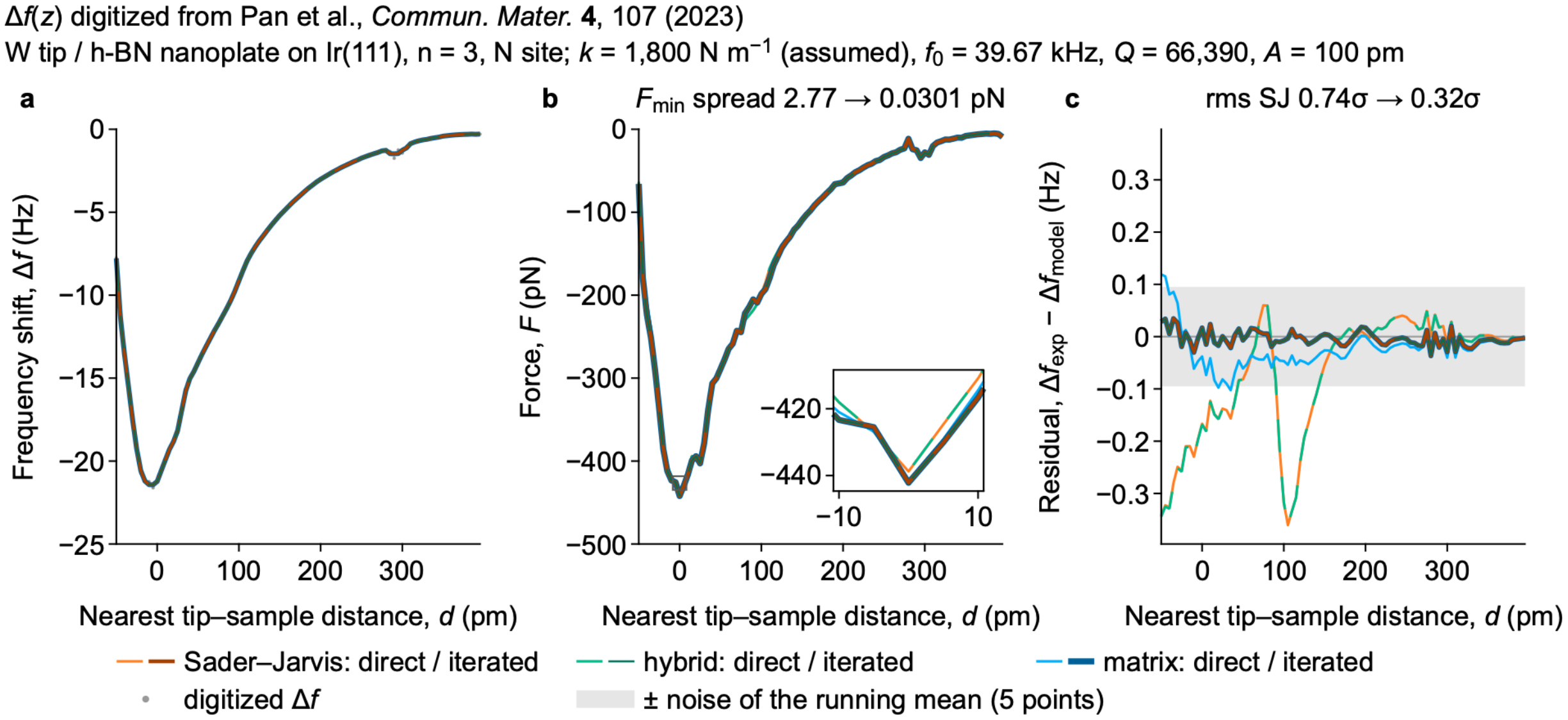

**Fig. R37 | W tip / h-BN nanoplate on Ir(111), n = 3, N site.** Panels as in Fig. R5. Frequency-shift curve digitized from Fig. 3a of [R24]; $k$ = 1,800 N $m^{-1}$ (assumed), $f_0$ = 39.67 kHz, $Q$ = 66,390, $A$ = 100 pm. Spread of the three force minima 2.77 → 0.03 pN; Sader-Jarvis closure 0.74 → 0.32 $\sigma$.

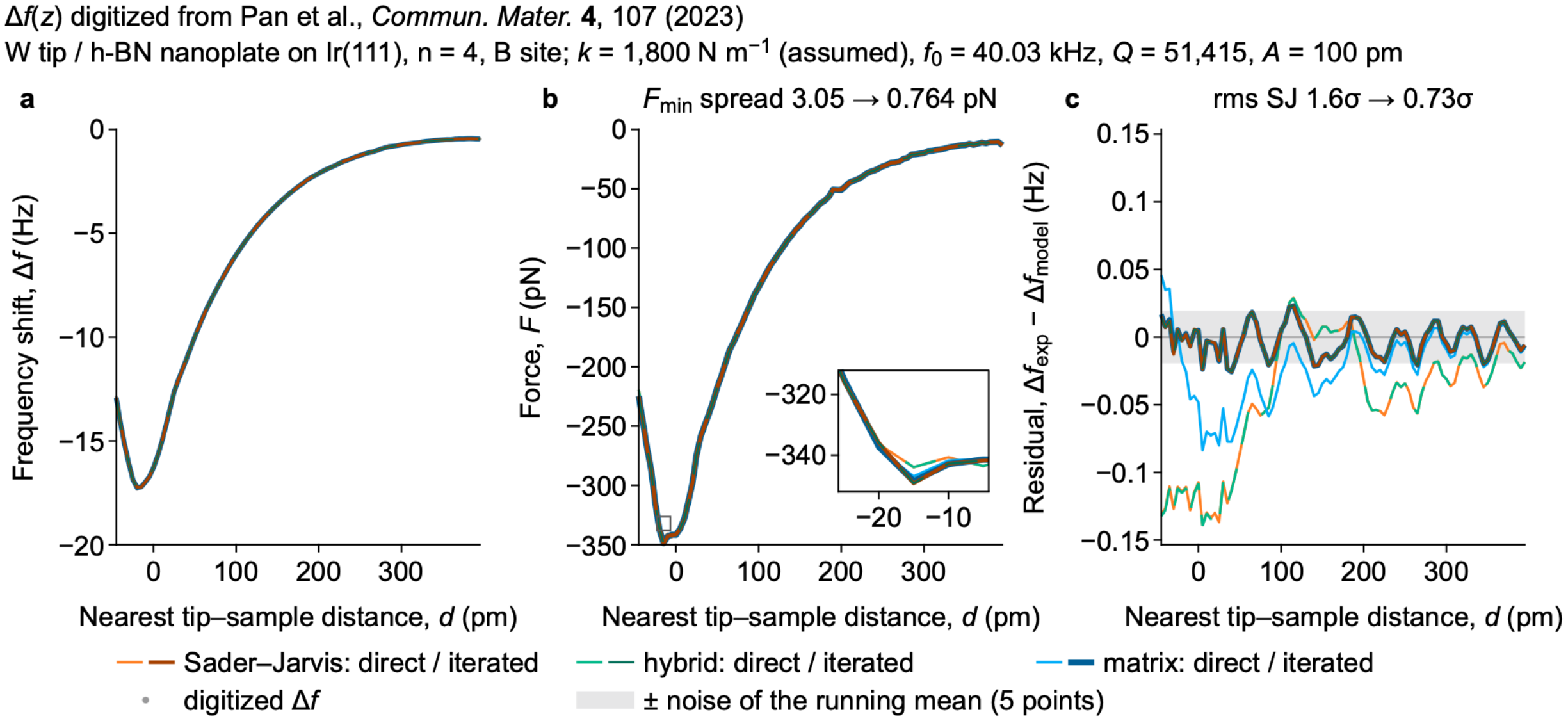

**Fig. R38 | W tip / h-BN nanoplate on Ir(111), n = 4, B site.** Panels as in Fig. R5. Frequency-shift curve digitized from Fig. 3a of [R24]; $k$ = 1,800 N $m^{-1}$ (assumed), $f_0$ = 40.03 kHz, $Q$ = 51,415, $A$ = 100 pm. Spread of the three force minima 3.05 → 0.76 pN; Sader-Jarvis closure 1.63 → 0.73 $\sigma$.

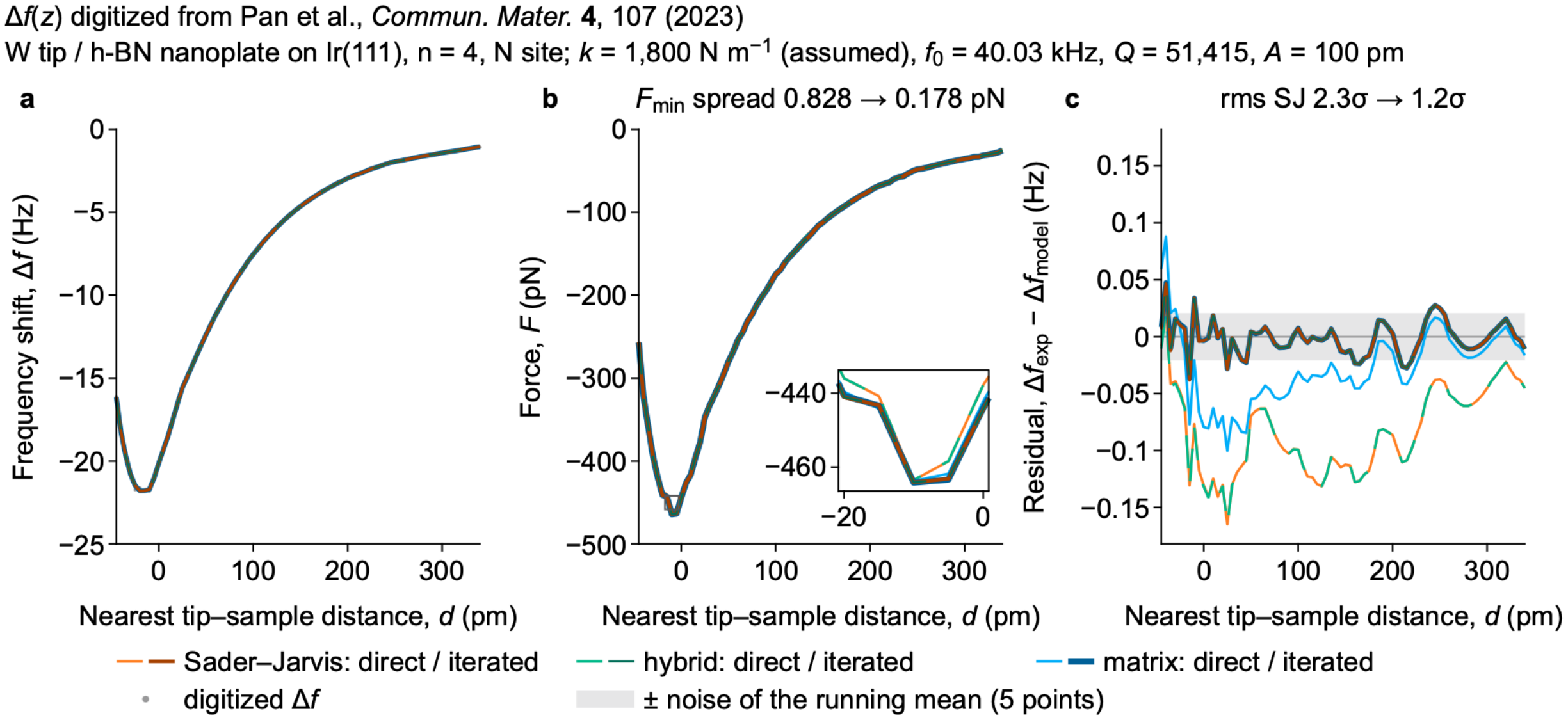

**Fig. R39 | W tip / h-BN nanoplate on Ir(111), n = 4, N site.** Panels as in Fig. R5. Frequency-shift curve digitized from Fig. 3a of [R24]; $k$ = 1,800 N $m^{-1}$ (assumed), $f_0$ = 40.03 kHz, $Q$ = 51,415, $A$ = 100 pm. Spread of the three force minima 0.83 → 0.18 pN; Sader-Jarvis closure 2.29 → 1.17 $\sigma$.

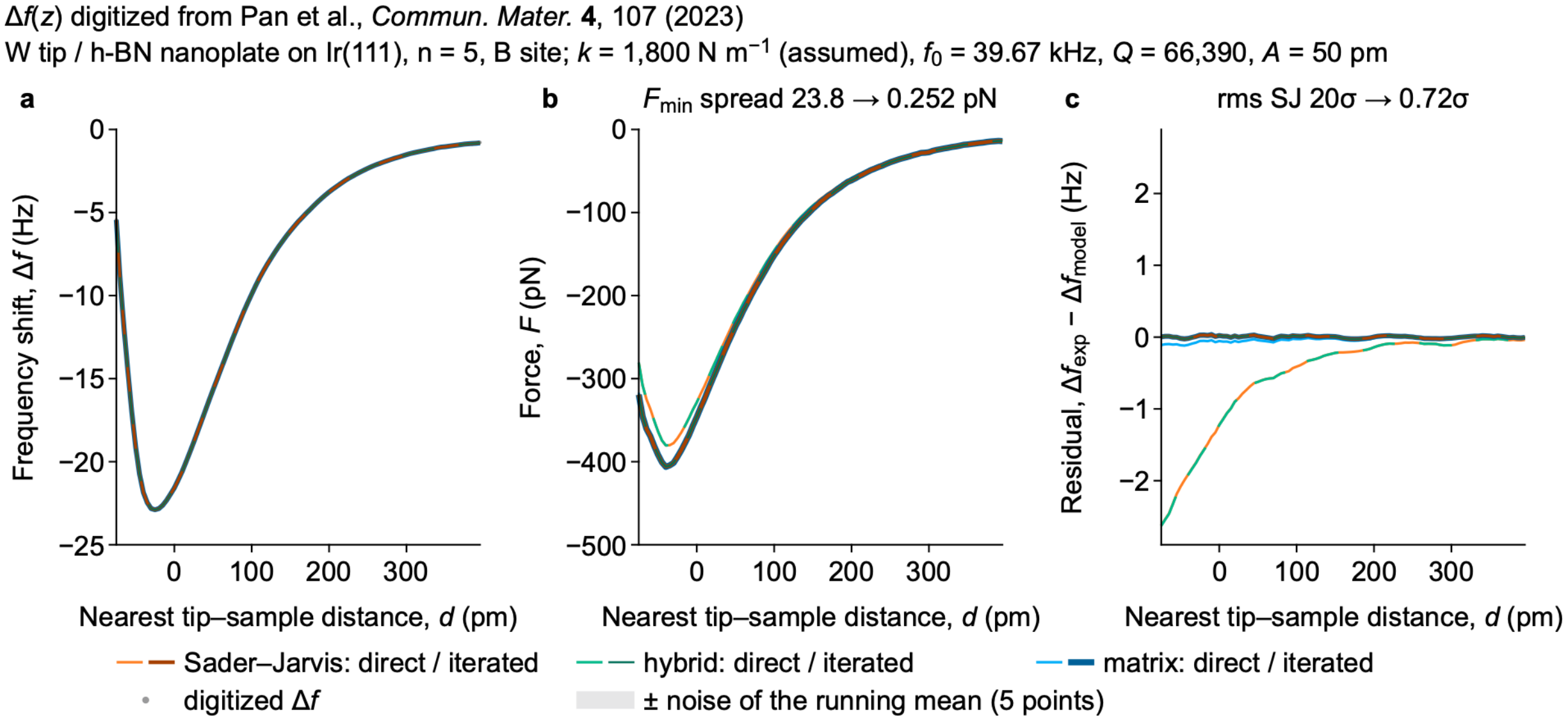

**Fig. R40 | W tip / h-BN nanoplate on Ir(111), n = 5, B site.** Panels as in Fig. R5. Frequency-shift curve digitized from Fig. 3a of [R24]; $k$ = 1,800 N $m^{-1}$ (assumed), $f_0$ = 39.67 kHz, $Q$ = 66,390, $A$ = 50 pm. Spread of the three force minima 23.8 → 0.25 pN; Sader-Jarvis closure 20.4 → 0.72 $\sigma$.

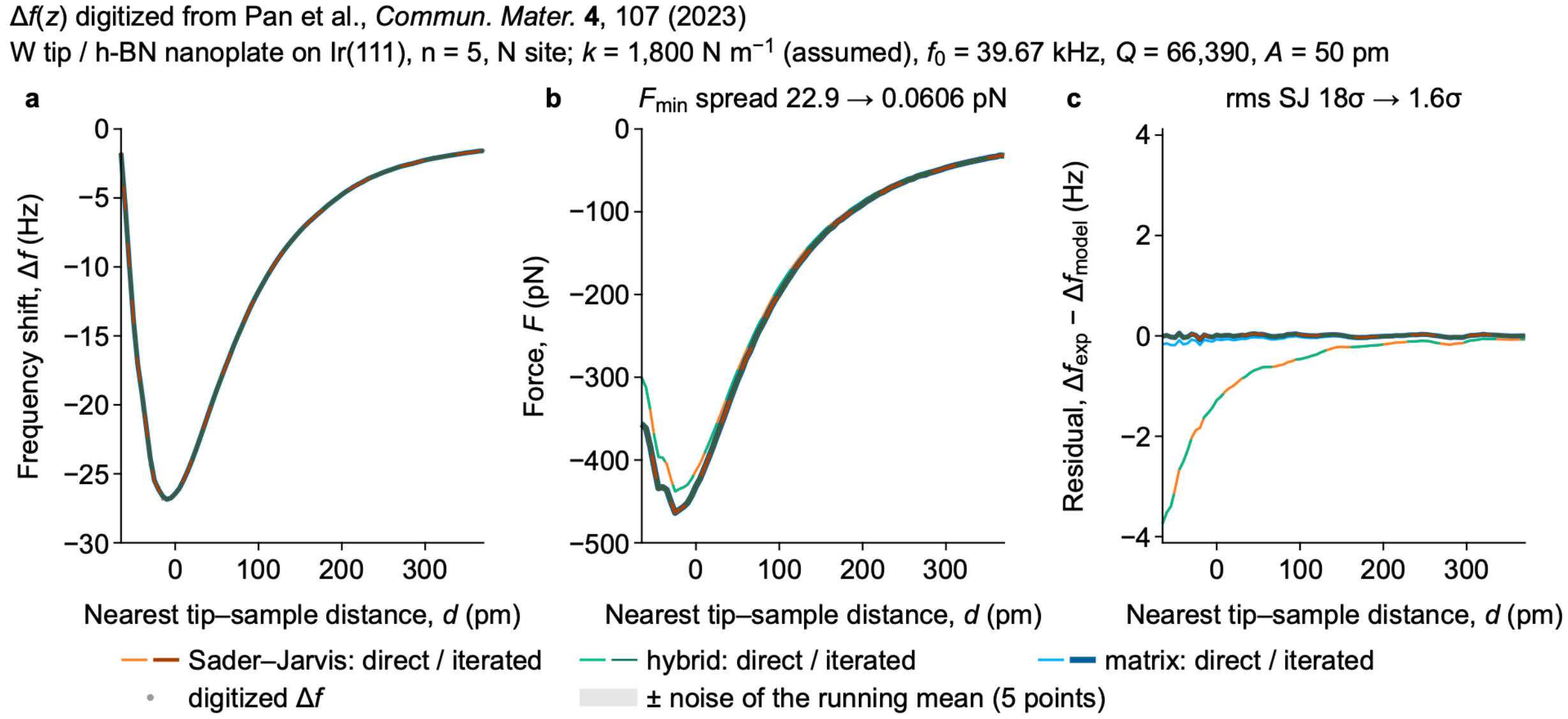

**Fig. R41 | W tip / h-BN nanoplate on Ir(111), n = 5, N site.** Panels as in Fig. R5. Frequency-shift curve digitized from Fig. 3a of [R24]; $k$ = 1,800 N $m^{-1}$ (assumed), $f_0$ = 39.67 kHz, $Q$ = 66,390, $A$ = 50 pm. Spread of the three force minima 22.9 → 0.061 pN; Sader-Jarvis closure 18.4 → 1.61 $\sigma$.

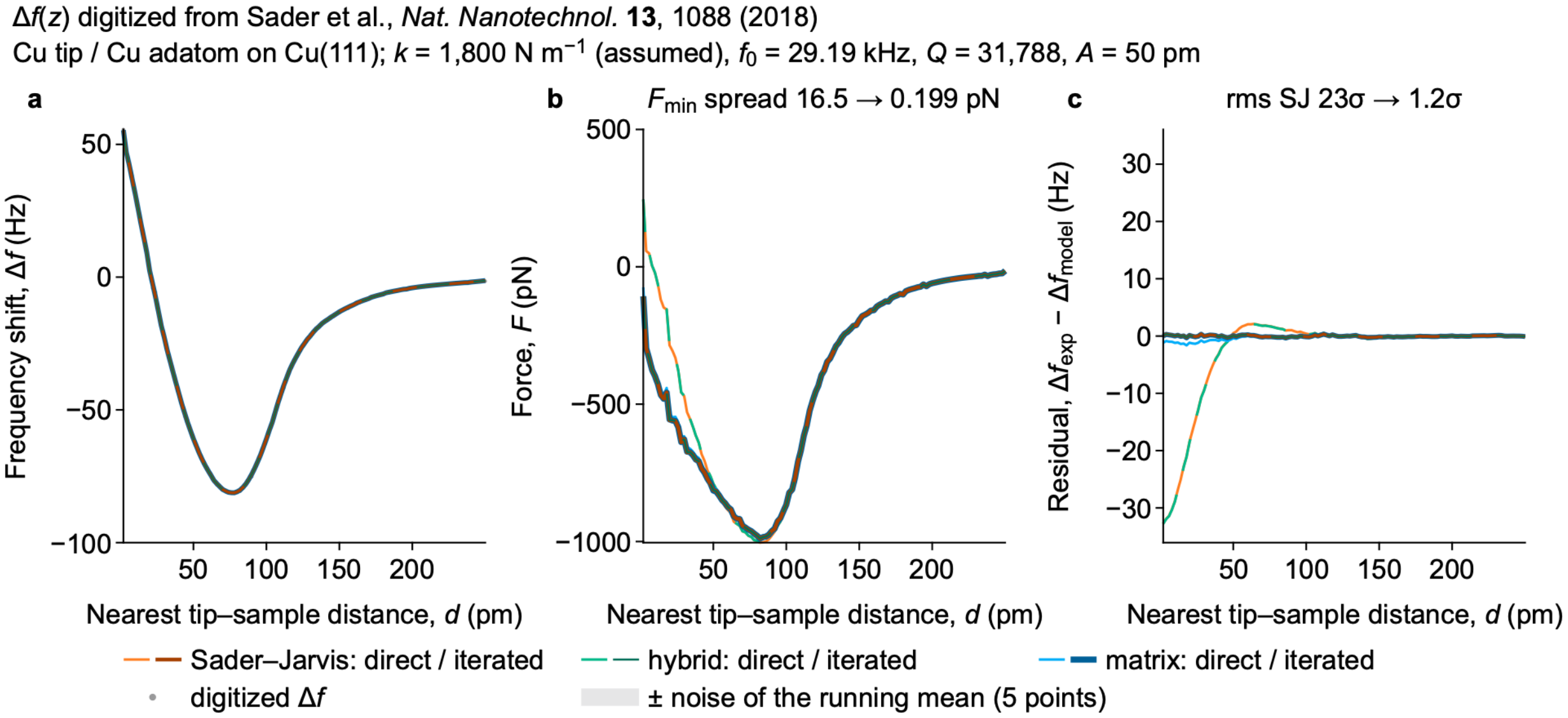

**Fig. R42 | Cu tip / Cu adatom on Cu(111).** Panels as in Fig. R5. Frequency-shift curve digitized from Fig. 4b of [R25]; $k$ = 1,800 N $m^{-1}$ (assumed), $f_0$ = 29.19 kHz, $Q$ = 31,788, $A$ = 50 pm. Spread of the three force minima 16.5 → 0.2 pN; Sader-Jarvis closure 23.1 → 1.15 $\sigma$.

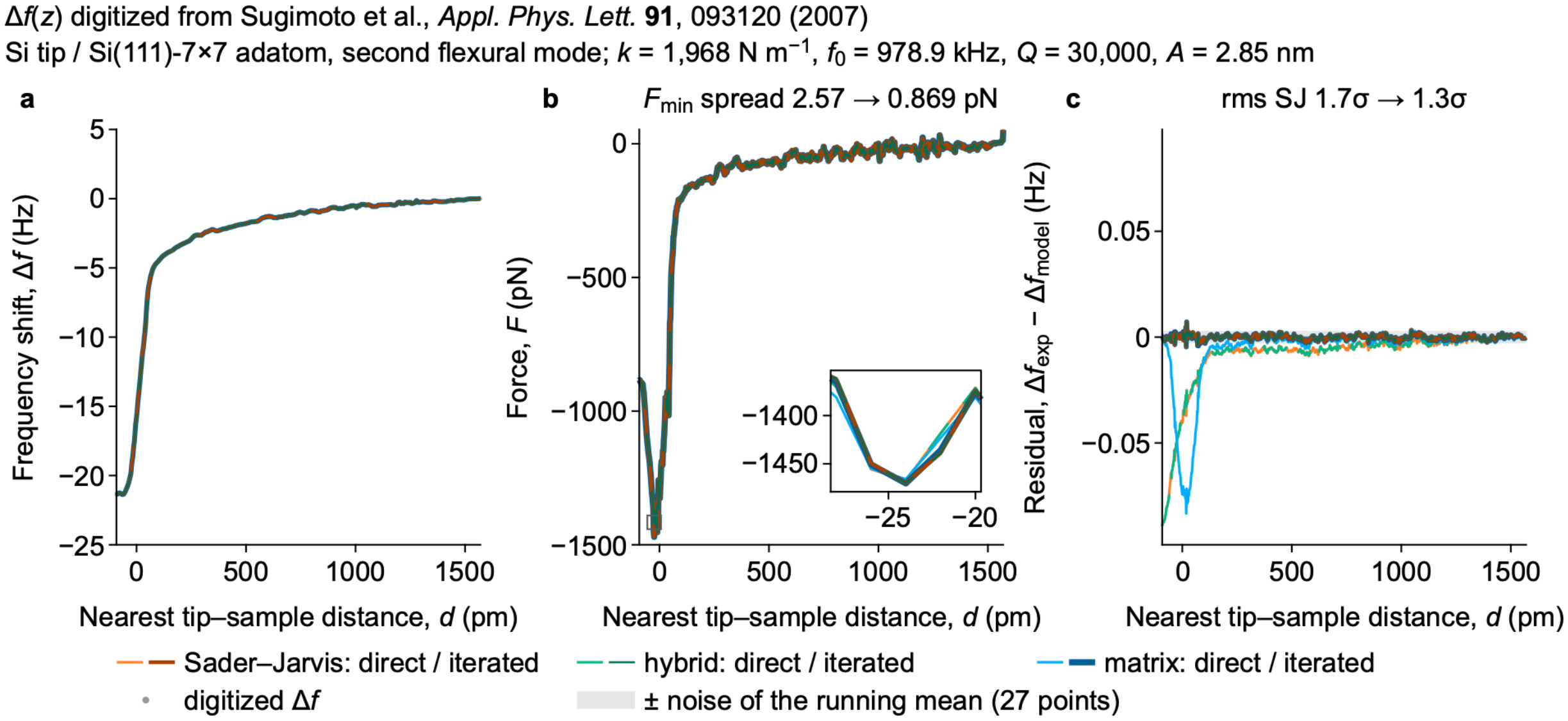

**Fig. R43 | Si tip / Si(111)-7×7 adatom, second flexural mode.** Panels as in Fig. R5. Frequency-shift curve digitized from Fig. 1 of [R26]; $k$ = 1,968 N $m^{-1}$, $f_0$ = 978.9 kHz, $Q$ = 30,000, $A$ = 2.85 nm. Spread of the three force minima 2.57 → 0.87 pN; Sader-Jarvis closure 1.66 → 1.26 $\sigma$.

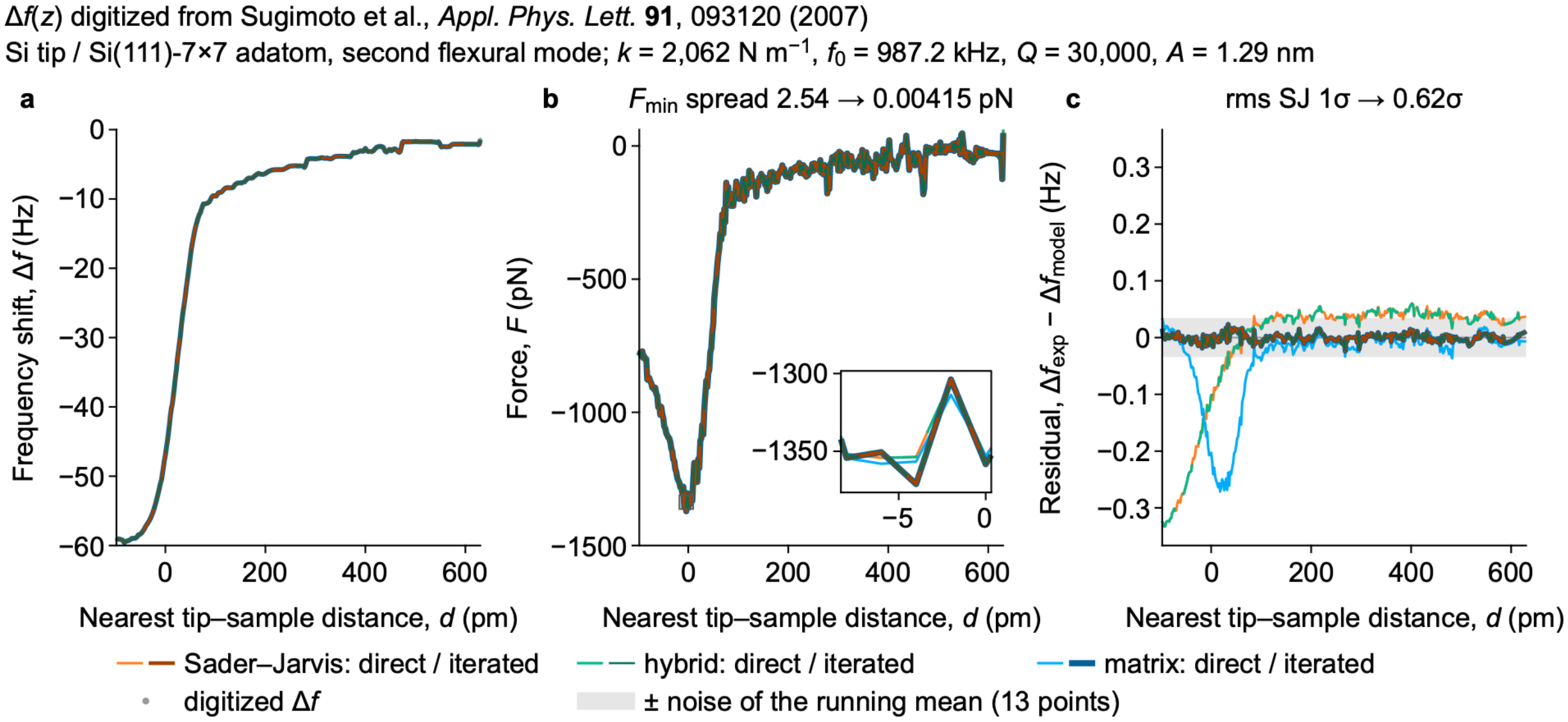

**Fig. R44 | Si tip / Si(111)-7×7 adatom, second flexural mode.** Panels as in Fig. R5. Frequency-shift curve digitized from Fig. 2 of [R26]; $k$ = 2,062 N $m^{-1}$, $f_0$ = 987.2 kHz, $Q$ = 30,000, $A$ = 1.29 nm. Spread of the three force minima 2.54 → 0.0041 pN; Sader-Jarvis closure 1.02 → 0.62 $\sigma$.

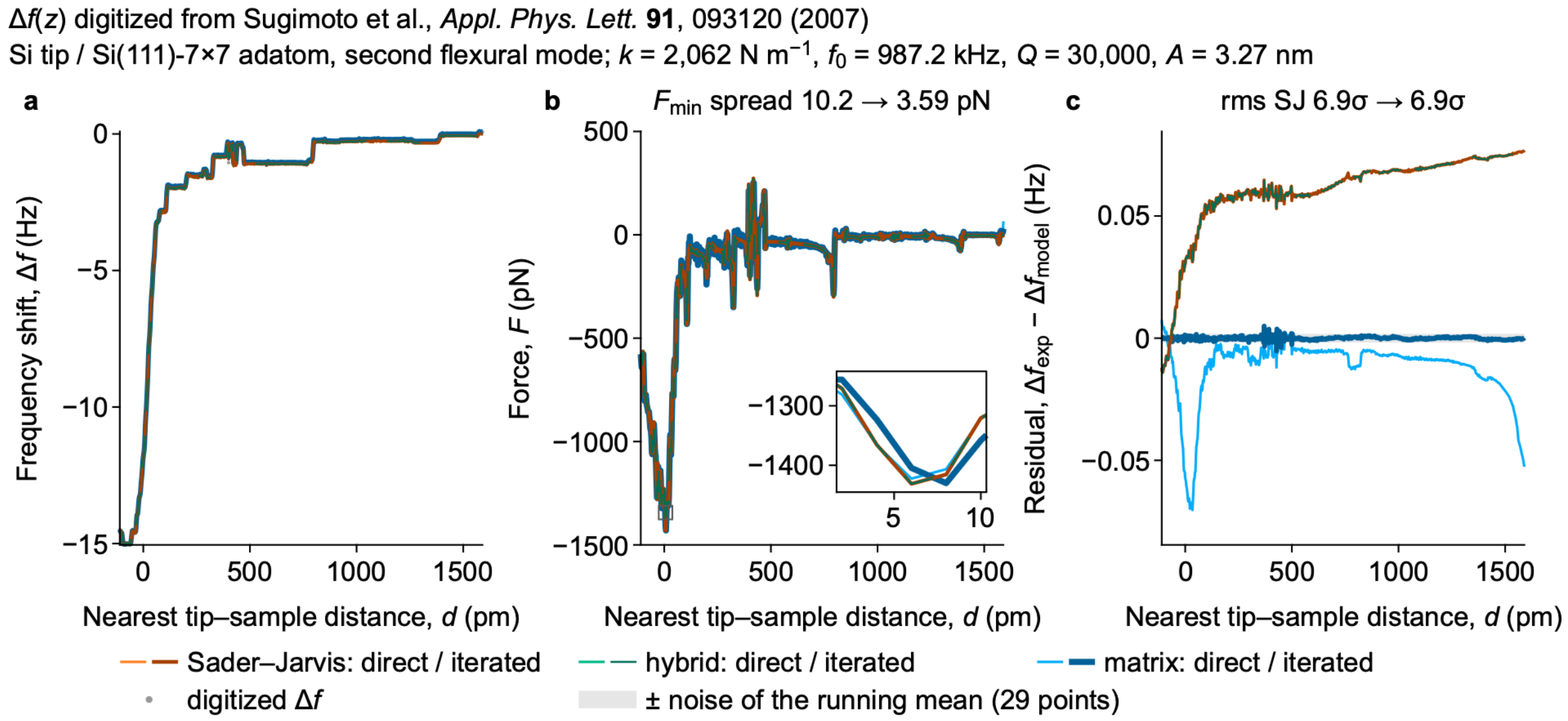

**Fig. R45 | Si tip / Si(111)-7×7 adatom, second flexural mode.** Panels as in Fig. R5. Frequency-shift curve digitized from Fig. 2 of [R26]; $k$ = 2,062 N $m^{-1}$, $f_0$ = 987.2 kHz, $Q$ = 30,000, $A$ = 3.27 nm. Spread of the three force minima 10.2 → 3.59 pN; Sader-Jarvis closure 6.95 → 6.95 $\sigma$.

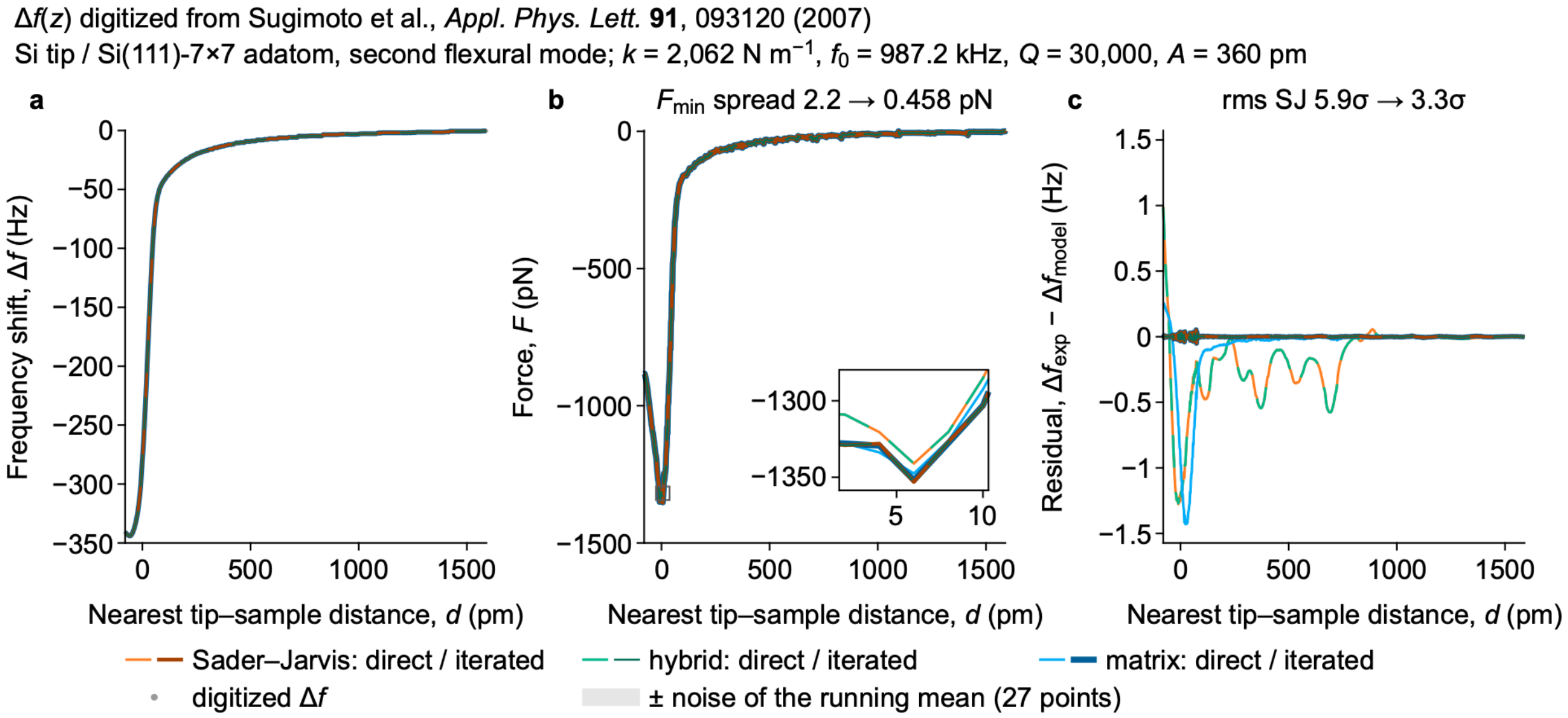

**Fig. R46 | Si tip / Si(111)-7×7 adatom, second flexural mode.** Panels as in Fig. R5. Frequency-shift curve digitized from Fig. 2 of [R26]; $k$ = 2,062 N $m^{-1}$, $f_0$ = 987.2 kHz, $Q$ = 30,000, $A$ = 360 pm. Spread of the three force minima 2.20 → 0.46 pN; Sader-Jarvis closure 5.94 → 3.29 $\sigma$.

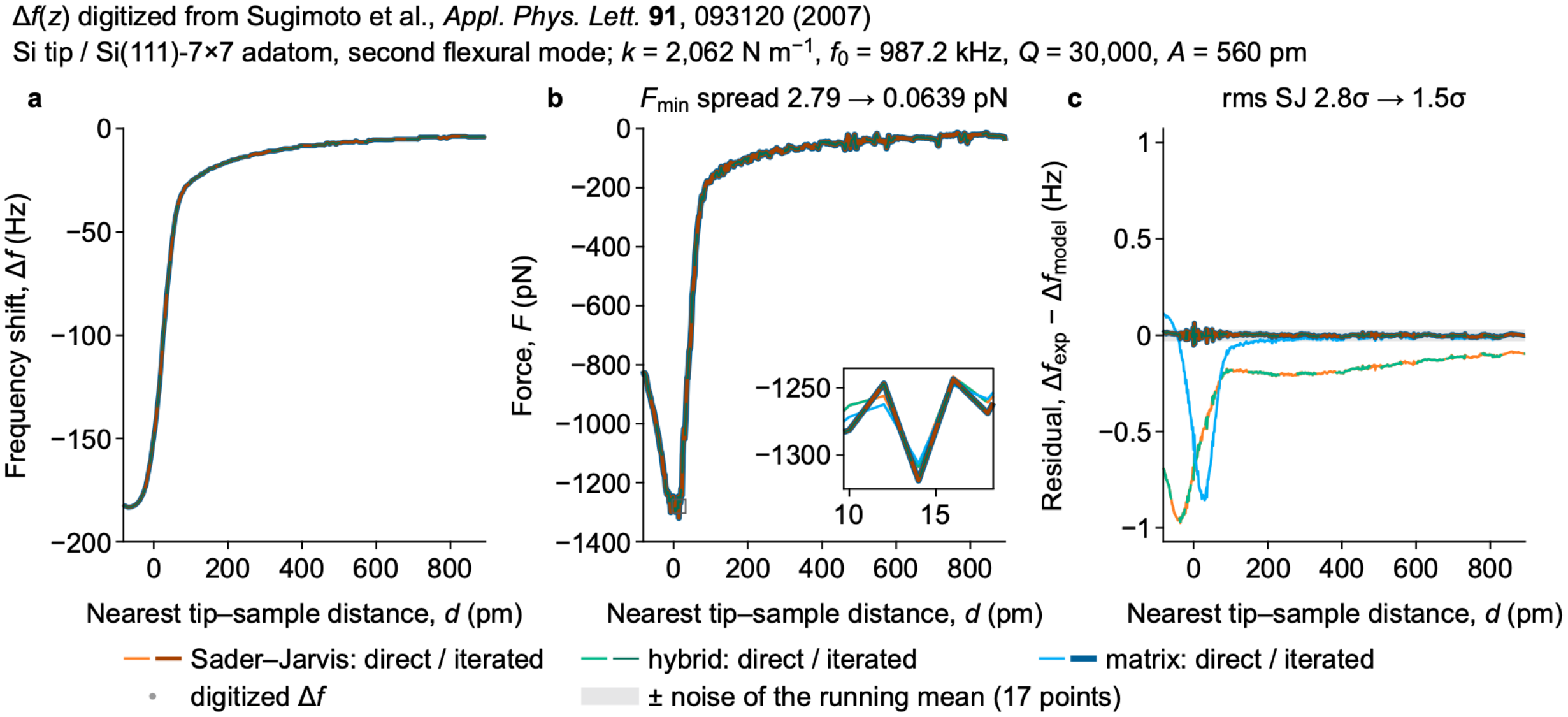

**Fig. R47 | Si tip / Si(111)-7×7 adatom, second flexural mode.** Panels as in Fig. R5. Frequency-shift curve digitized from Fig. 2 of [R26]; $k$ = 2,062 N m$^{-1}$, $f_0$ = 987.2 kHz, $Q$ = 30,000, $A$ = 560 pm. Spread of the three force minima 2.79 → 0.064 pN; Sader-Jarvis closure 2.84 → 1.49 $\sigma$.

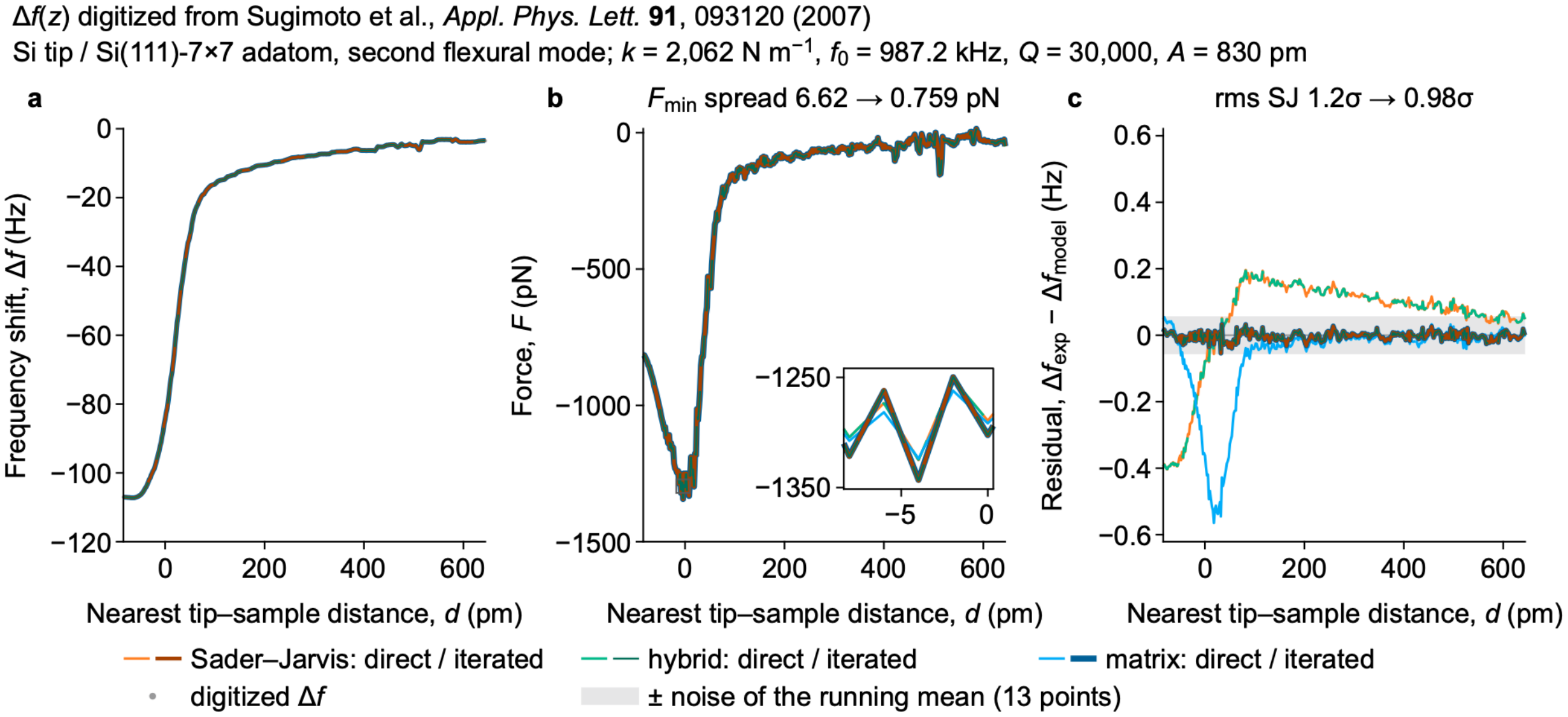

**Fig. R48 | Si tip / Si(111)-7×7 adatom, second flexural mode.** Panels as in Fig. R5. Frequency-shift curve digitized from Fig. 2 of [R26]; $k$ = 2,062 N m$^{-1}$, $f_0$ = 987.2 kHz, $Q$ = 30,000, $A$ = 830 pm. Spread of the three force minima 6.62 → 0.76 pN; Sader-Jarvis closure 1.19 → 0.98 $\sigma$.

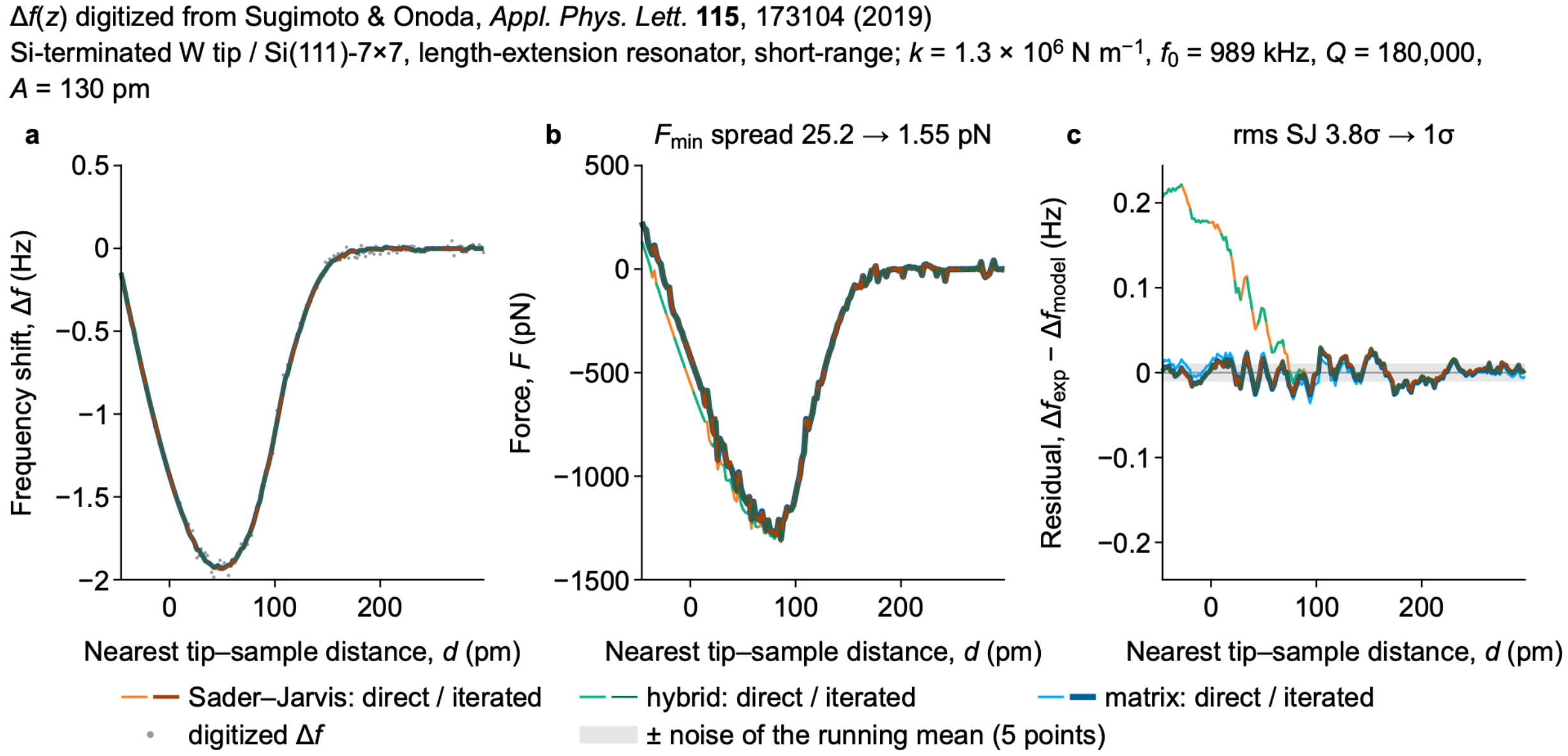

**Fig. R49 | Si-terminated W tip / Si(111)-7×7, length-extension resonator, short-range.** Panels as in Fig. R5. Frequency-shift curve digitized from Fig. 4 of [R27]; $k = 1.3 \times 10^6$ N $m^{-1}$, $f_0 = 989$ kHz, $Q = 180,000$, $A = 130$ pm. Spread of the three force minima 25.2 → 1.55 pN; Sader-Jarvis closure 3.85 → 1.02 $\sigma$.

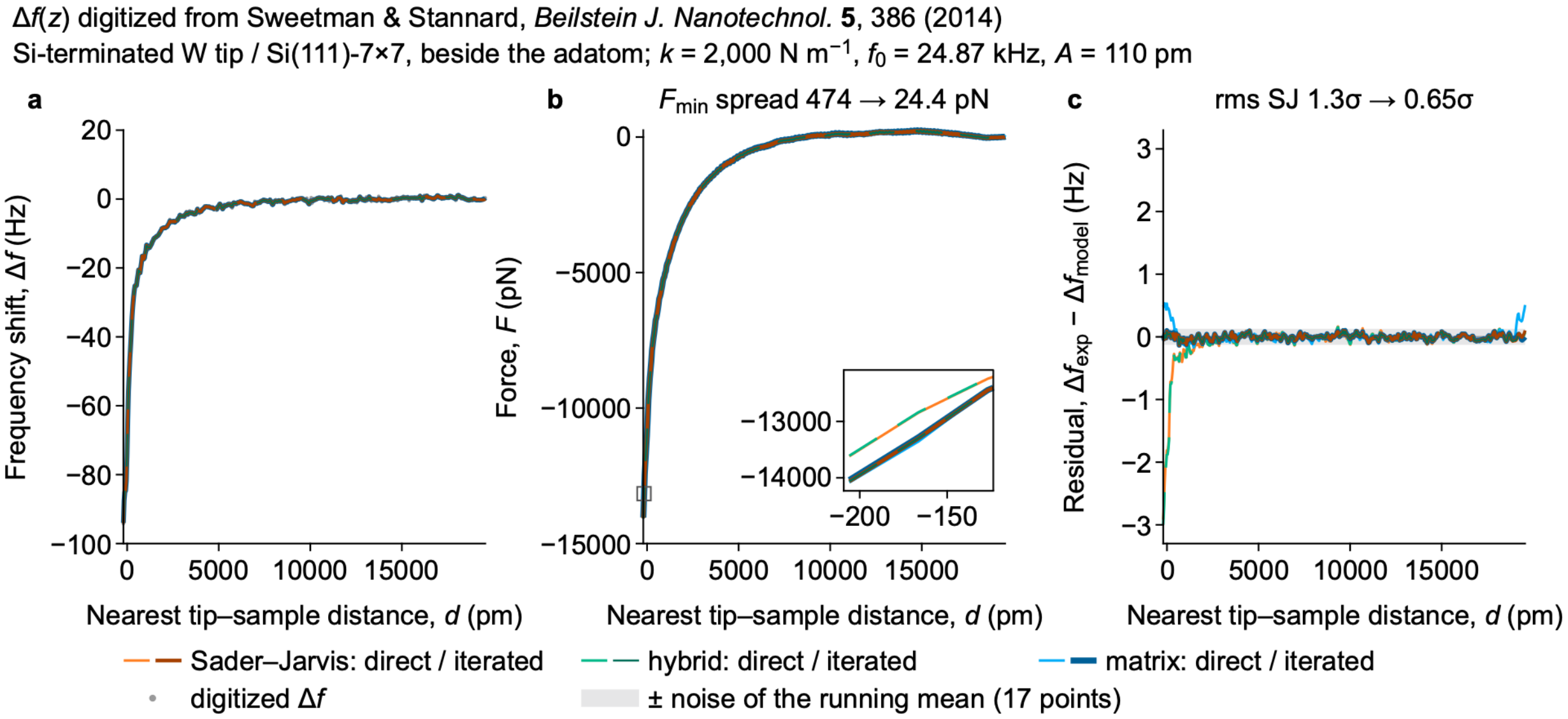

**Fig. R50 | Si-terminated W tip / Si(111)-7×7, beside the adatom.** Panels as in Fig. R5. Frequency-shift curve digitized from Fig. 3 of [R28]; $k = 2,000$ N $m^{-1}$, $f_0 = 24.87$ kHz, $A = 110$ pm. Spread of the three force minima 474 → 24.4 pN; Sader-Jarvis closure 1.30 → 0.65 $\sigma$.

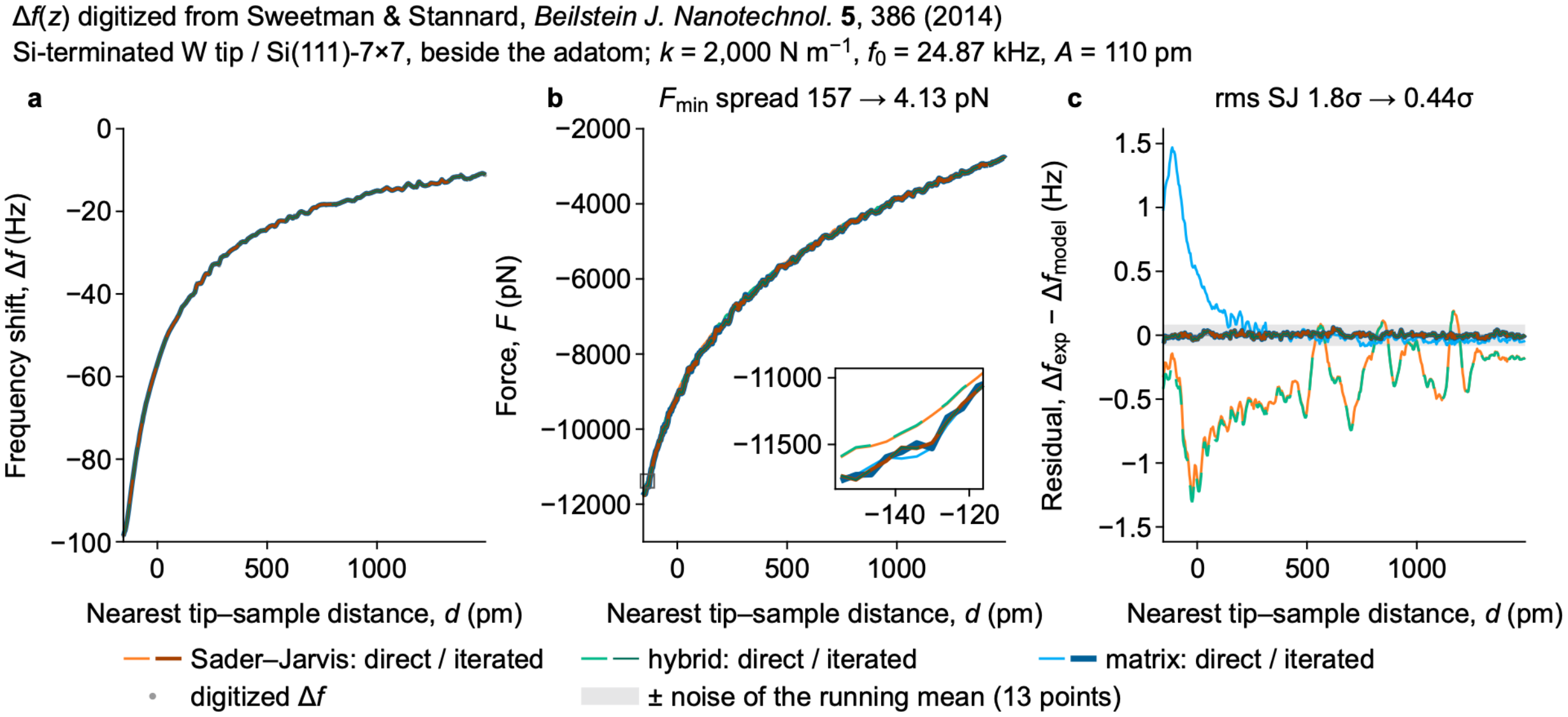

**Fig. R51 | Si-terminated W tip / Si(111)-7×7, beside the adatom.** Panels as in Fig. R5. Frequency-shift curve digitized from Fig. 3 of [R28]; $k = 2,000$ N $m^{-1}$, $f_0 = 24.87$ kHz, $A = 110$ pm. Spread of the three force minima 157 → 4.13 pN; Sader-Jarvis closure 1.84 → 0.44 $\sigma$.

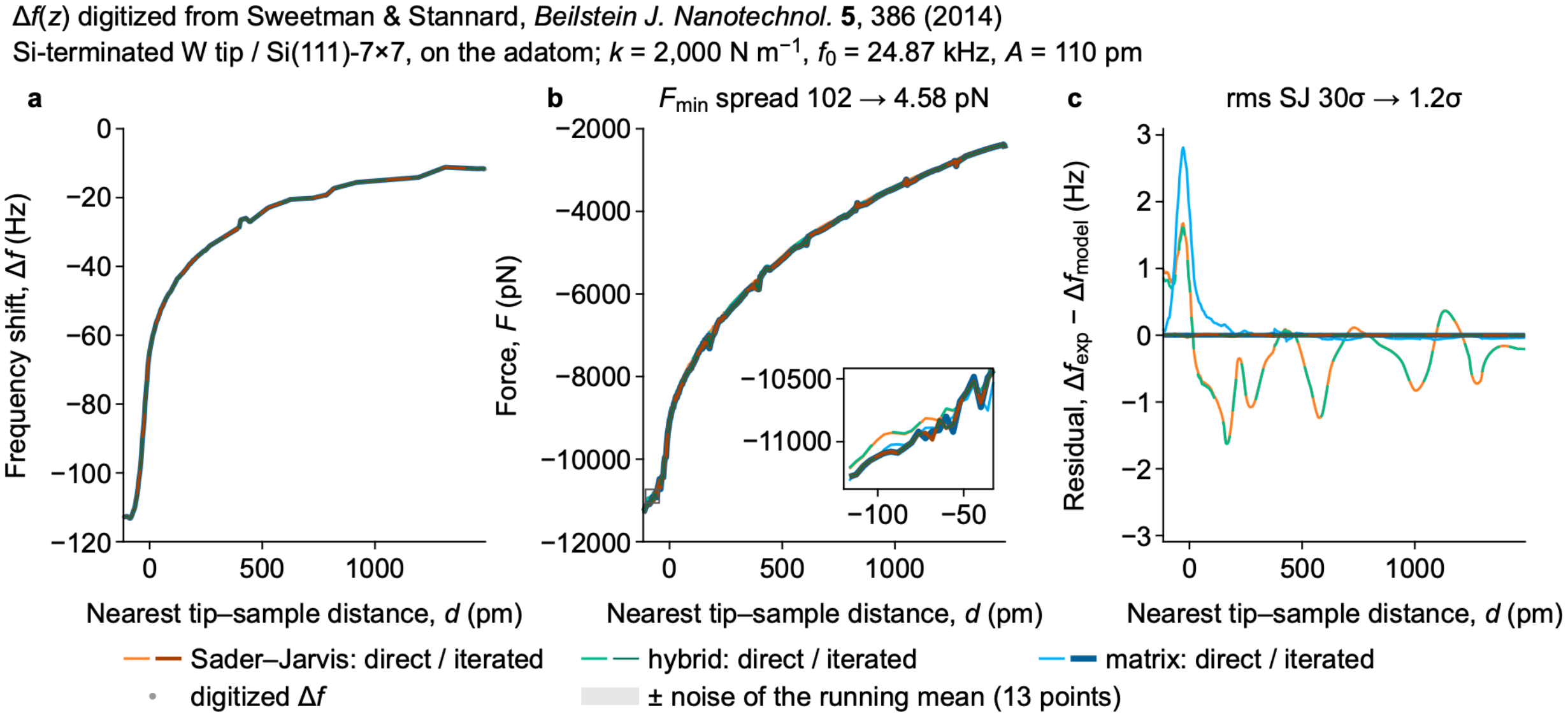

**Fig. R52 | Si-terminated W tip / Si(111)-7×7, on the adatom.** Panels as in Fig. R5. Frequency-shift curve digitized from Fig. 3 of [R28]; $k = 2,000$ N $m^{-1}$, $f_0 = 24.87$ kHz, $A = 110$ pm. Spread of the three force minima 102 → 4.58 pN; Sader-Jarvis closure 30.0 → 1.18 $\sigma$.

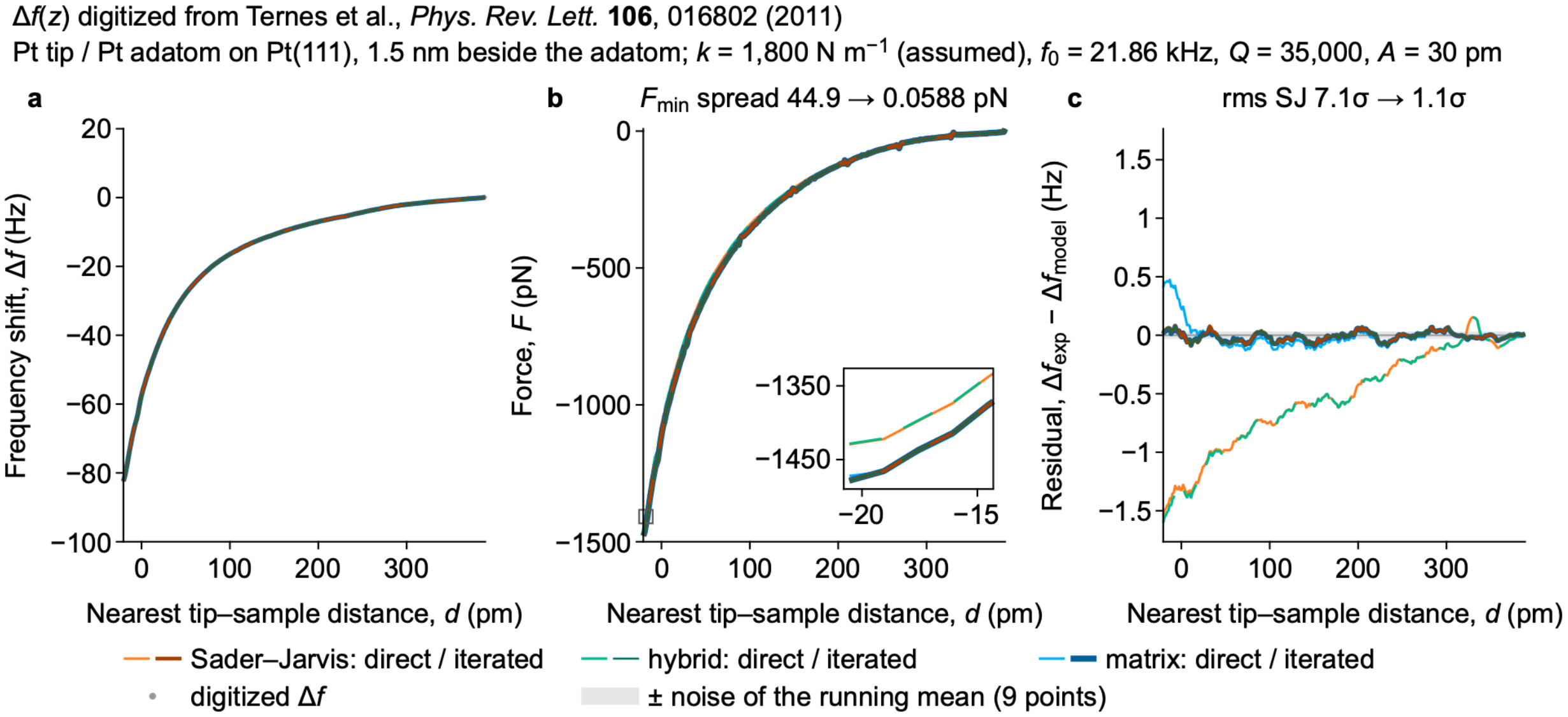

**Fig. R53 | Pt tip / Pt adatom on Pt(111), 1.5 nm beside the adatom.** Panels as in Fig. R5. Frequency-shift curve digitized from Fig. 1 of [R29]; $k$ = 1,800 N m$^{-1}$ (assumed), $f_0$ = 21.86 kHz, $Q$ = 35,000, $A$ = 30 pm. Spread of the three force minima 44.9 → 0.059 pN; Sader-Jarvis closure 7.10 → 1.08 $\sigma$.

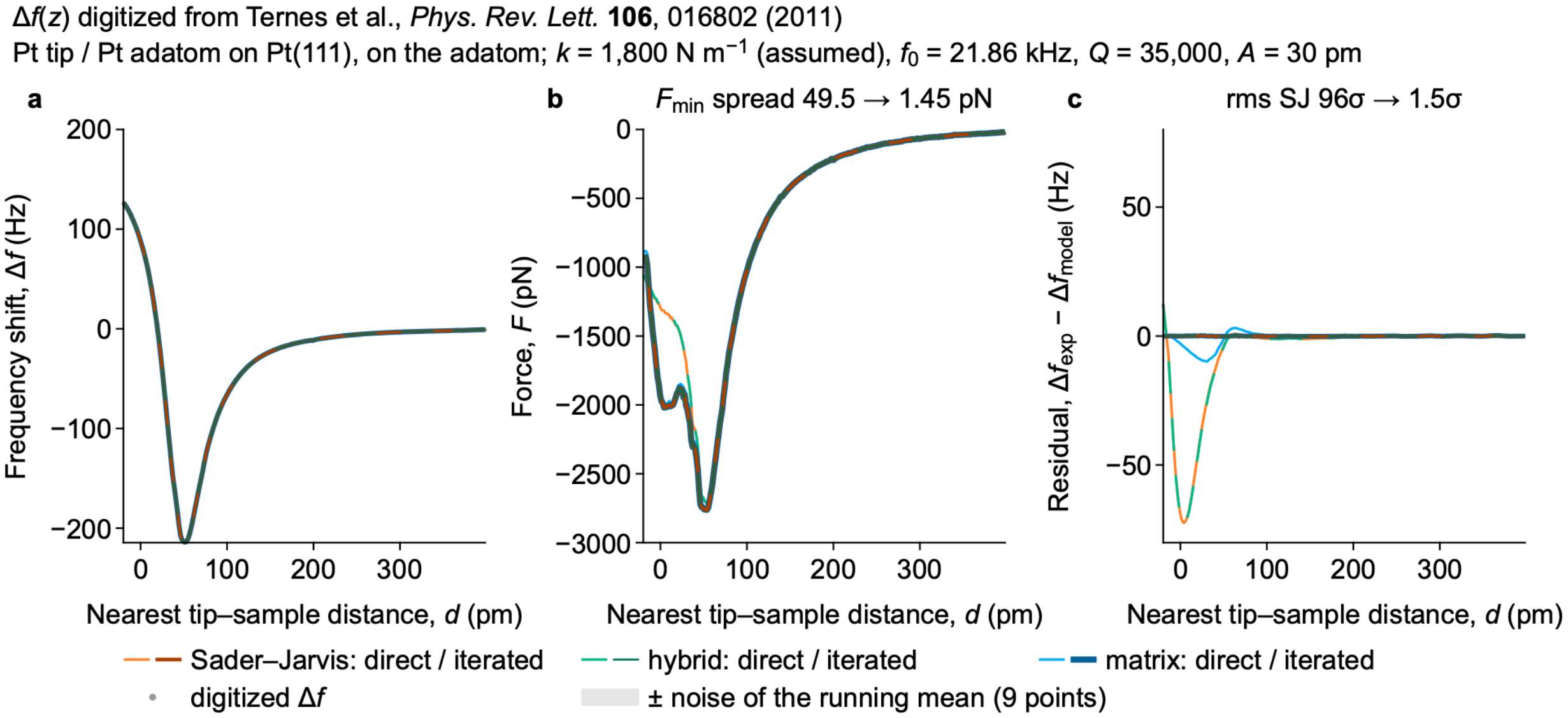

**Fig. R54 | Pt tip / Pt adatom on Pt(111), on the adatom.** Panels as in Fig. R5. Frequency-shift curve digitized from Fig. 1 of [R29]; $k$ = 1,800 N m$^{-1}$ (assumed), $f_0$ = 21.86 kHz, $Q$ = 35,000, $A$ = 30 pm. Spread of the three force minima 49.5 → 1.45 pN; Sader-Jarvis closure 95.6 → 1.53 $\sigma$.

## R3.2 Ionic Crystals and Oxides

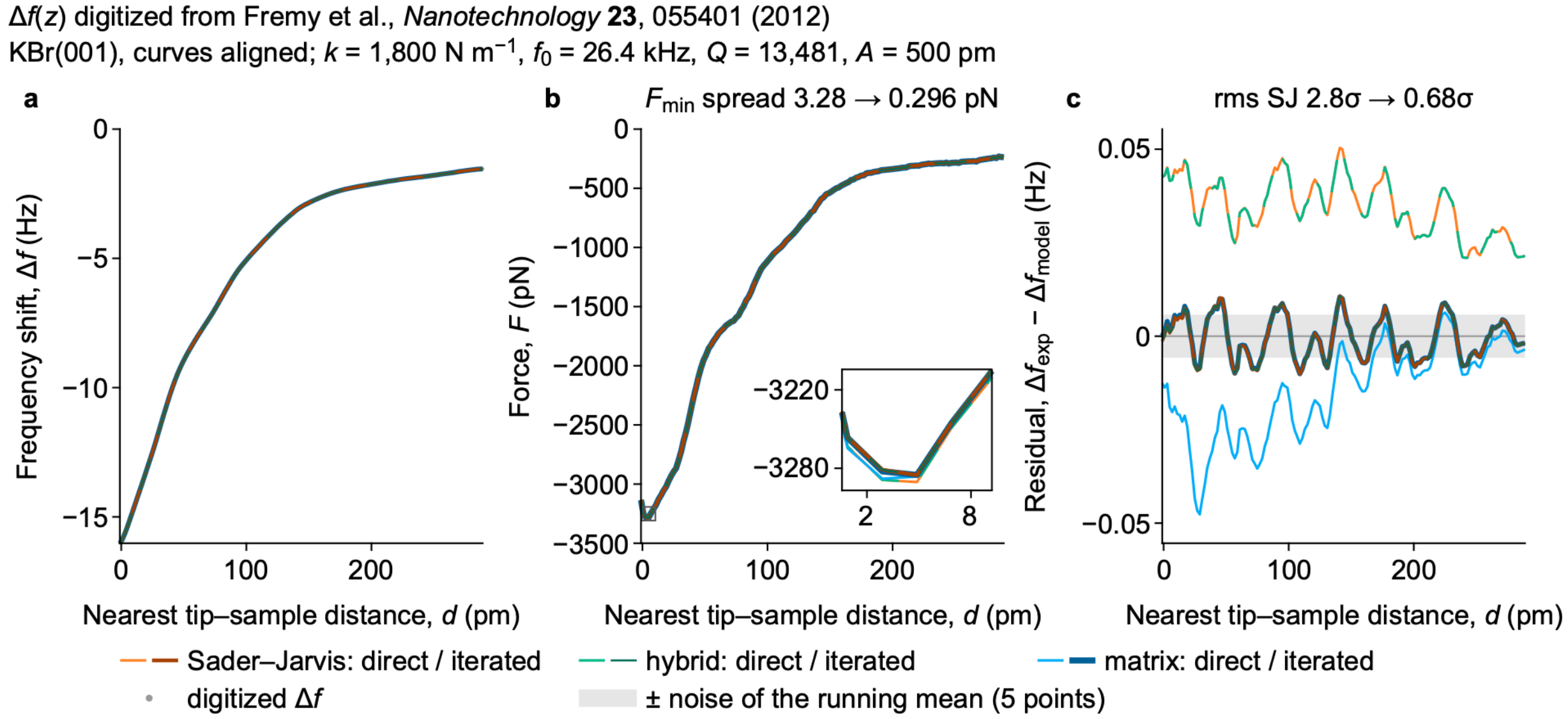

**Fig. R55 | KBr(001), curves aligned.** Panels as in Fig. R5. Frequency-shift curve digitized from Fig. 6 of [R30]; $k$ = 1,800 N m$^{-1}$, $f_0$ = 26.4 kHz, $Q$ = 13,481, $A$ = 500 pm. Spread of the three force minima 3.28 → 0.3 pN; Sader-Jarvis closure 2.80 → 0.68 $\sigma$.

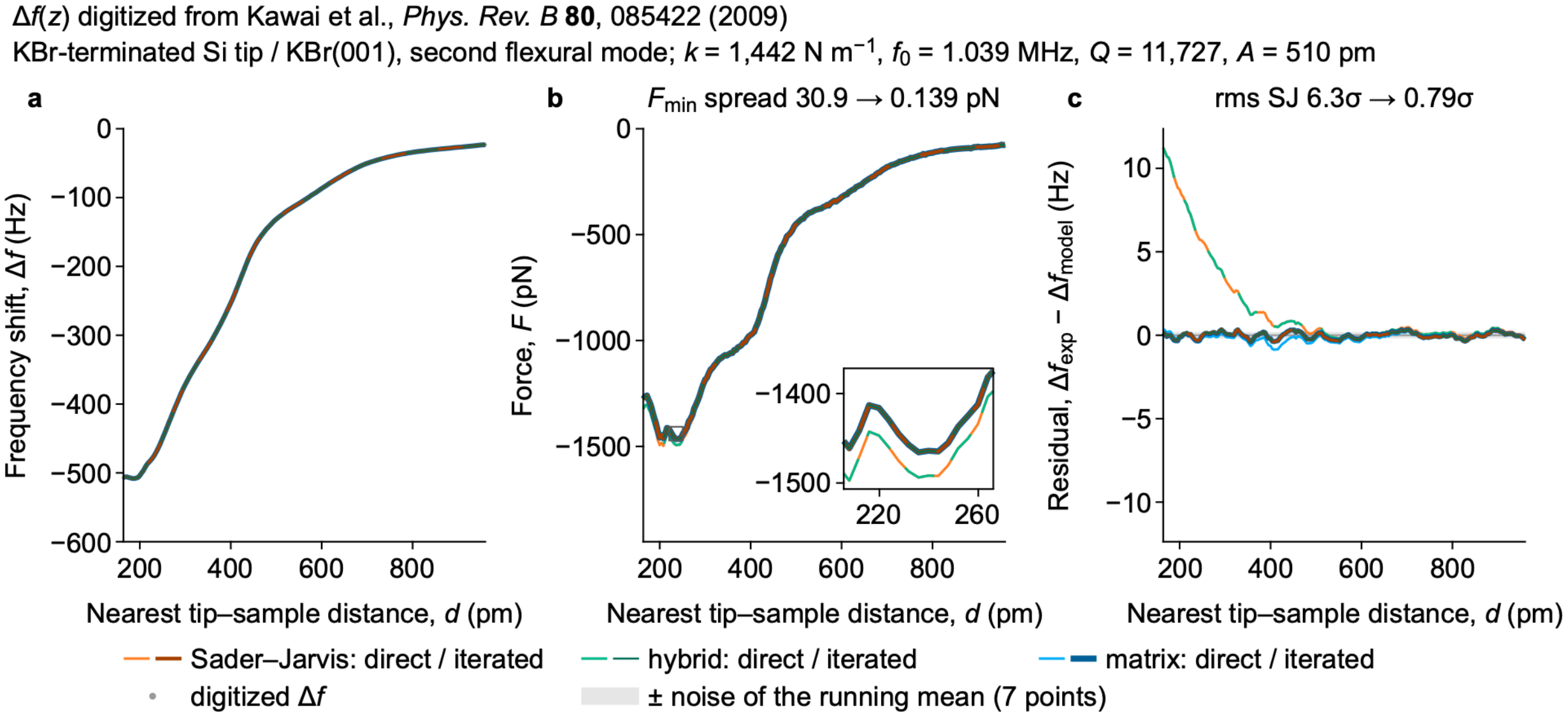

**Fig. R56 | KBr-terminated Si tip / KBr(001), second flexural mode.** Panels as in Fig. R5. Frequency-shift curve digitized from Fig. 2 of [R31]; $k$ = 1,442 N m$^{-1}$, $f_0$ = 1.039 MHz, $Q$ = 11,727, $A$ = 510 pm. Spread of the three force minima 30.9 → 0.14 pN; Sader-Jarvis closure 6.34 → 0.79 $\sigma$.

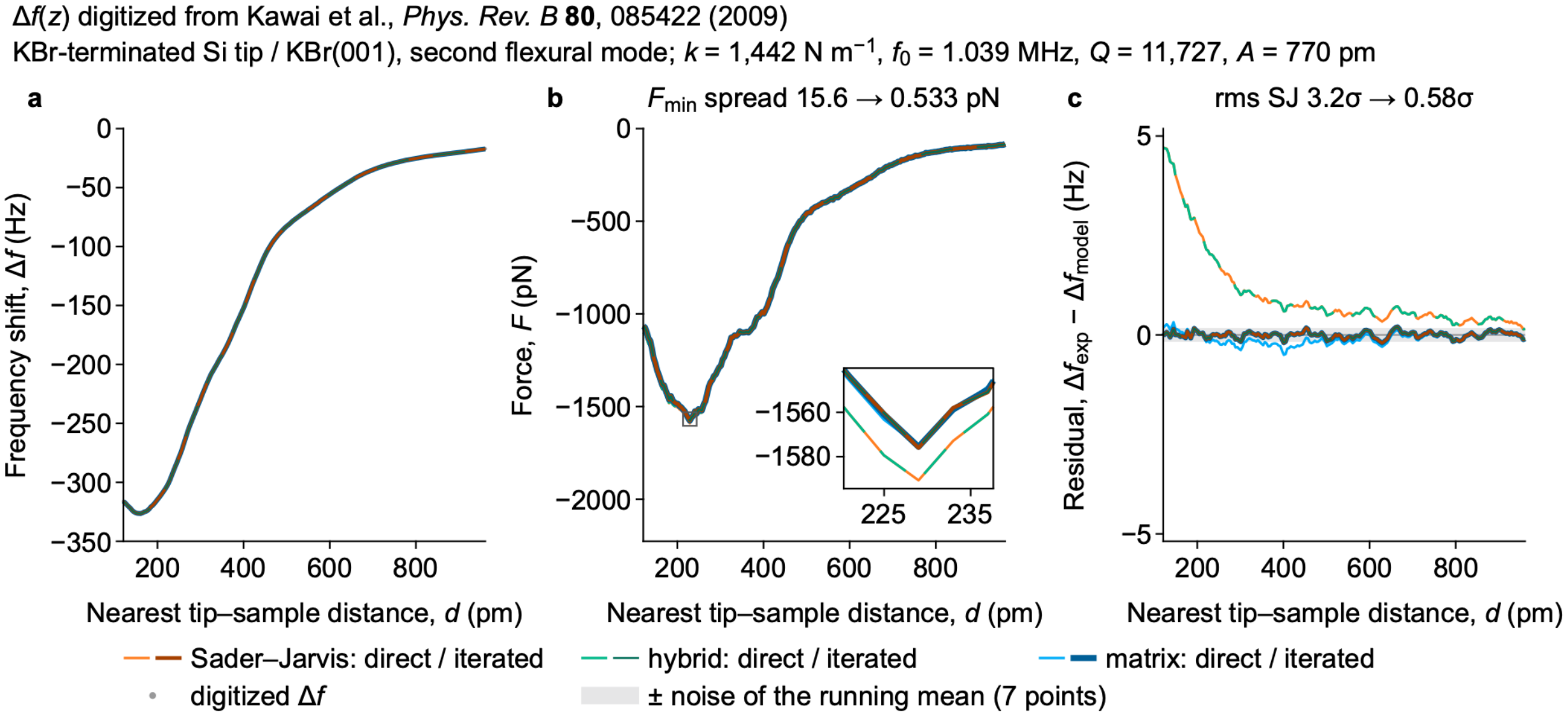

**Fig. R57 | KBr-terminated Si tip / KBr(001), second flexural mode.** Panels as in Fig. R5. Frequency-shift curve digitized from Fig. 2 of [R31]; $k$ = 1,442 N $m^{-1}$, $f_0$ = 1.039 MHz, $Q$ = 11,727, $A$ = 770 pm. Spread of the three force minima 15.6 → 0.53 pN; Sader-Jarvis closure 3.21 → 0.58 $\sigma$.

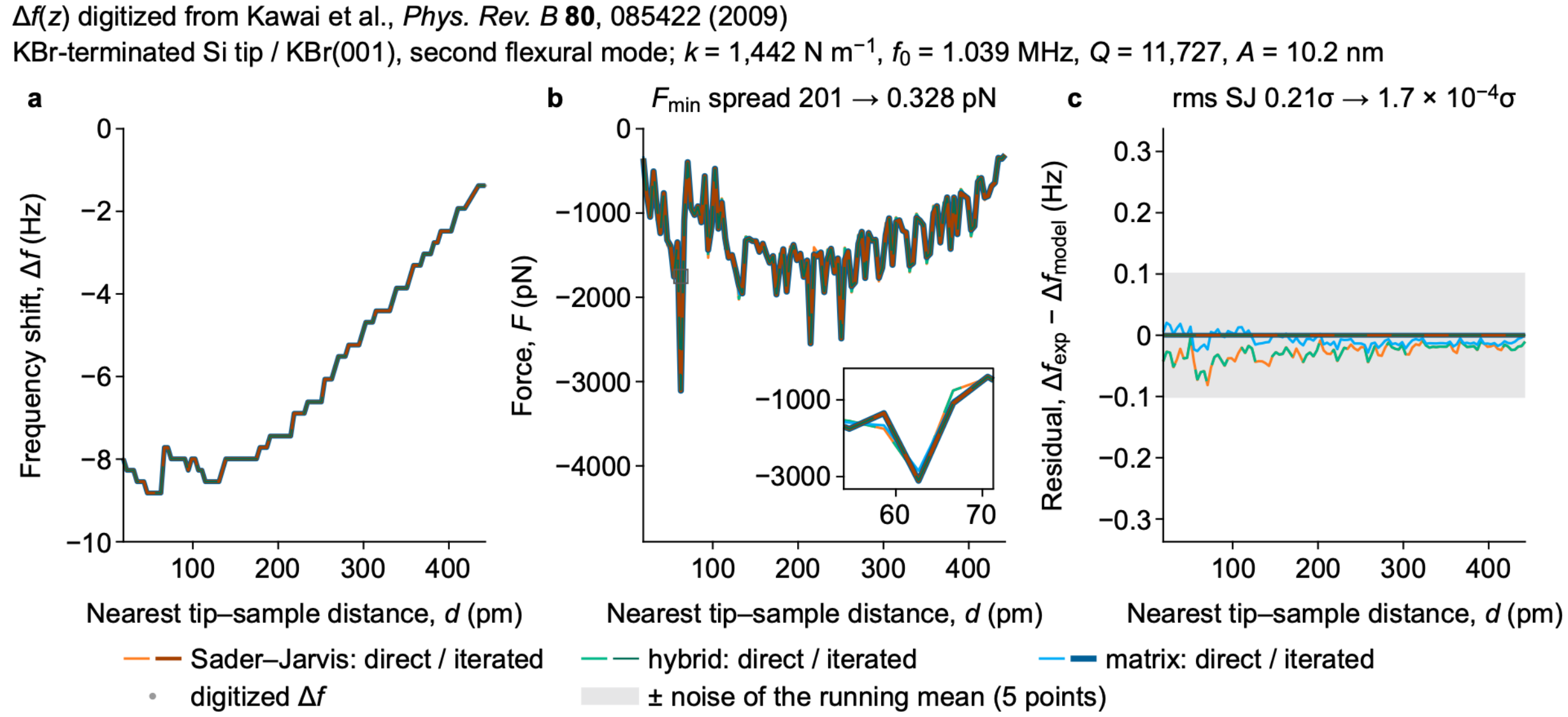

**Fig. R58 | KBr-terminated Si tip / KBr(001), second flexural mode.** Panels as in Fig. R5. Frequency-shift curve digitized from Fig. 2 of [R31]; $k$ = 1,442 N $m^{-1}$, $f_0$ = 1.039 MHz, $Q$ = 11,727, $A$ = 10.2 nm. Spread of the three force minima 201 → 0.33 pN; Sader-Jarvis closure 0.21 → $1.7 \times 10^{-4}$ $\sigma$.

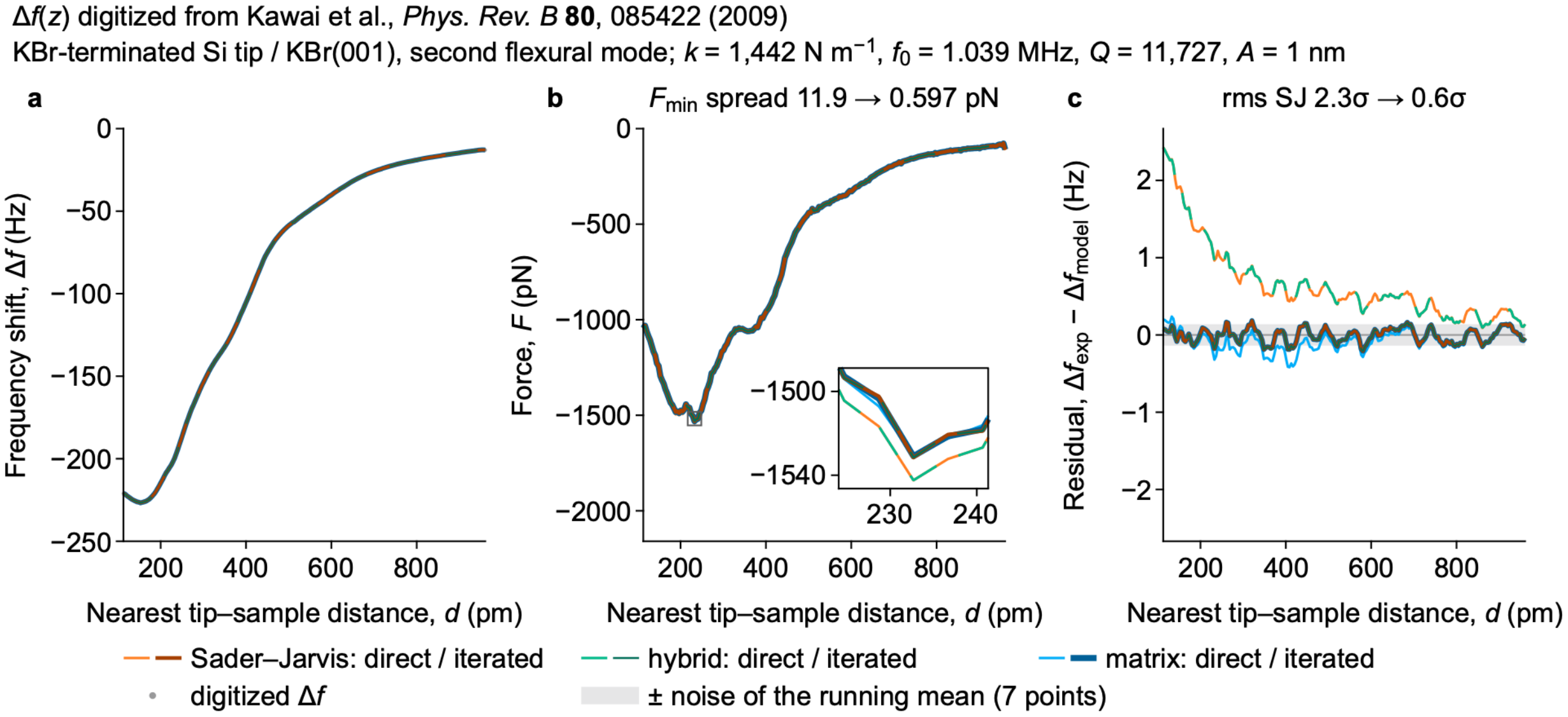

**Fig. R59 | KBr-terminated Si tip / KBr(001), second flexural mode.** Panels as in Fig. R5. Frequency-shift curve digitized from Fig. 2 of [R31]; $k = 1,442$ N m$^{-1}$, $f_0 = 1.039$ MHz, $Q = 11,727$, $A = 1$ nm. Spread of the three force minima 11.9 → 0.6 pN; Sader-Jarvis closure 2.31 → 0.6 $\sigma$.

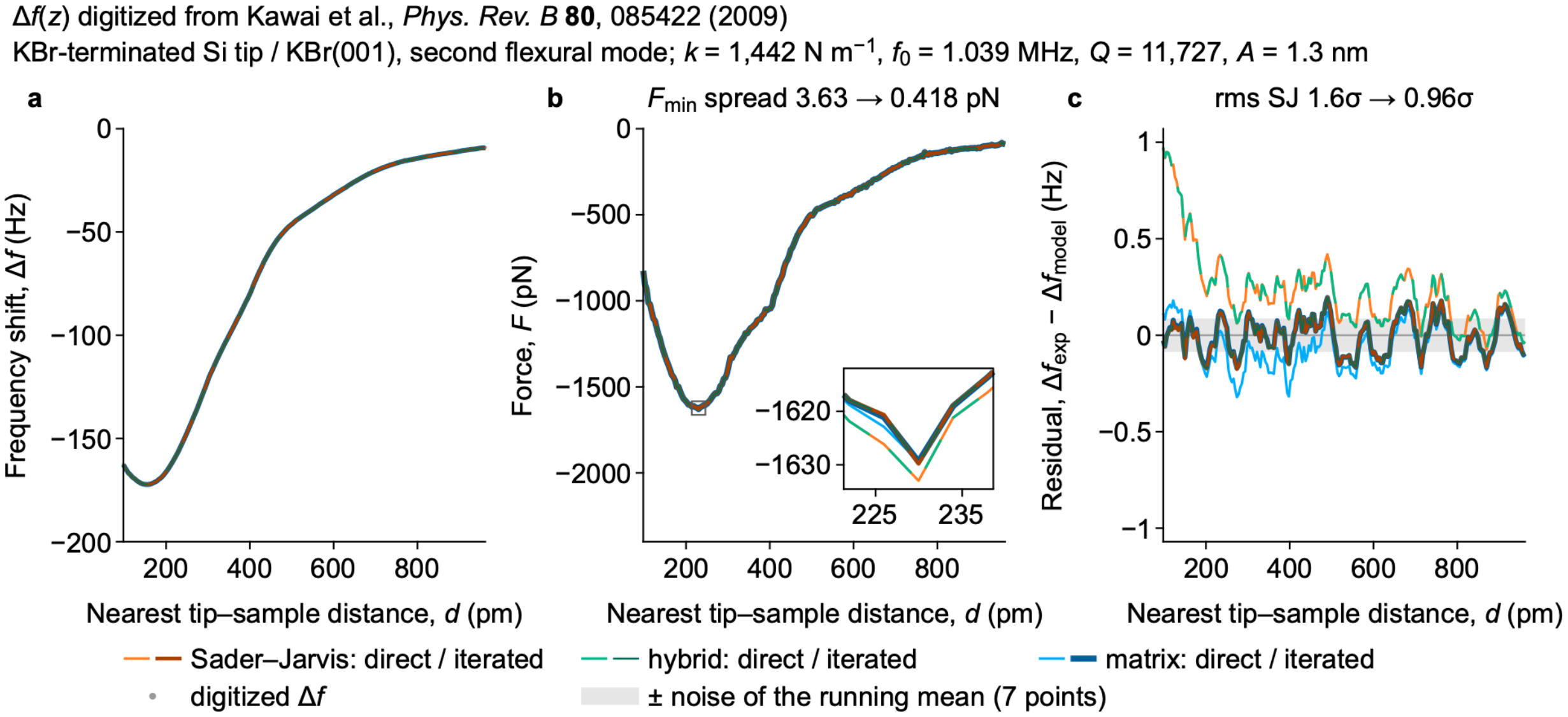

**Fig. R60 | KBr-terminated Si tip / KBr(001), second flexural mode.** Panels as in Fig. R5. Frequency-shift curve digitized from Fig. 2 of [R31]; $k = 1,442$ N m$^{-1}$, $f_0 = 1.039$ MHz, $Q = 11,727$, $A = 1.3$ nm. Spread of the three force minima 3.63 → 0.42 pN; Sader-Jarvis closure 1.61 → 0.96 $\sigma$.

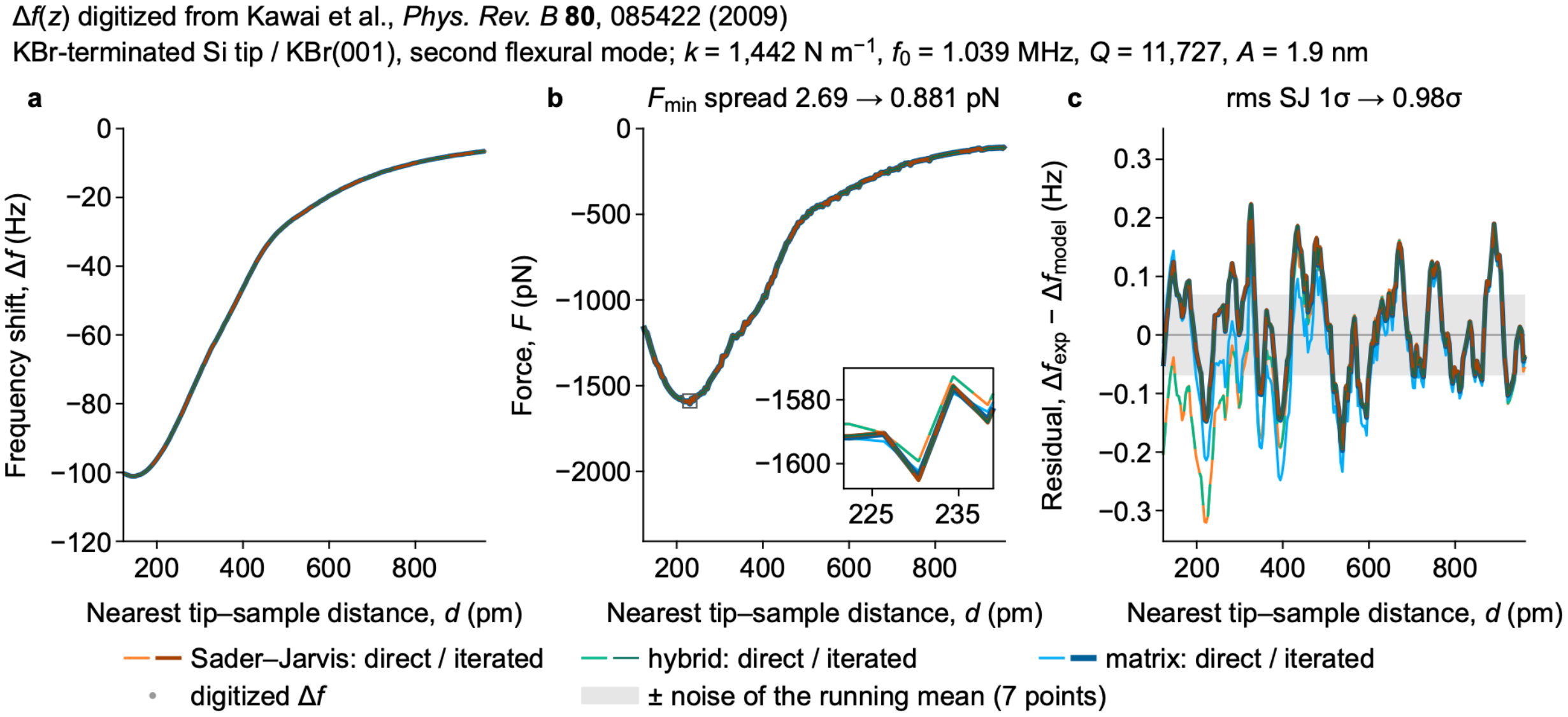

**Fig. R61 | KBr-terminated Si tip / KBr(001), second flexural mode.** Panels as in Fig. R5. Frequency-shift curve digitized from Fig. 2 of [R31]; $k = 1{,}442$ N m$^{-1}$, $f_0 = 1.039$ MHz, $Q = 11{,}727$, $A = 1.9$ nm. Spread of the three force minima 2.69 → 0.88 pN; Sader-Jarvis closure 1.04 → 0.98 $\sigma$.

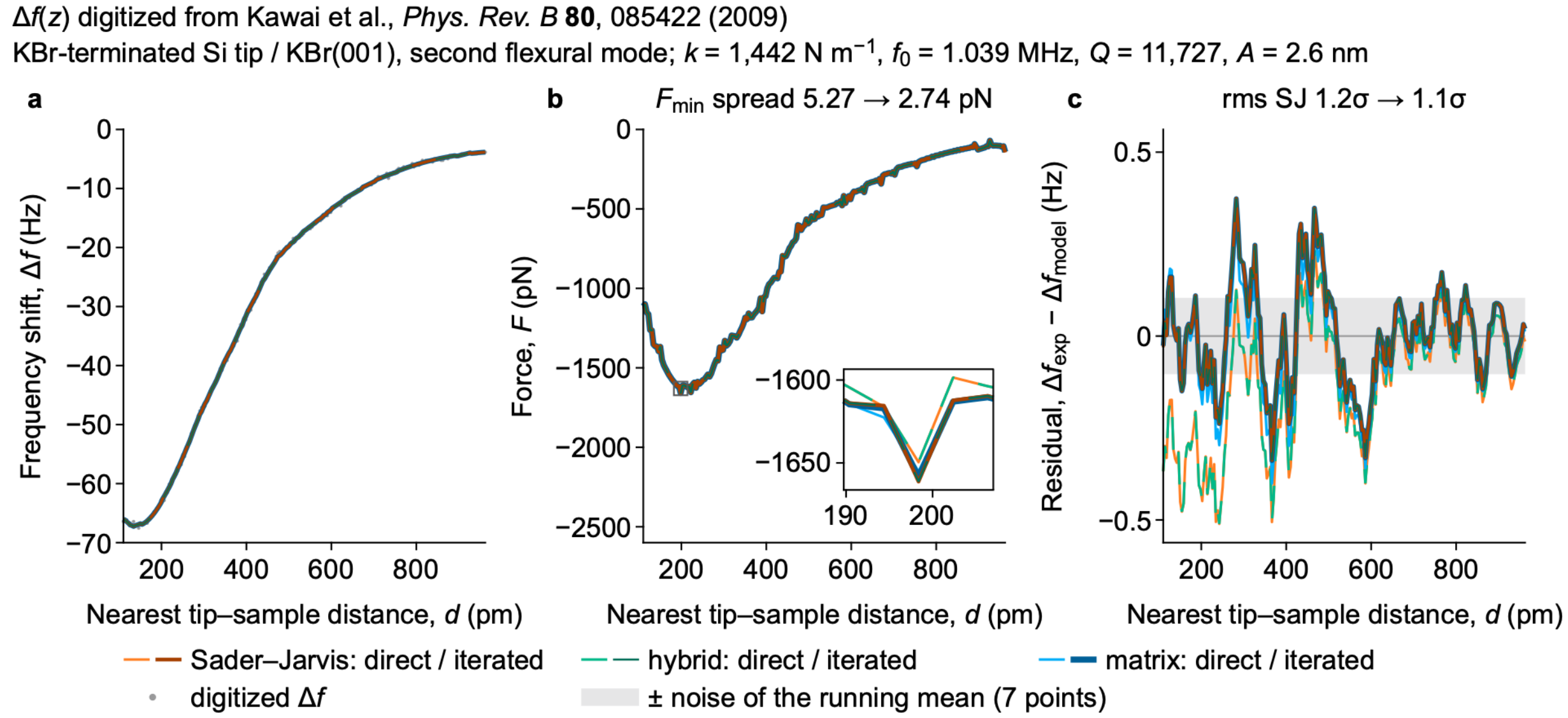

**Fig. R62 | KBr-terminated Si tip / KBr(001), second flexural mode.** Panels as in Fig. R5. Frequency-shift curve digitized from Fig. 2 of [R31]; $k = 1{,}442$ N m$^{-1}$, $f_0 = 1.039$ MHz, $Q = 11{,}727$, $A = 2.6$ nm. Spread of the three force minima 5.27 → 2.74 pN; Sader-Jarvis closure 1.24 → 1.09 $\sigma$.

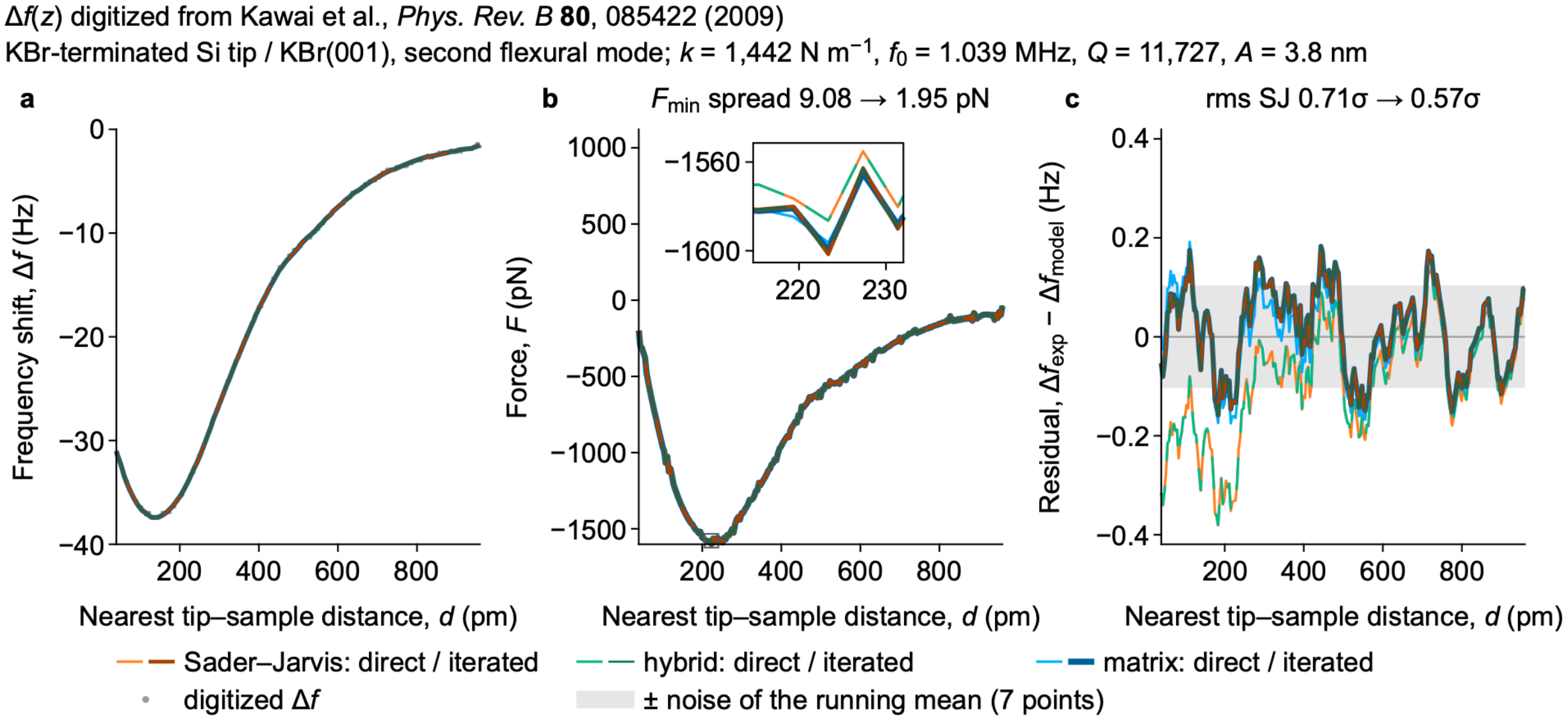

**Fig. R63 | KBr-terminated Si tip / KBr(001), second flexural mode.** Panels as in Fig. R5. Frequency-shift curve digitized from Fig. 2 of [R31]; $k$ = 1,442 N m$^{-1}$, $f_0$ = 1.039 MHz, $Q$ = 11,727, $A$ = 3.8 nm. Spread of the three force minima 9.08 → 1.95 pN; Sader-Jarvis closure 0.71 → 0.57 $\sigma$.

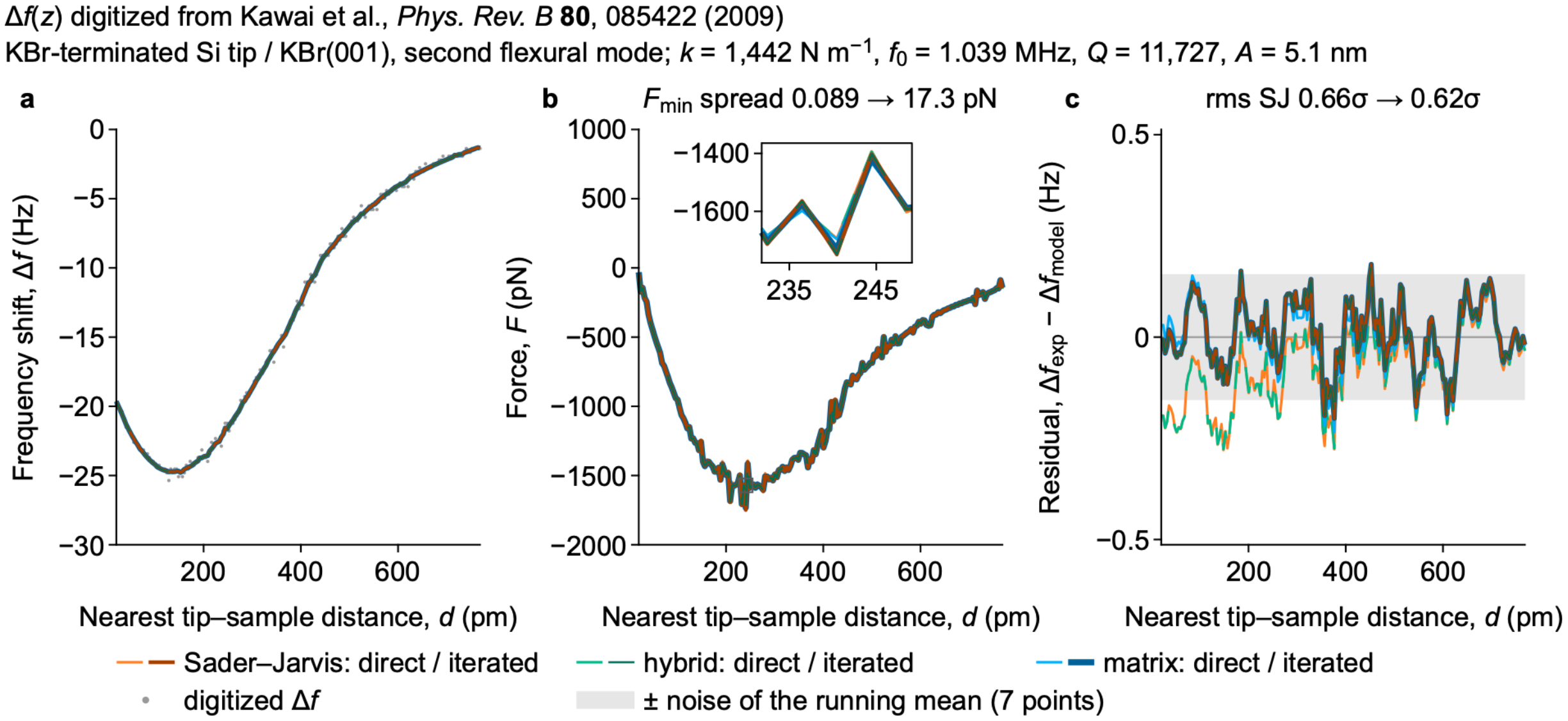

**Fig. R64 | KBr-terminated Si tip / KBr(001), second flexural mode.** Panels as in Fig. R5. Frequency-shift curve digitized from Fig. 2 of [R31]; $k$ = 1,442 N m$^{-1}$, $f_0$ = 1.039 MHz, $Q$ = 11,727, $A$ = 5.1 nm. Spread of the three force minima 0.089 → 17.3 pN; Sader-Jarvis closure 0.66 → 0.62 $\sigma$.

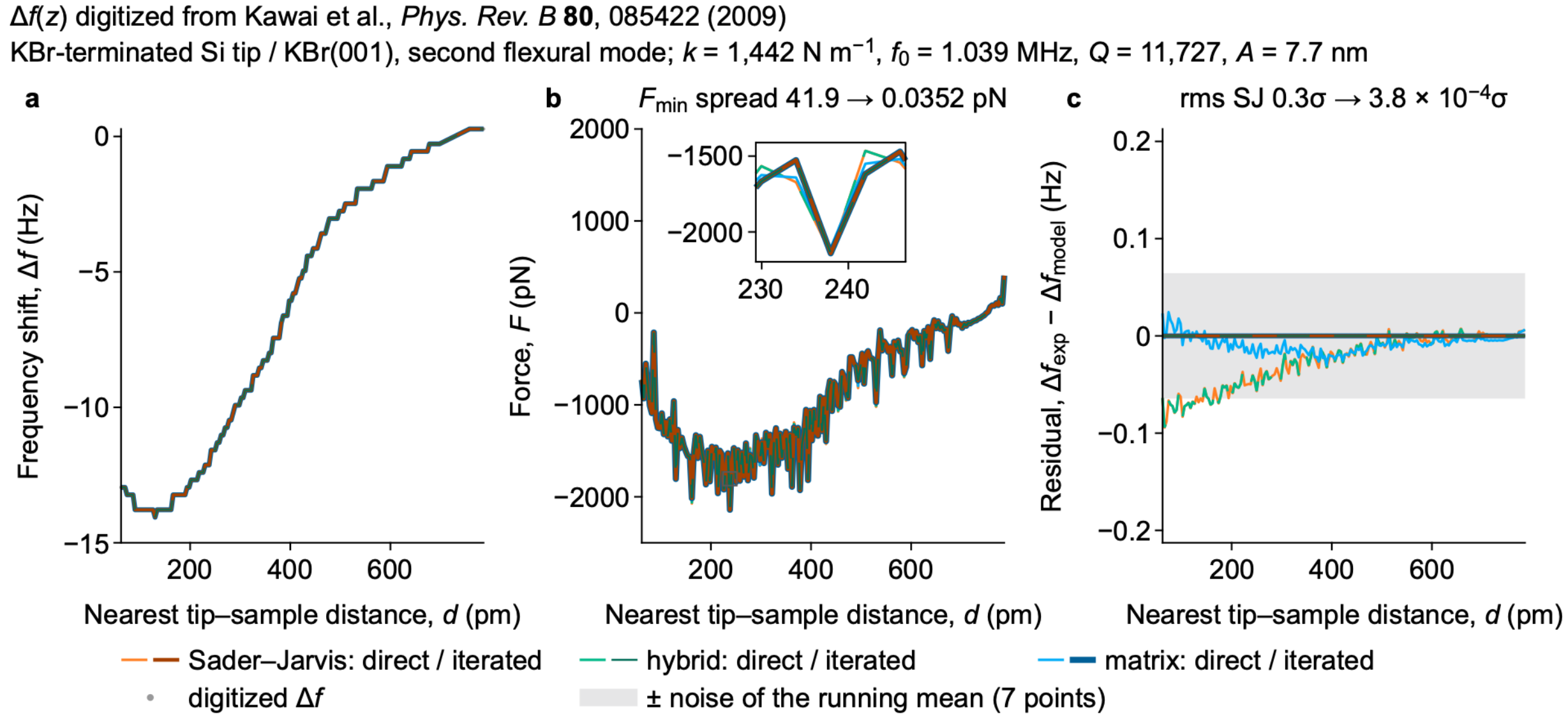

**Fig. R65 | KBr-terminated Si tip / KBr(001), second flexural mode.** Panels as in Fig. R5. Frequency-shift curve digitized from Fig. 2 of [R31]; $k$ = 1,442 N m$^{-1}$, $f_0$ = 1.039 MHz, $Q$ = 11,727, $A$ = 7.7 nm. Spread of the three force minima 41.9 → 0.035 pN; Sader-Jarvis closure 0.3 → $3.8 \times 10^{-4}$ $\sigma$.

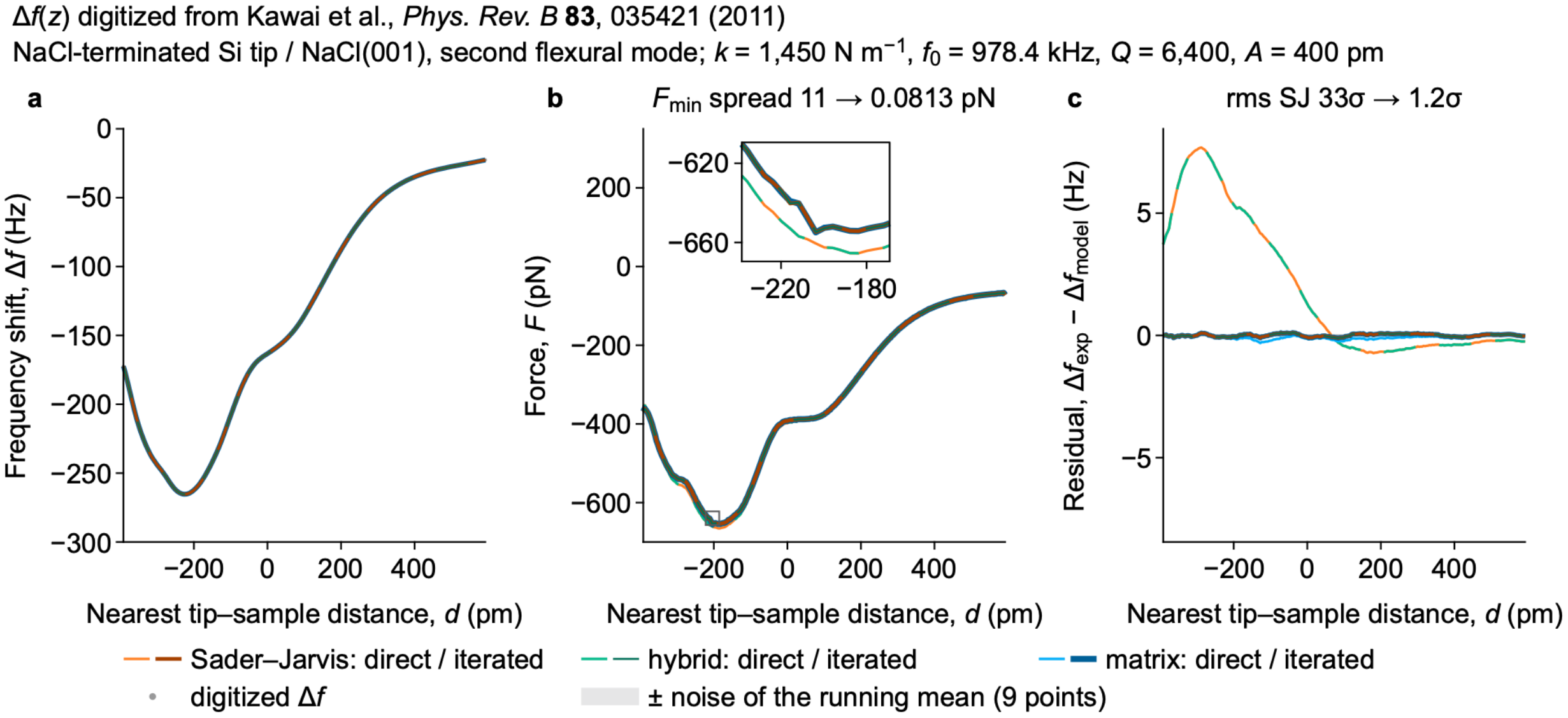

**Fig. R66 | NaCl-terminated Si tip / NaCl(001), second flexural mode.** Panels as in Fig. R5. Frequency-shift curve digitized from Fig. 2 of [R32]; $k$ = 1,450 N m$^{-1}$, $f_0$ = 978.4 kHz, $Q$ = 6,400, $A$ = 400 pm. Spread of the three force minima 11.0 → 0.081 pN; Sader-Jarvis closure 33.1 → 1.19 $\sigma$.

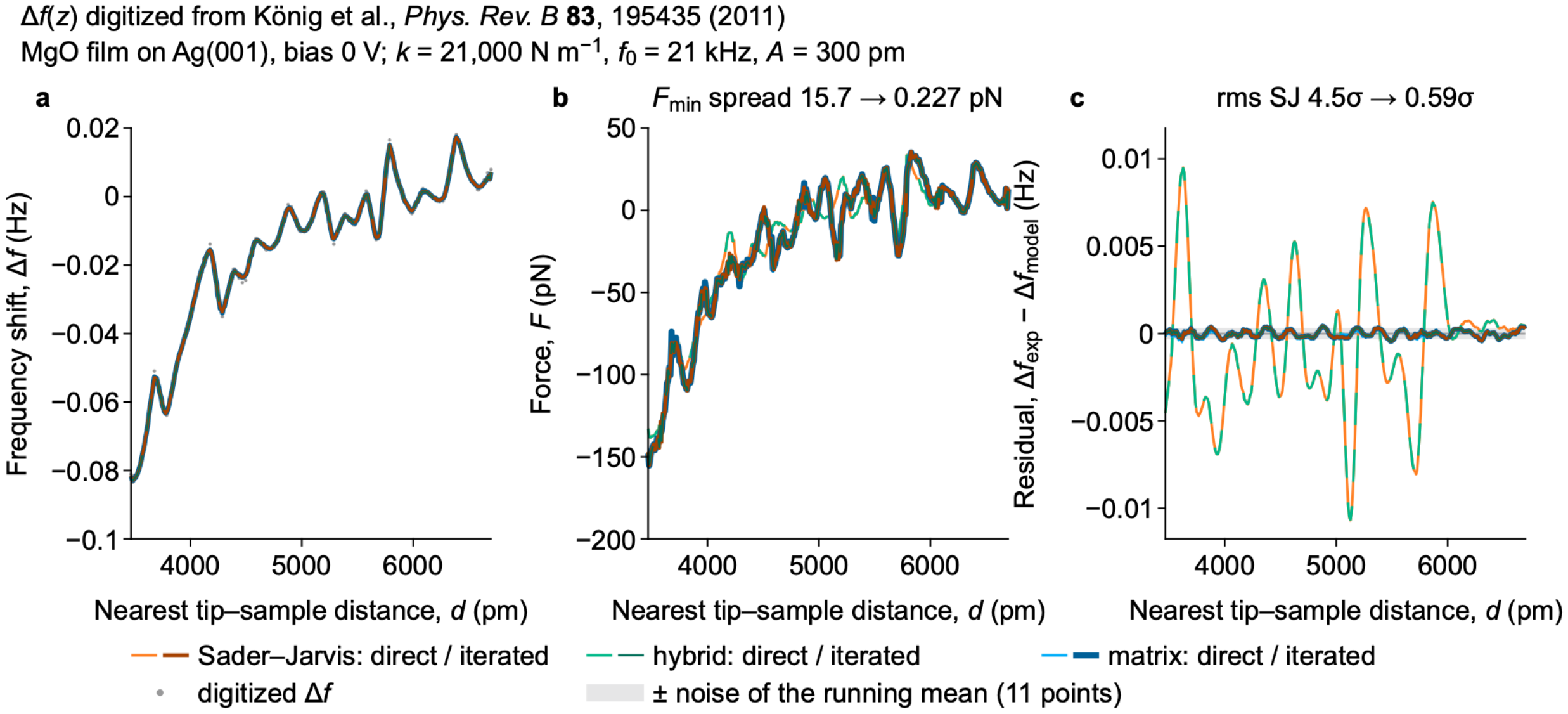

**Fig. R67 | MgO film on Ag(001), bias 0 V.** Panels as in Fig. R5. Frequency-shift curve digitized from Fig. 4 of [R33]; $k$ = 21,000 N m$^{-1}$, $f_0$ = 21 kHz, $A$ = 300 pm. Spread of the three force minima 15.7 → 0.23 pN; Sader-Jarvis closure 4.51 → 0.59 $\sigma$.

## R3.3 Metal Tip over CO

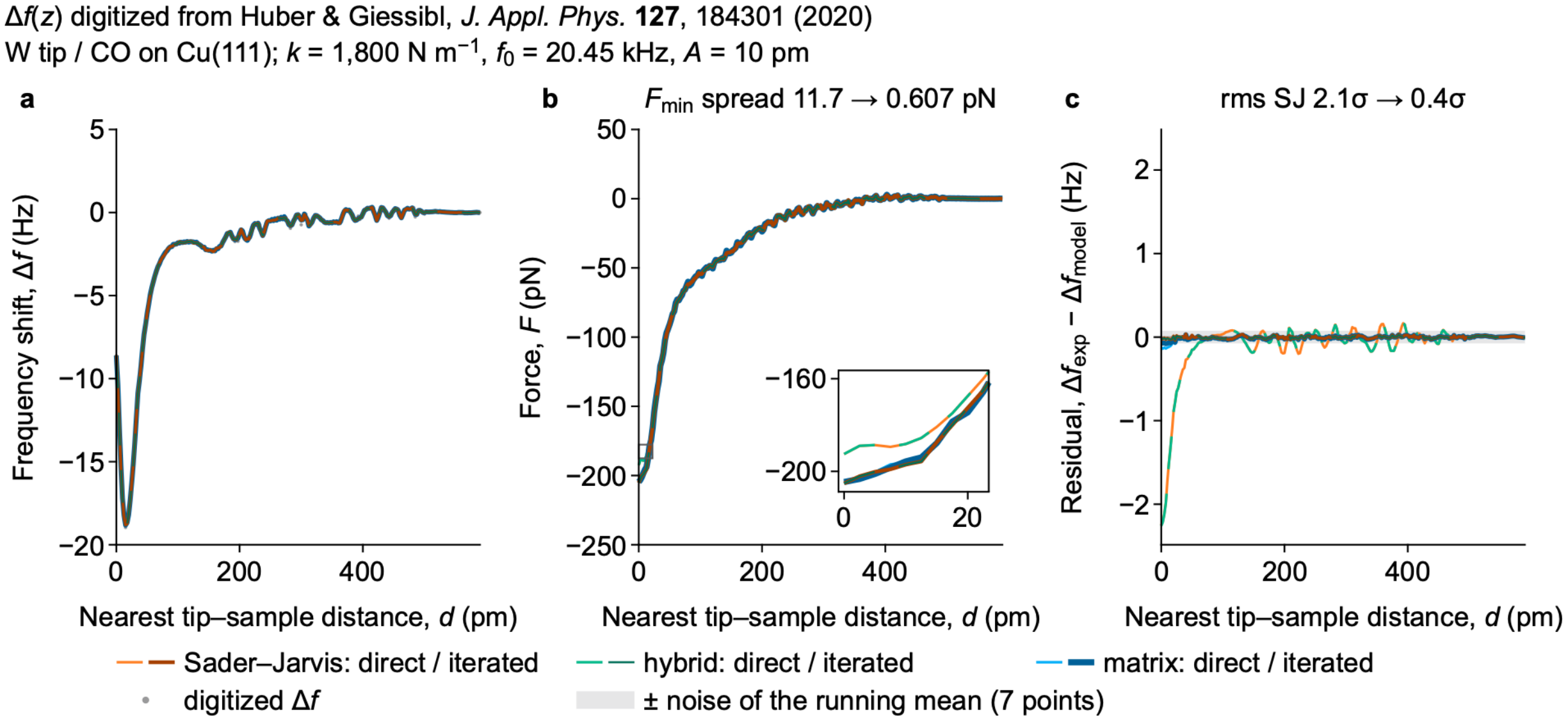

**Fig. R68 | W tip / CO on Cu(111).** Panels as in Fig. R5. Frequency-shift curve digitized from Fig. 2 of [R20]; $k$ = 1,800 N m$^{-1}$, $f_0$ = 20.45 kHz, $A$ = 10 pm. Spread of the three force minima 11.7 → 0.61 pN; Sader-Jarvis closure 2.05 → 0.4 $\sigma$.

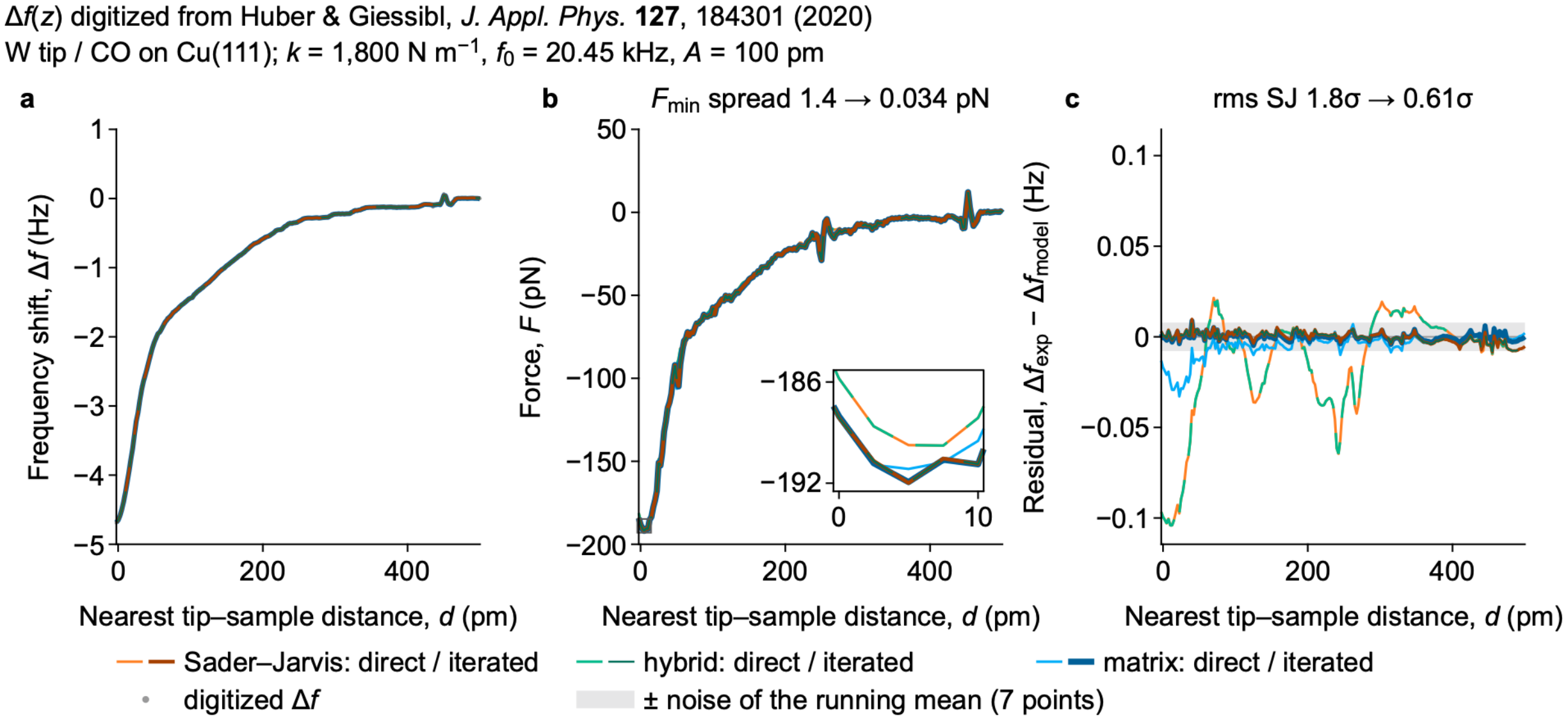

**Fig. R69 | W tip / CO on Cu(111).** Panels as in Fig. R5. Frequency-shift curve digitized from Fig. 2 of [R20]; $k$ = 1,800 N m$^{-1}$, $f_0$ = 20.45 kHz, $A$ = 100 pm. Spread of the three force minima 1.40 → 0.034 pN; Sader-Jarvis closure 1.79 → 0.61 $\sigma$.

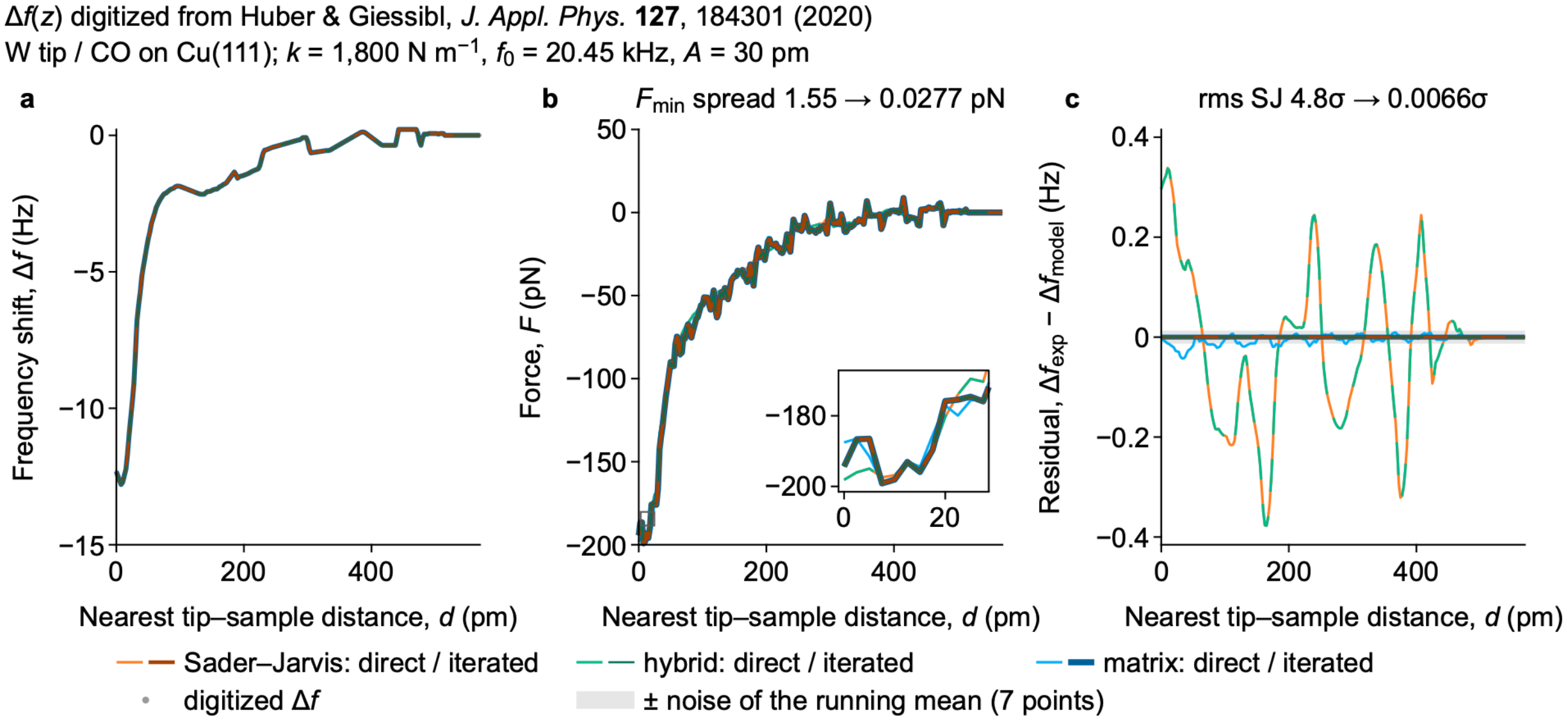

**Fig. R70 | W tip / CO on Cu(111).** Panels as in Fig. R5. Frequency-shift curve digitized from Fig. 2 of [R20]; $k$ = 1,800 N m$^{-1}$, $f_0$ = 20.45 kHz, $A$ = 30 pm. Spread of the three force minima 1.55 → 0.028 pN; Sader-Jarvis closure 4.81 → 0.0066 $\sigma$.

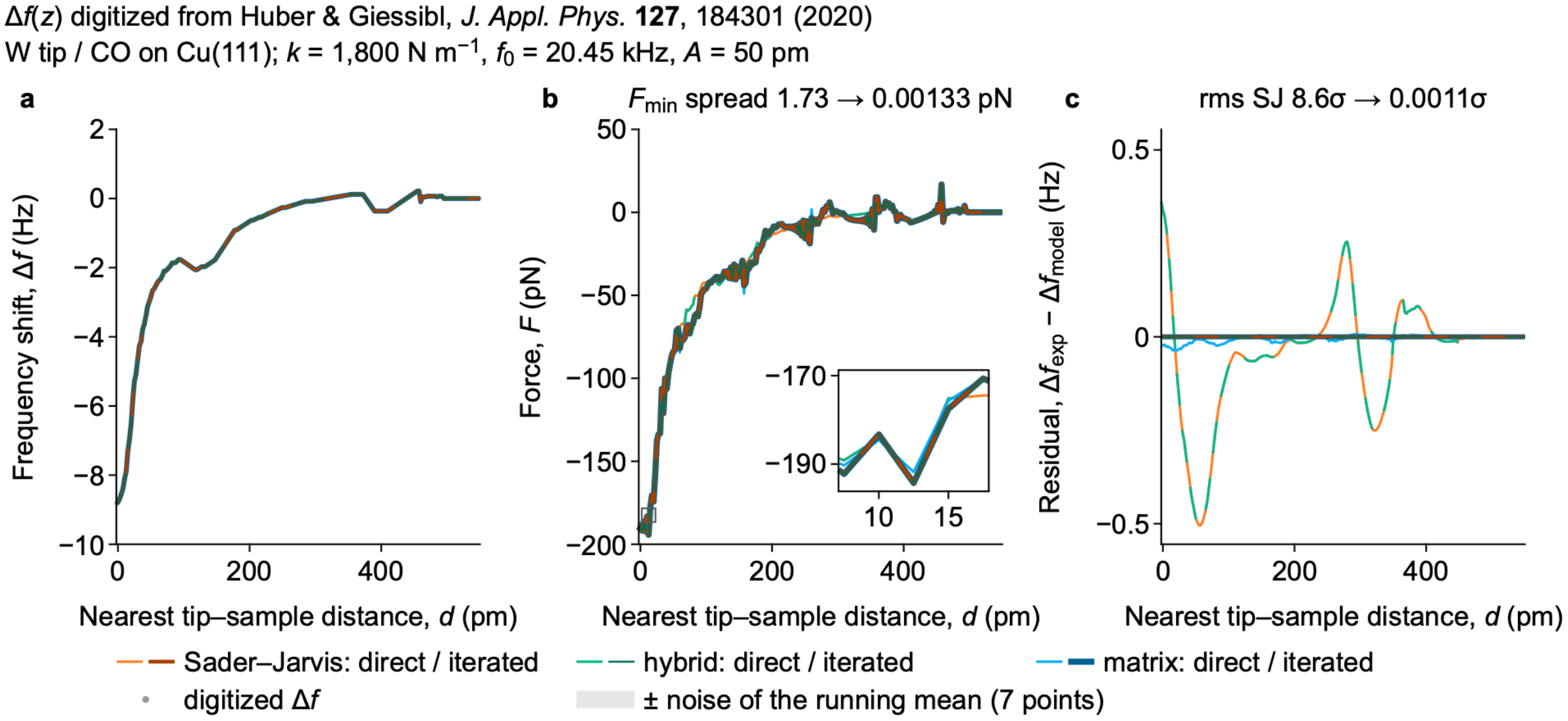

**Fig. R71 | W tip / CO on Cu(111).** Panels as in Fig. R5. Frequency-shift curve digitized from Fig. 2 of [R20]; $k$ = 1,800 N m$^{-1}$, $f_0$ = 20.45 kHz, $A$ = 50 pm. Spread of the three force minima 1.73 → 0.0013 pN; Sader-Jarvis closure 8.64 → 0.0011 $\sigma$.

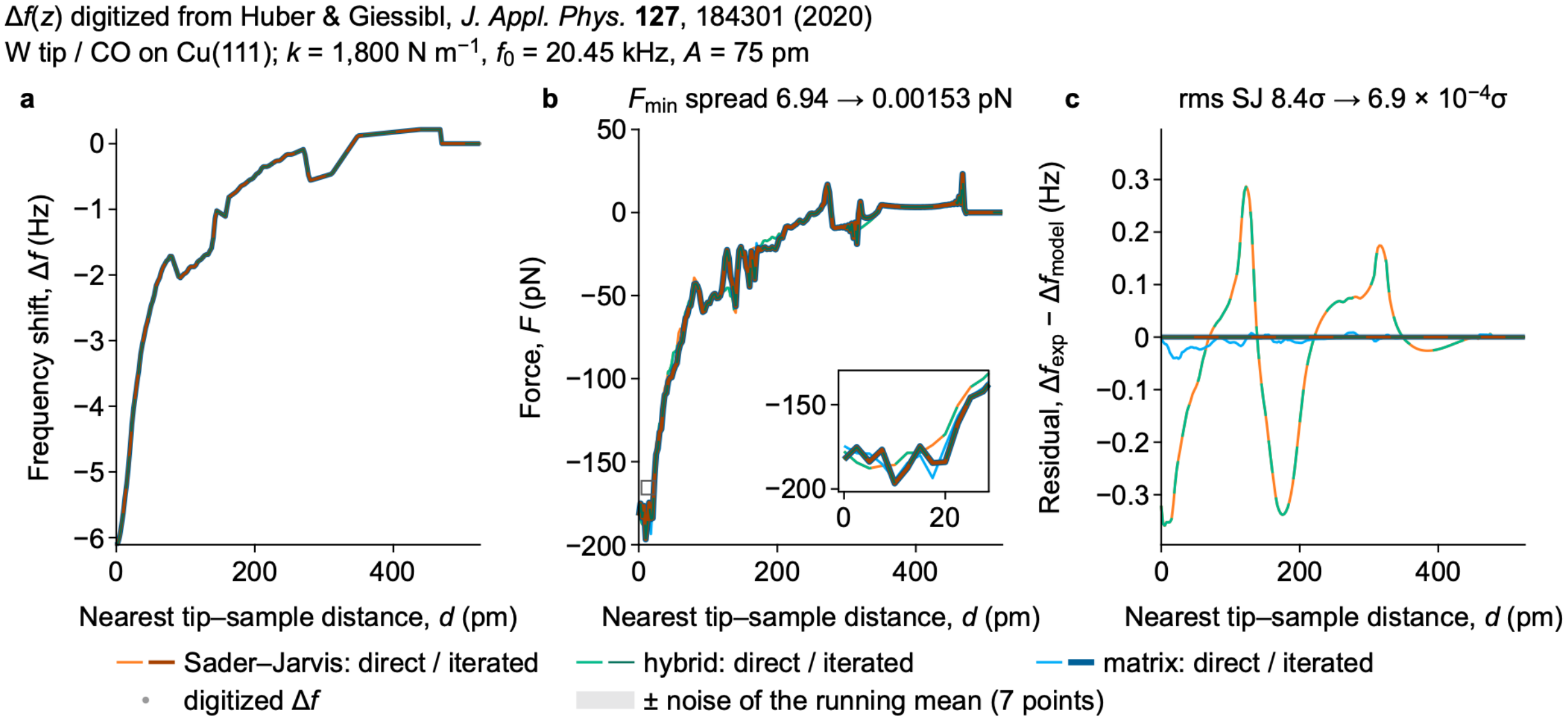

**Fig. R72 | W tip / CO on Cu(111).** Panels as in Fig. R5. Frequency-shift curve digitized from Fig. 2 of [R20]; $k$ = 1,800 N m$^{-1}$, $f_0$ = 20.45 kHz, $A$ = 75 pm. Spread of the three force minima 6.94 → 0.0015 pN; Sader-Jarvis closure 8.43 → $6.9×10^{-4}$ $\sigma$.

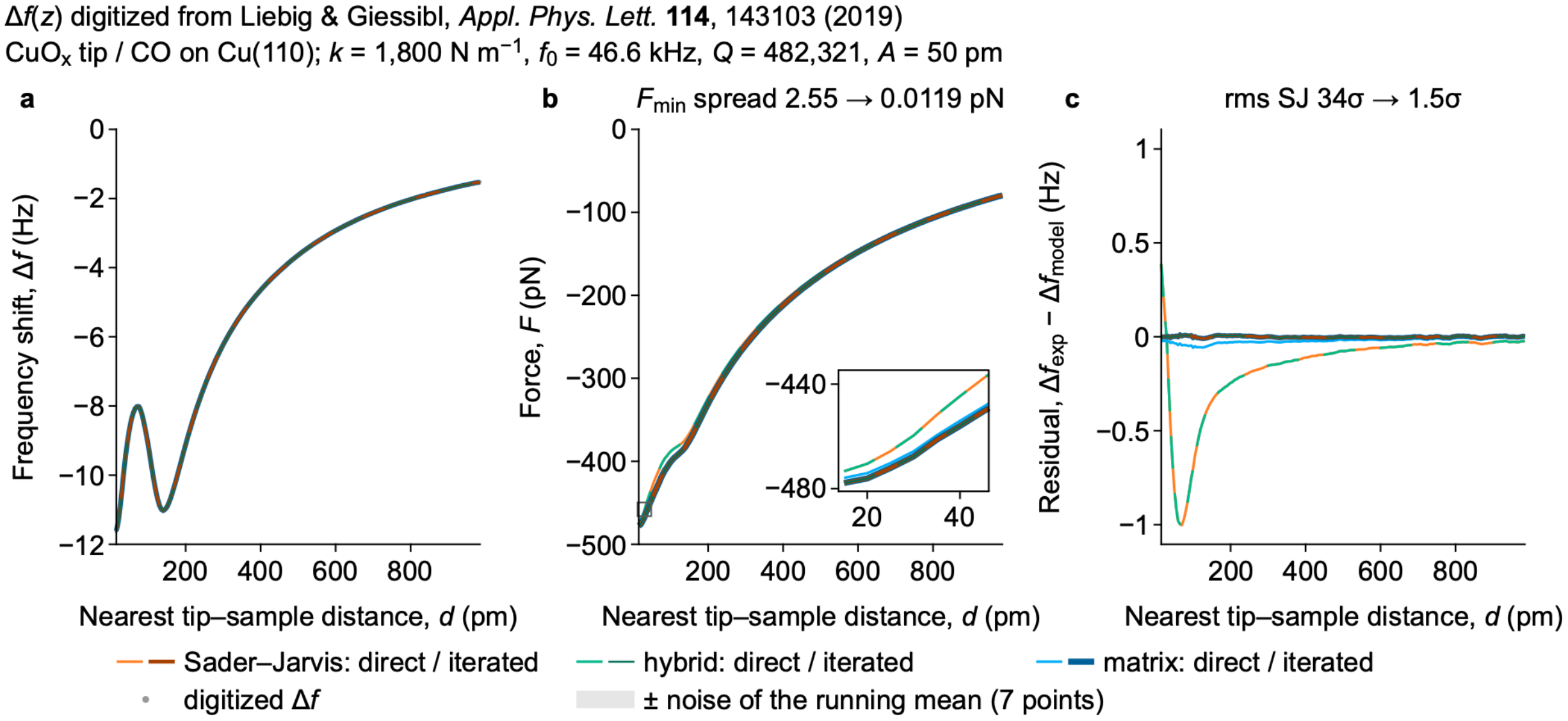

**Fig. R73 | $CuO_x$ tip / CO on Cu(110).** Panels as in Fig. R5. Frequency-shift curve digitized from Fig. 2b of [R34]; $k$ = 1,800 N $m^{-1}$, $f_0$ = 46.6 kHz, $Q$ = 482,321, $A$ = 50 pm. Spread of the three force minima 2.55 → 0.012 pN; Sader-Jarvis closure 34.2 → 1.49 $\sigma$.

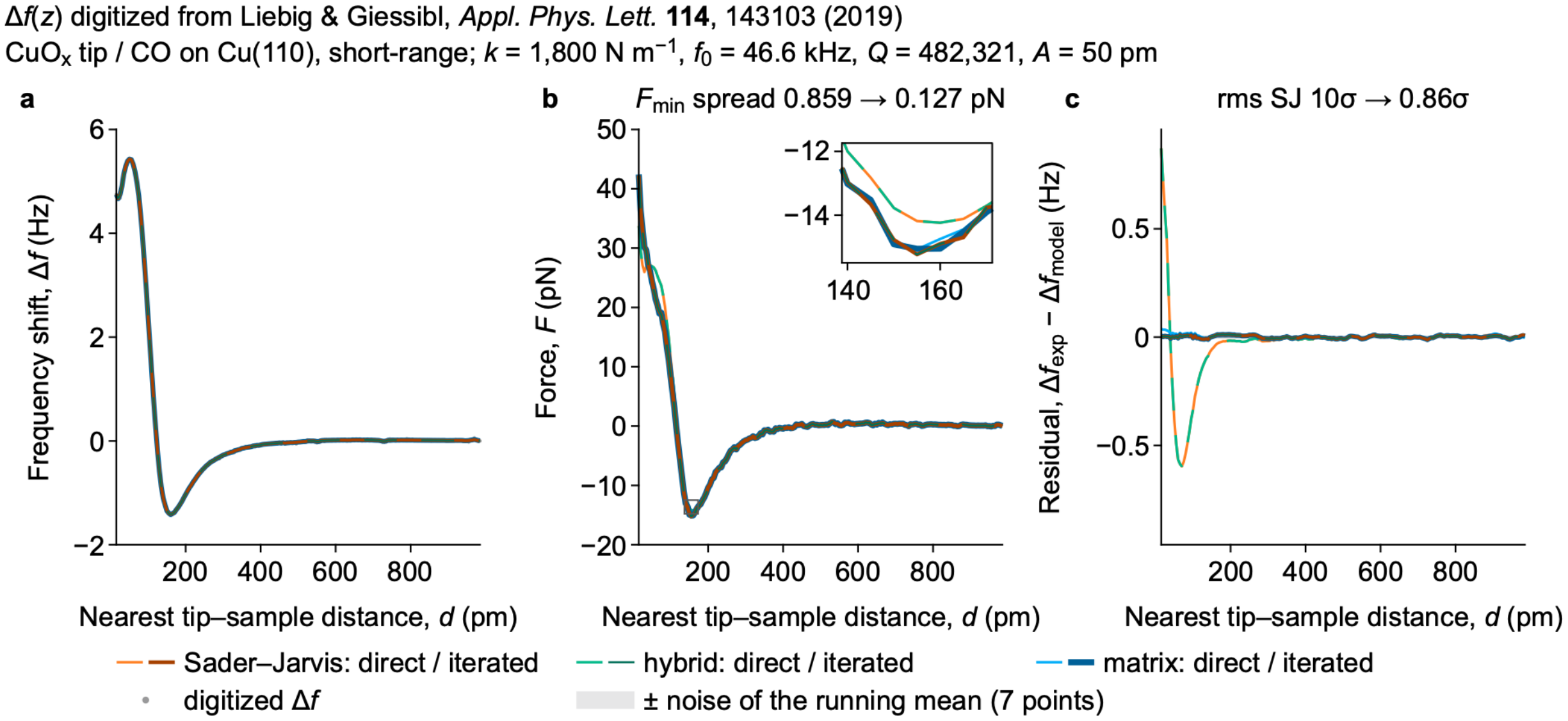

**Fig. R74 | $CuO_x$ tip / CO on Cu(110), short-range.** Panels as in Fig. R5. Frequency-shift curve digitized from Fig. 2b of [R34]; $k$ = 1,800 N $m^{-1}$, $f_0$ = 46.6 kHz, $Q$ = 482,321, $A$ = 50 pm. Spread of the three force minima 0.86 → 0.13 pN; Sader-Jarvis closure 10.5 → 0.86 $\sigma$.

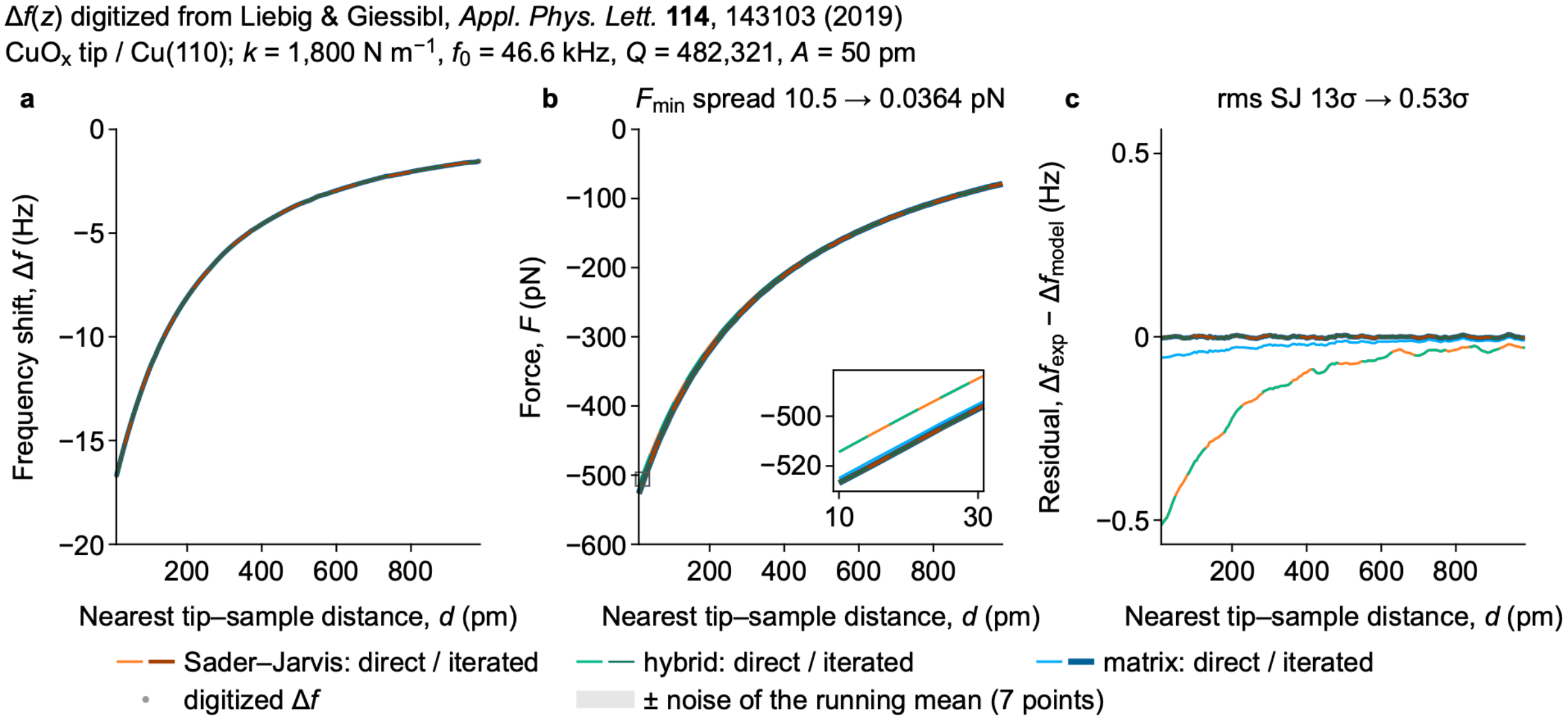

**Fig. R75 | $CuO_x$ tip / Cu(110).** Panels as in Fig. R5. Frequency-shift curve digitized from Fig. 2b of [R34]; $k$ = 1,800 N $m^{-1}$, $f_0$ = 46.6 kHz, $Q$ = 482,321, $A$ = 50 pm. Spread of the three force minima 10.5 → 0.036 pN; Sader-Jarvis closure 12.6 → 0.53 $\sigma$.

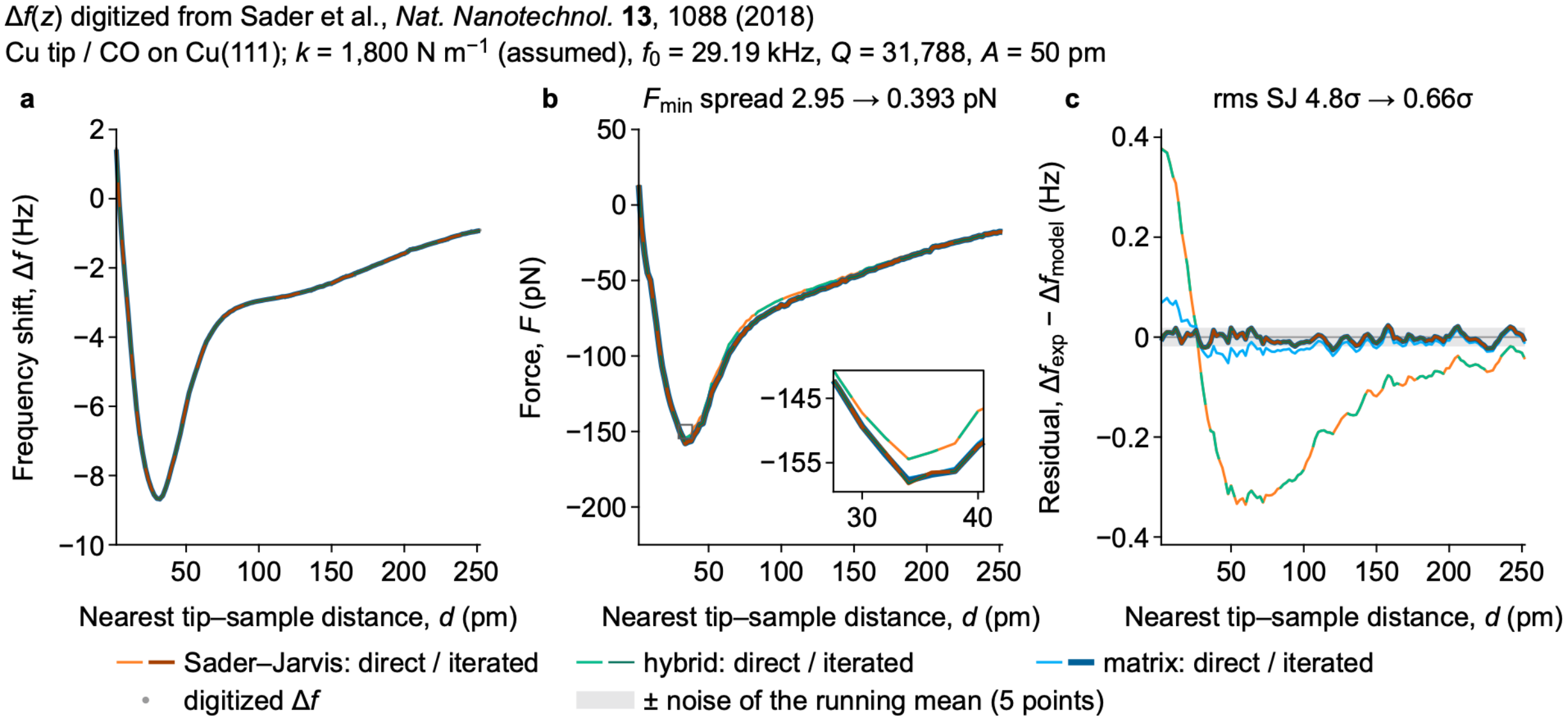

**Fig. R76 | Cu tip / CO on Cu(111).** Panels as in Fig. R5. Frequency-shift curve digitized from Fig. 4c of [R25]; $k$ = 1,800 N $m^{-1}$ (assumed), $f_0$ = 29.19 kHz, $Q$ = 31,788, $A$ = 50 pm. Spread of the three force minima 2.95 → 0.39 pN; Sader-Jarvis closure 4.78 → 0.66 $\sigma$.

## R3.4 Physisorption to Chemisorption

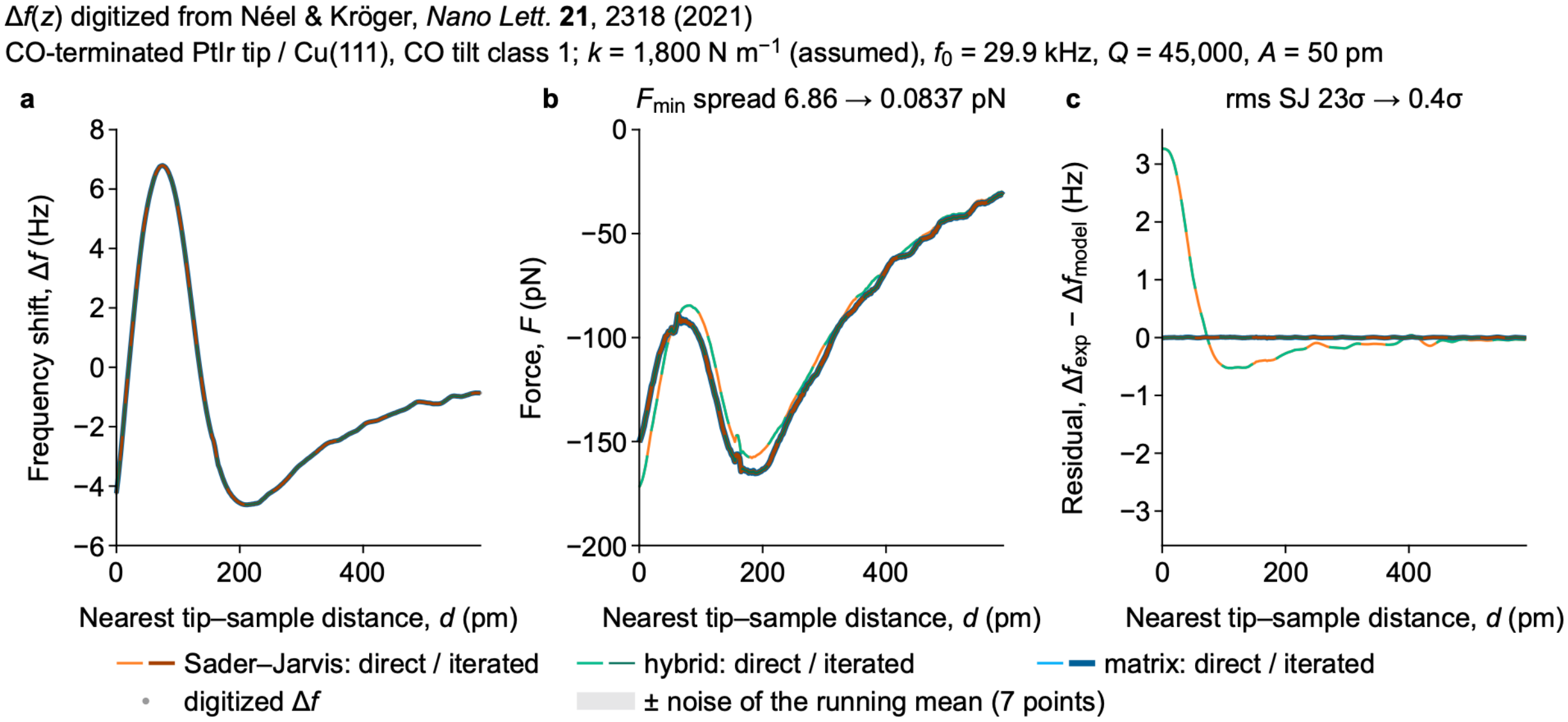

**Fig. R77 | CO-terminated PtIr tip / Cu(111), CO tilt class 1.** Panels as in Fig. R5. Frequency-shift curve digitized from Fig. 2 of [R35]; $k$ = 1,800 N m$^{-1}$ (assumed), $f_0$ = 29.9 kHz, $Q$ = 45,000, $A$ = 50 pm. Spread of the three force minima 6.86 → 0.084 pN; Sader-Jarvis closure 22.5 → 0.4 $\sigma$.

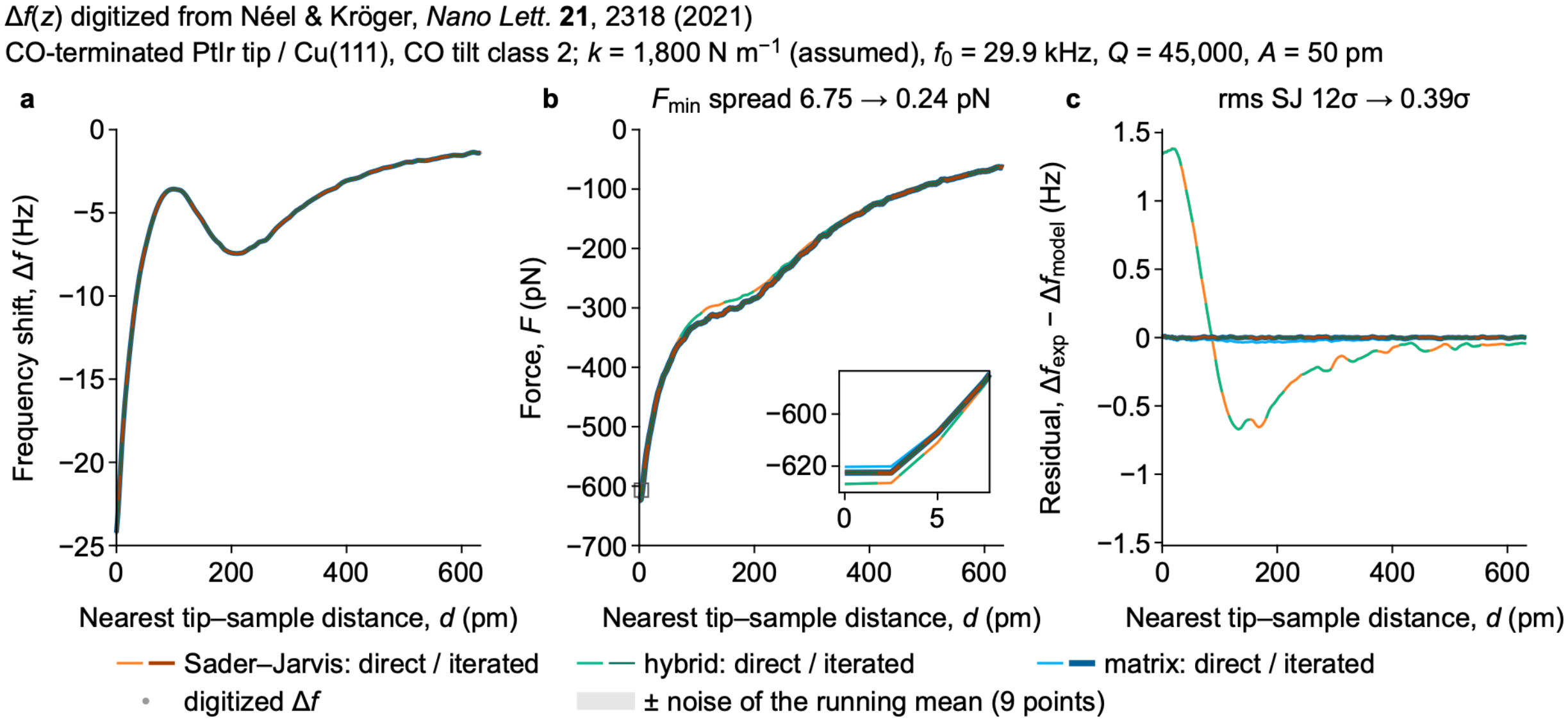

**Fig. R78 | CO-terminated PtIr tip / Cu(111), CO tilt class 2.** Panels as in Fig. R5. Frequency-shift curve digitized from Fig. 2 of [R35]; $k$ = 1,800 N m$^{-1}$ (assumed), $f_0$ = 29.9 kHz, $Q$ = 45,000, $A$ = 50 pm. Spread of the three force minima 6.75 → 0.24 pN; Sader-Jarvis closure 11.5 → 0.39 $\sigma$.

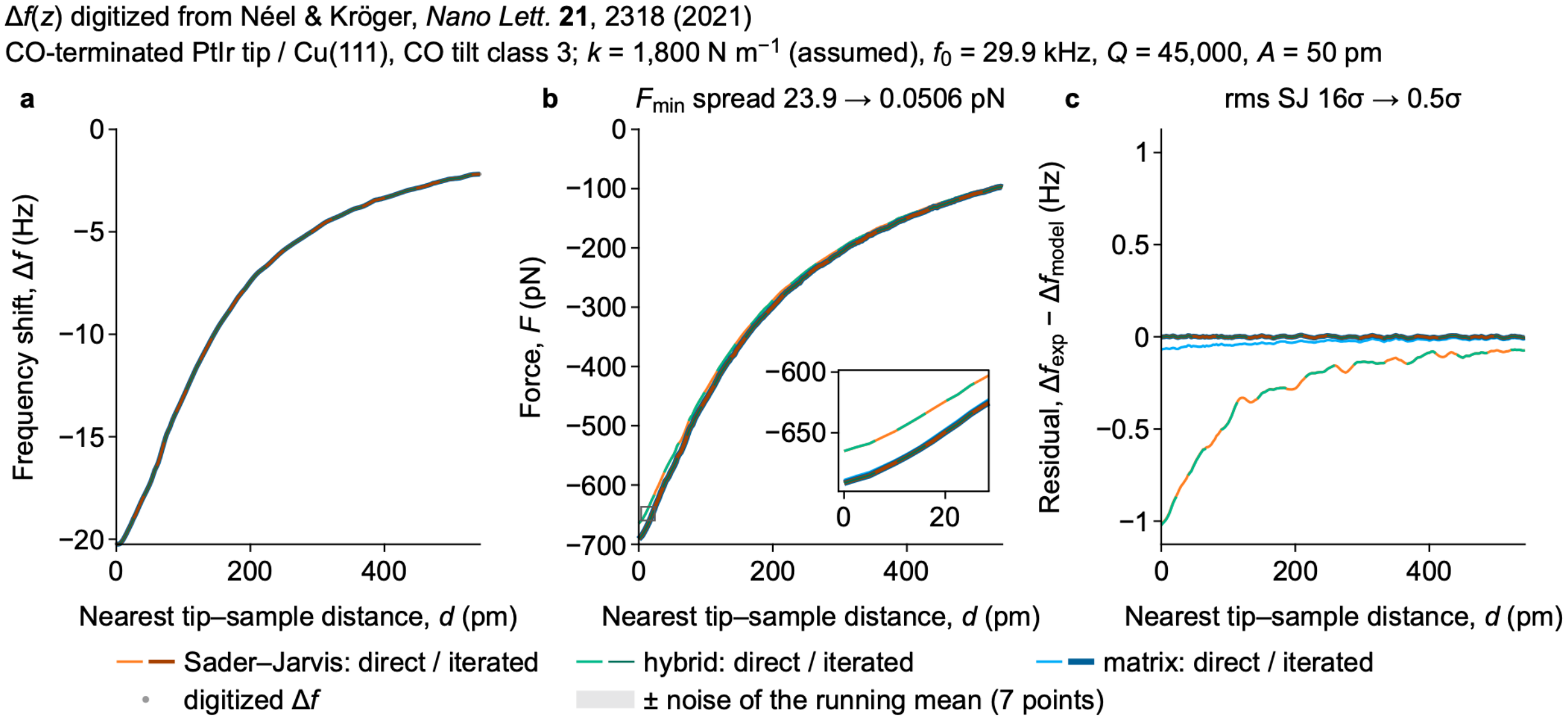

**Fig. R79 | CO-terminated PtIr tip / Cu(111), CO tilt class 3.** Panels as in Fig. R5. Frequency-shift curve digitized from Fig. 2 of [R35]; $k$ = 1,800 N m$^{-1}$ (assumed), $f_0$ = 29.9 kHz, $Q$ = 45,000, $A$ = 50 pm. Spread of the three force minima 23.9 → 0.051 pN; Sader-Jarvis closure 16.4 → 0.5 $\sigma$.

## R3.5 Functionalized Tips and Molecules

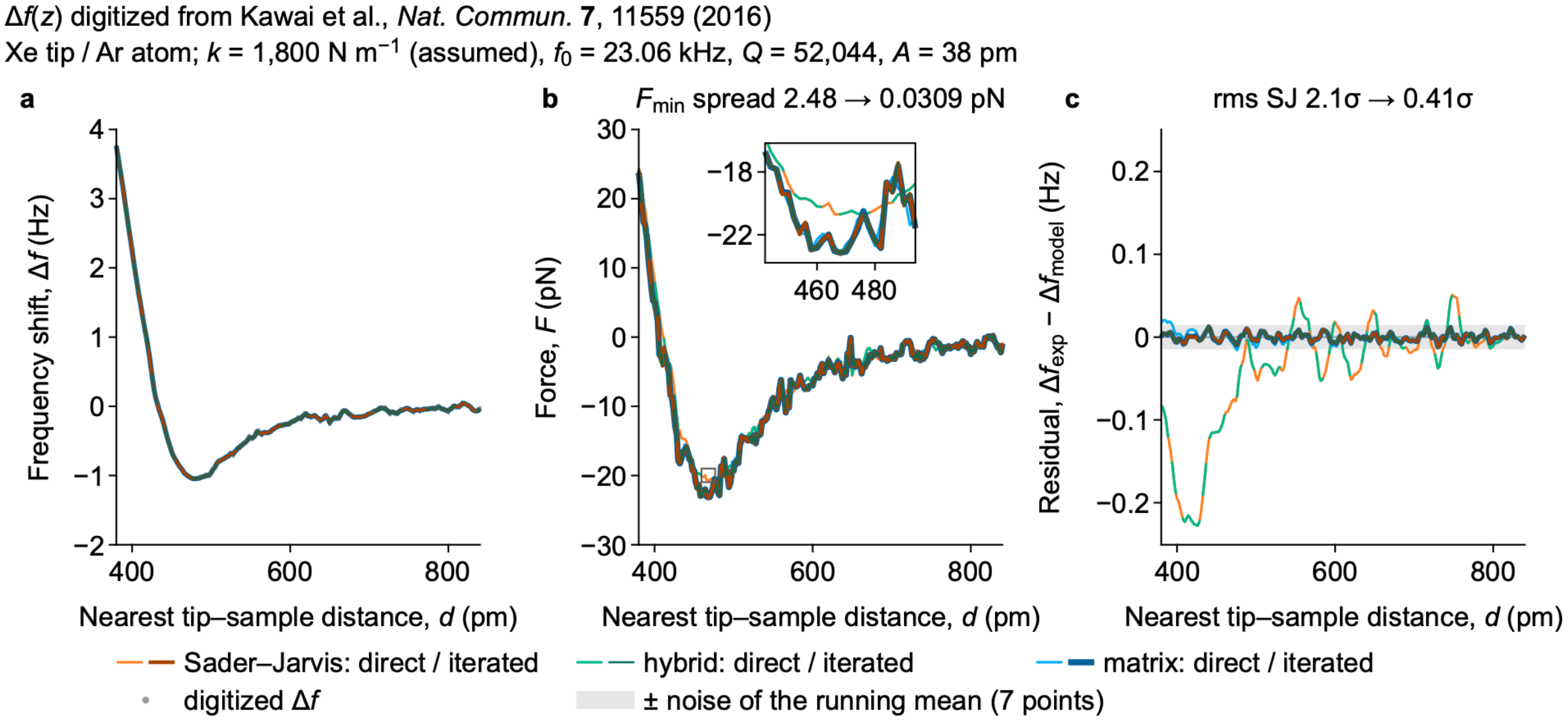

**Fig. R80 | Xe tip / Ar atom.** Panels as in Fig. R5. Frequency-shift curve digitized from Fig. 3c of [R6]; $k$ = 1,800 N m$^{-1}$ (assumed), $f_0$ = 23.06 kHz, $Q$ = 52,044, $A$ = 38 pm. Spread of the three force minima 2.48 → 0.031 pN; Sader-Jarvis closure 2.06 → 0.41 $\sigma$.

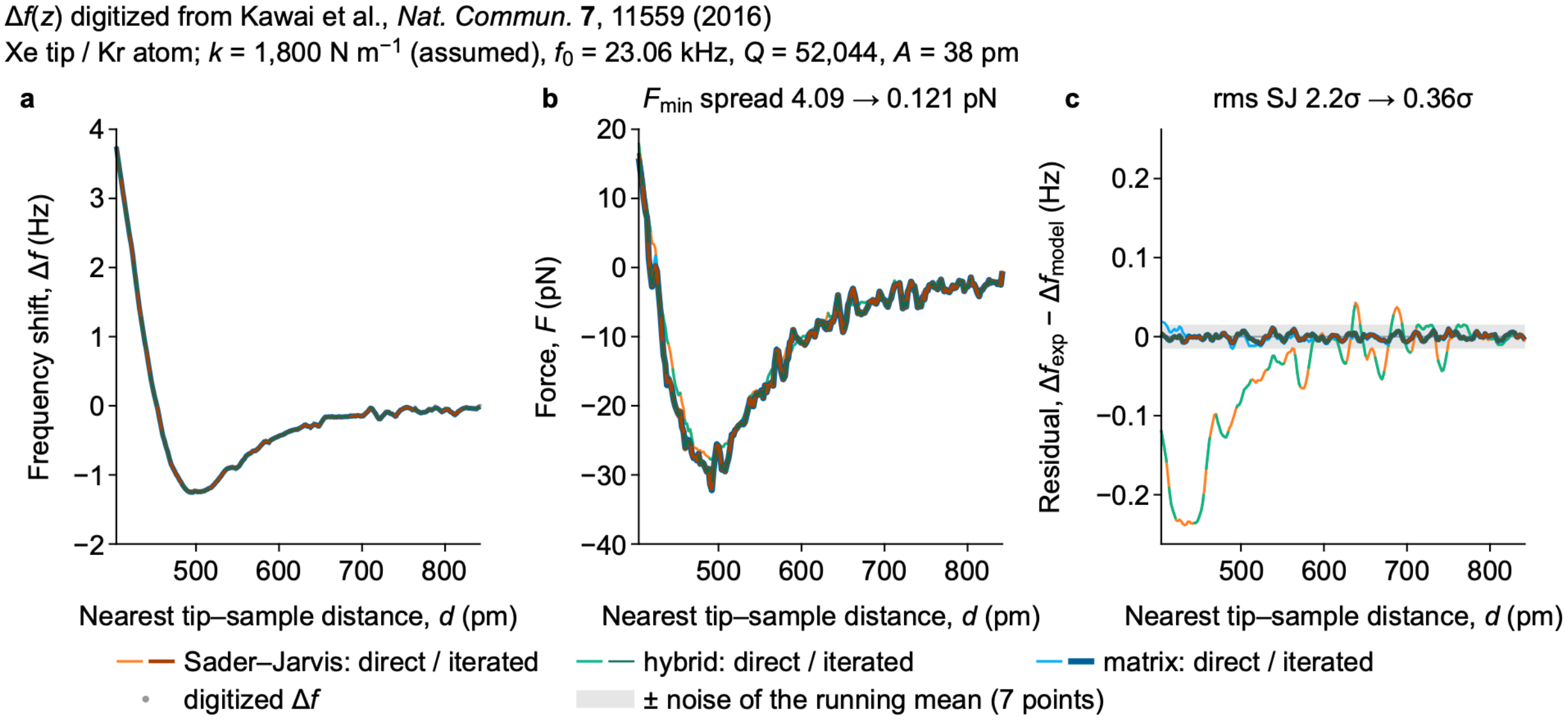

**Fig. R81 | Xe tip / Kr atom.** Panels as in Fig. R5. Frequency-shift curve digitized from Fig. 3c of [R6]; $k$ = 1,800 N $m^{-1}$ (assumed), $f_0$ = 23.06 kHz, $Q$ = 52,044, $A$ = 38 pm. Spread of the three force minima 4.09 → 0.12 pN; Sader-Jarvis closure 2.25 → 0.36 $\sigma$.

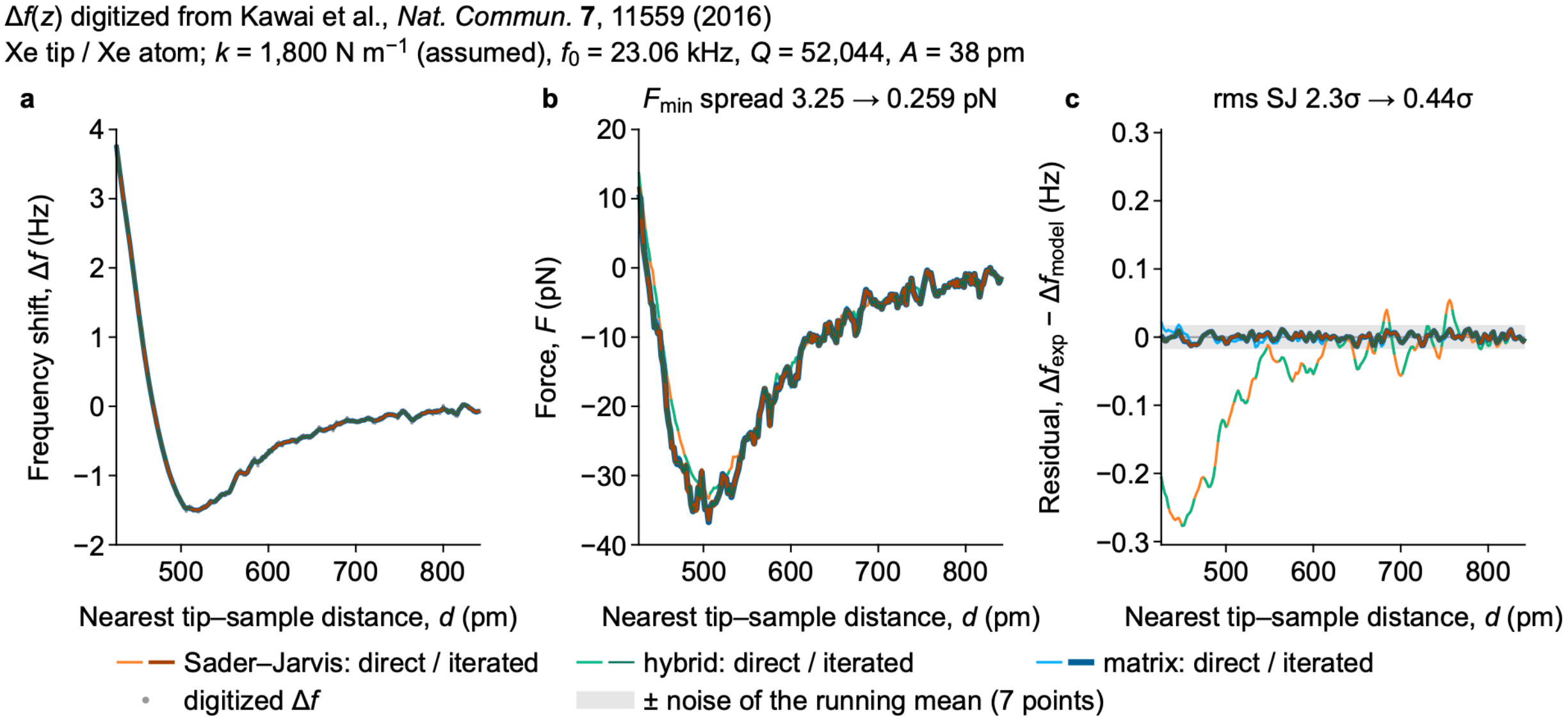

**Fig. R82 | Xe tip / Xe atom.** Panels as in Fig. R5. Frequency-shift curve digitized from Fig. 3c of [R6]; $k$ = 1,800 N $m^{-1}$ (assumed), $f_0$ = 23.06 kHz, $Q$ = 52,044, $A$ = 38 pm. Spread of the three force minima 3.25 → 0.26 pN; Sader-Jarvis closure 2.29 → 0.44 $\sigma$.

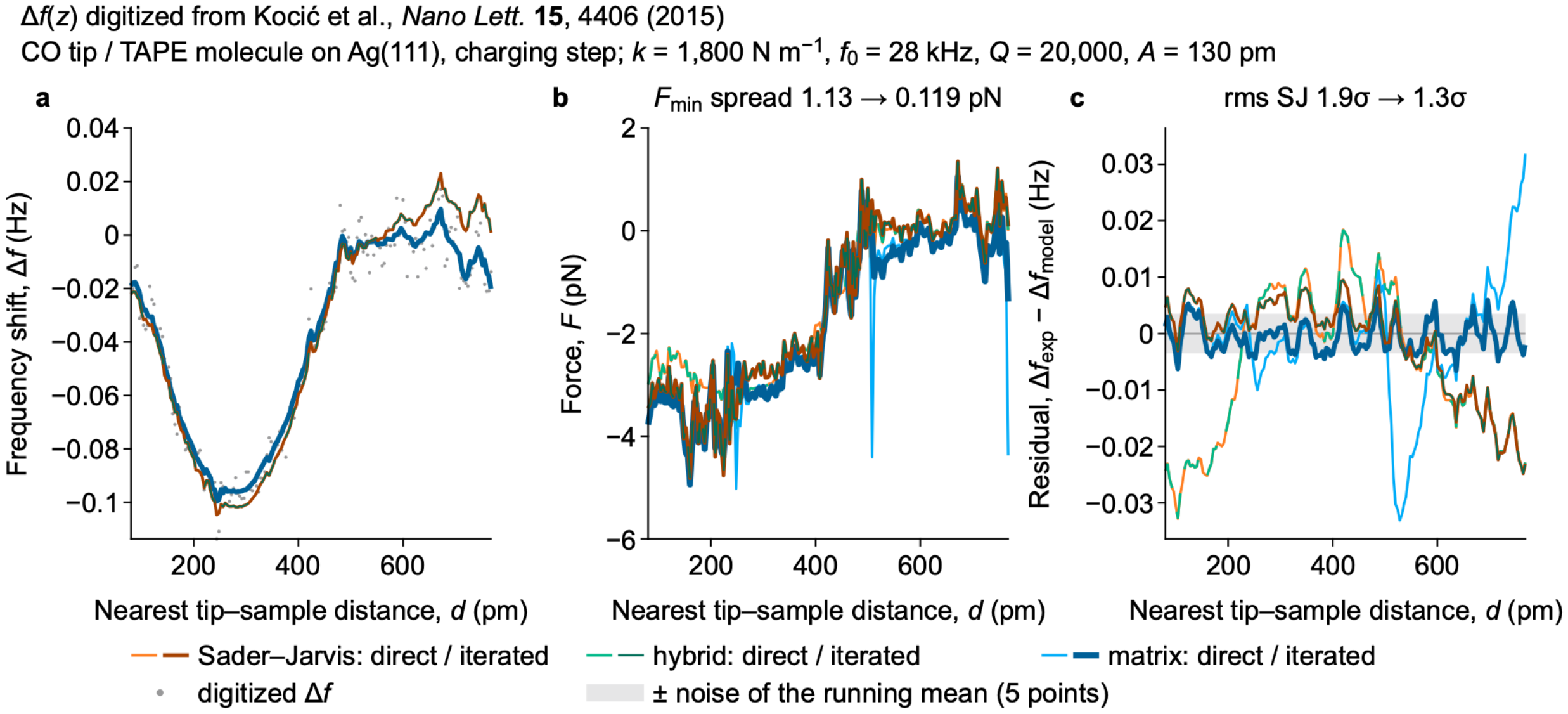

**Fig. R83 | CO tip / TAPE molecule on Ag(111), charging step.** Panels as in Fig. R5. Frequency-shift curve digitized from Fig. 3a of [R36]; $k$ = 1,800 N m$^{-1}$, $f_0$ = 28 kHz, $Q$ = 20,000, $A$ = 130 pm. Spread of the three force minima 1.13 → 0.12 pN; Sader-Jarvis closure 1.91 → 1.28 $\sigma$.

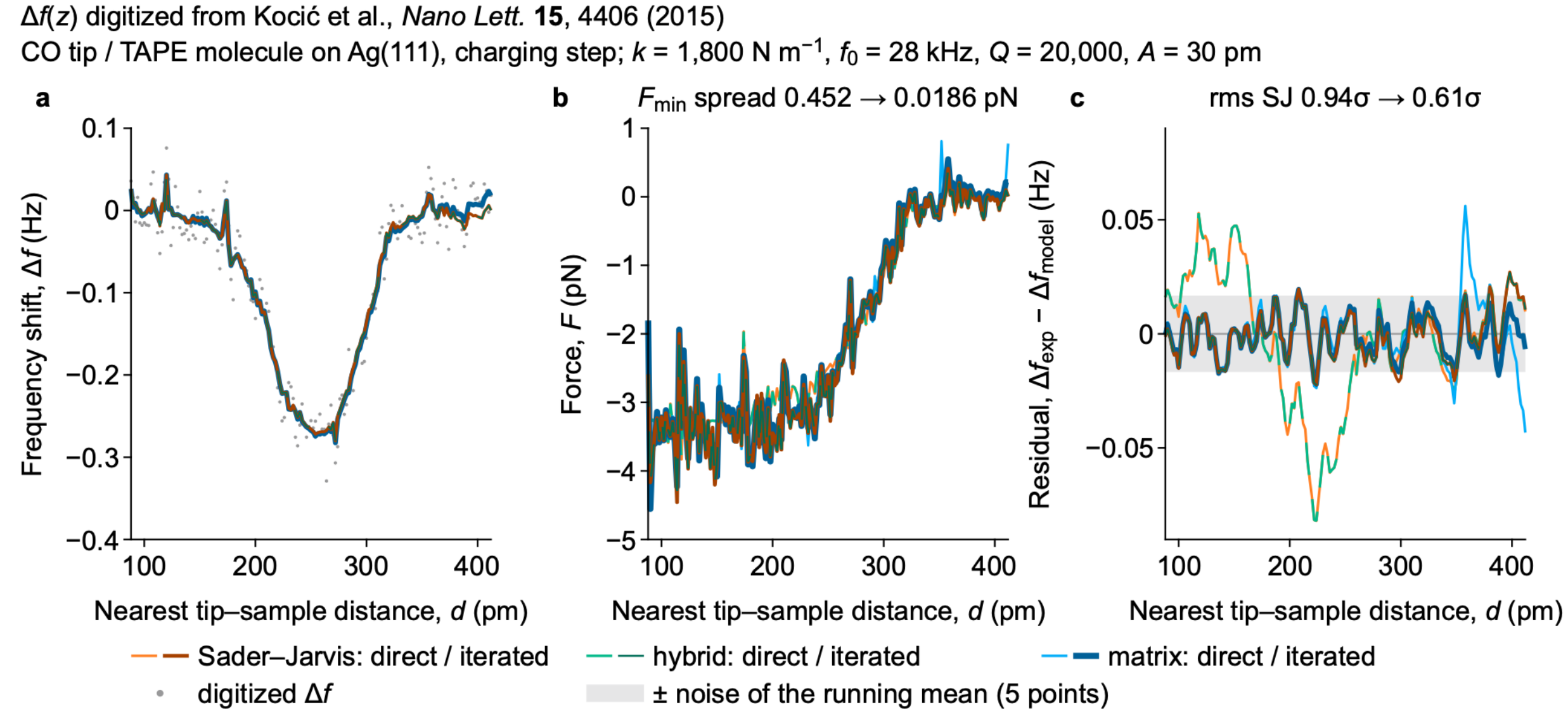

**Fig. R84 | CO tip / TAPE molecule on Ag(111), charging step.** Panels as in Fig. R5. Frequency-shift curve digitized from Fig. 3b of [R36]; $k$ = 1,800 N m$^{-1}$, $f_0$ = 28 kHz, $Q$ = 20,000, $A$ = 30 pm. Spread of the three force minima 0.45 → 0.019 pN; Sader-Jarvis closure 0.94 → 0.61 $\sigma$.

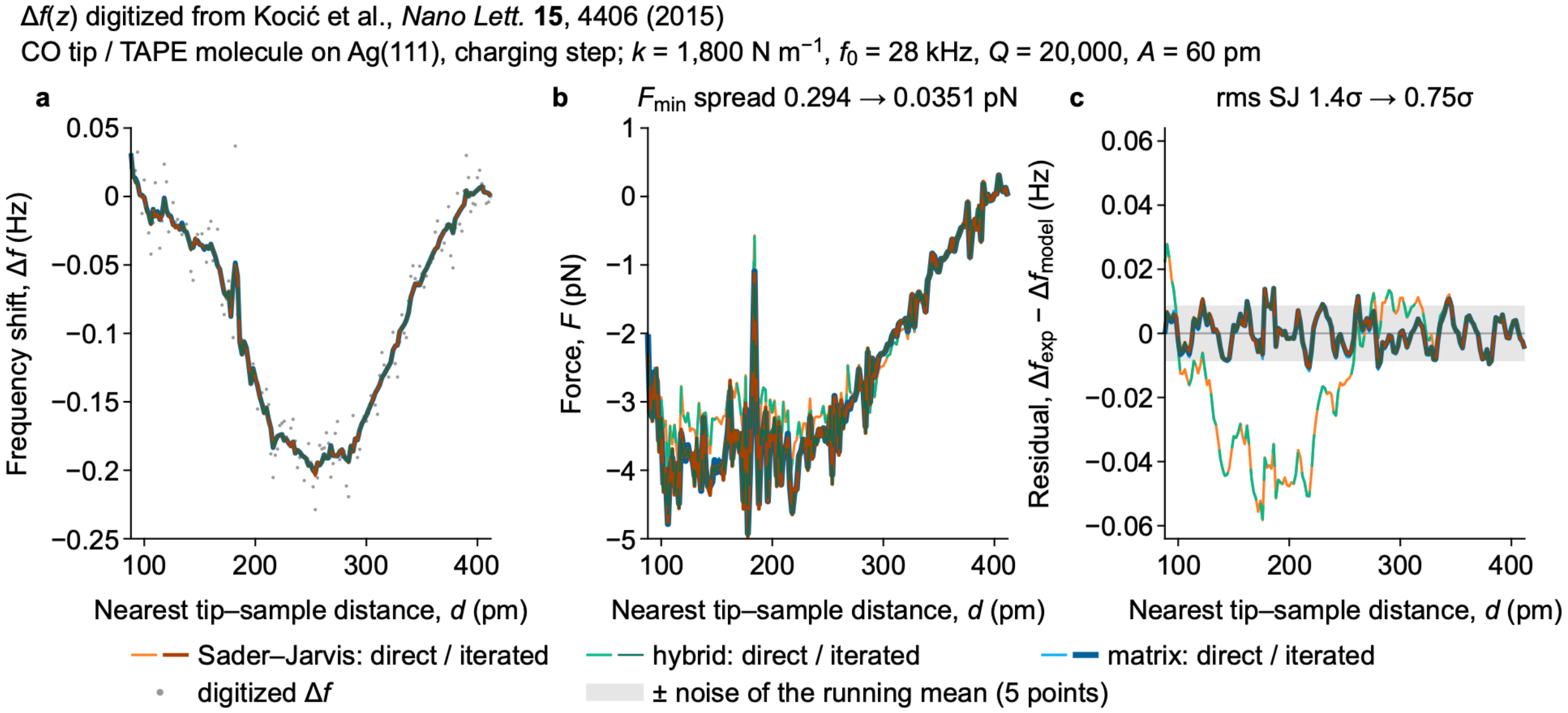

**Fig. R85 | CO tip / TAPE molecule on Ag(111), charging step.** Panels as in Fig. R5. Frequency-shift curve digitized from Fig. 3b of [R36]; $k = 1{,}800$ N m$^{-1}$, $f_0 = 28$ kHz, $Q = 20{,}000$, $A = 60$ pm. Spread of the three force minima 0.29 → 0.035 pN; Sader-Jarvis closure 1.44 → 0.75 $\sigma$.

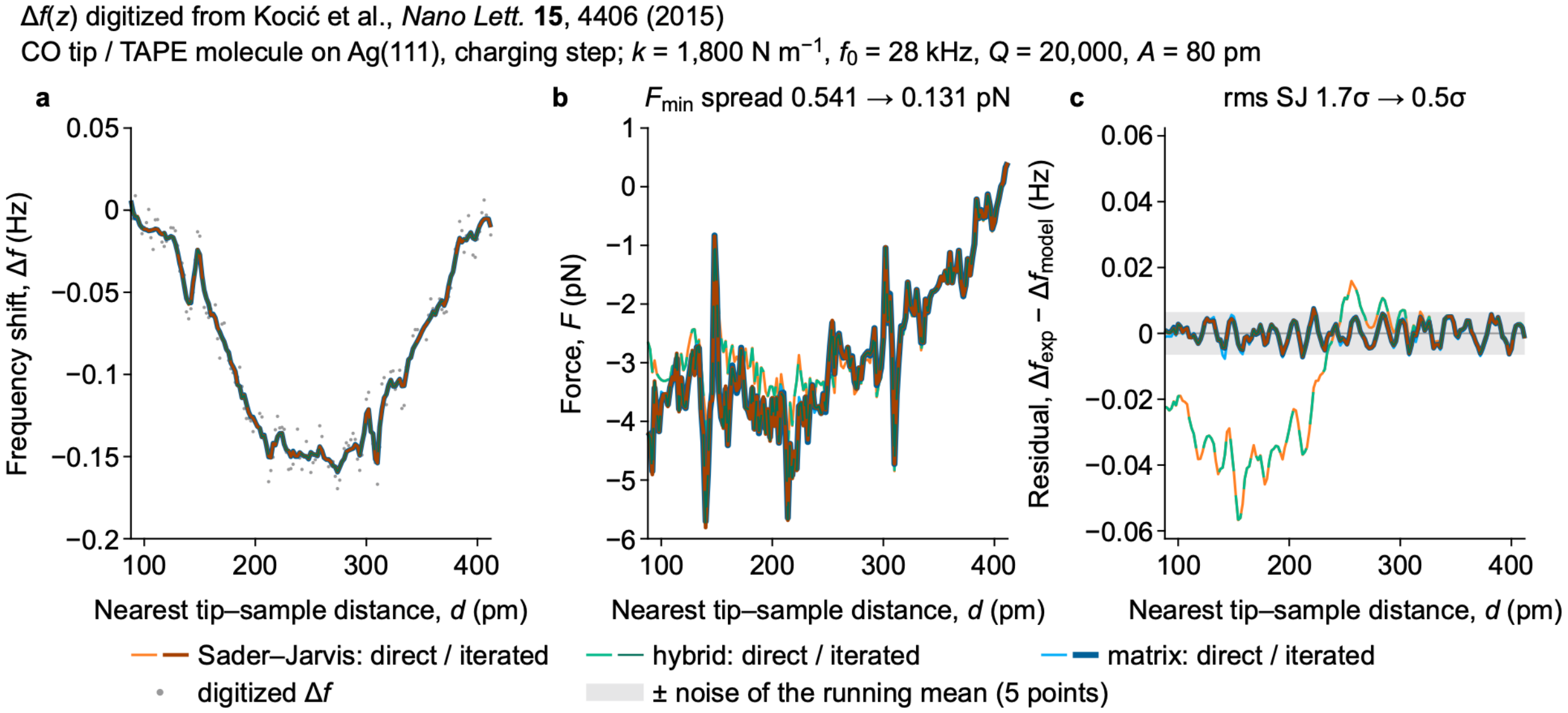

**Fig. R86 | CO tip / TAPE molecule on Ag(111), charging step.** Panels as in Fig. R5. Frequency-shift curve digitized from Fig. 3b of [R36]; $k = 1{,}800$ N m$^{-1}$, $f_0 = 28$ kHz, $Q = 20{,}000$, $A = 80$ pm. Spread of the three force minima 0.54 → 0.13 pN; Sader-Jarvis closure 1.66 → 0.5 $\sigma$.

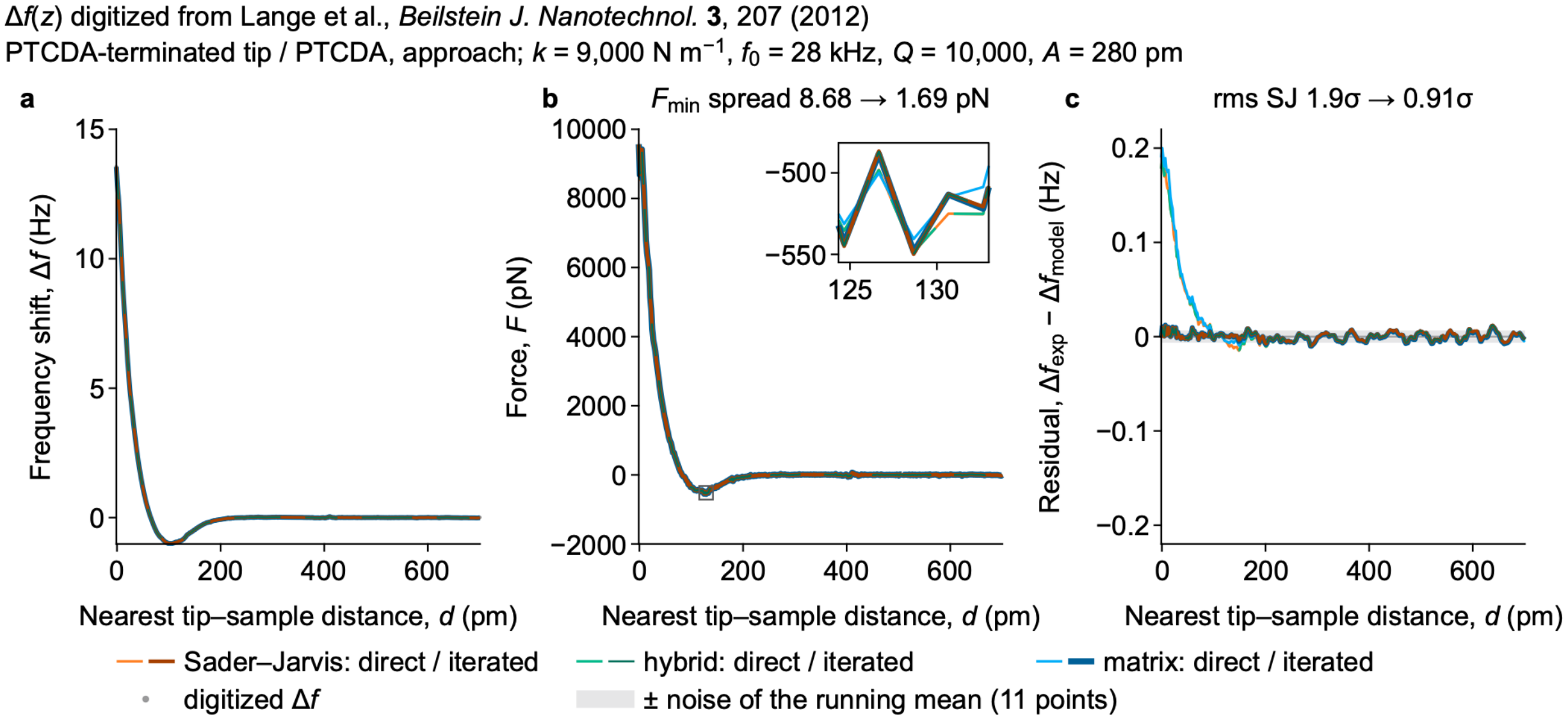

**Fig. R87 | PTCDA-terminated tip / PTCDA, approach.** Panels as in Fig. R5. Frequency-shift curve digitized from Fig. 3 of [R37]; $k$ = 9,000 N m$^{-1}$, $f_0$ = 28 kHz, $Q$ = 10,000, $A$ = 280 pm. Spread of the three force minima 8.68 → 1.69 pN; Sader-Jarvis closure 1.85 → 0.91 $\sigma$.

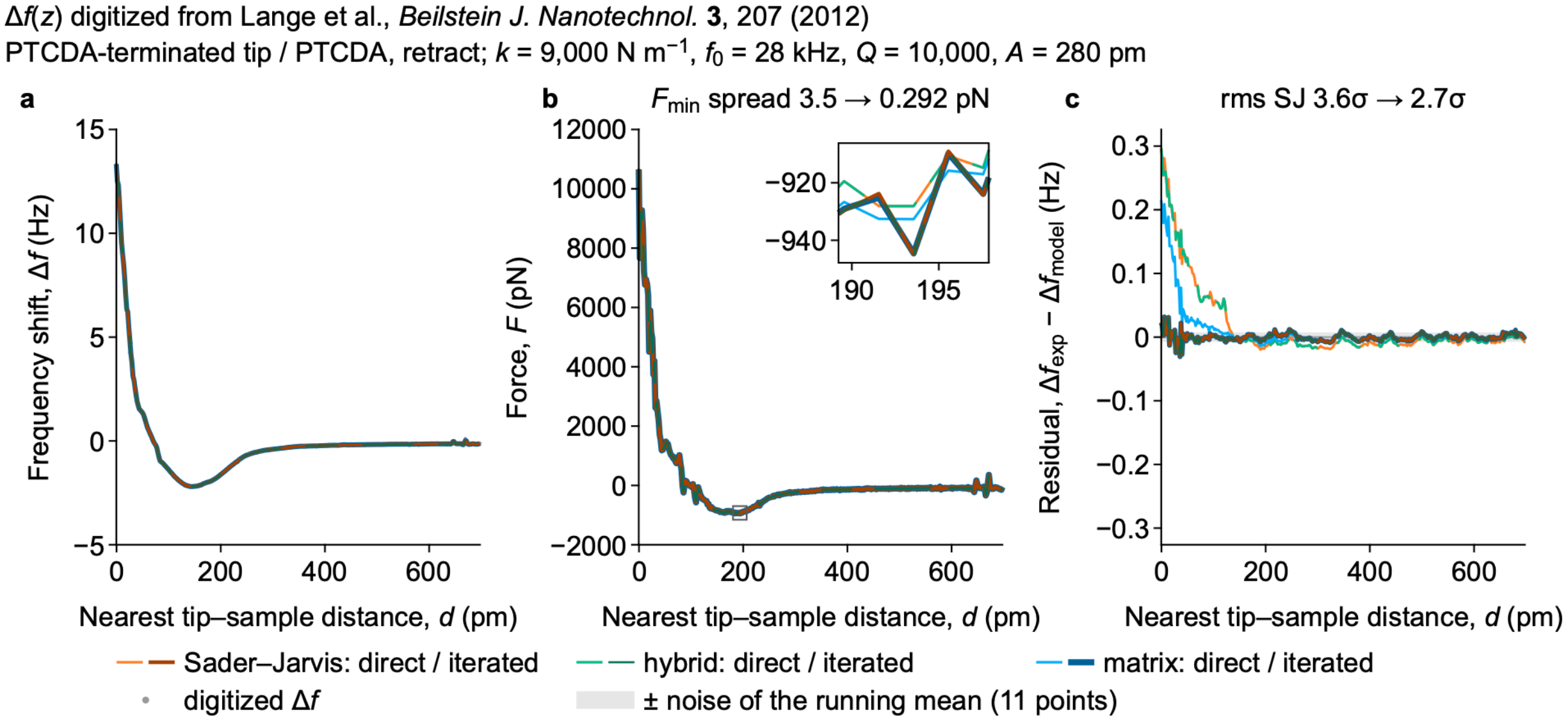

**Fig. R88 | PTCDA-terminated tip / PTCDA, retract.** Panels as in Fig. R5. Frequency-shift curve digitized from Fig. 3 of [R37]; $k$ = 9,000 N m$^{-1}$, $f_0$ = 28 kHz, $Q$ = 10,000, $A$ = 280 pm. Spread of the three force minima 3.50 → 0.29 pN; Sader-Jarvis closure 3.64 → 2.66 $\sigma$.

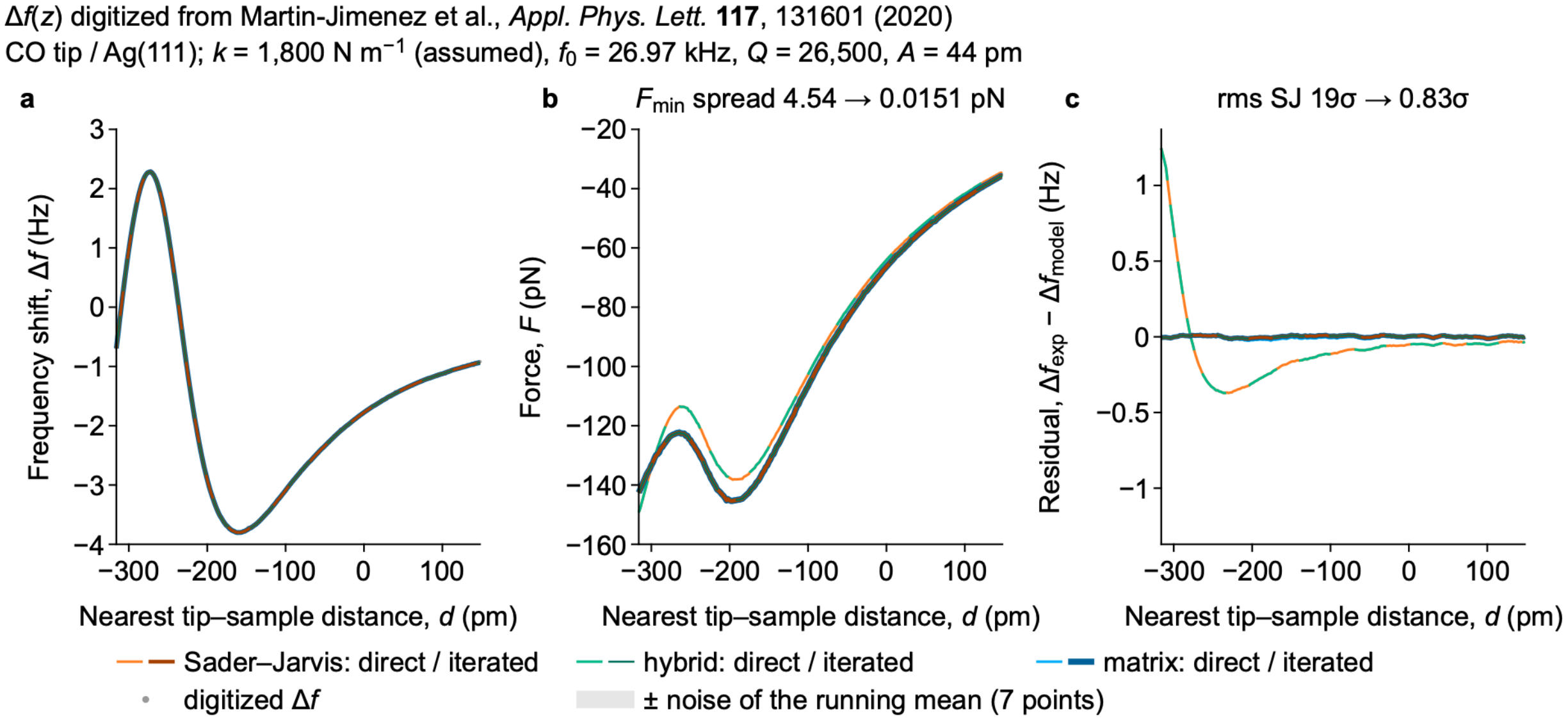

**Fig. R89 | CO tip / Ag(111).** Panels as in Fig. R5. Frequency-shift curve digitized from Fig. 2c of [R38]; $k$ = 1,800 N $m^{-1}$ (assumed), $f_0$ = 26.97 kHz, $Q$ = 26,500, $A$ = 44 pm. Spread of the three force minima 4.54 → 0.015 pN; Sader-Jarvis closure 19.3 → 0.83 $\sigma$.

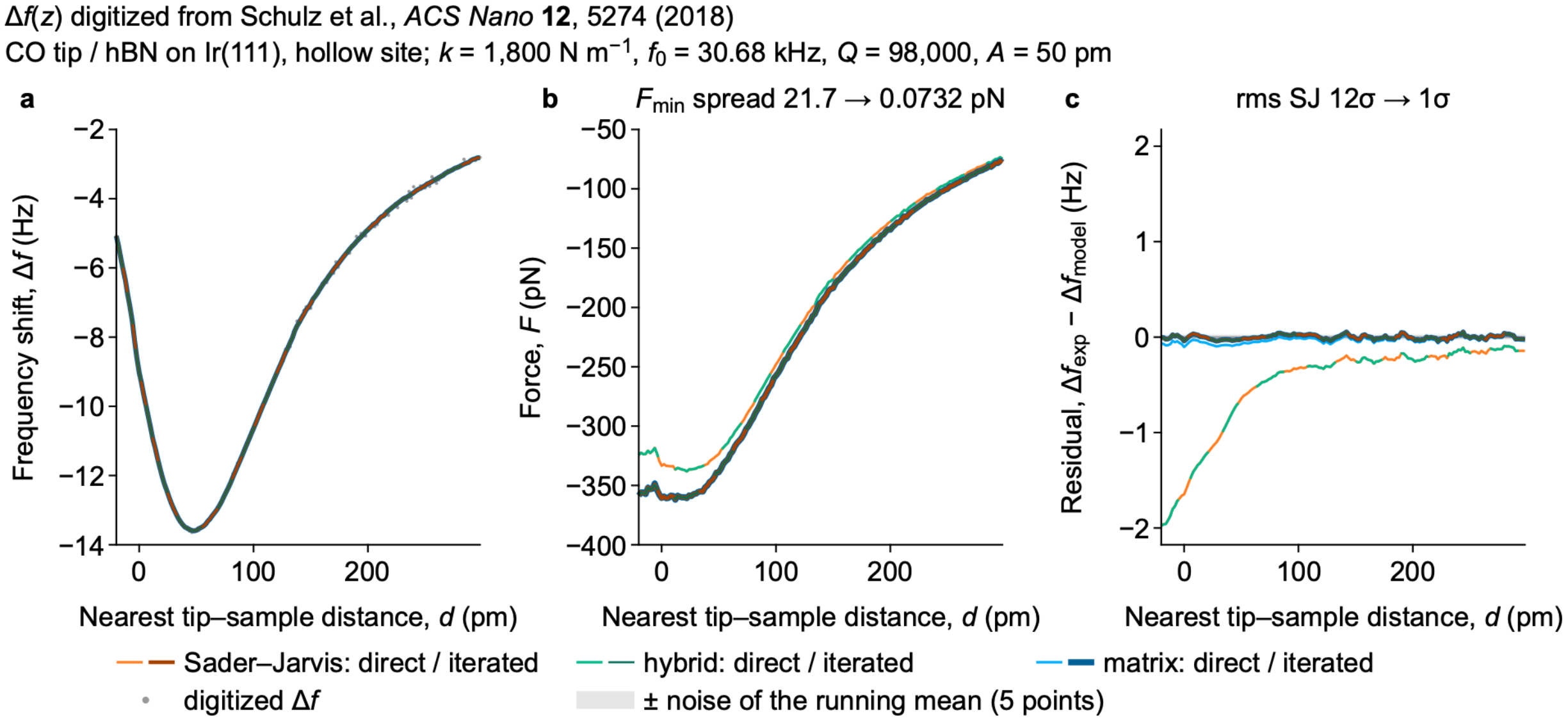

**Fig. R90 | CO tip / hBN on Ir(111), hollow site.** Panels as in Fig. R5. Frequency-shift curve digitized from Fig. 2j of [R39]; $k$ = 1,800 N $m^{-1}$, $f_0$ = 30.68 kHz, $Q$ = 98,000, $A$ = 50 pm. Spread of the three force minima 21.7 → 0.073 pN; Sader-Jarvis closure 12.4 → 1.04 $\sigma$.

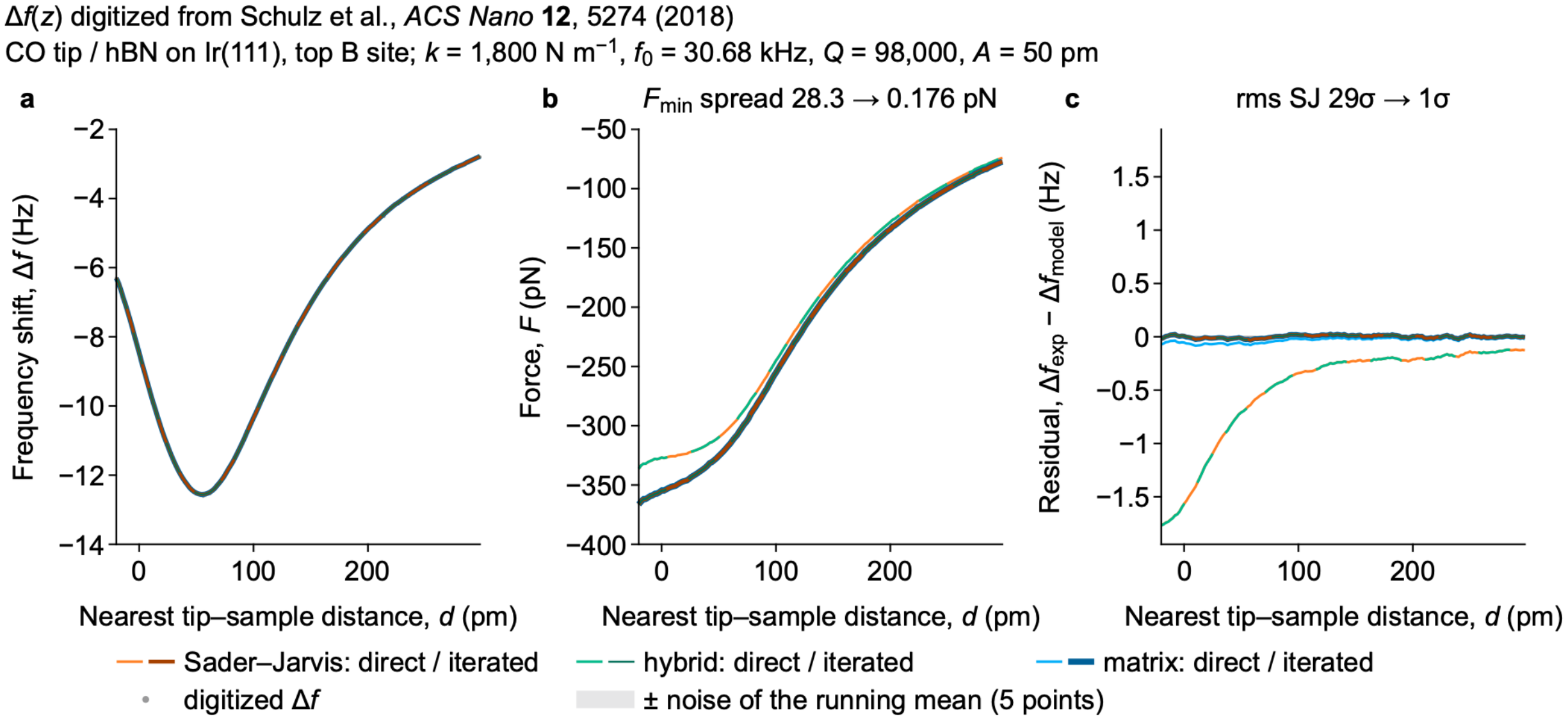

**Fig. R91 | CO tip / hBN on Ir(111), top B site.** Panels as in Fig. R5. Frequency-shift curve digitized from Fig. 2j of [R39]; $k$ = 1,800 N m$^{-1}$, $f_0$ = 30.68 kHz, $Q$ = 98,000, $A$ = 50 pm. Spread of the three force minima 28.3 → 0.18 pN; Sader-Jarvis closure 29.0 → 1.00 $\sigma$.

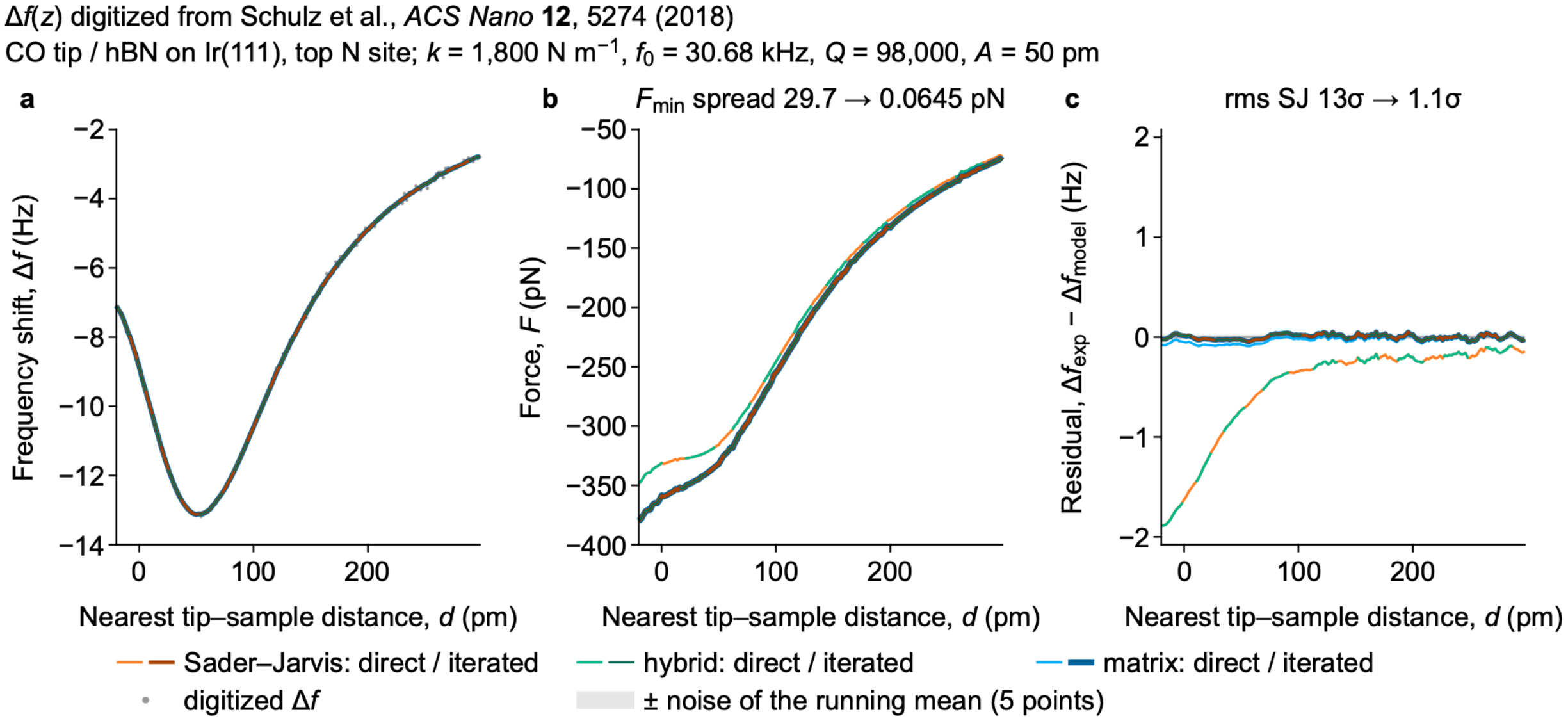

**Fig. R92 | CO tip / hBN on Ir(111), top N site.** Panels as in Fig. R5. Frequency-shift curve digitized from Fig. 2j of [R39]; $k$ = 1,800 N m$^{-1}$, $f_0$ = 30.68 kHz, $Q$ = 98,000, $A$ = 50 pm. Spread of the three force minima 29.7 → 0.065 pN; Sader-Jarvis closure 13.3 → 1.06 $\sigma$.

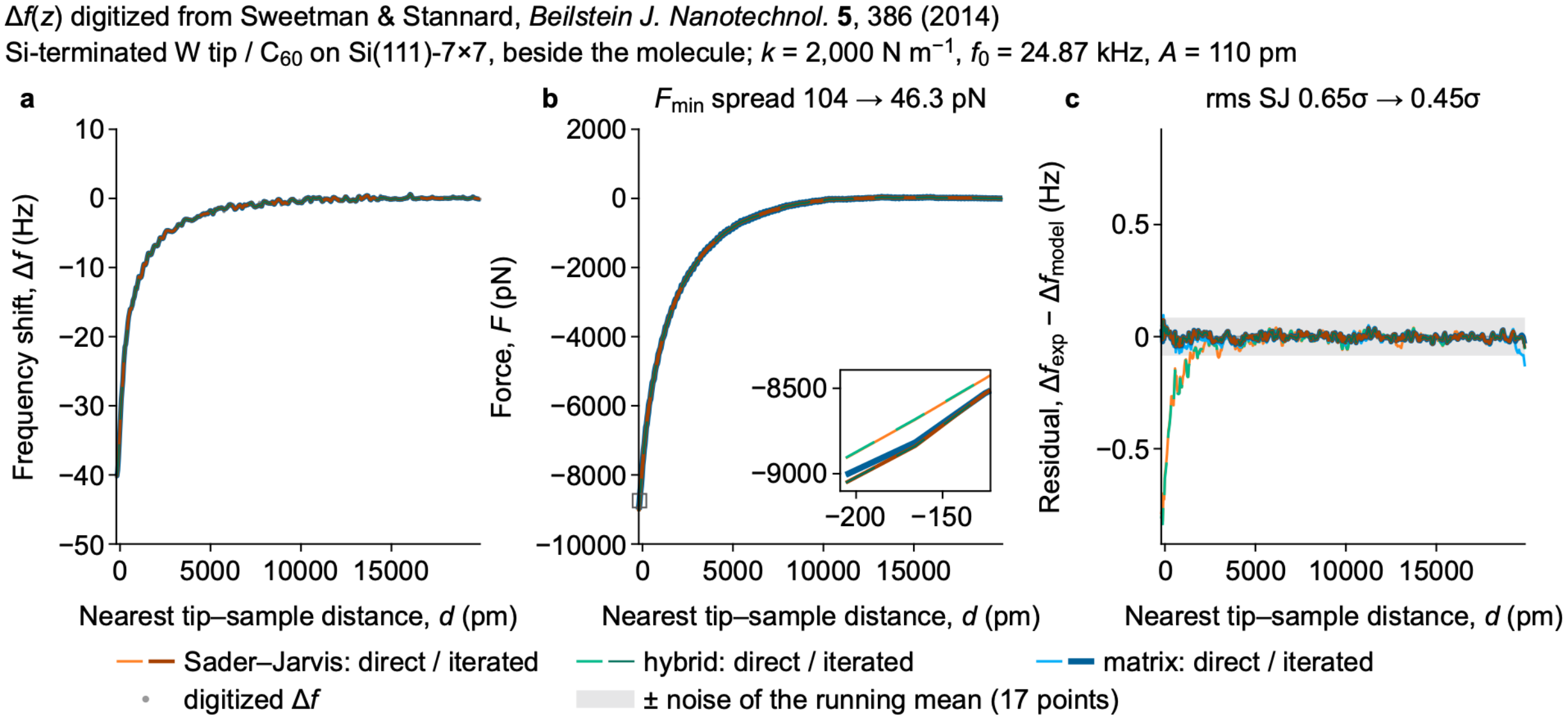

**Fig. R93 | Si-terminated W tip / $C_{60}$ on Si(111)-7×7, beside the molecule.** Panels as in Fig. R5. Frequency-shift curve digitized from Fig. 3 of [R28]; $k = 2,000$ N $m^{-1}$, $f_0 = 24.87$ kHz, $A = 110$ pm. Spread of the three force minima 104 → 46.3 pN; Sader-Jarvis closure 0.65 → 0.45 $\sigma$.

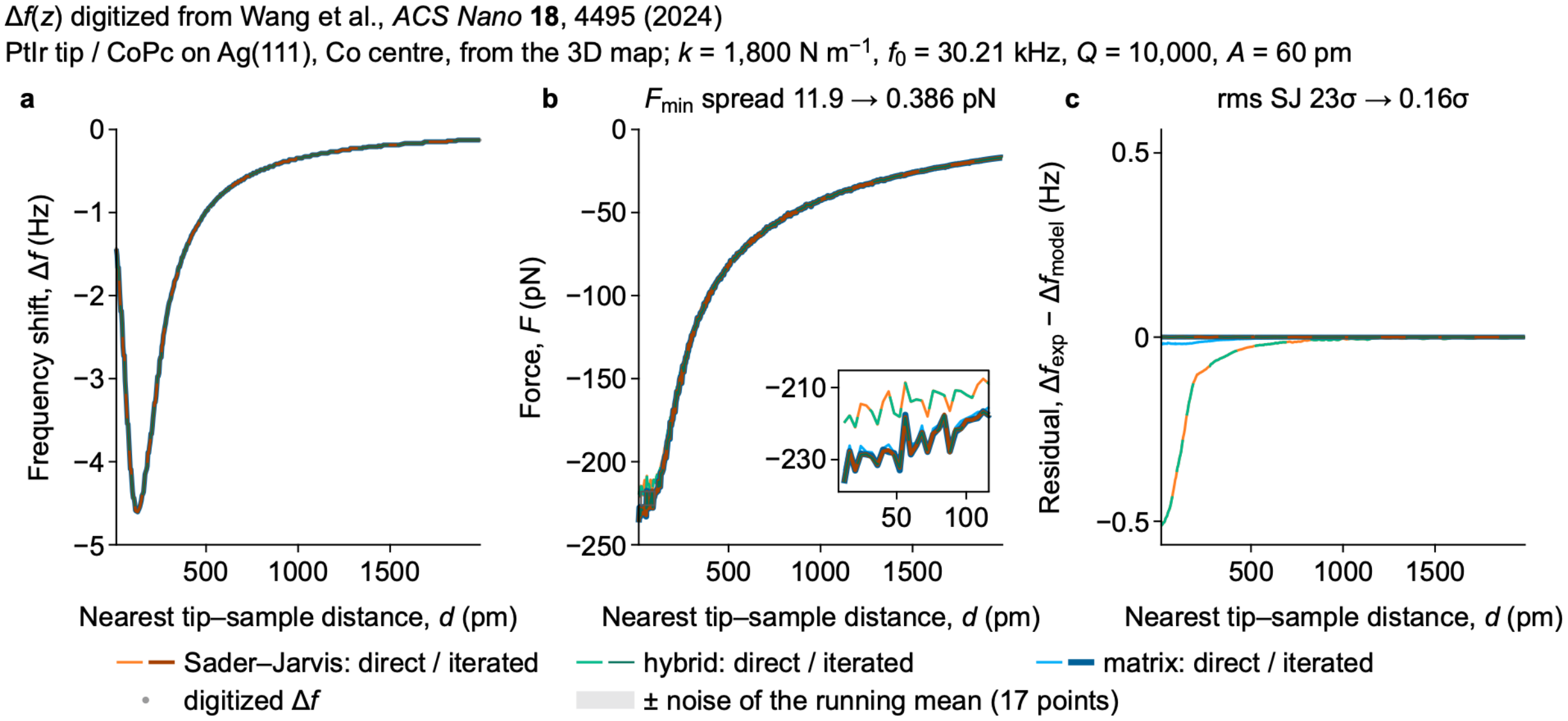

**Fig. R94 | PtIr tip / CoPc on Ag(111), Co centre, from the 3D map.** Panels as in Fig. R5. Frequency-shift curve digitized from Fig. 5 of [R40]; $k = 1,800$ N $m^{-1}$, $f_0 = 30.21$ kHz, $Q = 10,000$, $A = 60$ pm. Spread of the three force minima 11.9 → 0.39 pN; Sader-Jarvis closure 22.6 → 0.16 $\sigma$.

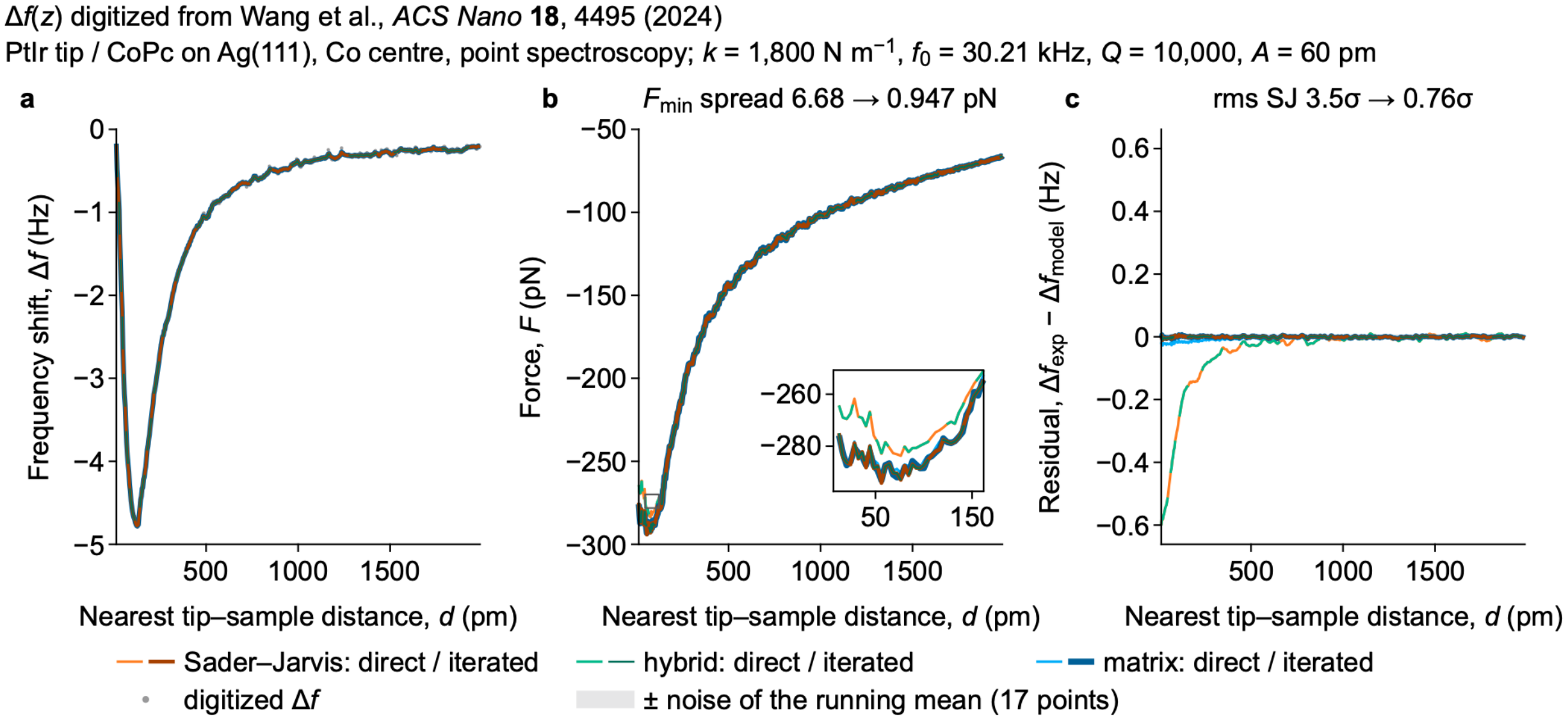

**Fig. R95 | PtIr tip / CoPc on Ag(111), Co centre, point spectroscopy.** Panels as in Fig. R5. Frequency-shift curve digitized from Fig. 5 of [R40]; $k$ = 1,800 N m$^{-1}$, $f_0$ = 30.21 kHz, $Q$ = 10,000, $A$ = 60 pm. Spread of the three force minima 6.68 → 0.95 pN; Sader-Jarvis closure 3.55 → 0.76 $\sigma$.

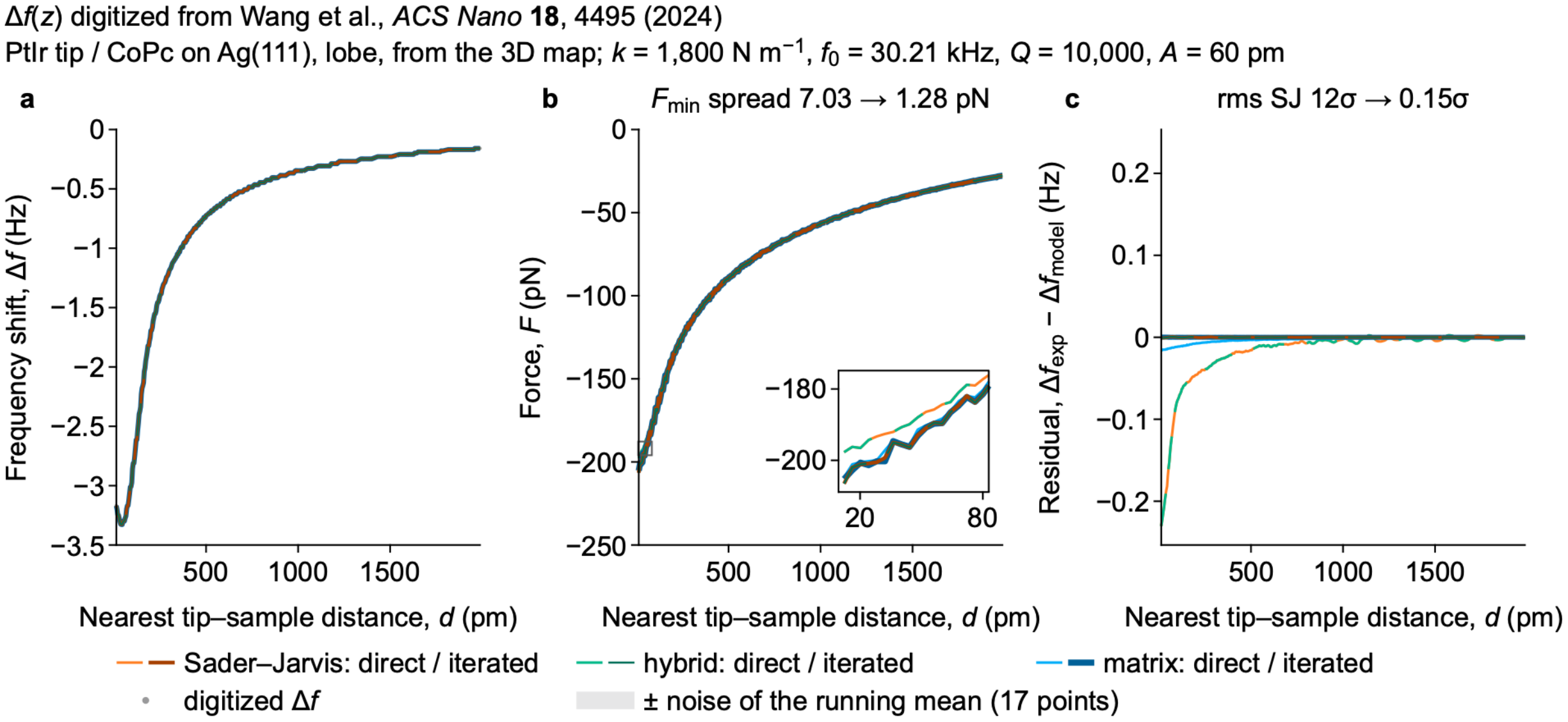

**Fig. R96 | PtIr tip / CoPc on Ag(111), lobe, from the 3D map.** Panels as in Fig. R5. Frequency-shift curve digitized from Fig. 5 of [R40]; $k$ = 1,800 N m$^{-1}$, $f_0$ = 30.21 kHz, $Q$ = 10,000, $A$ = 60 pm. Spread of the three force minima 7.03 → 1.28 pN; Sader-Jarvis closure 11.8 → 0.15 $\sigma$.

## R3.6 Exchange and Difference

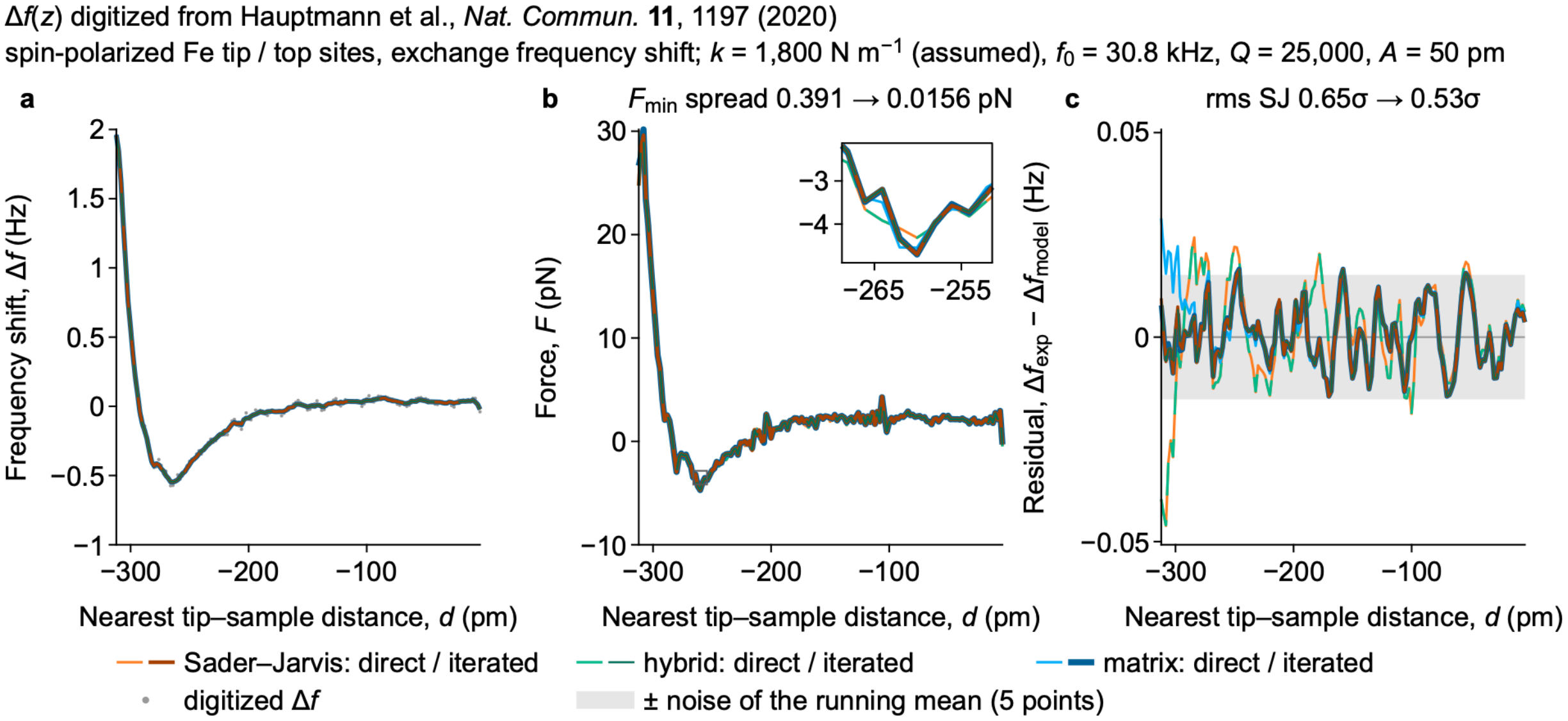

**Fig. R97 | Spin-polarized Fe tip / top sites, exchange frequency shift.** Panels as in Fig. R5. Frequency-shift curve digitized from Fig. 2 of [R41]; $k = 1,800$ N m$^{-1}$ (assumed), $f_0 = 30.8$ kHz, $Q = 25,000$, $A = 50$ pm. Spread of the three force minima $0.39 \rightarrow 0.016$ pN; Sader-Jarvis closure $0.65 \rightarrow 0.53\ \sigma$.

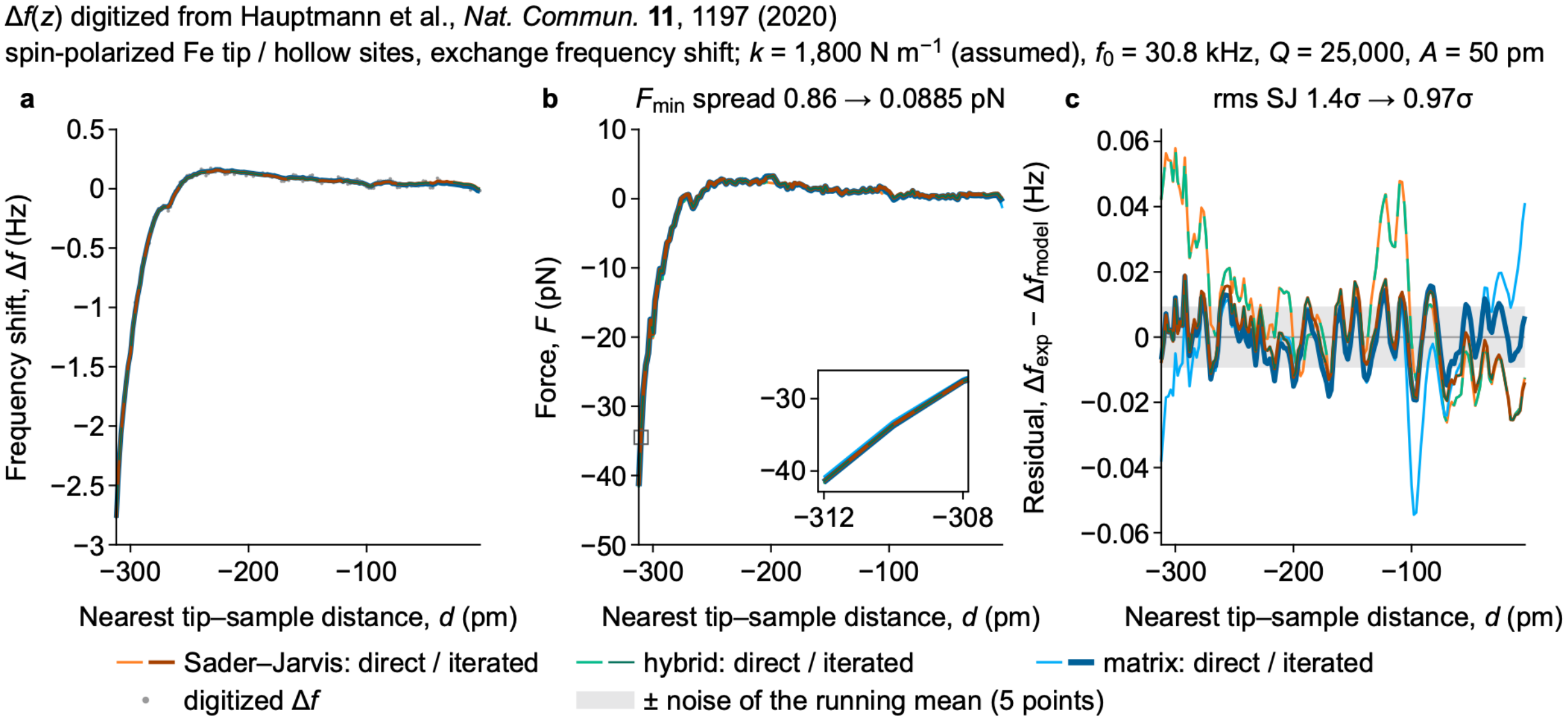

**Fig. R98 | Spin-polarized Fe tip / hollow sites, exchange frequency shift.** Panels as in Fig. R5. Frequency-shift curve digitized from Fig. 2 of [R41]; $k = 1,800$ N m$^{-1}$ (assumed), $f_0 = 30.8$ kHz, $Q = 25,000$, $A = 50$ pm. Spread of the three force minima $0.86 \rightarrow 0.088$ pN; Sader-Jarvis closure $1.36 \rightarrow 0.97\ \sigma$.

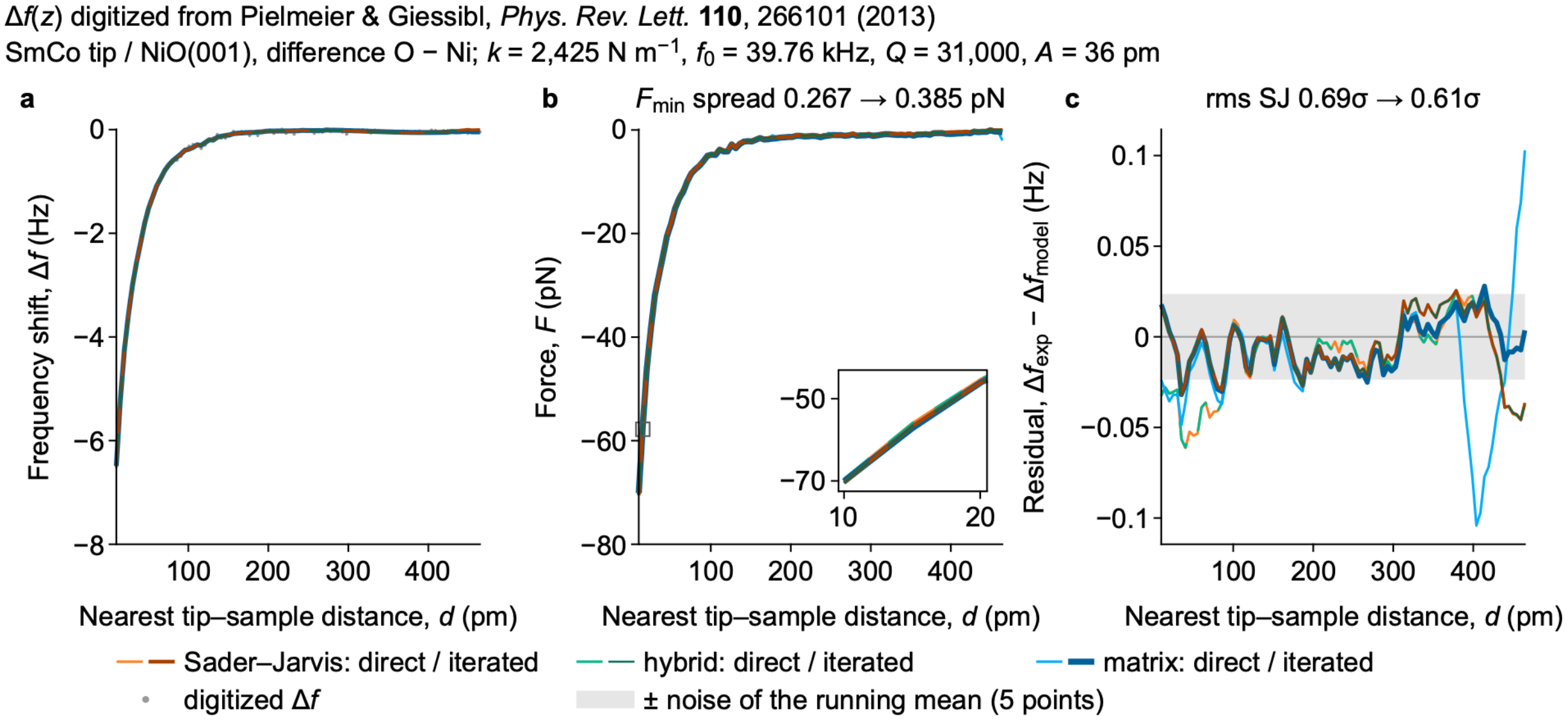

**Fig. R99 | SmCo tip / NiO(001), difference O − Ni.** Panels as in Fig. R5. Frequency-shift curve digitized from Fig. 3 of [R42]; $k$ = 2,425 N m$^{-1}$, $f_0$ = 39.76 kHz, $Q$ = 31,000, $A$ = 36 pm. Spread of the three force minima 0.27 → 0.38 pN; Sader-Jarvis closure 0.69 → 0.61 $\sigma$.

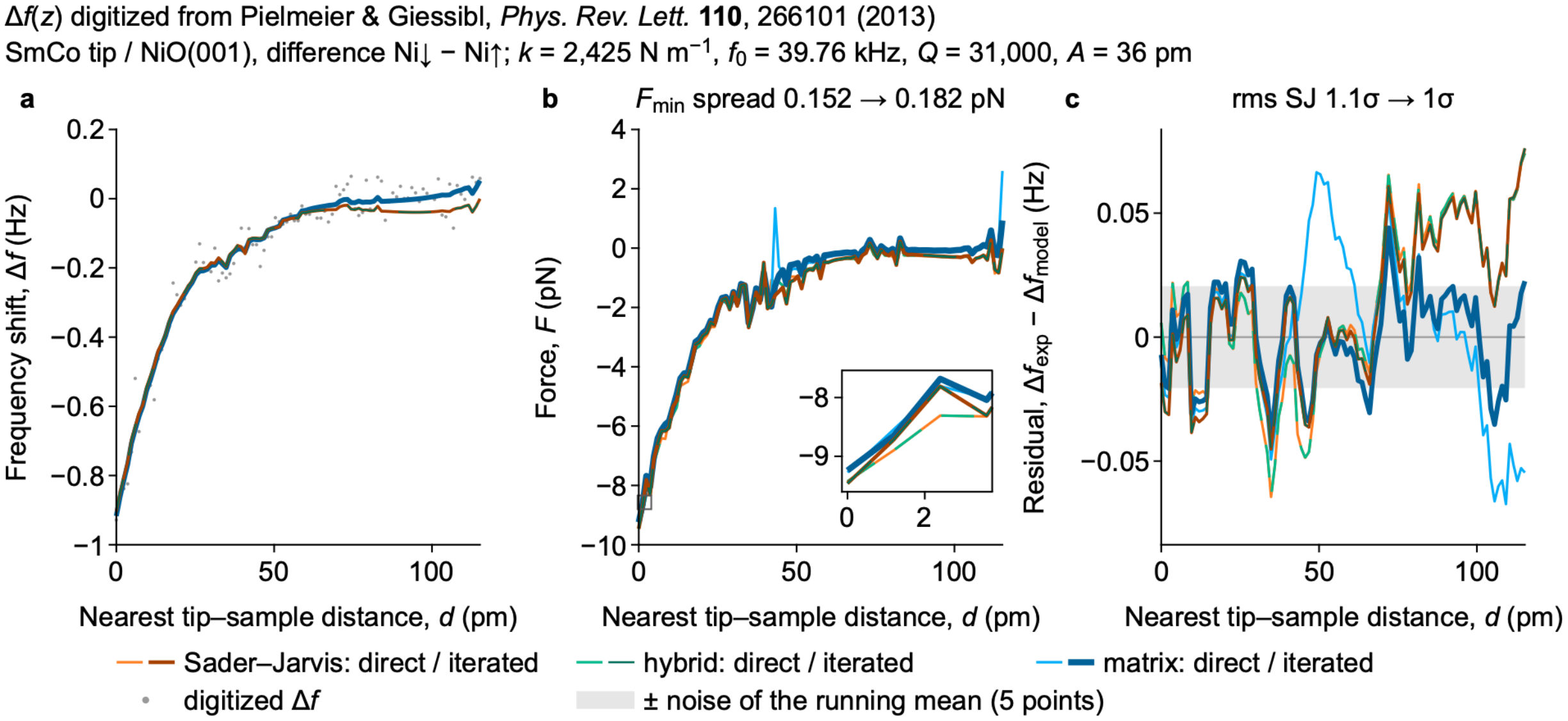

**Fig. R100 | SmCo tip / NiO(001), difference Ni↓ − Ni↑.** Panels as in Fig. R5. Frequency-shift curve digitized from Fig. 3 of [R42]; $k$ = 2,425 N m$^{-1}$, $f_0$ = 39.76 kHz, $Q$ = 31,000, $A$ = 36 pm. Spread of the three force minima 0.15 → 0.18 pN; Sader-Jarvis closure 1.06 → 1.02 $\sigma$.

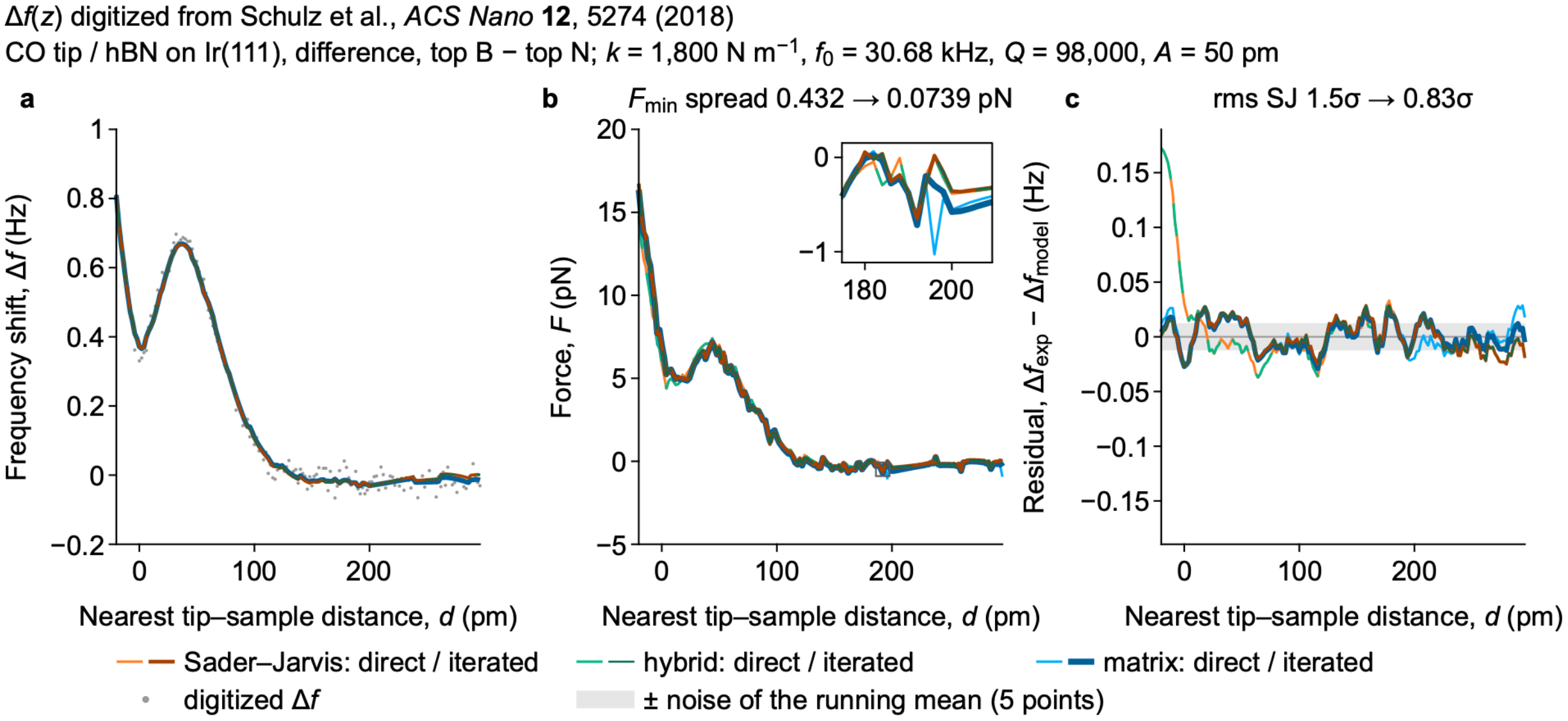

**Fig. R101 | CO tip / hBN on Ir(111), difference, top B − top N.** Panels as in Fig. R5. Frequency-shift curve digitized from Fig. 2k of [R39]; $k$ = 1,800 N m$^{-1}$, $f_0$ = 30.68 kHz, $Q$ = 98,000, $A$ = 50 pm. Spread of the three force minima 0.43 → 0.074 pN; Sader-Jarvis closure 1.47 → 0.83 $\sigma$.

## R3.7 Liquid

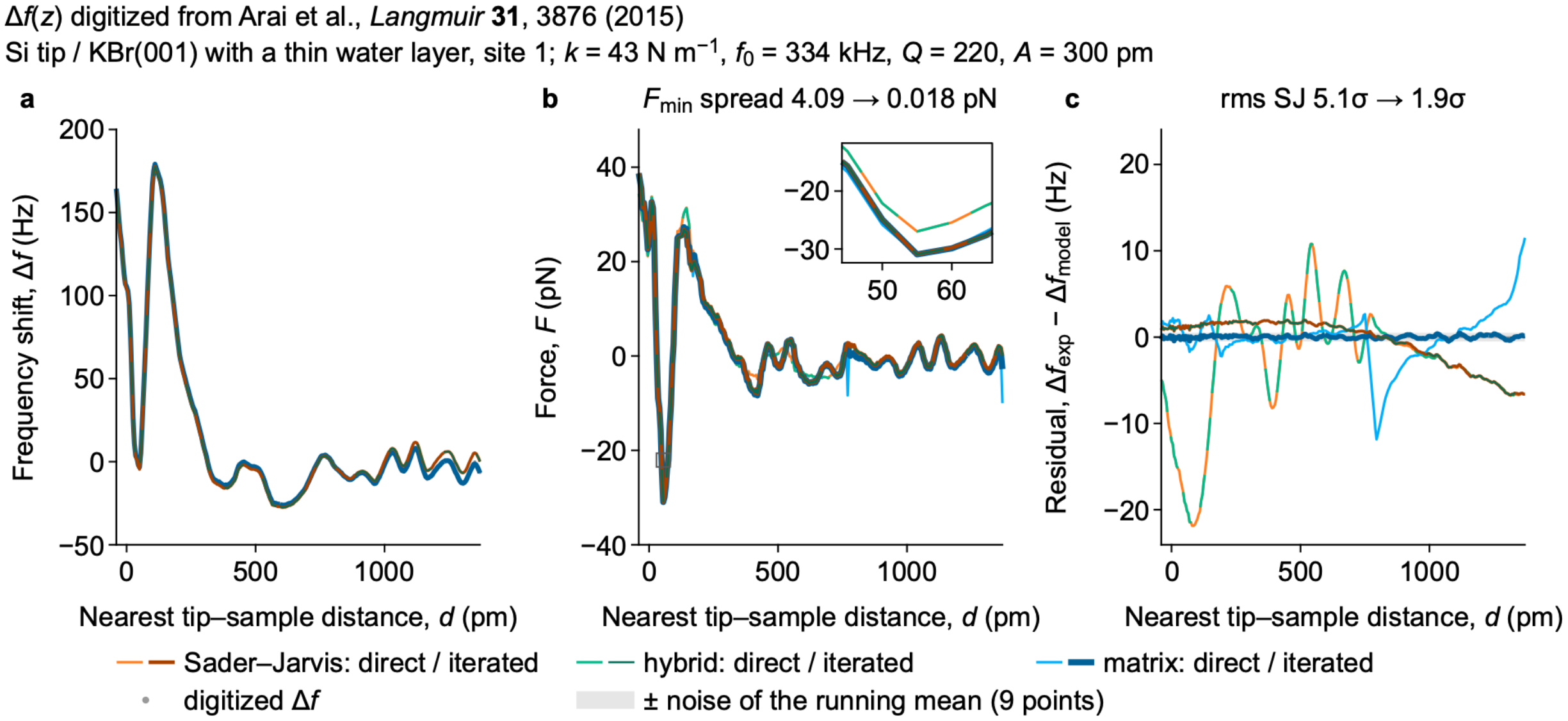

**Fig. R102 | Si tip / KBr(001) with a thin water layer, site 1.** Panels as in Fig. R5. Frequency-shift curve digitized from Fig. 5 of [R43]; $k$ = 43 N m$^{-1}$, $f_0$ = 334 kHz, $Q$ = 220, $A$ = 300 pm. Spread of the three force minima 4.09 → 0.018 pN; Sader-Jarvis closure 5.08 → 1.91 $\sigma$.

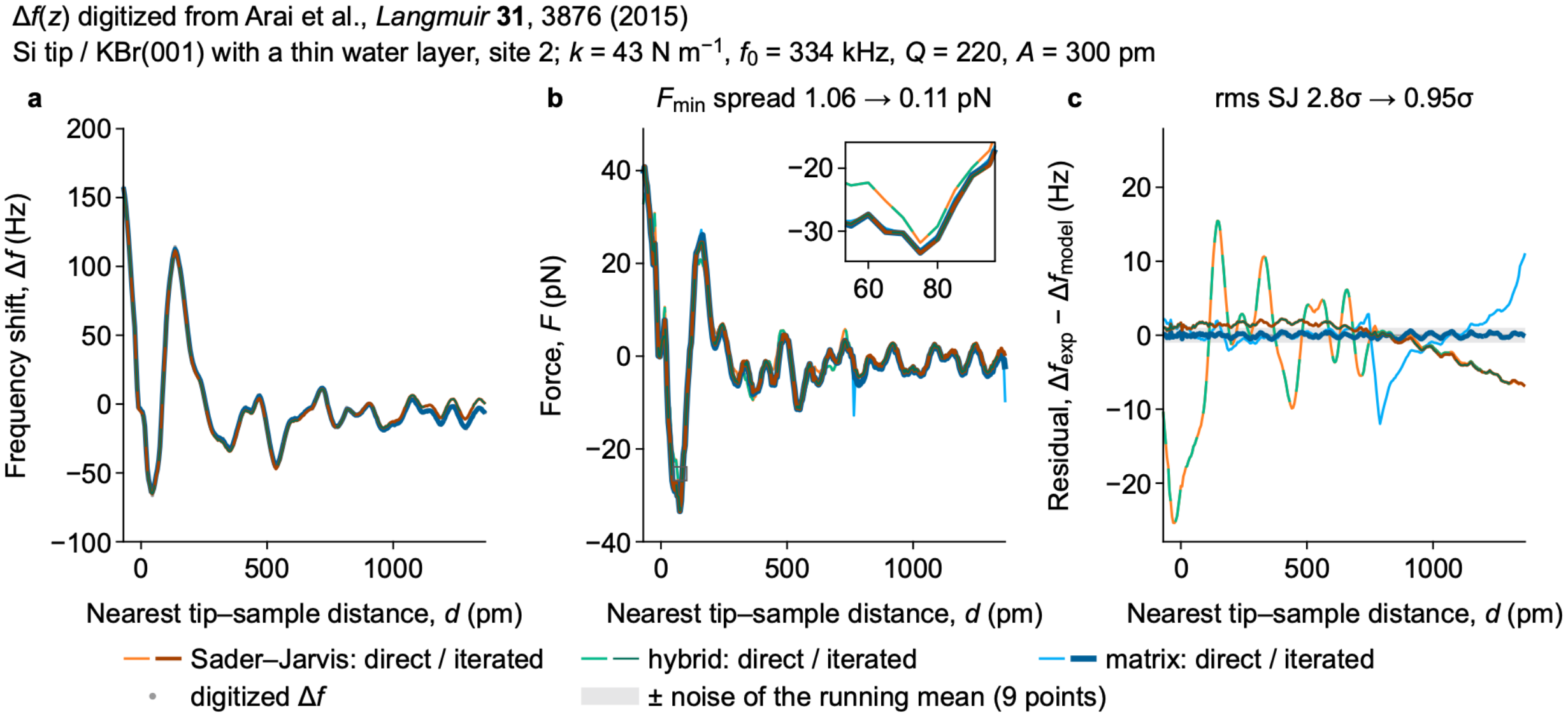

**Fig. R103 | Si tip / KBr(001) with a thin water layer, site 2.** Panels as in Fig. R5. Frequency-shift curve digitized from Fig. 5 of [R43]; $k = 43$ N m$^{-1}$, $f_0 = 334$ kHz, $Q = 220$, $A = 300$ pm. Spread of the three force minima 1.06 → 0.11 pN; Sader-Jarvis closure 2.75 → 0.95 $\sigma$.

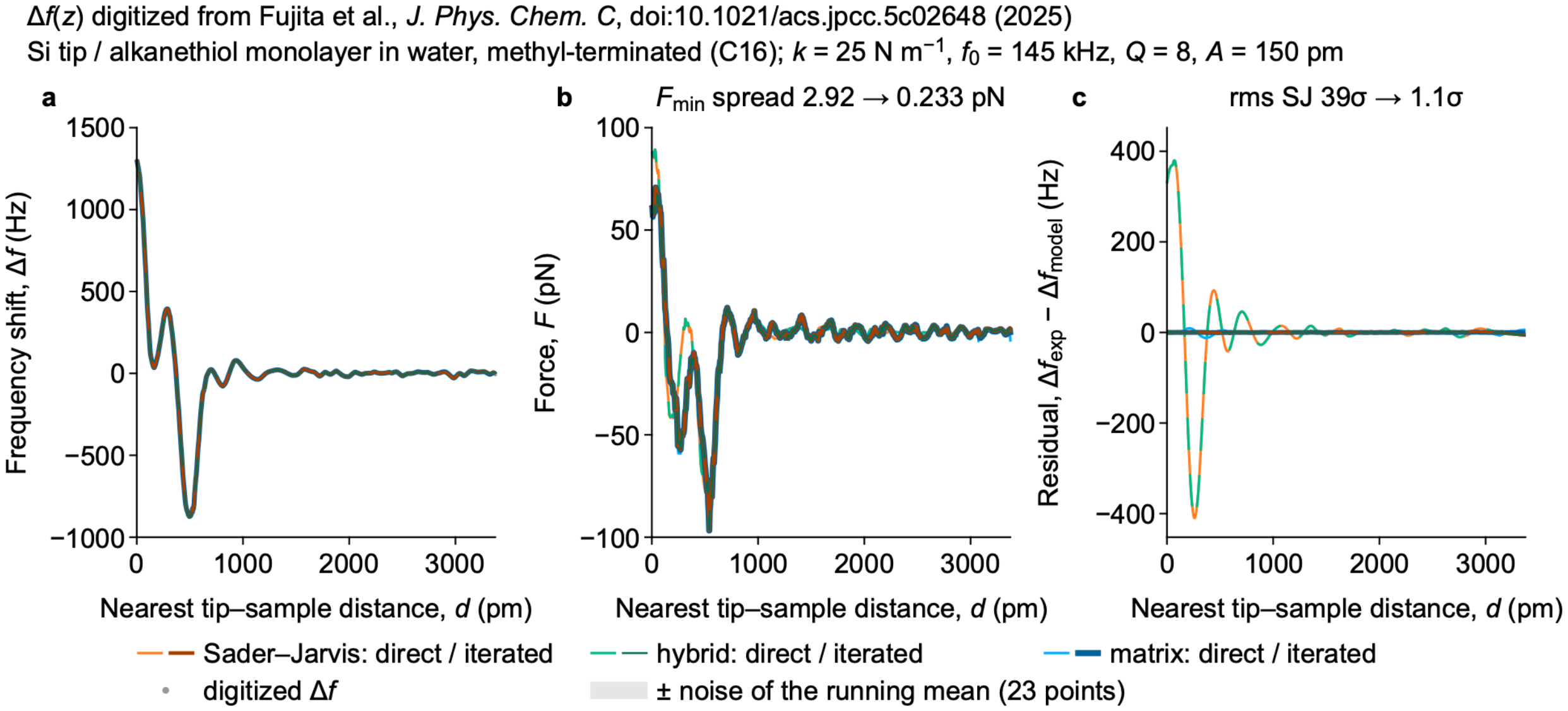

**Fig. R104 | Si tip / alkanethiol monolayer in water, methyl-terminated (C16).** Panels as in Fig. R5. Frequency-shift curve digitized from Fig. 3 of [R44]; $k = 25$ N m$^{-1}$, $f_0 = 145$ kHz, $Q = 8$, $A = 150$ pm. Spread of the three force minima 2.92 → 0.23 pN; Sader-Jarvis closure 39.3 → 1.07 $\sigma$.

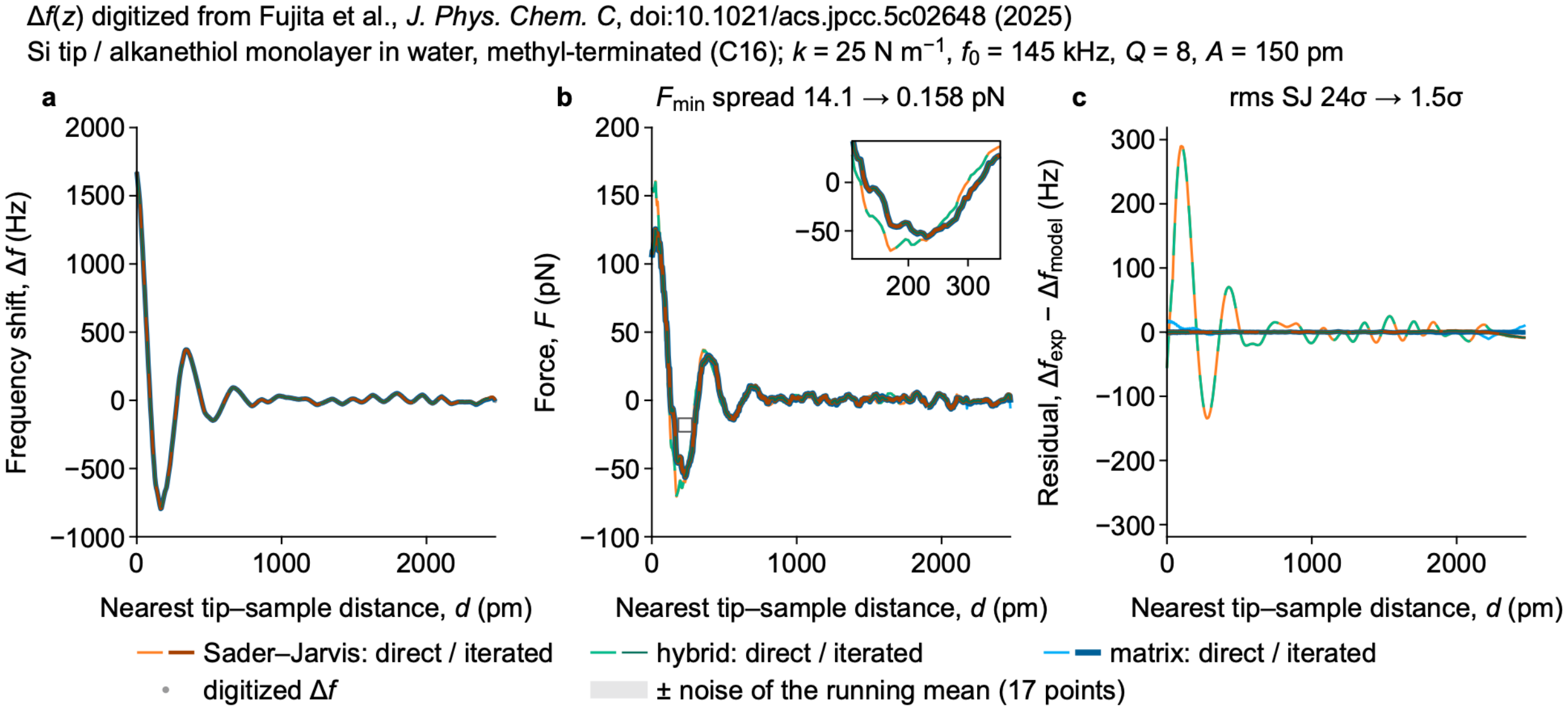

**Fig. R105 | Si tip / alkanethiol monolayer in water, methyl-terminated (C16).** Panels as in Fig. R5. Frequency-shift curve digitized from Fig. 6 of [R44]; $k = 25$ N m$^{-1}$, $f_0 = 145$ kHz, $Q = 8$, $A = 150$ pm. Spread of the three force minima 14.1 → 0.16 pN; Sader-Jarvis closure 24.4 → 1.52 $\sigma$.

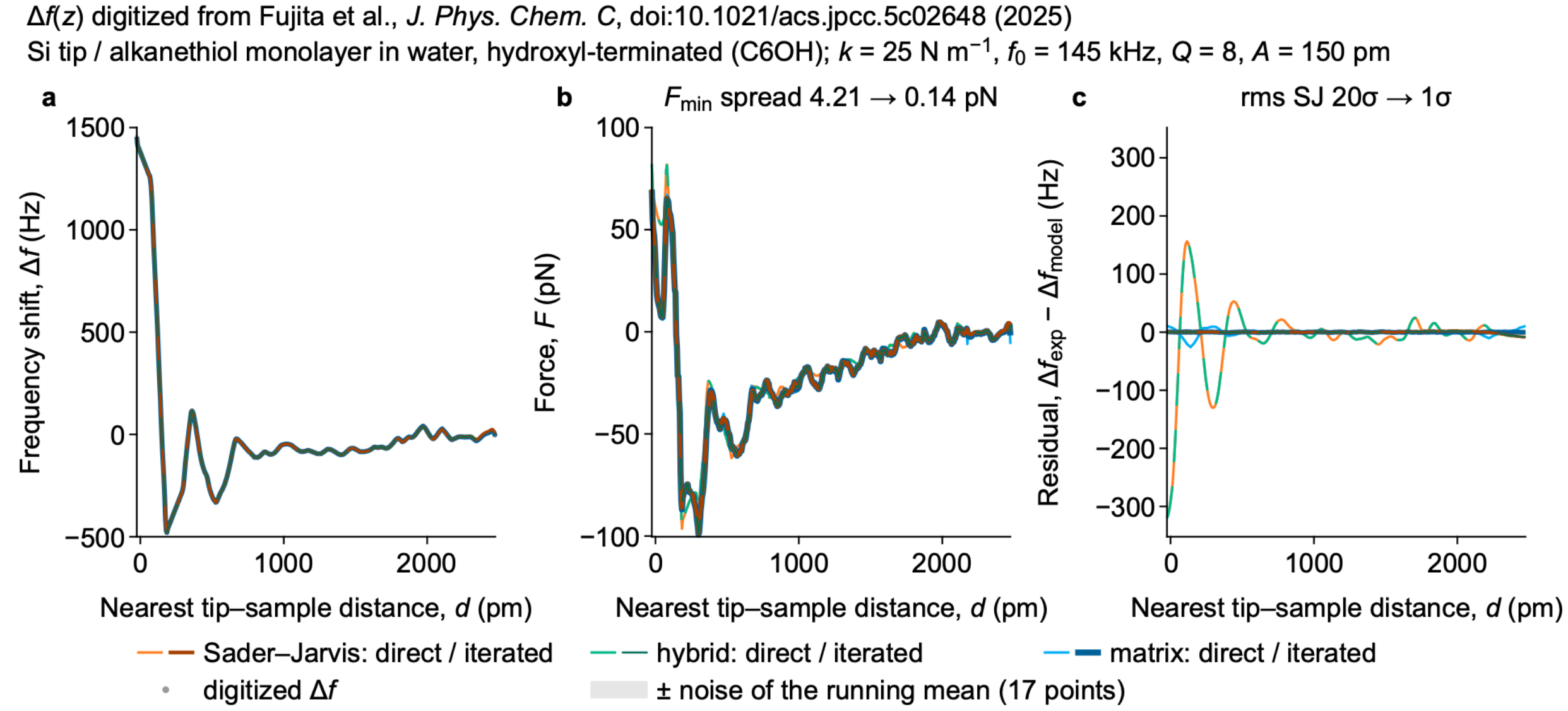

**Fig. R106 | Si tip / alkanethiol monolayer in water, hydroxyl-terminated (C6OH).** Panels as in Fig. R5. Frequency-shift curve digitized from Fig. 6 of [R44]; $k = 25$ N m$^{-1}$, $f_0 = 145$ kHz, $Q = 8$, $A = 150$ pm. Spread of the three force minima 4.21 → 0.14 pN; Sader-Jarvis closure 20.2 → 1.01 $\sigma$.

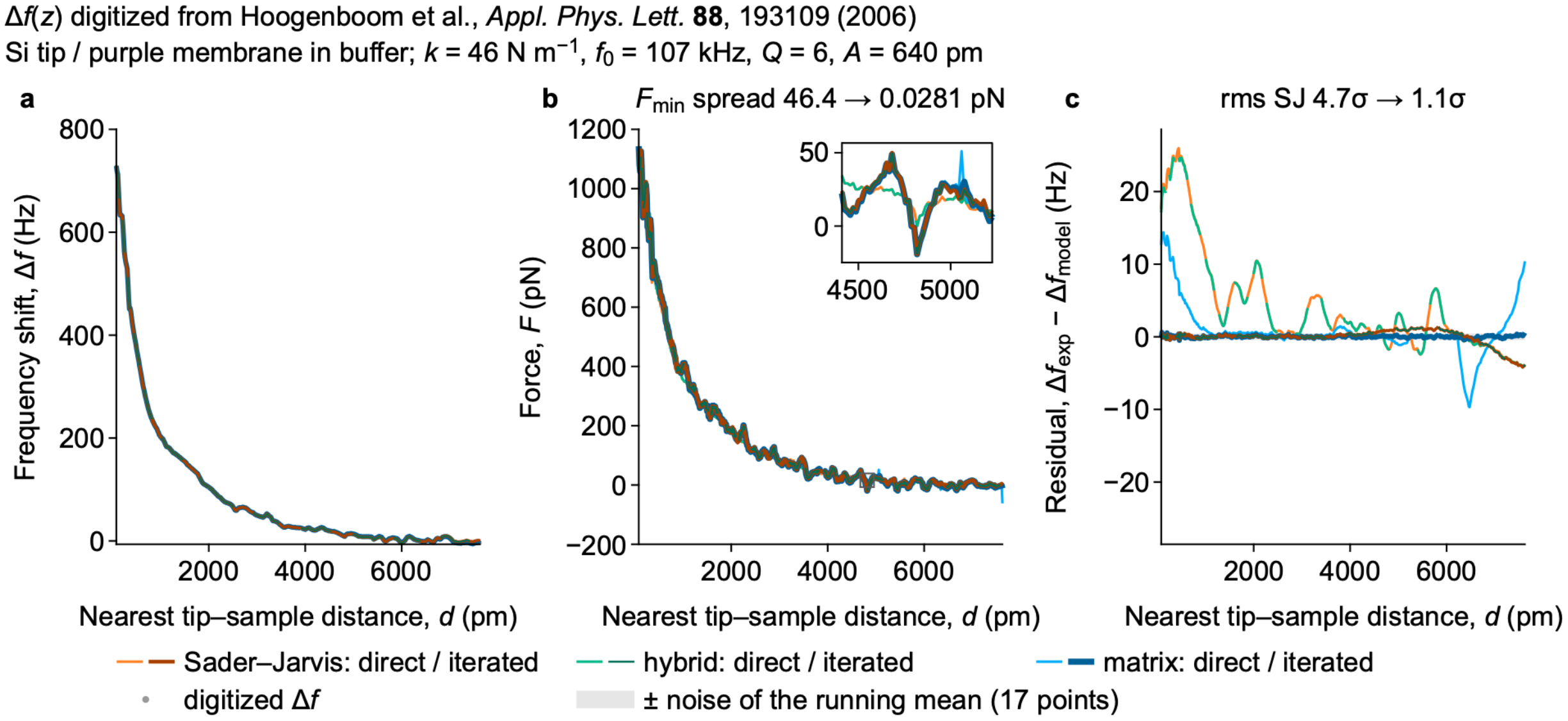

**Fig. R107 | Si tip / purple membrane in buffer.** Panels as in Fig. R5. Frequency-shift curve digitized from Fig. 4 of [R45]; $k = 46$ N m$^{-1}$, $f_0 = 107$ kHz, $Q = 6$, $A = 640$ pm. Spread of the three force minima 46.4 → 0.028 pN; Sader-Jarvis closure 4.66 → 1.13 $\sigma$.

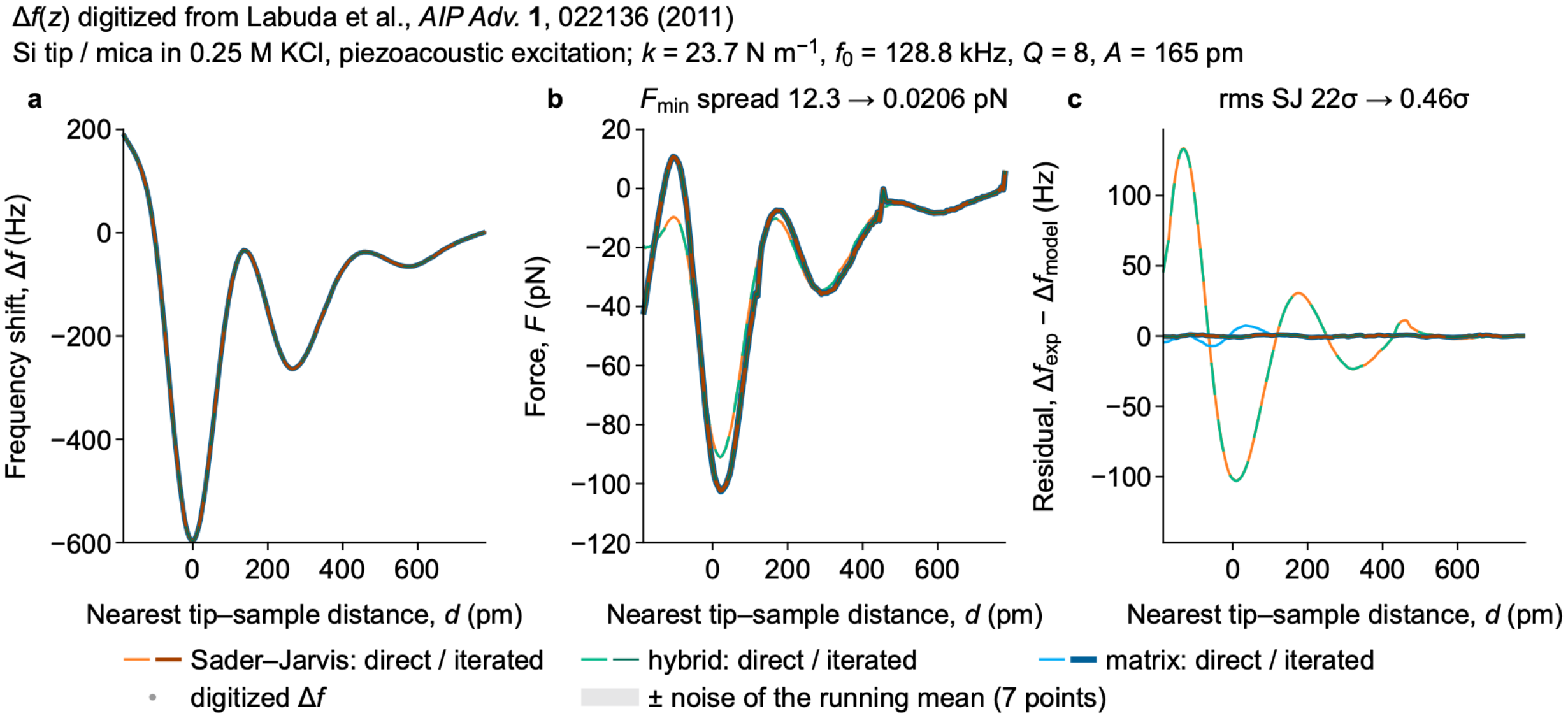

**Fig. R108 | Si tip / mica in 0.25 M KCl, piezoacoustic excitation.** Panels as in Fig. R5. Frequency-shift curve digitized from Fig. 2 of [R46]; $k = 23.7$ N m$^{-1}$, $f_0 = 128.8$ kHz, $Q = 8$, $A = 165$ pm. Spread of the three force minima 12.3 → 0.021 pN; Sader-Jarvis closure 21.9 → 0.46 $\sigma$.

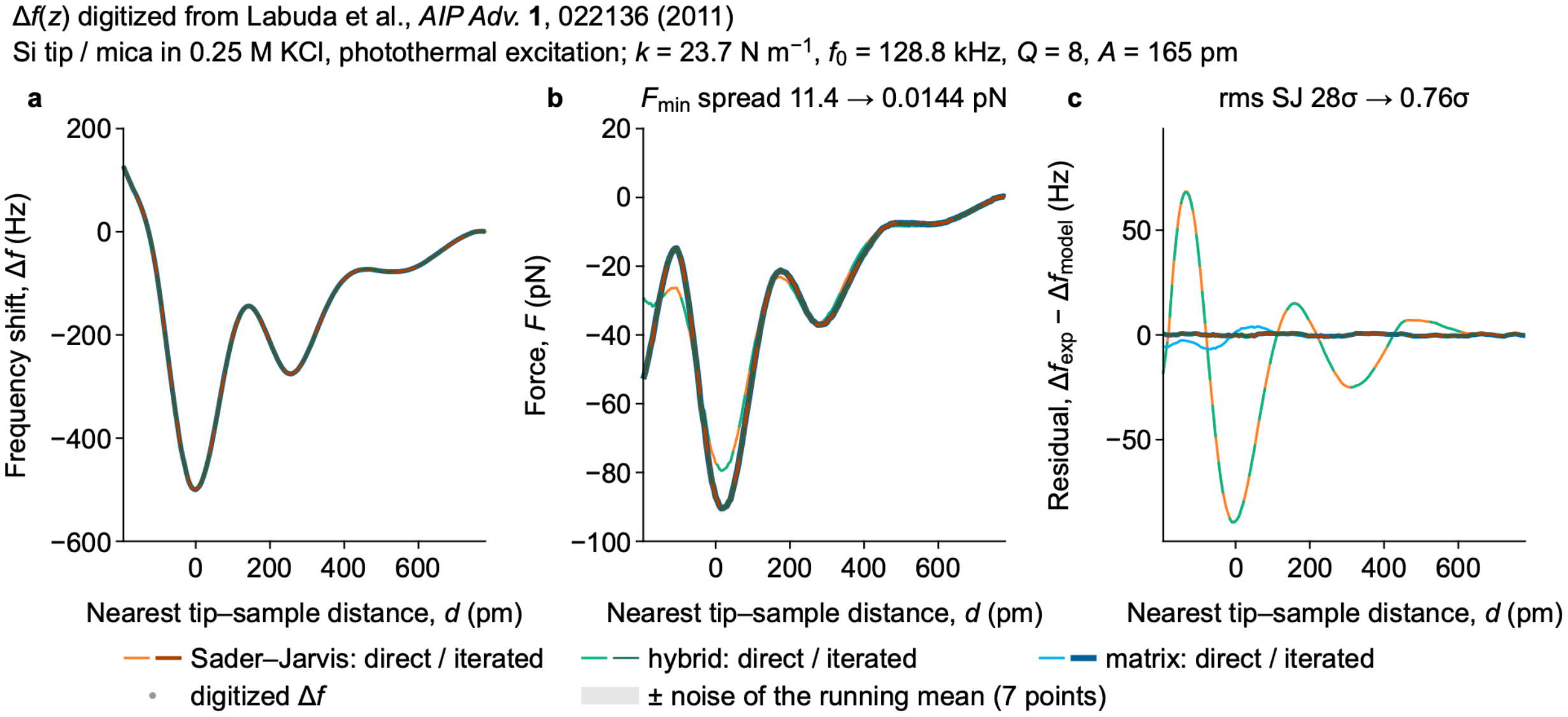

**Fig. R109 | Si tip / mica in 0.25 M KCl, photothermal excitation.** Panels as in Fig. R5. Frequency-shift curve digitized from Fig. 2 of [R46]; $k = 23.7$ N m$^{-1}$, $f_0 = 128.8$ kHz, $Q = 8$, $A = 165$ pm. Spread of the three force minima 11.4 → 0.014 pN; Sader-Jarvis closure 28.3 → 0.76 $\sigma$.

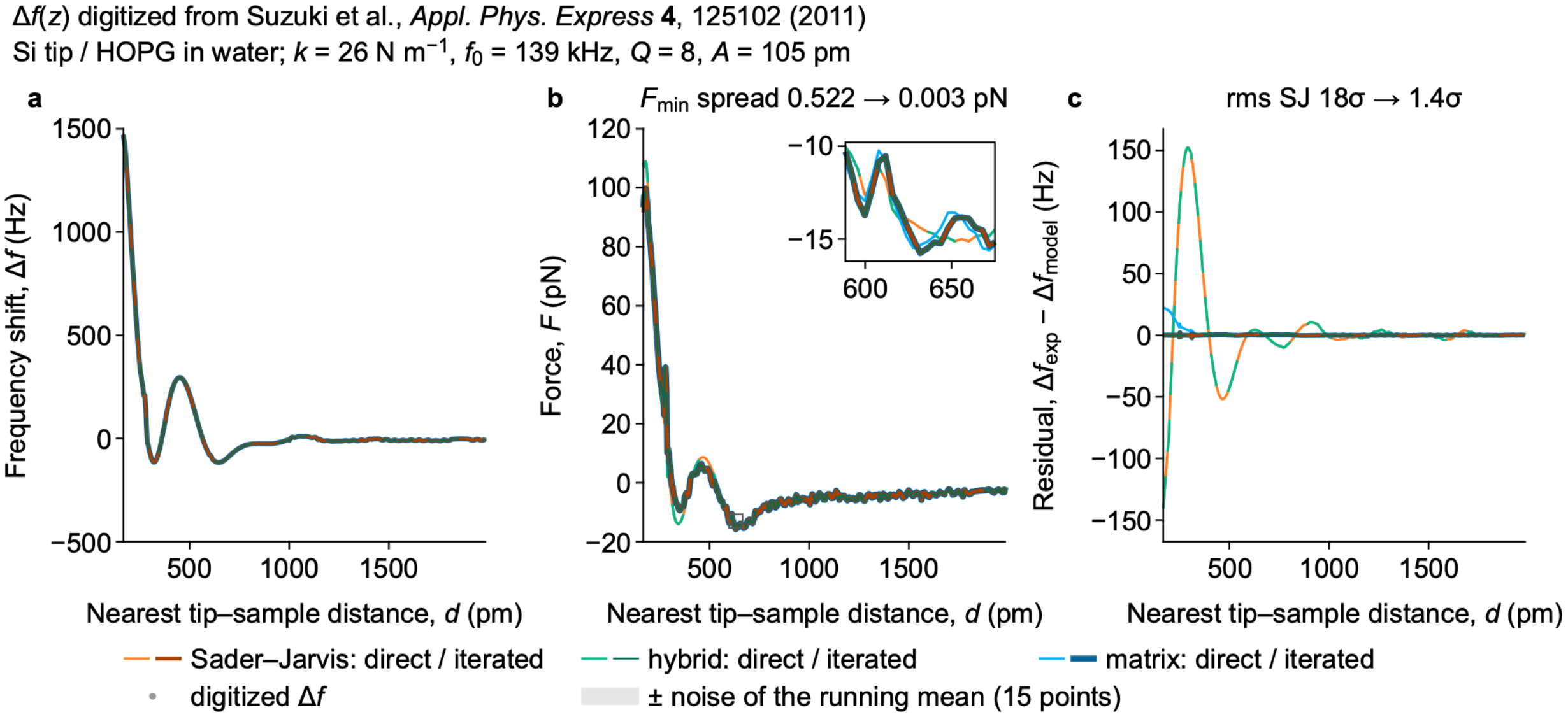

**Fig. R110 | Si tip / HOPG in water.** Panels as in Fig. R5. Frequency-shift curve digitized from Fig. 2 of [R47]; $k = 26$ N m$^{-1}$, $f_0 = 139$ kHz, $Q = 8$, $A = 105$ pm. Spread of the three force minima 0.52 → 0.003 pN; Sader-Jarvis closure 17.8 → 1.43 $\sigma$.

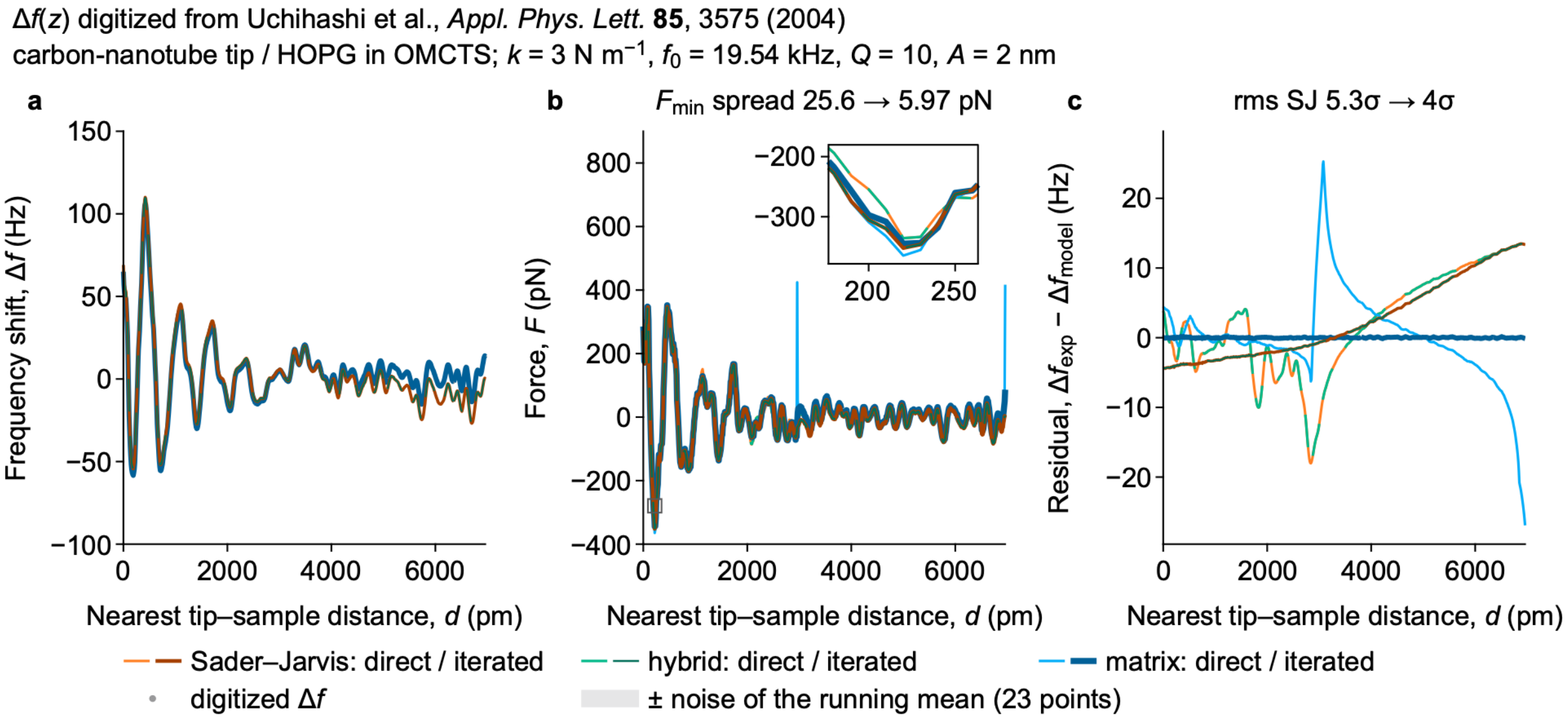

**Fig. R111 | Carbon-nanotube tip / HOPG in OMCTS.** Panels as in Fig. R5. Frequency-shift curve digitized from Fig. 1 of [R12]; $k = 3\ \mathrm{N\,m^{-1}}$, $f_0 = 19.54$ kHz, $Q = 10$, $A = 2$ nm. Spread of the three force minima 25.6 → 5.97 pN; Sader-Jarvis closure 5.30 → 3.97 $\sigma$.

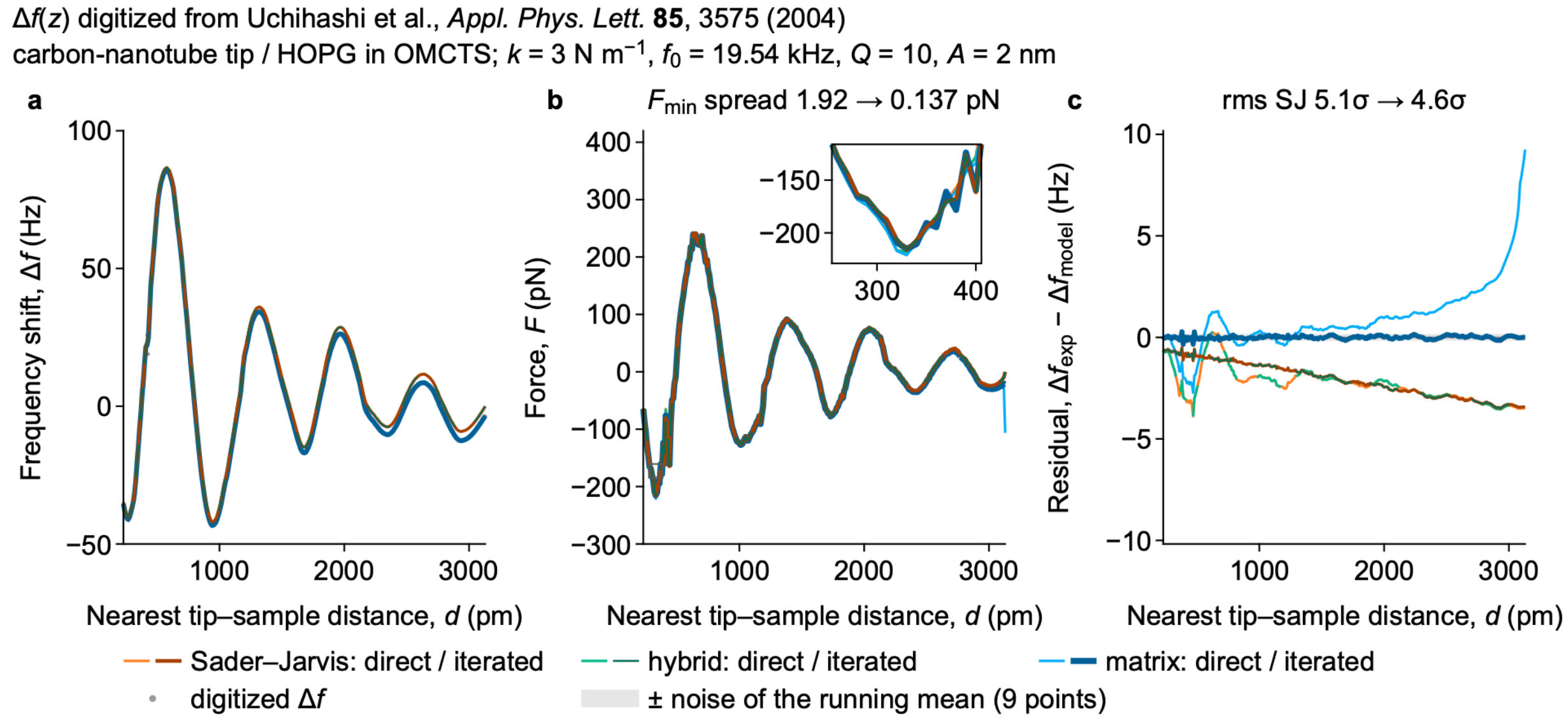

**Fig. R112 | Carbon-nanotube tip / HOPG in OMCTS.** Panels as in Fig. R5. Frequency-shift curve digitized from Fig. 2 of [R12]; $k = 3\ \mathrm{N\,m^{-1}}$, $f_0 = 19.54$ kHz, $Q = 10$, $A = 2$ nm. Spread of the three force minima 1.92 → 0.14 pN; Sader-Jarvis closure 5.06 → 4.62 $\sigma$.

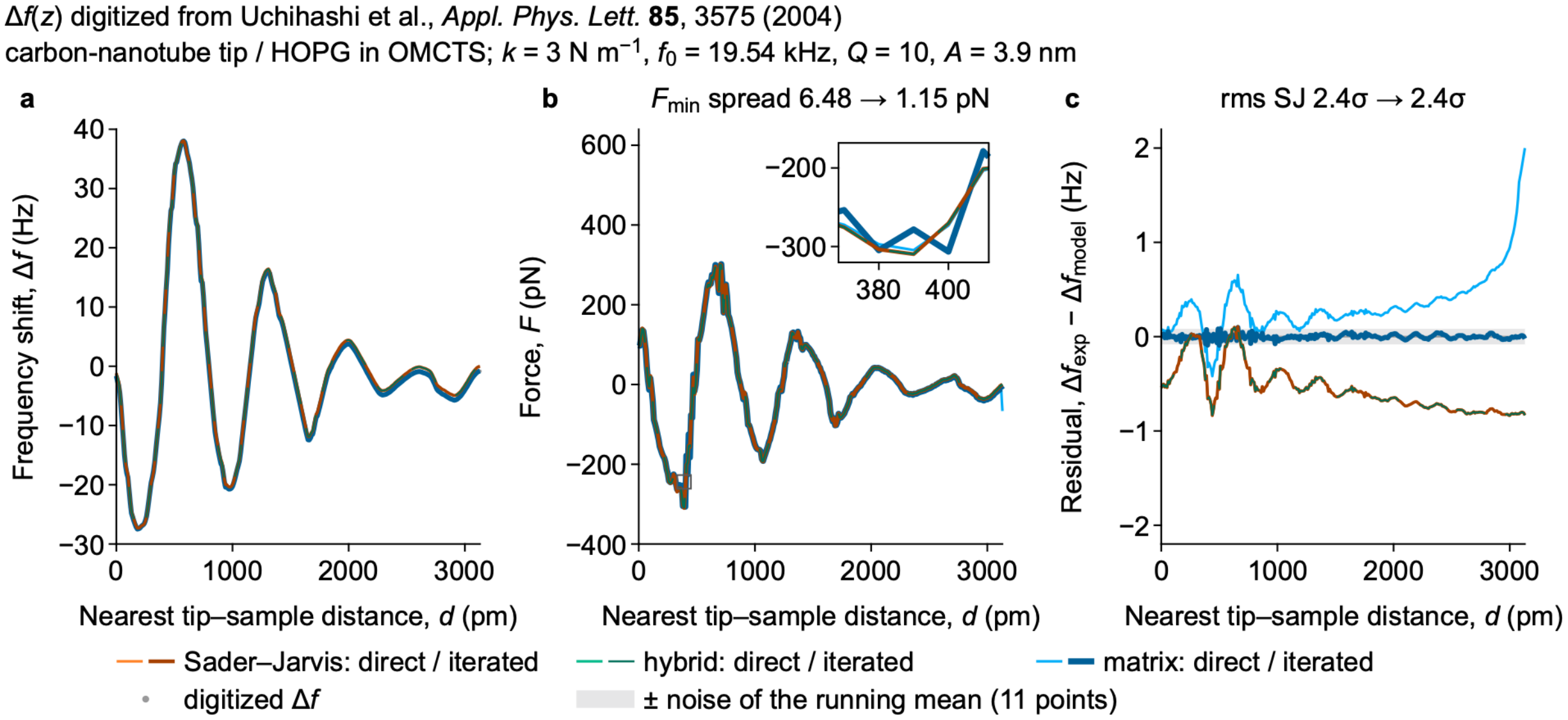

**Fig. R113 | Carbon-nanotube tip / HOPG in OMCTS.** Panels as in Fig. R5. Frequency-shift curve digitized from Fig. 2 of [R12]; $k = 3$ N m$^{-1}$, $f_0 = 19.54$ kHz, $Q = 10$, $A = 3.9$ nm. Spread of the three force minima 6.48 → 1.15 pN; Sader-Jarvis closure 2.44 → 2.44 $\sigma$.

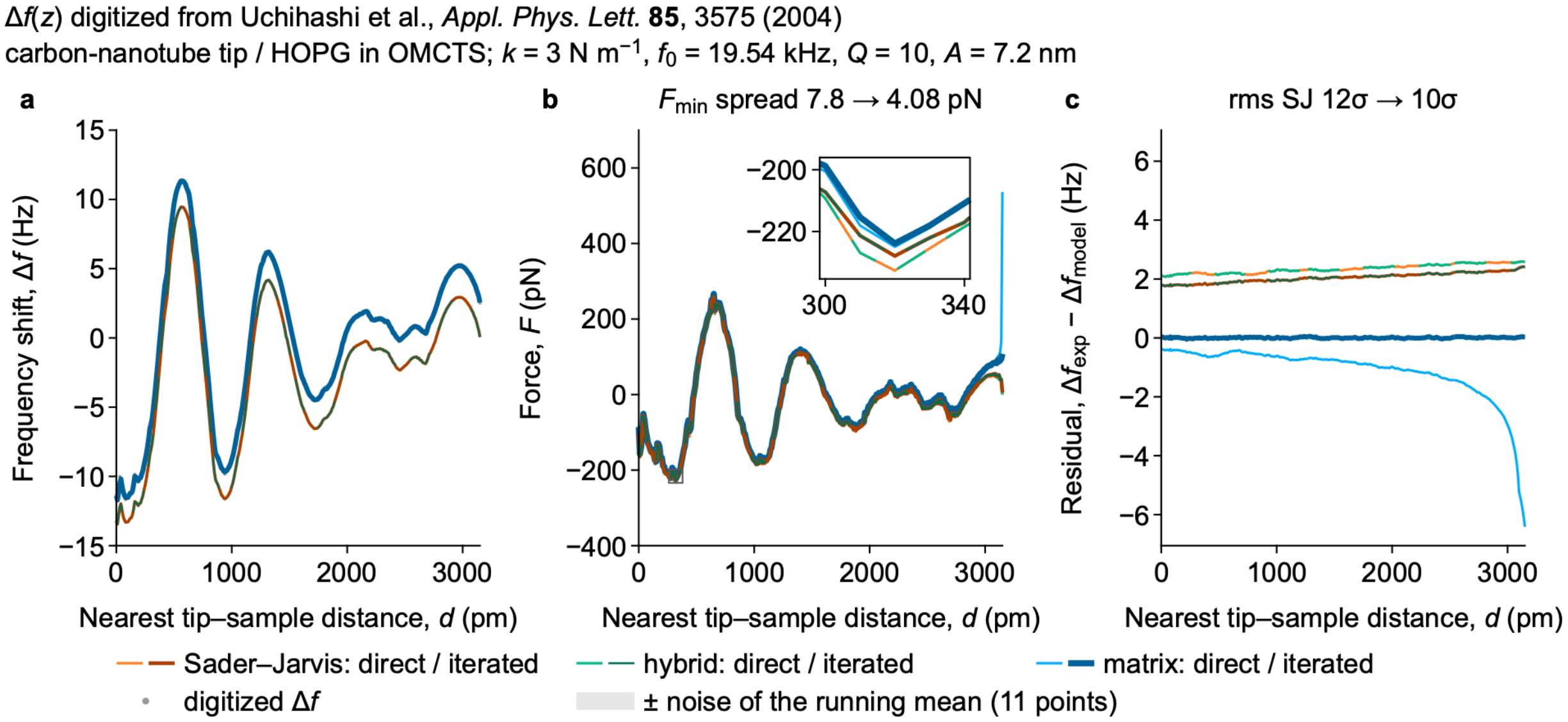

**Fig. R114 | Carbon-nanotube tip / HOPG in OMCTS.** Panels as in Fig. R5. Frequency-shift curve digitized from Fig. 2 of [R12]; $k = 3$ N m$^{-1}$, $f_0 = 19.54$ kHz, $Q = 10$, $A = 7.2$ nm. Spread of the three force minima 7.80 → 4.08 pN; Sader-Jarvis closure 12.0 → 10.5 $\sigma$.

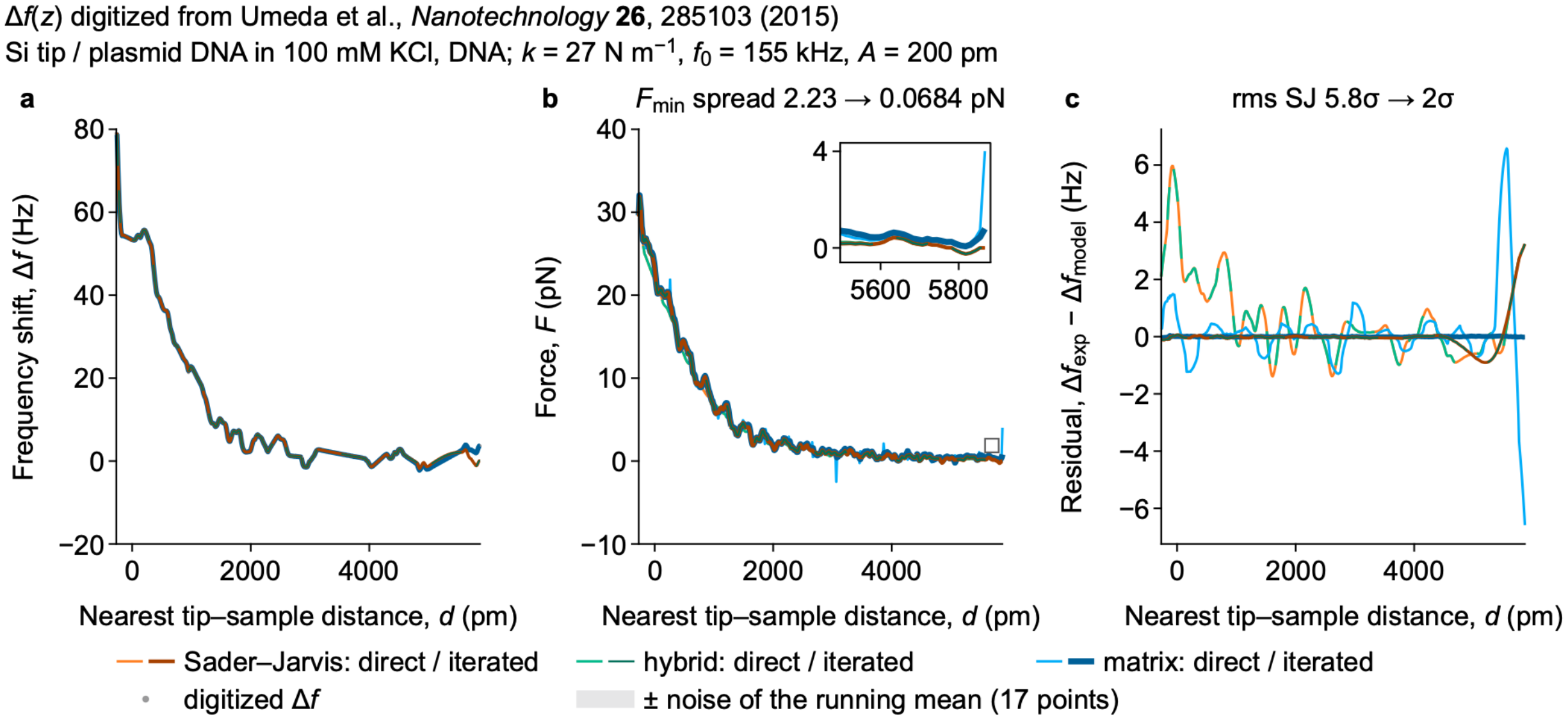

**Fig. R115 | Si tip / plasmid DNA in 100 mM KCl, DNA.** Panels as in Fig. R5. Frequency-shift curve digitized from Fig. 3 of [R48]; $k = 27$ N m$^{-1}$, $f_0 = 155$ kHz, $A = 200$ pm. Spread of the three force minima 2.23 → 0.068 pN; Sader-Jarvis closure 5.78 → 1.96 $\sigma$.

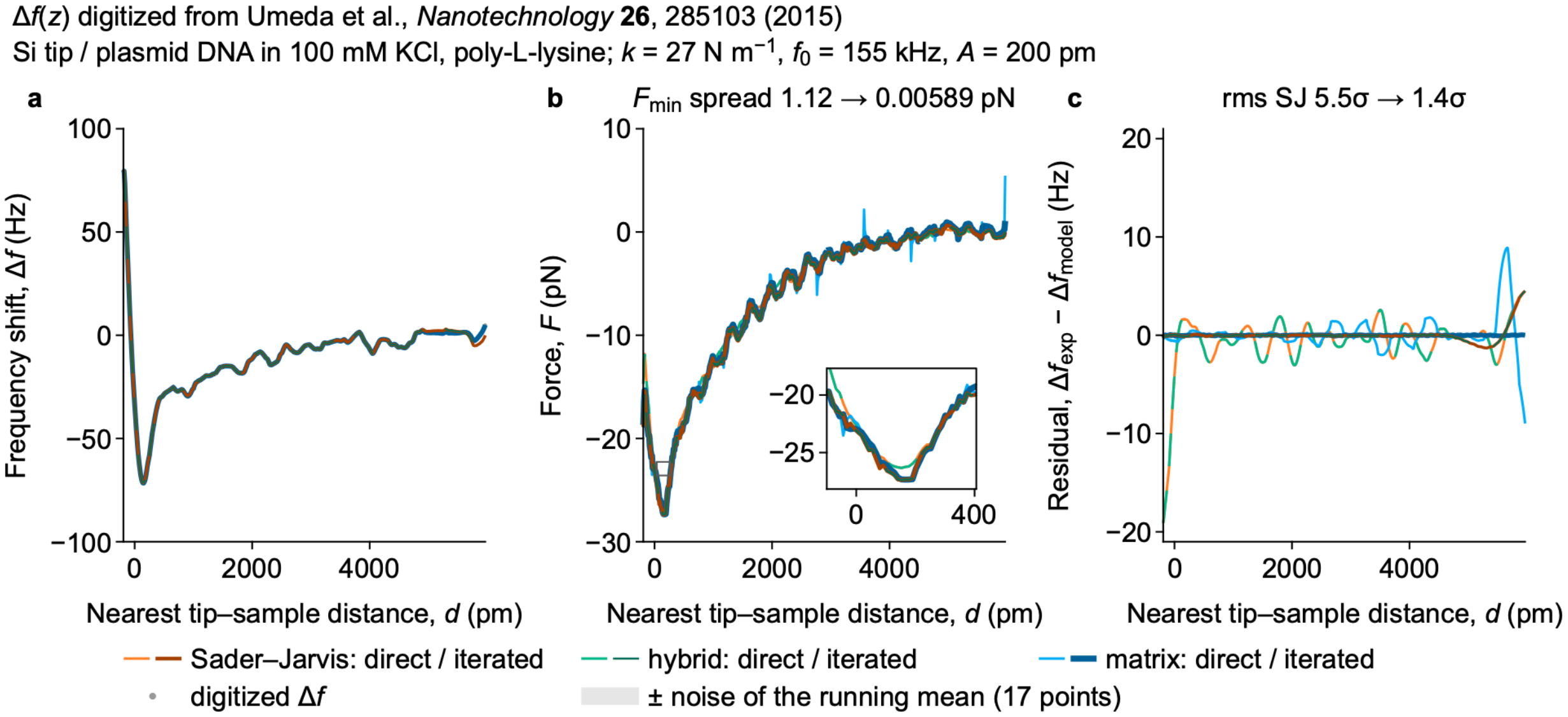

**Fig. R116 | Si tip / plasmid DNA in 100 mM KCl, poly-L-lysine.** Panels as in Fig. R5. Frequency-shift curve digitized from Fig. 3 of [R48]; $k = 27$ N m$^{-1}$, $f_0 = 155$ kHz, $A = 200$ pm. Spread of the three force minima 1.12 → 0.0059 pN; Sader-Jarvis closure 5.48 → 1.39 $\sigma$.

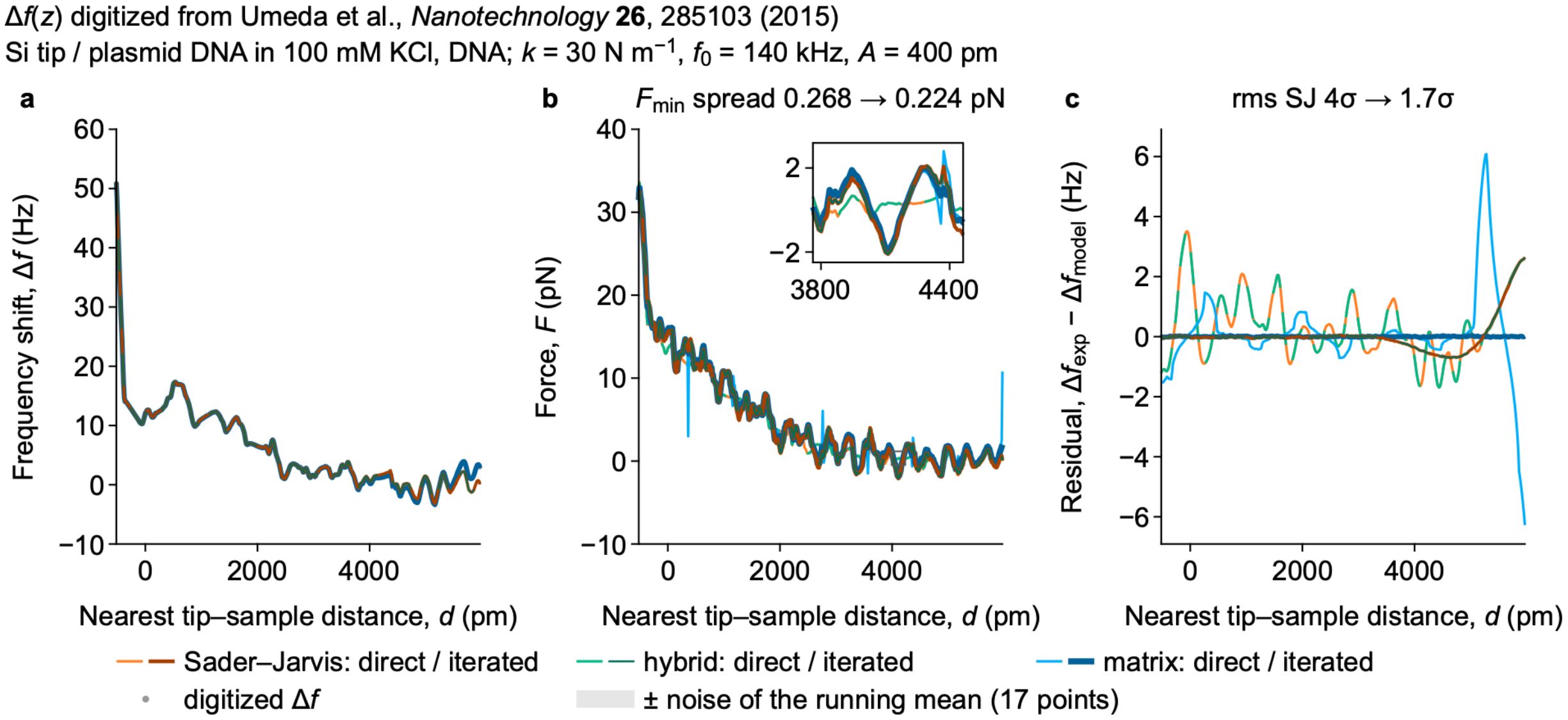

**Fig. R117 | Si tip / plasmid DNA in 100 mM KCl, DNA.** Panels as in Fig. R5. Frequency-shift curve digitized from Fig. 3 of [R48]; $k = 30$ N m$^{-1}$, $f_0 = 140$ kHz, $A = 400$ pm. Spread of the three force minima 0.27 → 0.22 pN; Sader-Jarvis closure 4.00 → 1.74 $\sigma$.

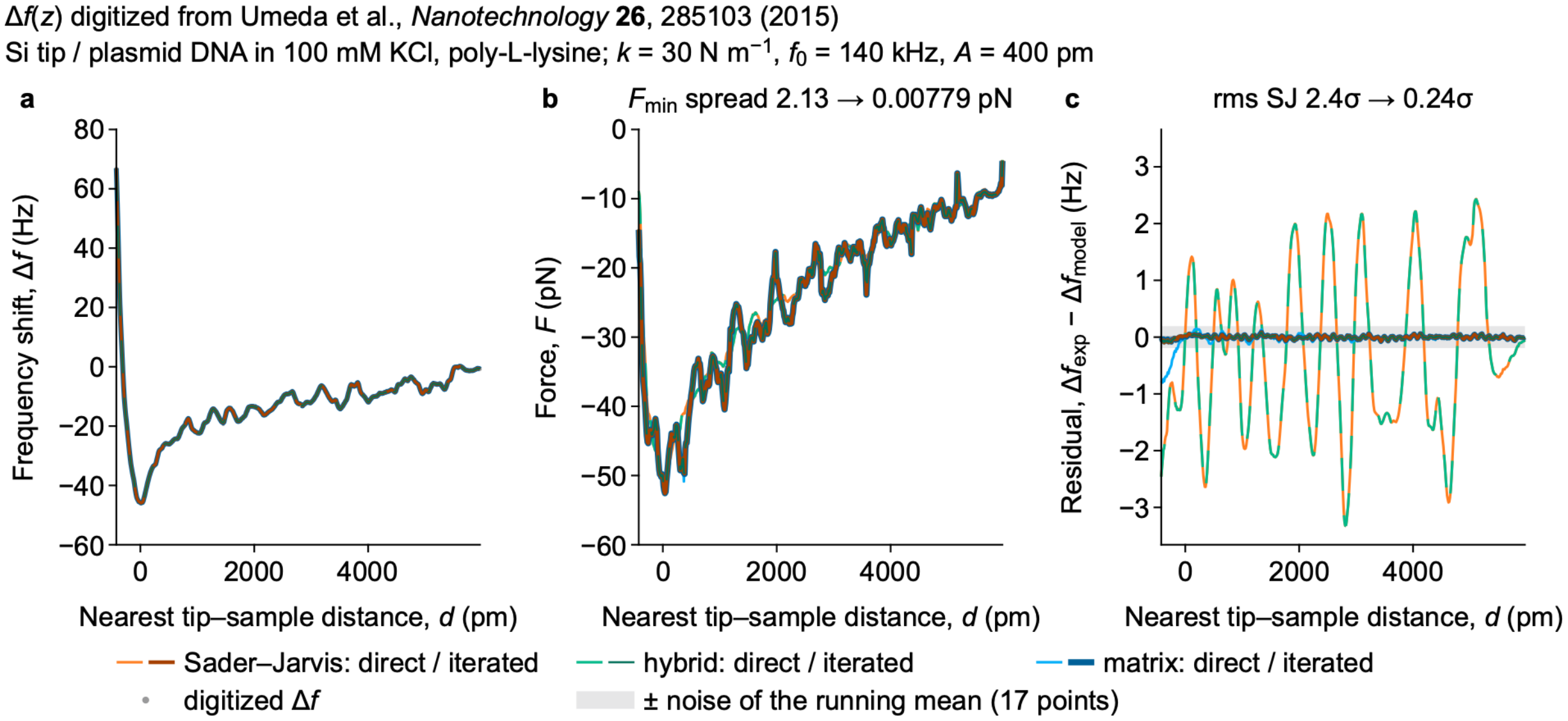

**Fig. R118 | Si tip / plasmid DNA in 100 mM KCl, poly-L-lysine.** Panels as in Fig. R5. Frequency-shift curve digitized from Fig. 3 of [R48]; $k = 30$ N m$^{-1}$, $f_0 = 140$ kHz, $A = 400$ pm. Spread of the three force minima 2.13 → 0.0078 pN; Sader-Jarvis closure 2.37 → 0.24 $\sigma$.

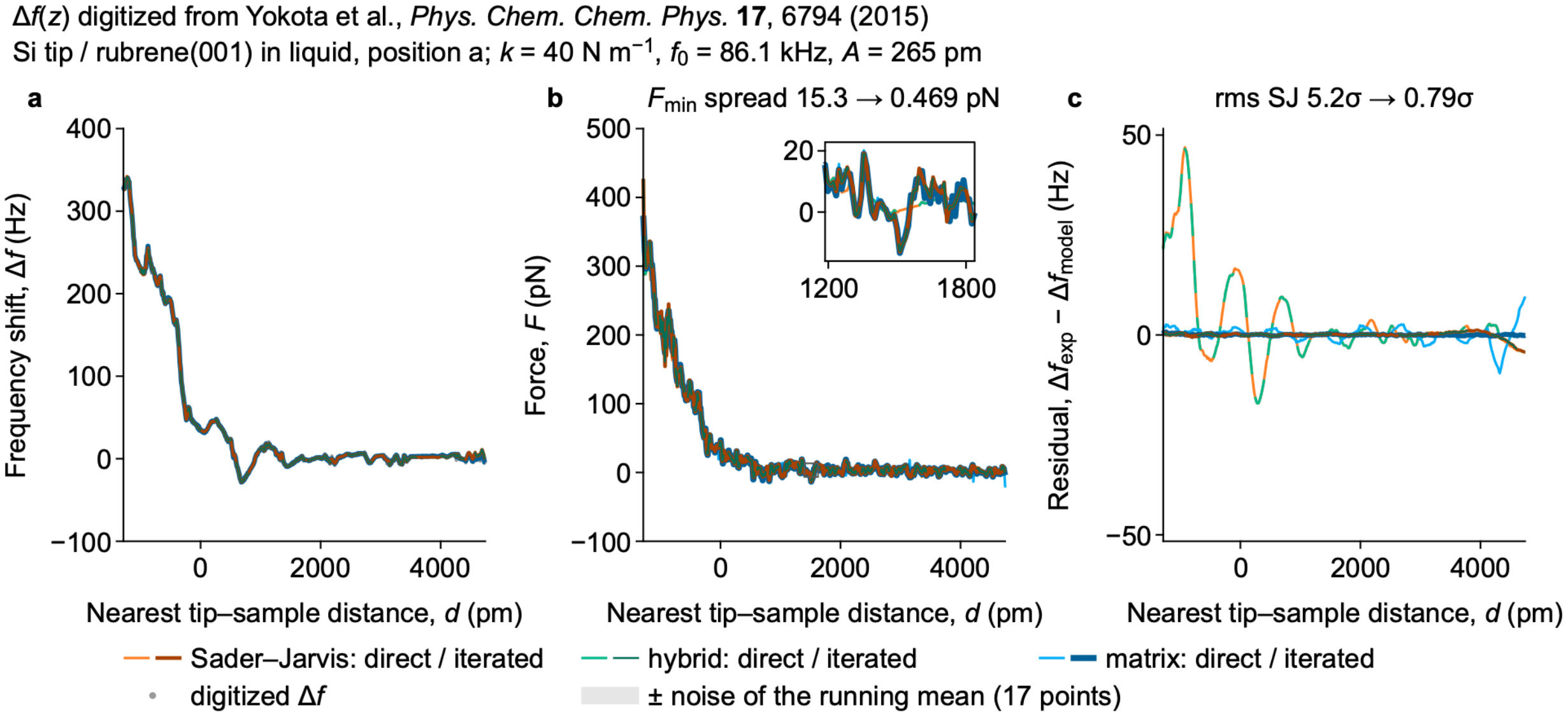

**Fig. R119 | Si tip / rubrene(001) in liquid, position a.** Panels as in Fig. R5. Frequency-shift curve digitized from Fig. 4 of [R49]; $k = 40$ N m$^{-1}$, $f_0 = 86.1$ kHz, $A = 265$ pm. Spread of the three force minima 15.3 → 0.47 pN; Sader-Jarvis closure 5.18 → 0.79 $\sigma$.

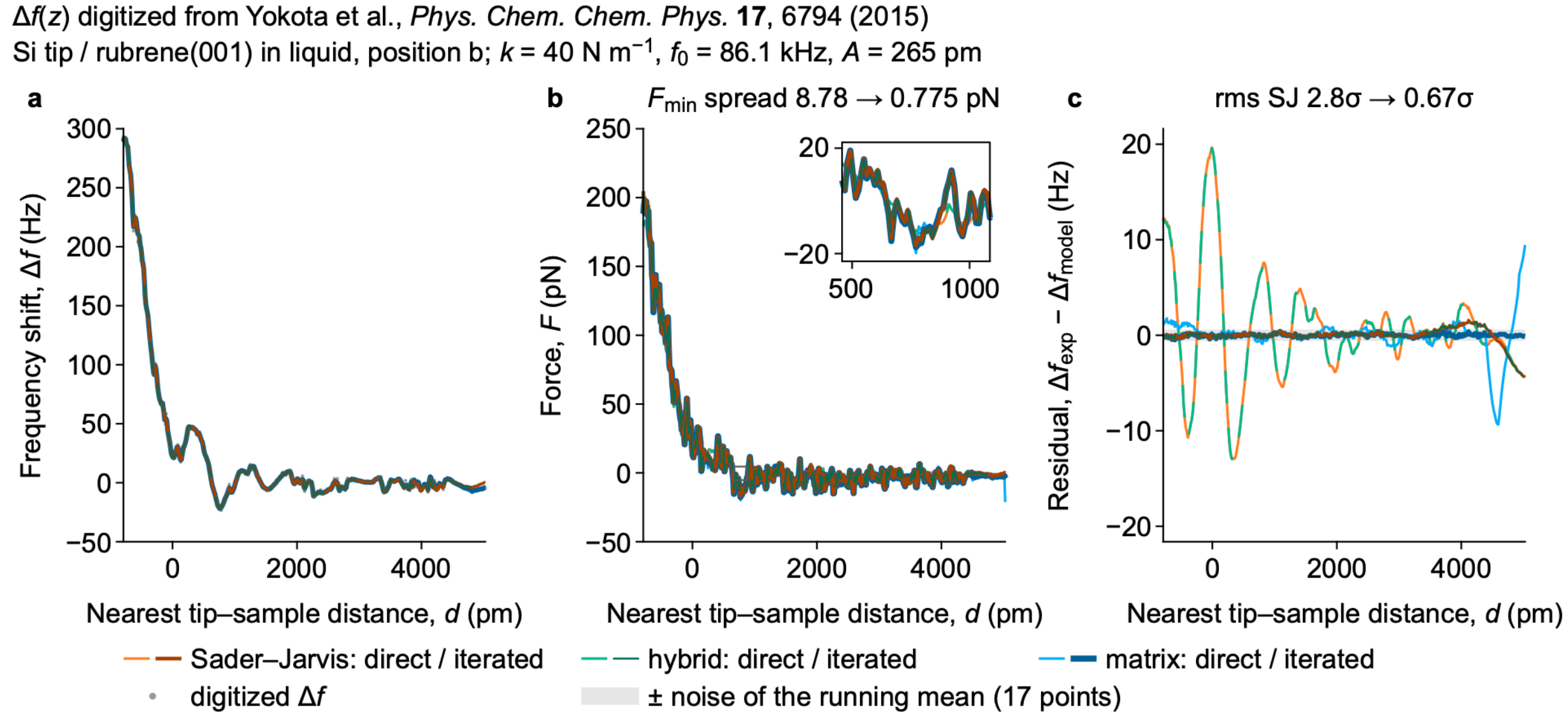

**Fig. R120 | Si tip / rubrene(001) in liquid, position b.** Panels as in Fig. R5. Frequency-shift curve digitized from Fig. 4 of [R49]; $k = 40$ N m$^{-1}$, $f_0 = 86.1$ kHz, $A = 265$ pm. Spread of the three force minima 8.78 → 0.77 pN; Sader-Jarvis closure 2.82 → 0.67 $\sigma$.

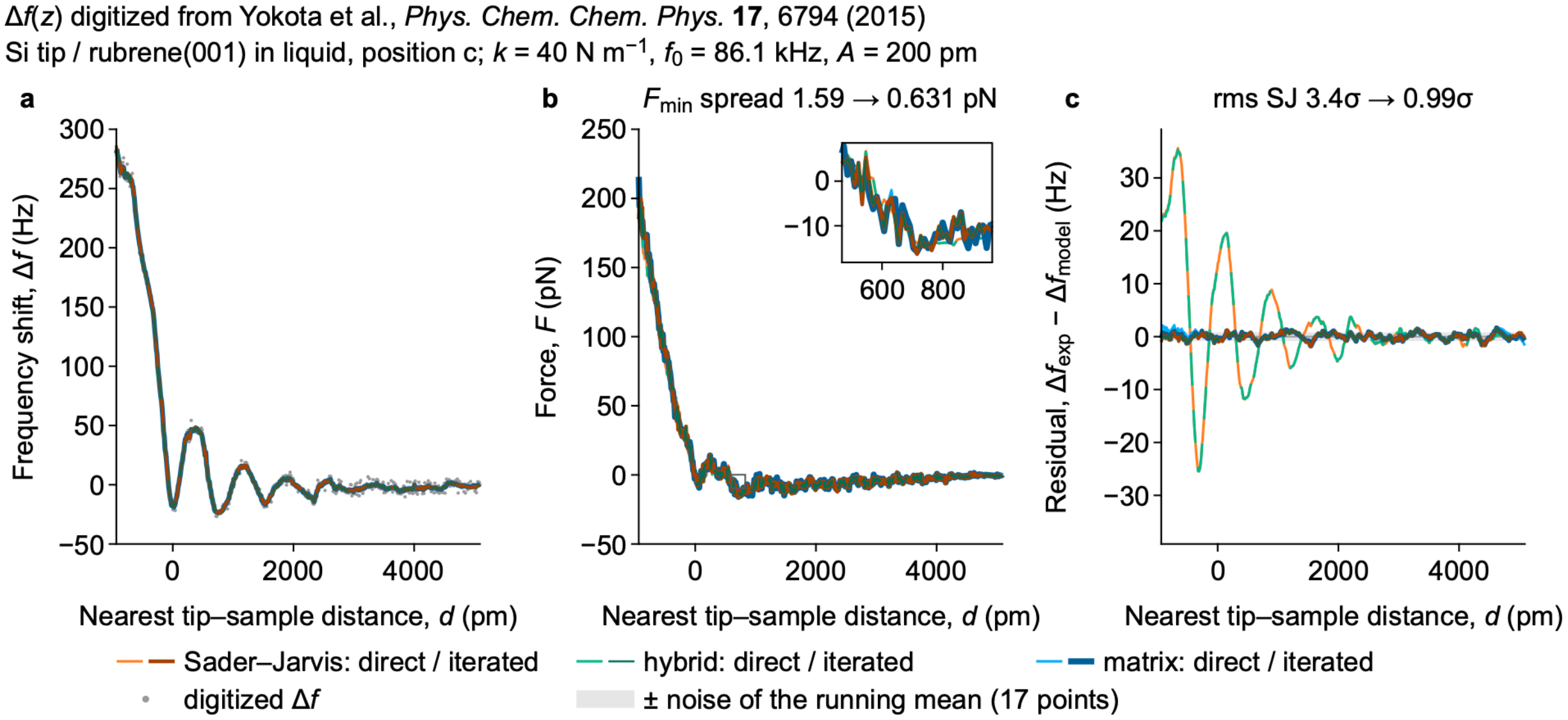

**Fig. R121 | Si tip / rubrene(001) in liquid, position c.** Panels as in Fig. R5. Frequency-shift curve digitized from Fig. 4 of [R49]; $k = 40$ N m$^{-1}$, $f_0 = 86.1$ kHz, $A = 200$ pm. Spread of the three force minima 1.59 → 0.63 pN; Sader-Jarvis closure 3.37 → 0.99 $\sigma$.

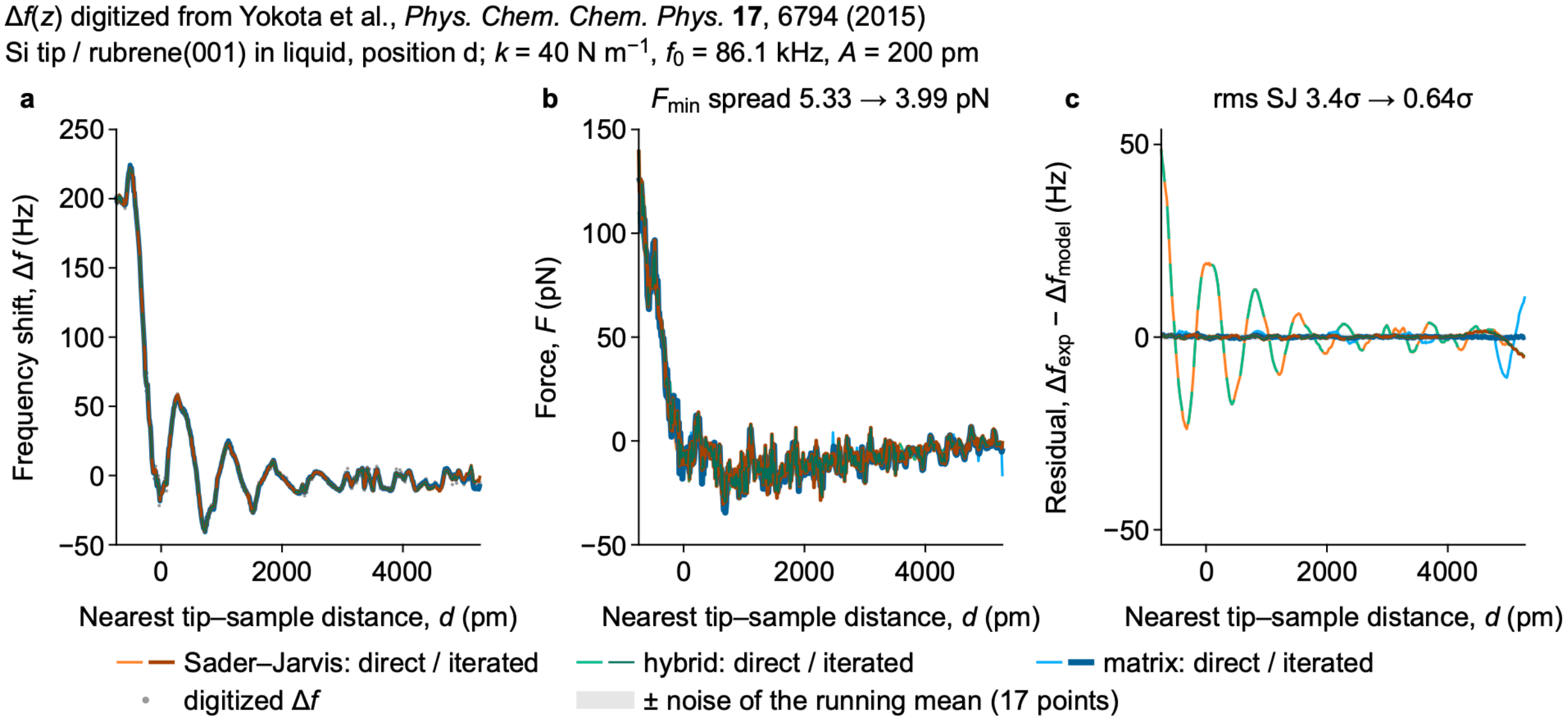

**Fig. R122 | Si tip / rubrene(001) in liquid, position d.** Panels as in Fig. R5. Frequency-shift curve digitized from Fig. 4 of [R49]; $k = 40$ N m$^{-1}$, $f_0 = 86.1$ kHz, $A = 200$ pm. Spread of the three force minima 5.33 → 3.99 pN; Sader-Jarvis closure 3.41 → 0.64 $\sigma$.

# R3.8 Soft Cantilever

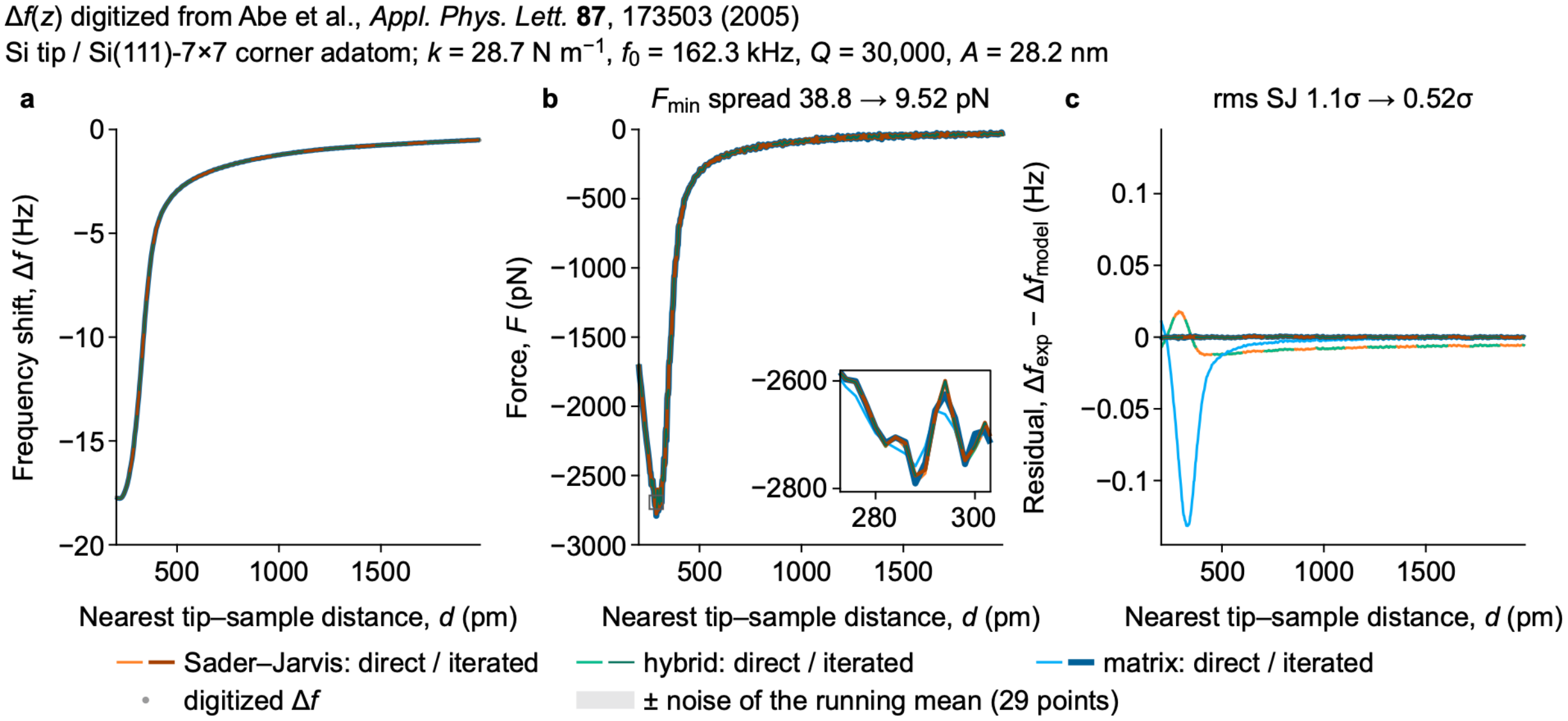

**Fig. R123 | Si tip / Si(111)-7×7 corner adatom.** Panels as in Fig. R5. Frequency-shift curve digitized from Fig. 2 of [R50]; $k$ = 28.7 N $m^{-1}$, $f_0$ = 162.3 kHz, $Q$ = 30,000, $A$ = 28.2 nm. Spread of the three force minima 38.8 → 9.52 pN; Sader-Jarvis closure 1.08 → 0.52 $\sigma$.

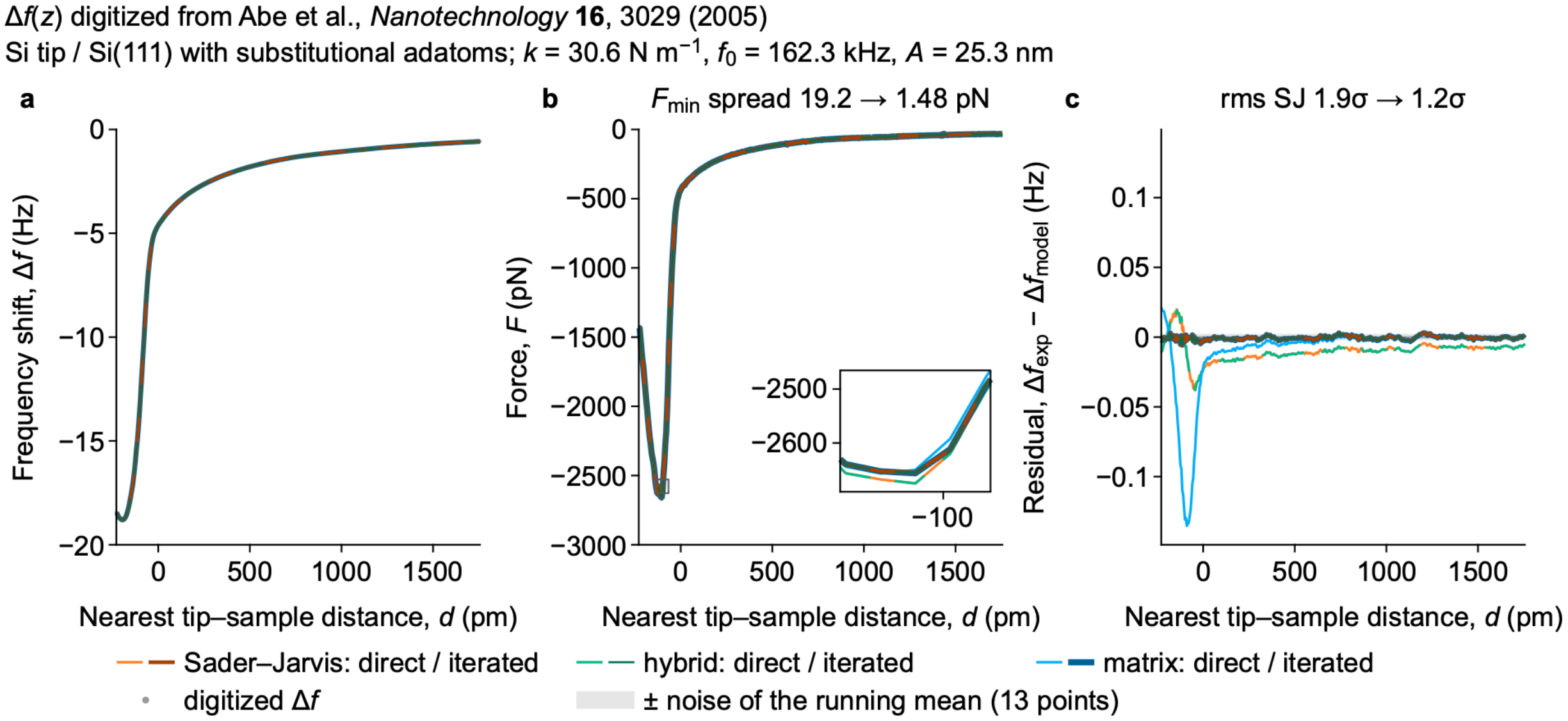

**Fig. R124 | Si tip / Si(111) with substitutional adatoms.** Panels as in Fig. R5. Frequency-shift curve digitized from Fig. 5 of [R51]; $k$ = 30.6 N $m^{-1}$, $f_0$ = 162.3 kHz, $A$ = 25.3 nm. Spread of the three force minima 19.2 → 1.48 pN; Sader-Jarvis closure 1.94 → 1.23 $\sigma$.

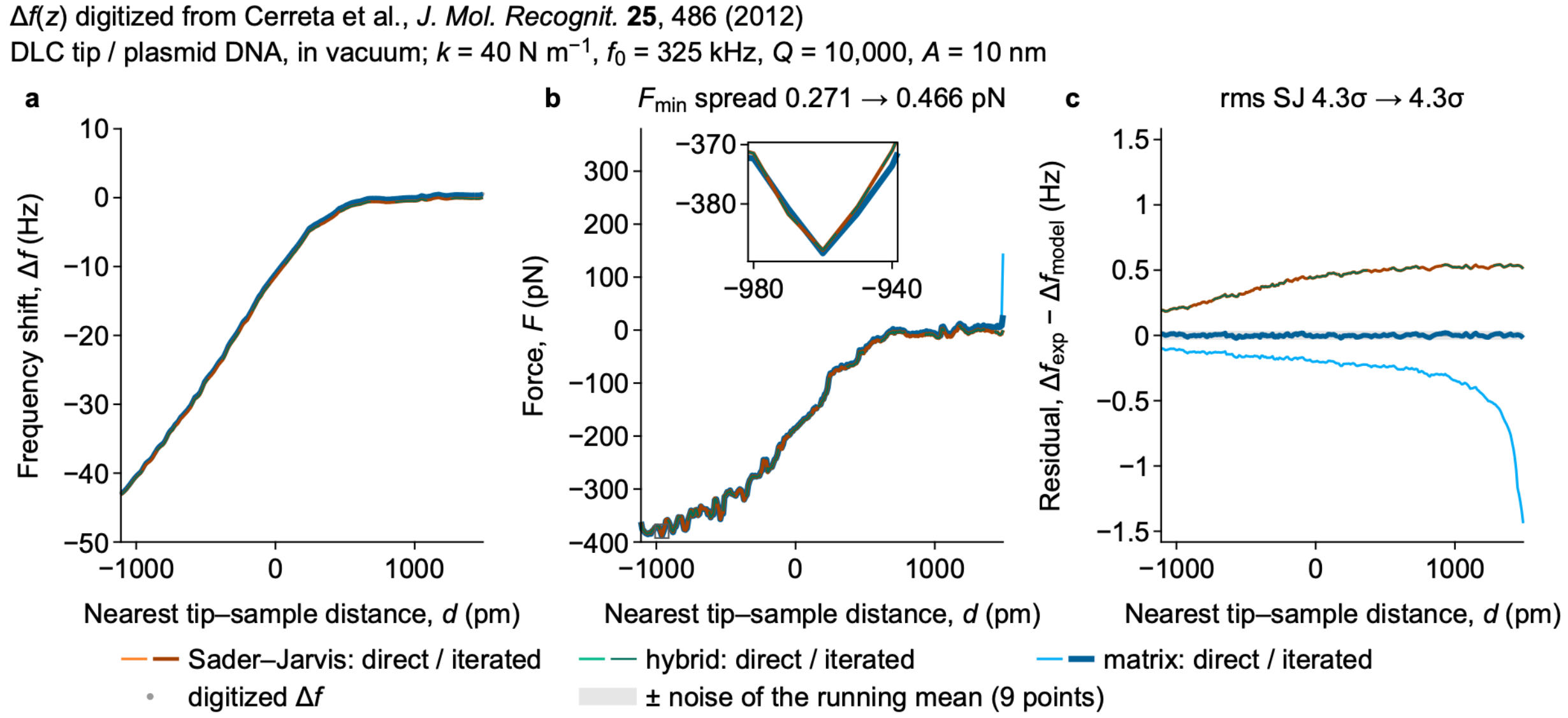

**Fig. R125 | DLC tip / plasmid DNA, in vacuum.** Panels as in Fig. R5. Frequency-shift curve digitized from Fig. 3 of [R52]; $k = 40$ N m$^{-1}$, $f_0 = 325$ kHz, $Q = 10{,}000$, $A = 10$ nm. Spread of the three force minima 0.27 → 0.47 pN; Sader-Jarvis closure 4.29 → 4.29 $\sigma$.

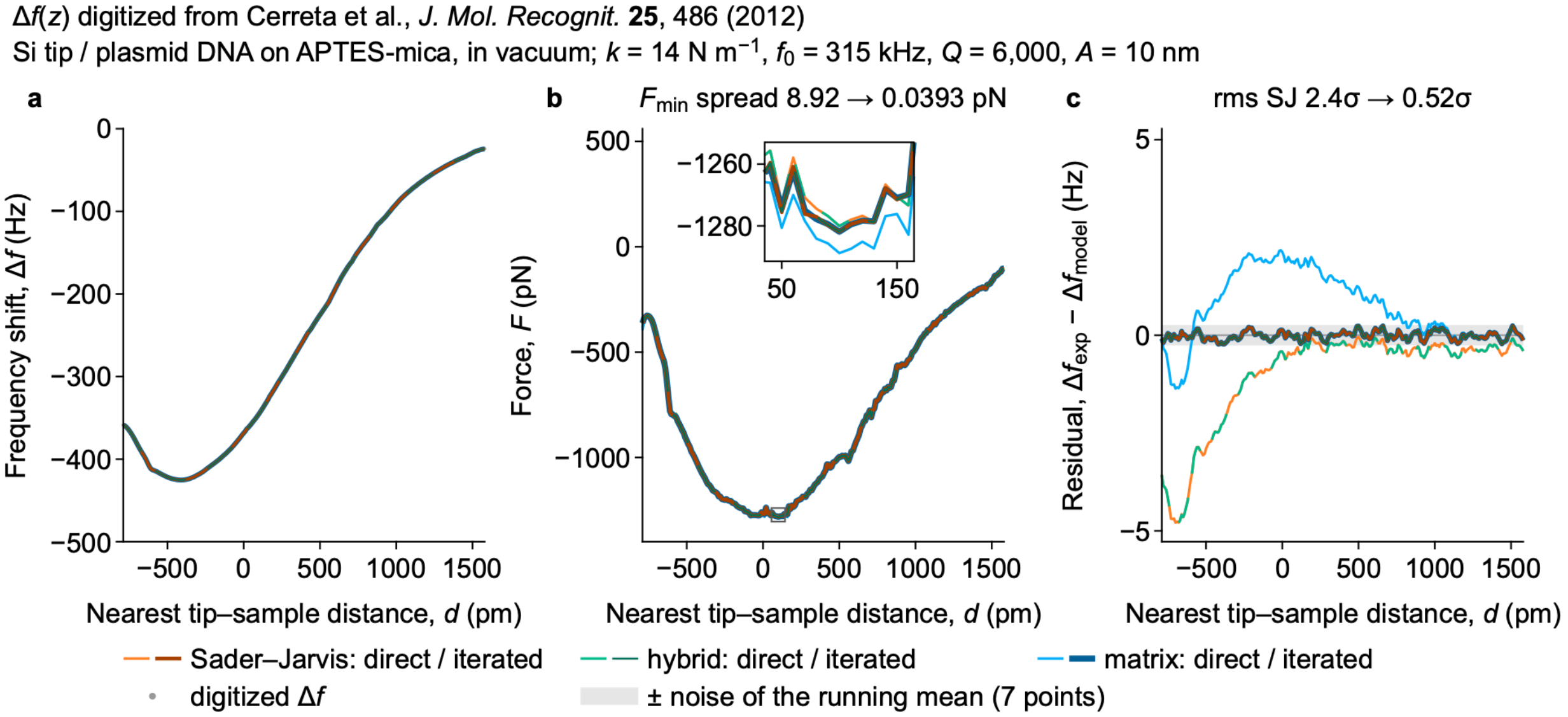

**Fig. R126 | Si tip / plasmid DNA on APTES-mica, in vacuum.** Panels as in Fig. R5. Frequency-shift curve digitized from Fig. 4b of [R52]; $k = 14$ N m$^{-1}$, $f_0 = 315$ kHz, $Q = 6{,}000$, $A = 10$ nm. Spread of the three force minima 8.92 → 0.039 pN; Sader-Jarvis closure 2.39 → 0.52 $\sigma$.

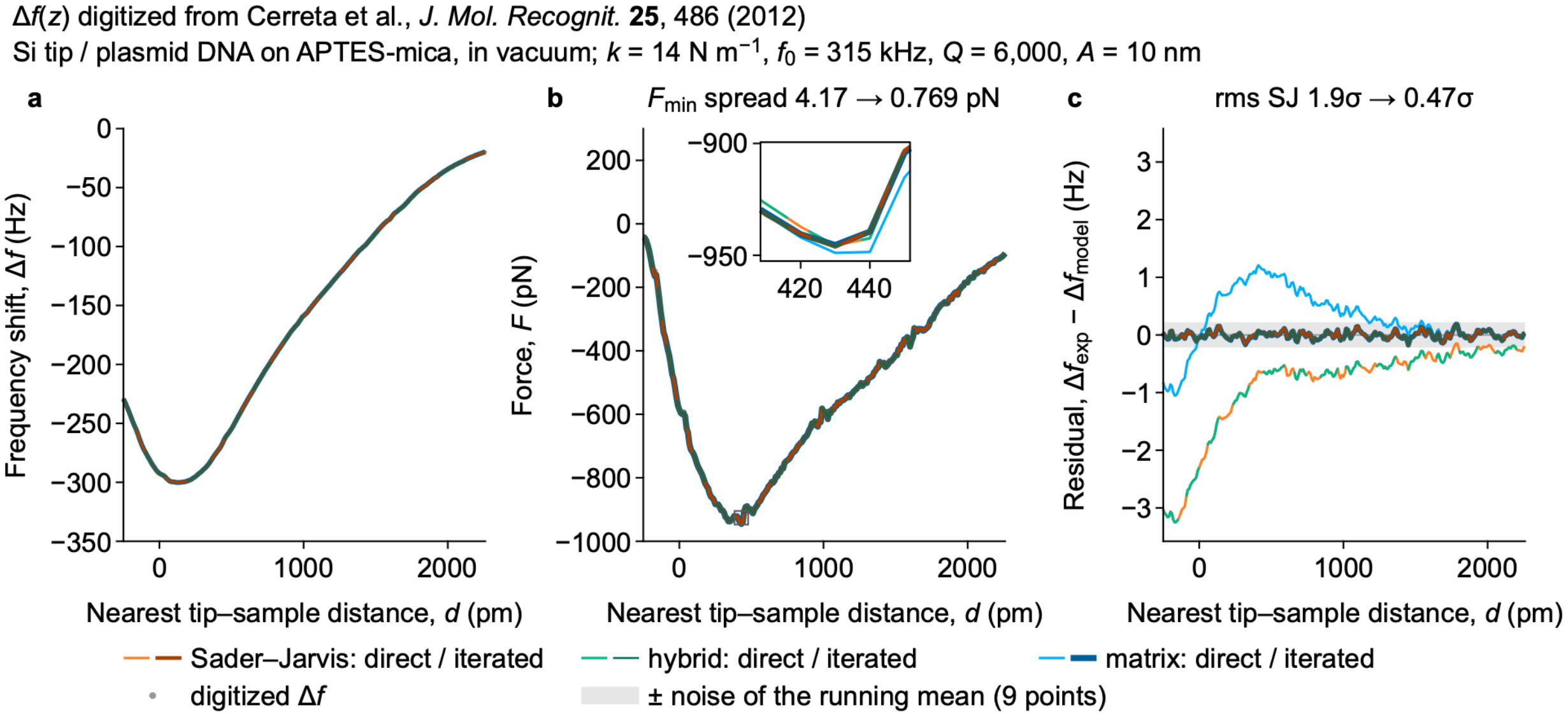

**Fig. R127 | Si tip / plasmid DNA on APTES-mica, in vacuum.** Panels as in Fig. R5. Frequency-shift curve digitized from Fig. 4b of [R52]; $k = 14$ N m$^{-1}$, $f_0 = 315$ kHz, $Q = 6{,}000$, $A = 10$ nm. Spread of the three force minima 4.17 → 0.77 pN; Sader-Jarvis closure 1.86 → 0.47 $\sigma$.

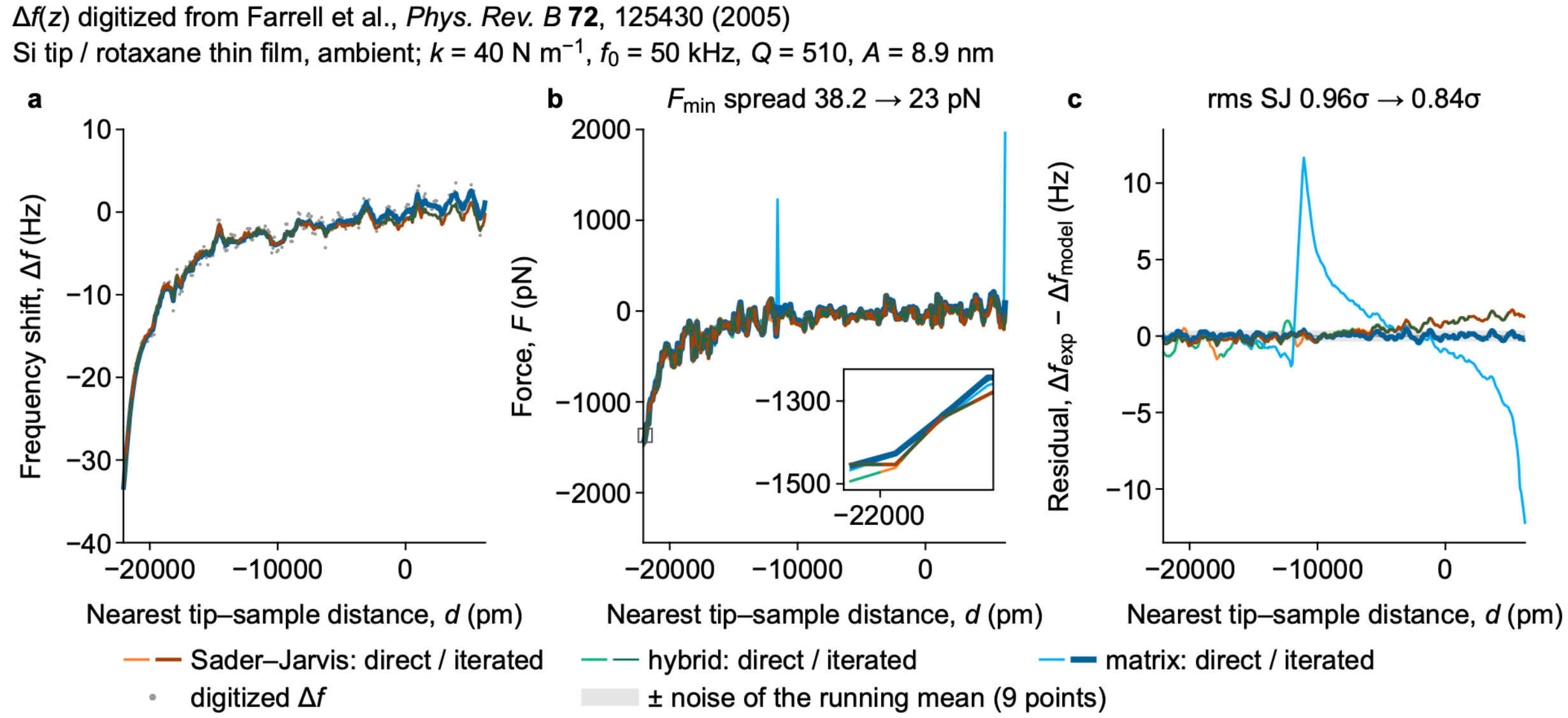

**Fig. R128 | Si tip / rotaxane thin film, ambient.** Panels as in Fig. R5. Frequency-shift curve digitized from Fig. 7 of [R53]; $k = 40$ N m$^{-1}$, $f_0 = 50$ kHz, $Q = 510$, $A = 8.9$ nm. Spread of the three force minima 38.2 → 23.0 pN; Sader-Jarvis closure 0.96 → 0.84 $\sigma$.

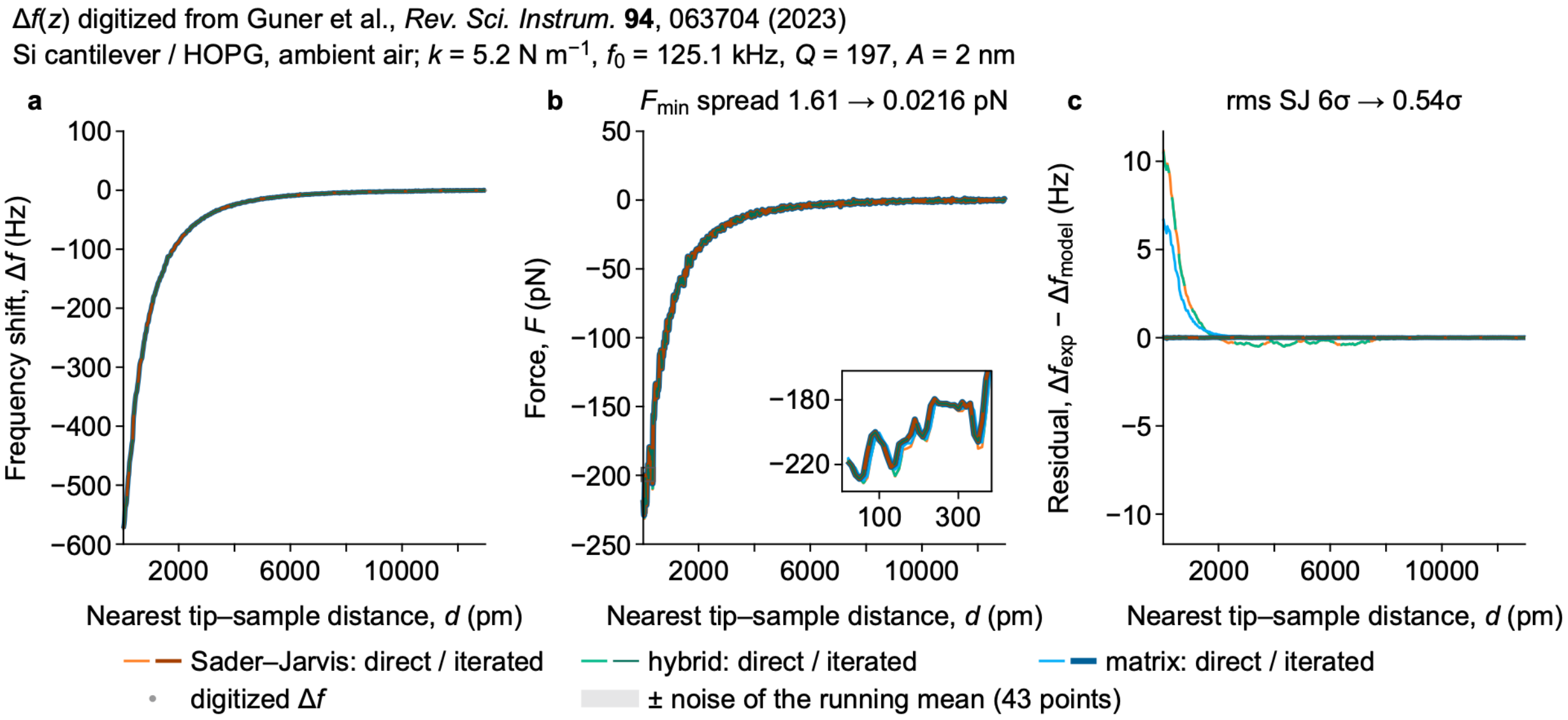

**Fig. R129 | Si cantilever / HOPG, ambient air.** Panels as in Fig. R5. Frequency-shift curve digitized from Fig. 7a of [R54]; $k = 5.2$ N m$^{-1}$, $f_0 = 125.1$ kHz, $Q = 197$, $A = 2$ nm. Spread of the three force minima 1.61 → 0.022 pN; Sader-Jarvis closure 6.05 → 0.54 $\sigma$.

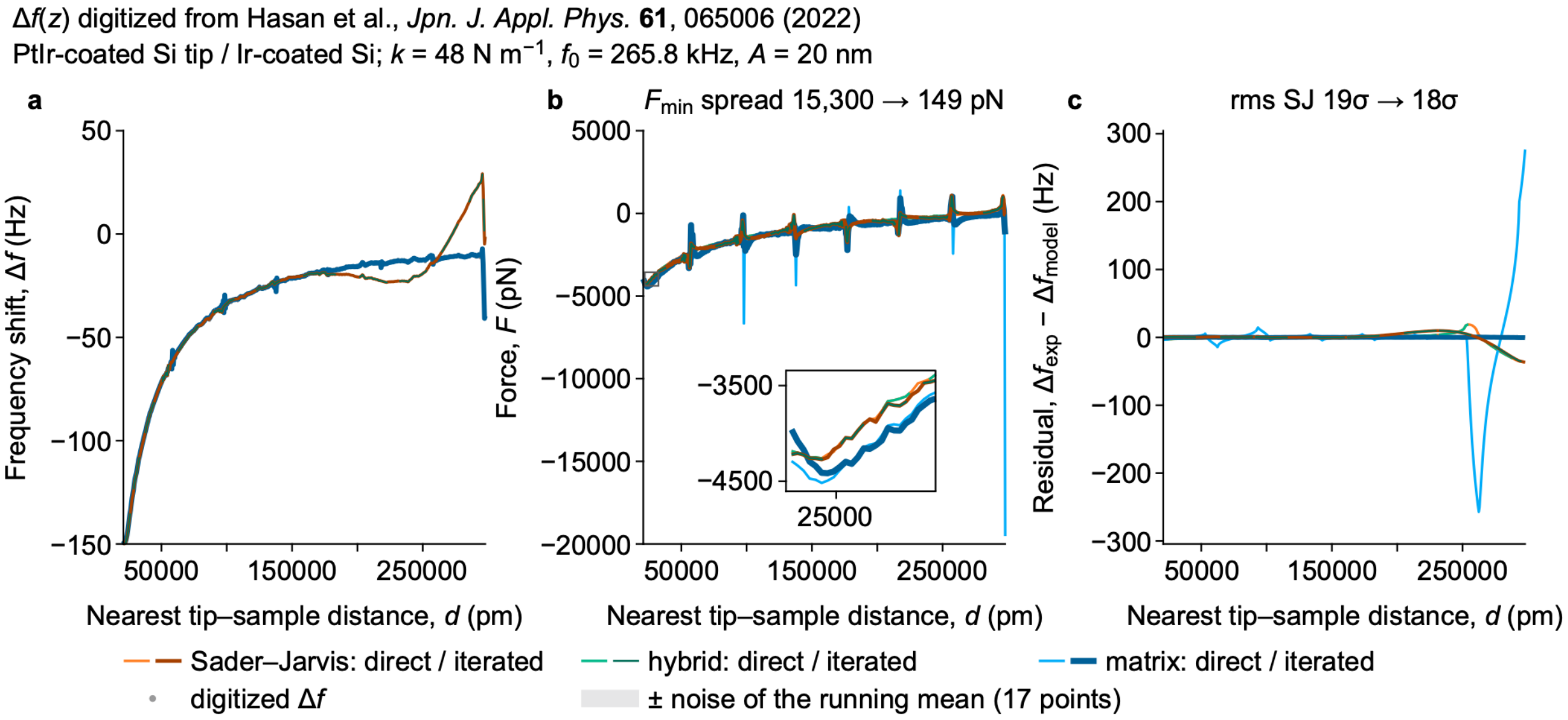

**Fig. R130 | PtIr-coated Si tip / Ir-coated Si.** Panels as in Fig. R5. Frequency-shift curve digitized from Fig. 4 of [R55]; $k = 48$ N m$^{-1}$, $f_0 = 265.8$ kHz, $A = 20$ nm. Spread of the three force minima 15259 → 149 pN; Sader-Jarvis closure 19.3 → 17.9 $\sigma$.

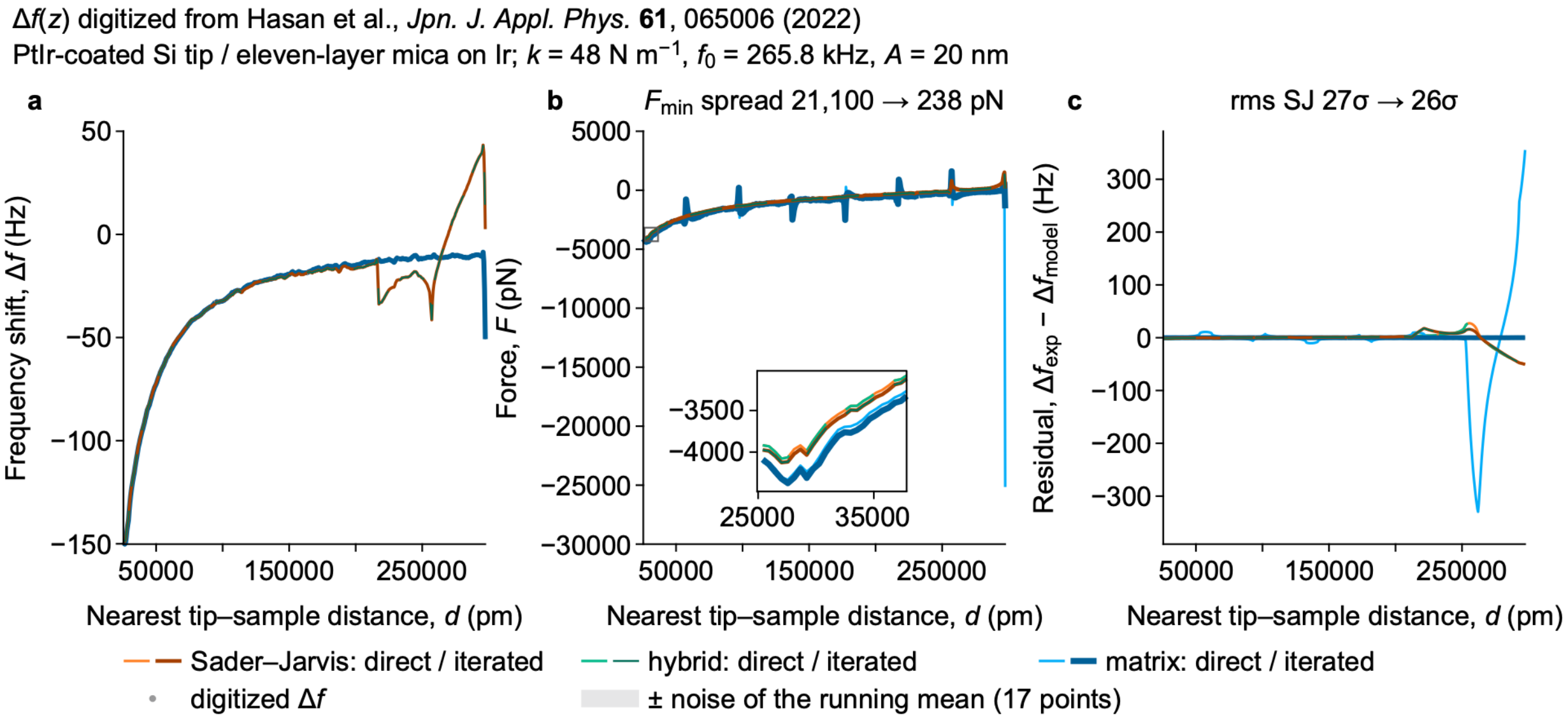

**Fig. R131 | PtIr-coated Si tip / eleven-layer mica on Ir.** Panels as in Fig. R5. Frequency-shift curve digitized from Fig. 4 of [R55]; $k = 48$ N $m^{-1}$, $f_0 = 265.8$ kHz, $A = 20$ nm. Spread of the three force minima 21071 → 238 pN; Sader-Jarvis closure 26.8 → 25.8 $\sigma$.

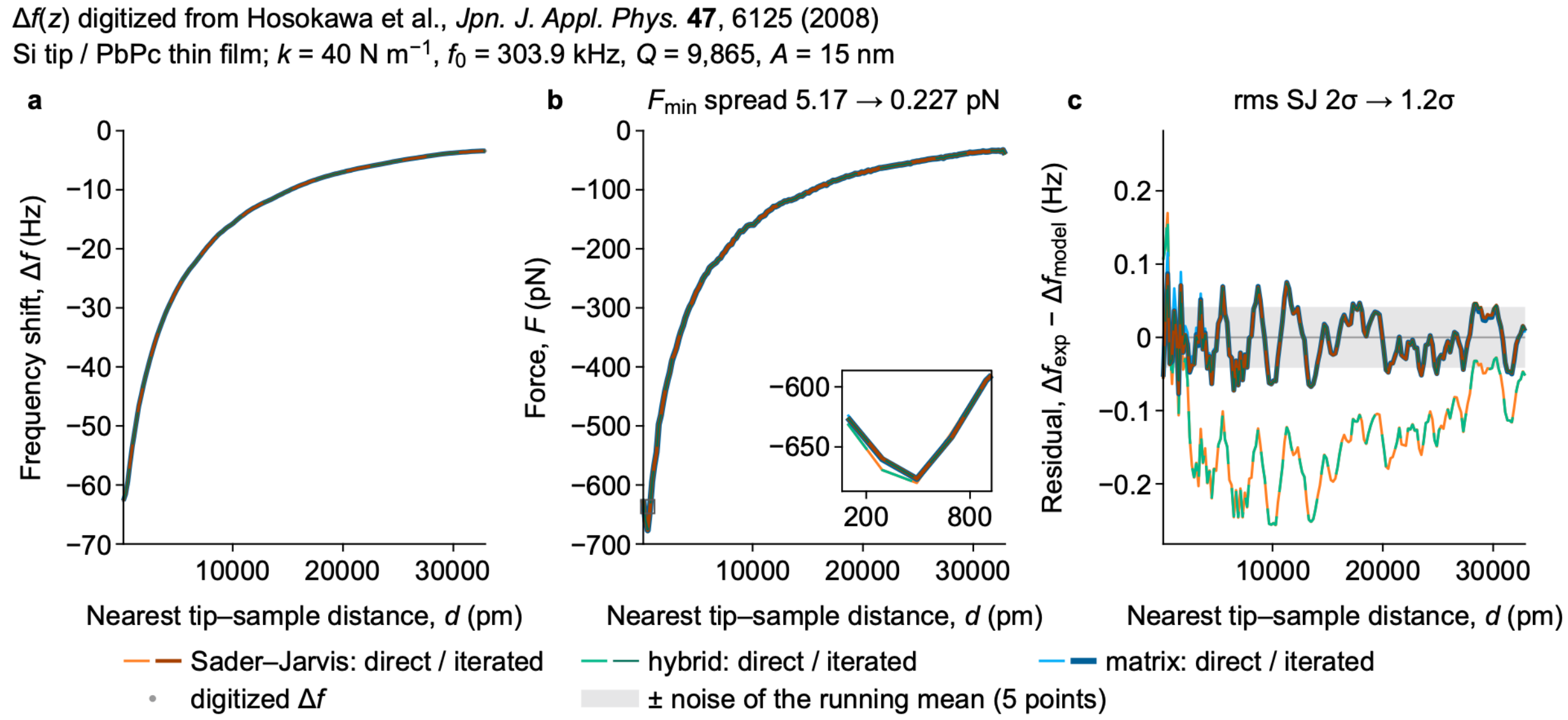

**Fig. R132 | Si tip / PbPc thin film.** Panels as in Fig. R5. Frequency-shift curve digitized from Fig. 1 of [R56]; $k = 40$ N $m^{-1}$, $f_0 = 303.9$ kHz, $Q = 9{,}865$, $A = 15$ nm. Spread of the three force minima 5.17 → 0.23 pN; Sader-Jarvis closure 1.97 → 1.15 $\sigma$.

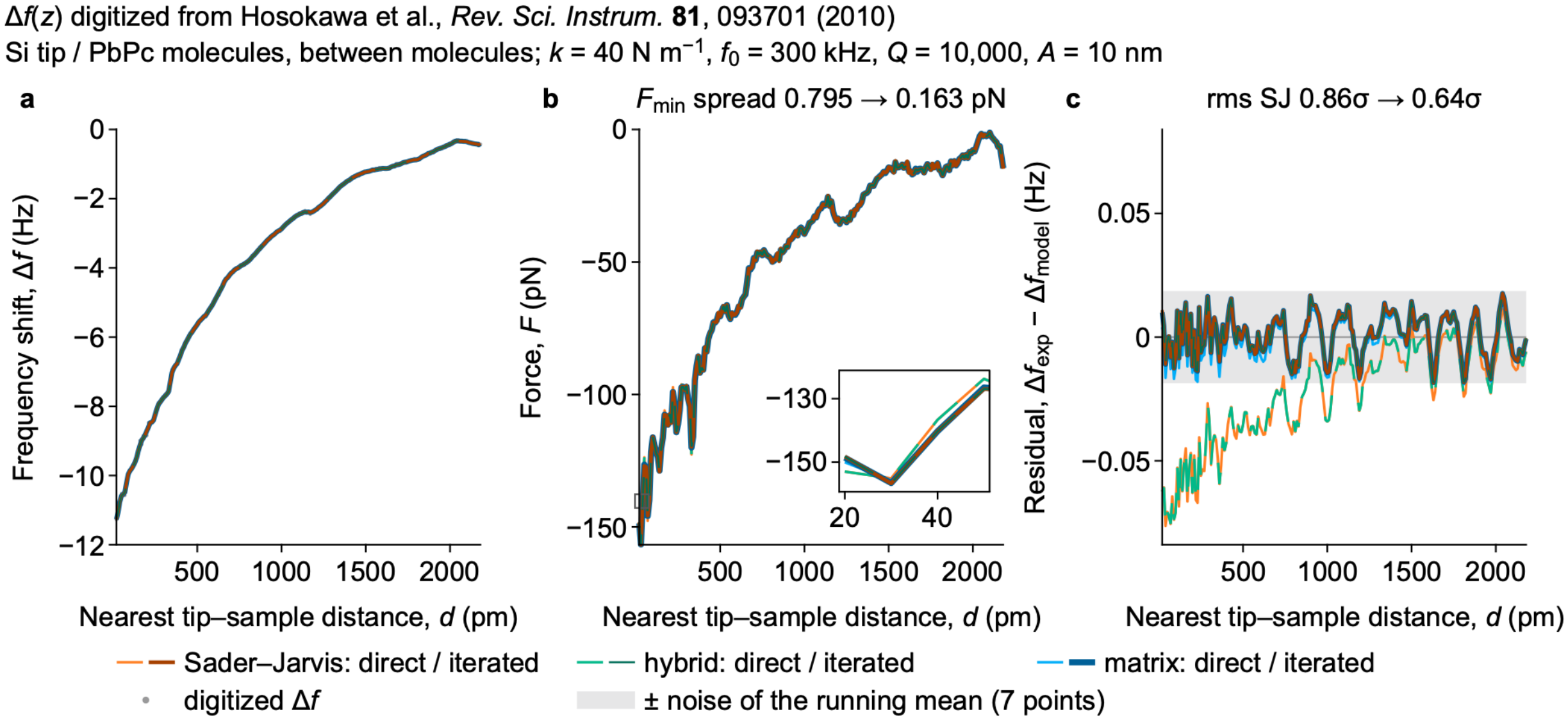

**Fig. R133 | Si tip / PbPc molecules, between molecules.** Panels as in Fig. R5. Frequency-shift curve digitized from Fig. 3 of [R57]; $k = 40$ N m$^{-1}$, $f_0 = 300$ kHz, $Q = 10{,}000$, $A = 10$ nm. Spread of the three force minima 0.8 → 0.16 pN; Sader-Jarvis closure 0.86 → 0.64 $\sigma$.

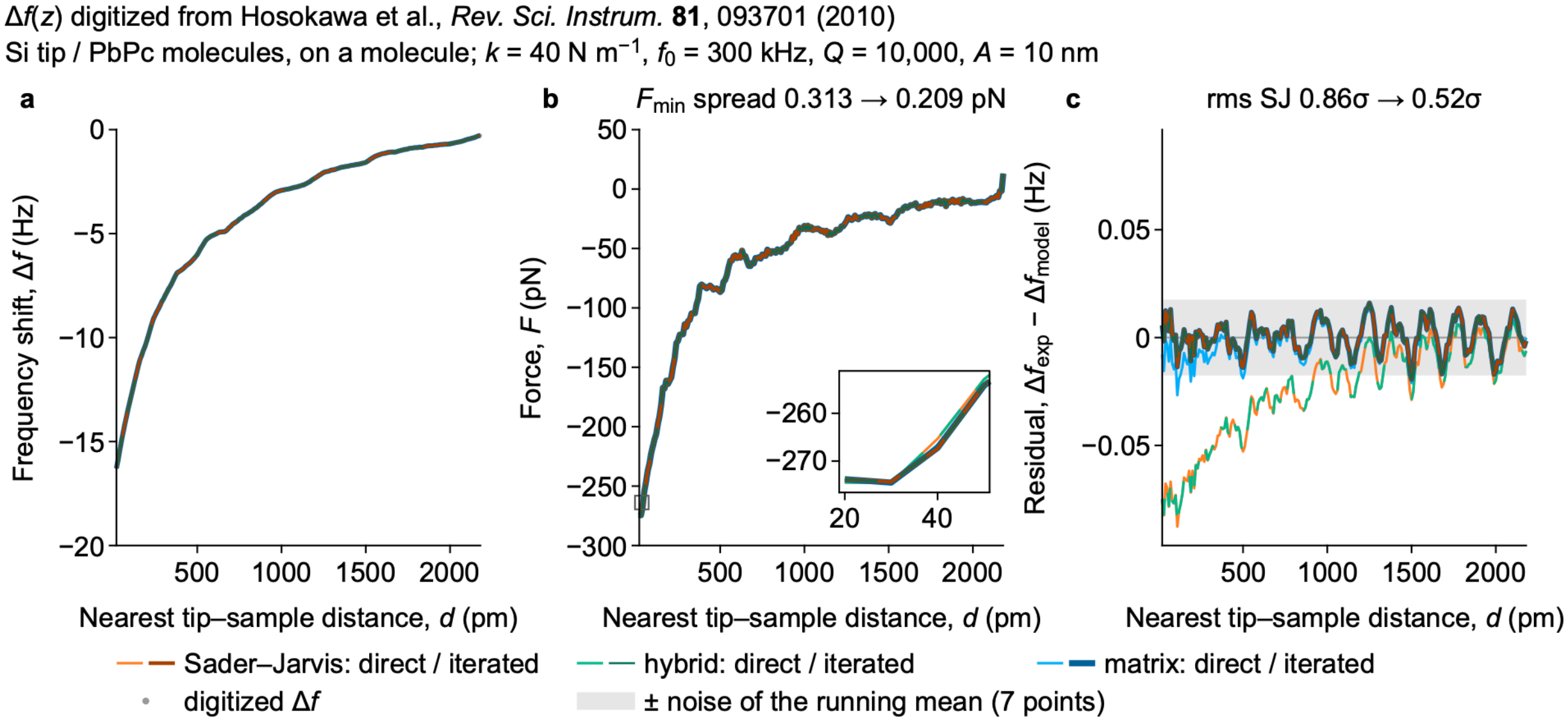

**Fig. R134 | Si tip / PbPc molecules, on a molecule.** Panels as in Fig. R5. Frequency-shift curve digitized from Fig. 3 of [R57]; $k = 40$ N m$^{-1}$, $f_0 = 300$ kHz, $Q = 10{,}000$, $A = 10$ nm. Spread of the three force minima 0.31 → 0.21 pN; Sader-Jarvis closure 0.86 → 0.52 $\sigma$.

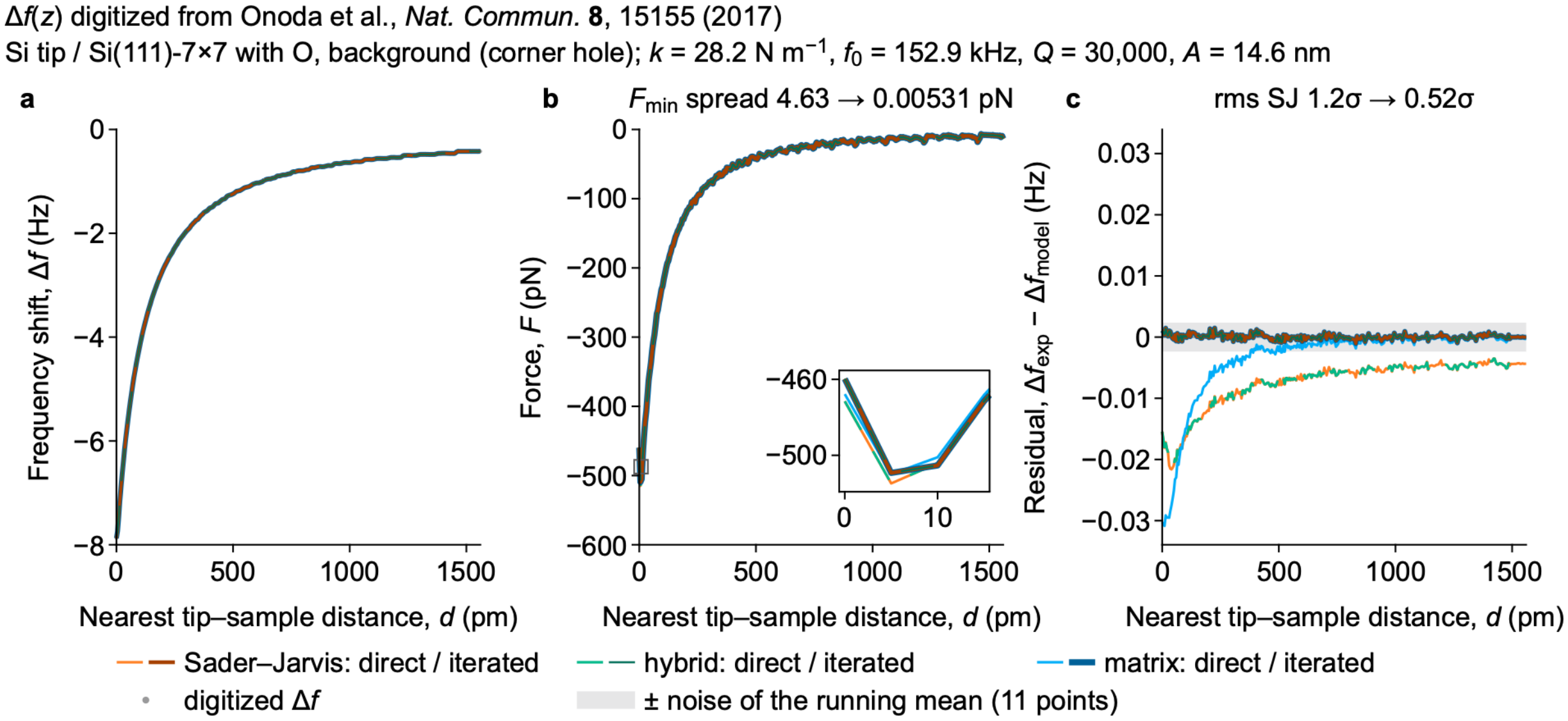

**Fig. R135 | Si tip / Si(111)-7×7 with O, background (corner hole).** Panels as in Fig. R5. Frequency-shift curve digitized from Fig. 1b of [R13]; $k$ = 28.2 N $m^{-1}$, $f_0$ = 152.9 kHz, $Q$ = 30,000, $A$ = 14.6 nm. Spread of the three force minima 4.63 → 0.0053 pN; Sader-Jarvis closure 1.20 → 0.52 $\sigma$.

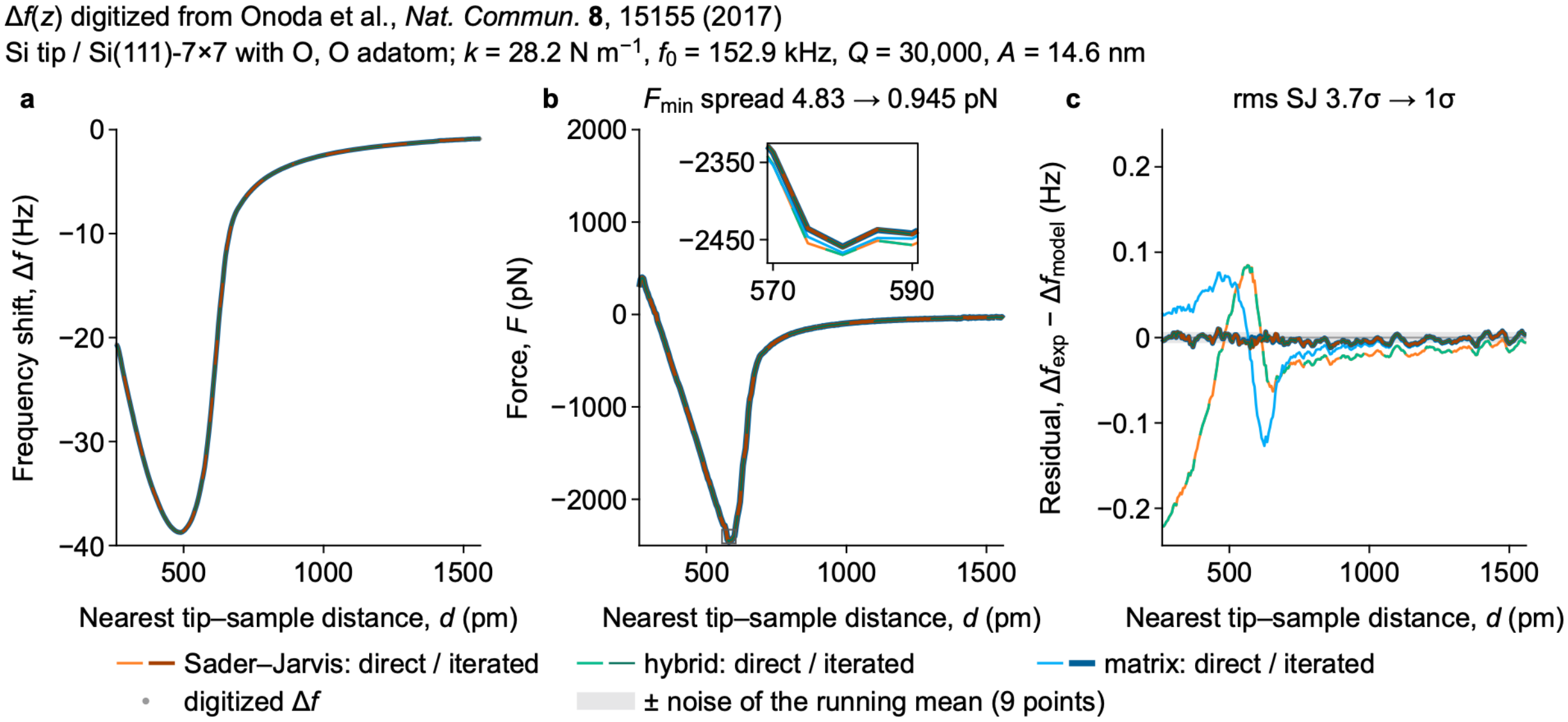

**Fig. R136 | Si tip / Si(111)-7×7 with O, O adatom.** Panels as in Fig. R5. Frequency-shift curve digitized from Fig. 1b of [R13]; $k$ = 28.2 N $m^{-1}$, $f_0$ = 152.9 kHz, $Q$ = 30,000, $A$ = 14.6 nm. Spread of the three force minima 4.83 → 0.95 pN; Sader-Jarvis closure 3.68 → 1.05 $\sigma$.

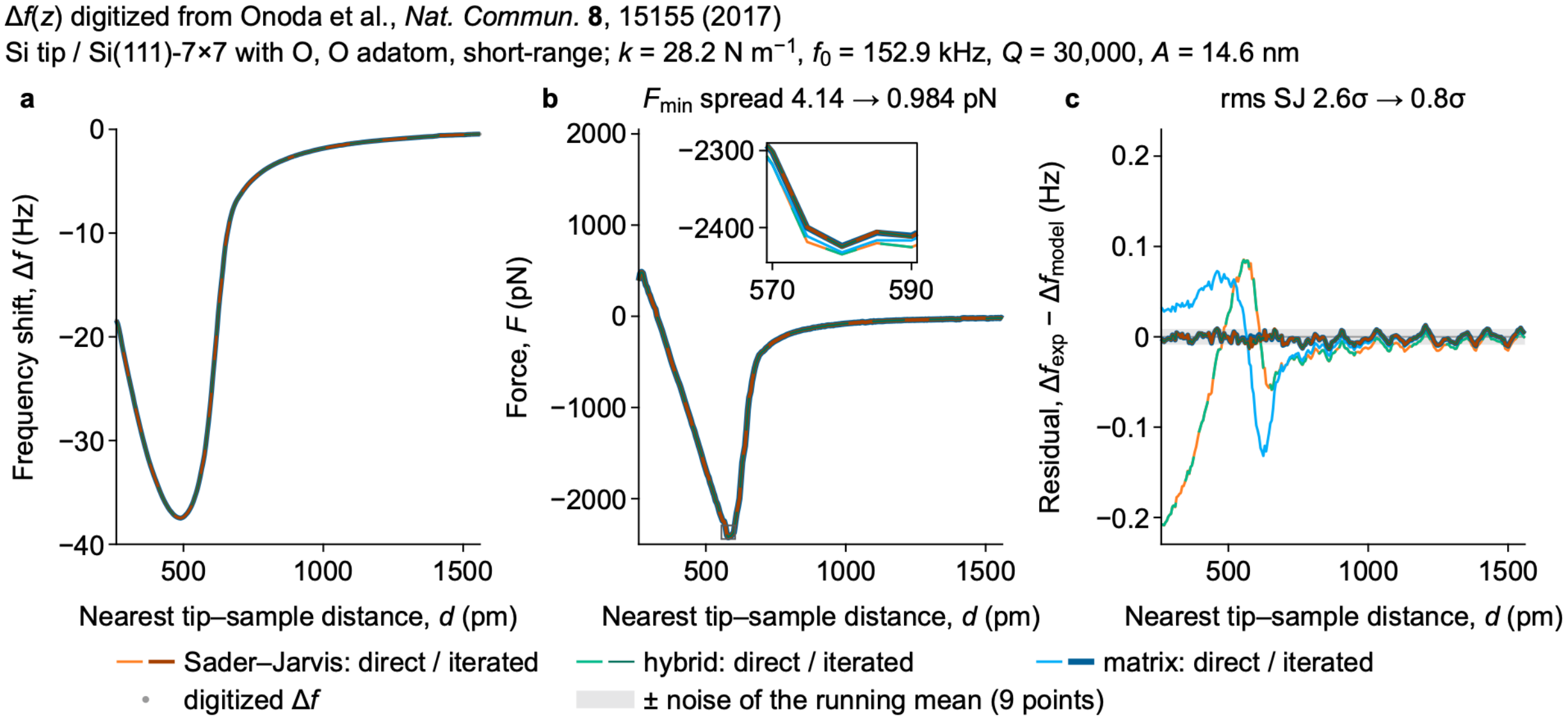

**Fig. R137 | Si tip / Si(111)-7×7 with O, O adatom, short-range.** Panels as in Fig. R5. Frequency-shift curve digitized from Fig. 1b of [R13]; $k = 28.2$ N m$^{-1}$, $f_0 = 152.9$ kHz, $Q = 30,000$, $A = 14.6$ nm. Spread of the three force minima 4.14 → 0.98 pN; Sader-Jarvis closure 2.56 → 0.8 $\sigma$.

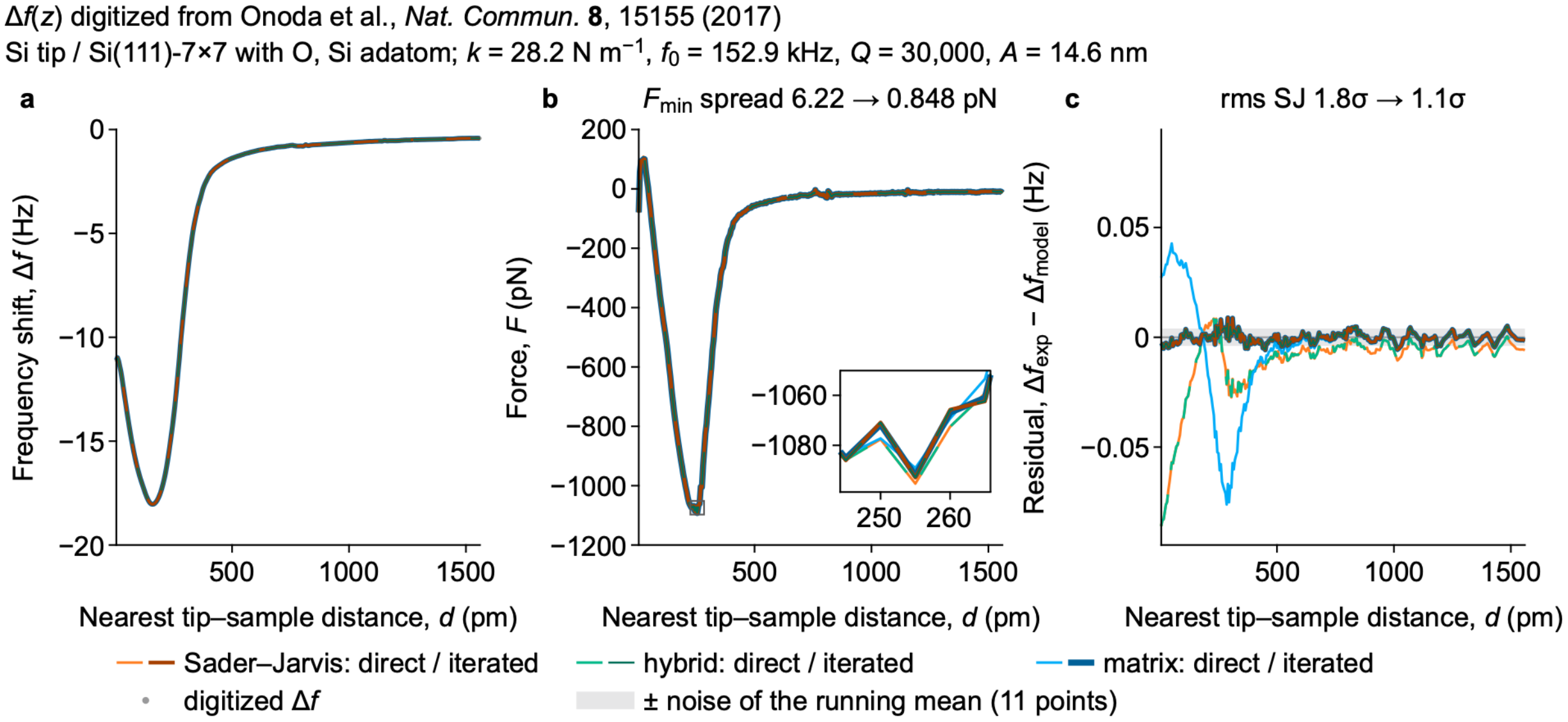

**Fig. R138 | Si tip / Si(111)-7×7 with O, Si adatom.** Panels as in Fig. R5. Frequency-shift curve digitized from Fig. 1b of [R13]; $k = 28.2$ N m$^{-1}$, $f_0 = 152.9$ kHz, $Q = 30,000$, $A = 14.6$ nm. Spread of the three force minima 6.22 → 0.85 pN; Sader-Jarvis closure 1.84 → 1.15 $\sigma$.

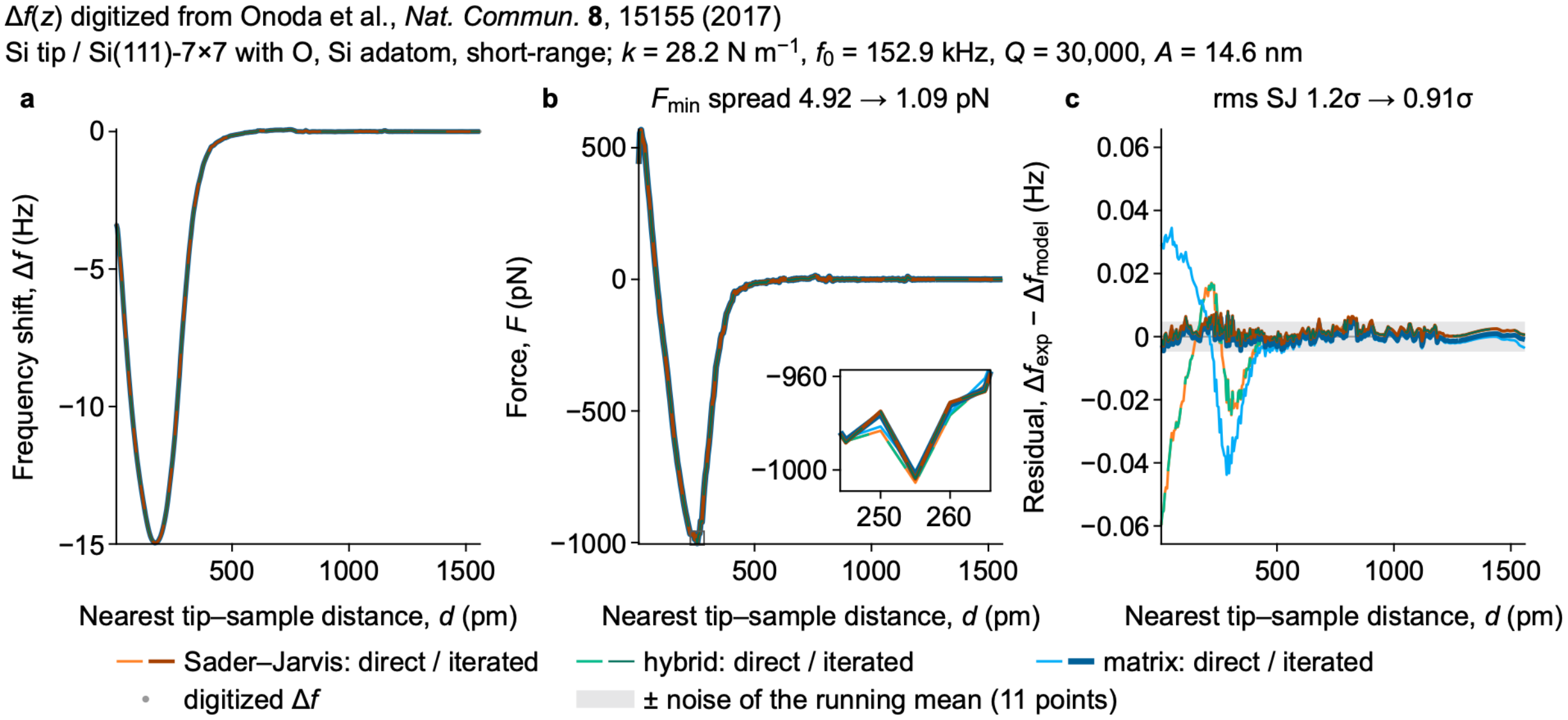

**Fig. R139 | Si tip / Si(111)-7×7 with O, Si adatom, short-range.** Panels as in Fig. R5. Frequency-shift curve digitized from Fig. 1b of [R13]; $k = 28.2$ N m$^{-1}$, $f_0 = 152.9$ kHz, $Q = 30,000$, $A = 14.6$ nm. Spread of the three force minima 4.92 → 1.09 pN; Sader-Jarvis closure 1.19 → 0.91 $\sigma$.

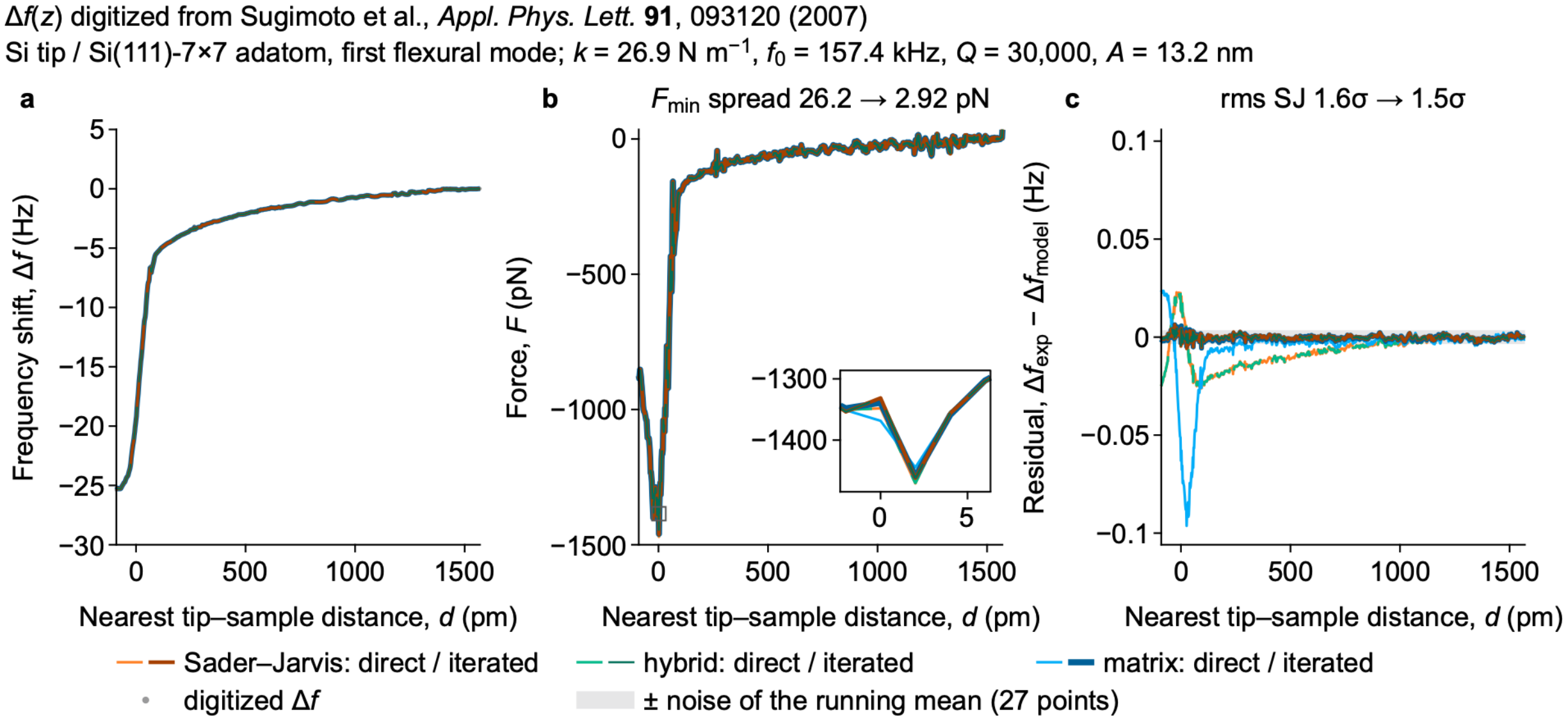

**Fig. R140 | Si tip / Si(111)-7×7 adatom, first flexural mode.** Panels as in Fig. R5. Frequency-shift curve digitized from Fig. 1 of [R26]; $k = 26.9$ N m$^{-1}$, $f_0 = 157.4$ kHz, $Q = 30,000$, $A = 13.2$ nm. Spread of the three force minima 26.2 → 2.92 pN; Sader-Jarvis closure 1.57 → 1.47 $\sigma$.

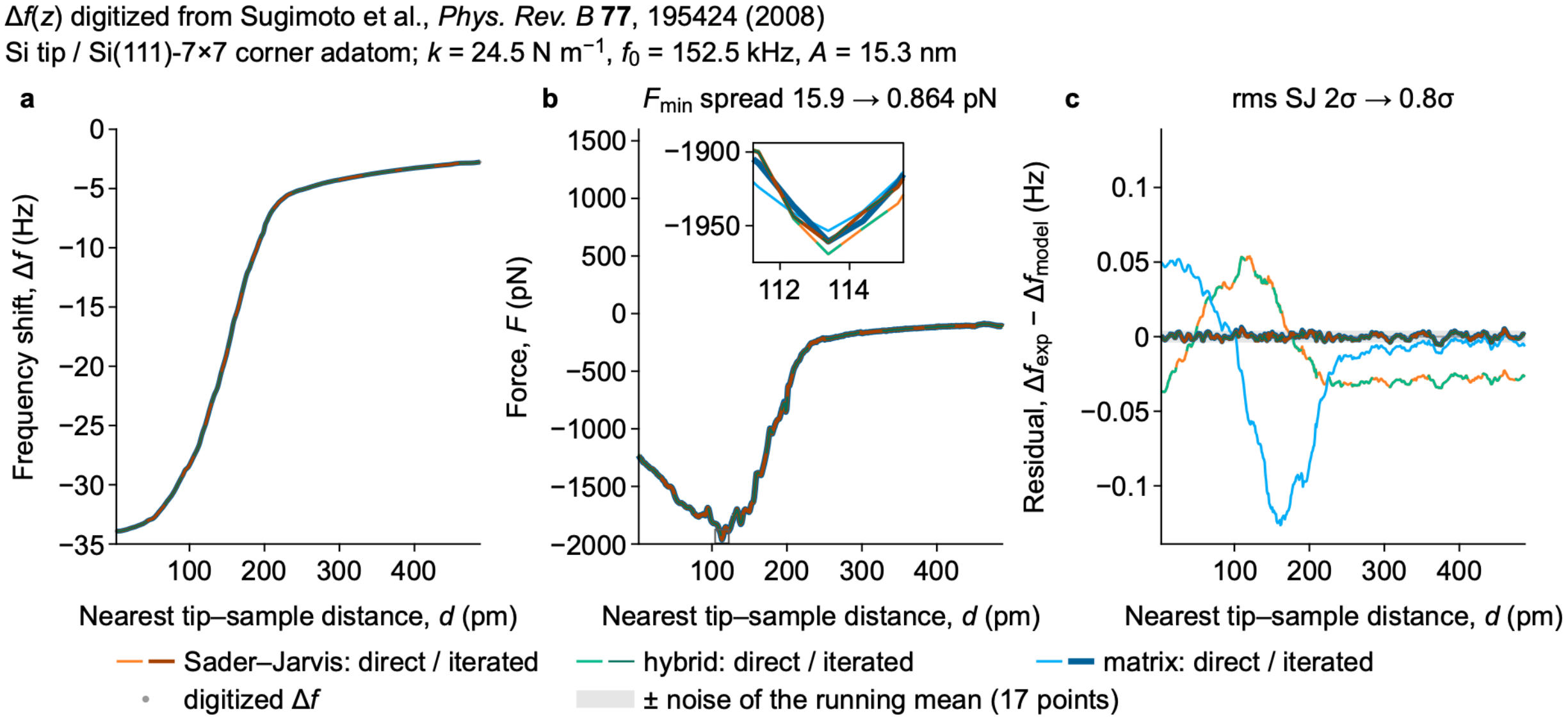

**Fig. R141 | Si tip / Si(111)-7×7 corner adatom.** Panels as in Fig. R5. Frequency-shift curve digitized from Fig. 2 of [R58]; $k = 24.5$ N $m^{-1}$, $f_0 = 152.5$ kHz, $A = 15.3$ nm. Spread of the three force minima 15.9 → 0.86 pN; Sader-Jarvis closure 1.96 → 0.8 $\sigma$.

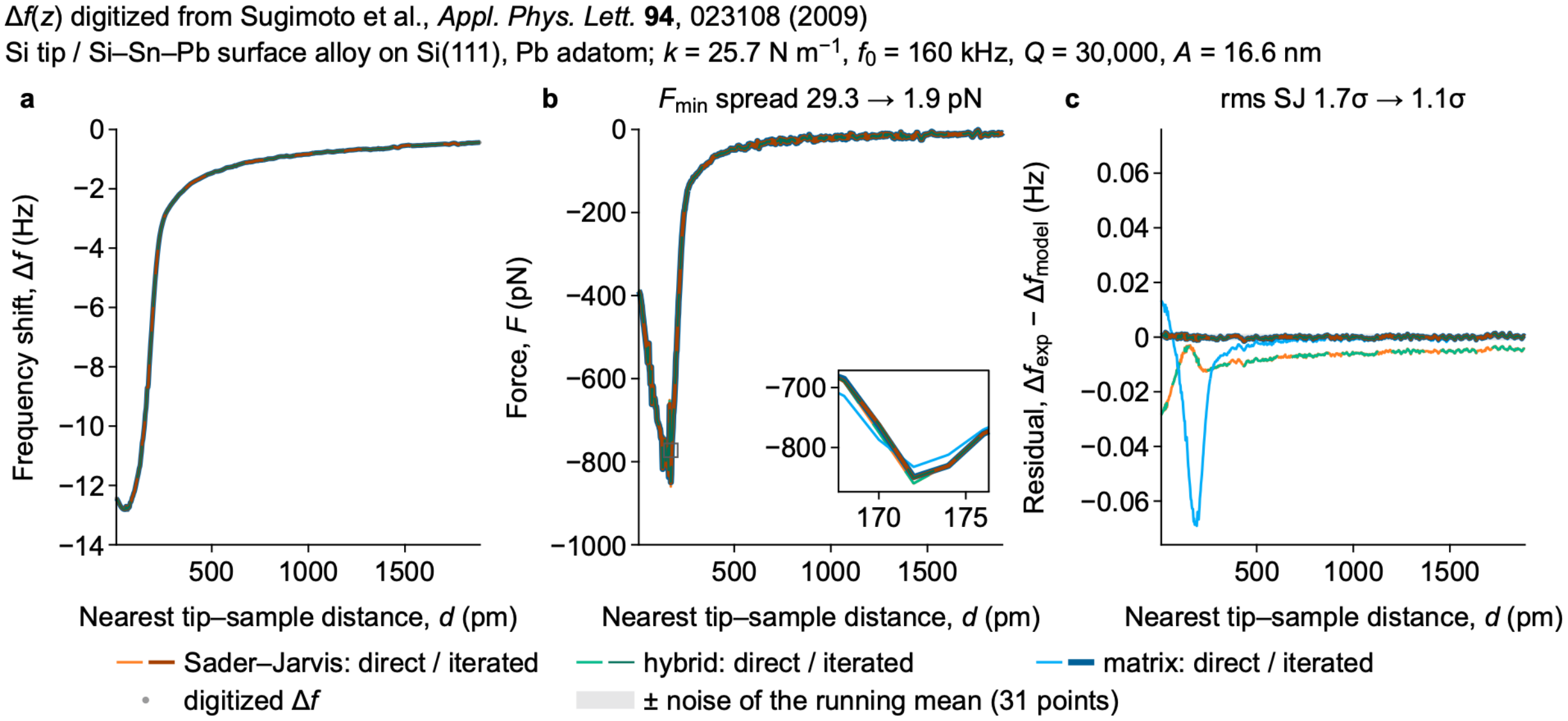

**Fig. R142 | Si tip / Si-Sn-Pb surface alloy on Si(111), Pb adatom.** Panels as in Fig. R5. Frequency-shift curve digitized from Fig. 2 of [R59]; $k = 25.7$ N $m^{-1}$, $f_0 = 160$ kHz, $Q = 30,000$, $A = 16.6$ nm. Spread of the three force minima 29.3 → 1.90 pN; Sader-Jarvis closure 1.67 → 1.13 $\sigma$.

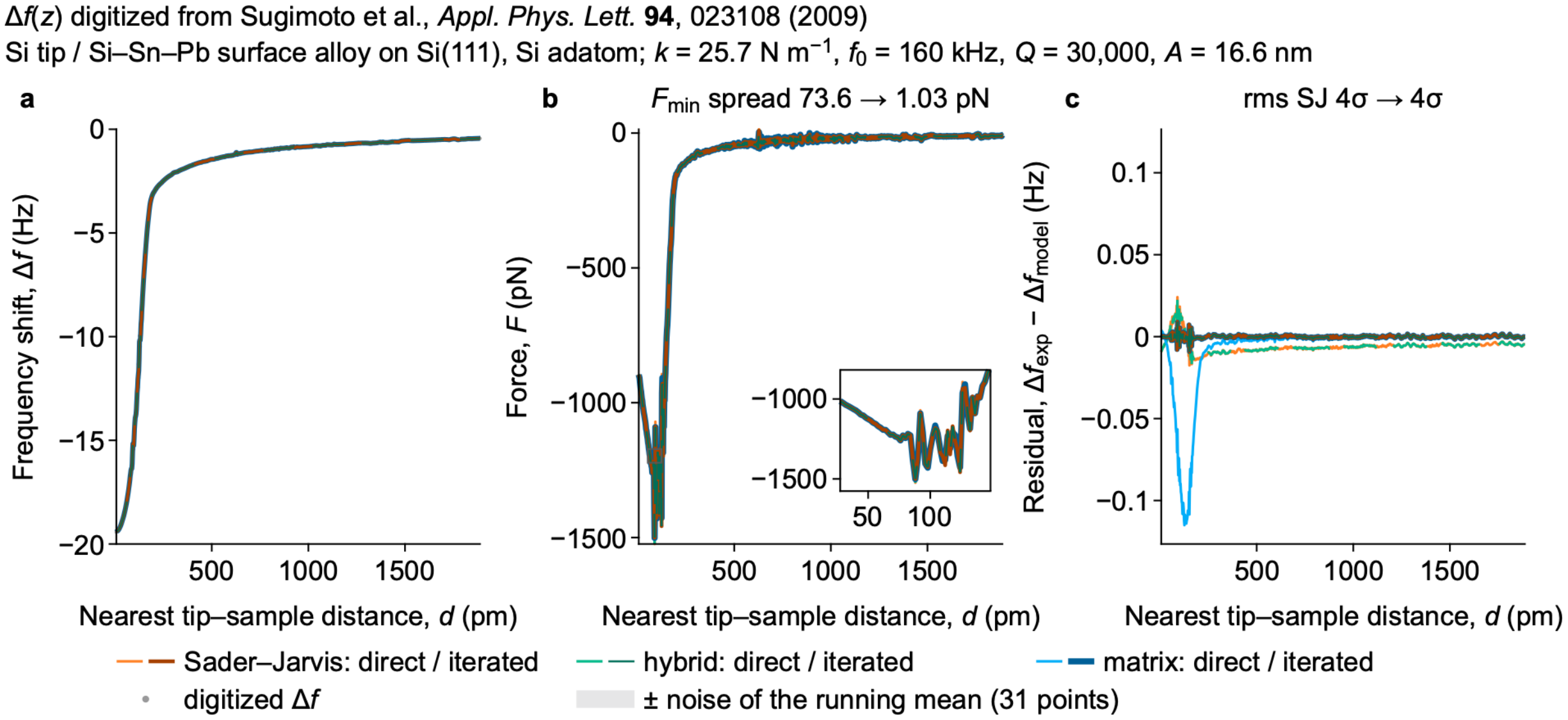

**Fig. R143 | Si tip / Si-Sn-Pb surface alloy on Si(111), Si adatom.** Panels as in Fig. R5. Frequency-shift curve digitized from Fig. 2 of [R59]; $k = 25.7$ N m$^{-1}$, $f_0 = 160$ kHz, $Q = 30,000$, $A = 16.6$ nm. Spread of the three force minima 73.6 → 1.03 pN; Sader-Jarvis closure 4.03 → 4.02 $\sigma$.

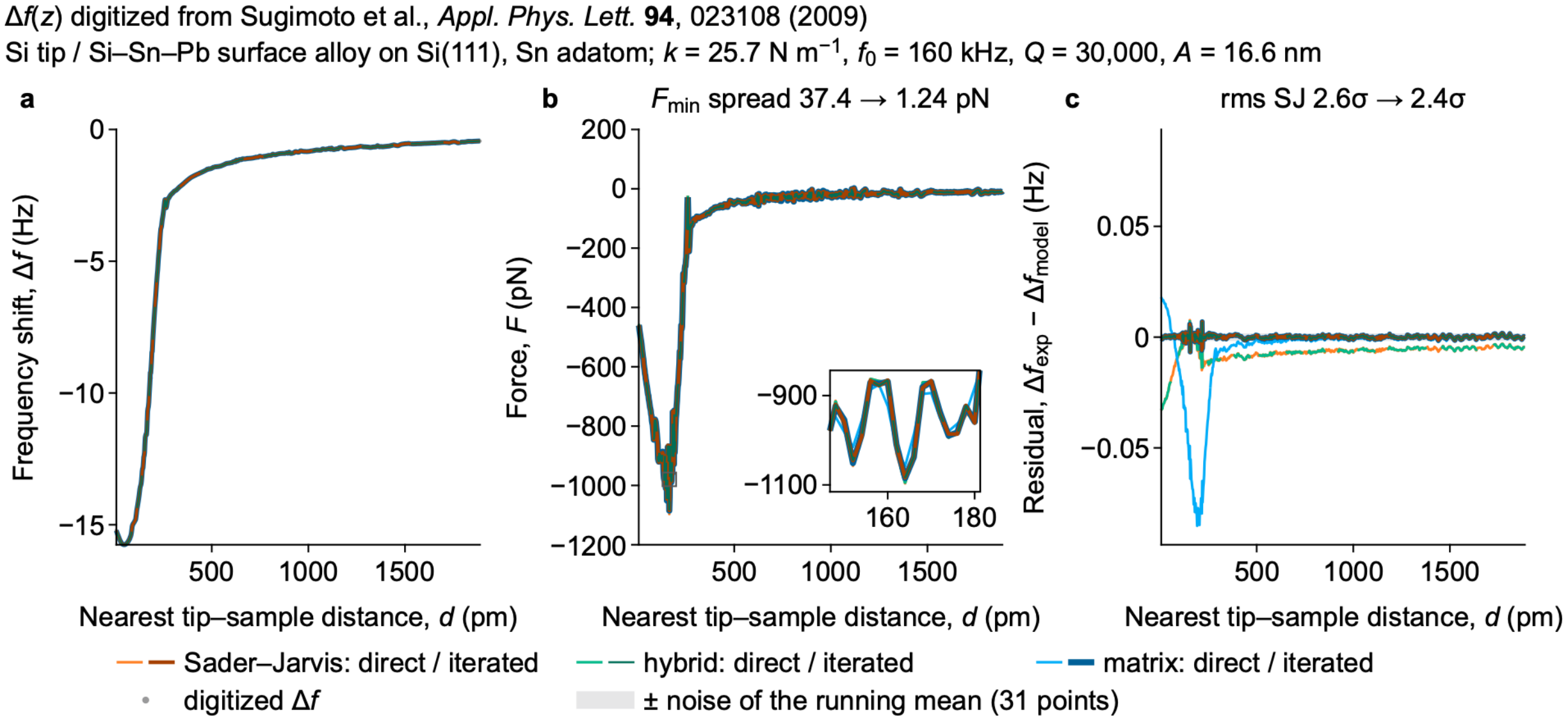

**Fig. R144 | Si tip / Si-Sn-Pb surface alloy on Si(111), Sn adatom.** Panels as in Fig. R5. Frequency-shift curve digitized from Fig. 2 of [R59]; $k = 25.7$ N m$^{-1}$, $f_0 = 160$ kHz, $Q = 30,000$, $A = 16.6$ nm. Spread of the three force minima 37.4 → 1.24 pN; Sader-Jarvis closure 2.57 → 2.45 $\sigma$.

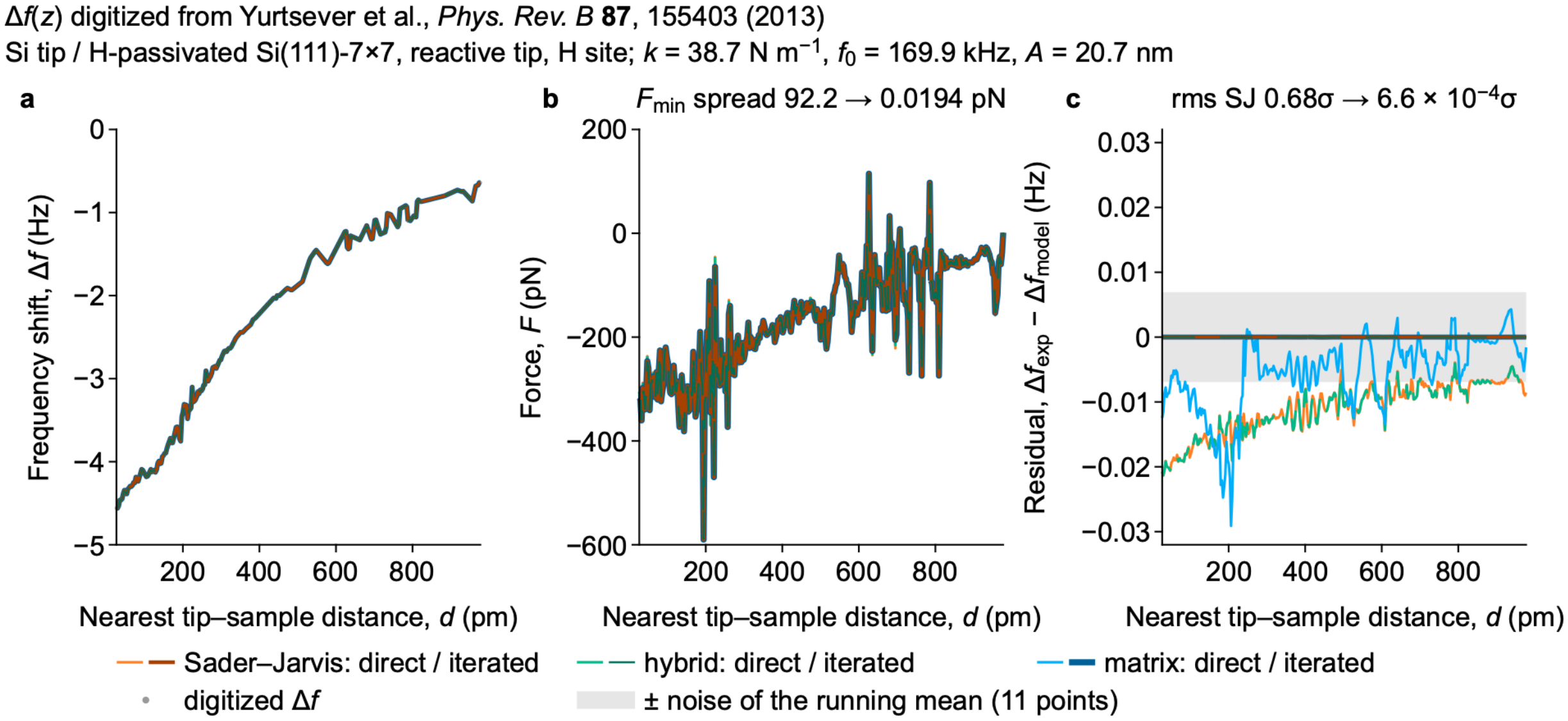

**Fig. R145 | Si tip / H-passivated Si(111)-7×7, reactive tip, H site.** Panels as in Fig. R5. Frequency-shift curve digitized from Fig. 3 of [R60]; $k = 38.7$ N m$^{-1}$, $f_0 = 169.9$ kHz, $A = 20.7$ nm. Spread of the three force minima 92.2 → 0.019 pN; Sader-Jarvis closure 0.68 → $6.6×10^{-4}$ $\sigma$.

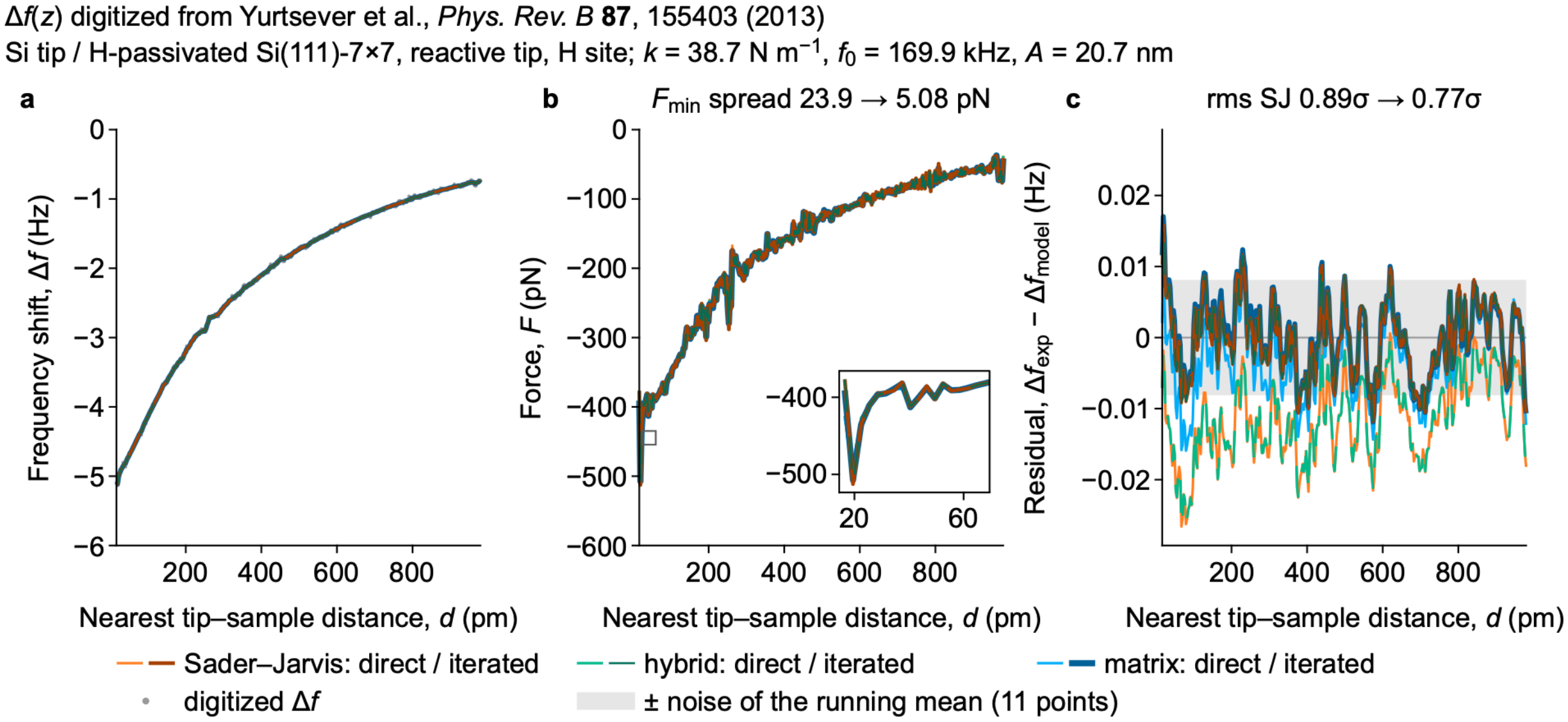

**Fig. R146 | Si tip / H-passivated Si(111)-7×7, reactive tip, H site.** Panels as in Fig. R5. Frequency-shift curve digitized from Fig. 3 of [R60]; $k = 38.7$ N m$^{-1}$, $f_0 = 169.9$ kHz, $A = 20.7$ nm. Spread of the three force minima 23.9 → 5.08 pN; Sader-Jarvis closure 0.89 → 0.77 $\sigma$.

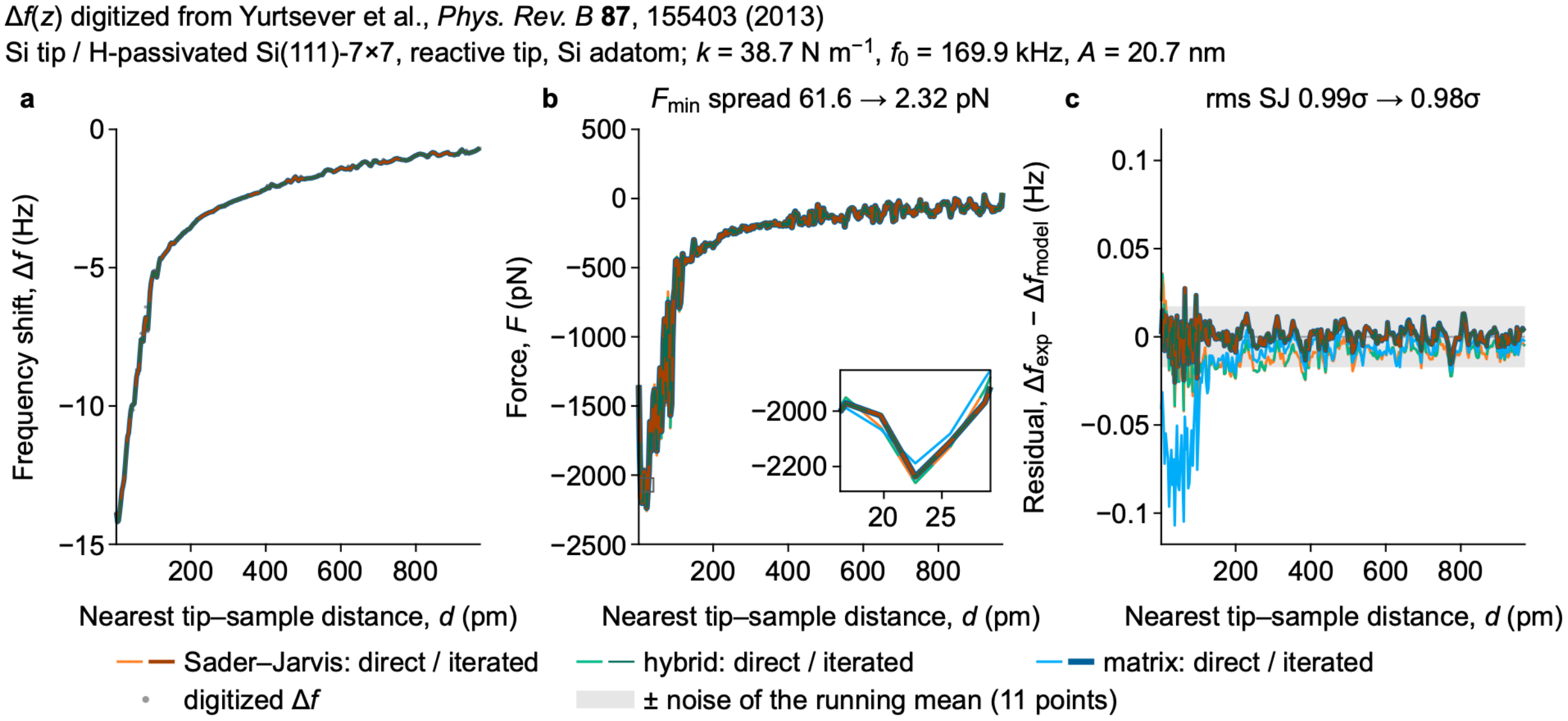

**Fig. R147 | Si tip / H-passivated Si(111)-7×7, reactive tip, Si adatom.** Panels as in Fig. R5. Frequency-shift curve digitized from Fig. 3 of [R60]; $k = 38.7$ N $m^{-1}$, $f_0 = 169.9$ kHz, $A = 20.7$ nm. Spread of the three force minima 61.6 → 2.32 pN; Sader-Jarvis closure 0.99 → 0.98 $\sigma$.

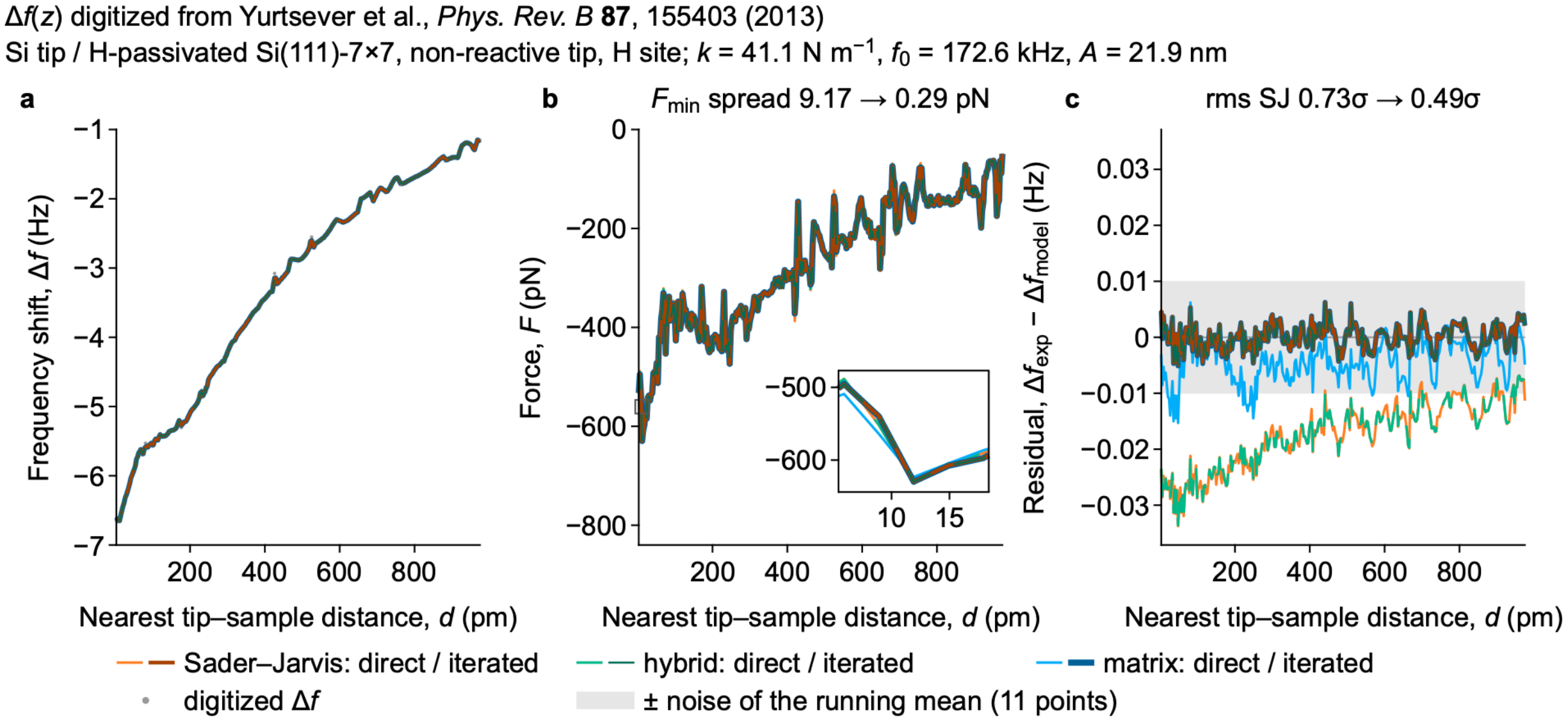

**Fig. R148 | Si tip / H-passivated Si(111)-7×7, non-reactive tip, H site.** Panels as in Fig. R5. Frequency-shift curve digitized from Fig. 3 of [R60]; $k = 41.1$ N $m^{-1}$, $f_0 = 172.6$ kHz, $A = 21.9$ nm. Spread of the three force minima 9.17 → 0.29 pN; Sader-Jarvis closure 0.73 → 0.49 $\sigma$.

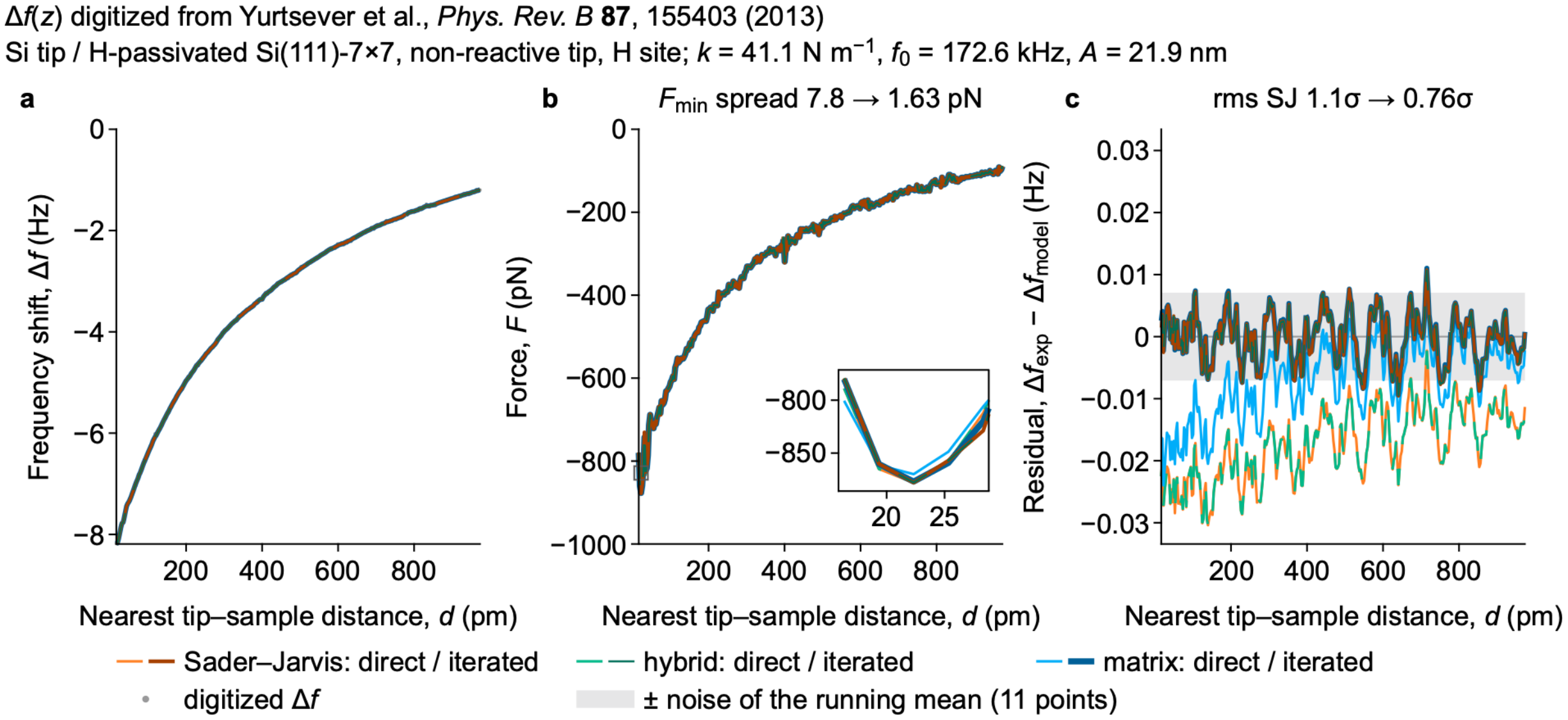

**Fig. R149 | Si tip / H-passivated Si(111)-7×7, non-reactive tip, H site.** Panels as in Fig. R5. Frequency-shift curve digitized from Fig. 3 of [R60]; $k = 41.1$ N m$^{-1}$, $f_0 = 172.6$ kHz, $A = 21.9$ nm. Spread of the three force minima 7.80 → 1.63 pN; Sader-Jarvis closure 1.08 → 0.76 $\sigma$.

## R3.9 Curves Not in the Statistics

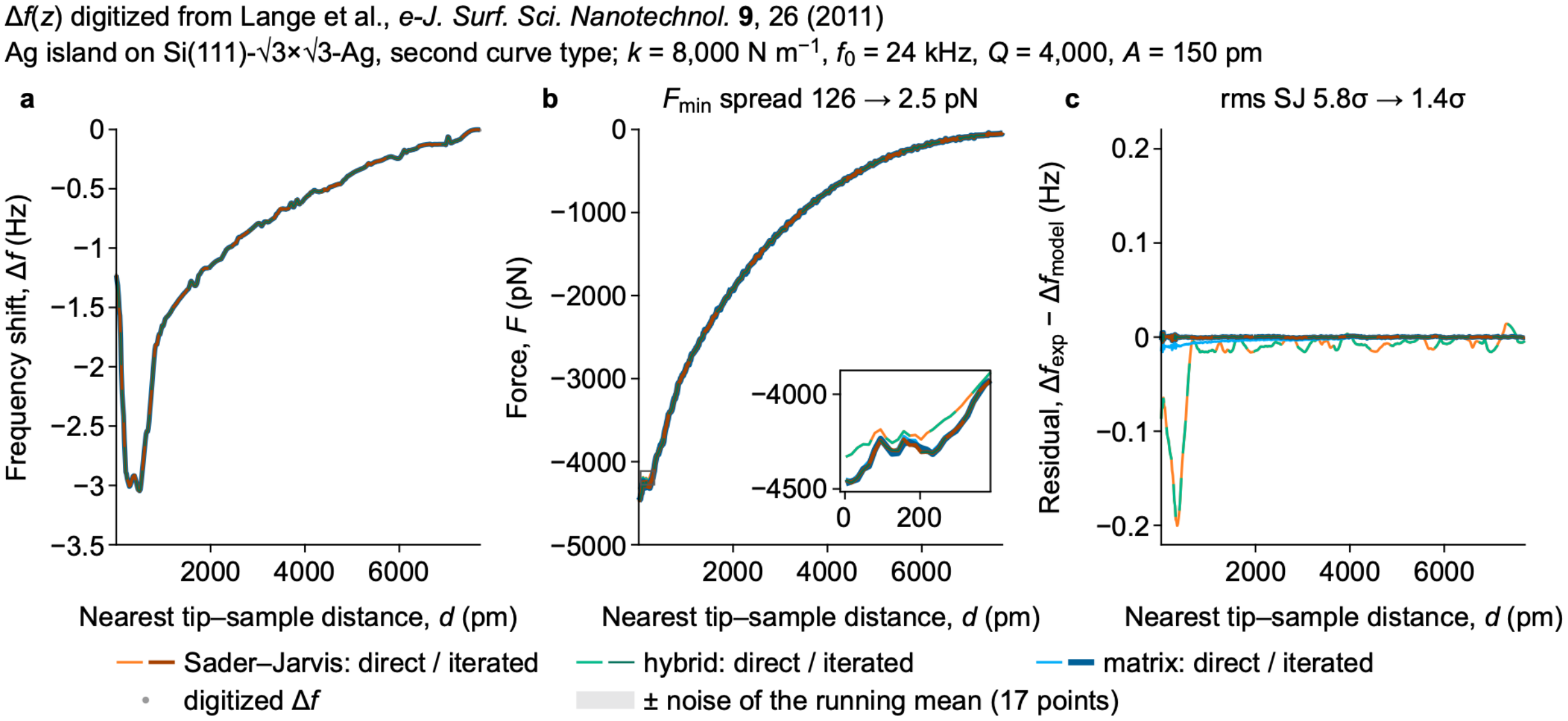

**Fig. R150 | Ag island on Si(111)-√3×√3-Ag, second curve type.** Panels as in Fig. R5. Frequency-shift curve digitized from Fig. 2 of [R21]; $k = 8{,}000$ N m$^{-1}$, $f_0 = 24$ kHz, $Q = 4{,}000$, $A = 150$ pm. Spread of the three force minima 126 → 2.50 pN; Sader-Jarvis closure 5.81 → 1.38 $\sigma$. Not counted in the statistics: gap in the digitized trace.

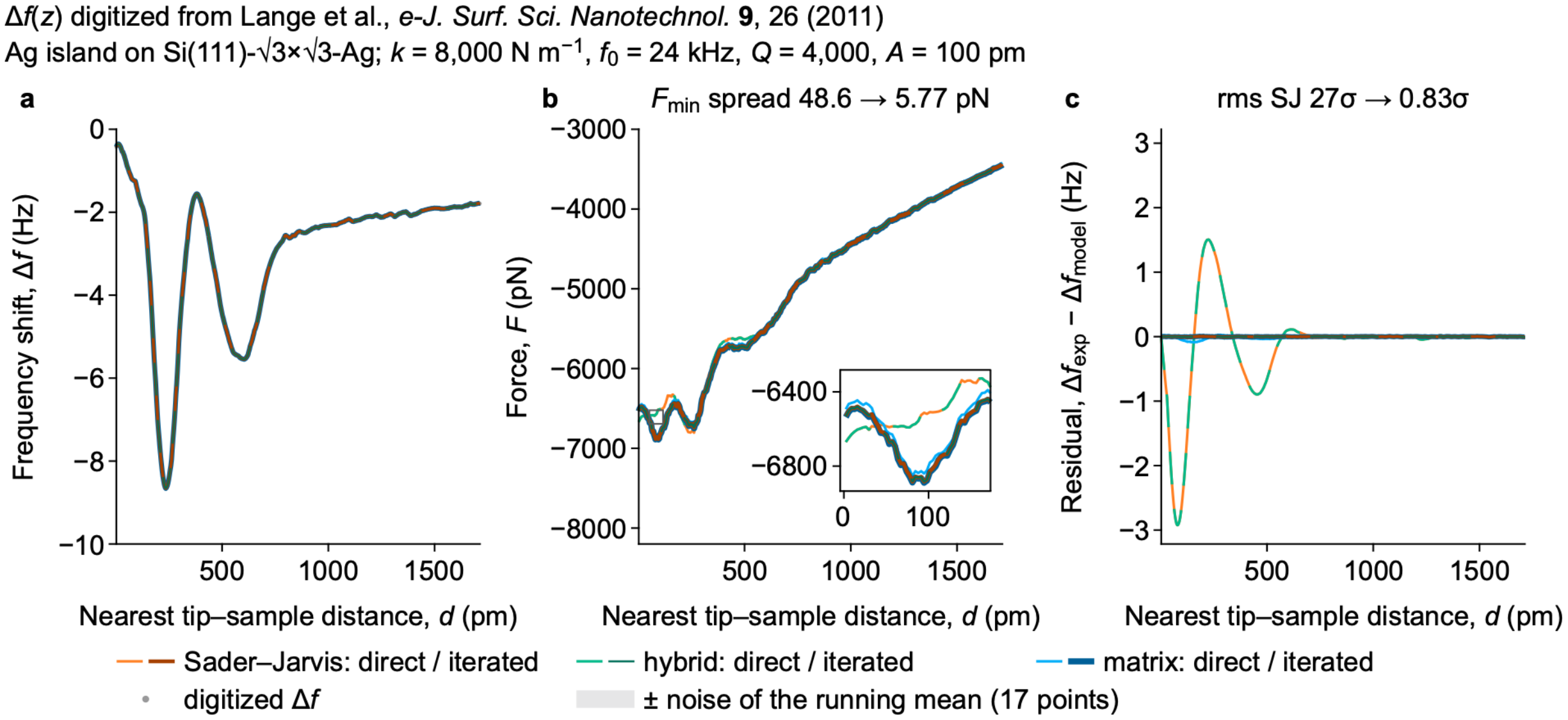

**Fig. R151 | Ag island on Si(111)-$\sqrt{3}\times\sqrt{3}$-Ag.** Panels as in Fig. R5. Frequency-shift curve digitized from Fig. 4 of [R21]; $k = 8{,}000$ N m$^{-1}$, $f_0 = 24$ kHz, $Q = 4{,}000$, $A = 100$ pm. Spread of the three force minima 48.6 → 5.77 pN; Sader-Jarvis closure 27.2 → 0.83 $\sigma$. Not counted in the statistics: the frequency shift has not decayed at the end of the curve.

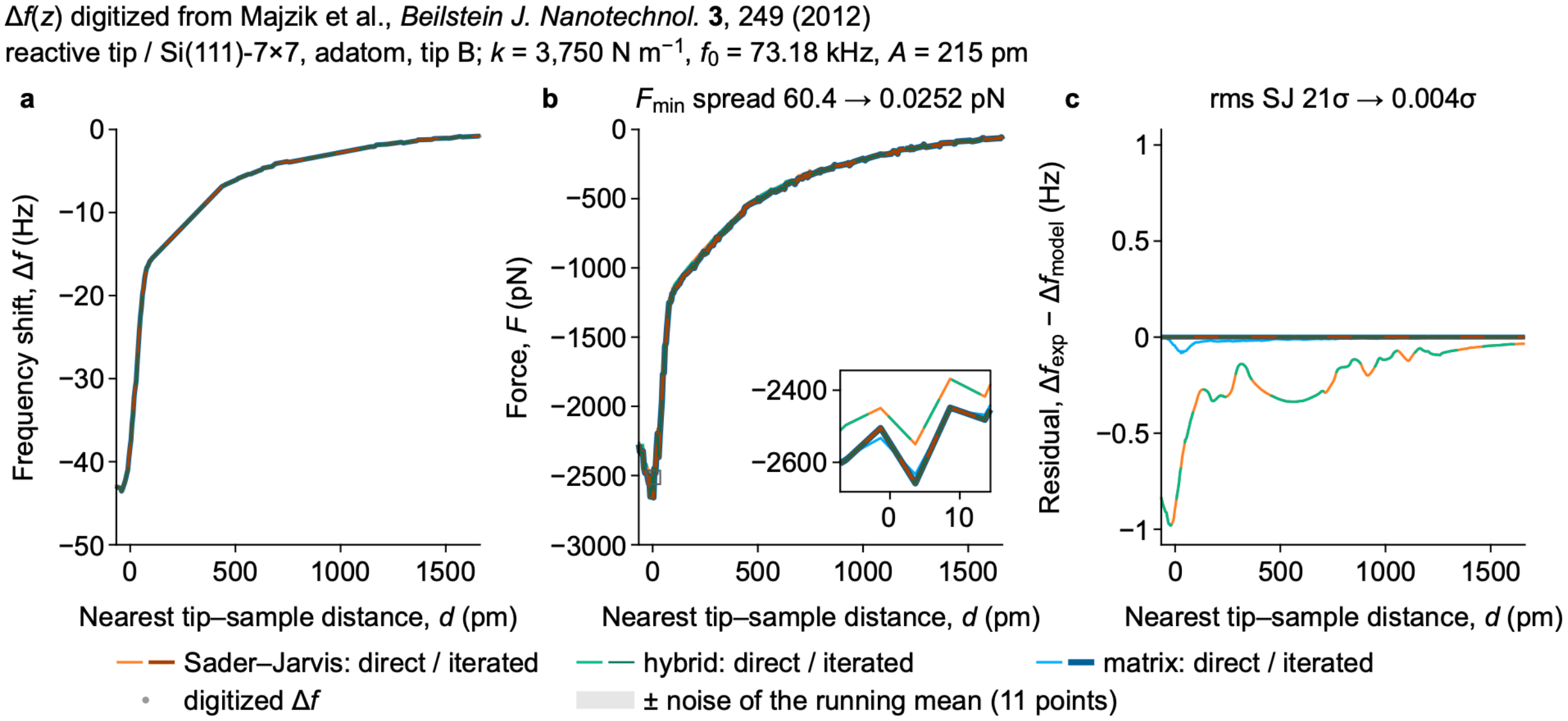

**Fig. R152 | Reactive tip / Si(111)-7×7, adatom, tip B.** Panels as in Fig. R5. Frequency-shift curve digitized from Fig. 10 of [R15]; $k = 3{,}750$ N m$^{-1}$, $f_0 = 73.18$ kHz, $A = 215$ pm. Spread of the three force minima 60.4 → 0.025 pN; Sader-Jarvis closure 21.0 → 0.004 $\sigma$. Not counted in the statistics: gap in the digitized trace.

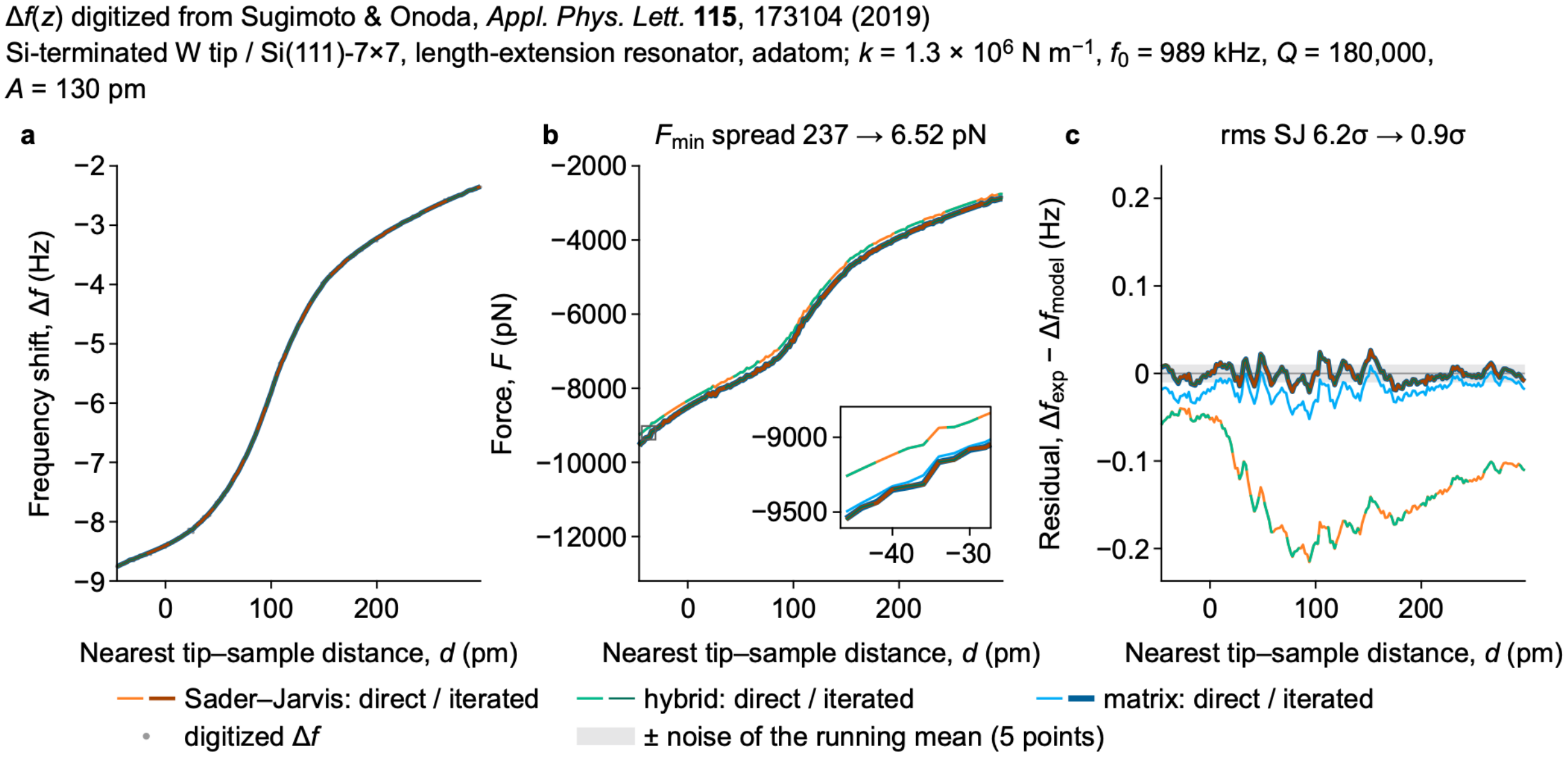

**Fig. R153 | Si-terminated W tip / Si(111)-7×7, length-extension resonator, adatom.** Panels as in Fig. R5. Frequency-shift curve digitized from Fig. 4 of [R27]; $k = 1.3 \times 10^6$ N m$^{-1}$, $f_0 = 989$ kHz, $Q = 180{,}000$, $A = 130$ pm. Spread of the three force minima 237 → 6.52 pN; Sader-Jarvis closure 6.19 → 0.9 $\sigma$. Not counted in the statistics: the frequency shift has not decayed at the end of the curve.

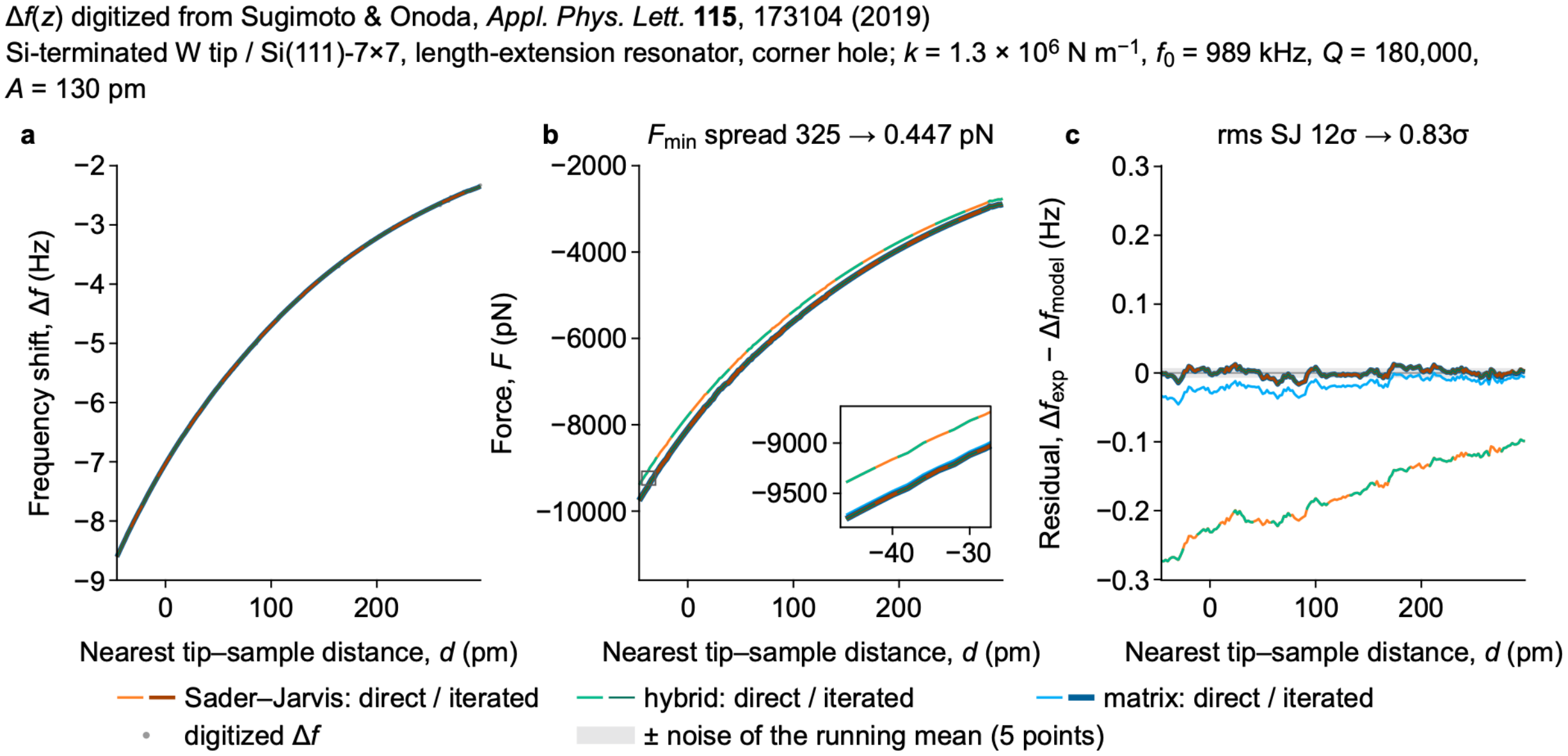

**Fig. R154 | Si-terminated W tip / Si(111)-7×7, length-extension resonator, corner hole.** Panels as in Fig. R5. Frequency-shift curve digitized from Fig. 4 of [R27]; $k = 1.3 \times 10^6$ N m$^{-1}$, $f_0 = 989$ kHz, $Q = 180{,}000$, $A = 130$ pm. Spread of the three force minima 325 → 0.45 pN; Sader-Jarvis closure 11.8 → 0.83 $\sigma$. Not counted in the statistics: the frequency shift has not decayed at the end of the curve.

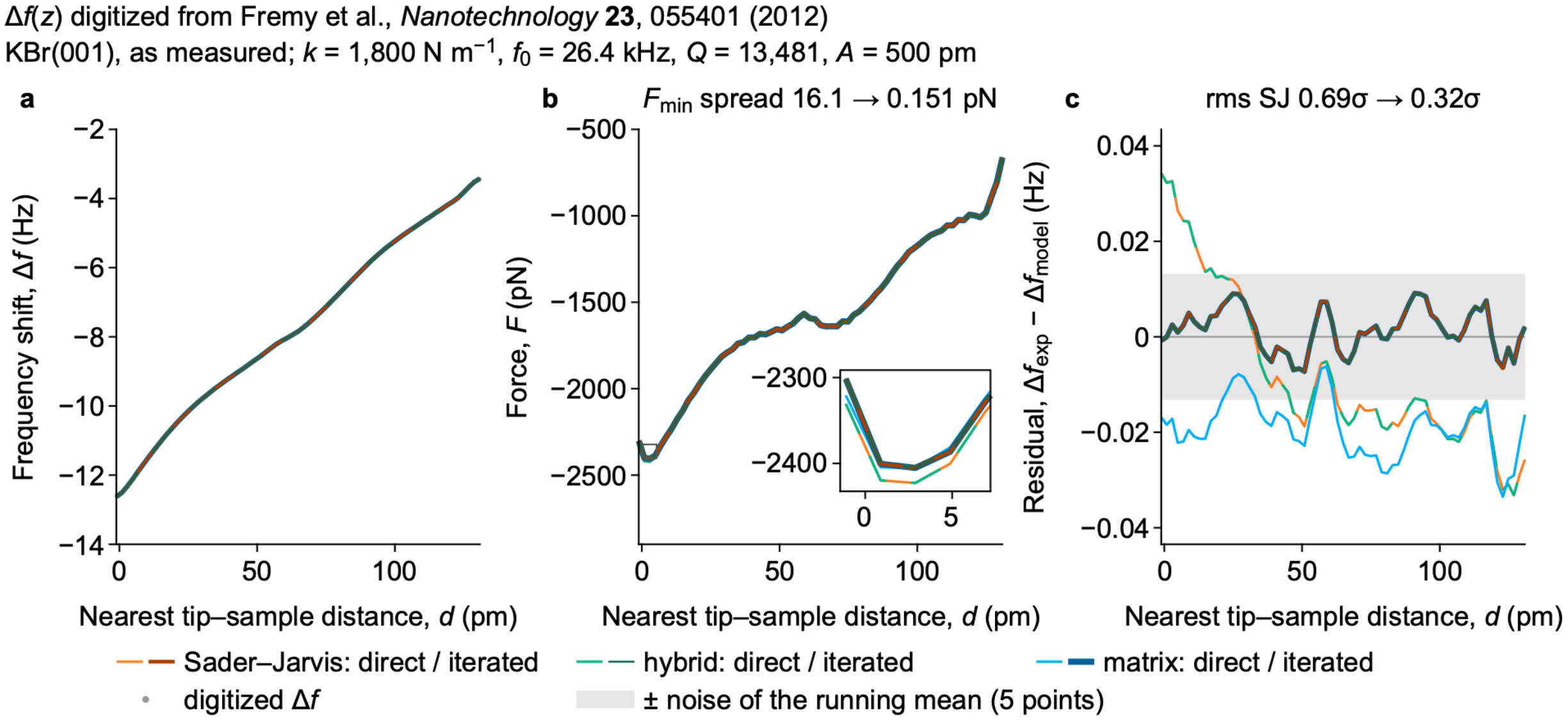

**Fig. R155 | KBr(001), as measured.** Panels as in Fig. R5. Frequency-shift curve digitized from Fig. 6 of [R30]; $k$ = 1,800 N m$^{-1}$, $f_0$ = 26.4 kHz, $Q$ = 13,481, $A$ = 500 pm. Spread of the three force minima 16.1 → 0.15 pN; Sader-Jarvis closure 0.69 → 0.32 $\sigma$. Not counted in the statistics: the frequency shift has not decayed at the end of the curve.

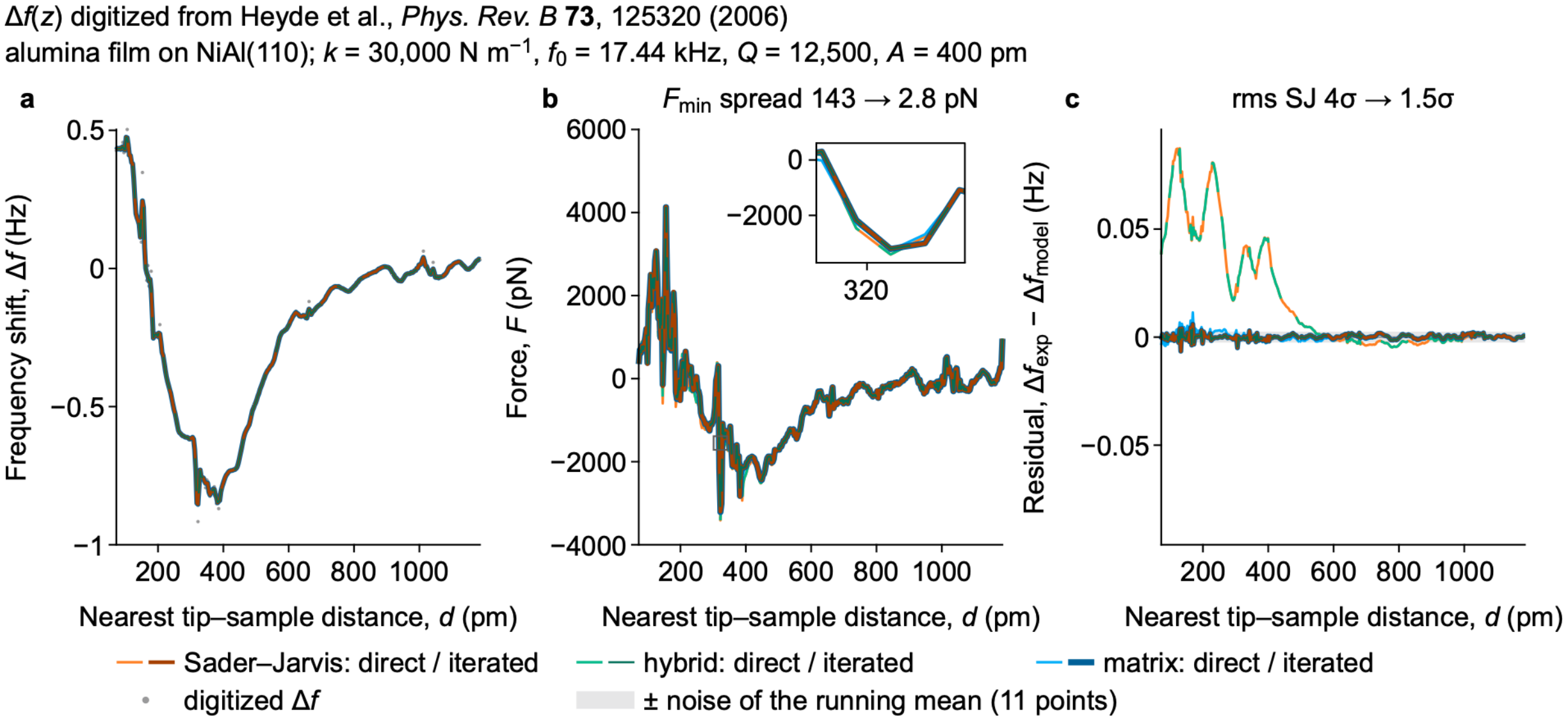

**Fig. R156 | Alumina film on NiAl(110).** Panels as in Fig. R5. Frequency-shift curve digitized from Fig. 3 of [R19]; $k$ = 30,000 N m$^{-1}$, $f_0$ = 17.44 kHz, $Q$ = 12,500, $A$ = 400 pm. Spread of the three force minima 143 → 2.80 pN; Sader-Jarvis closure 3.99 → 1.55 $\sigma$. Not counted in the statistics: the frequency shift has not decayed at the end of the curve.

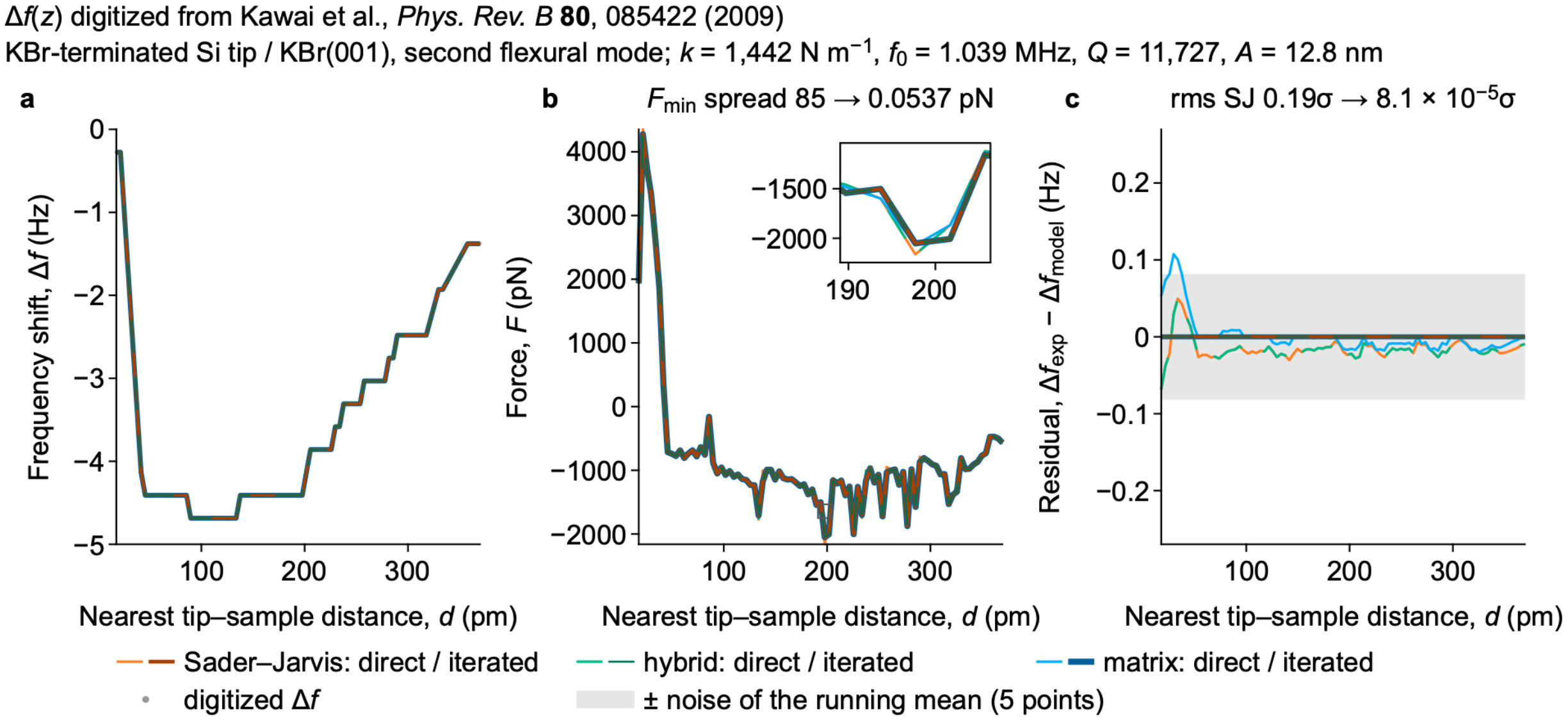

**Fig. R157 | KBr-terminated Si tip / KBr(001), second flexural mode.** Panels as in Fig. R5. Frequency-shift curve digitized from Fig. 2 of [R31]; $k$ = 1,442 N m$^{-1}$, $f_0$ = 1.039 MHz, $Q$ = 11,727, $A$ = 12.8 nm. Spread of the three force minima 85.0 → 0.054 pN; Sader-Jarvis closure 0.19 → $8.1 \times 10^{-5}$ $\sigma$. Not counted in the statistics: gap in the digitized trace.

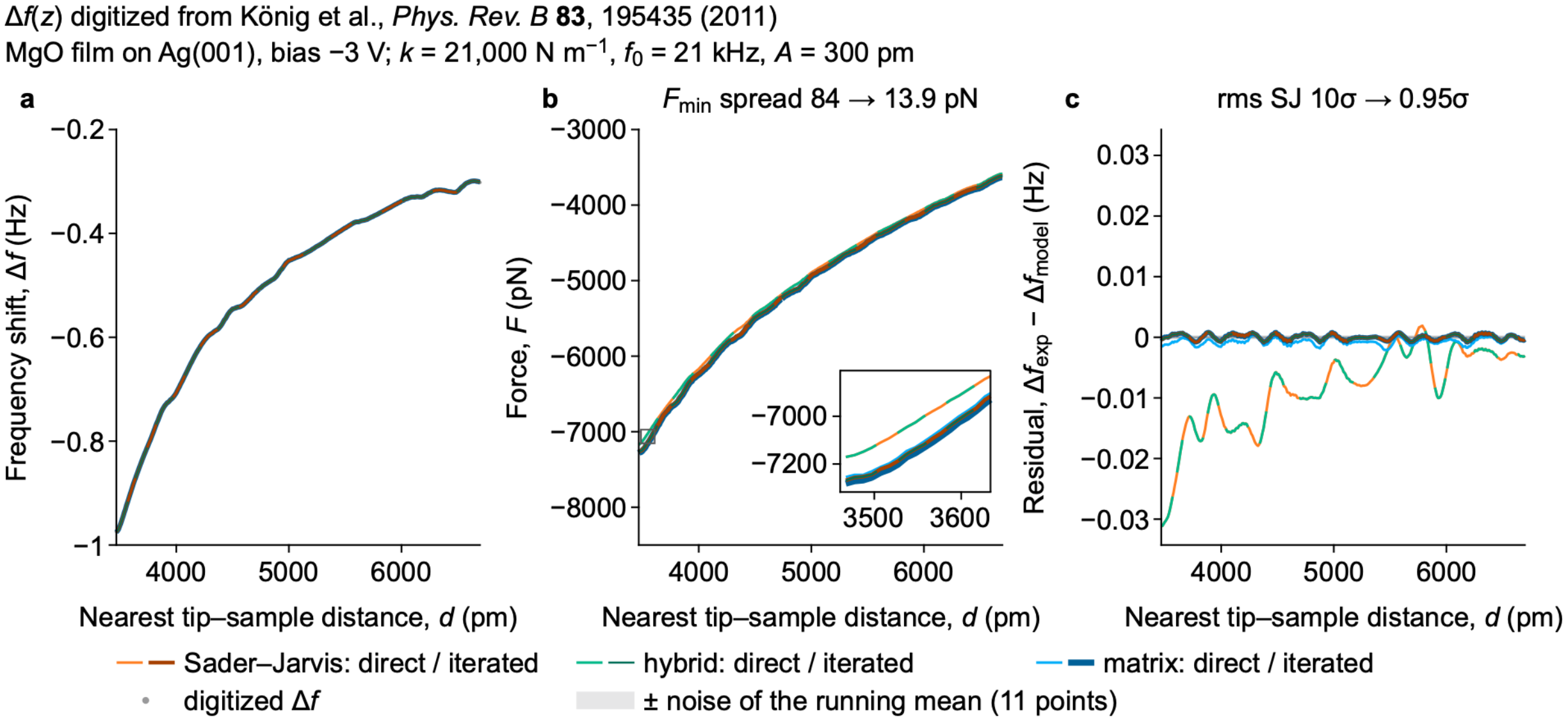

**Fig. R158 | MgO film on Ag(001), bias −3 V.** Panels as in Fig. R5. Frequency-shift curve digitized from Fig. 4 of [R33]; $k$ = 21,000 N m$^{-1}$, $f_0$ = 21 kHz, $A$ = 300 pm. Spread of the three force minima 84.0 → 13.9 pN; Sader-Jarvis closure 9.99 → 0.95 $\sigma$. Not counted in the statistics: the frequency shift has not decayed at the end of the curve.

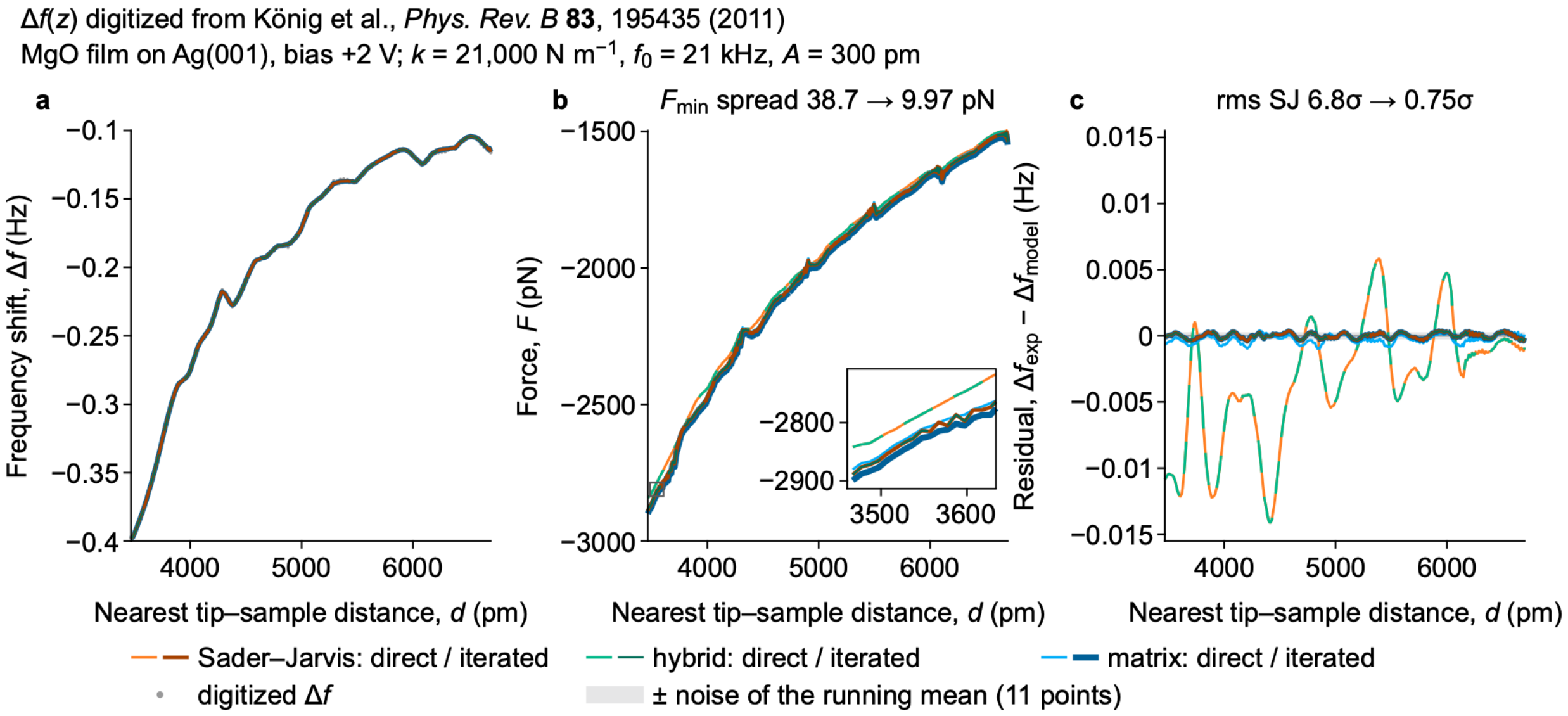

**Fig. R159 | MgO film on Ag(001), bias +2 V.** Panels as in Fig. R5. Frequency-shift curve digitized from Fig. 4 of [R33]; $k$ = 21,000 N $m^{-1}$, $f_0$ = 21 kHz, $A$ = 300 pm. Spread of the three force minima 38.7 → 9.97 pN; Sader-Jarvis closure 6.78 → 0.75 $\sigma$. Not counted in the statistics: the frequency shift has not decayed at the end of the curve.

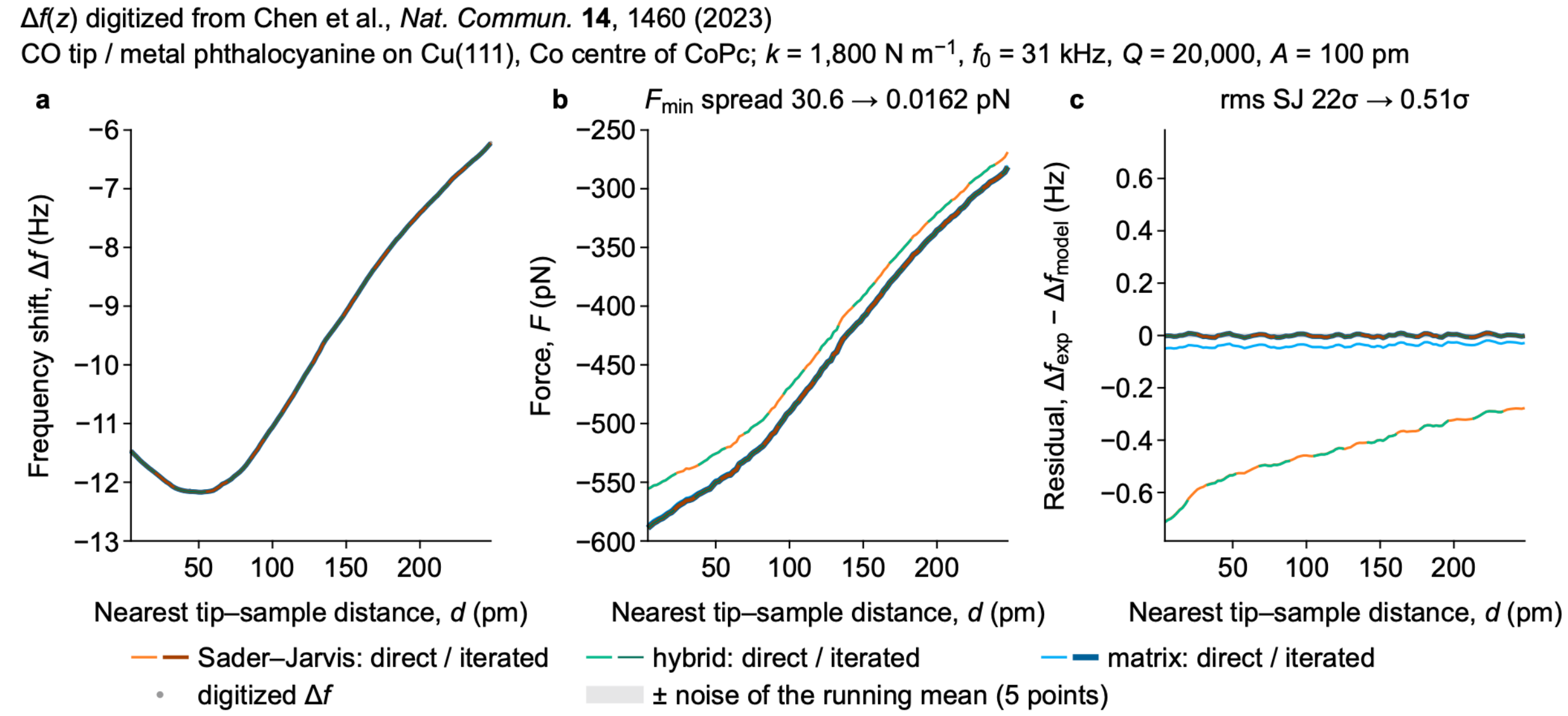

**Fig. R160 | CO tip / metal phthalocyanine on Cu(111), Co centre of CoPc.** Panels as in Fig. R5. Frequency-shift curve digitized from Fig. 3a of [R61]; $k$ = 1,800 N $m^{-1}$, $f_0$ = 31 kHz, $Q$ = 20,000, $A$ = 100 pm. Spread of the three force minima 30.6 → 0.016 pN; Sader-Jarvis closure 21.7 → 0.51 $\sigma$. Not counted in the statistics: the frequency shift has not decayed at the end of the curve.

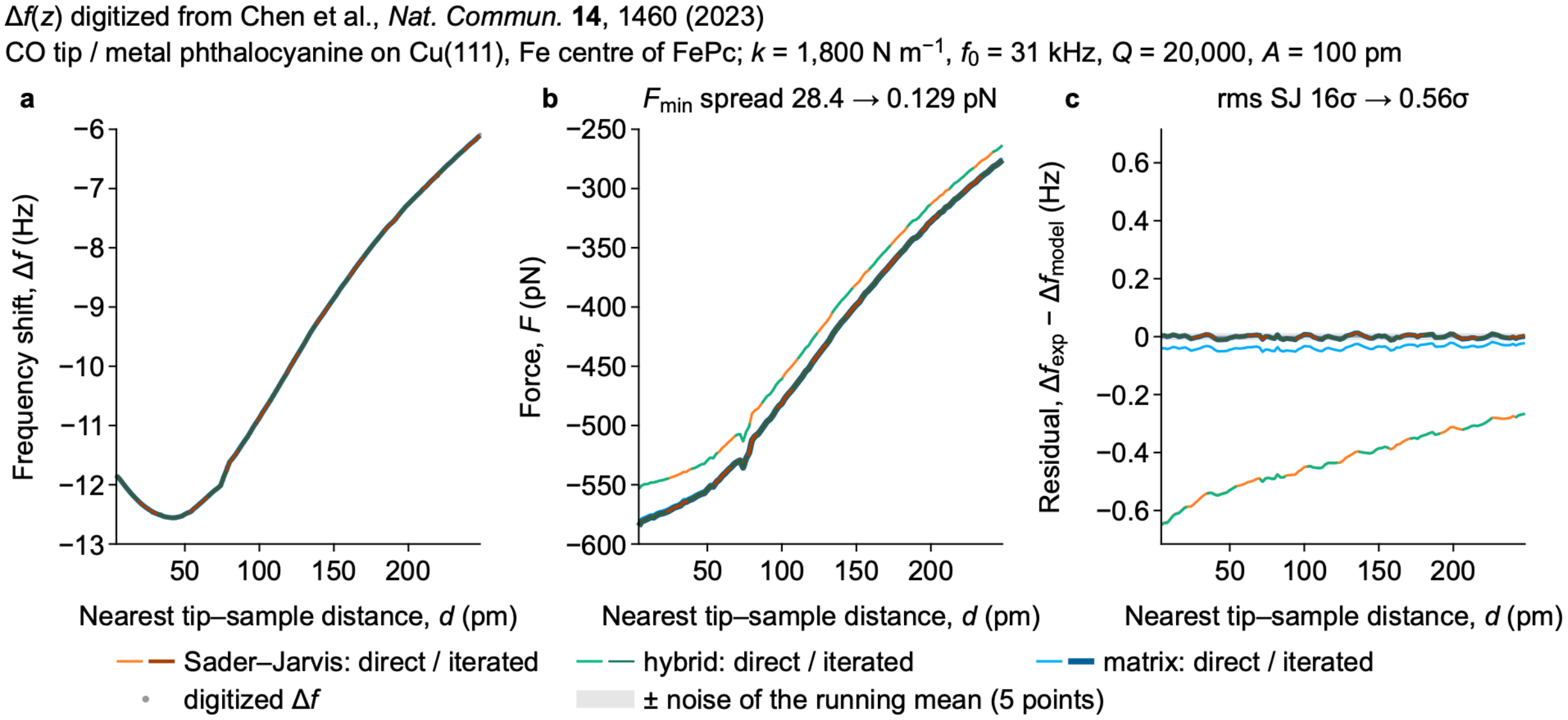

**Fig. R161 | CO tip / metal phthalocyanine on Cu(111), Fe centre of FePc.** Panels as in Fig. R5. Frequency-shift curve digitized from Fig. 3a of [R61]; $k$ = 1,800 N $m^{-1}$, $f_0$ = 31 kHz, $Q$ = 20,000, $A$ = 100 pm. Spread of the three force minima 28.4 → 0.13 pN; Sader-Jarvis closure 16.0 → 0.56 $\sigma$. Not counted in the statistics: the frequency shift has not decayed at the end of the curve.

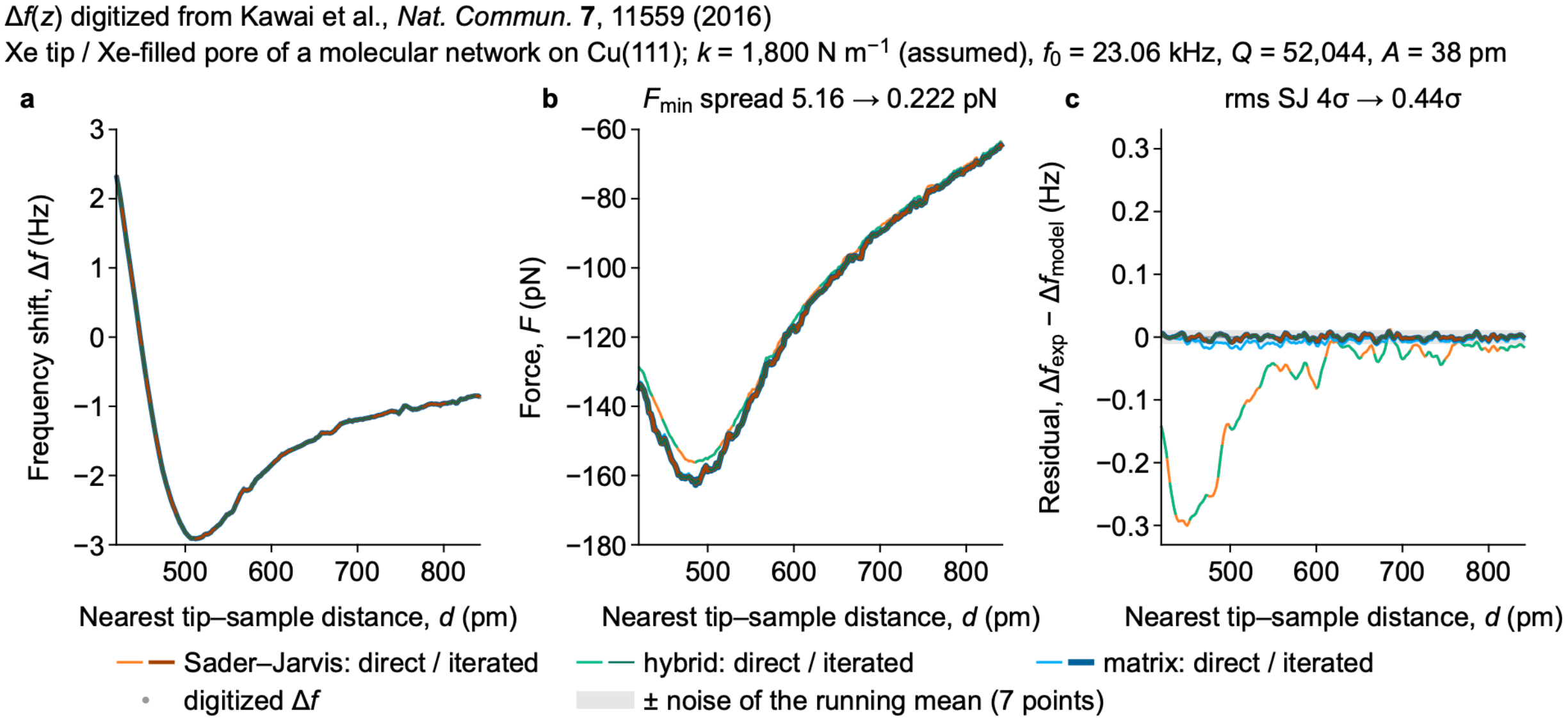

**Fig. R162 | Xe tip / Xe-filled pore of a molecular network on Cu(111).** Panels as in Fig. R5. Frequency-shift curve digitized from Fig. 3b of [R6]; $k$ = 1,800 N $m^{-1}$ (assumed), $f_0$ = 23.06 kHz, $Q$ = 52,044, $A$ = 38 pm. Spread of the three force minima 5.16 → 0.22 pN; Sader-Jarvis closure 4.01 → 0.44 $\sigma$. Not counted in the statistics: the frequency shift has not decayed at the end of the curve.

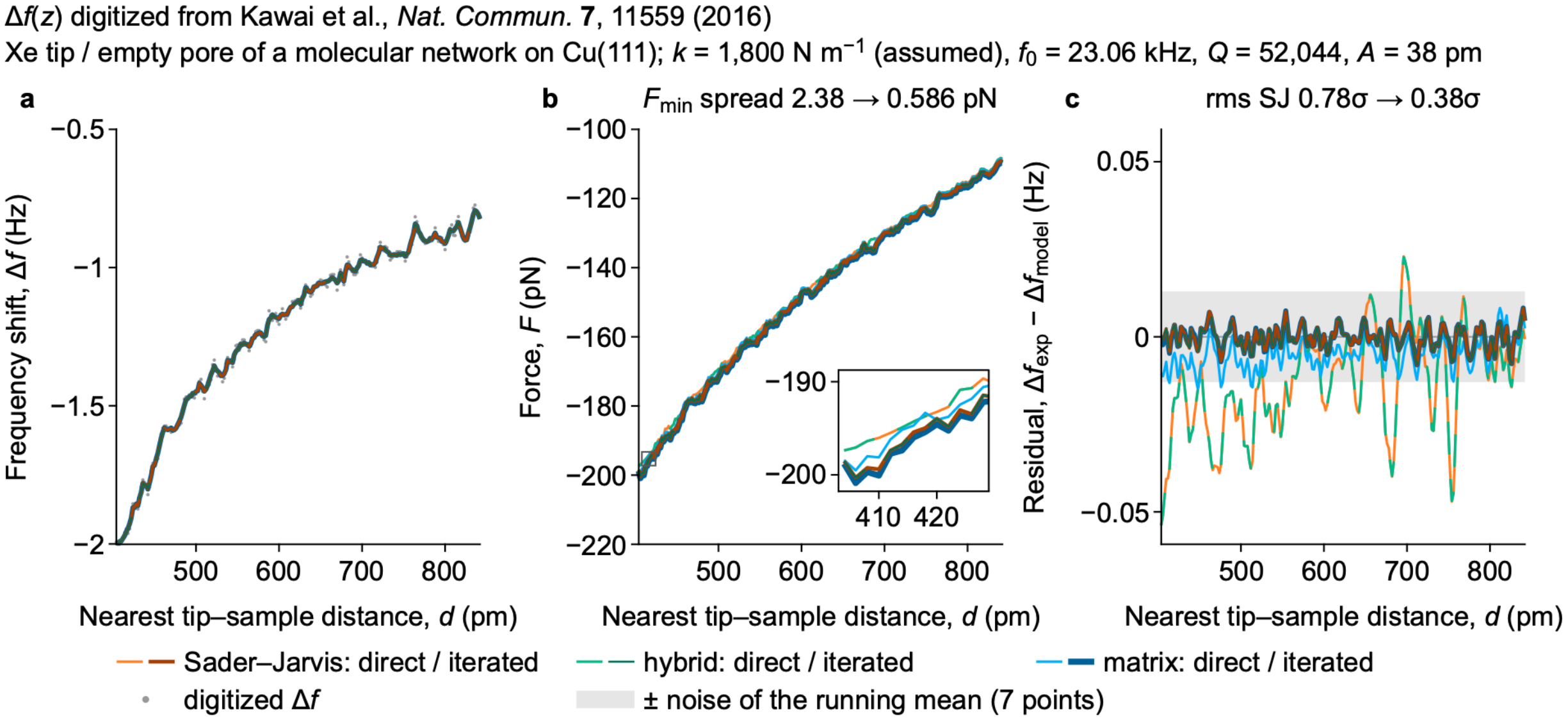

**Fig. R163 | Xe tip / empty pore of a molecular network on Cu(111).** Panels as in Fig. R5. Frequency-shift curve digitized from Fig. 3b of [R6]; $k = 1{,}800$ N m$^{-1}$ (assumed), $f_0 = 23.06$ kHz, $Q = 52{,}044$, $A = 38$ pm. Spread of the three force minima 2.38 → 0.59 pN; Sader-Jarvis closure 0.78 → 0.38 $\sigma$. Not counted in the statistics: the frequency shift has not decayed at the end of the curve.

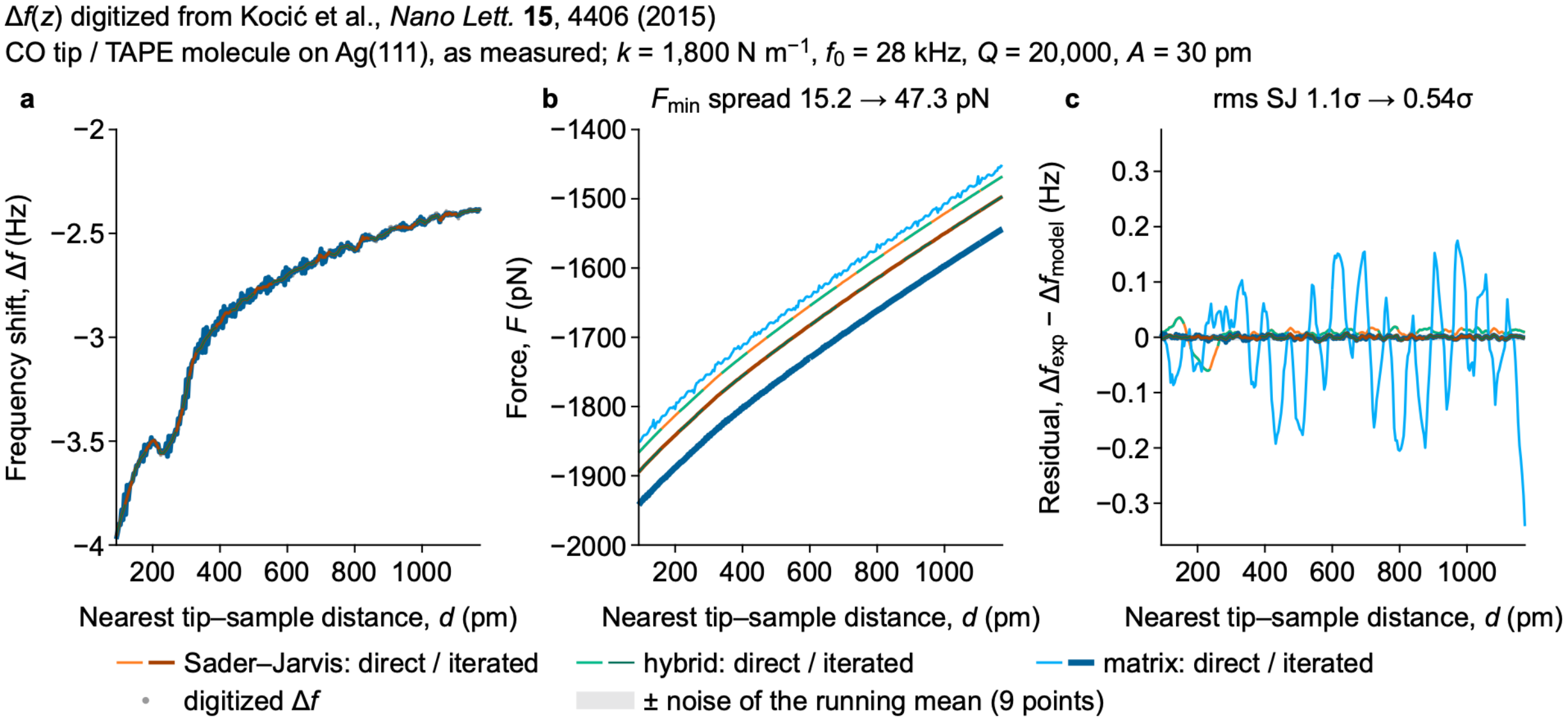

**Fig. R164 | CO tip / TAPE molecule on Ag(111), as measured.** Panels as in Fig. R5. Frequency-shift curve digitized from Fig. 2b of [R36]; $k = 1{,}800$ N m$^{-1}$, $f_0 = 28$ kHz, $Q = 20{,}000$, $A = 30$ pm. Spread of the three force minima 15.2 → 47.3 pN; Sader-Jarvis closure 1.10 → 0.54 $\sigma$. Not counted in the statistics: the frequency shift has not decayed at the end of the curve.

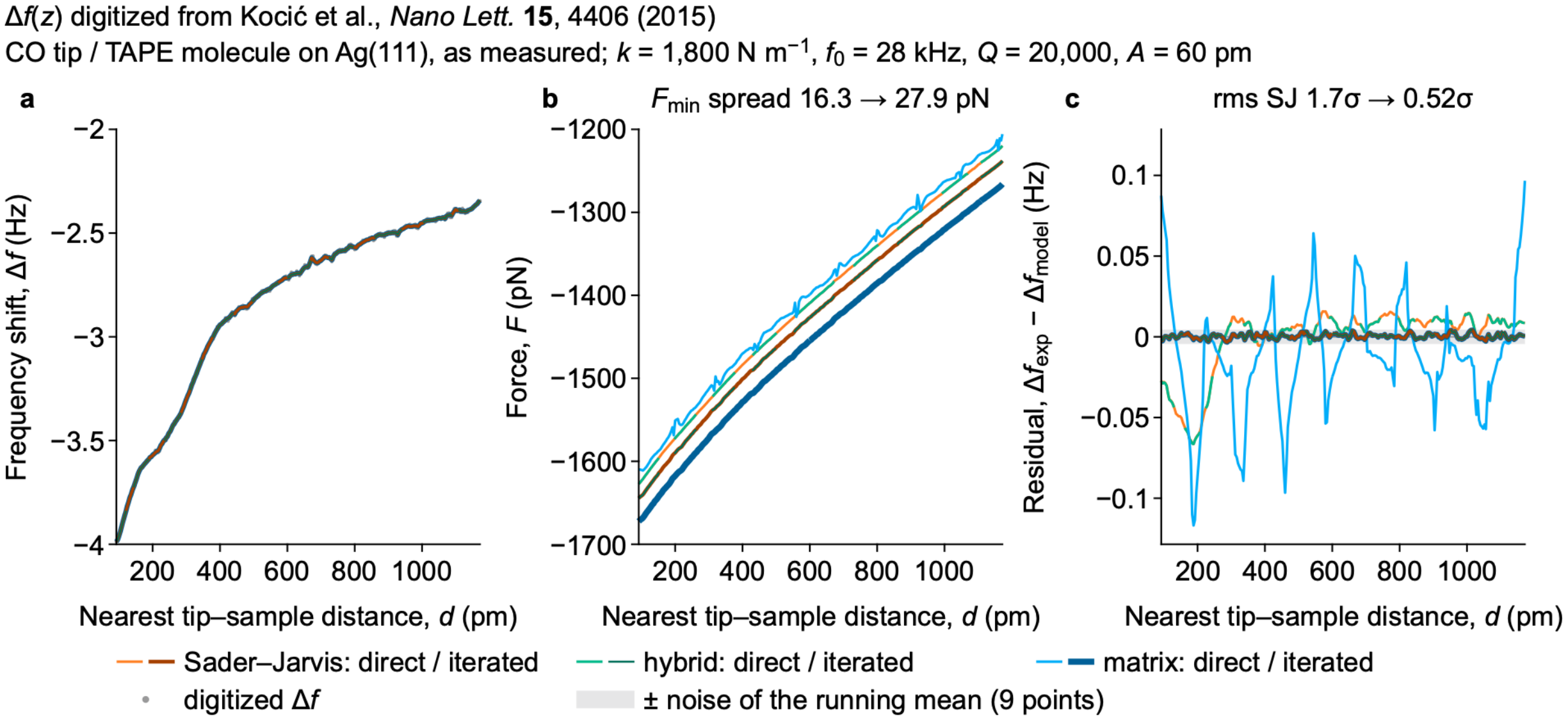

**Fig. R165 | CO tip / TAPE molecule on Ag(111), as measured.** Panels as in Fig. R5. Frequency-shift curve digitized from Fig. 2b of [R36]; $k$ = 1,800 N m$^{-1}$, $f_0$ = 28 kHz, $Q$ = 20,000, $A$ = 60 pm. Spread of the three force minima 16.3 → 27.9 pN; Sader-Jarvis closure 1.65 → 0.52 $\sigma$. Not counted in the statistics: the frequency shift has not decayed at the end of the curve.

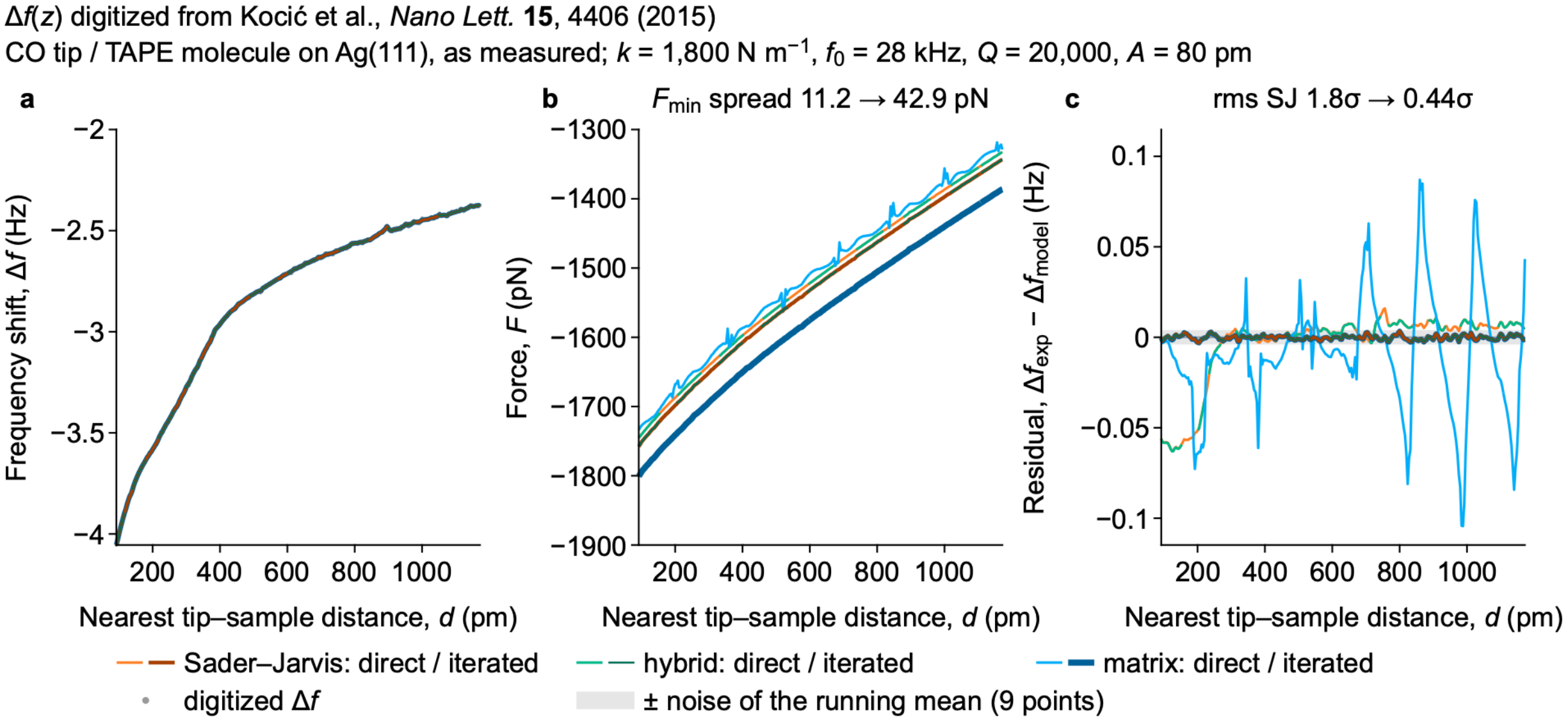

**Fig. R166 | CO tip / TAPE molecule on Ag(111), as measured.** Panels as in Fig. R5. Frequency-shift curve digitized from Fig. 2b of [R36]; $k$ = 1,800 N m$^{-1}$, $f_0$ = 28 kHz, $Q$ = 20,000, $A$ = 80 pm. Spread of the three force minima 11.2 → 42.9 pN; Sader-Jarvis closure 1.80 → 0.44 $\sigma$. Not counted in the statistics: the frequency shift has not decayed at the end of the curve.

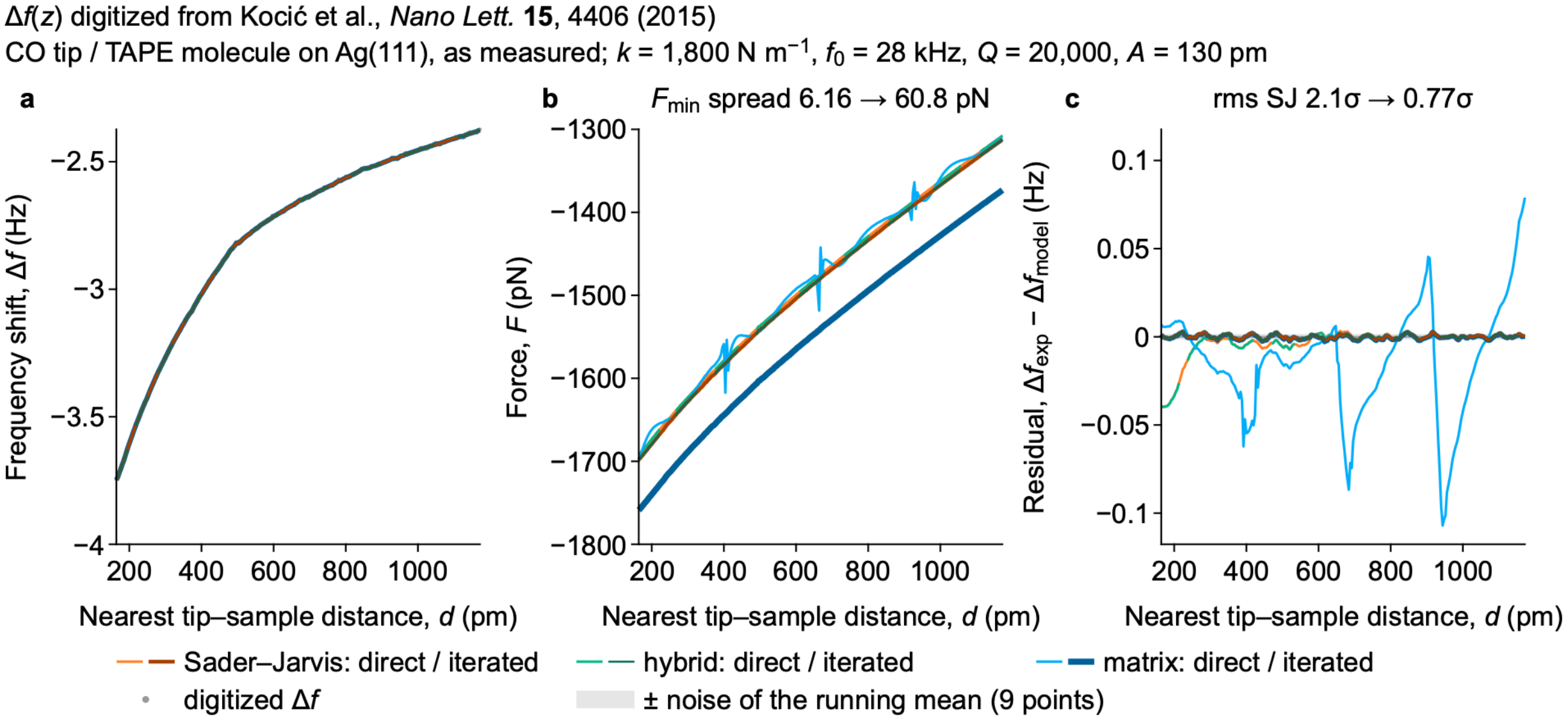

**Fig. R167 | CO tip / TAPE molecule on Ag(111), as measured.** Panels as in Fig. R5. Frequency-shift curve digitized from Fig. 2b of [R36]; $k = 1,800$ N m$^{-1}$, $f_0 = 28$ kHz, $Q = 20,000$, $A = 130$ pm. Spread of the three force minima 6.16 → 60.8 pN; Sader-Jarvis closure 2.06 → 0.77 $\sigma$. Not counted in the statistics: the frequency shift has not decayed at the end of the curve.

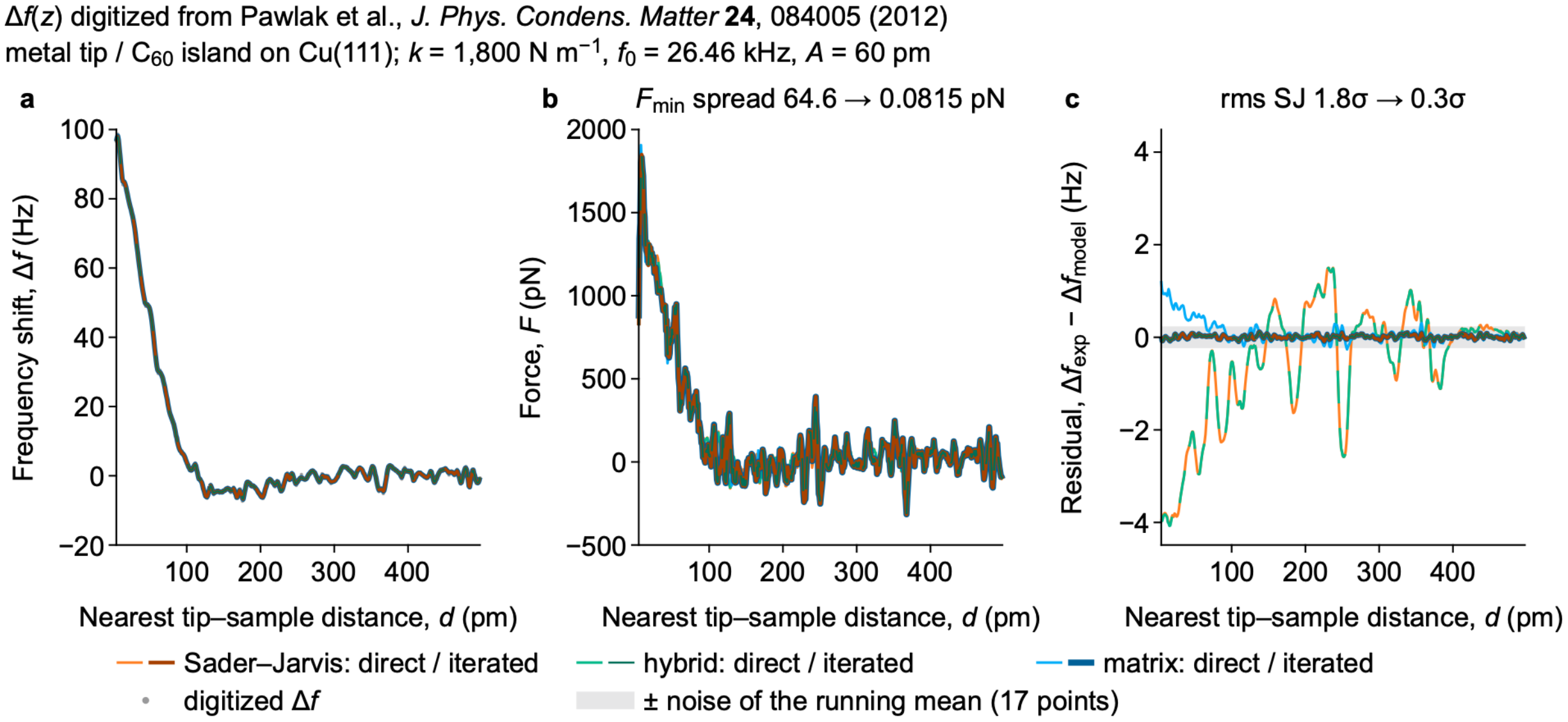

**Fig. R168 | Metal tip / $C_{60}$ island on Cu(111).** Panels as in Fig. R5. Frequency-shift curve digitized from Fig. 8 of [R62]; $k = 1,800$ N m$^{-1}$, $f_0 = 26.46$ kHz, $A = 60$ pm. Spread of the three force minima 64.6 → 0.081 pN; Sader-Jarvis closure 1.81 → 0.3 $\sigma$. Not counted in the statistics: the frequency shift has not decayed at the end of the curve.

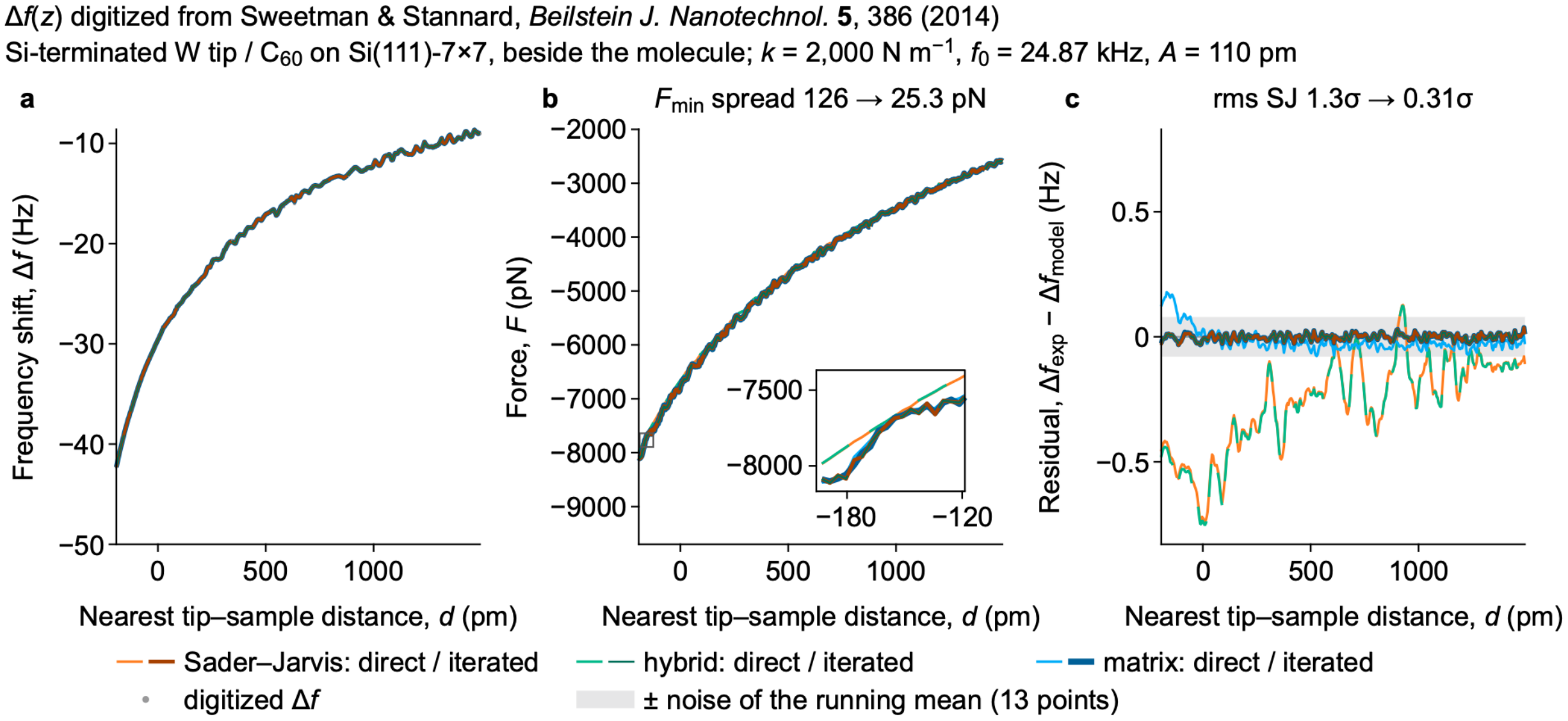

**Fig. R169 | Si-terminated W tip / $C_{60}$ on Si(111)-7×7, beside the molecule.** Panels as in Fig. R5. Frequency-shift curve digitized from Fig. 3 of [R28]; $k$ = 2,000 N $m^{-1}$, $f_0$ = 24.87 kHz, $A$ = 110 pm. Spread of the three force minima 126 → 25.3 pN; Sader-Jarvis closure 1.29 → 0.31 $\sigma$. Not counted in the statistics: the frequency shift has not decayed at the end of the curve.

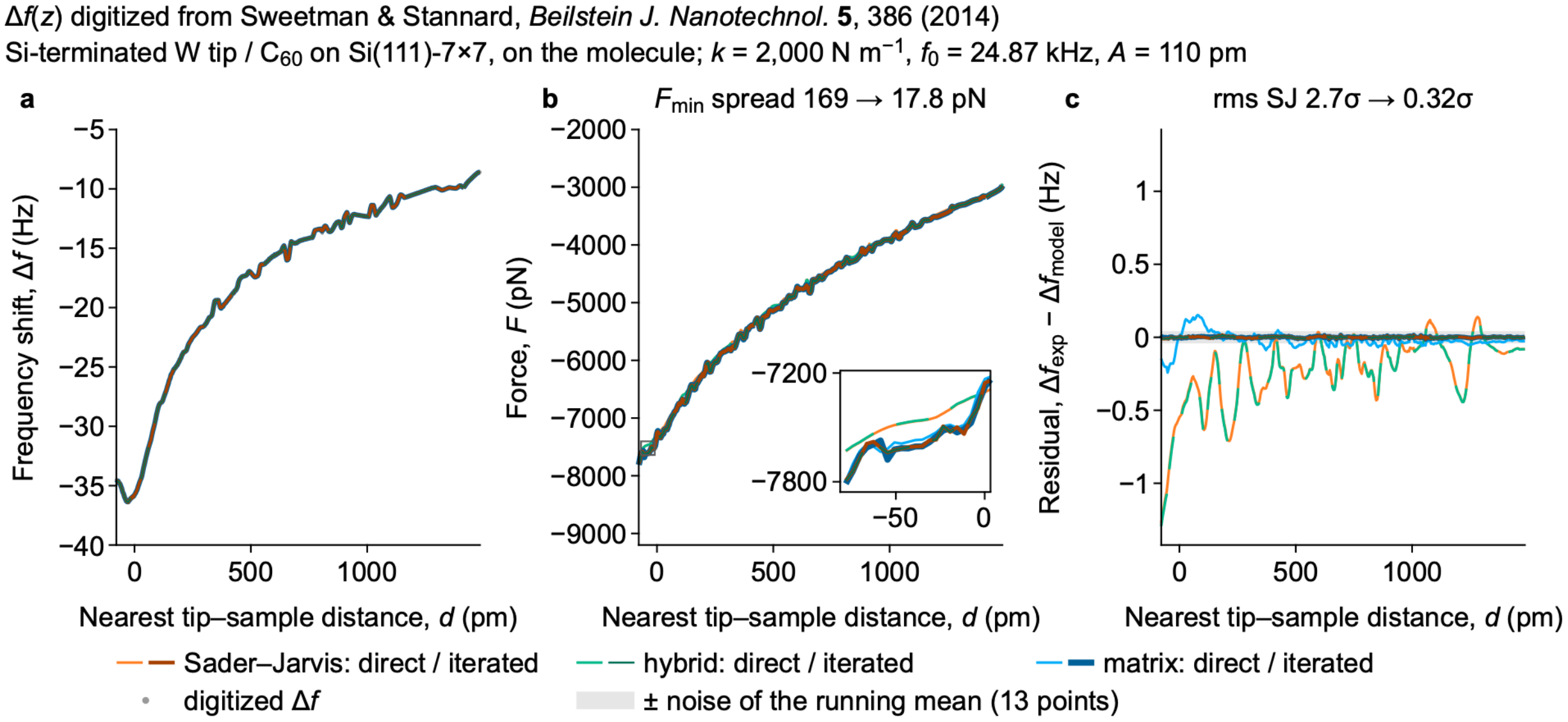

**Fig. R170 | Si-terminated W tip / $C_{60}$ on Si(111)-7×7, on the molecule.** Panels as in Fig. R5. Frequency-shift curve digitized from Fig. 3 of [R28]; $k$ = 2,000 N $m^{-1}$, $f_0$ = 24.87 kHz, $A$ = 110 pm. Spread of the three force minima 169 → 17.8 pN; Sader-Jarvis closure 2.68 → 0.32 $\sigma$. Not counted in the statistics: the frequency shift has not decayed at the end of the curve.

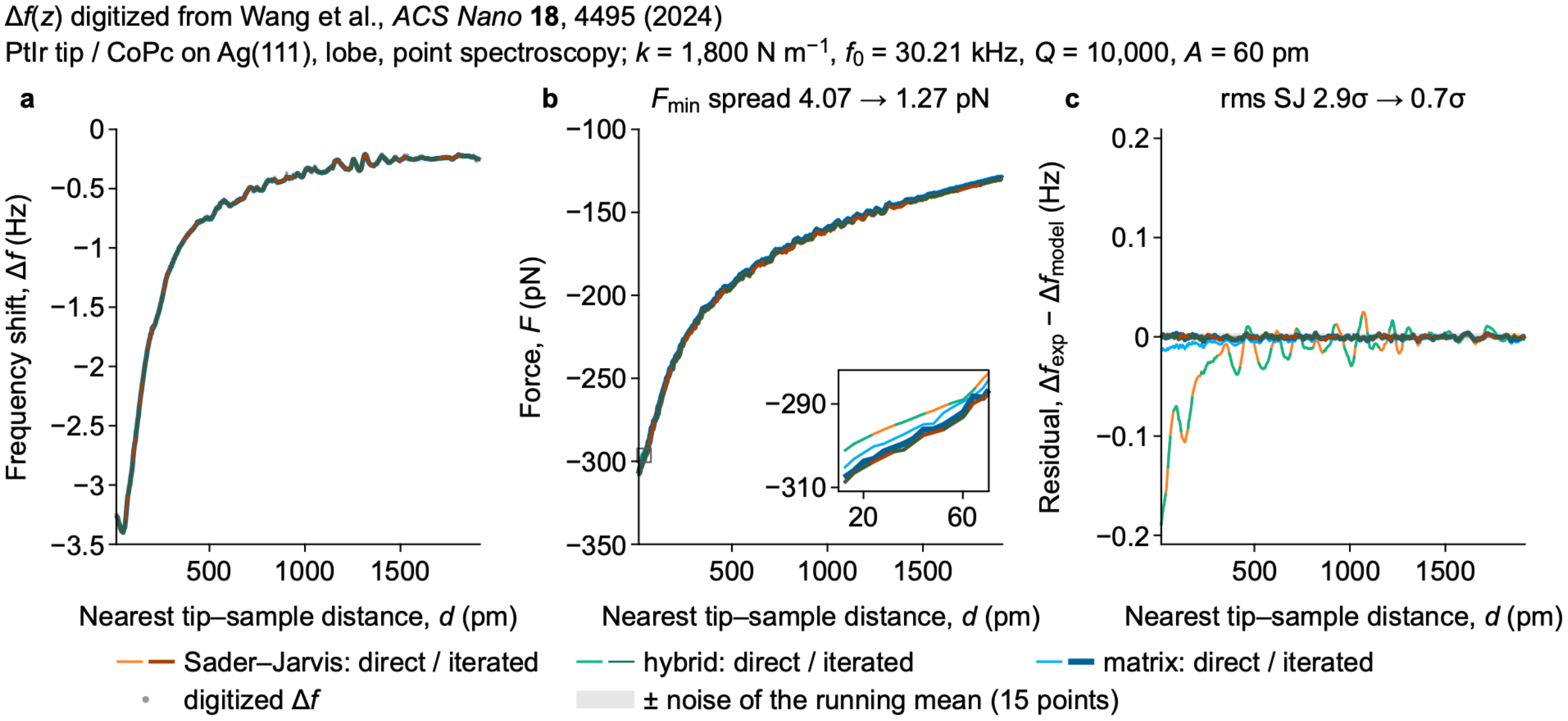

**Fig. R171 | PtIr tip / CoPc on Ag(111), lobe, point spectroscopy.** Panels as in Fig. R5. Frequency-shift curve digitized from Fig. 5 of [R40]; $k = 1{,}800$ N m$^{-1}$, $f_0 = 30.21$ kHz, $Q = 10{,}000$, $A = 60$ pm. Spread of the three force minima 4.07 → 1.27 pN; Sader-Jarvis closure 2.91 → 0.7 $\sigma$. Not counted in the statistics: the frequency shift has not decayed at the end of the curve.

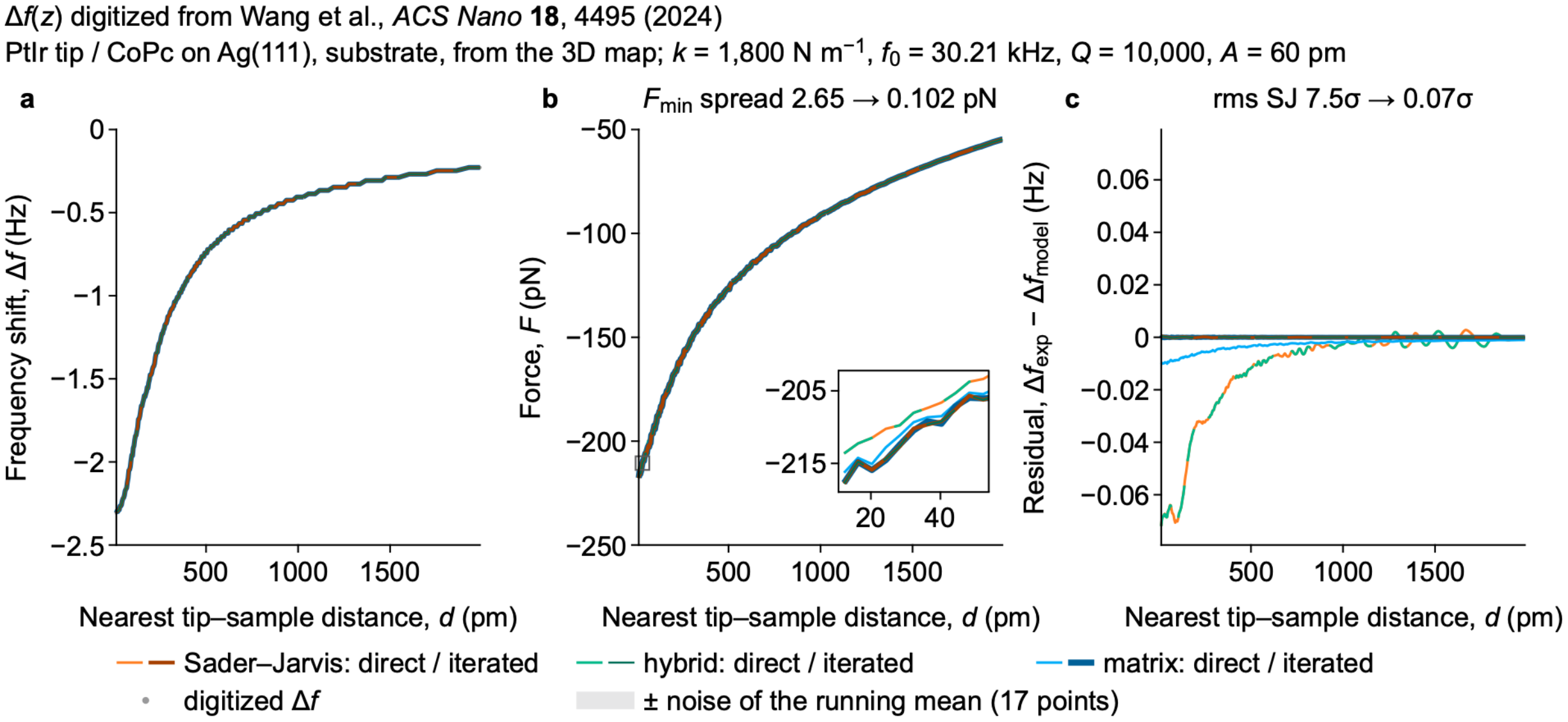

**Fig. R172 | PtIr tip / CoPc on Ag(111), substrate, from the 3D map.** Panels as in Fig. R5. Frequency-shift curve digitized from Fig. 5 of [R40]; $k = 1{,}800$ N m$^{-1}$, $f_0 = 30.21$ kHz, $Q = 10{,}000$, $A = 60$ pm. Spread of the three force minima 2.65 → 0.1 pN; Sader-Jarvis closure 7.53 → 0.07 $\sigma$. Not counted in the statistics: the frequency shift has not decayed at the end of the curve.

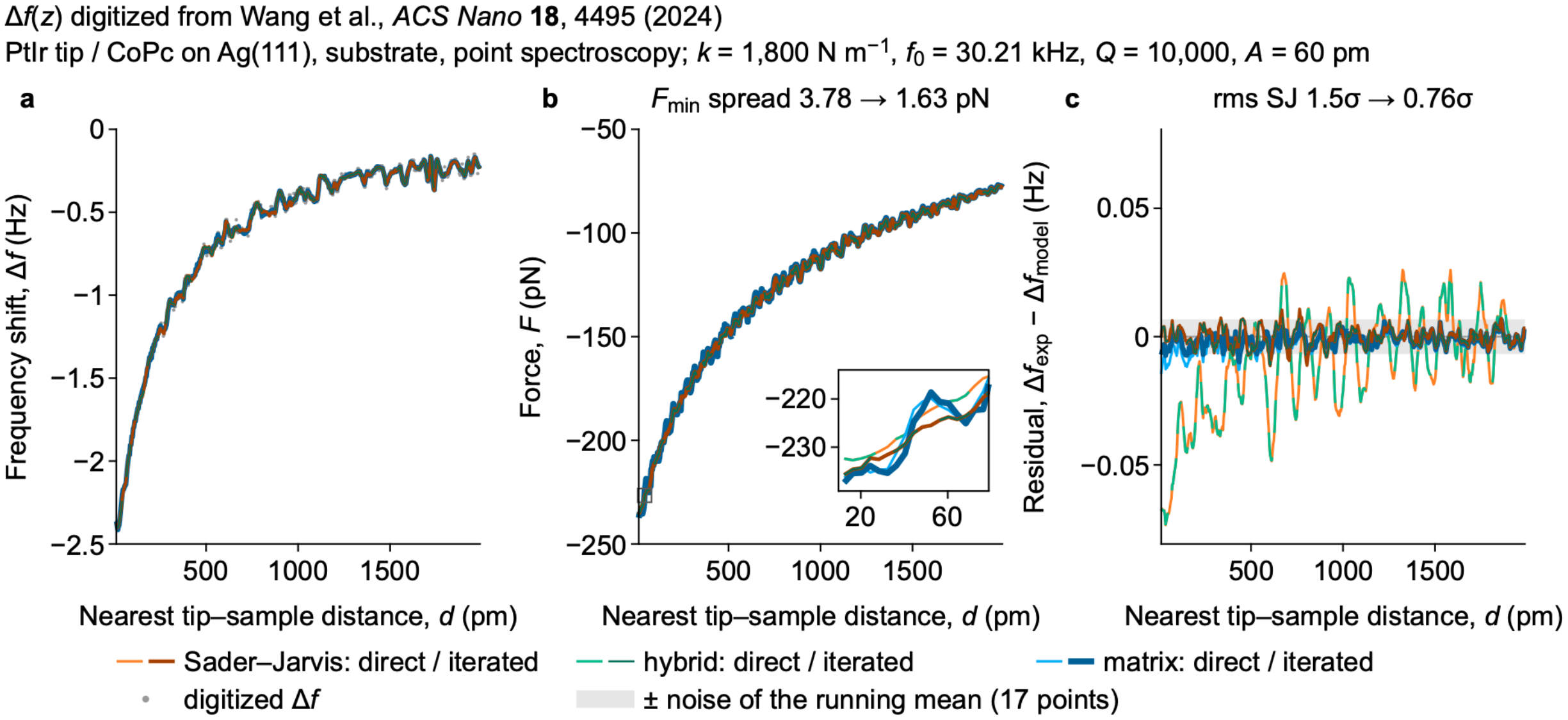

**Fig. R173 | PtIr tip / CoPc on Ag(111), substrate, point spectroscopy.** Panels as in Fig. R5. Frequency-shift curve digitized from Fig. 5 of [R40]; $k$ = 1,800 N m$^{-1}$, $f_0$ = 30.21 kHz, $Q$ = 10,000, $A$ = 60 pm. Spread of the three force minima 3.78 → 1.63 pN; Sader-Jarvis closure 1.45 → 0.76 $\sigma$. Not counted in the statistics: the frequency shift has not decayed at the end of the curve.

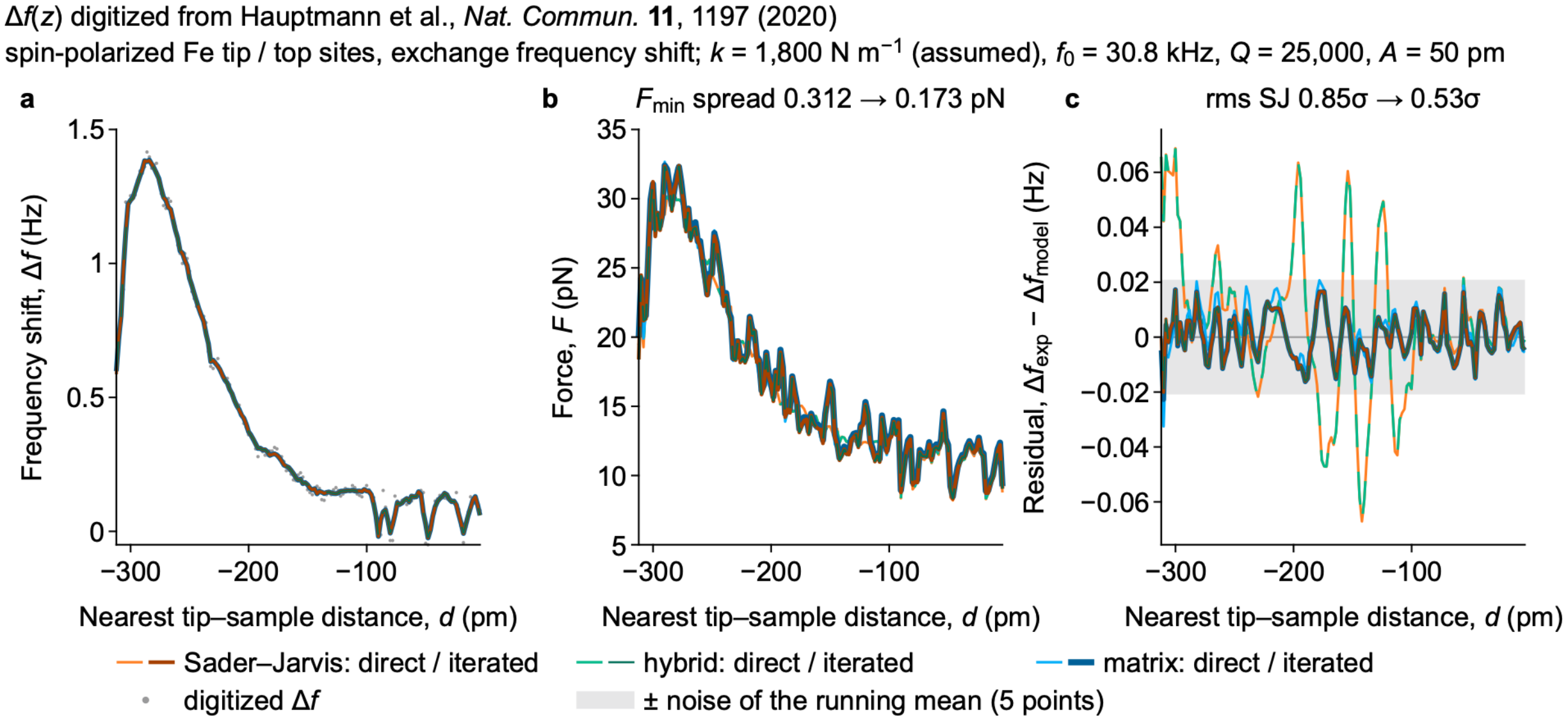

**Fig. R174 | Spin-polarized Fe tip / top sites, exchange frequency shift.** Panels as in Fig. R5. Frequency-shift curve digitized from Fig. 2 of [R41]; $k$ = 1,800 N m$^{-1}$ (assumed), $f_0$ = 30.8 kHz, $Q$ = 25,000, $A$ = 50 pm. Spread of the three force minima 0.31 → 0.17 pN; Sader-Jarvis closure 0.85 → 0.53 $\sigma$. Not counted in the statistics: the frequency shift has not decayed at the end of the curve.

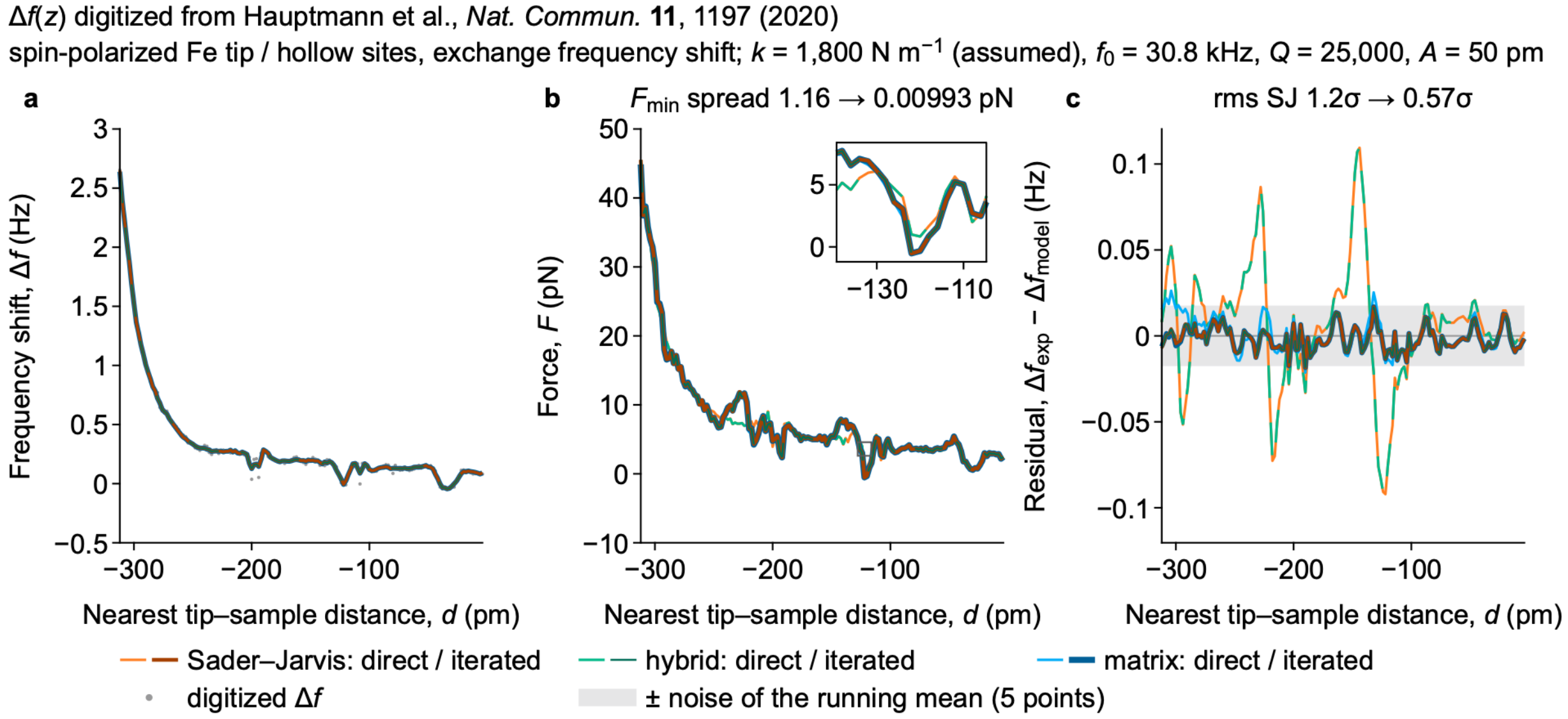

**Fig. R175 | Spin-polarized Fe tip / hollow sites, exchange frequency shift.** Panels as in Fig. R5. Frequency-shift curve digitized from Fig. 2 of [R41]; $k = 1,800$ N m$^{-1}$ (assumed), $f_0 = 30.8$ kHz, $Q = 25,000$, $A = 50$ pm. Spread of the three force minima 1.16 → 0.0099 pN; Sader-Jarvis closure 1.19 → 0.57 $\sigma$. Not counted in the statistics: the frequency shift has not decayed at the end of the curve.

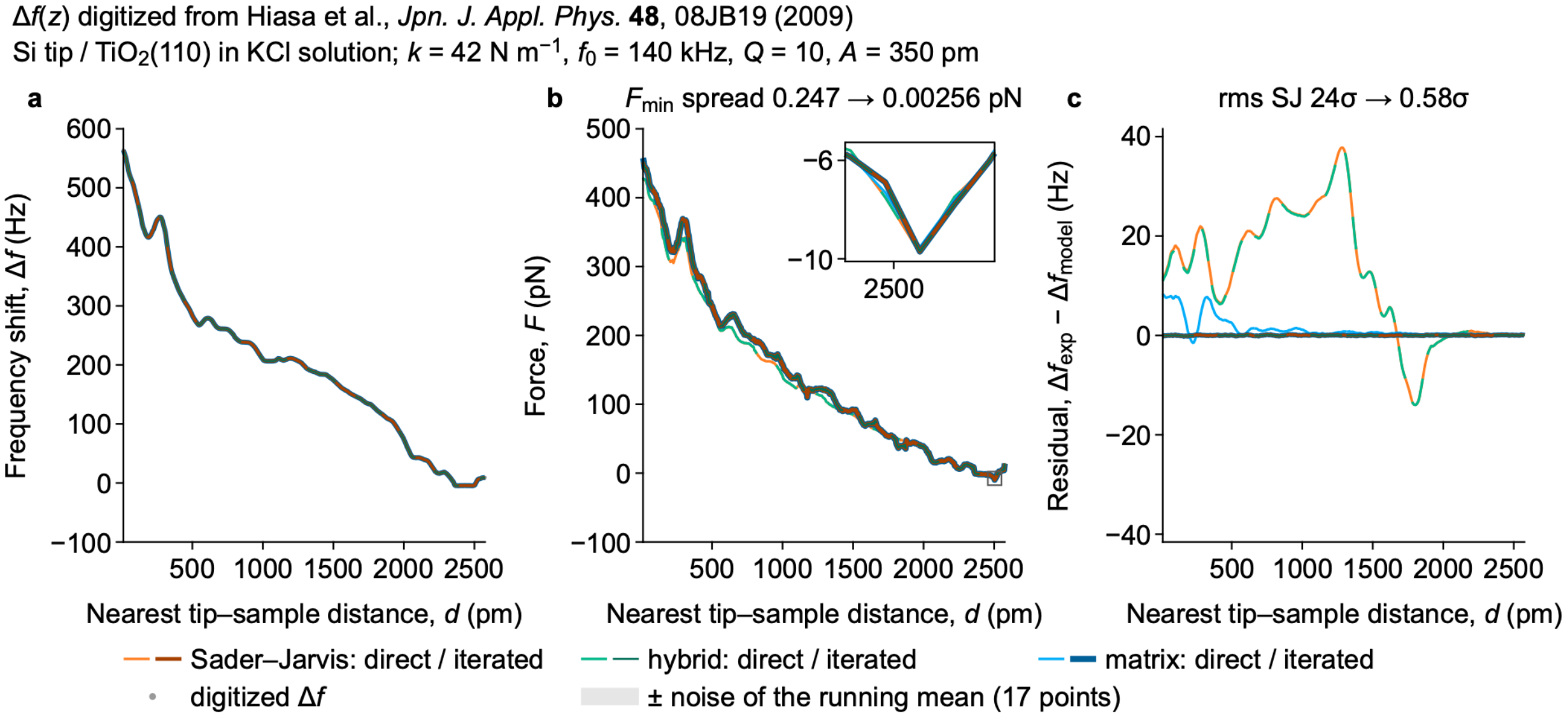

**Fig. R176 | Si tip / $TiO_2$(110) in KCl solution.** Panels as in Fig. R5. Frequency-shift curve digitized from Fig. 2 of [R63]; $k = 42$ N m$^{-1}$, $f_0 = 140$ kHz, $Q = 10$, $A = 350$ pm. Spread of the three force minima 0.25 → 0.0026 pN; Sader-Jarvis closure 24.2 → 0.58 $\sigma$. Not counted in the statistics: the frequency shift has not decayed at the end of the curve.

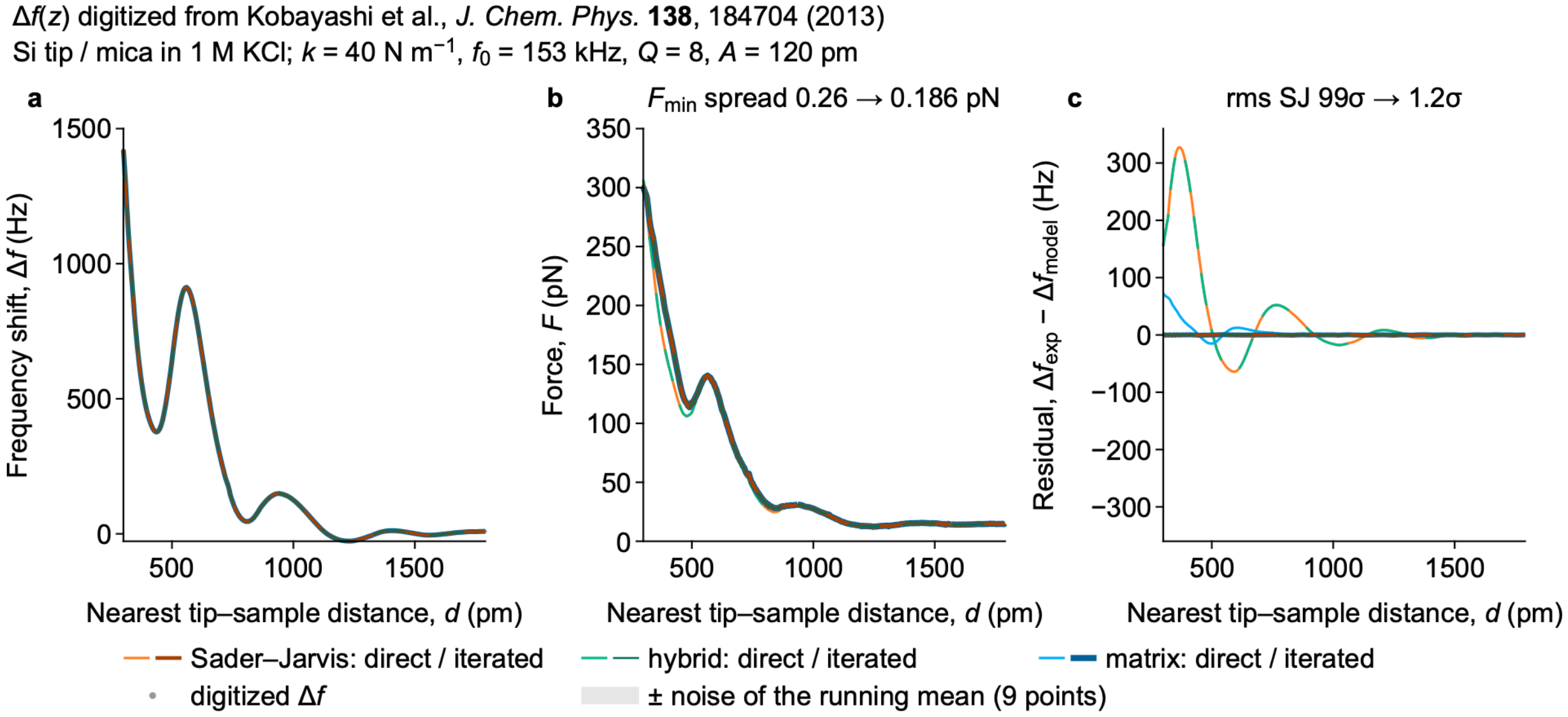

**Fig. R177 | Si tip / mica in 1 M KCl.** Panels as in Fig. R5. Frequency-shift curve digitized from Fig. 4 of [R64]; $k = 40$ N m$^{-1}$, $f_0 = 153$ kHz, $Q = 8$, $A = 120$ pm. Spread of the three force minima 0.26 → 0.19 pN; Sader-Jarvis closure 99.4 → 1.17 $\sigma$. Not counted in the statistics: the frequency shift has not decayed at the end of the curve.

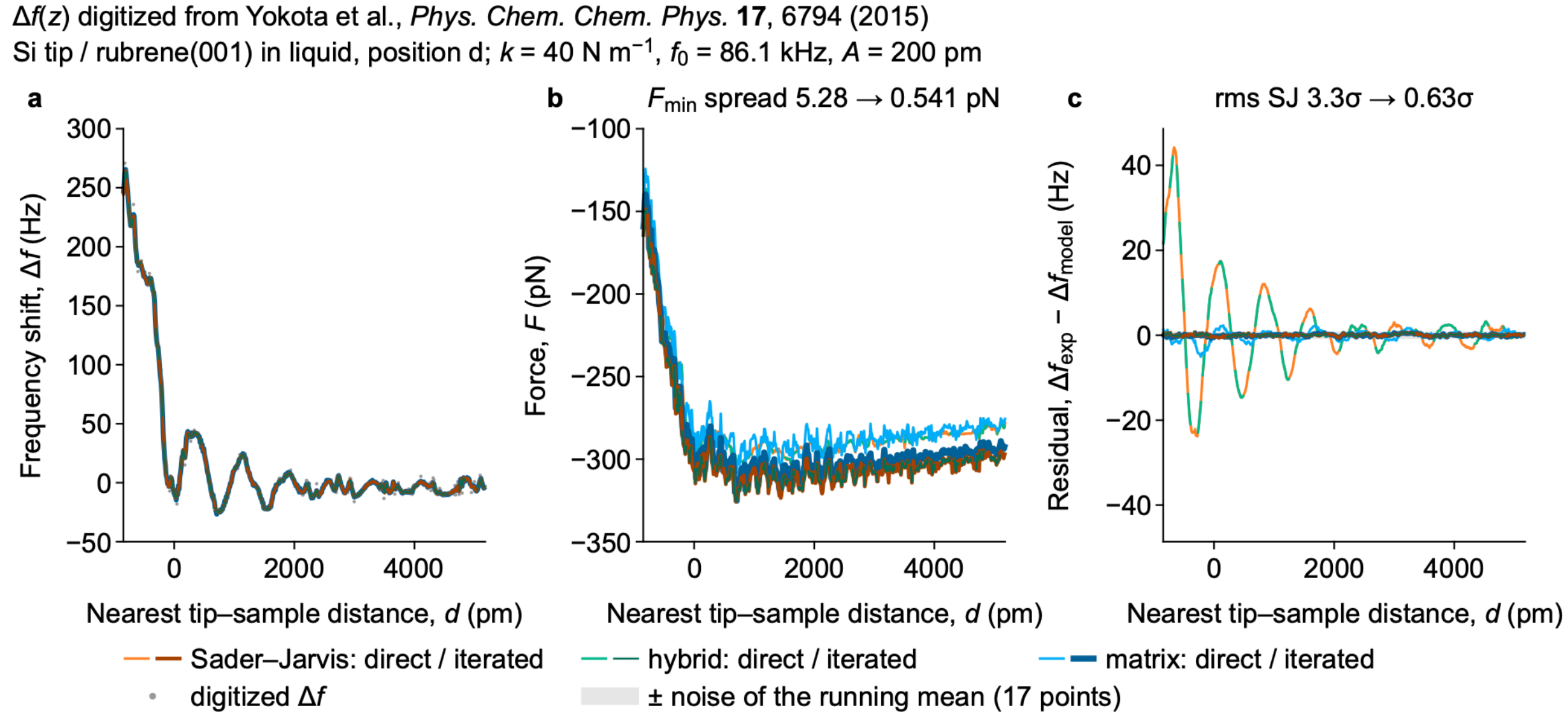

**Fig. R178 | Si tip / rubrene(001) in liquid, position d.** Panels as in Fig. R5. Frequency-shift curve digitized from Fig. 4 of [R49]; $k = 40$ N m$^{-1}$, $f_0 = 86.1$ kHz, $A = 200$ pm. Spread of the three force minima 5.28 → 0.54 pN; Sader-Jarvis closure 3.30 → 0.63 $\sigma$. Not counted in the statistics: the frequency shift has not decayed at the end of the curve.

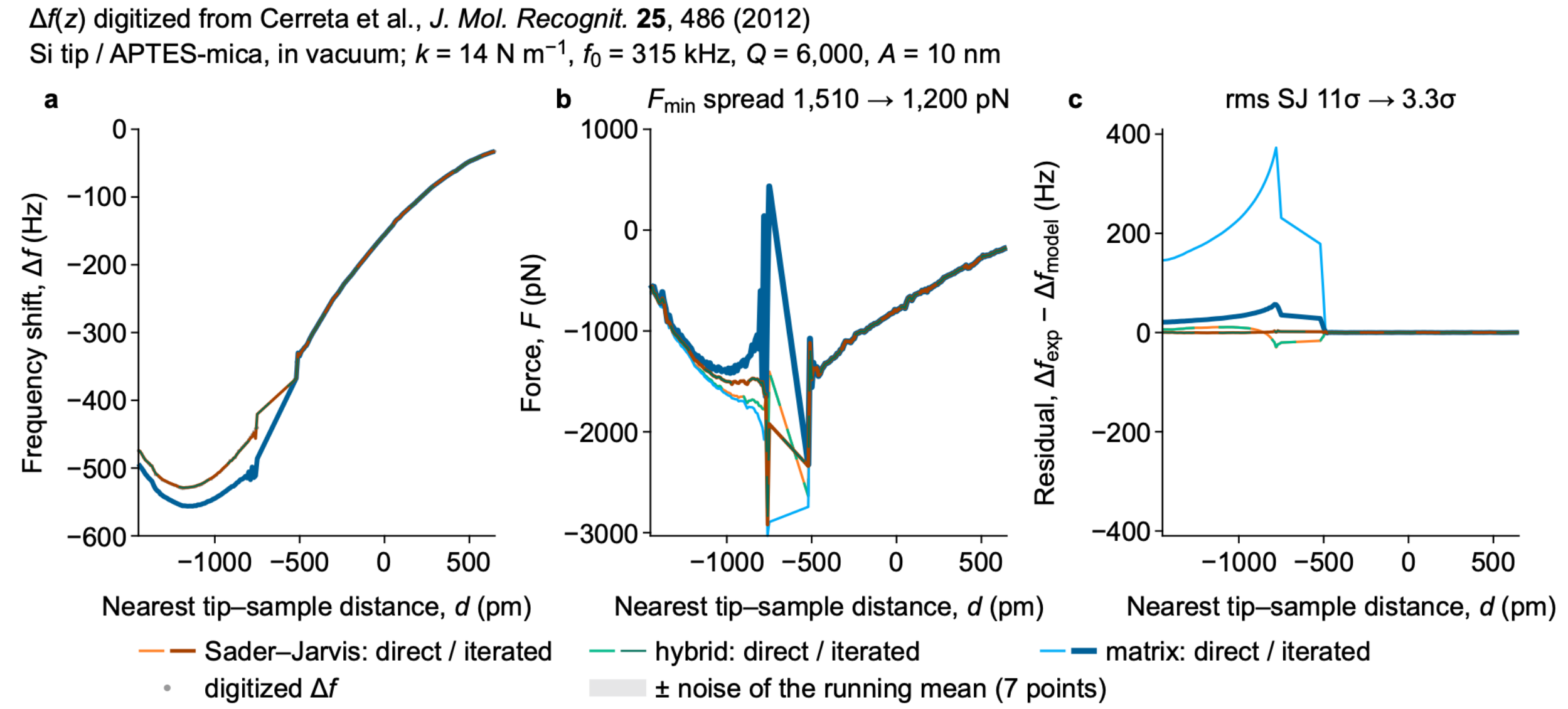

**Fig. R179 | Si tip / APTES-mica, in vacuum.** Panels as in Fig. R5. Frequency-shift curve digitized from Fig. 4b of [R52]; $k = 14$ N m$^{-1}$, $f_0 = 315$ kHz, $Q = 6{,}000$, $A = 10$ nm. Spread of the three force minima 1509 → 1200 pN; Sader-Jarvis closure 11.4 → 3.32 $\sigma$. Not counted in the statistics: gap in the digitized trace.

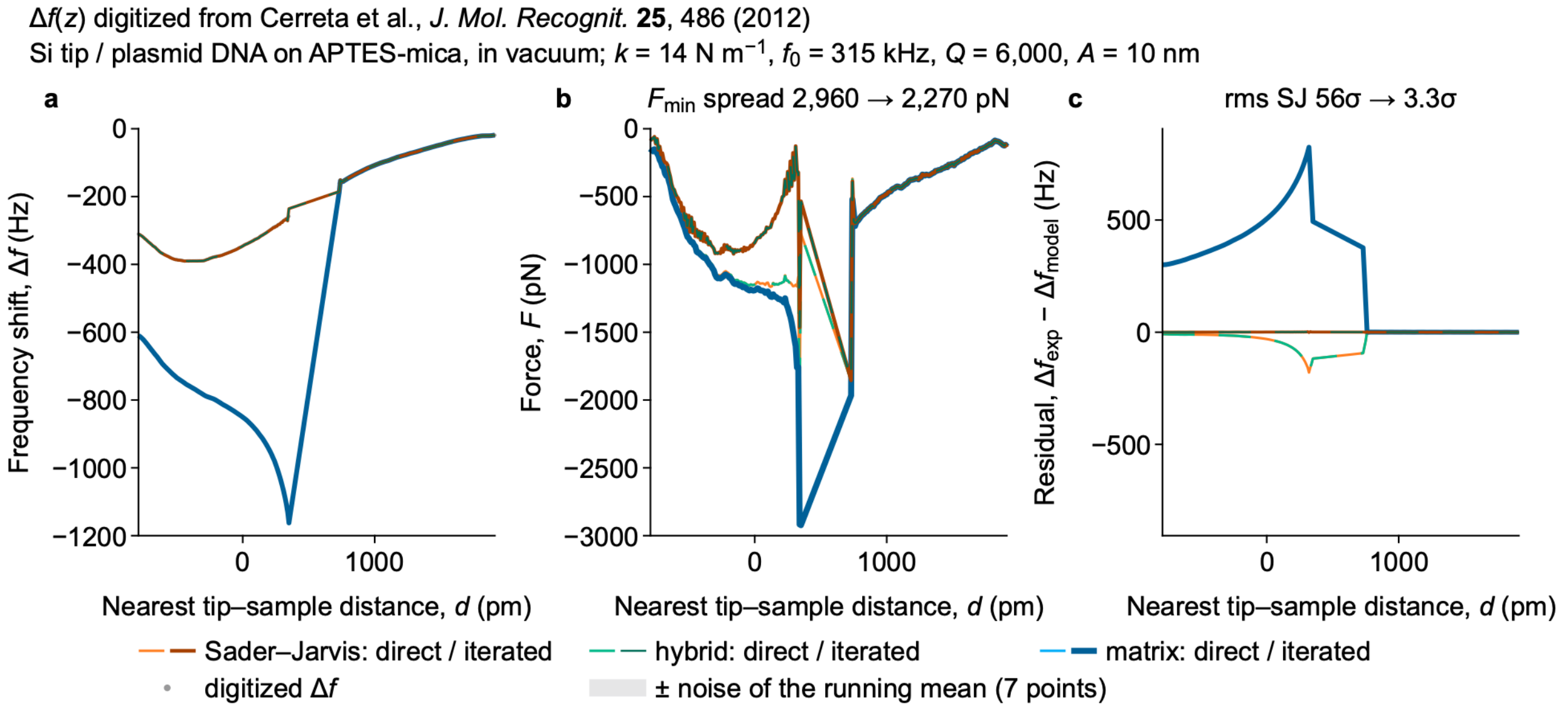

**Fig. R180 | Si tip / plasmid DNA on APTES-mica, in vacuum.** Panels as in Fig. R5. Frequency-shift curve digitized from Fig. 4b of [R52]; $k = 14$ N m$^{-1}$, $f_0 = 315$ kHz, $Q = 6{,}000$, $A = 10$ nm. Spread of the three force minima 2964 → 2271 pN; Sader-Jarvis closure 56.1 → 3.34 $\sigma$. Not counted in the statistics: gap in the digitized trace.

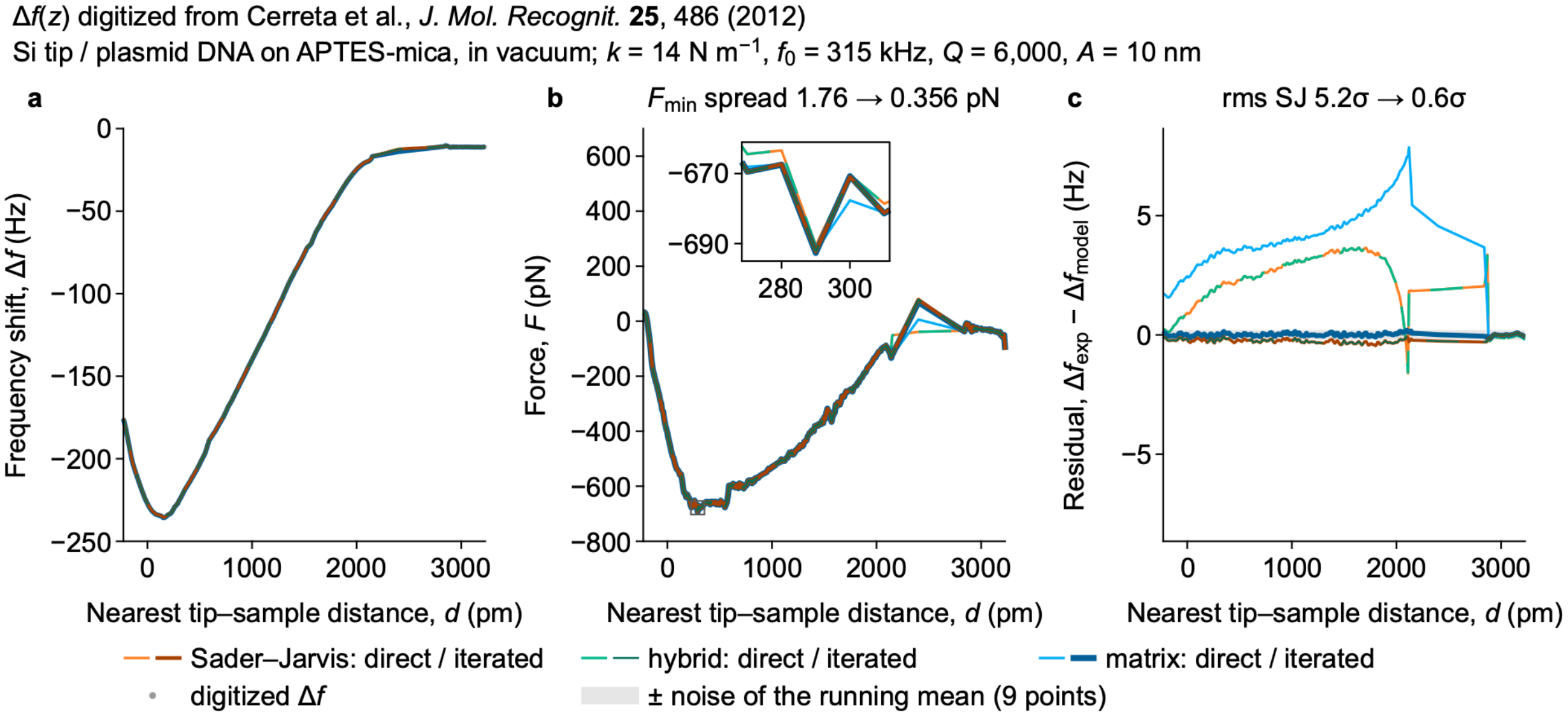

**Fig. R181 | Si tip / plasmid DNA on APTES-mica, in vacuum.** Panels as in Fig. R5. Frequency-shift curve digitized from Fig. 4b of [R52]; $k = 14$ N m$^{-1}$, $f_0 = 315$ kHz, $Q = 6{,}000$, $A = 10$ nm. Spread of the three force minima 1.76 → 0.36 pN; Sader-Jarvis closure 5.20 → 0.6 $\sigma$. Not counted in the statistics: gap in the digitized trace.

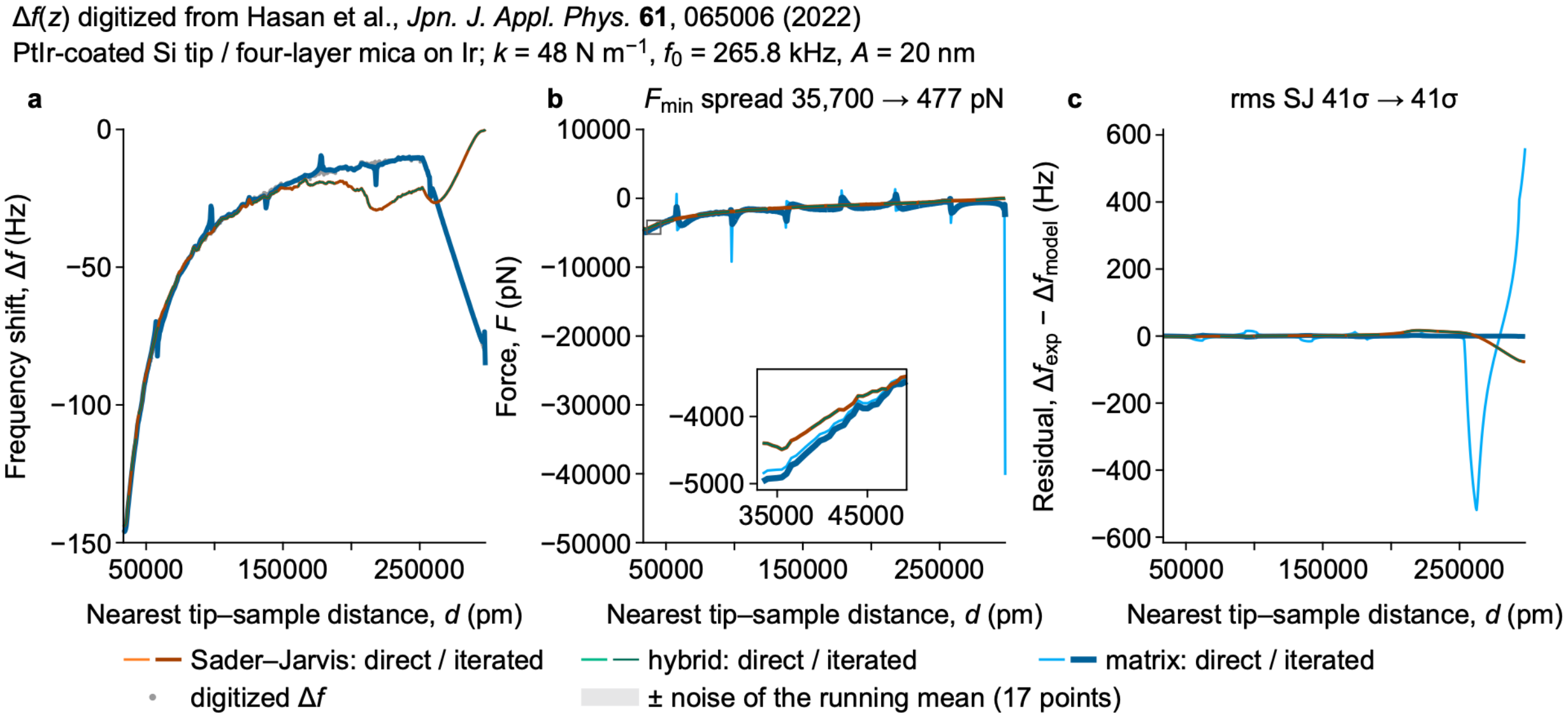

**Fig. R182 | PtIr-coated Si tip / four-layer mica on Ir.** Panels as in Fig. R5. Frequency-shift curve digitized from Fig. 4 of [R55]; $k = 48$ N m$^{-1}$, $f_0 = 265.8$ kHz, $A = 20$ nm. Spread of the three force minima 35685 → 477 pN; Sader-Jarvis closure 41.3 → 41.3 $\sigma$. Not counted in the statistics: gap in the digitized trace.

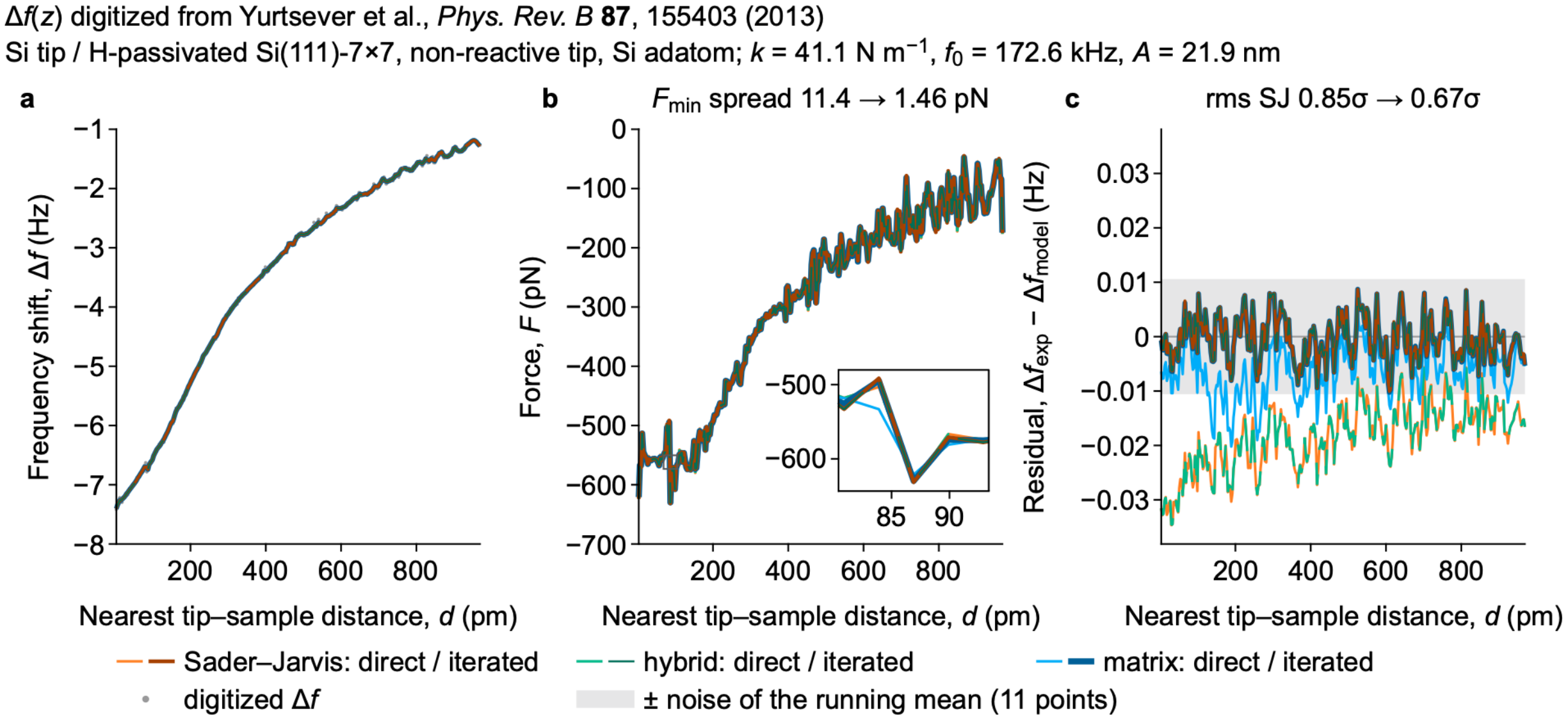

**Fig. R183 | Si tip / H-passivated Si(111)-7×7, non-reactive tip, Si adatom.** Panels as in Fig. R5. Frequency-shift curve digitized from Fig. 3 of [R60]; $k = 41.1$ N m$^{-1}$, $f_0 = 172.6$ kHz, $A = 21.9$ nm. Spread of the three force minima 11.4 → 1.46 pN; Sader-Jarvis closure 0.85 → 0.67 $\sigma$. Not counted in the statistics: the frequency shift has not decayed at the end of the curve.

# Section R4. Benchmark on Emulated Force Curves: Experiment by Experiment

This section draws every emulated experiment (136; Supplementary Note 5.3), grouped by class as in Supplementary Fig. 9. Each figure and caption cites the publication the experiment was emulated from and gives the system and the parameters of the emulation, taken from that publication. Where a publication gives a range for the stiffness of its cantilever, a value within that range was used; where it gives no stiffness for its qPlus sensor, the nominal 1,800 N $m^{-1}$ was used. Each experiment starts from a force built from the published force-distance information, computes the frequency shift of the published sensor with an exact-orbit simulation and reconstructs the force from it, without noise and with noise (signal-to-noise ratio 200). Each figure shows a, the emulated frequency shift and one noisy realization; b, the true force and the forces of the three techniques, direct and iterated; c, the force error $F - F_{\text{true}}$ without noise and the spread of the iterated forces with noise. Default settings.

## R4.1 Metallic and Covalent Bonds

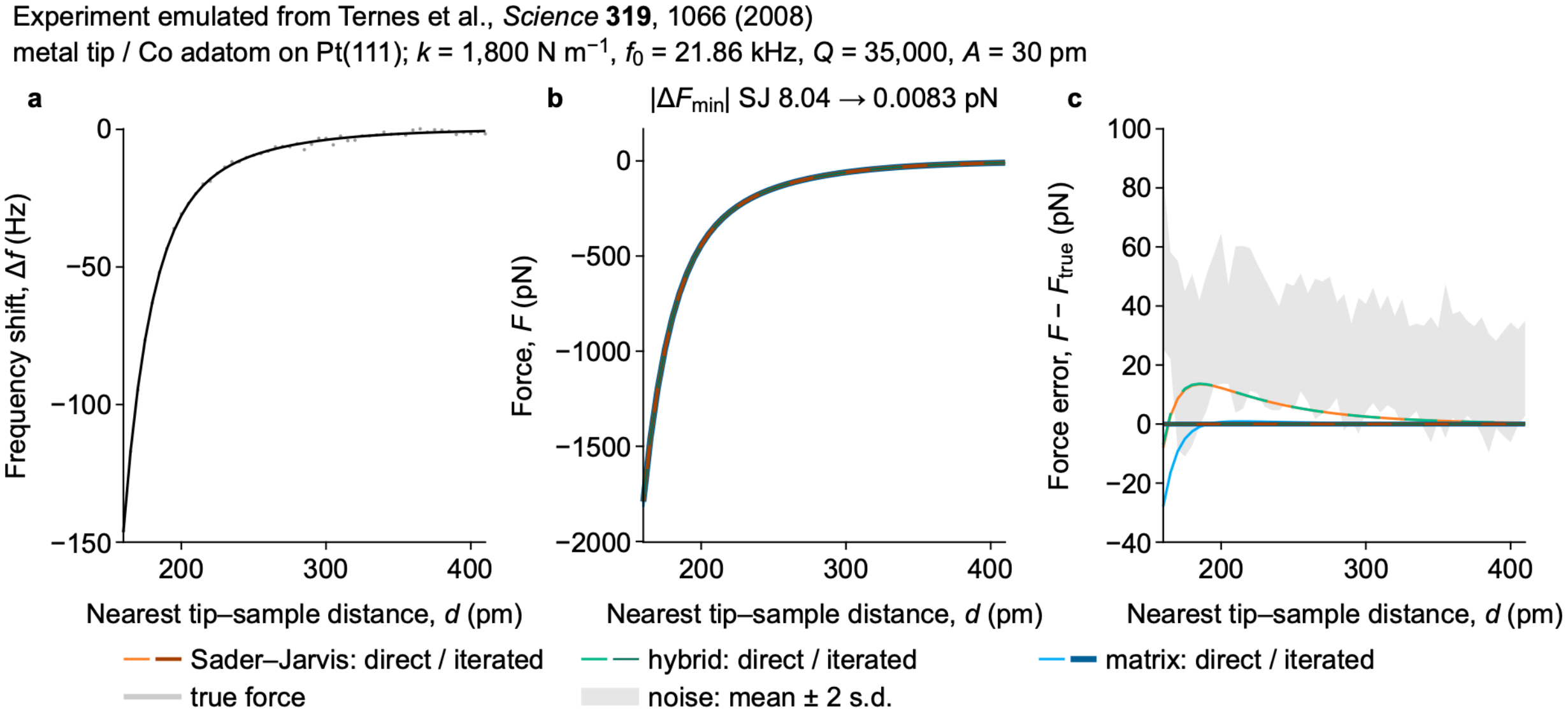

**Fig. R184 | Metal tip / Co adatom on Pt(111).** a, Emulated frequency shift (black) and one noisy realization at a signal-to-noise ratio of 200 (grey dots). b, True force (grey) and the forces of Sader-Jarvis, hybrid and matrix used directly (light, thin) and iterated (full colour), without noise. c, Force error $F - F_{\text{true}}$ without noise; grey band: mean ± 2 s.d. of the iterated forces with noise. Experiment emulated from [R4]; $k$ = 1,800 N $m^{-1}$, $f_0$ = 21.86 kHz, $Q$ = 35,000, $A$ = 30 pm. Error of the force minimum without noise (SJ / hybrid / matrix): 8.04 / 7.04 / 27.9 pN direct, 0.0083 / 0.0084 / 0.012 pN iterated.

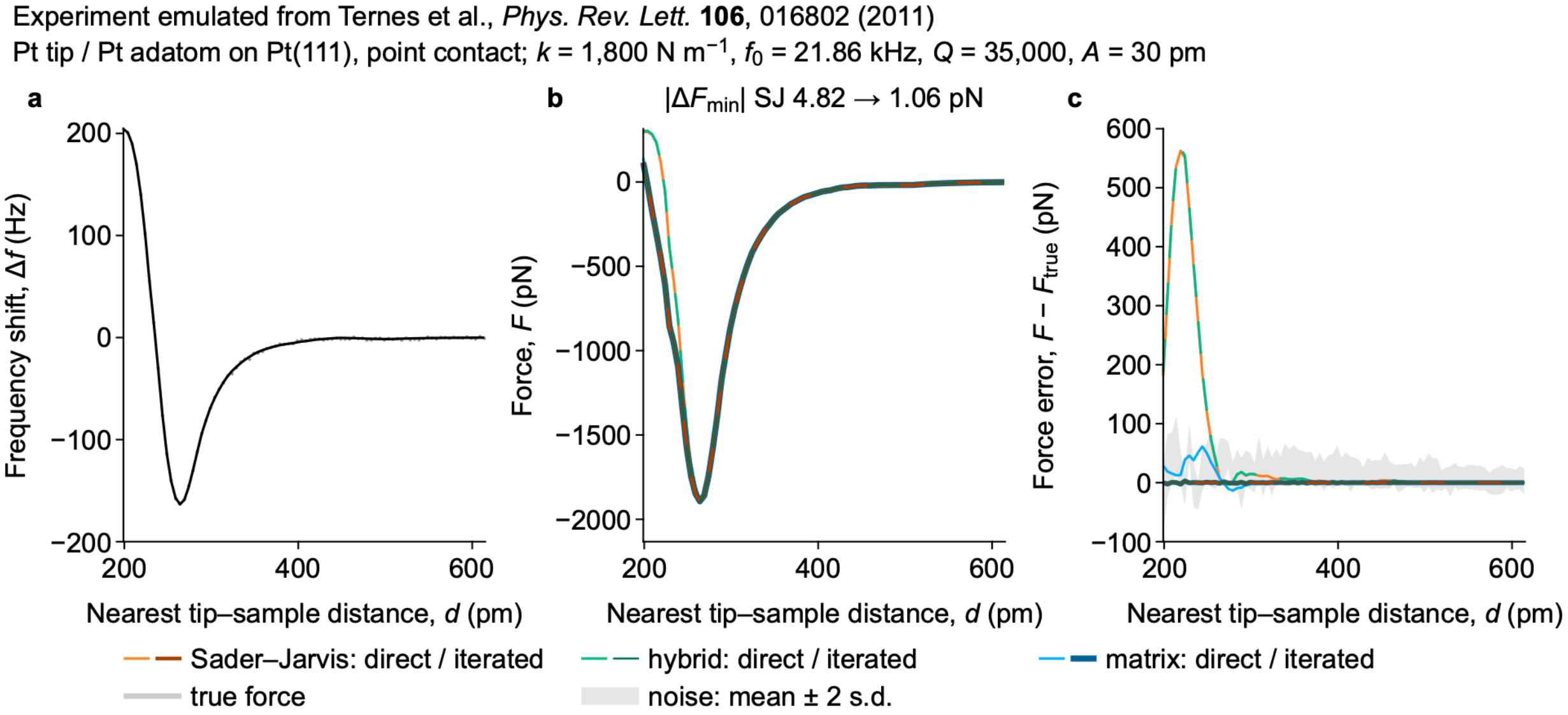

**Fig. R185 | Pt tip / Pt adatom on Pt(111), point contact.** Panels as in Fig. R184. Experiment emulated from [R29]; $k$ = 1,800 N m$^{-1}$, $f_0$ = 21.86 kHz, $Q$ = 35,000, $A$ = 30 pm. Error of the force minimum without noise (SJ / hybrid / matrix): 4.82 / 6.99 / 7.30 pN direct, 1.06 / 1.06 / 1.06 pN iterated.

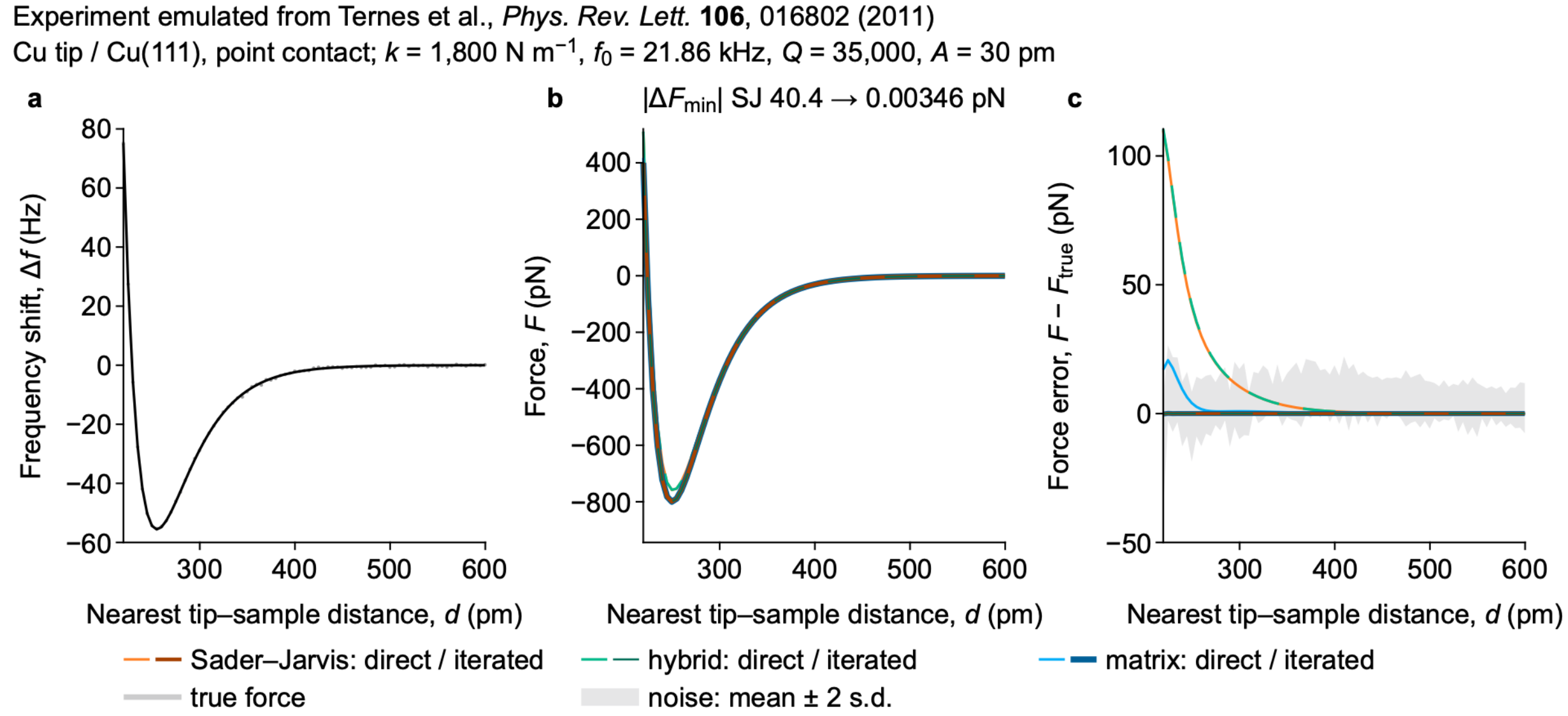

**Fig. R186 | Cu tip / Cu(111), point contact.** Panels as in Fig. R184. Experiment emulated from [R29]; $k$ = 1,800 N m$^{-1}$, $f_0$ = 21.86 kHz, $Q$ = 35,000, $A$ = 30 pm. Error of the force minimum without noise (SJ / hybrid / matrix): 40.4 / 40.9 / 3.93 pN direct, 0.0035 / 0.0035 / 0.0016 pN iterated.

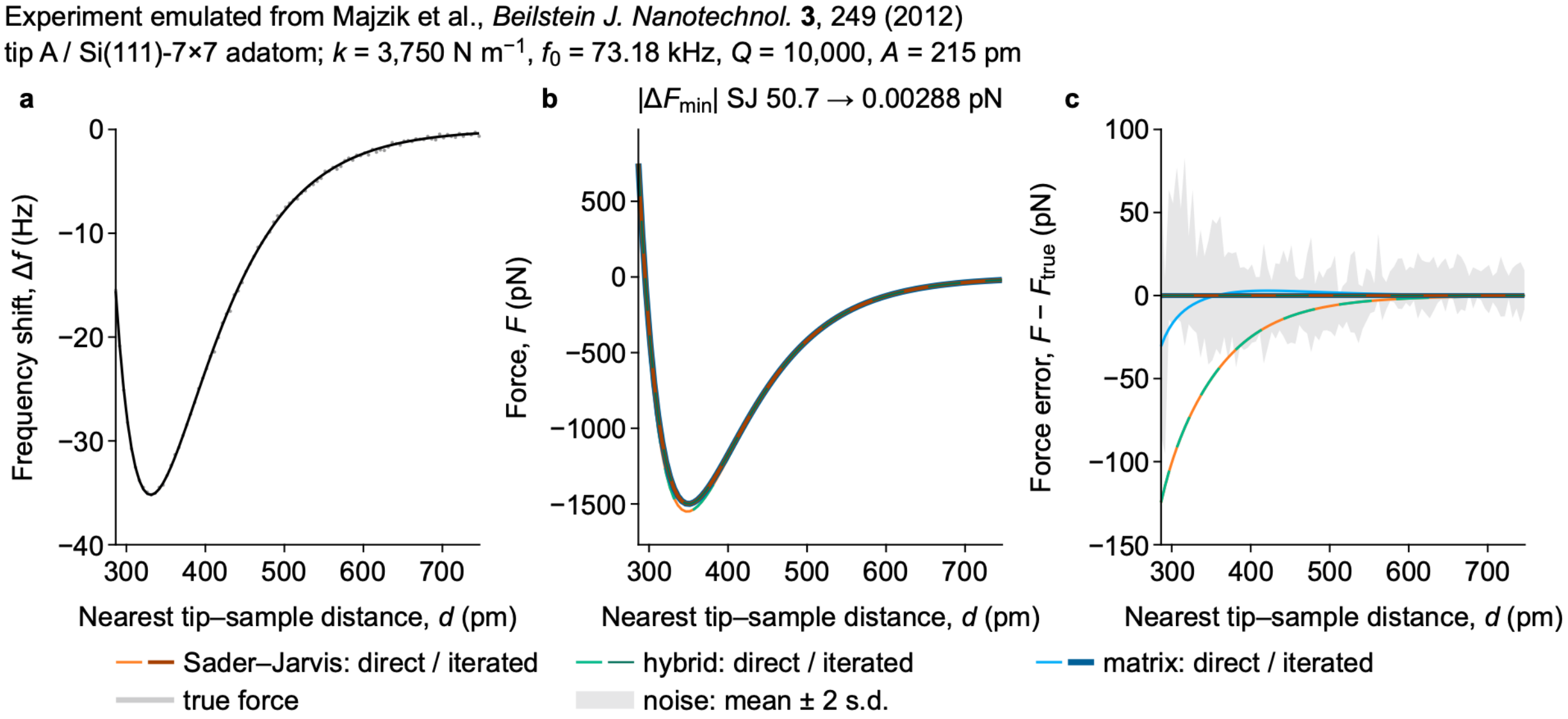

**Fig. R187 | Tip A / Si(111)-7×7 adatom.** Panels as in Fig. R184. Experiment emulated from [R15]; $k$ = 3,750 N m$^{-1}$, $f_0$ = 73.18 kHz, $Q$ = 10,000, $A$ = 215 pm. Error of the force minimum without noise (SJ / hybrid / matrix): 50.7 / 50.7 / 0.83 pN direct, 0.0029 / 0.0029 / $5.2×10^{-4}$ pN iterated.

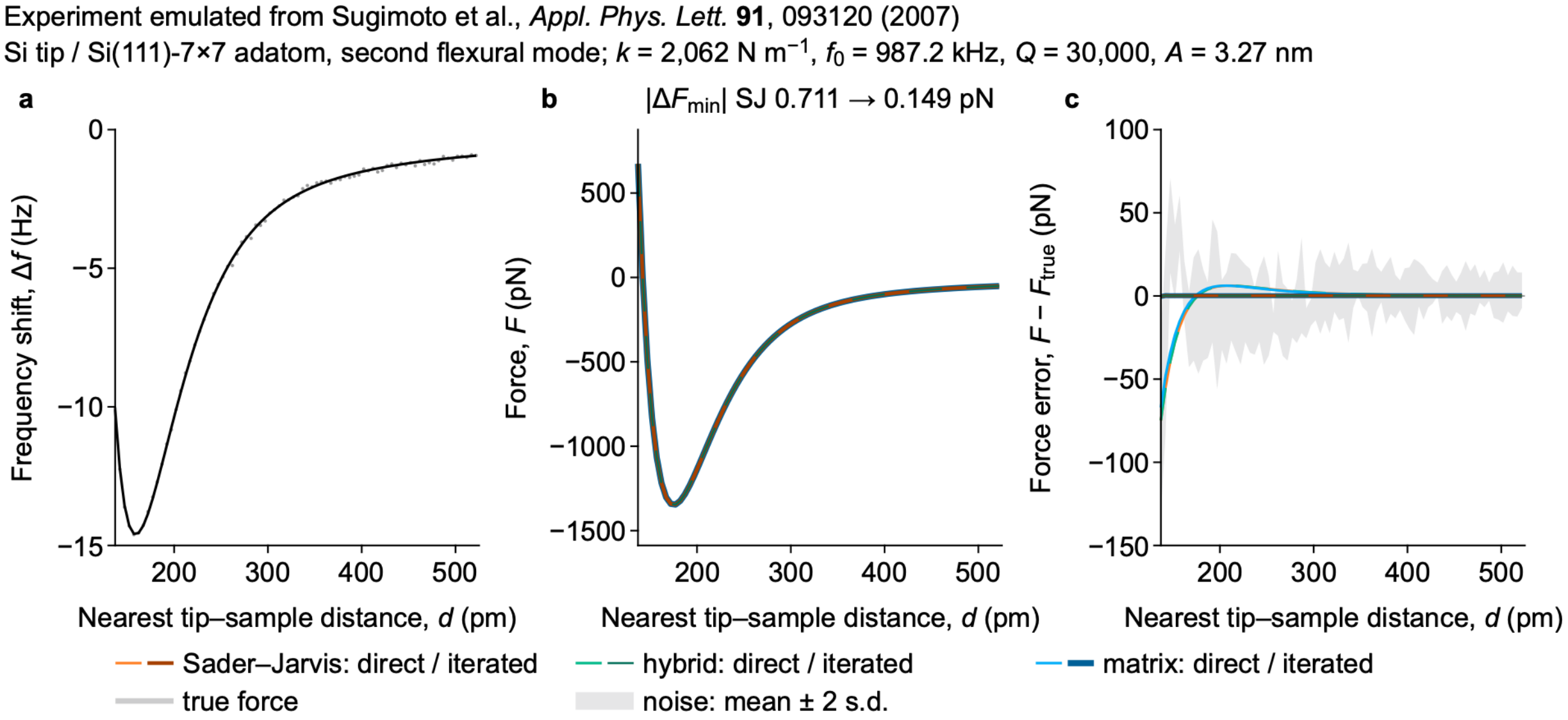

**Fig. R188 | Si tip / Si(111)-7×7 adatom, second flexural mode.** Panels as in Fig. R184. Experiment emulated from [R26]; $k$ = 2,062 N m$^{-1}$, $f_0$ = 987.2 kHz, $Q$ = 30,000, $A$ = 3.27 nm. Error of the force minimum without noise (SJ / hybrid / matrix): 0.71 / 0.71 / 0.57 pN direct, 0.15 / 0.15 / 0.15 pN iterated.

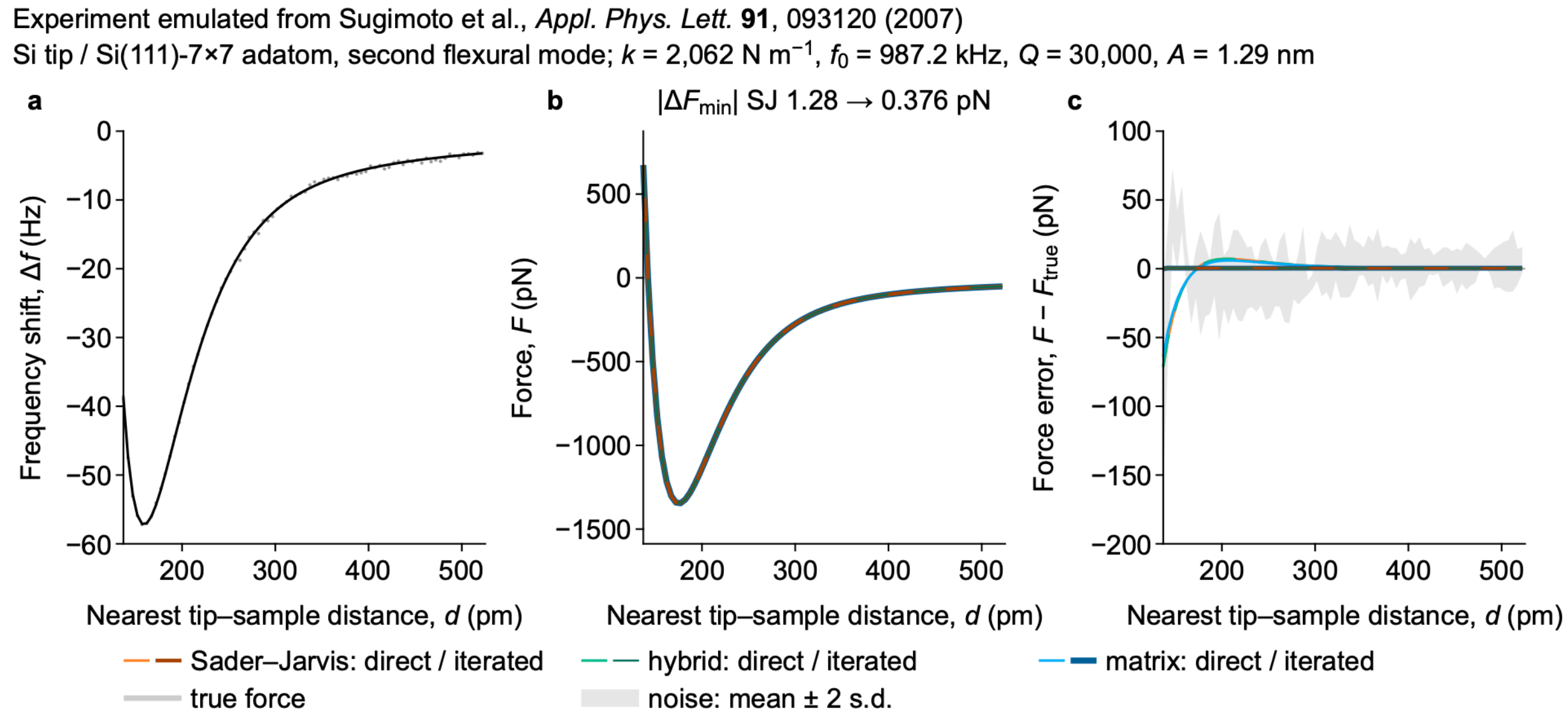

**Fig. R189 | Si tip / Si(111)-7×7 adatom, second flexural mode.** Panels as in Fig. R184. Experiment emulated from [R26]; $k$ = 2,062 N m$^{-1}$, $f_0$ = 987.2 kHz, $Q$ = 30,000, $A$ = 1.29 nm. Error of the force minimum without noise (SJ / hybrid / matrix): 1.28 / 1.28 / 0.42 pN direct, 0.38 / 0.38 / 0.38 pN iterated.

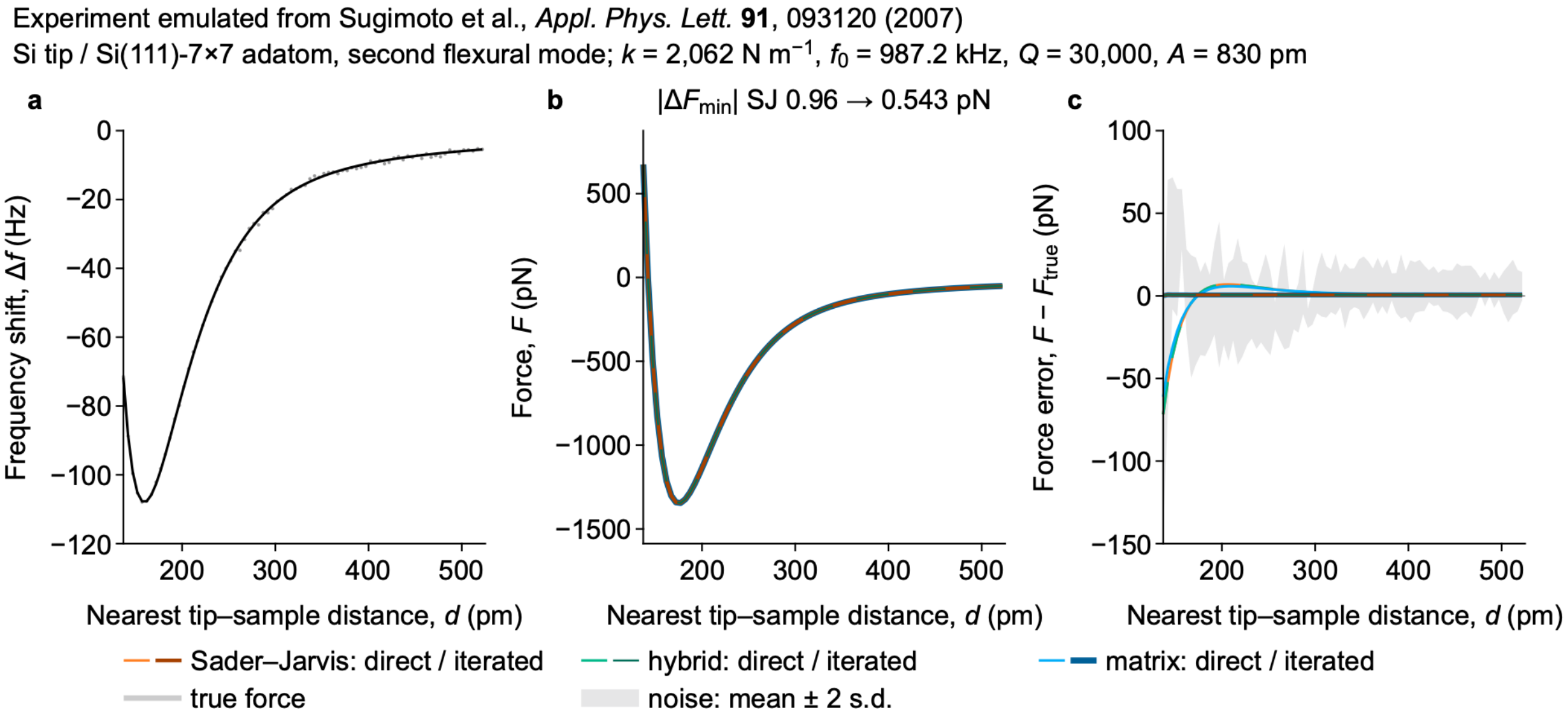

**Fig. R190 | Si tip / Si(111)-7×7 adatom, second flexural mode.** Panels as in Fig. R184. Experiment emulated from [R26]; $k$ = 2,062 N m$^{-1}$, $f_0$ = 987.2 kHz, $Q$ = 30,000, $A$ = 830 pm. Error of the force minimum without noise (SJ / hybrid / matrix): 0.96 / 0.96 / 0.28 pN direct, 0.54 / 0.54 / 0.53 pN iterated.

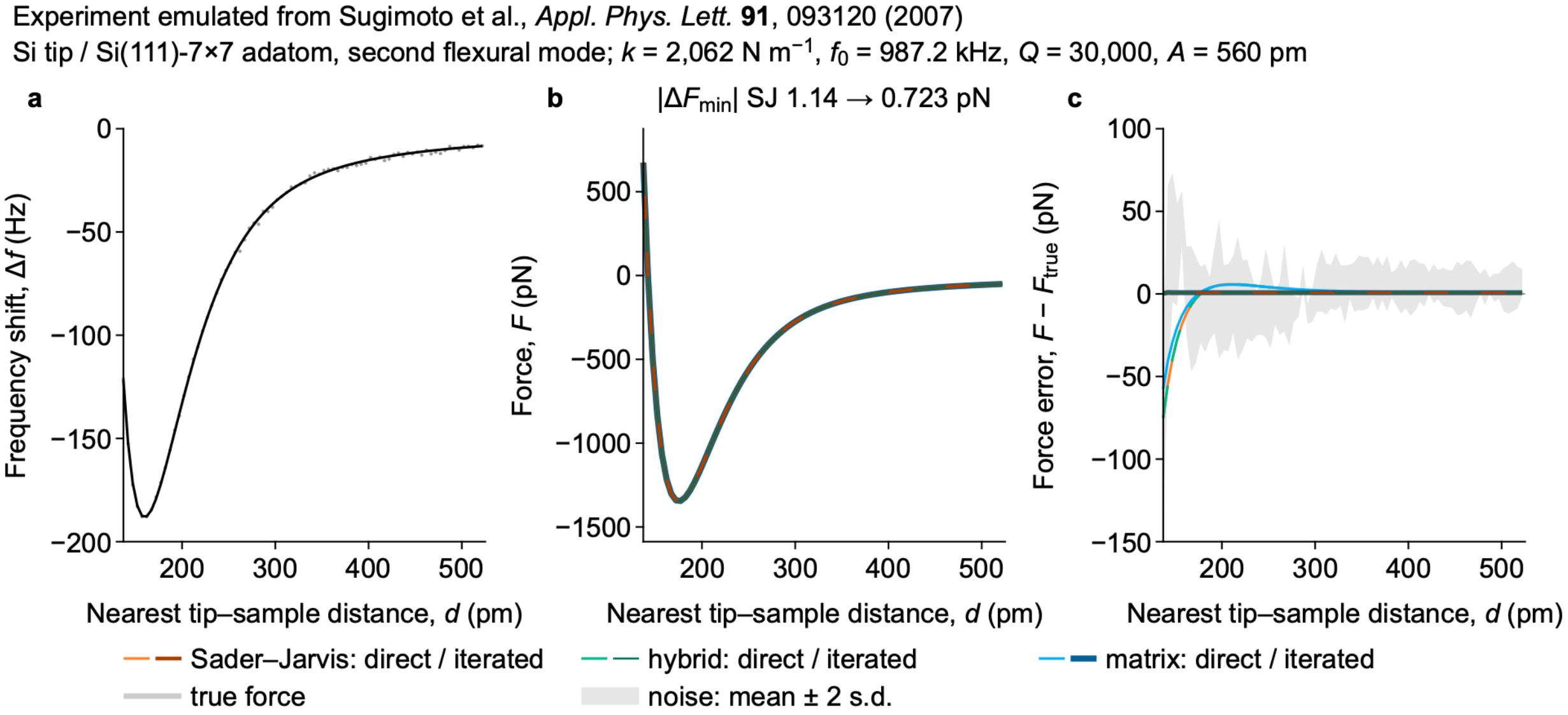

**Fig. R191 | Si tip / Si(111)-7×7 adatom, second flexural mode.** Panels as in Fig. R184. Experiment emulated from [R26]; $k$ = 2,062 N m$^{-1}$, $f_0$ = 987.2 kHz, $Q$ = 30,000, $A$ = 560 pm. Error of the force minimum without noise (SJ / hybrid / matrix): 1.14 / 1.13 / 0.11 pN direct, 0.72 / 0.72 / 0.73 pN iterated.

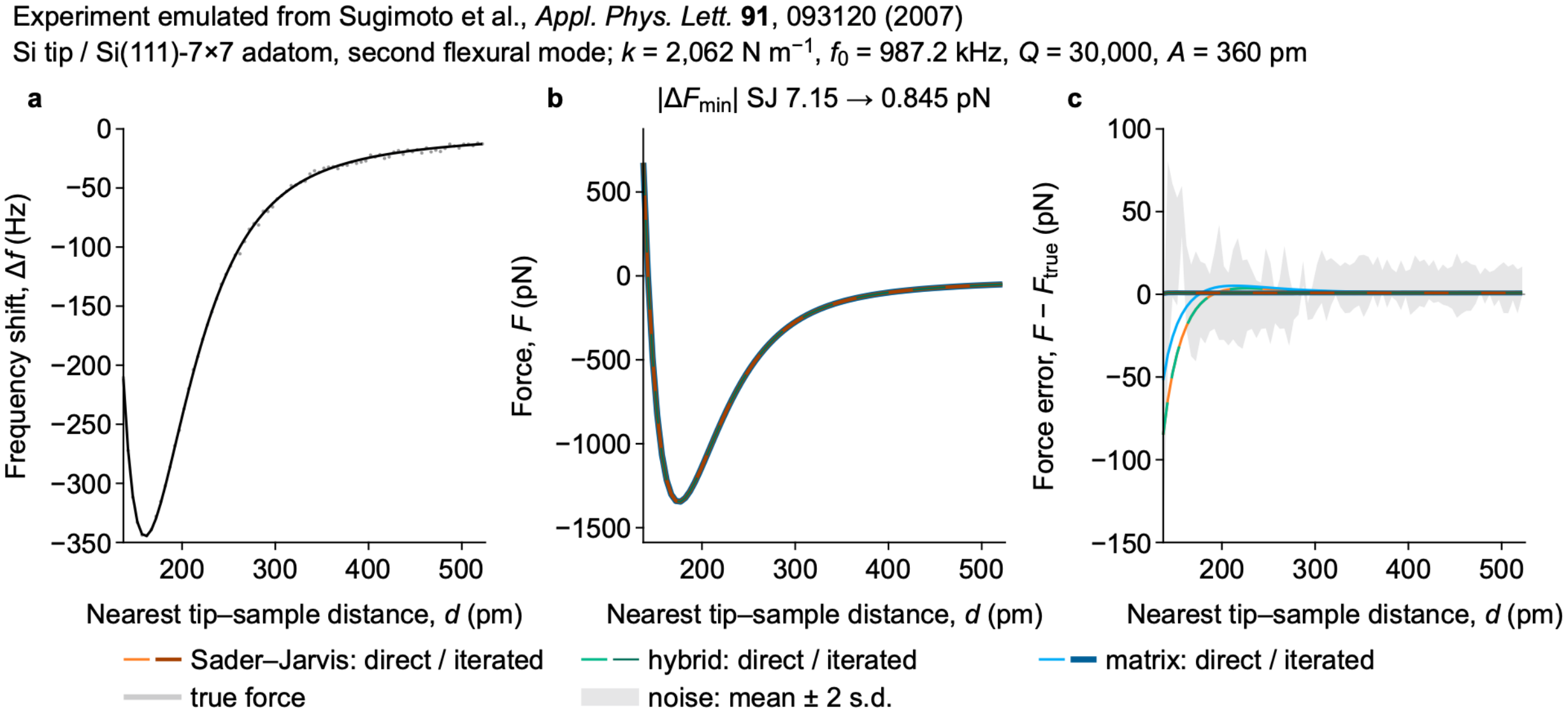

**Fig. R192 | Si tip / Si(111)-7×7 adatom, second flexural mode.** Panels as in Fig. R184. Experiment emulated from [R26]; $k$ = 2,062 N m$^{-1}$, $f_0$ = 987.2 kHz, $Q$ = 30,000, $A$ = 360 pm. Error of the force minimum without noise (SJ / hybrid / matrix): 7.15 / 7.14 / 0.23 pN direct, 0.85 / 0.85 / 0.85 pN iterated.

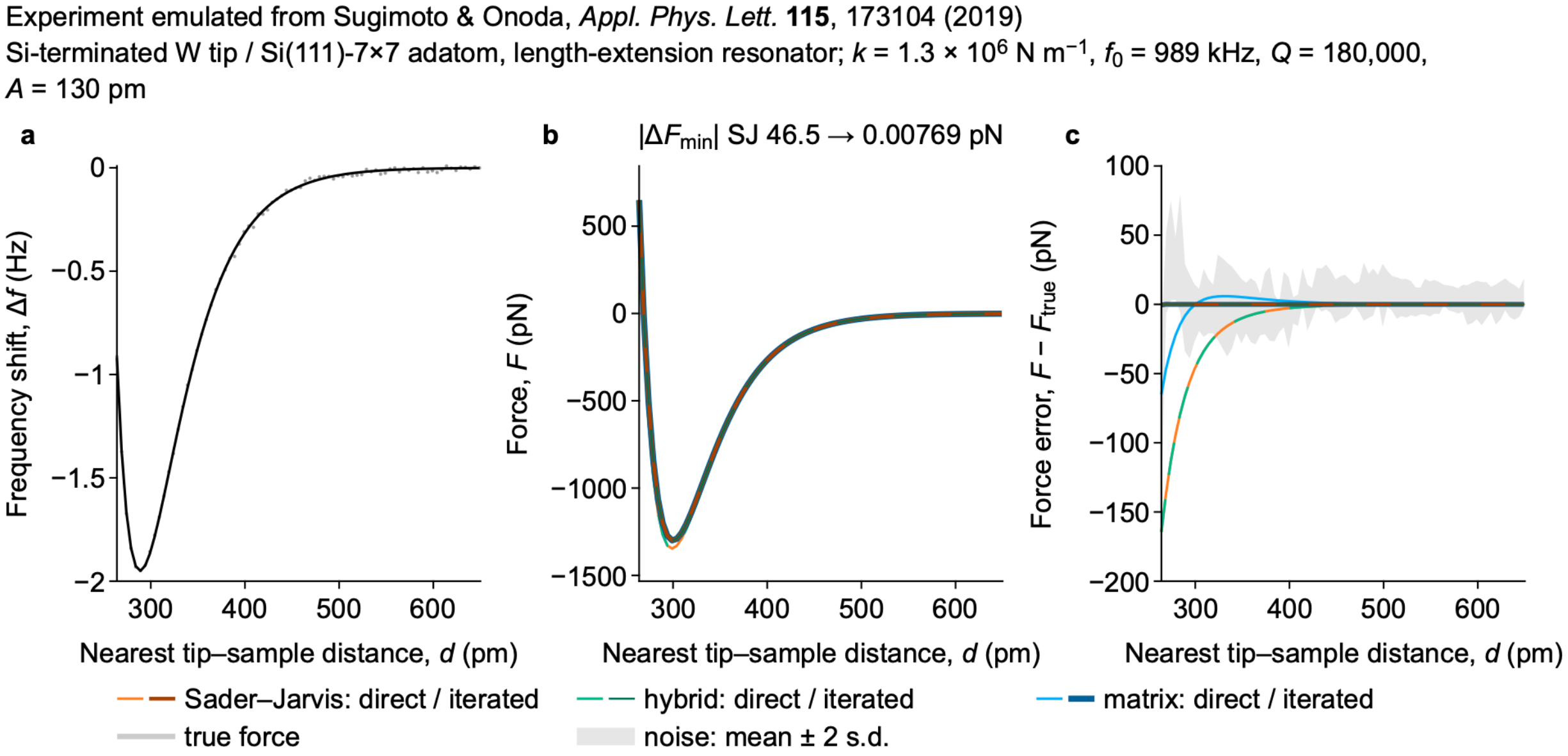

**Fig. R193 | Si-terminated W tip / Si(111)-7×7 adatom, length-extension resonator.** Panels as in Fig. R184. Experiment emulated from [R27]; $k = 1.3 \times 10^6$ N m$^{-1}$, $f_0$ = 989 kHz, $Q$ = 180,000, $A$ = 130 pm. Error of the force minimum without noise (SJ / hybrid / matrix): 46.5 / 46.5 / 0.12 pN direct, 0.0077 / 0.0077 / $4.4 \times 10^{-5}$ pN iterated.

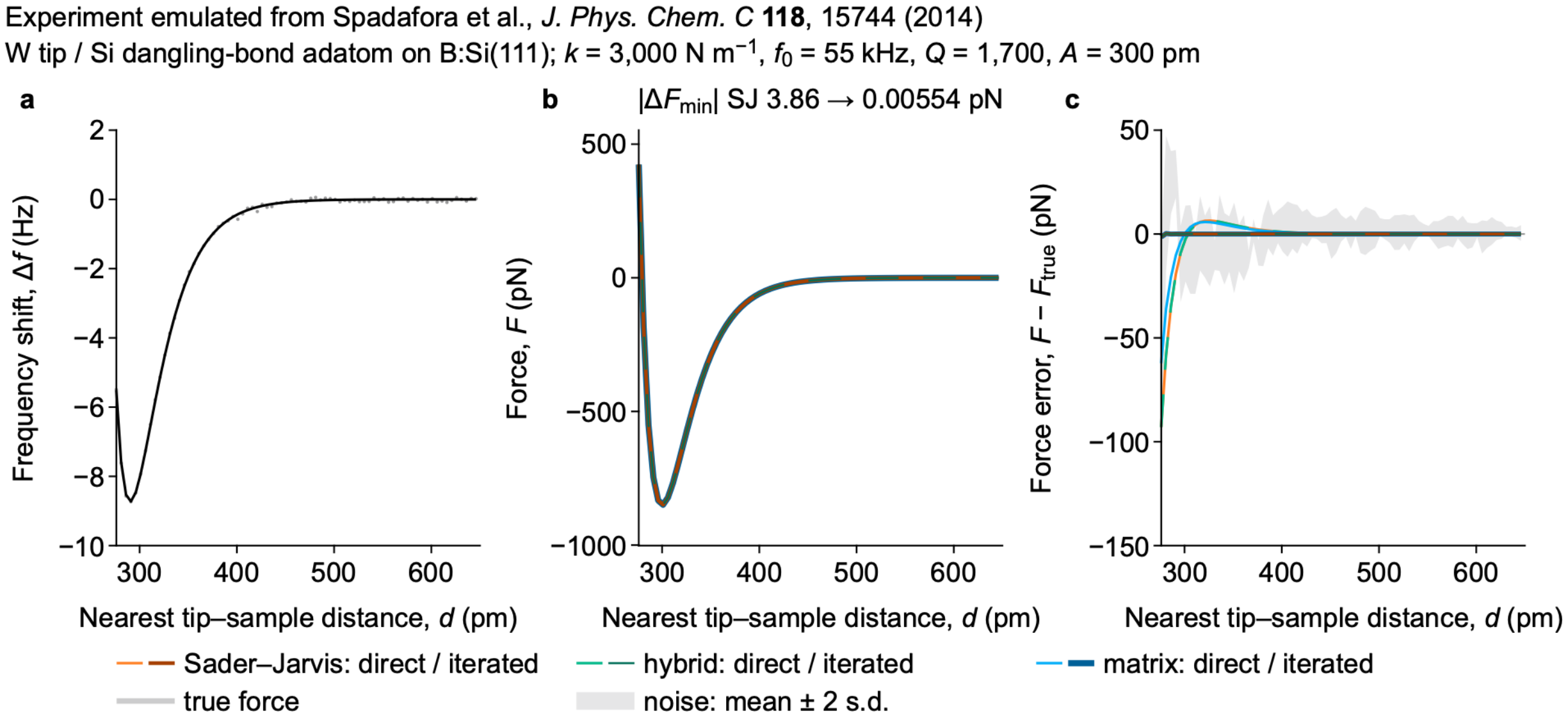

**Fig. R194 | W tip / Si dangling-bond adatom on B:Si(111).** Panels as in Fig. R184. Experiment emulated from [R65]; $k$ = 3,000 N m$^{-1}$, $f_0$ = 55 kHz, $Q$ = 1,700, $A$ = 300 pm. Error of the force minimum without noise (SJ / hybrid / matrix): 3.86 / 3.86 / 0.16 pN direct, 0.0055 / 0.0055 / 0.0053 pN iterated.

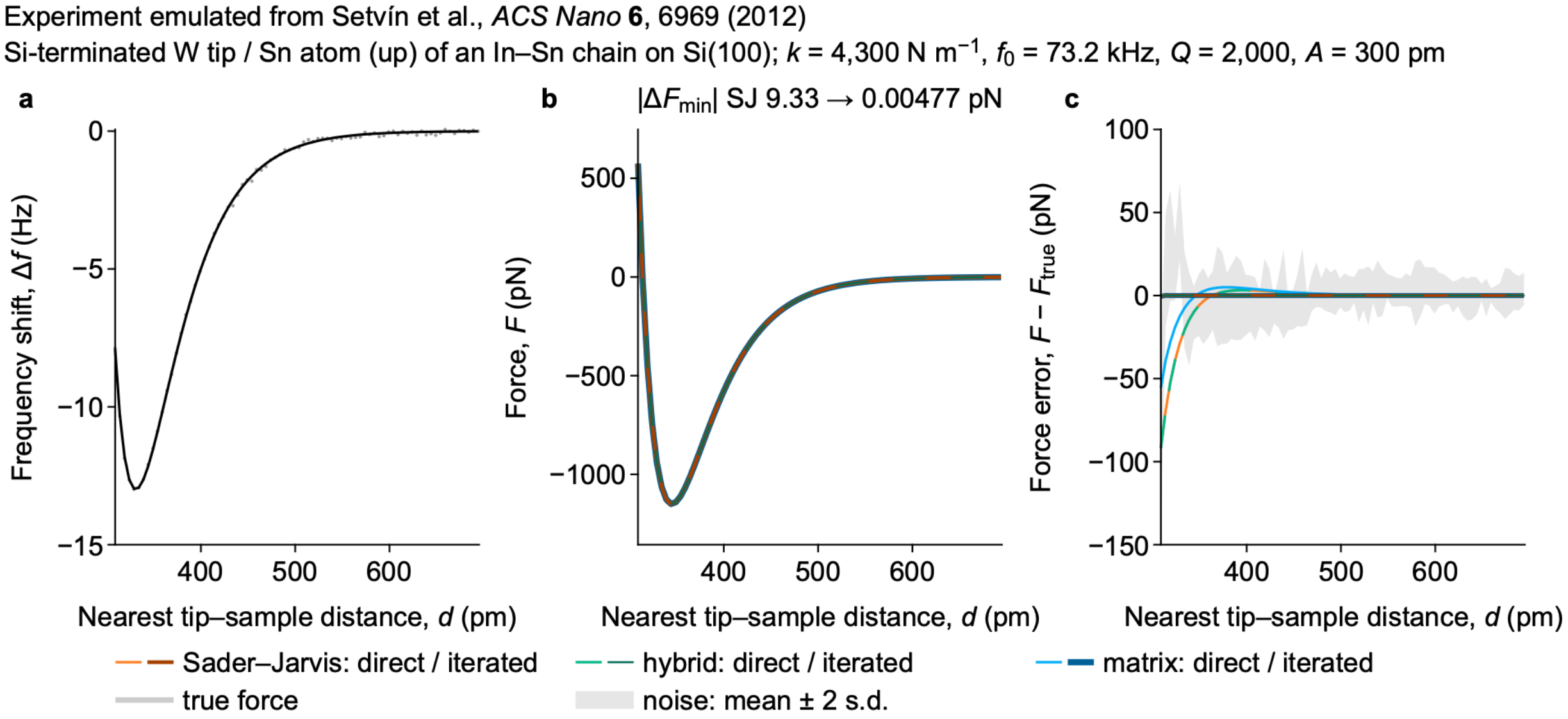

**Fig. R195 | Si-terminated W tip / Sn atom (up) of an In-Sn chain on Si(100).** Panels as in Fig. R184. Experiment emulated from [R66]; $k$ = 4,300 N $m^{-1}$, $f_0$ = 73.2 kHz, $Q$ = 2,000, $A$ = 300 pm. Error of the force minimum without noise (SJ / hybrid / matrix): 9.33 / 9.33 / 0.59 pN direct, 0.0048 / 0.0048 / $5.3×10^{-4}$ pN iterated.

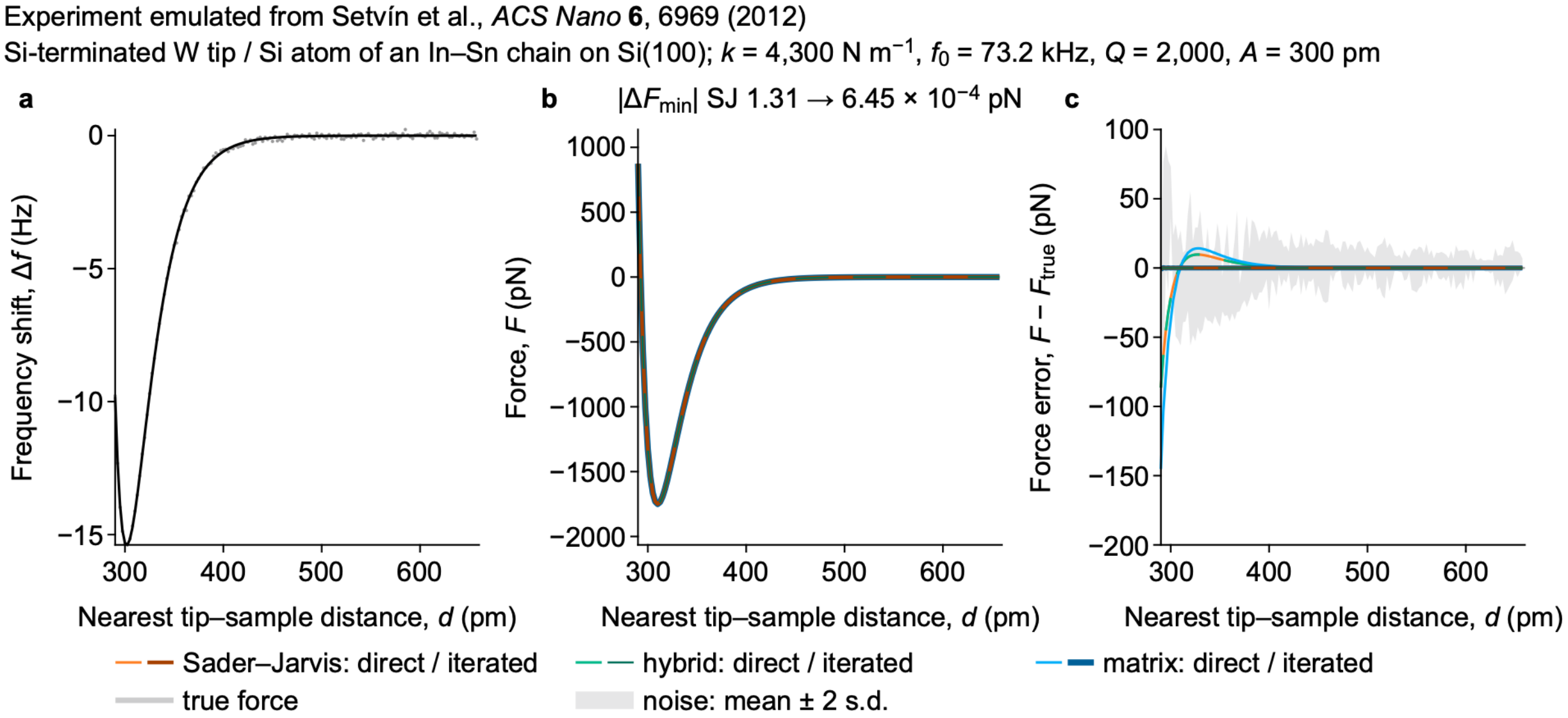

**Fig. R196 | Si-terminated W tip / Si atom of an In-Sn chain on Si(100).** Panels as in Fig. R184. Experiment emulated from [R66]; $k$ = 4,300 N $m^{-1}$, $f_0$ = 73.2 kHz, $Q$ = 2,000, $A$ = 300 pm. Error of the force minimum without noise (SJ / hybrid / matrix): 1.31 / 1.31 / 0.14 pN direct, $6.4×10^{-4}$ / $6.5×10^{-4}$ / 0.015 pN iterated.

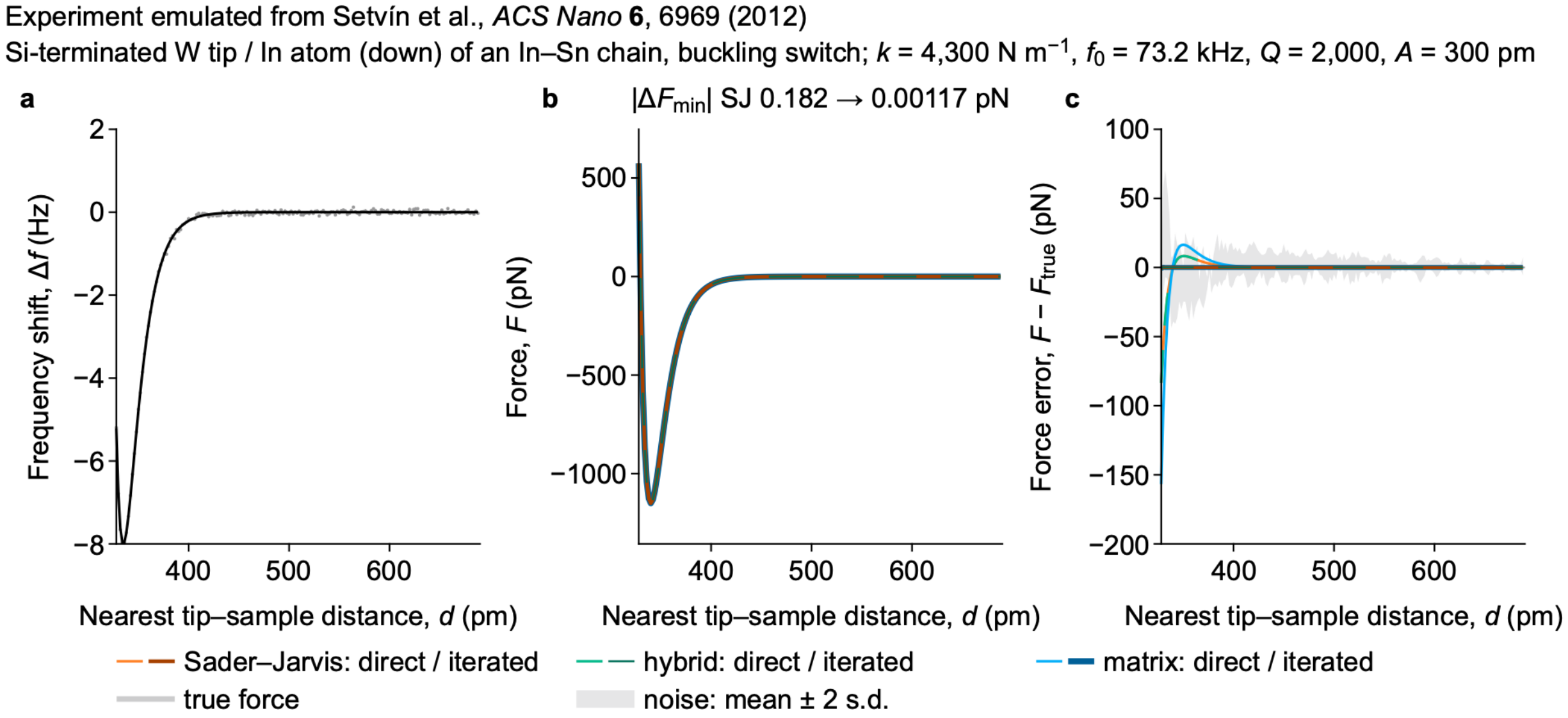

**Fig. R197 | Si-terminated W tip / In atom (down) of an In-Sn chain, buckling switch.** Panels as in Fig. R184. Experiment emulated from [R66]; $k$ = 4,300 N m$^{-1}$, $f_0$ = 73.2 kHz, $Q$ = 2,000, $A$ = 300 pm. Error of the force minimum without noise (SJ / hybrid / matrix): 0.18 / 0.18 / 1.76 pN direct, 0.0012 / 0.0012 / 0.0036 pN iterated.

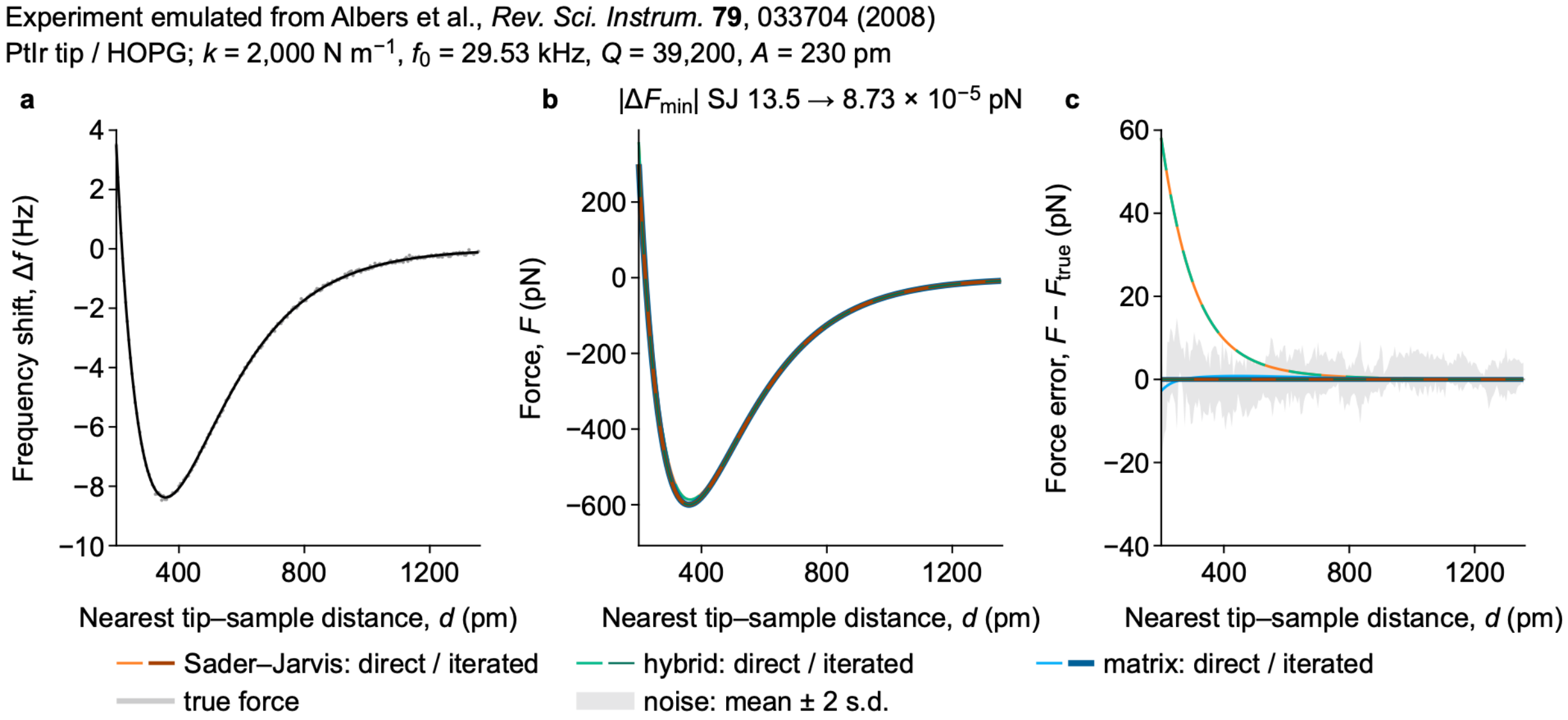

**Fig. R198 | PtIr tip / HOPG.** Panels as in Fig. R184. Experiment emulated from [R67]; $k$ = 2,000 N m$^{-1}$, $f_0$ = 29.53 kHz, $Q$ = 39,200, $A$ = 230 pm. Error of the force minimum without noise (SJ / hybrid / matrix): 13.5 / 13.5 / 0.7 pN direct, $8.7 \times 10^{-5}$ / $8.9 \times 10^{-5}$ / $8.5 \times 10^{-4}$ pN iterated.

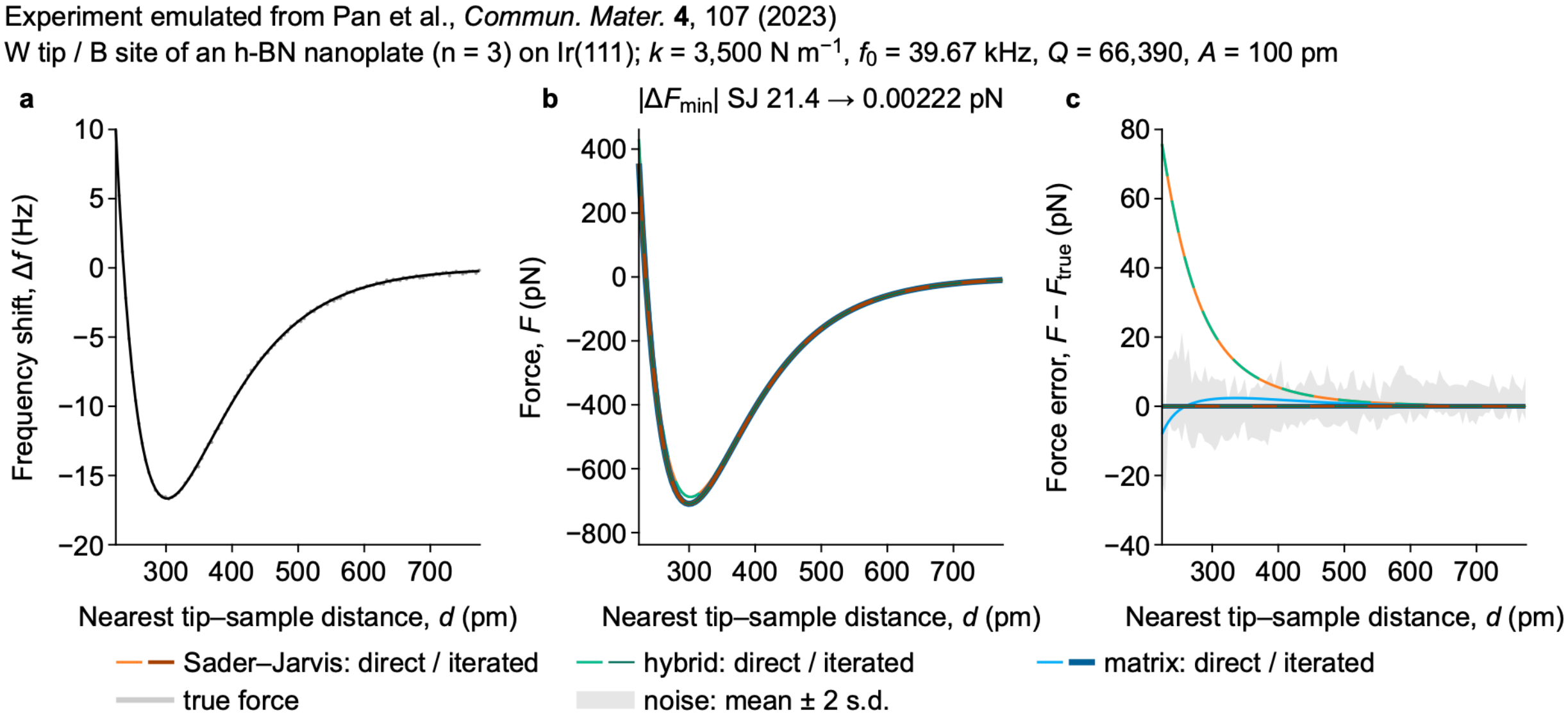

**Fig. R199 | W tip / B site of an h-BN nanoplate (n = 3) on Ir(111).** Panels as in Fig. R184. Experiment emulated from [R24]; $k$ = 3,500 N m$^{-1}$, $f_0$ = 39.67 kHz, $Q$ = 66,390, $A$ = 100 pm. Error of the force minimum without noise (SJ / hybrid / matrix): 21.4 / 21.5 / 2.05 pN direct, 0.0022 / 0.0022 / $1.9×10^{-4}$ pN iterated.

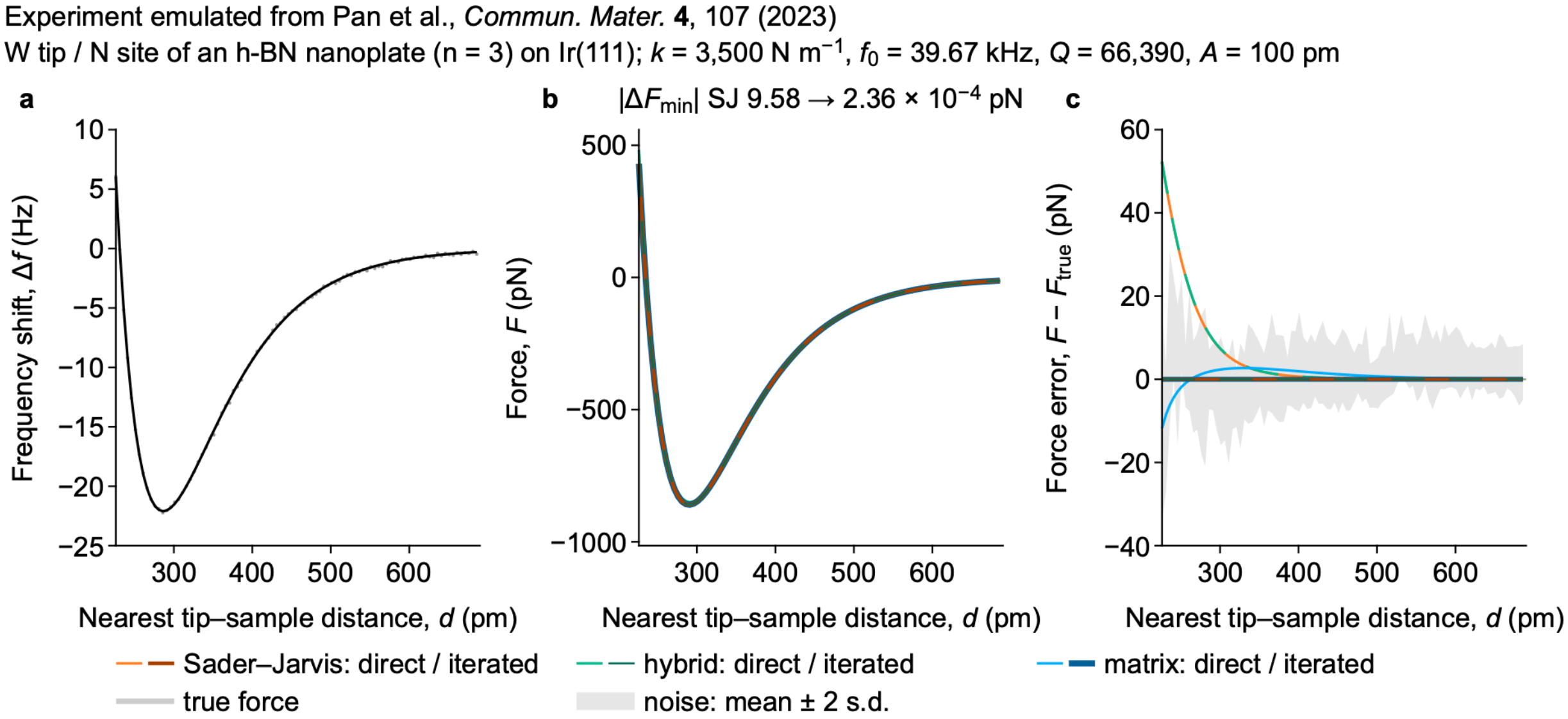

**Fig. R200 | W tip / N site of an h-BN nanoplate (n = 3) on Ir(111).** Panels as in Fig. R184. Experiment emulated from [R24]; $k$ = 3,500 N m$^{-1}$, $f_0$ = 39.67 kHz, $Q$ = 66,390, $A$ = 100 pm. Error of the force minimum without noise (SJ / hybrid / matrix): 9.58 / 9.66 / 1.99 pN direct, $2.4×10^{-4}$ / $2.2×10^{-4}$ / $2.3×10^{-4}$ pN iterated.

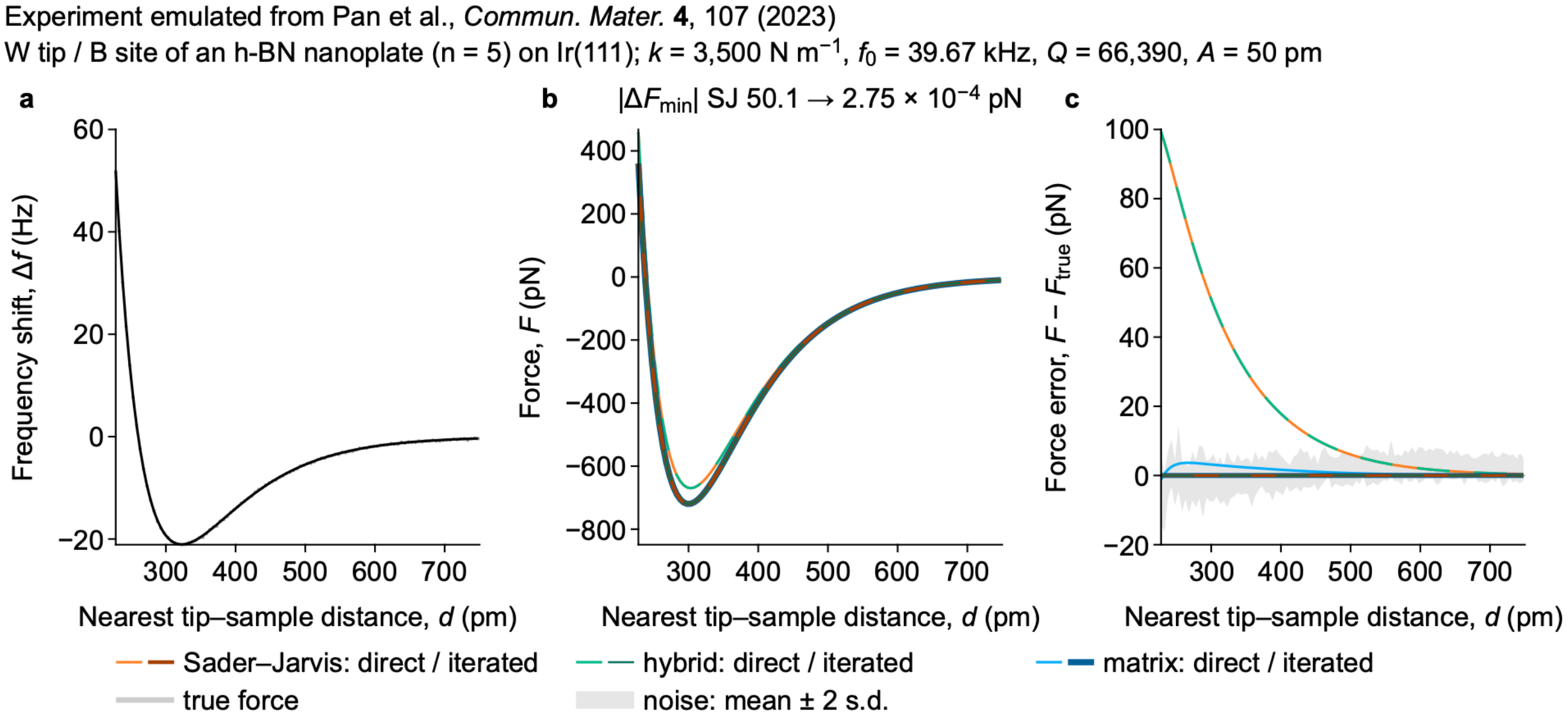

**Fig. R201 | W tip / B site of an h-BN nanoplate (n = 5) on Ir(111).** Panels as in Fig. R184. Experiment emulated from [R24]; $k$ = 3,500 N $m^{-1}$, $f_0$ = 39.67 kHz, $Q$ = 66,390, $A$ = 50 pm. Error of the force minimum without noise (SJ / hybrid / matrix): 50.1 / 50.2 / 3.17 pN direct, $2.8 \times 10^{-4}$ / $2.8 \times 10^{-4}$ / $2.8 \times 10^{-4}$ pN iterated.

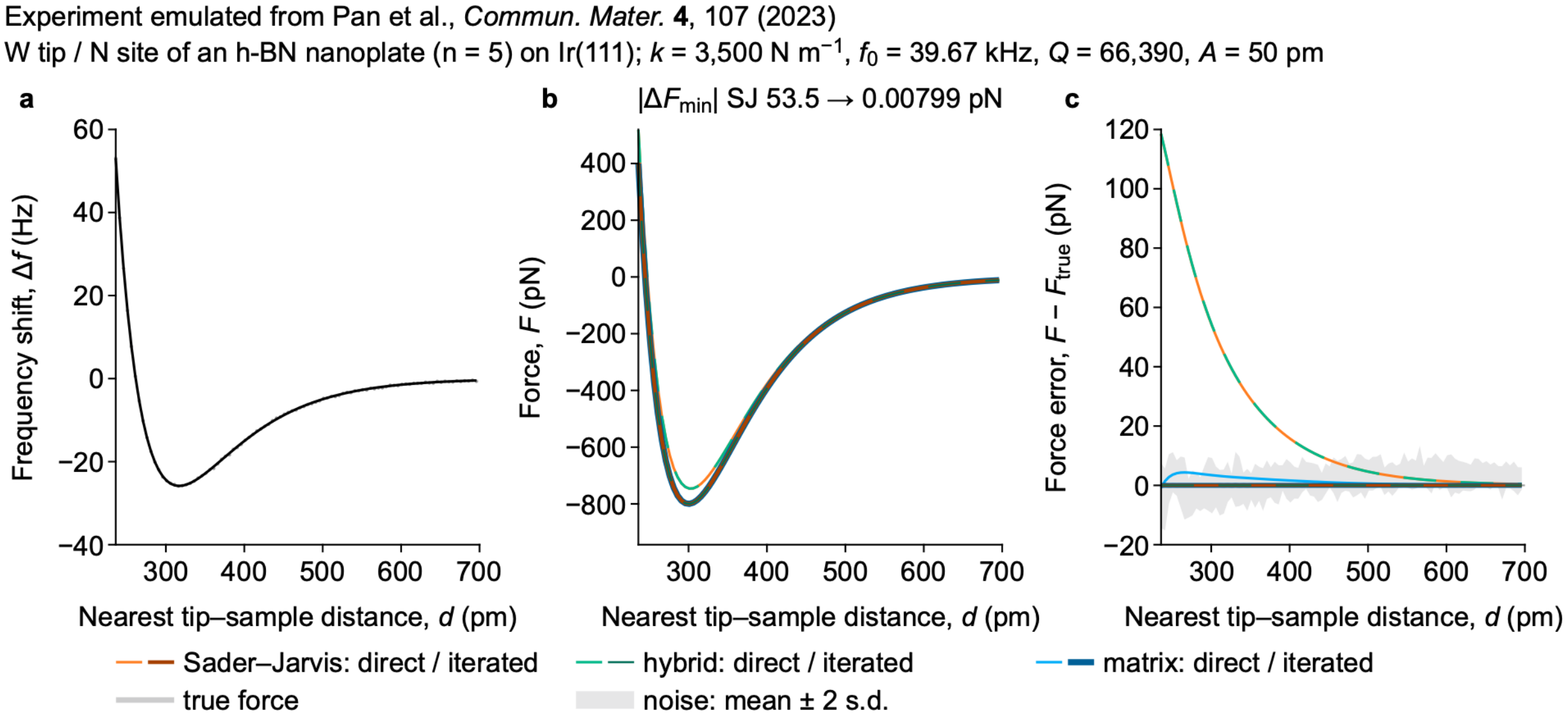

**Fig. R202 | W tip / N site of an h-BN nanoplate (n = 5) on Ir(111).** Panels as in Fig. R184. Experiment emulated from [R24]; $k$ = 3,500 N $m^{-1}$, $f_0$ = 39.67 kHz, $Q$ = 66,390, $A$ = 50 pm. Error of the force minimum without noise (SJ / hybrid / matrix): 53.5 / 53.7 / 3.46 pN direct, 0.008 / 0.008 / 0.01 pN iterated.

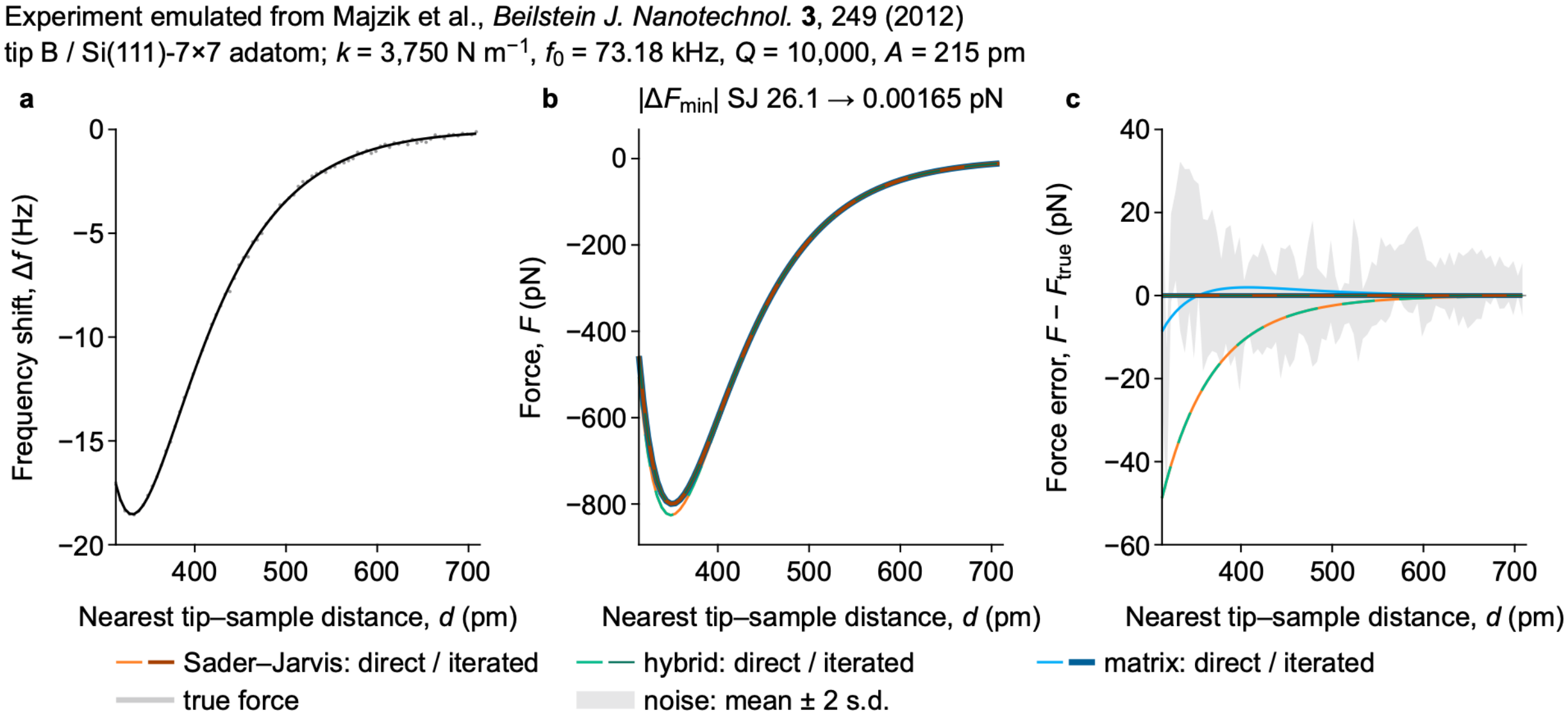

**Fig. R203 | Tip B / Si(111)-7×7 adatom.** Panels as in Fig. R184. Experiment emulated from [R15]; $k$ = 3,750 N m$^{-1}$, $f_0$ = 73.18 kHz, $Q$ = 10,000, $A$ = 215 pm. Error of the force minimum without noise (SJ / hybrid / matrix): 26.1 / 26.1 / 0.34 pN direct, 0.0016 / 0.0017 / $2.3×10^{-4}$ pN iterated.

## R4.2 Ionic Crystals and Oxides

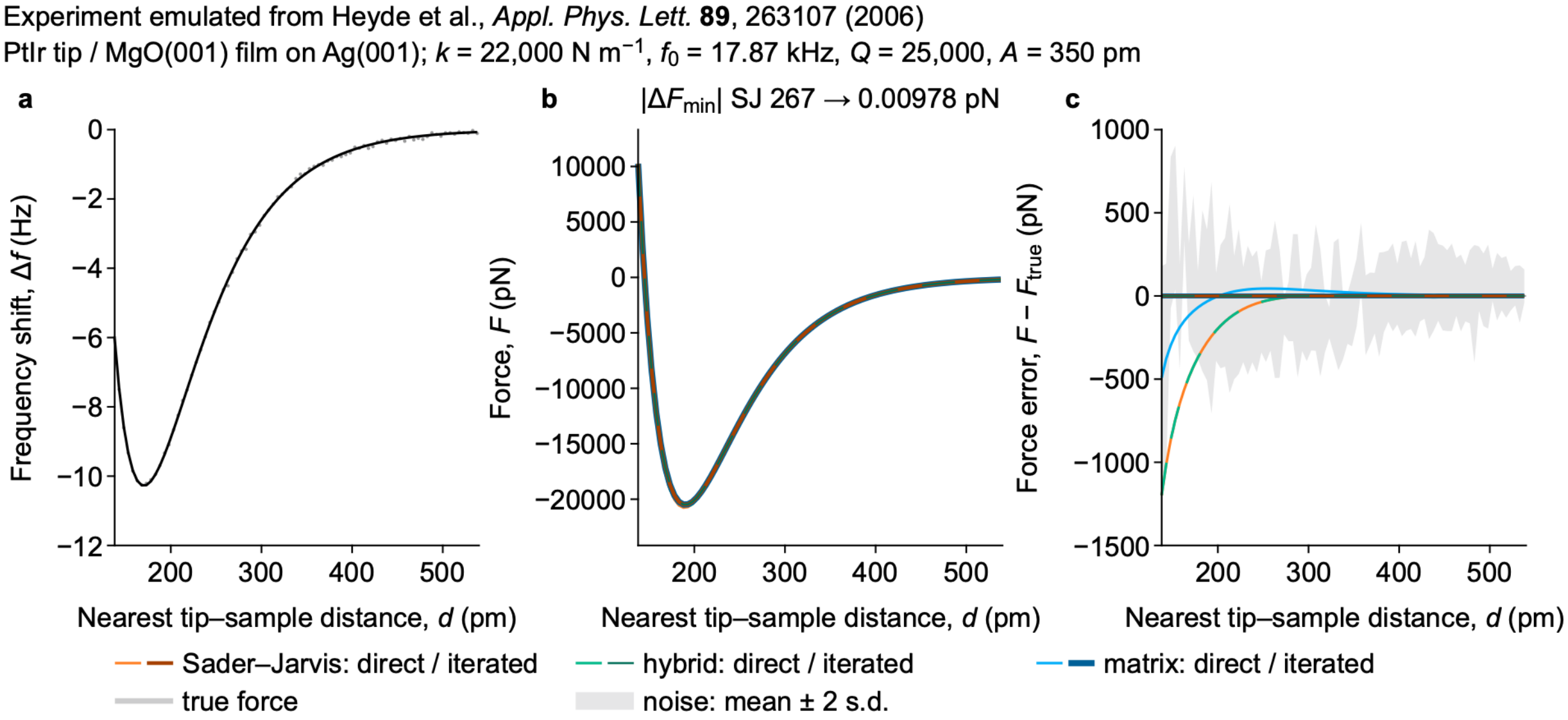

**Fig. R204 | PtIr tip / MgO(001) film on Ag(001).** Panels as in Fig. R184. Experiment emulated from [R68]; $k$ = 22,000 N m$^{-1}$, $f_0$ = 17.87 kHz, $Q$ = 25,000, $A$ = 350 pm. Error of the force minimum without noise (SJ / hybrid / matrix): 267 / 266 / 27.7 pN direct, 0.0098 / 0.0098 / 0.0097 pN iterated.

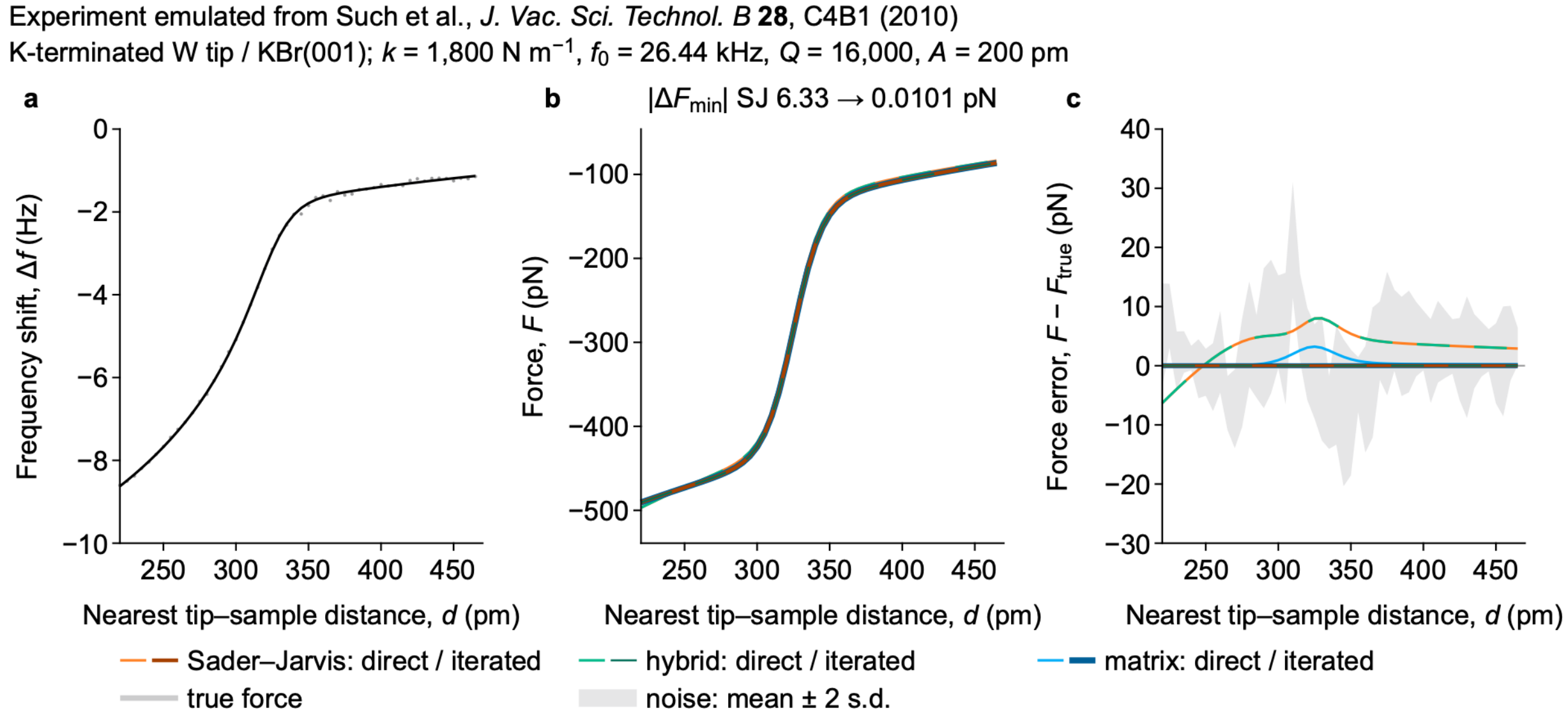

**Fig. R205 | K-terminated W tip / KBr(001).** Panels as in Fig. R184. Experiment emulated from [R69]; $k$ = 1,800 N m$^{-1}$, $f_0$ = 26.44 kHz, $Q$ = 16,000, $A$ = 200 pm. Error of the force minimum without noise (SJ / hybrid / matrix): 6.33 / 6.32 / 0.14 pN direct, 0.01 / 0.01 / $7.4×10^{-4}$ pN iterated.

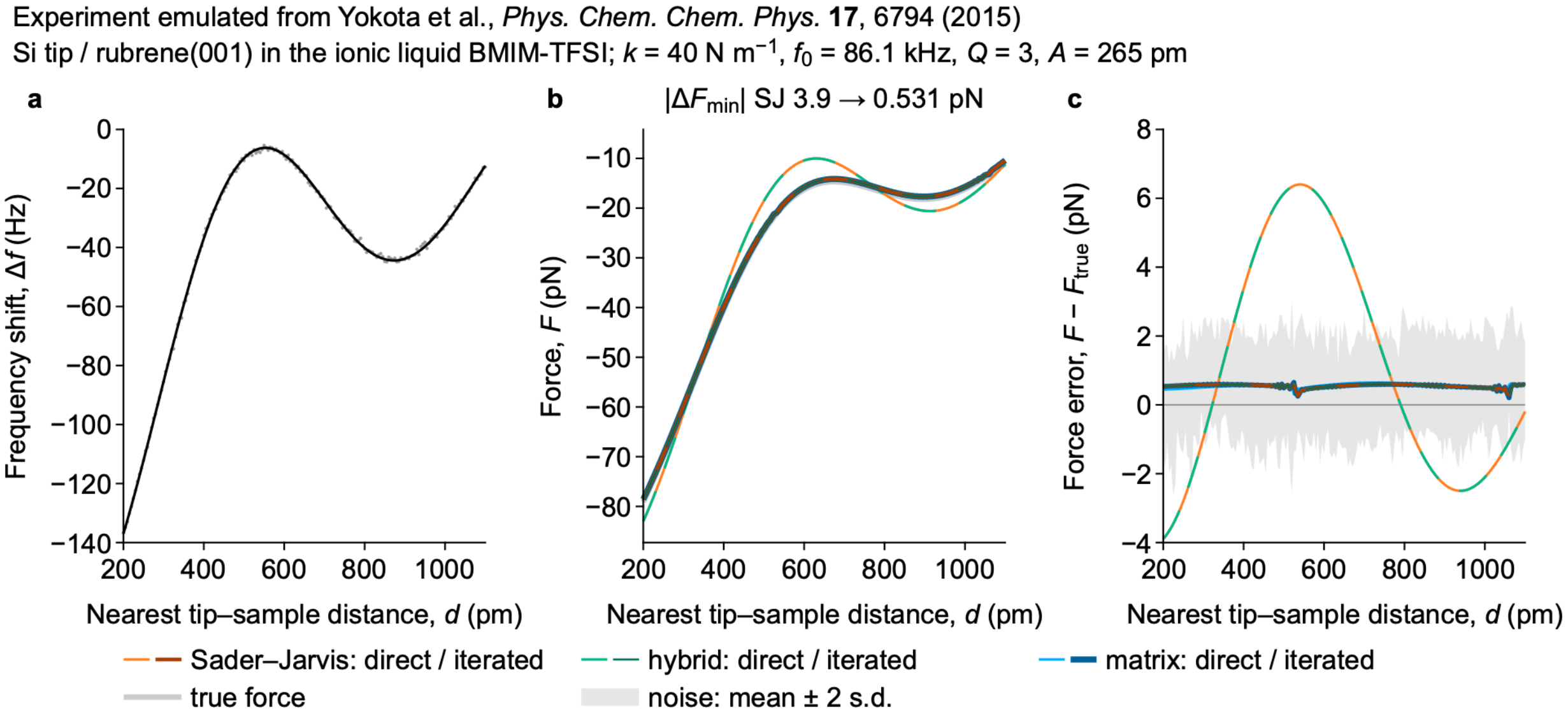

**Fig. R206 | Si tip / rubrene(001) in the ionic liquid BMIM-TFSI.** Panels as in Fig. R184. Experiment emulated from [R49]; $k$ = 40 N m$^{-1}$, $f_0$ = 86.1 kHz, $Q$ = 3, $A$ = 265 pm. Error of the force minimum without noise (SJ / hybrid / matrix): 3.90 / 3.89 / 0.44 pN direct, 0.53 / 0.53 / 0.53 pN iterated.

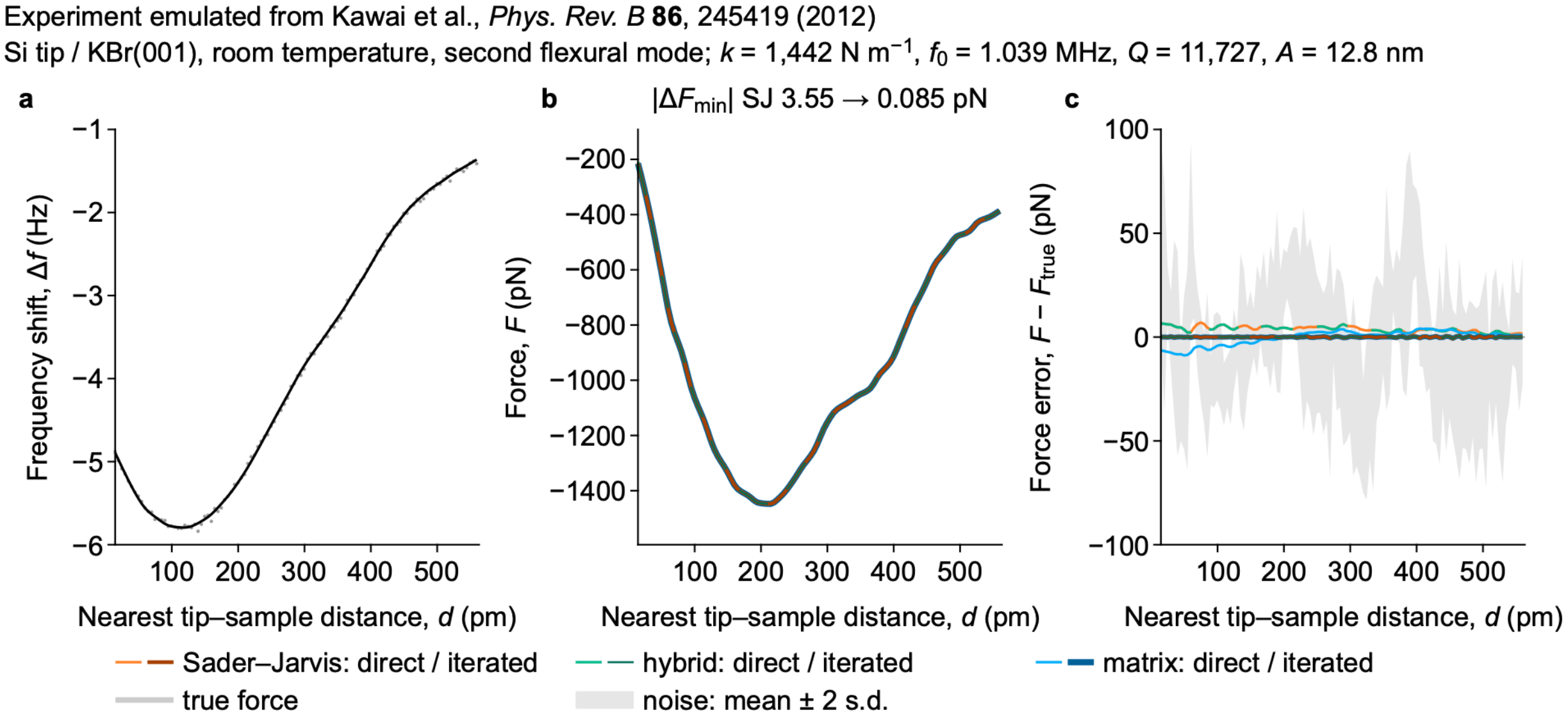

**Fig. R207 | Si tip / KBr(001), room temperature, second flexural mode.** Panels as in Fig. R184. Experiment emulated from [R70]; $k$ = 1,442 N m$^{-1}$, $f_0$ = 1.039 MHz, $Q$ = 11,727, $A$ = 12.8 nm. Error of the force minimum without noise (SJ / hybrid / matrix): 3.55 / 3.55 / 0.086 pN direct, 0.085 / 0.085 / 0.03 pN iterated.

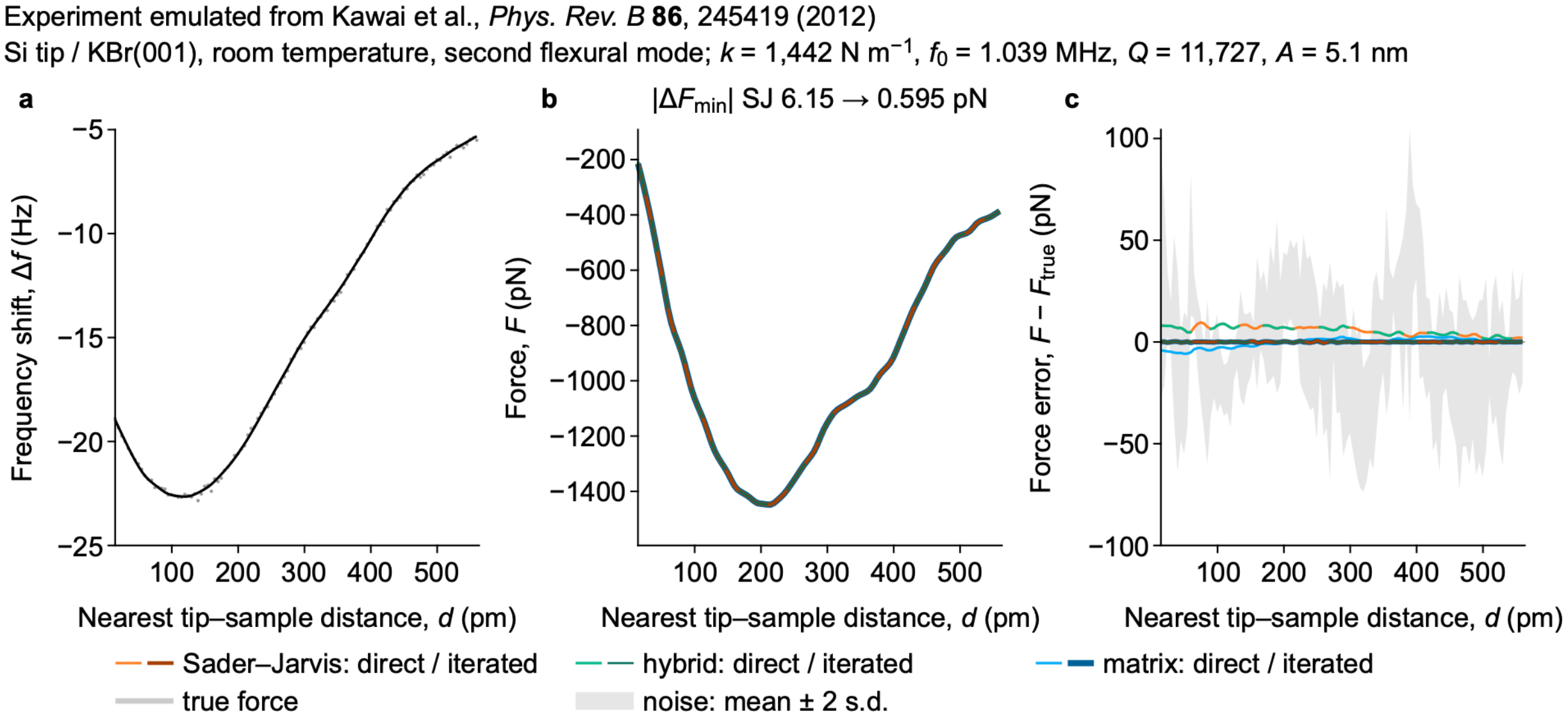

**Fig. R208 | Si tip / KBr(001), room temperature, second flexural mode.** Panels as in Fig. R184. Experiment emulated from [R70]; $k$ = 1,442 N m$^{-1}$, $f_0$ = 1.039 MHz, $Q$ = 11,727, $A$ = 5.1 nm. Error of the force minimum without noise (SJ / hybrid / matrix): 6.15 / 6.15 / 0.19 pN direct, 0.59 / 0.59 / 0.54 pN iterated.

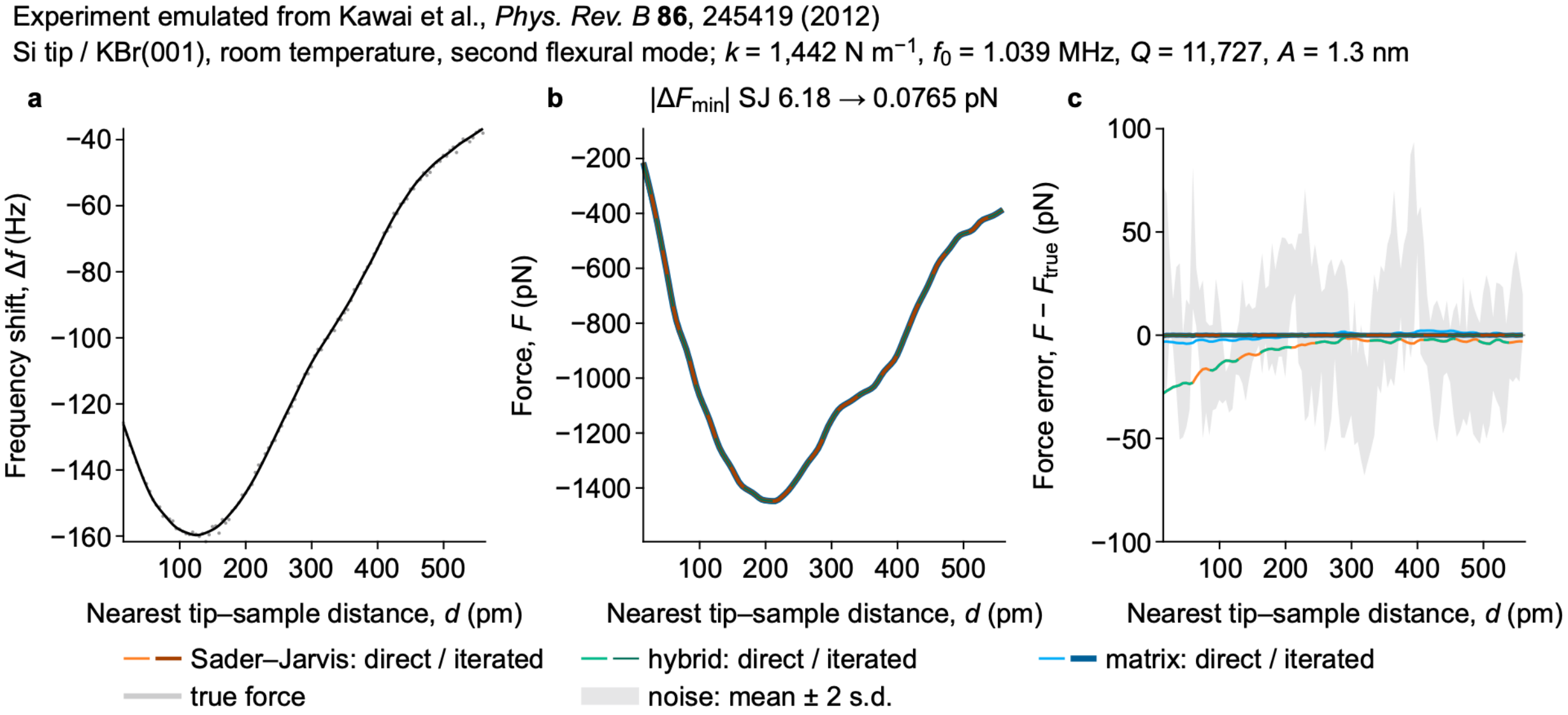

**Fig. R209 | Si tip / KBr(001), room temperature, second flexural mode.** Panels as in Fig. R184. Experiment emulated from [R70]; $k$ = 1,442 N m$^{-1}$, $f_0$ = 1.039 MHz, $Q$ = 11,727, $A$ = 1.3 nm. Error of the force minimum without noise (SJ / hybrid / matrix): 6.18 / 6.17 / 0.68 pN direct, 0.077 / 0.077 / 0.16 pN iterated.

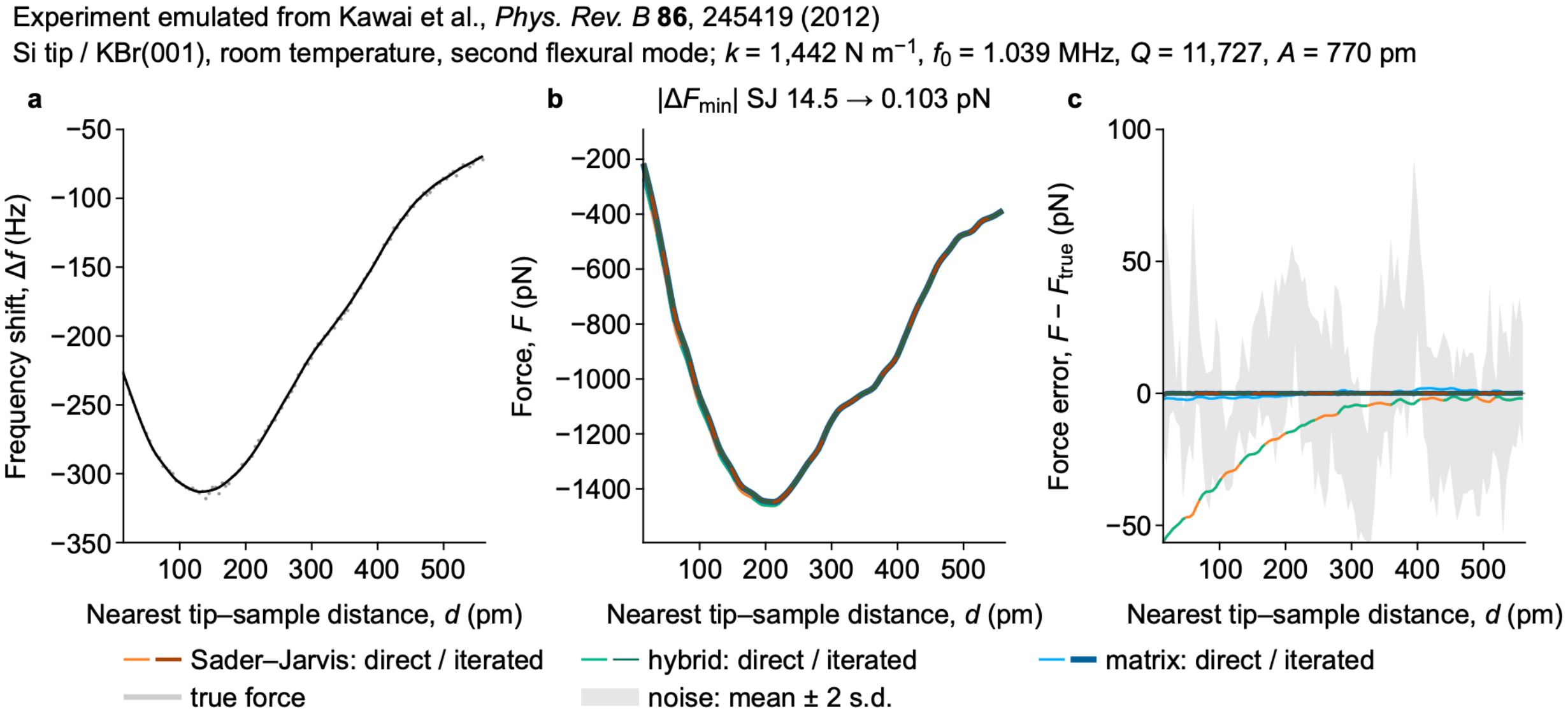

**Fig. R210 | Si tip / KBr(001), room temperature, second flexural mode.** Panels as in Fig. R184. Experiment emulated from [R70]; $k$ = 1,442 N m$^{-1}$, $f_0$ = 1.039 MHz, $Q$ = 11,727, $A$ = 770 pm. Error of the force minimum without noise (SJ / hybrid / matrix): 14.5 / 14.5 / 0.88 pN direct, 0.1 / 0.1 / 0.16 pN iterated.

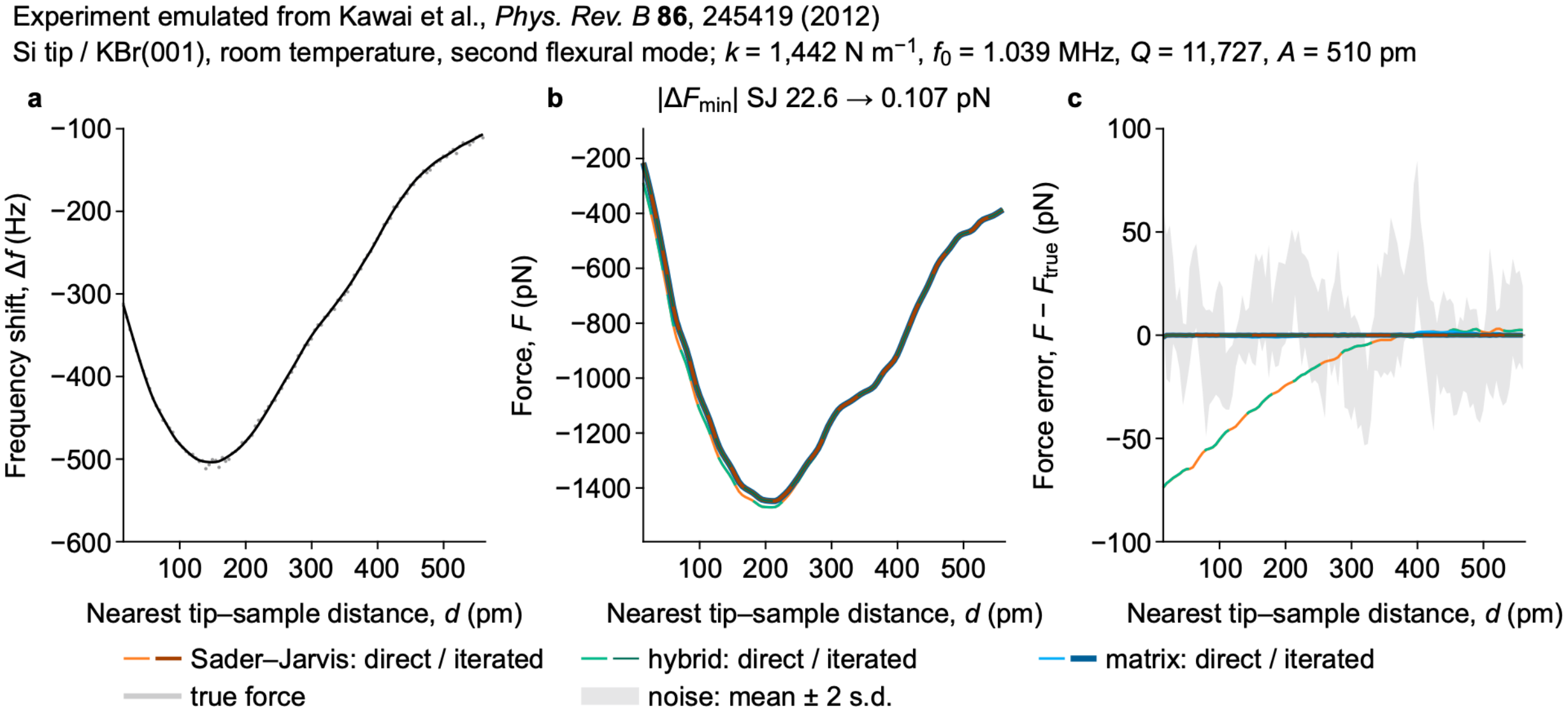

**Fig. R211 | Si tip / KBr(001), room temperature, second flexural mode.** Panels as in Fig. R184. Experiment emulated from [R70]; $k$ = 1,442 N m$^{-1}$, $f_0$ = 1.039 MHz, $Q$ = 11,727, $A$ = 510 pm. Error of the force minimum without noise (SJ / hybrid / matrix): 22.6 / 22.6 / 0.9 pN direct, 0.11 / 0.11 / 0.15 pN iterated.

## R4.3 Metal Tip over CO

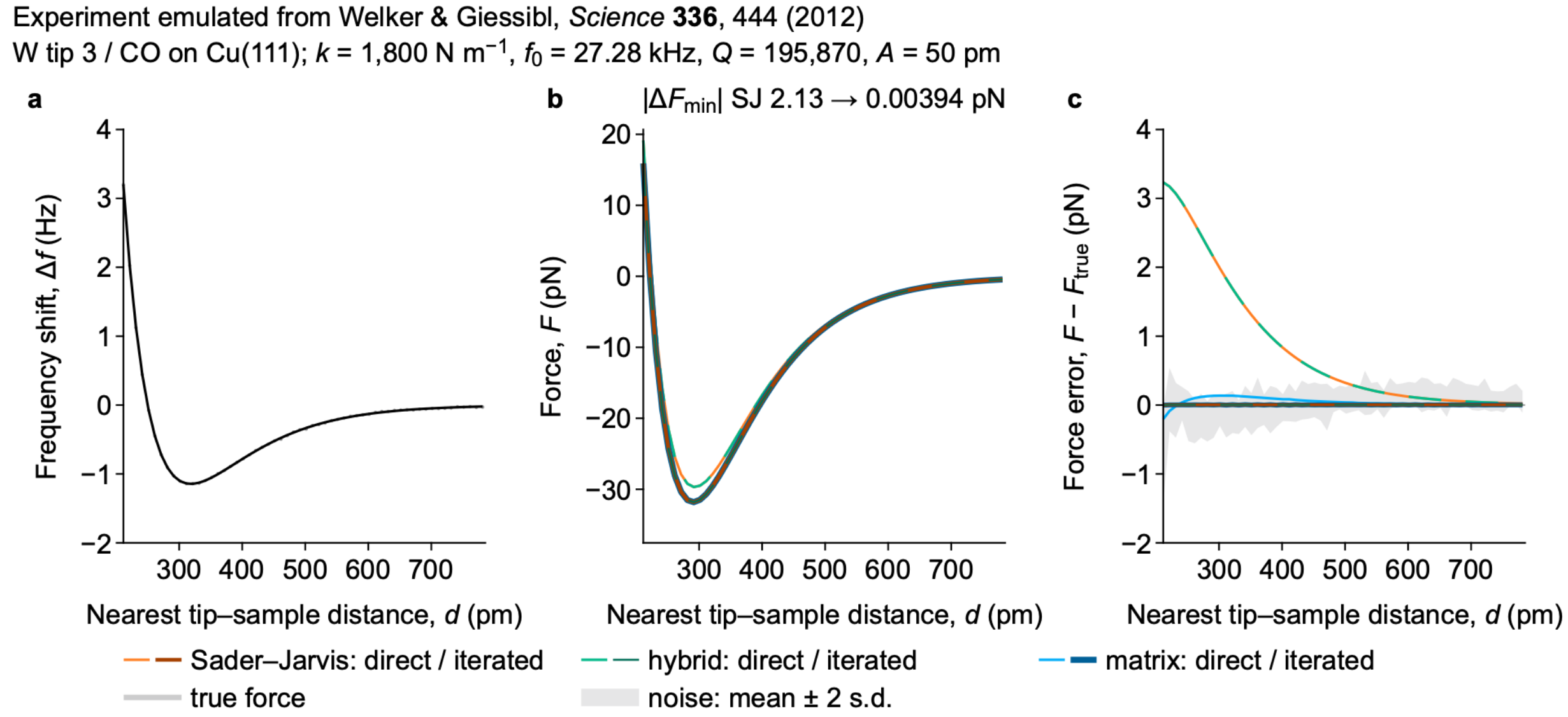

**Fig. R212 | W tip 3 / CO on Cu(111).** Panels as in Fig. R184. Experiment emulated from [R5]; $k$ = 1,800 N m$^{-1}$, $f_0$ = 27.28 kHz, $Q$ = 195,870, $A$ = 50 pm. Error of the force minimum without noise (SJ / hybrid / matrix): 2.13 / 2.13 / 0.13 pN direct, 0.0039 / 0.0039 / $9.5 \times 10^{-4}$ pN iterated.

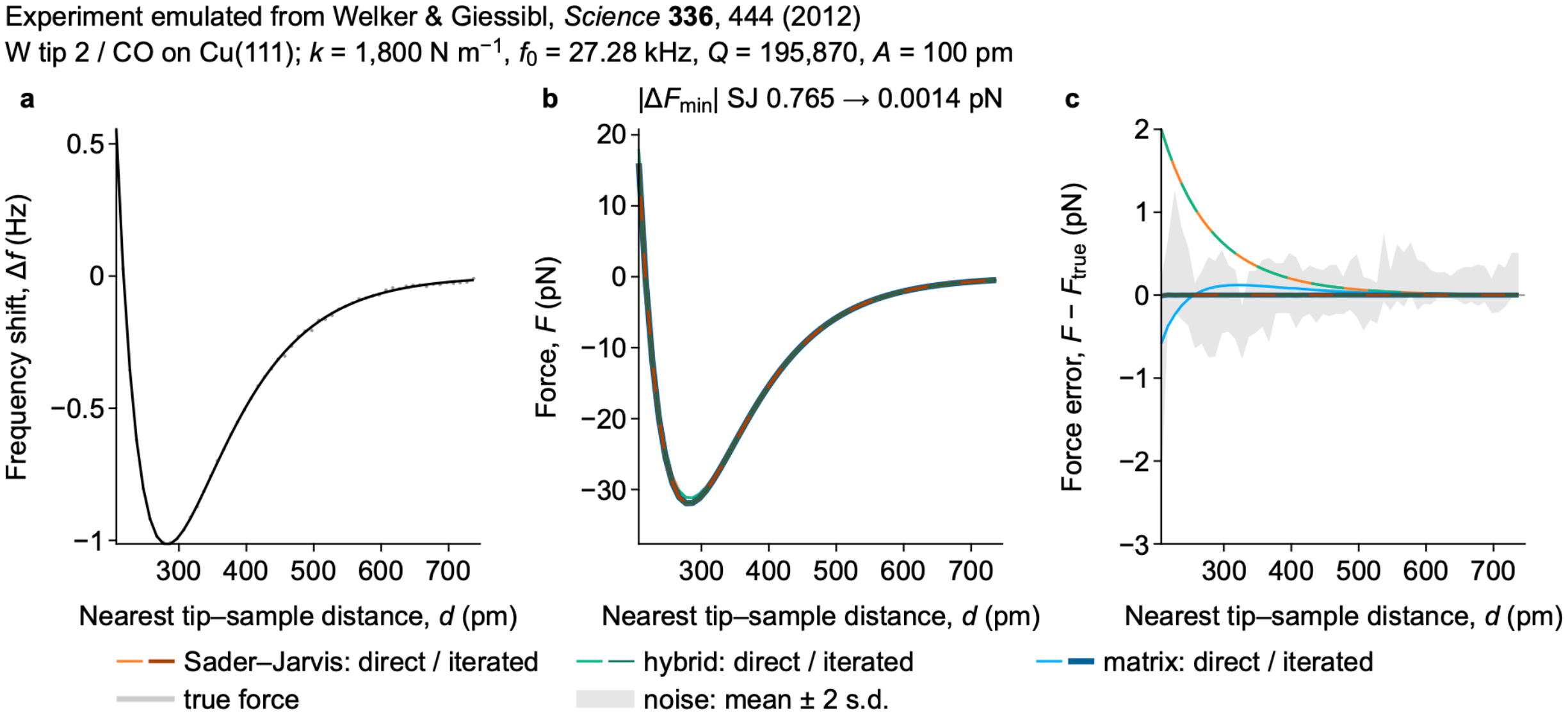

**Fig. R213 | W tip 2 / CO on Cu(111).** Panels as in Fig. R184. Experiment emulated from [R5]; $k$ = 1,800 N m$^{-1}$, $f_0$ = 27.28 kHz, $Q$ = 195,870, $A$ = 100 pm. Error of the force minimum without noise (SJ / hybrid / matrix): 0.77 / 0.77 / 0.089 pN direct, 0.0014 / 0.0014 / 0.0011 pN iterated.

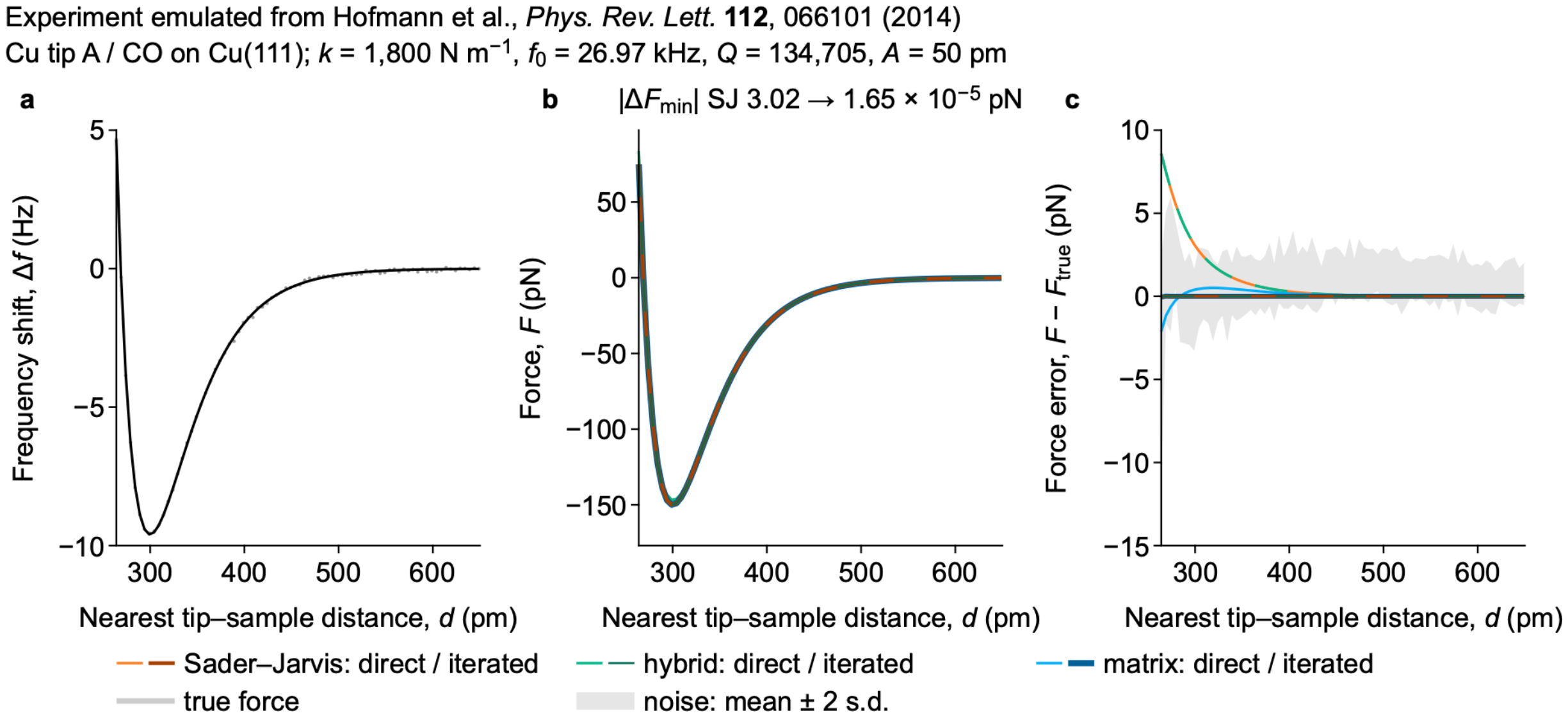

**Fig. R214 | Cu tip A / CO on Cu(111).** Panels as in Fig. R184. Experiment emulated from [R71]; $k$ = 1,800 N m$^{-1}$, $f_0$ = 26.97 kHz, $Q$ = 134,705, $A$ = 50 pm. Error of the force minimum without noise (SJ / hybrid / matrix): 3.02 / 3.03 / 0.41 pN direct, $1.7×10^{-5}$ / $1.6×10^{-5}$ / $5.8×10^{-5}$ pN iterated.

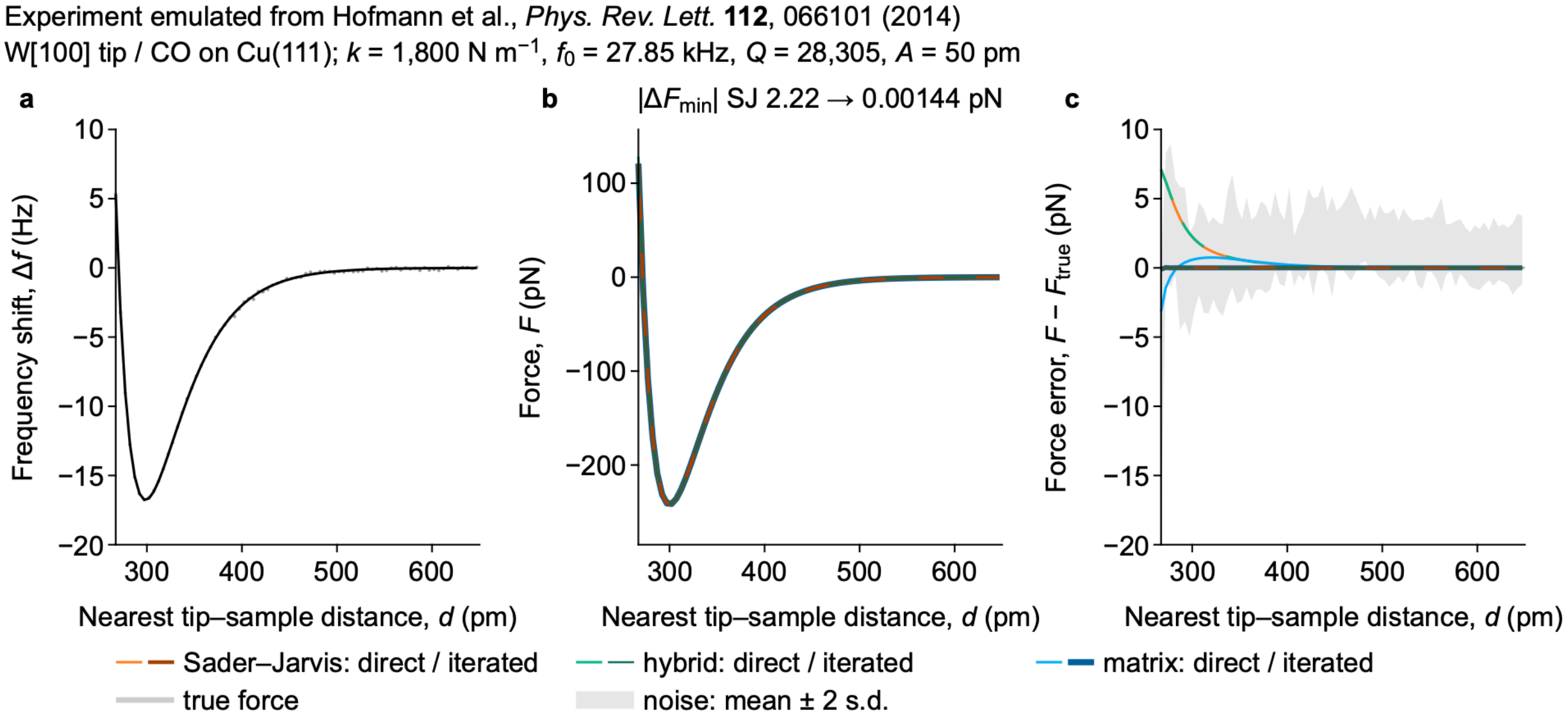

**Fig. R215 | W[100] tip / CO on Cu(111).** Panels as in Fig. R184. Experiment emulated from [R71]; $k$ = 1,800 N m$^{-1}$, $f_0$ = 27.85 kHz, $Q$ = 28,305, $A$ = 50 pm. Error of the force minimum without noise (SJ / hybrid / matrix): 2.22 / 2.24 / 0.58 pN direct, 0.0014 / 0.0014 / 0.0013 pN iterated.

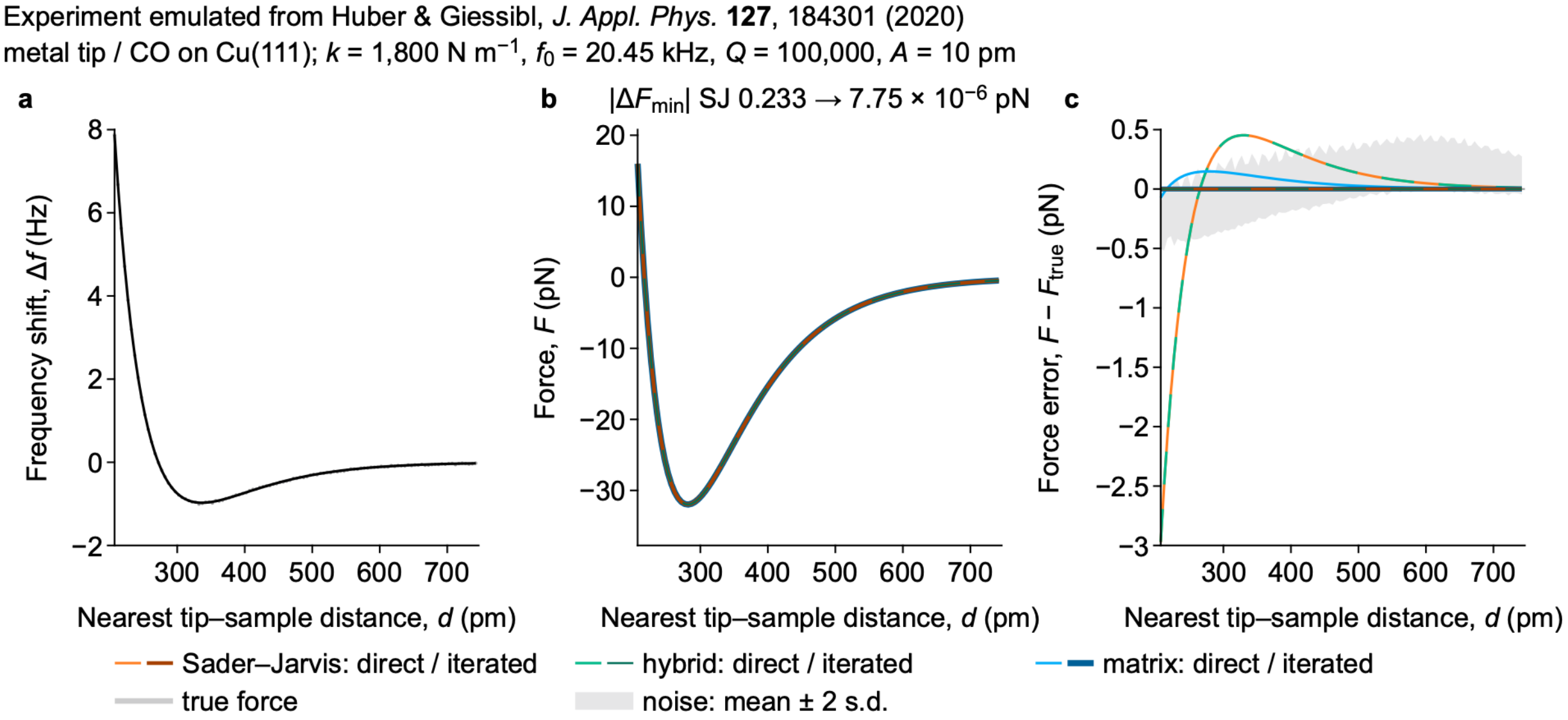

**Fig. R216 | Metal tip / CO on Cu(111).** Panels as in Fig. R184. Experiment emulated from [R20]; $k$ = 1,800 N m$^{-1}$, $f_0$ = 20.45 kHz, $Q$ = 100,000, $A$ = 10 pm. Error of the force minimum without noise (SJ / hybrid / matrix): 0.23 / 0.23 / 0.15 pN direct, $7.8 \times 10^{-6}$ / $7.8 \times 10^{-6}$ / $2.1 \times 10^{-6}$ pN iterated.

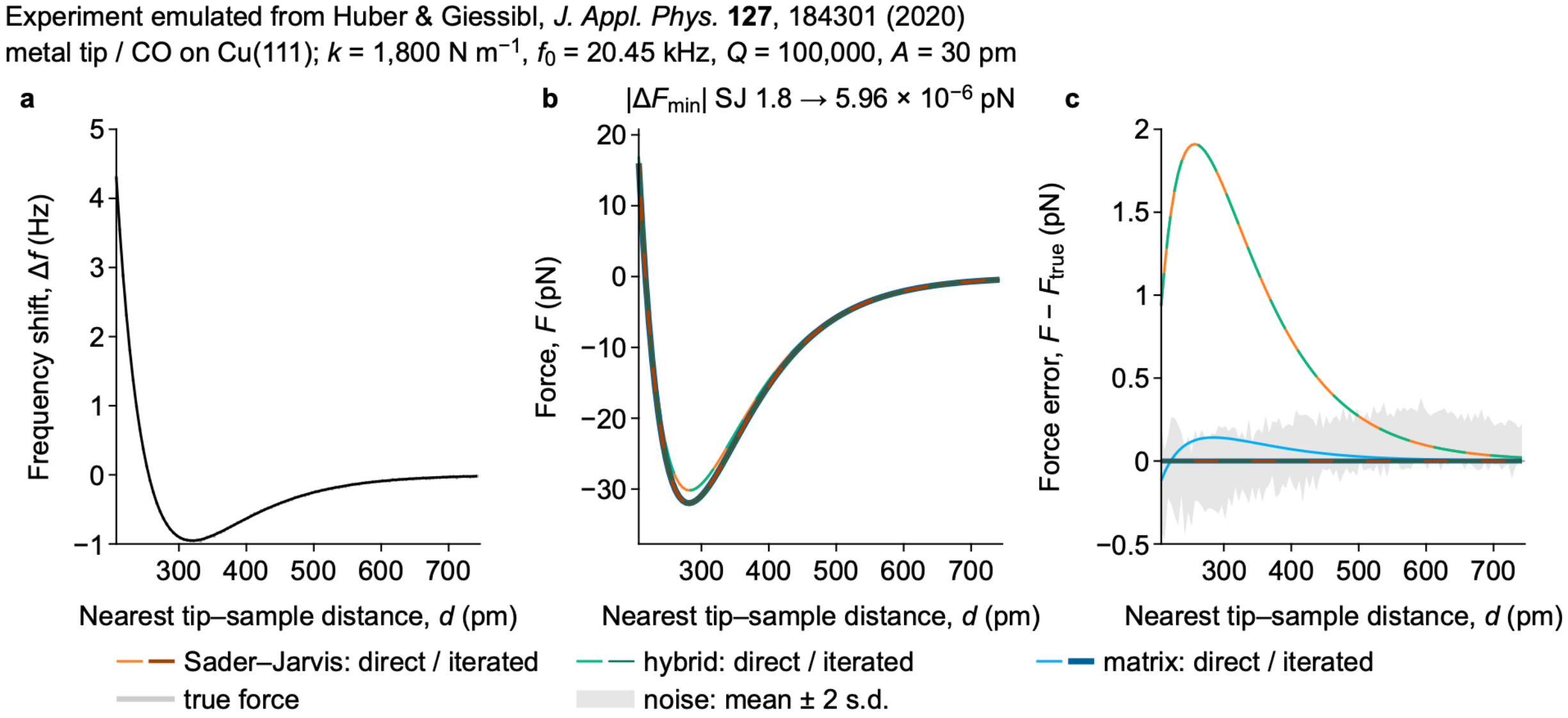

**Fig. R217 | Metal tip / CO on Cu(111).** Panels as in Fig. R184. Experiment emulated from [R20]; $k$ = 1,800 N m$^{-1}$, $f_0$ = 20.45 kHz, $Q$ = 100,000, $A$ = 30 pm. Error of the force minimum without noise (SJ / hybrid / matrix): 1.80 / 1.80 / 0.14 pN direct, $6.0×10^{-6}$ / $6.0×10^{-6}$ / $6.8×10^{-6}$ pN iterated.

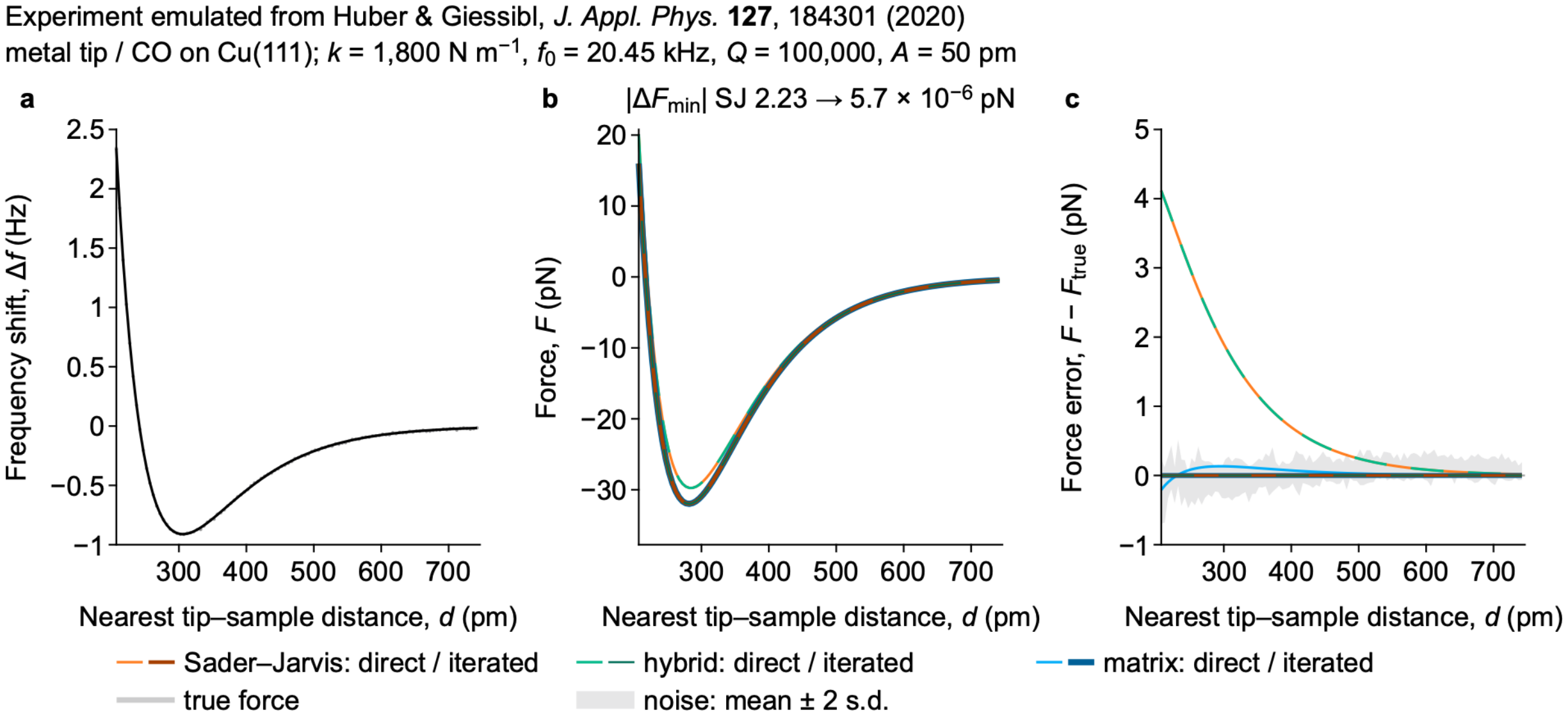

**Fig. R218 | Metal tip / CO on Cu(111).** Panels as in Fig. R184. Experiment emulated from [R20]; $k$ = 1,800 N m$^{-1}$, $f_0$ = 20.45 kHz, $Q$ = 100,000, $A$ = 50 pm. Error of the force minimum without noise (SJ / hybrid / matrix): 2.23 / 2.23 / 0.13 pN direct, $5.7×10^{-6}$ / $5.7×10^{-6}$ / $6.1×10^{-6}$ pN iterated.

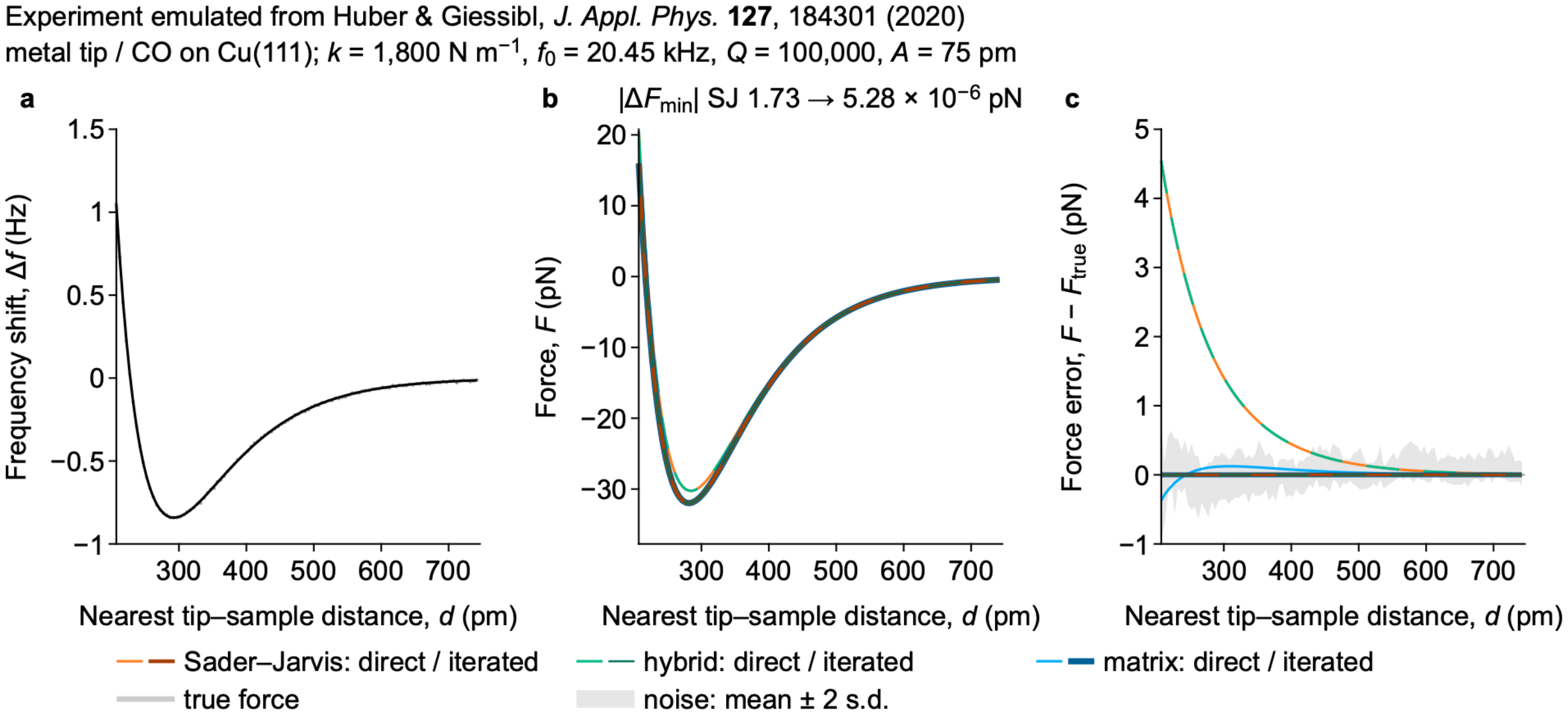

**Fig. R219 | Metal tip / CO on Cu(111).** Panels as in Fig. R184. Experiment emulated from [R20]; $k$ = 1,800 N m$^{-1}$, $f_0$ = 20.45 kHz, $Q$ = 100,000, $A$ = 75 pm. Error of the force minimum without noise (SJ / hybrid / matrix): 1.73 / 1.73 / 0.11 pN direct, $5.3×10^{-6}$ / $5.3×10^{-6}$ / $7.7×10^{-6}$ pN iterated.

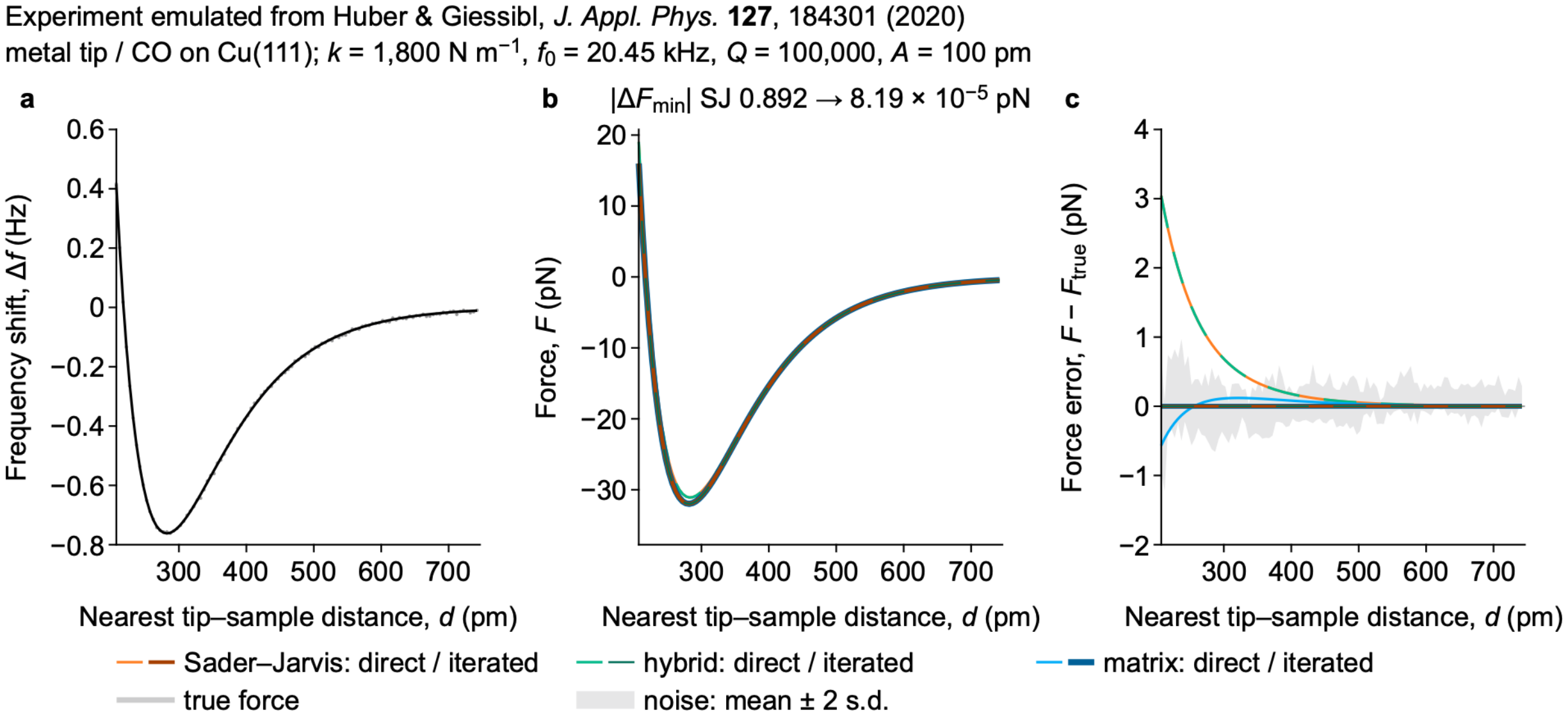

**Fig. R220 | Metal tip / CO on Cu(111).** Panels as in Fig. R184. Experiment emulated from [R20]; $k$ = 1,800 N m$^{-1}$, $f_0$ = 20.45 kHz, $Q$ = 100,000, $A$ = 100 pm. Error of the force minimum without noise (SJ / hybrid / matrix): 0.89 / 0.89 / 0.087 pN direct, $8.2×10^{-5}$ / $8.2×10^{-5}$ / $1.0×10^{-5}$ pN iterated.

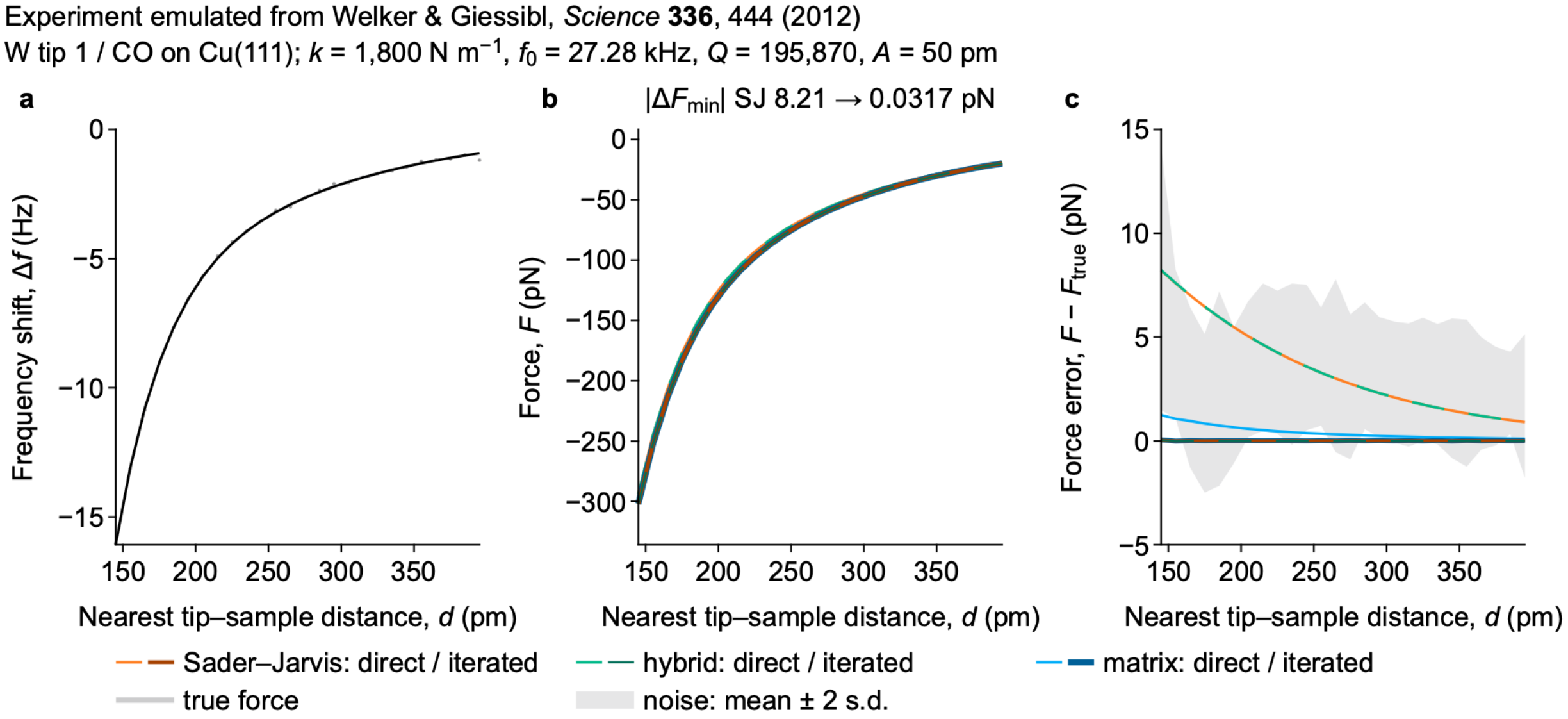

**Fig. R221 | W tip 1 / CO on Cu(111).** Panels as in Fig. R184. Experiment emulated from [R5]; $k$ = 1,800 N m$^{-1}$, $f_0$ = 27.28 kHz, $Q$ = 195,870, $A$ = 50 pm. Error of the force minimum without noise (SJ / hybrid / matrix): 8.21 / 8.23 / 1.25 pN direct, 0.032 / 0.032 / 0.043 pN iterated.

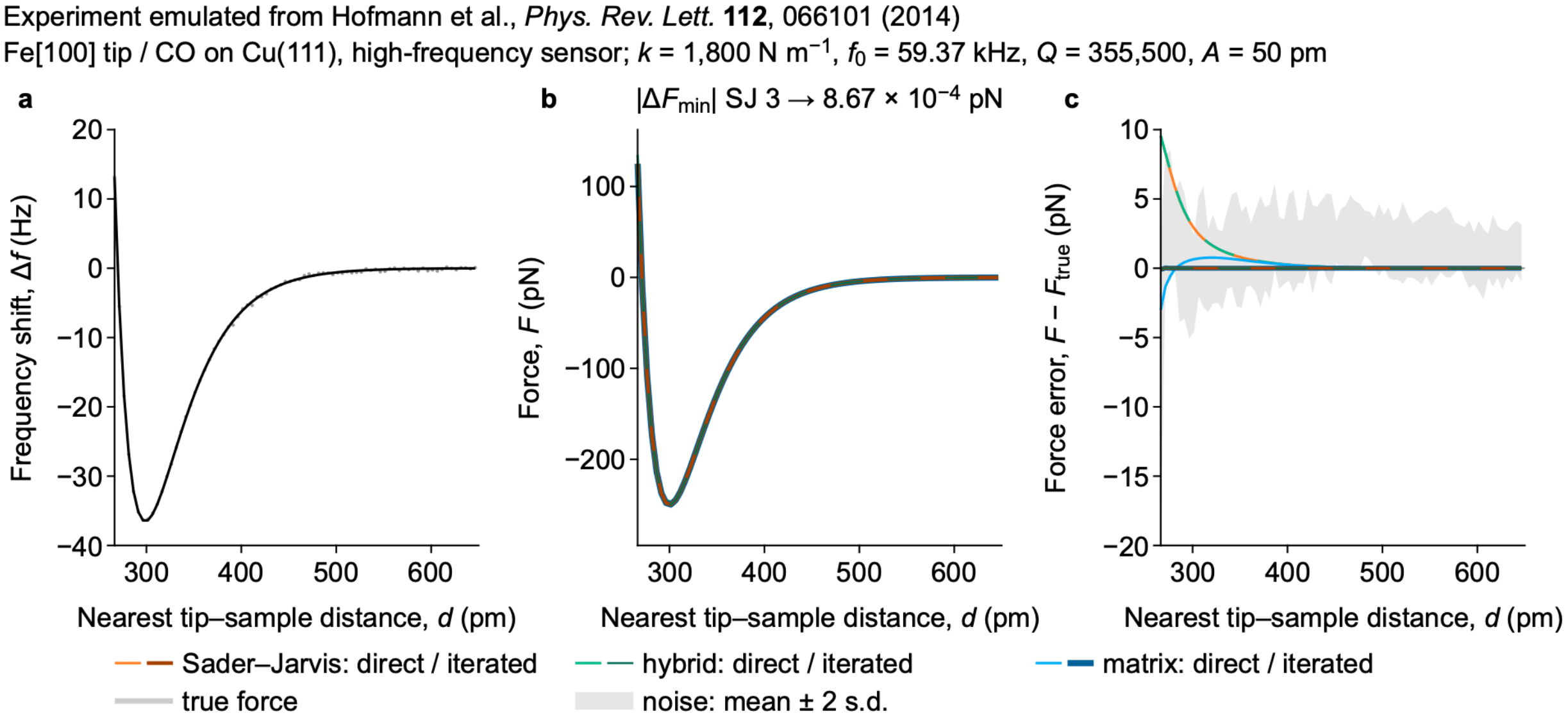

**Fig. R222 | Fe[100] tip / CO on Cu(111), high-frequency sensor.** Panels as in Fig. R184. Experiment emulated from [R71]; $k$ = 1,800 N m$^{-1}$, $f_0$ = 59.37 kHz, $Q$ = 355,500, $A$ = 50 pm. Error of the force minimum without noise (SJ / hybrid / matrix): 3.00 / 3.03 / 0.63 pN direct, $8.7×10^{-4}$ / $8.6×10^{-4}$ / $6.4×10^{-4}$ pN iterated.

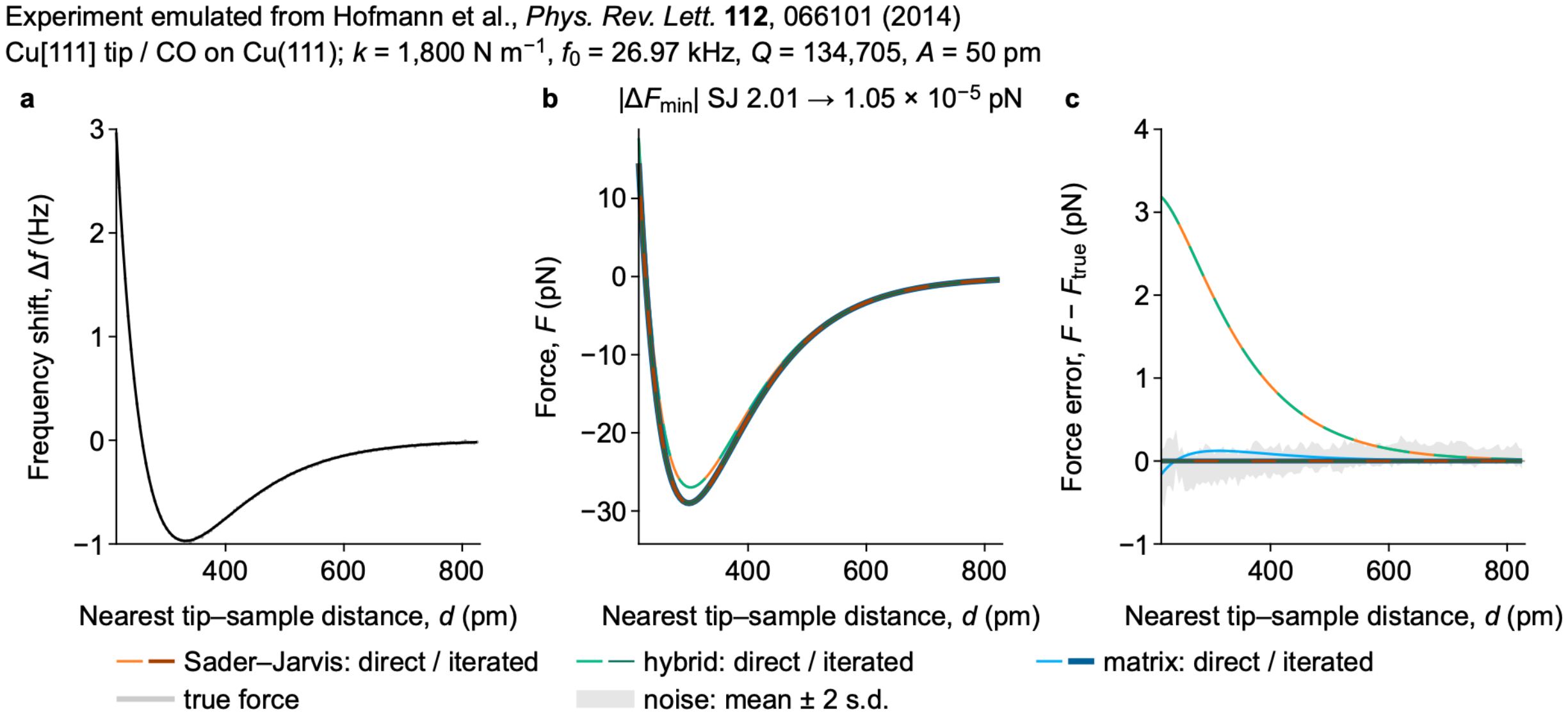

**Fig. R223 | Cu[111] tip / CO on Cu(111).** Panels as in Fig. R184. Experiment emulated from [R71]; $k$ = 1,800 N m$^{-1}$, $f_0$ = 26.97 kHz, $Q$ = 134,705, $A$ = 50 pm. Error of the force minimum without noise (SJ / hybrid / matrix): 2.01 / 2.01 / 0.12 pN direct, $1.0×10^{-5}$ / $1.0×10^{-5}$ / $7.5×10^{-6}$ pN iterated.

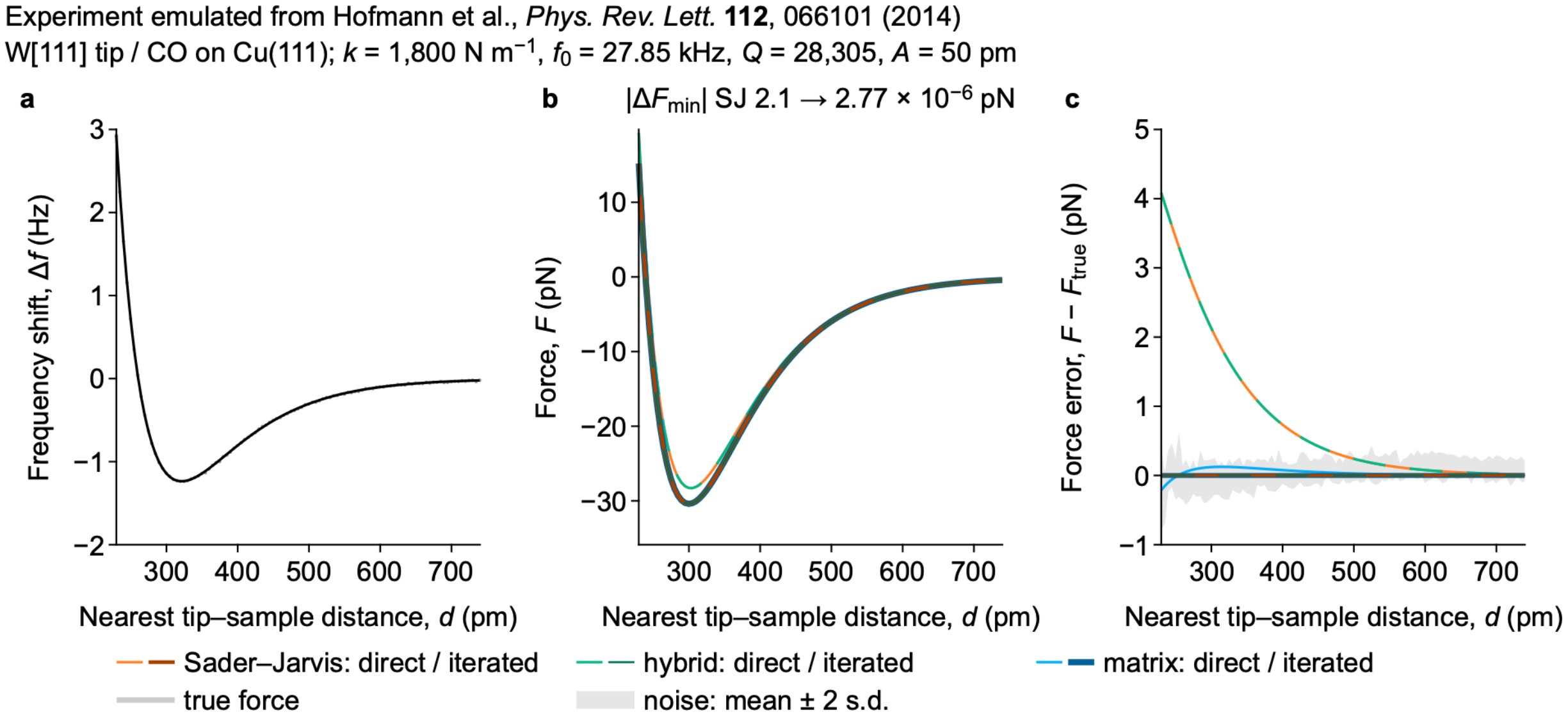

**Fig. R224 | W[111] tip / CO on Cu(111).** Panels as in Fig. R184. Experiment emulated from [R71]; $k$ = 1,800 N m$^{-1}$, $f_0$ = 27.85 kHz, $Q$ = 28,305, $A$ = 50 pm. Error of the force minimum without noise (SJ / hybrid / matrix): 2.10 / 2.10 / 0.12 pN direct, $2.8×10^{-6}$ / $2.8×10^{-6}$ / $4.4×10^{-6}$ pN iterated.

## R4.4 Physisorption to Chemisorption

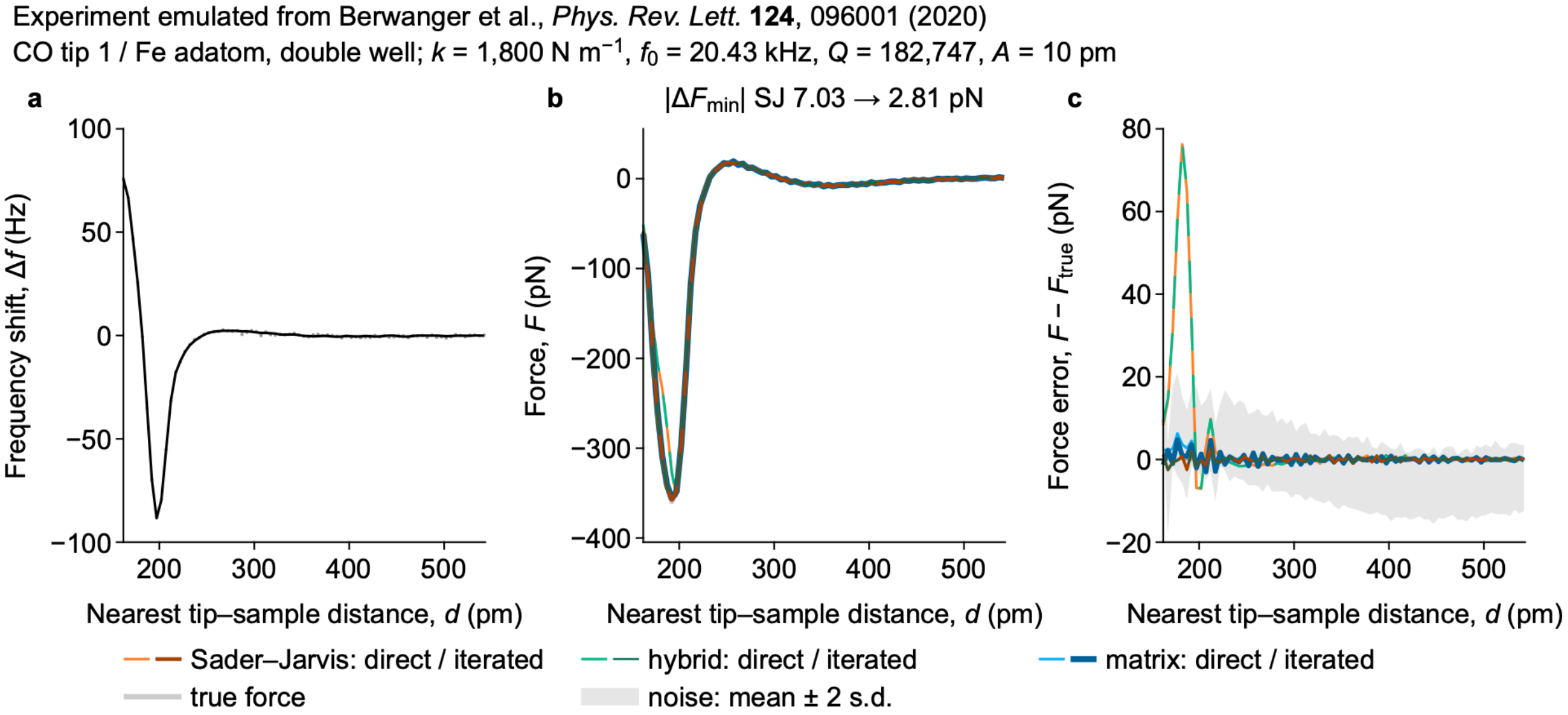

**Fig. R225 | CO tip 1 / Fe adatom, double well.** Panels as in Fig. R184. Experiment emulated from [R72]; $k$ = 1,800 N $m^{-1}$, $f_0$ = 20.43 kHz, $Q$ = 182,747, $A$ = 10 pm. Error of the force minimum without noise (SJ / hybrid / matrix): 7.03 / 7.36 / 4.93 pN direct, 2.81 / 2.80 / 3.52 pN iterated.

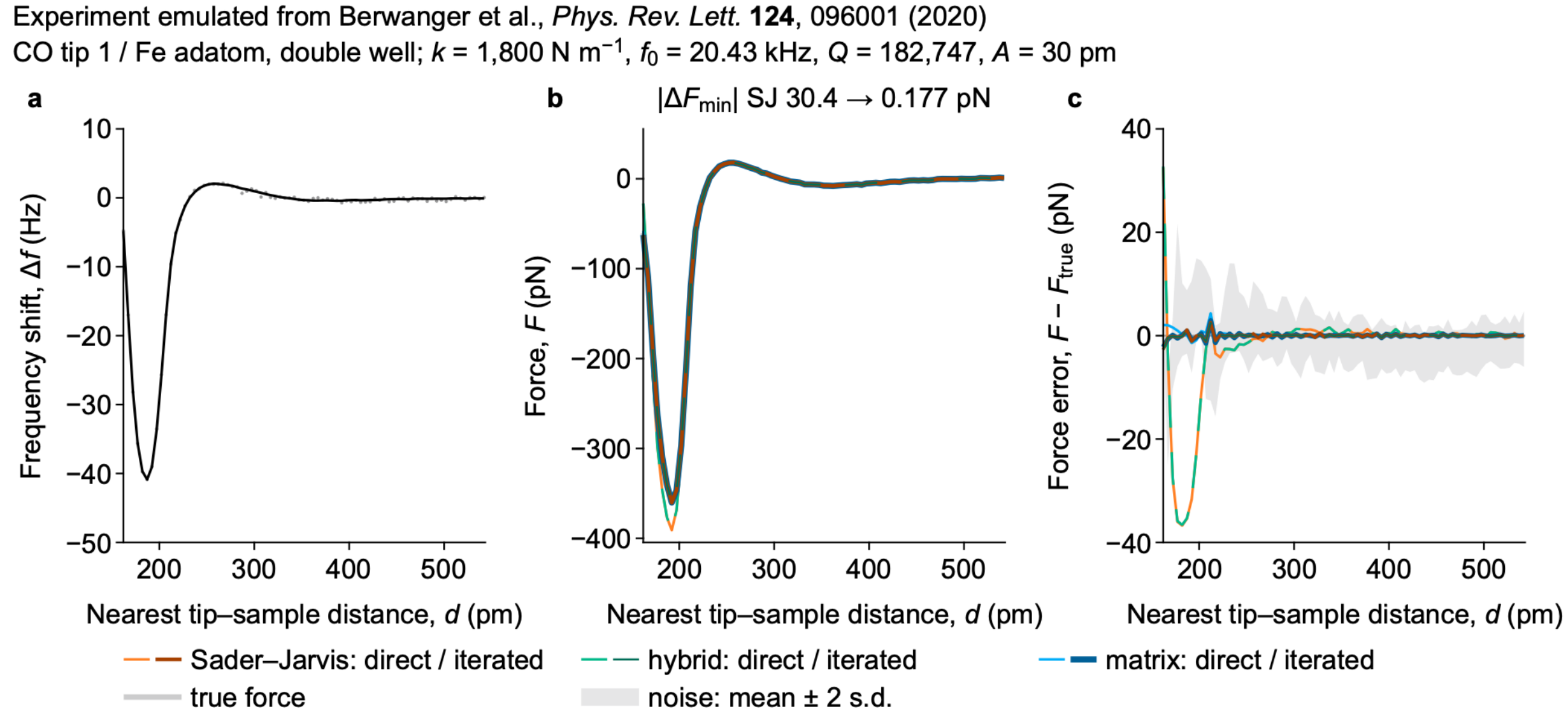

**Fig. R226 | CO tip 1 / Fe adatom, double well.** Panels as in Fig. R184. Experiment emulated from [R72]; $k$ = 1,800 N $m^{-1}$, $f_0$ = 20.43 kHz, $Q$ = 182,747, $A$ = 30 pm. Error of the force minimum without noise (SJ / hybrid / matrix): 30.4 / 30.3 / 0.5 pN direct, 0.18 / 0.18 / 0.058 pN iterated.

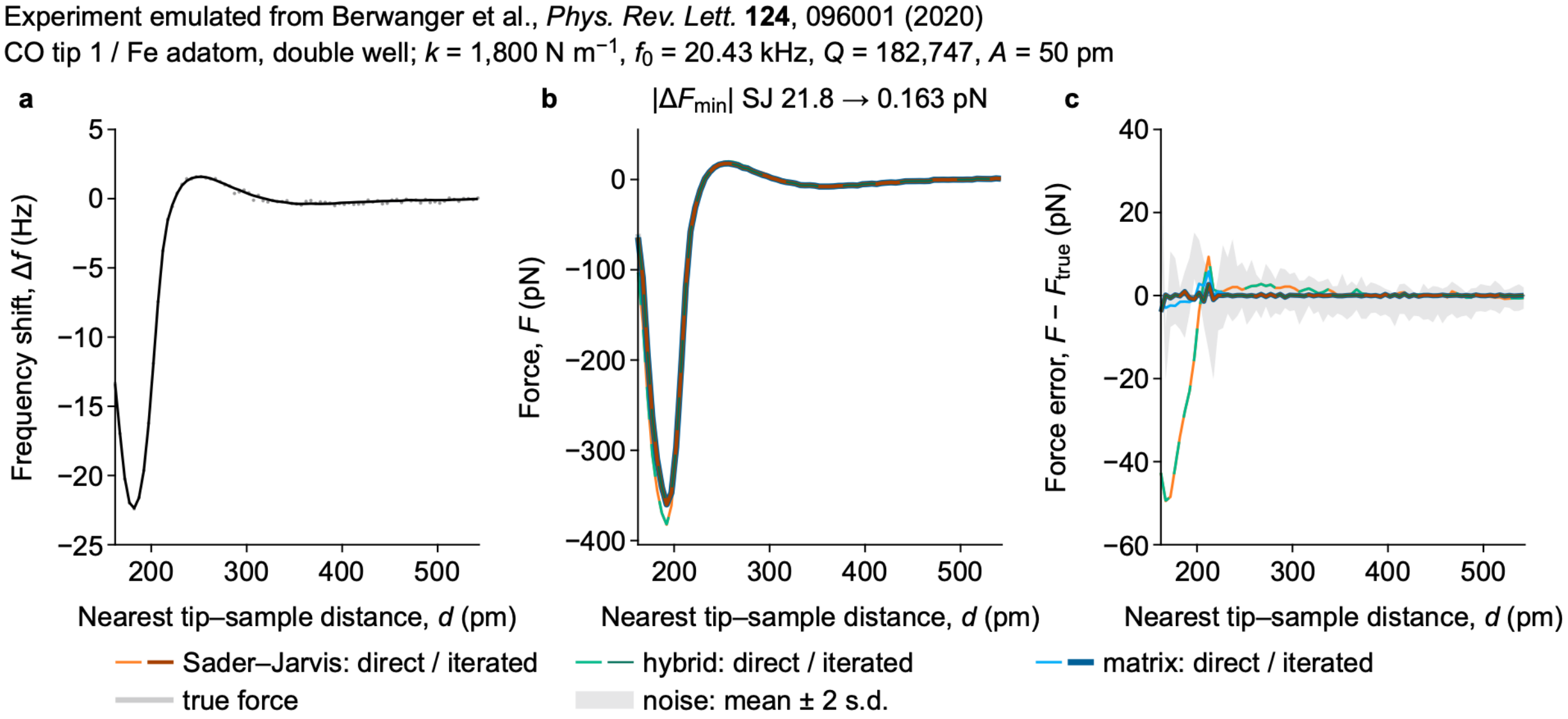

**Fig. R227 | CO tip 1 / Fe adatom, double well.** Panels as in Fig. R184. Experiment emulated from [R72]; $k$ = 1,800 N m$^{-1}$, $f_0$ = 20.43 kHz, $Q$ = 182,747, $A$ = 50 pm. Error of the force minimum without noise (SJ / hybrid / matrix): 21.8 / 21.7 / 0.58 pN direct, 0.16 / 0.16 / 0.17 pN iterated.

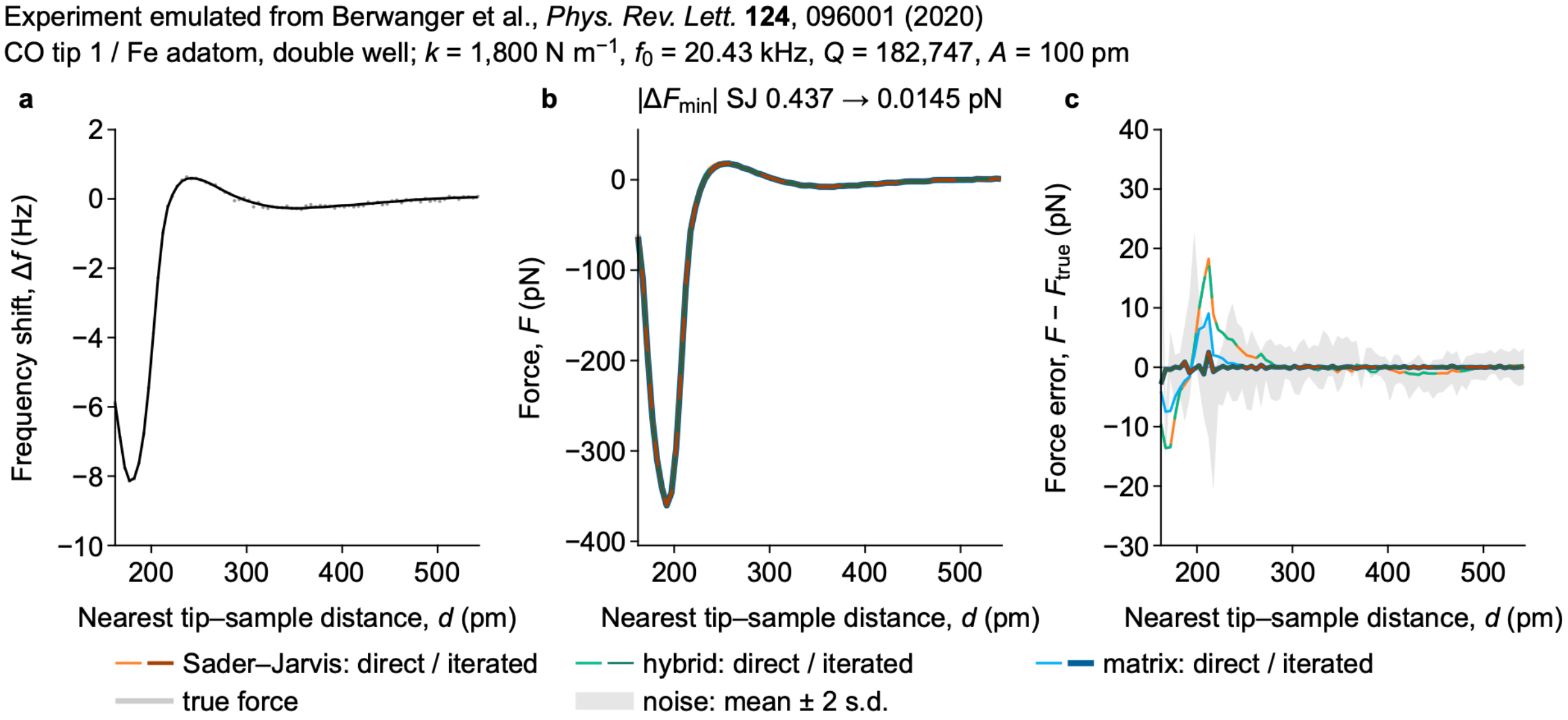

**Fig. R228 | CO tip 1 / Fe adatom, double well.** Panels as in Fig. R184. Experiment emulated from [R72]; $k$ = 1,800 N m$^{-1}$, $f_0$ = 20.43 kHz, $Q$ = 182,747, $A$ = 100 pm. Error of the force minimum without noise (SJ / hybrid / matrix): 0.44 / 0.44 / 0.38 pN direct, 0.014 / 0.014 / 0.01 pN iterated.

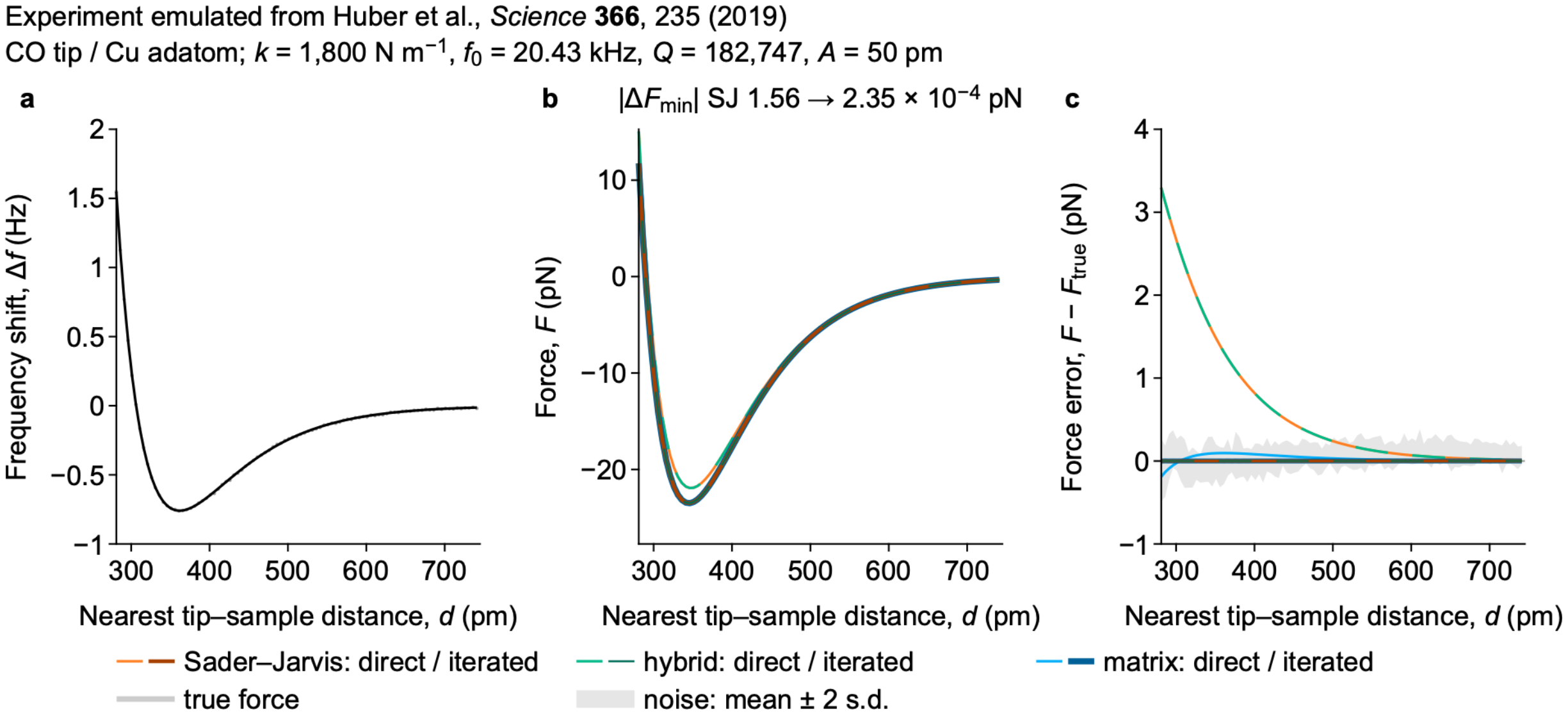

**Fig. R229 | CO tip / Cu adatom.** Panels as in Fig. R184. Experiment emulated from [R73]; $k$ = 1,800 N m$^{-1}$, $f_0$ = 20.43 kHz, $Q$ = 182,747, $A$ = 50 pm. Error of the force minimum without noise (SJ / hybrid / matrix): 1.56 / 1.56 / 0.091 pN direct, $2.3×10^{-4}$ / $2.3×10^{-4}$ / $3.1×10^{-4}$ pN iterated.

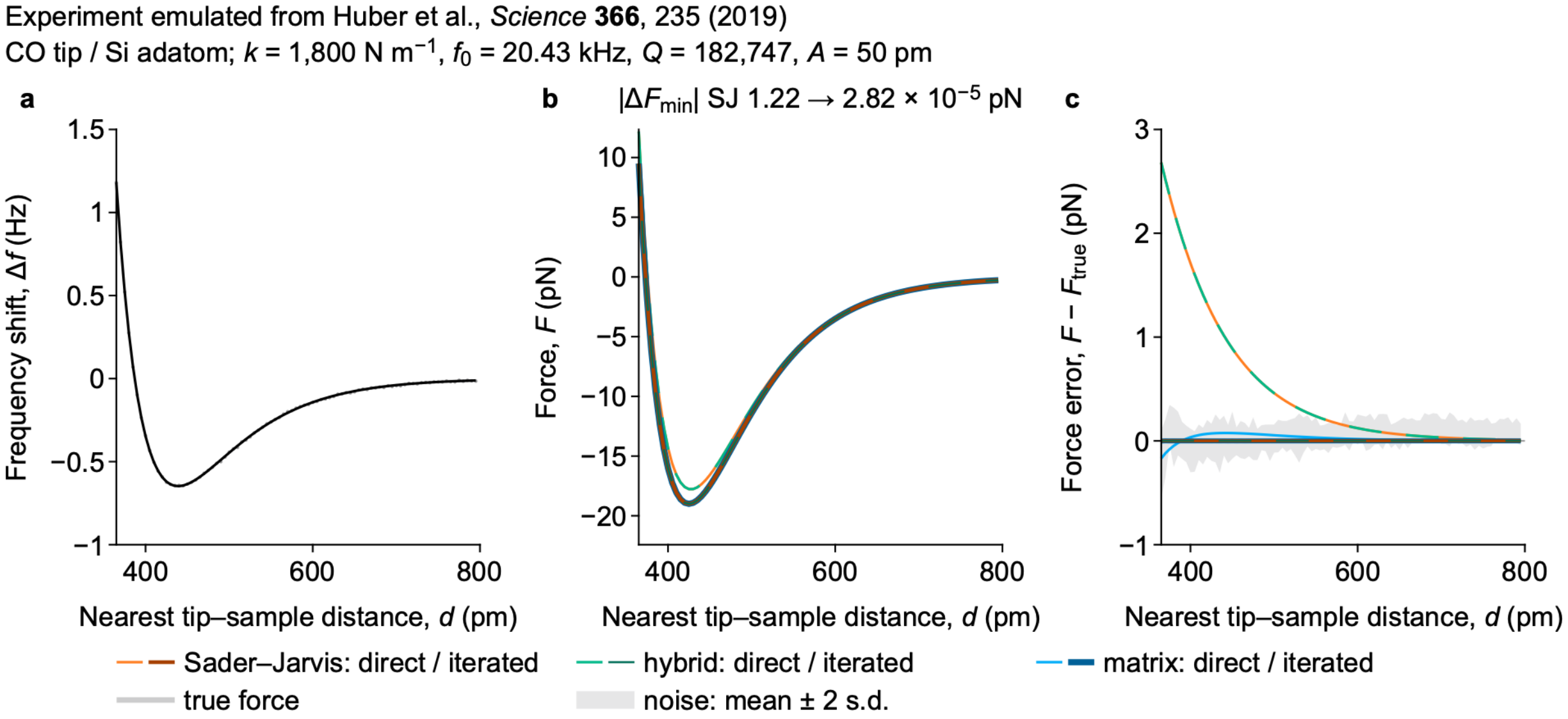

**Fig. R230 | CO tip / Si adatom.** Panels as in Fig. R184. Experiment emulated from [R73]; $k$ = 1,800 N m$^{-1}$, $f_0$ = 20.43 kHz, $Q$ = 182,747, $A$ = 50 pm. Error of the force minimum without noise (SJ / hybrid / matrix): 1.22 / 1.22 / 0.071 pN direct, $2.8×10^{-5}$ / $2.8×10^{-5}$ / $2.8×10^{-5}$ pN iterated.

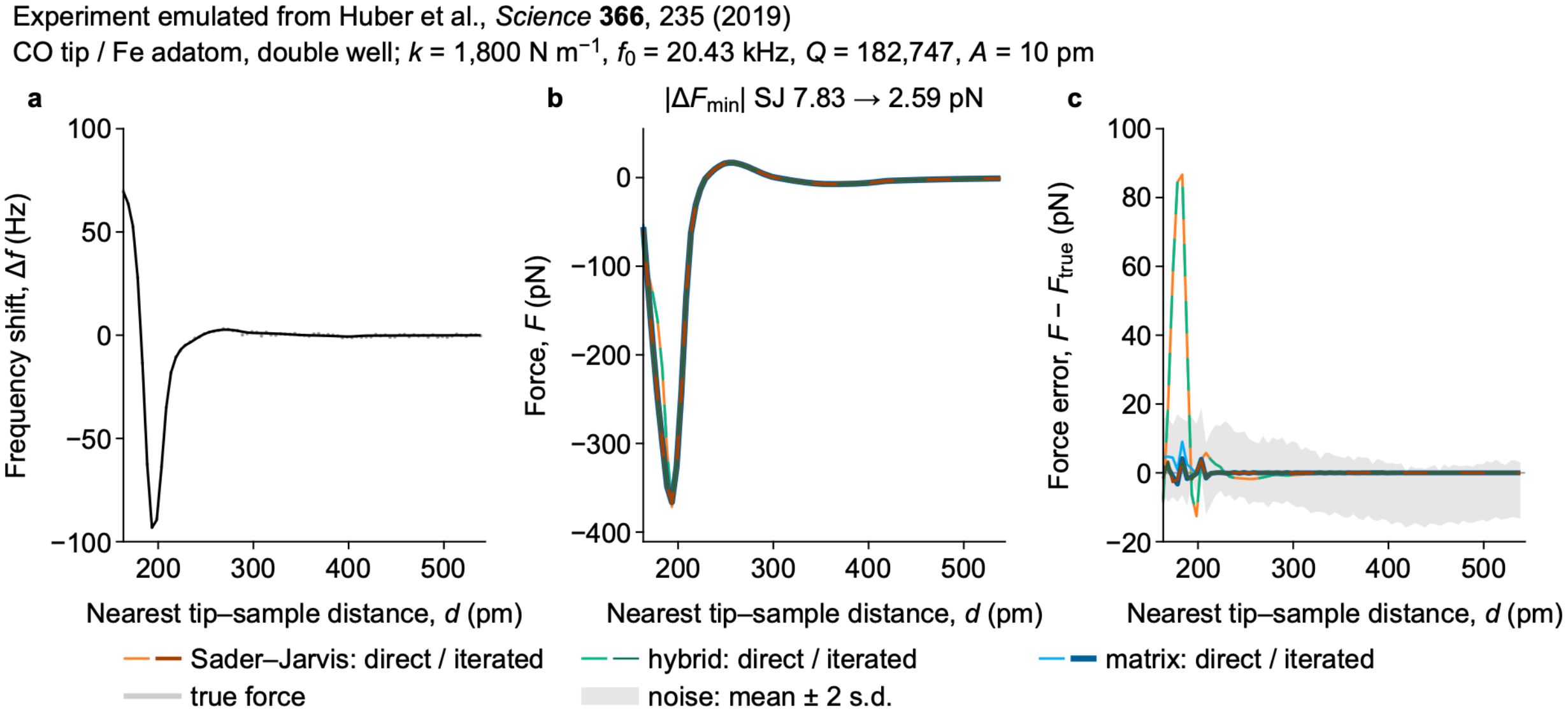

**Fig. R231 | CO tip / Fe adatom, double well.** Panels as in Fig. R184. Experiment emulated from [R73]; $k$ = 1,800 N m$^{-1}$, $f_0$ = 20.43 kHz, $Q$ = 182,747, $A$ = 10 pm. Error of the force minimum without noise (SJ / hybrid / matrix): 7.83 / 7.47 / 0.66 pN direct, 2.59 / 2.59 / 2.08 pN iterated.

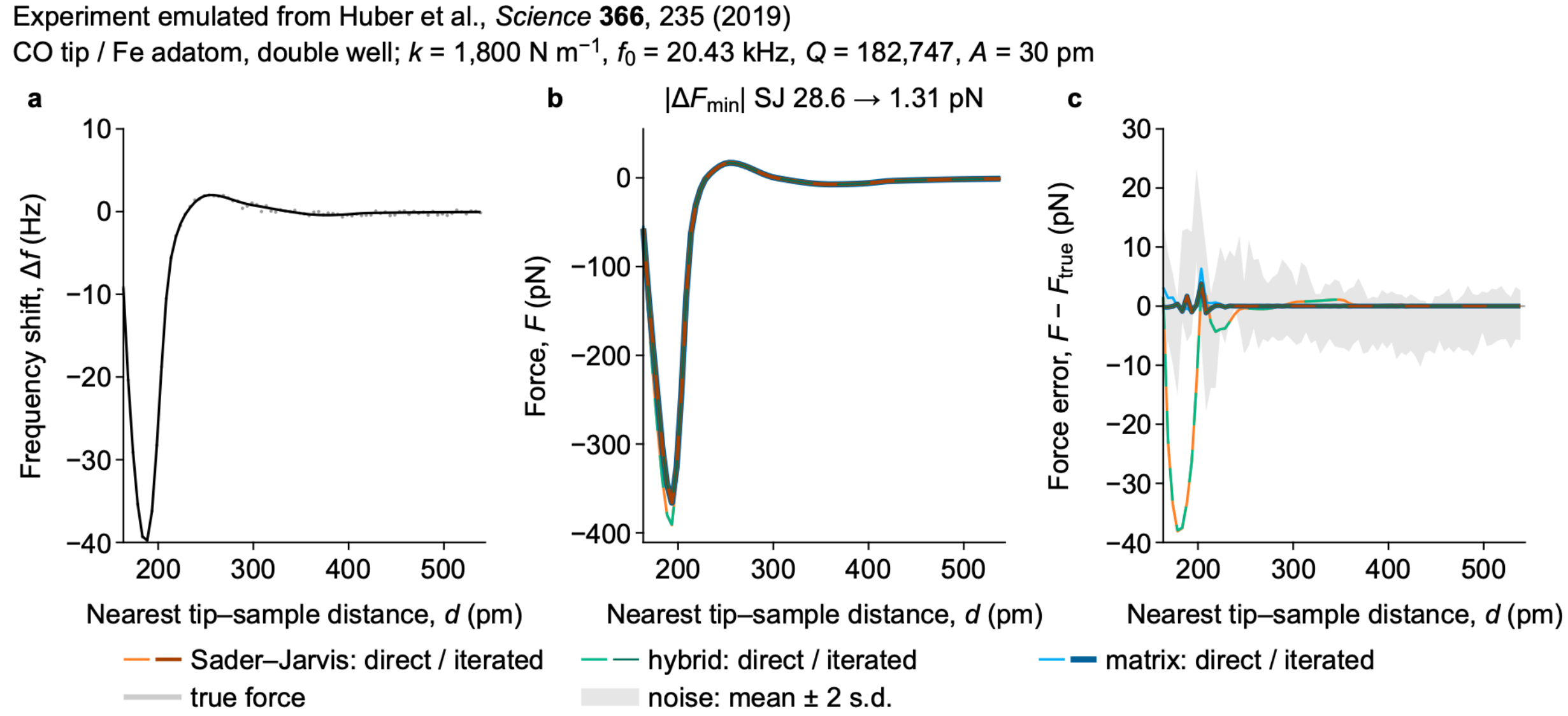

**Fig. R232 | CO tip / Fe adatom, double well.** Panels as in Fig. R184. Experiment emulated from [R73]; $k$ = 1,800 N m$^{-1}$, $f_0$ = 20.43 kHz, $Q$ = 182,747, $A$ = 30 pm. Error of the force minimum without noise (SJ / hybrid / matrix): 28.6 / 28.5 / 1.52 pN direct, 1.31 / 1.31 / 1.31 pN iterated.

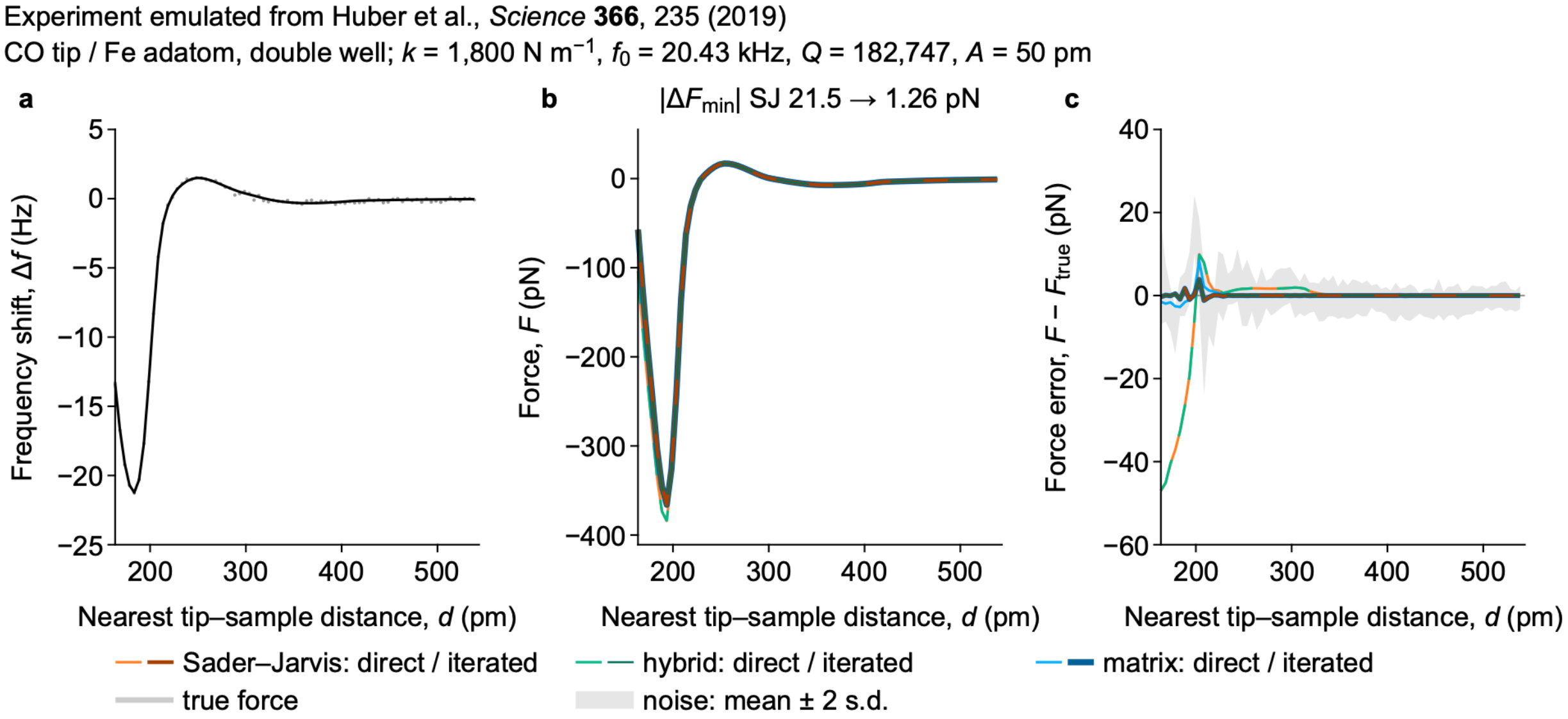

**Fig. R233 | CO tip / Fe adatom, double well.** Panels as in Fig. R184. Experiment emulated from [R73]; $k$ = 1,800 N m$^{-1}$, $f_0$ = 20.43 kHz, $Q$ = 182,747, $A$ = 50 pm. Error of the force minimum without noise (SJ / hybrid / matrix): 21.5 / 21.5 / 1.62 pN direct, 1.26 / 1.26 / 1.26 pN iterated.

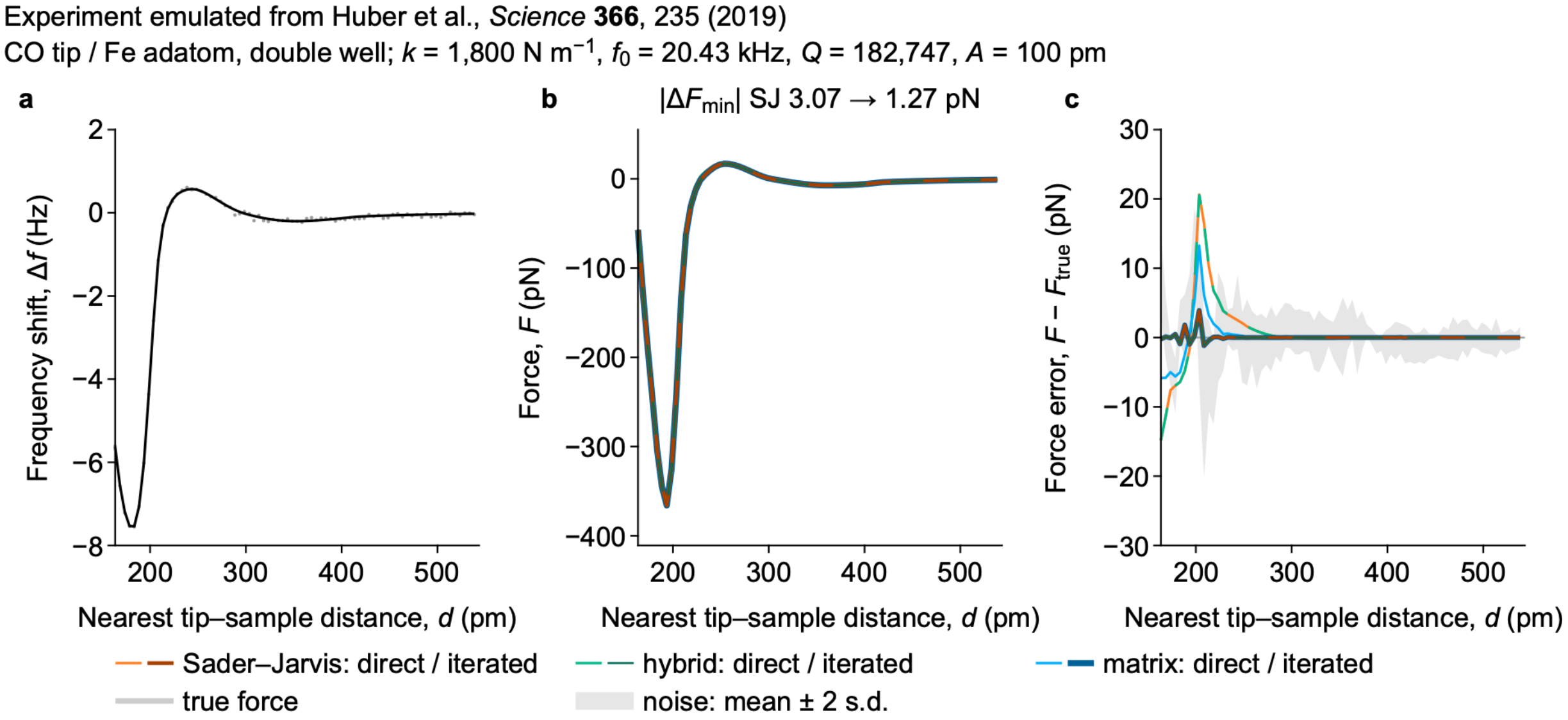

**Fig. R234 | CO tip / Fe adatom, double well.** Panels as in Fig. R184. Experiment emulated from [R73]; $k$ = 1,800 N m$^{-1}$, $f_0$ = 20.43 kHz, $Q$ = 182,747, $A$ = 100 pm. Error of the force minimum without noise (SJ / hybrid / matrix): 3.07 / 3.07 / 0.58 pN direct, 1.27 / 1.27 / 1.27 pN iterated.

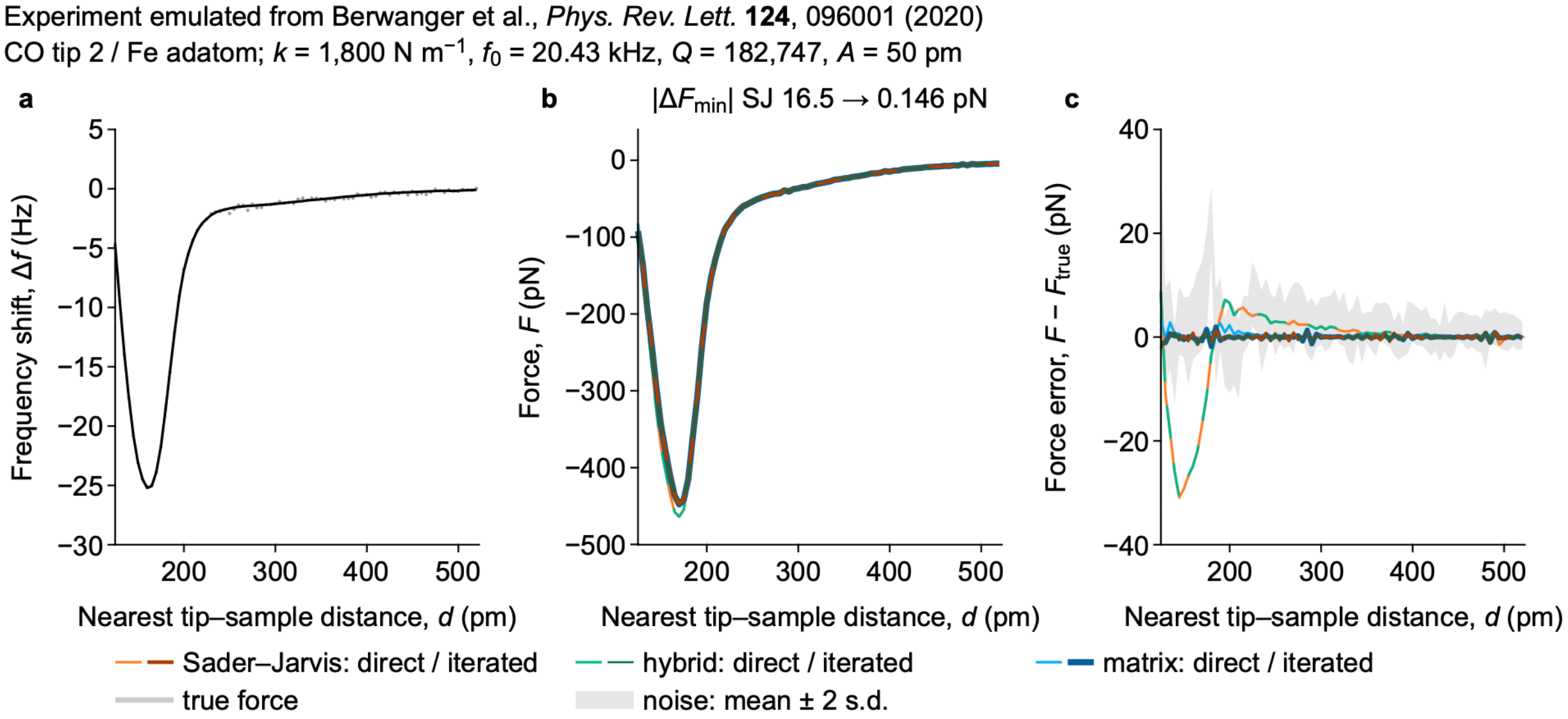

**Fig. R235 | CO tip 2 / Fe adatom.** Panels as in Fig. R184. Experiment emulated from [R72]; $k$ = 1,800 N m$^{-1}$, $f_0$ = 20.43 kHz, $Q$ = 182,747, $A$ = 50 pm. Error of the force minimum without noise (SJ / hybrid / matrix): 16.5 / 16.4 / 0.8 pN direct, 0.15 / 0.15 / 0.53 pN iterated.

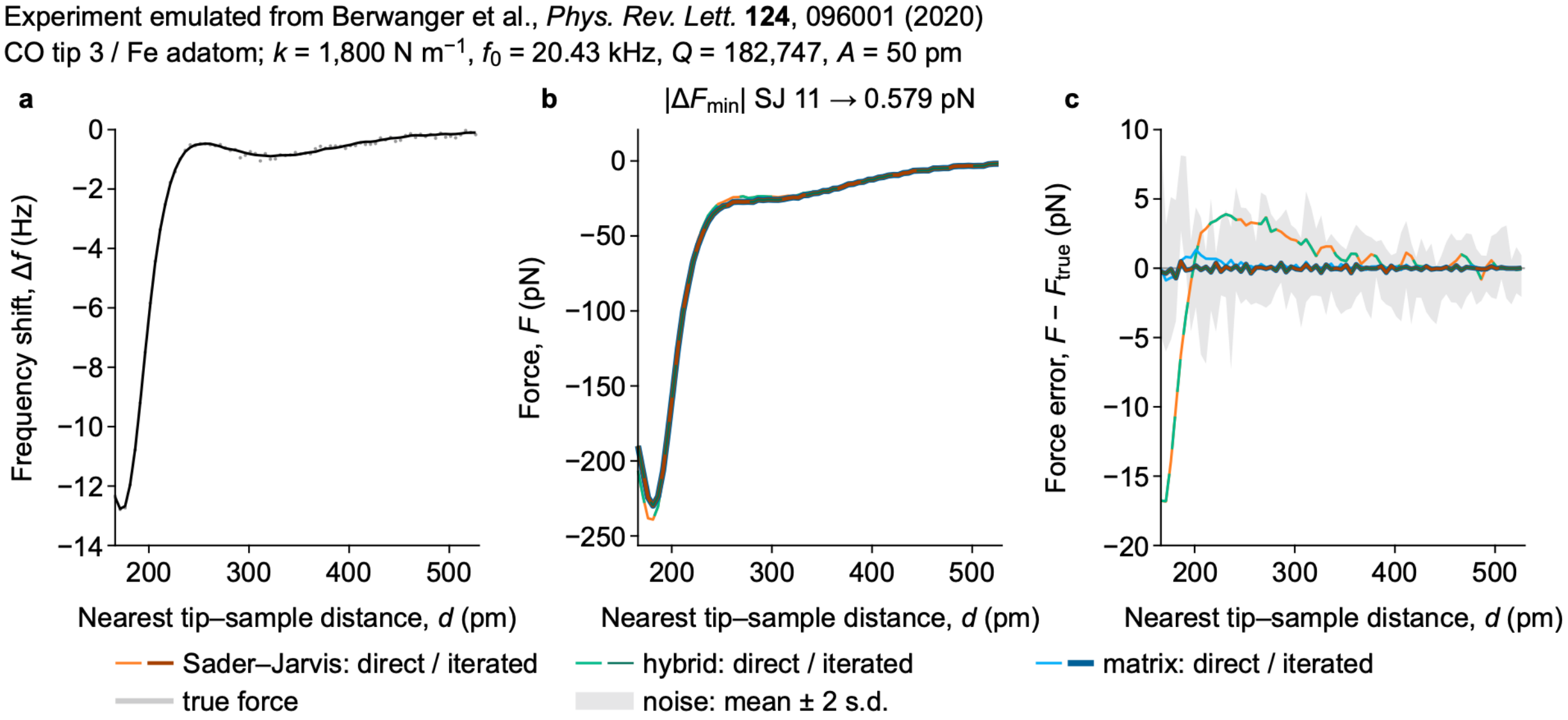

**Fig. R236 | CO tip 3 / Fe adatom.** Panels as in Fig. R184. Experiment emulated from [R72]; $k$ = 1,800 N m$^{-1}$, $f_0$ = 20.43 kHz, $Q$ = 182,747, $A$ = 50 pm. Error of the force minimum without noise (SJ / hybrid / matrix): 11.0 / 11.0 / 0.52 pN direct, 0.58 / 0.58 / 0.57 pN iterated.

## R4.5 Functionalized Tips and Molecules

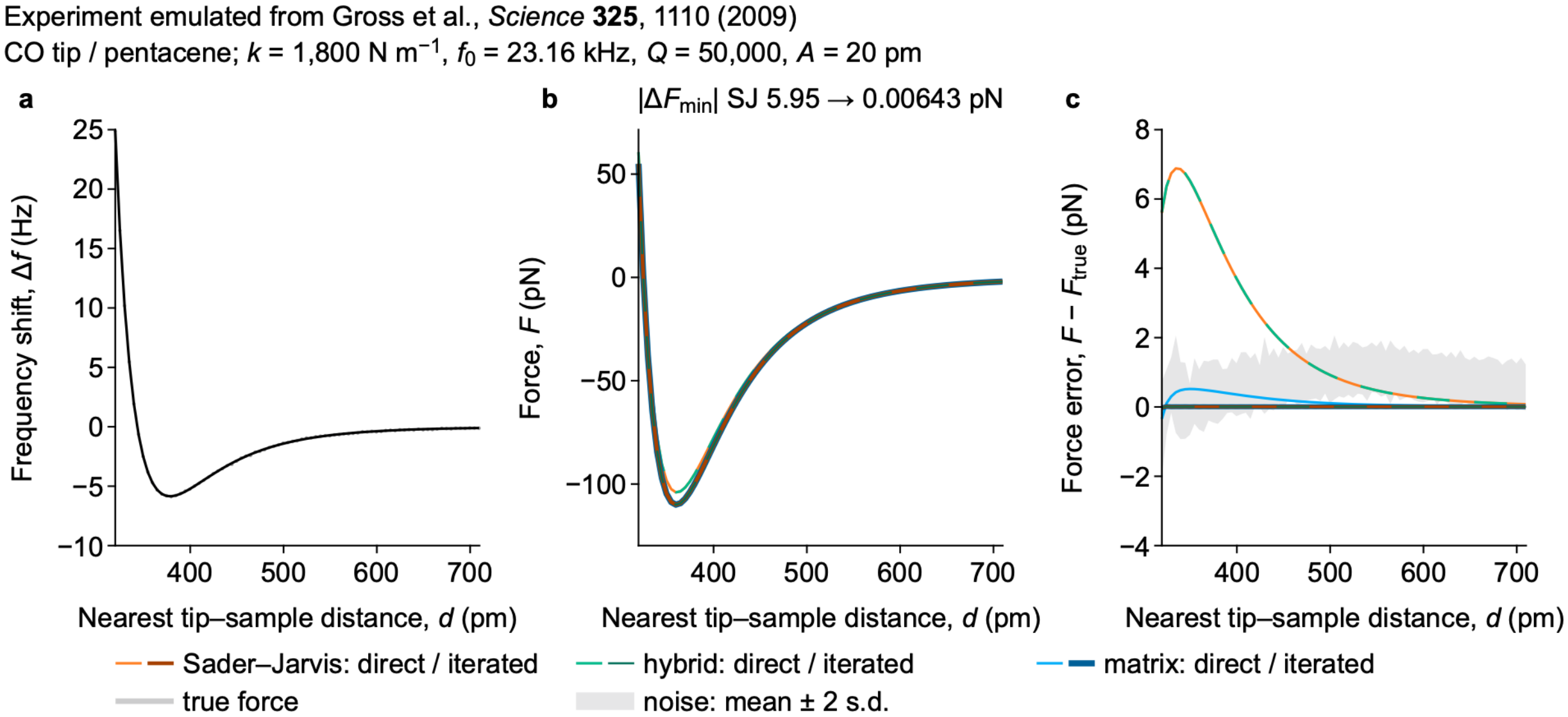

**Fig. R237 | CO tip / pentacene.** Panels as in Fig. R184. Experiment emulated from [R74]; $k$ = 1,800 N m$^{-1}$, $f_0$ = 23.16 kHz, $Q$ = 50,000, $A$ = 20 pm. Error of the force minimum without noise (SJ / hybrid / matrix): 5.95 / 5.96 / 0.5 pN direct, 0.0064 / 0.0064 / 0.0052 pN iterated.

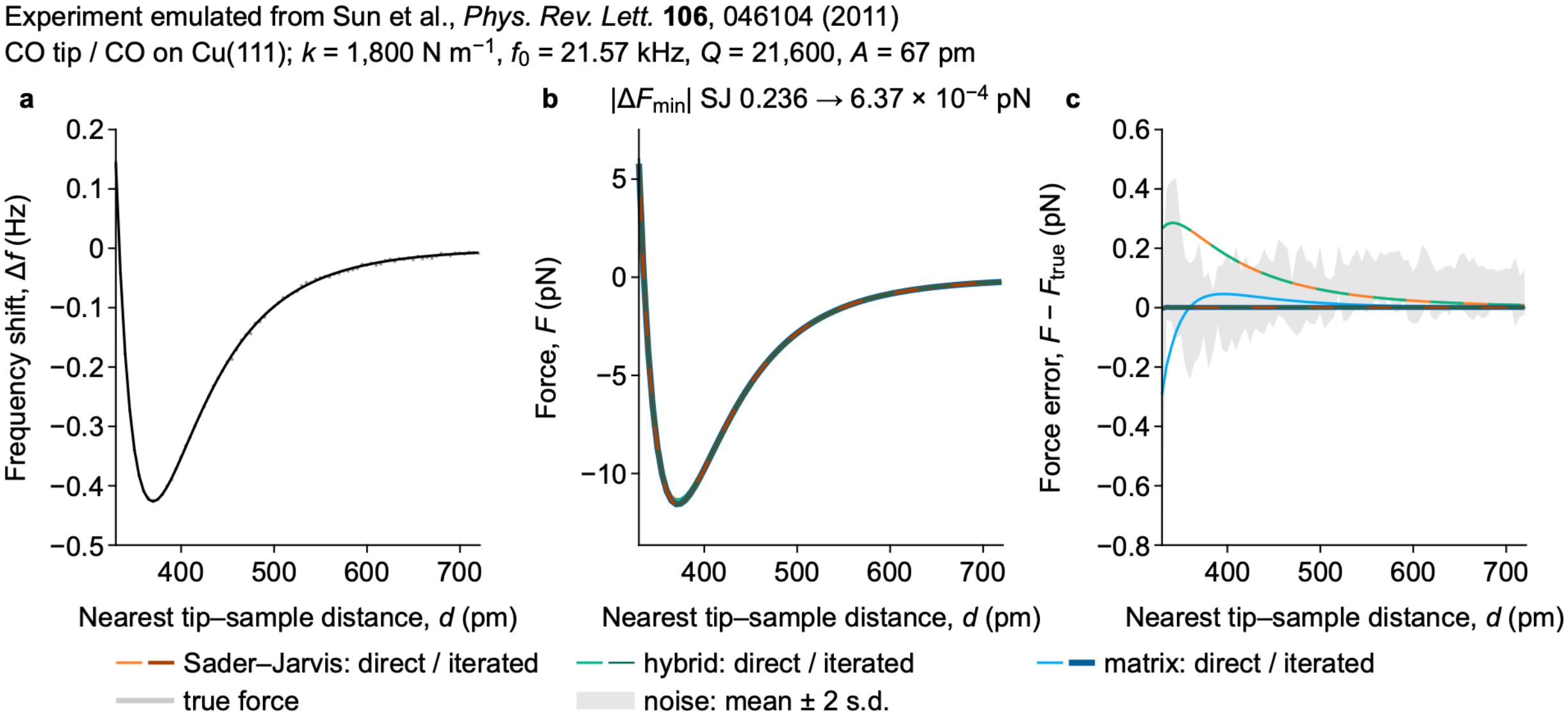

**Fig. R238 | CO tip / CO on Cu(111).** Panels as in Fig. R184. Experiment emulated from [R75]; $k$ = 1,800 N m$^{-1}$, $f_0$ = 21.57 kHz, $Q$ = 21,600, $A$ = 67 pm. Error of the force minimum without noise (SJ / hybrid / matrix): 0.24 / 0.24 / 0.03 pN direct, $6.4 \times 10^{-4}$ / $6.4 \times 10^{-4}$ / $5.8 \times 10^{-4}$ pN iterated.

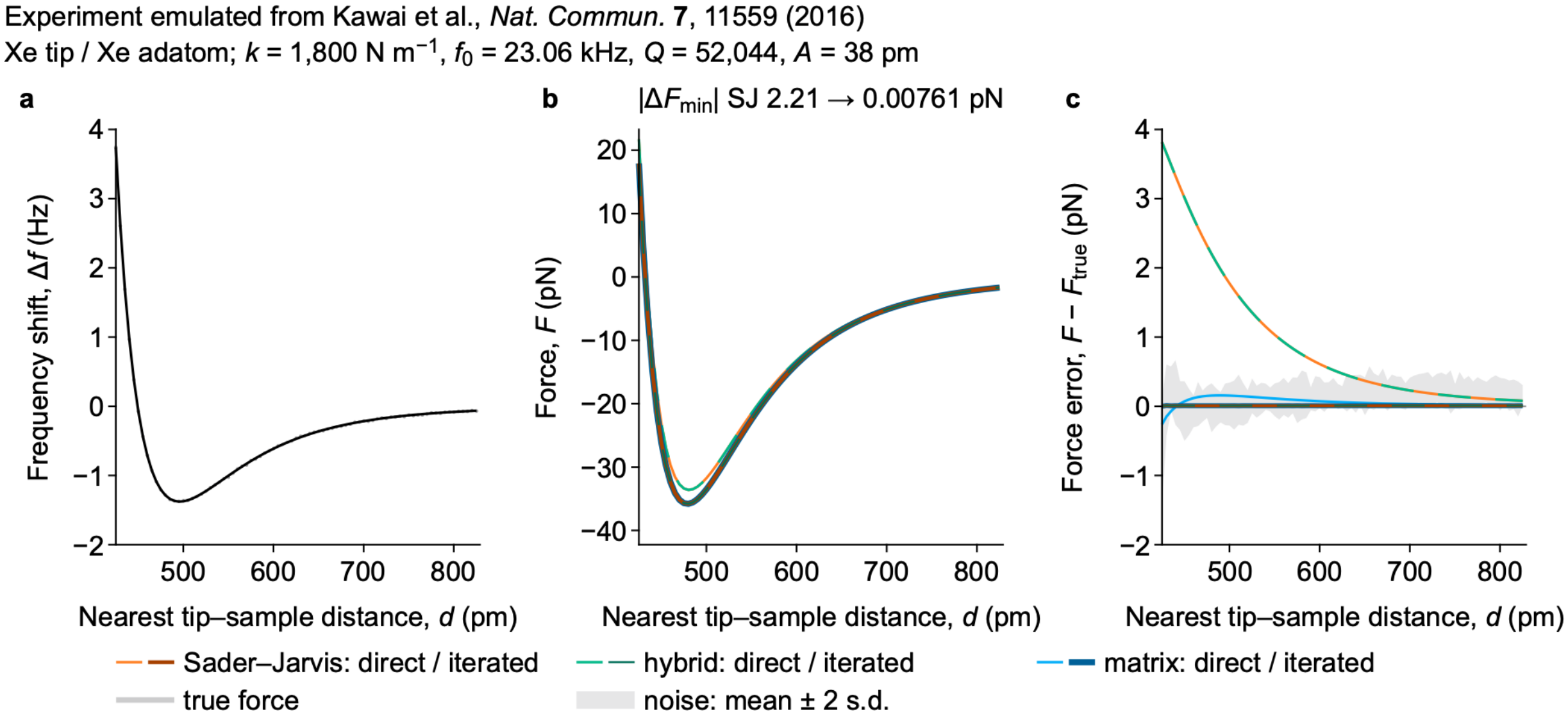

**Fig. R239 | Xe tip / Xe adatom.** Panels as in Fig. R184. Experiment emulated from [R6]; $k$ = 1,800 N m$^{-1}$, $f_0$ = 23.06 kHz, $Q$ = 52,044, $A$ = 38 pm. Error of the force minimum without noise (SJ / hybrid / matrix): 2.21 / 2.21 / 0.15 pN direct, 0.0076 / 0.0076 / 0.0076 pN iterated.

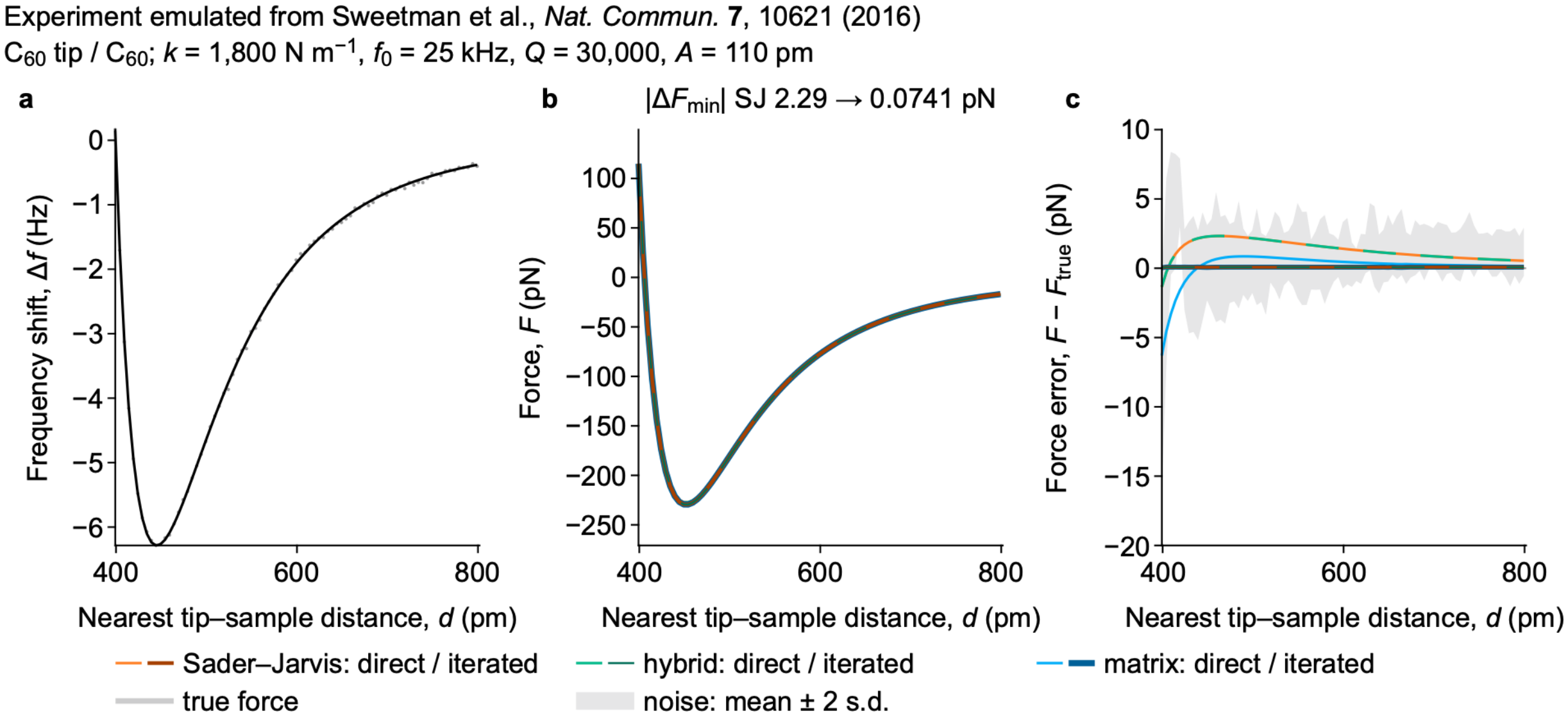

**Fig. R240 | $C_{60}$ tip / $C_{60}$.** Panels as in Fig. R184. Experiment emulated from [R14]; $k$ = 1,800 N m$^{-1}$, $f_0$ = 25 kHz, $Q$ = 30,000, $A$ = 110 pm. Error of the force minimum without noise (SJ / hybrid / matrix): 2.29 / 2.30 / 0.5 pN direct, 0.074 / 0.074 / 0.062 pN iterated.

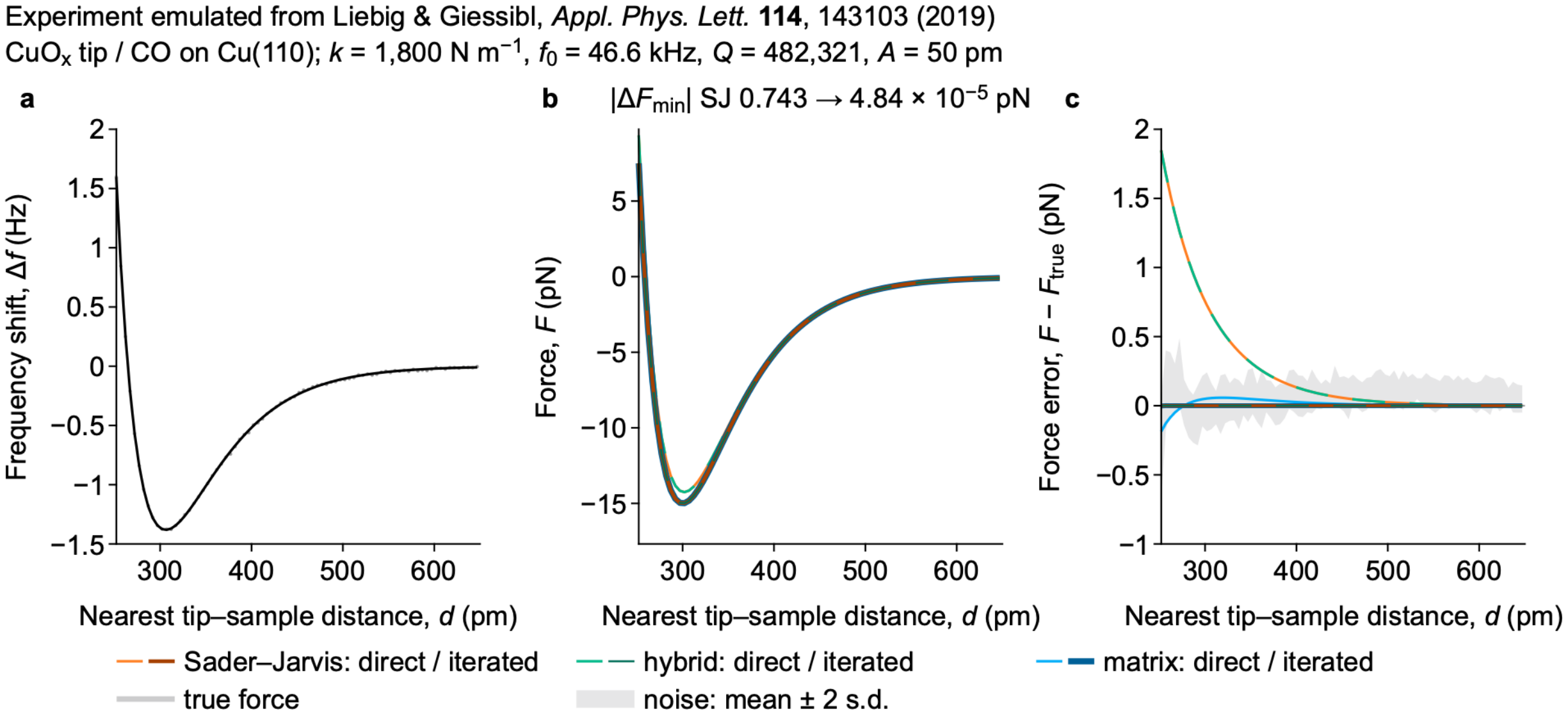

**Fig. R241 | $CuO_x$ tip / CO on Cu(110).** Panels as in Fig. R184. Experiment emulated from [R34]; $k$ = 1,800 N m$^{-1}$, $f_0$ = 46.6 kHz, $Q$ = 482,321, $A$ = 50 pm. Error of the force minimum without noise (SJ / hybrid / matrix): 0.74 / 0.74 / 0.05 pN direct, $4.8×10^{-5}$ / $4.8×10^{-5}$ / $1.3×10^{-5}$ pN iterated.

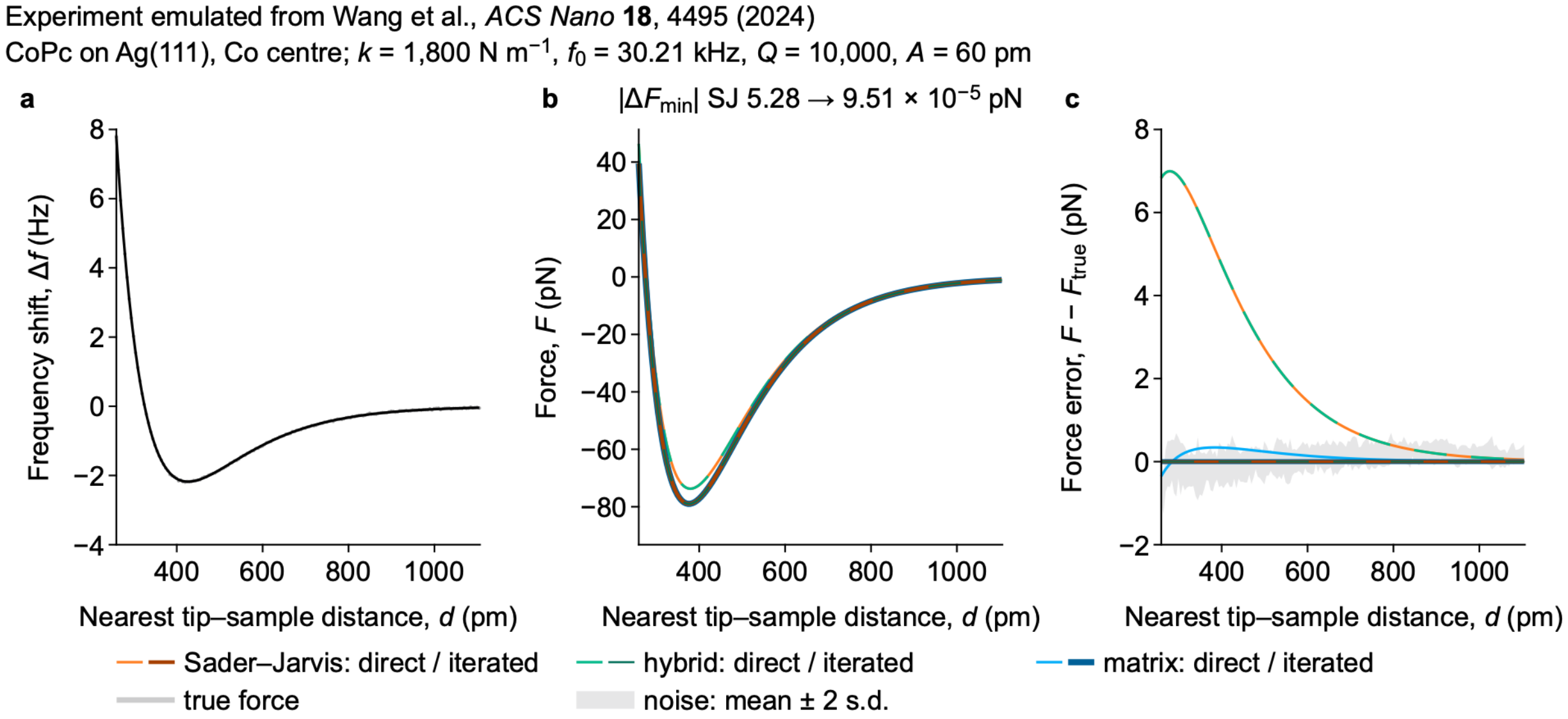

**Fig. R242 | CoPc on Ag(111), Co centre.** Panels as in Fig. R184. Experiment emulated from [R40]; $k$ = 1,800 N m$^{-1}$, $f_0$ = 30.21 kHz, $Q$ = 10,000, $A$ = 60 pm. Error of the force minimum without noise (SJ / hybrid / matrix): 5.28 / 5.28 / 0.34 pN direct, $9.5×10^{-5}$ / $9.5×10^{-5}$ / $6.9×10^{-5}$ pN iterated.

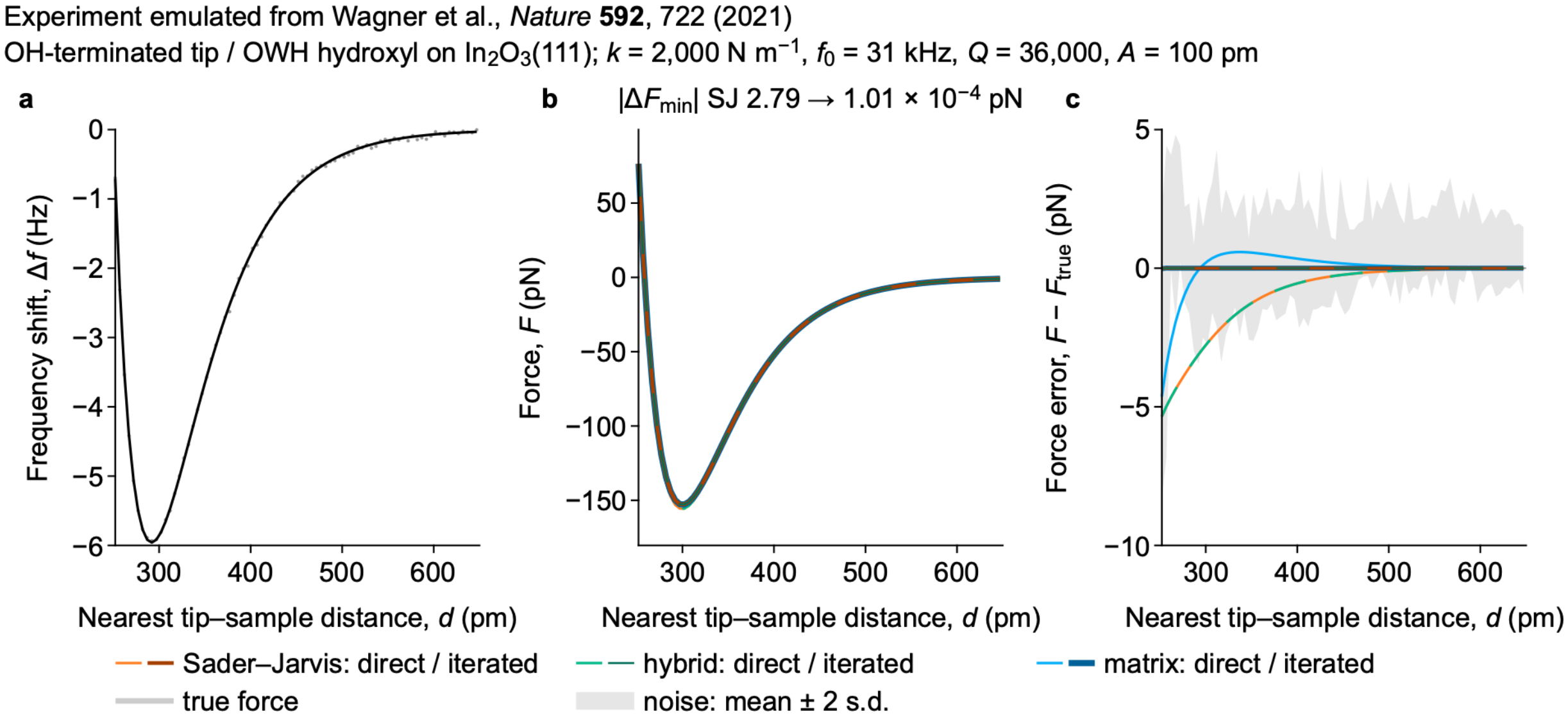

**Fig. R243 | OH-terminated tip / OWH hydroxyl on $In_2O_3(111)$.** Panels as in Fig. R184. Experiment emulated from [R76]; $k$ = 2,000 N $m^{-1}$, $f_0$ = 31 kHz, $Q$ = 36,000, $A$ = 100 pm. Error of the force minimum without noise (SJ / hybrid / matrix): 2.79 / 2.78 / 0.2 pN direct, $1.0 \times 10^{-4}$ / $1.0 \times 10^{-4}$ / $1.5 \times 10^{-4}$ pN iterated.

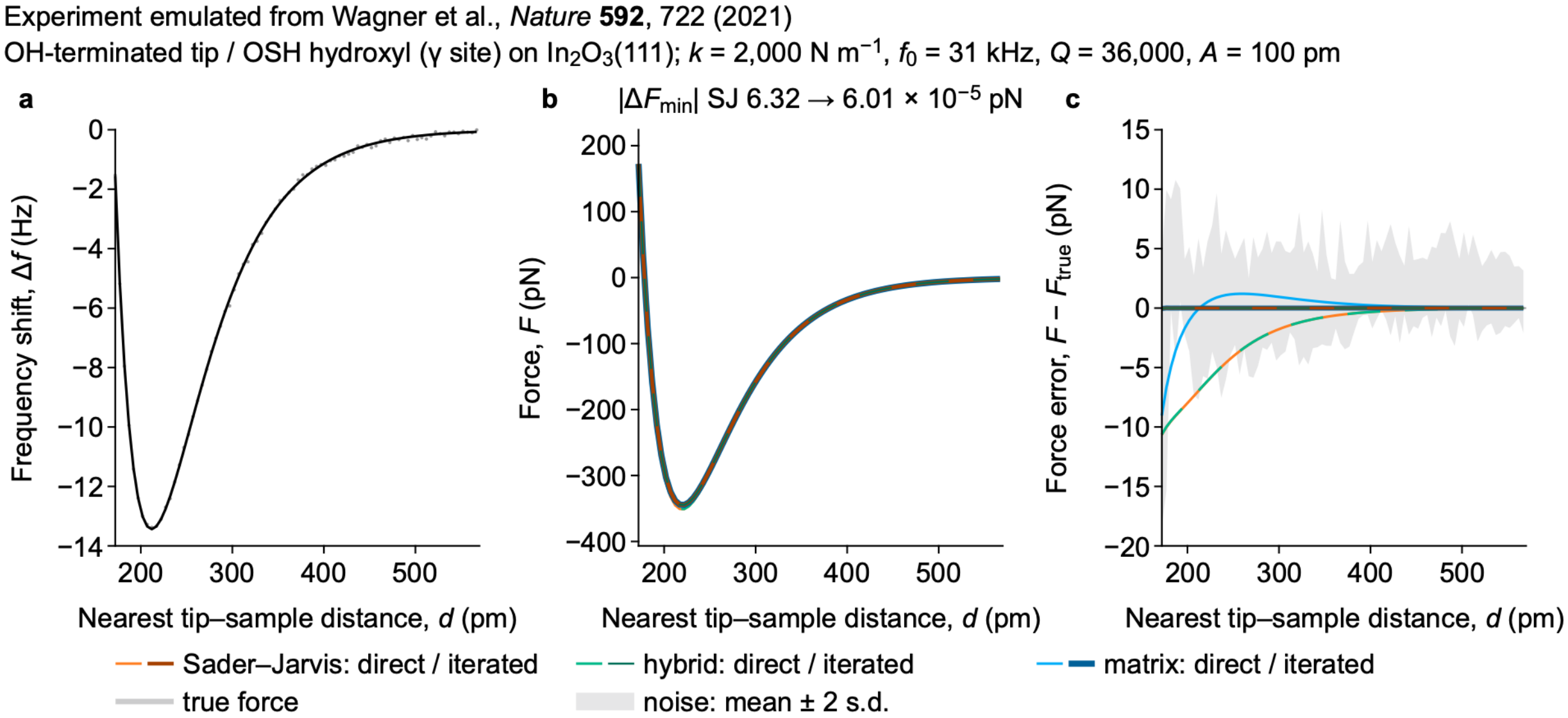

**Fig. R244 | OH-terminated tip / OSH hydroxyl (γ site) on $In_2O_3(111)$.** Panels as in Fig. R184. Experiment emulated from [R76]; $k$ = 2,000 N $m^{-1}$, $f_0$ = 31 kHz, $Q$ = 36,000, $A$ = 100 pm. Error of the force minimum without noise (SJ / hybrid / matrix): 6.32 / 6.30 / 0.41 pN direct, $6.0 \times 10^{-5}$ / $7.1 \times 10^{-5}$ / $2.8 \times 10^{-4}$ pN iterated.

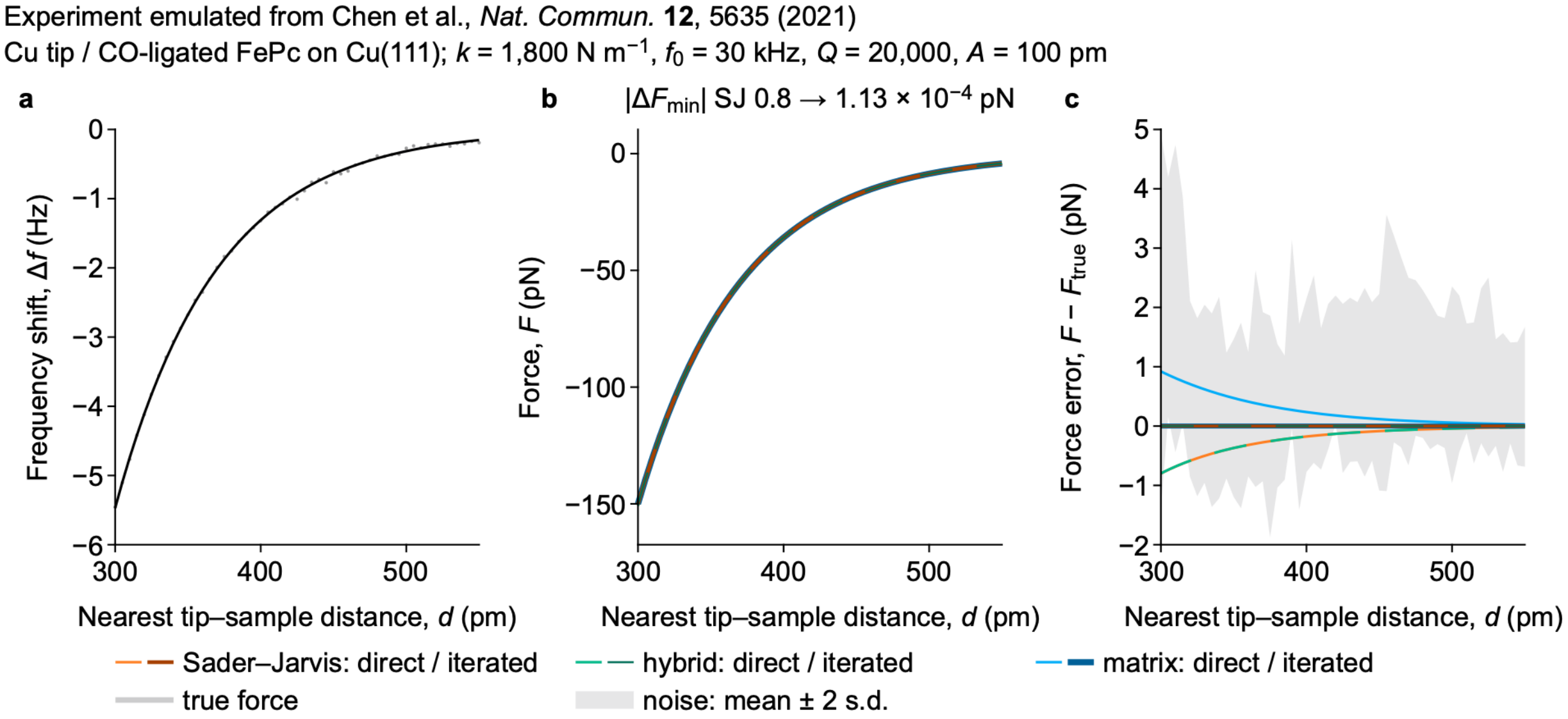

**Fig. R245 | Cu tip / CO-ligated FePc on Cu(111).** Panels as in Fig. R184. Experiment emulated from [R77]; $k$ = 1,800 N m$^{-1}$, $f_0$ = 30 kHz, $Q$ = 20,000, $A$ = 100 pm. Error of the force minimum without noise (SJ / hybrid / matrix): 0.8 / 0.8 / 0.92 pN direct, $1.1×10^{-4}$ / $1.1×10^{-4}$ / $6.9×10^{-6}$ pN iterated.

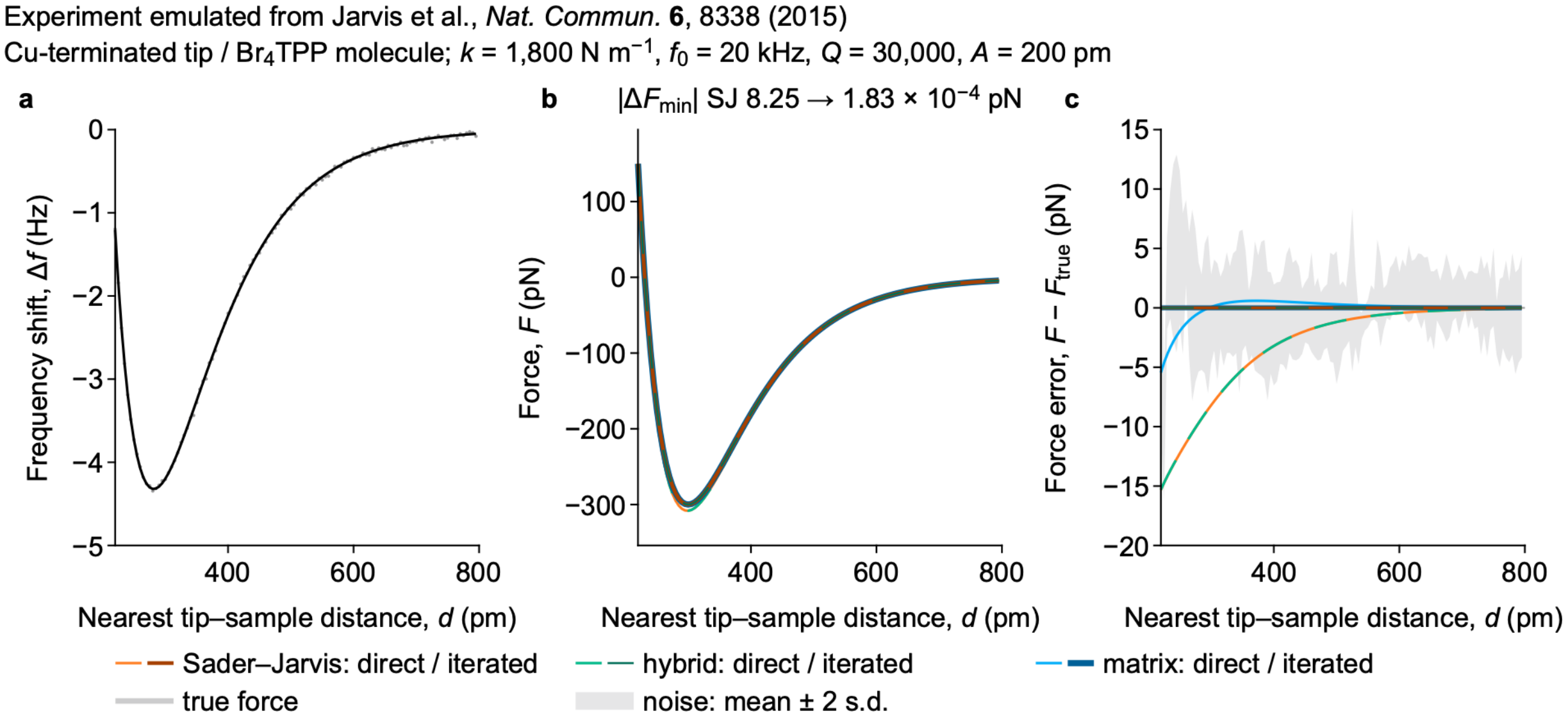

**Fig. R246 | Cu-terminated tip / $Br_4TPP$ molecule.** Panels as in Fig. R184. Experiment emulated from [R16]; $k$ = 1,800 N m$^{-1}$, $f_0$ = 20 kHz, $Q$ = 30,000, $A$ = 200 pm. Error of the force minimum without noise (SJ / hybrid / matrix): 8.25 / 8.24 / 0.067 pN direct, $1.8×10^{-4}$ / $1.8×10^{-4}$ / $5.2×10^{-5}$ pN iterated.

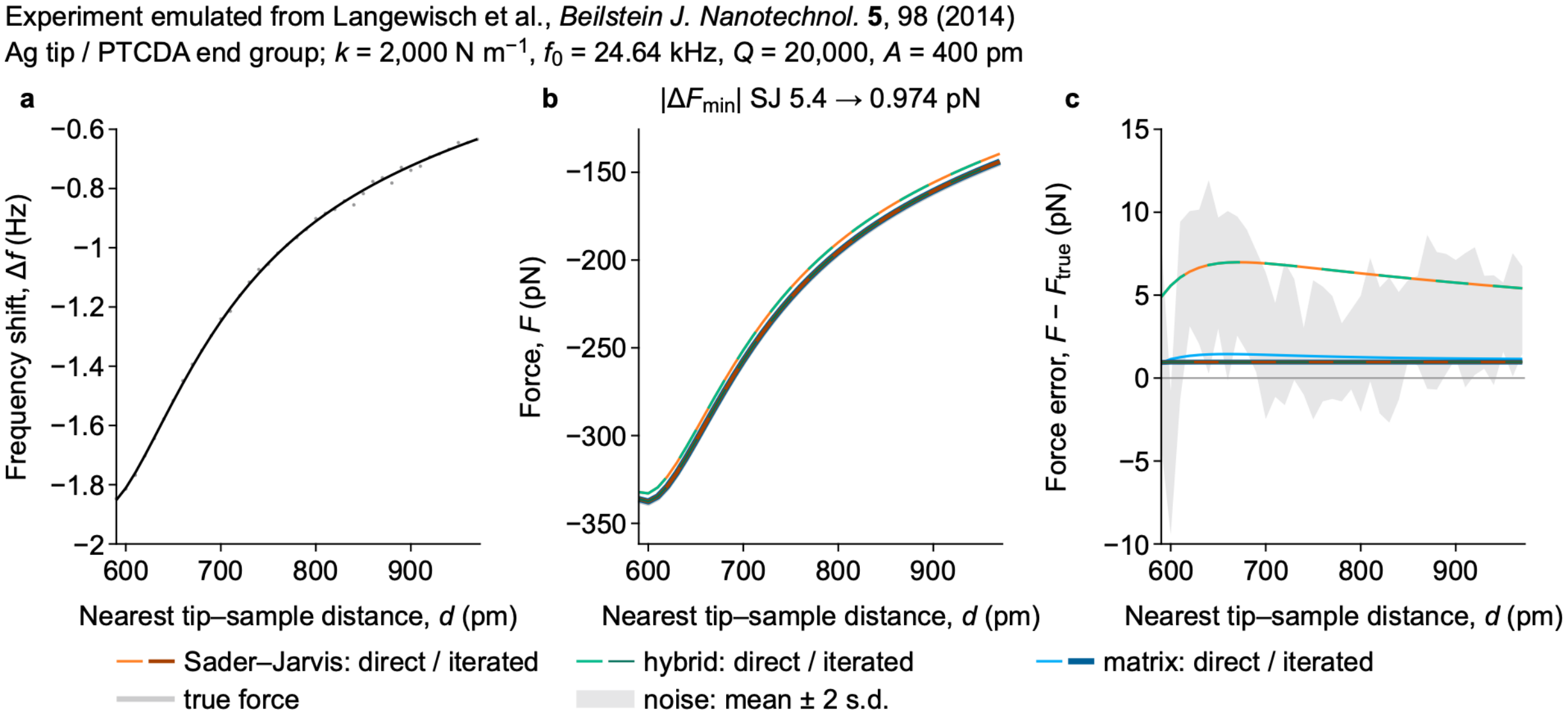

**Fig. R247 | Ag tip / PTCDA end group.** Panels as in Fig. R184. Experiment emulated from [R10]; $k$ = 2,000 N m$^{-1}$, $f_0$ = 24.64 kHz, $Q$ = 20,000, $A$ = 400 pm. Error of the force minimum without noise (SJ / hybrid / matrix): 5.40 / 5.40 / 1.11 pN direct, 0.97 / 0.97 / 0.97 pN iterated.

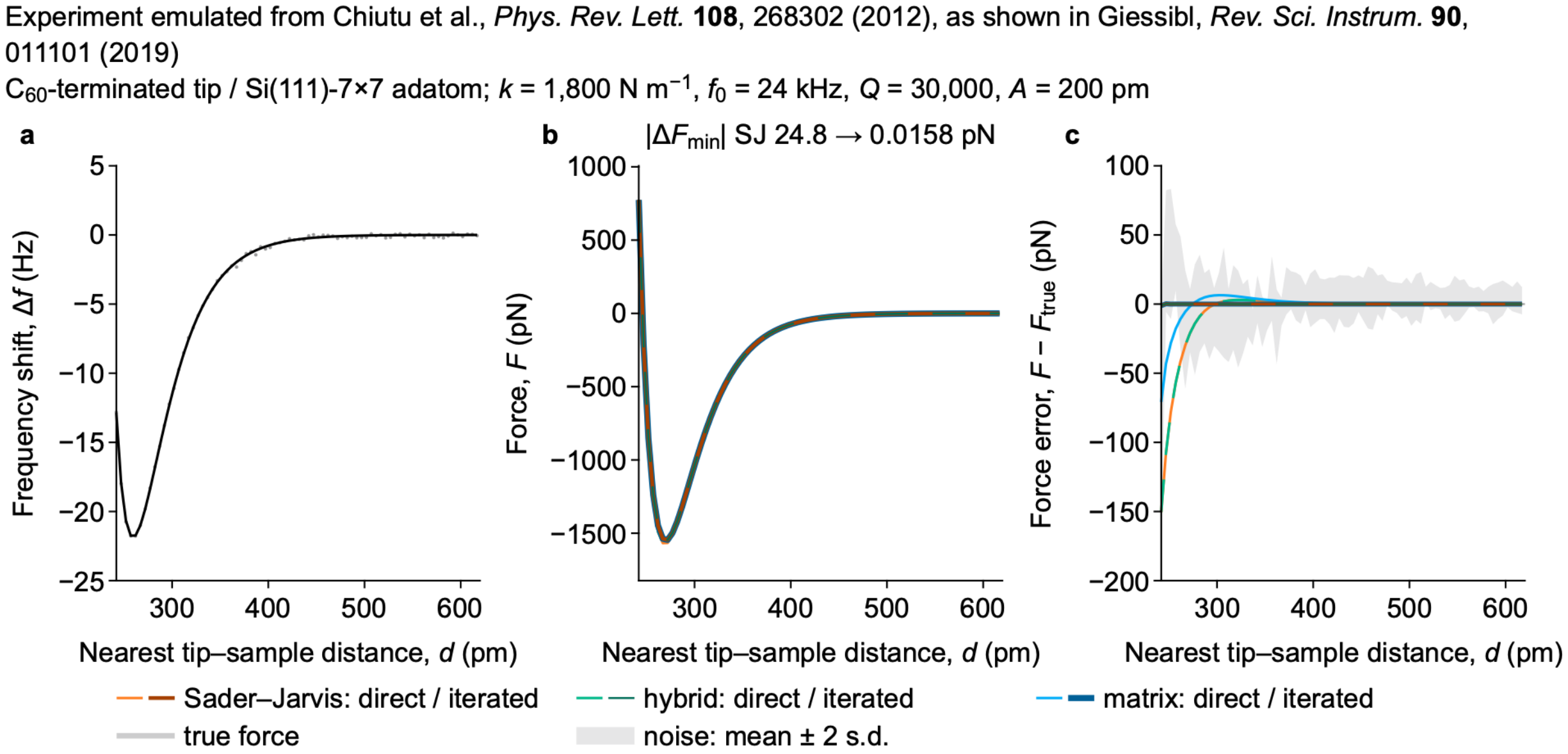

**Fig. R248 | $C_{60}$-terminated tip / Si(111)-7×7 adatom.** Panels as in Fig. R184. Experiment emulated from [R78], as shown in [R18]; $k$ = 1,800 N m$^{-1}$, $f_0$ = 24 kHz, $Q$ = 30,000, $A$ = 200 pm. Error of the force minimum without noise (SJ / hybrid / matrix): 24.8 / 24.8 / 3.18 pN direct, 0.016 / 0.016 / 0.011 pN iterated.

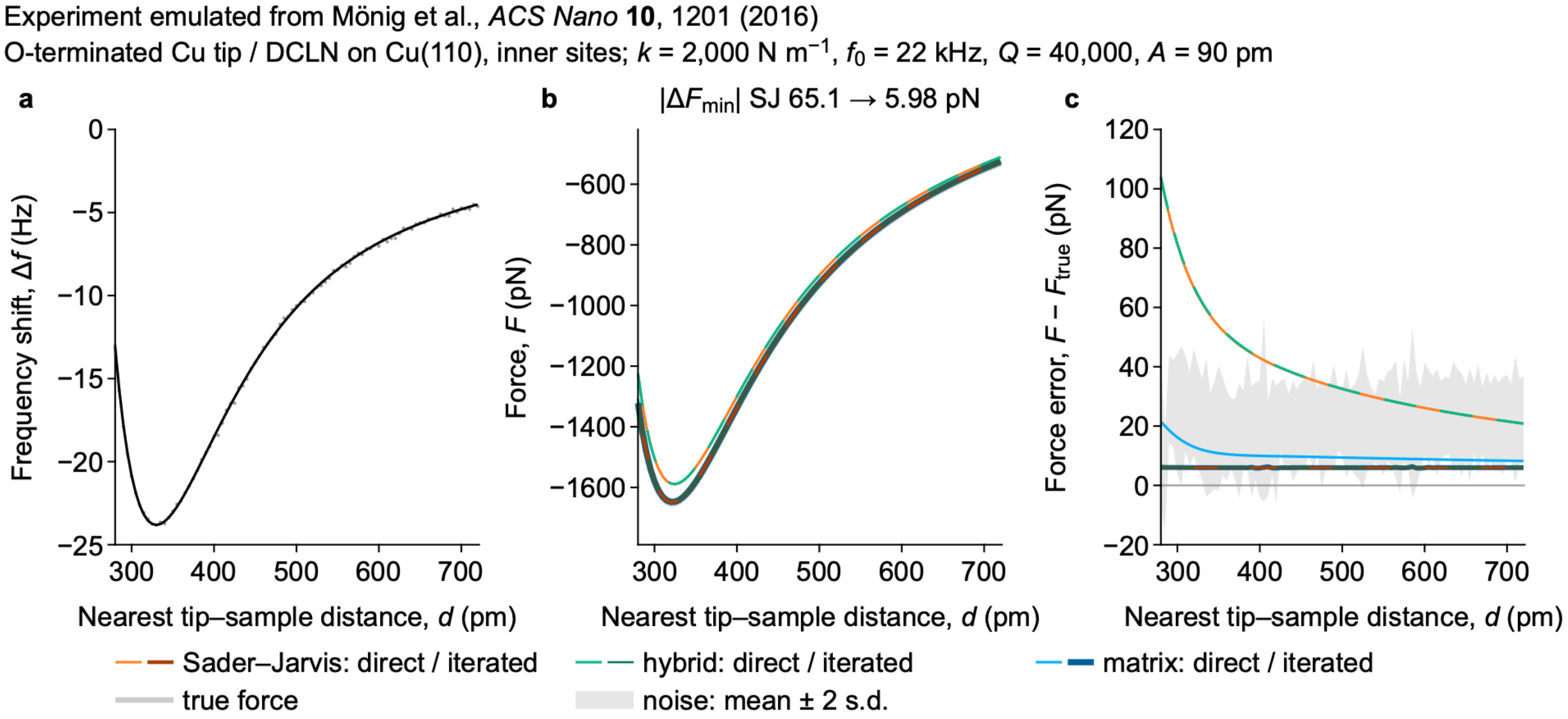

**Fig. R249 | O-terminated Cu tip / DCLN on Cu(110), inner sites.** Panels as in Fig. R184. Experiment emulated from [R79]; $k = 2{,}000$ N m$^{-1}$, $f_0 = 22$ kHz, $Q = 40{,}000$, $A = 90$ pm. Error of the force minimum without noise (SJ / hybrid / matrix): 65.1 / 65.4 / 12.8 pN direct, 5.98 / 5.98 / 5.99 pN iterated.

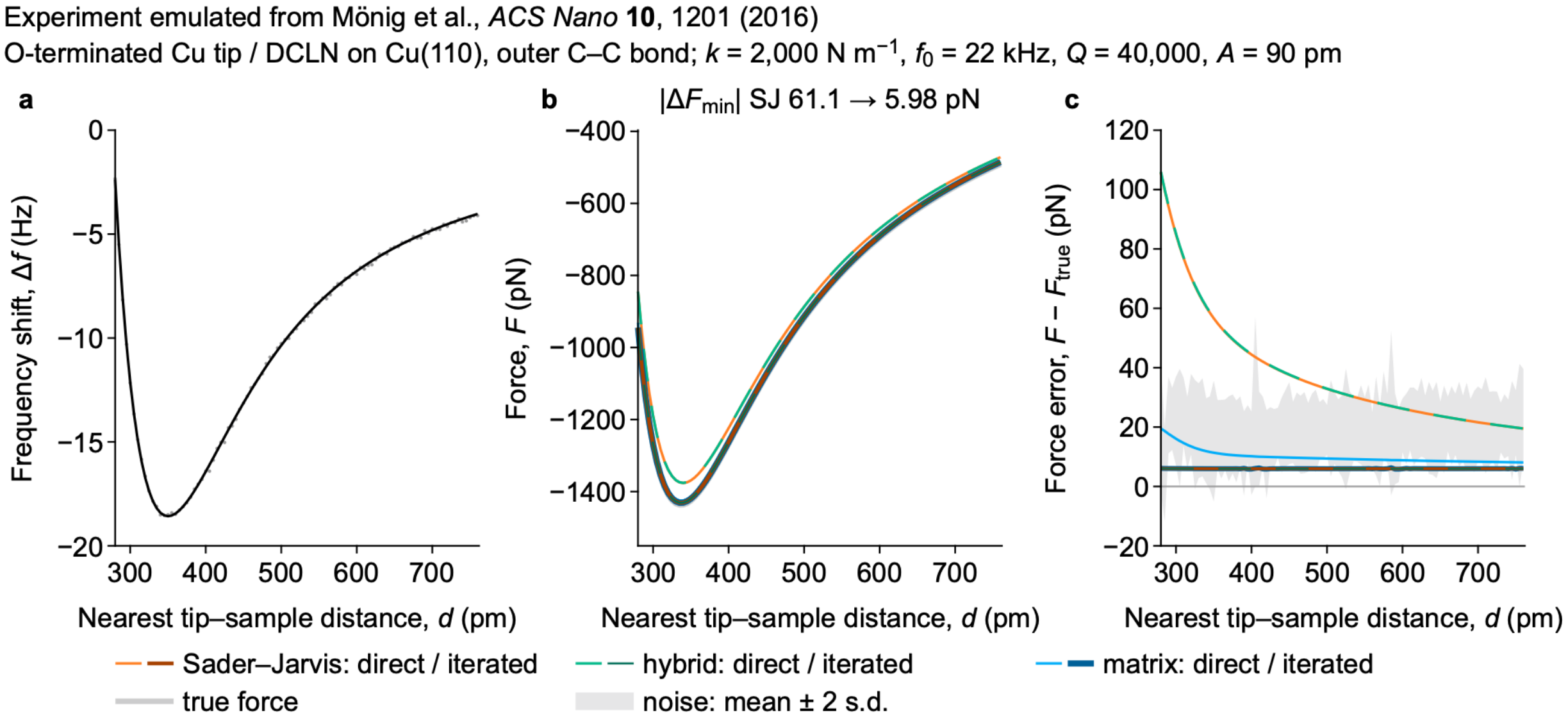

**Fig. R250 | O-terminated Cu tip / DCLN on Cu(110), outer C-C bond.** Panels as in Fig. R184. Experiment emulated from [R79]; $k = 2{,}000$ N m$^{-1}$, $f_0 = 22$ kHz, $Q = 40{,}000$, $A = 90$ pm. Error of the force minimum without noise (SJ / hybrid / matrix): 61.1 / 61.3 / 12.1 pN direct, 5.98 / 5.98 / 5.98 pN iterated.

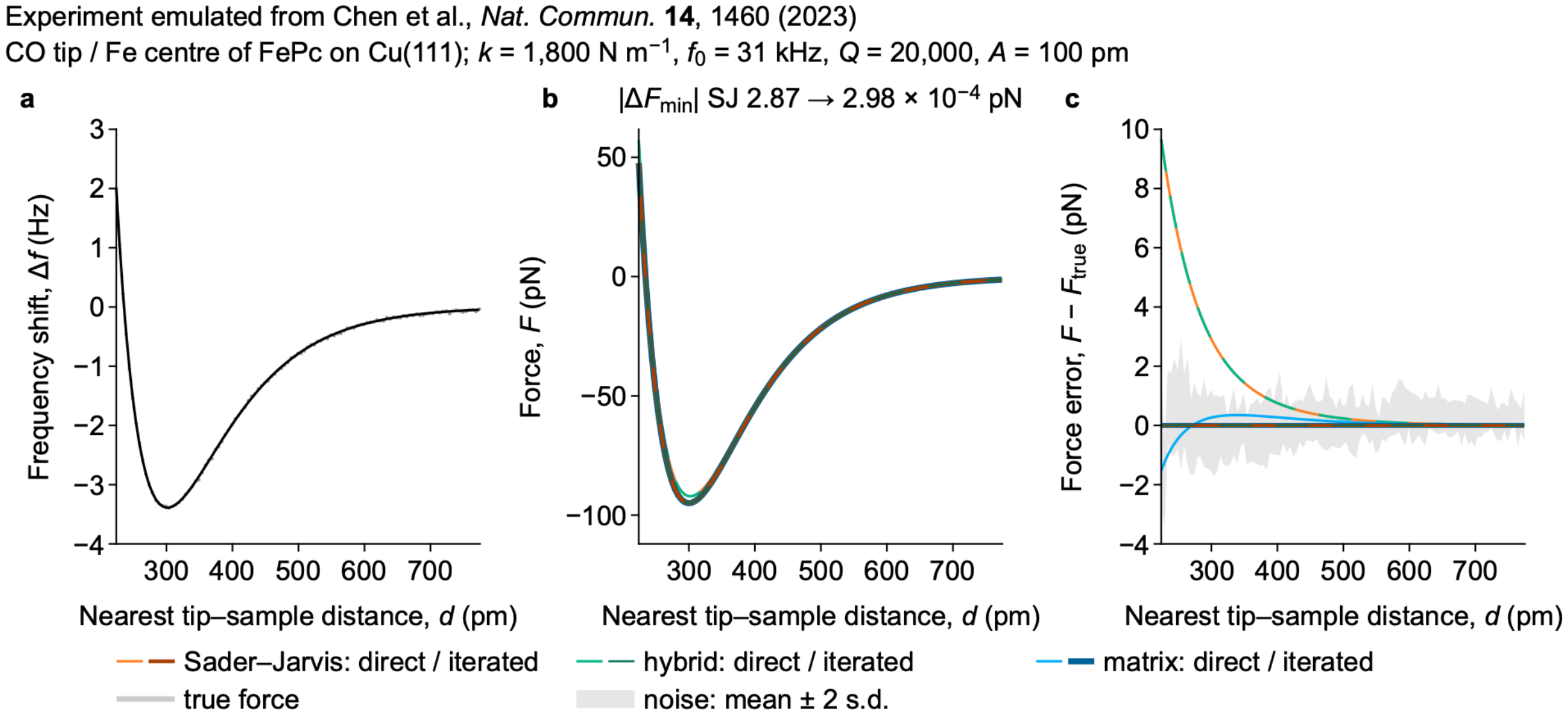

**Fig. R251 | CO tip / Fe centre of FePc on Cu(111).** Panels as in Fig. R184. Experiment emulated from [R61]; $k$ = 1,800 N m$^{-1}$, $f_0$ = 31 kHz, $Q$ = 20,000, $A$ = 100 pm. Error of the force minimum without noise (SJ / hybrid / matrix): 2.87 / 2.87 / 0.27 pN direct, $3.0×10^{-4}$ / $3.0×10^{-4}$ / $3.2×10^{-5}$ pN iterated.

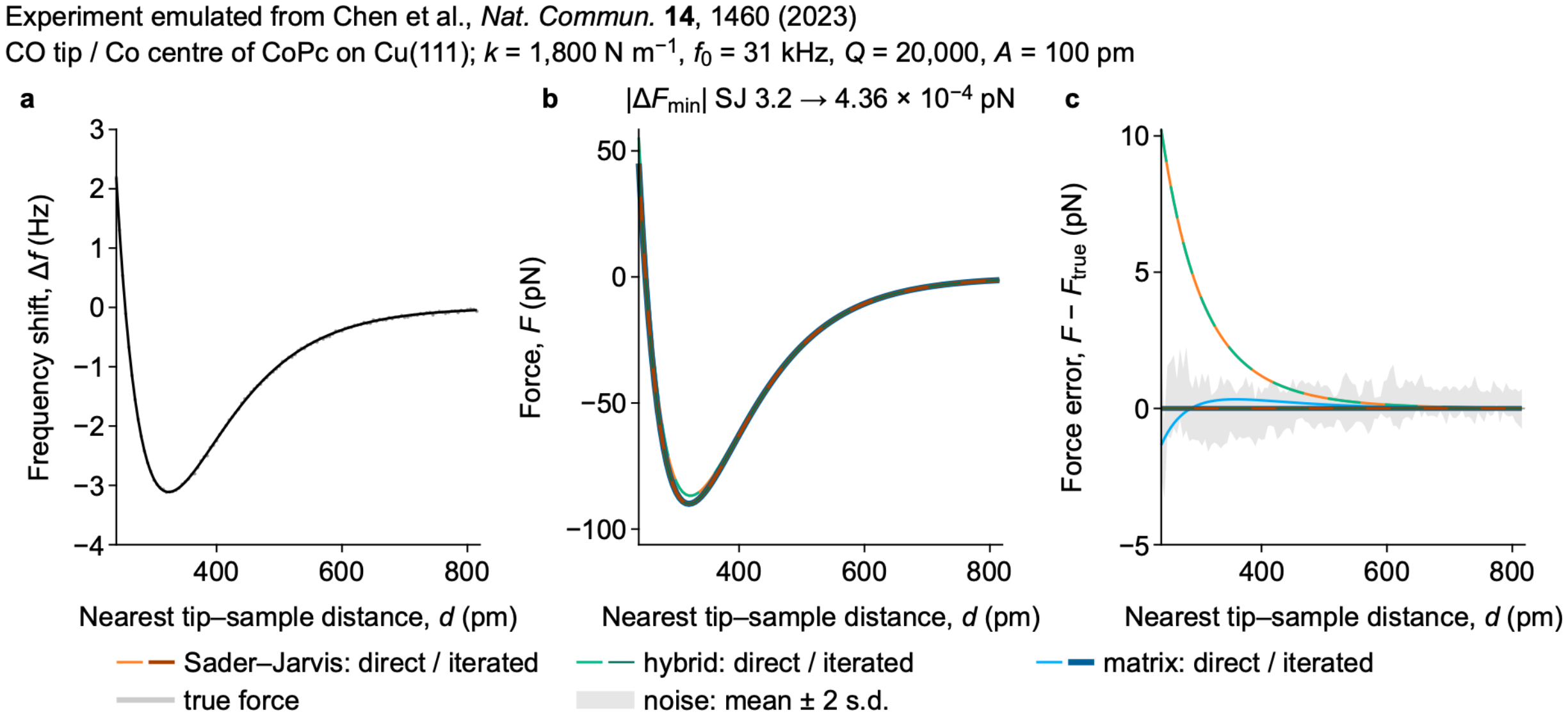

**Fig. R252 | CO tip / Co centre of CoPc on Cu(111).** Panels as in Fig. R184. Experiment emulated from [R61]; $k$ = 1,800 N m$^{-1}$, $f_0$ = 31 kHz, $Q$ = 20,000, $A$ = 100 pm. Error of the force minimum without noise (SJ / hybrid / matrix): 3.20 / 3.20 / 0.26 pN direct, $4.4×10^{-4}$ / $4.4×10^{-4}$ / $2.0×10^{-5}$ pN iterated.

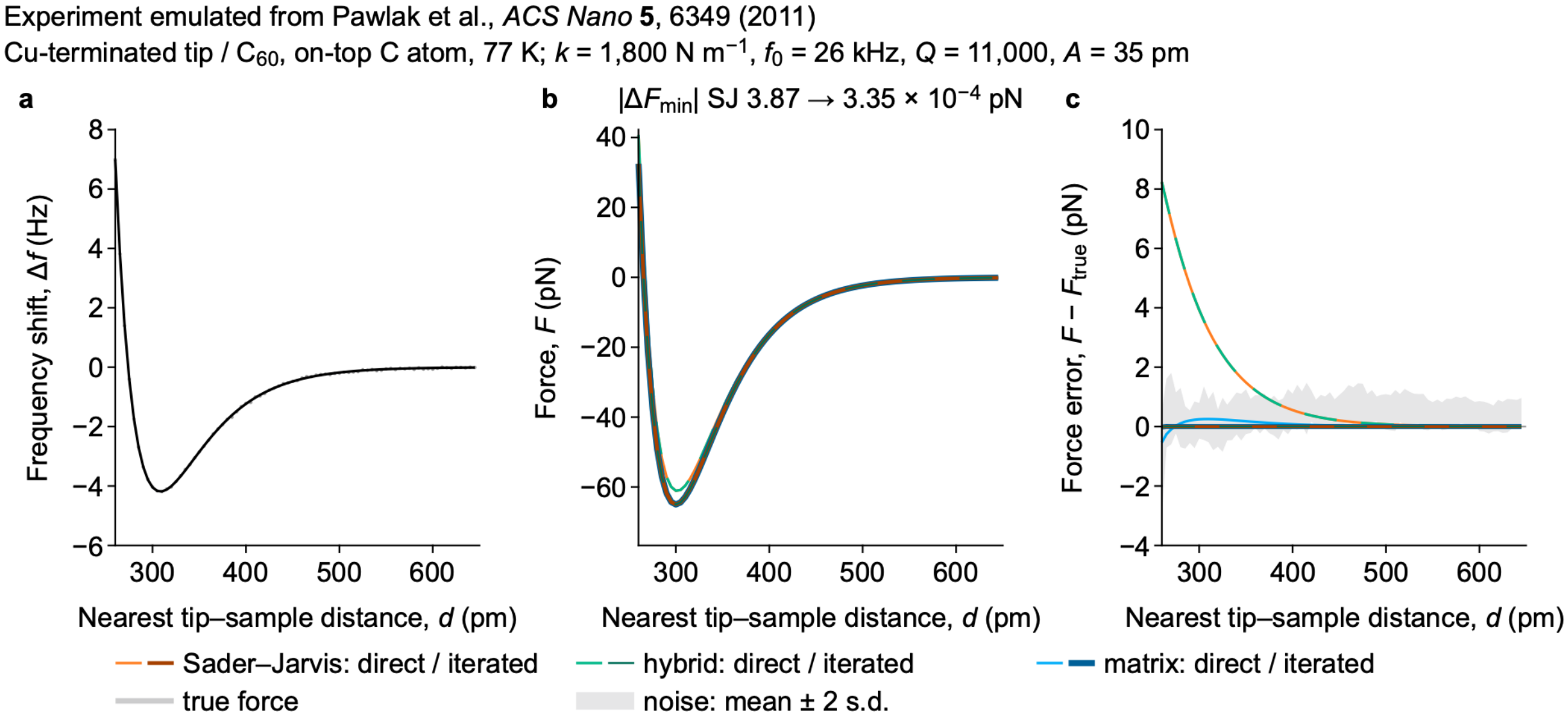

**Fig. R253 | Cu-terminated tip / $C_{60}$, on-top C atom, 77 K.** Panels as in Fig. R184. Experiment emulated from [R80]; $k = 1{,}800$ N $m^{-1}$, $f_0 = 26$ kHz, $Q = 11{,}000$, $A = 35$ pm. Error of the force minimum without noise (SJ / hybrid / matrix): 3.87 / 3.87 / 0.25 pN direct, $3.3×10^{-4}$ / $3.4×10^{-4}$ / $7.8×10^{-5}$ pN iterated.

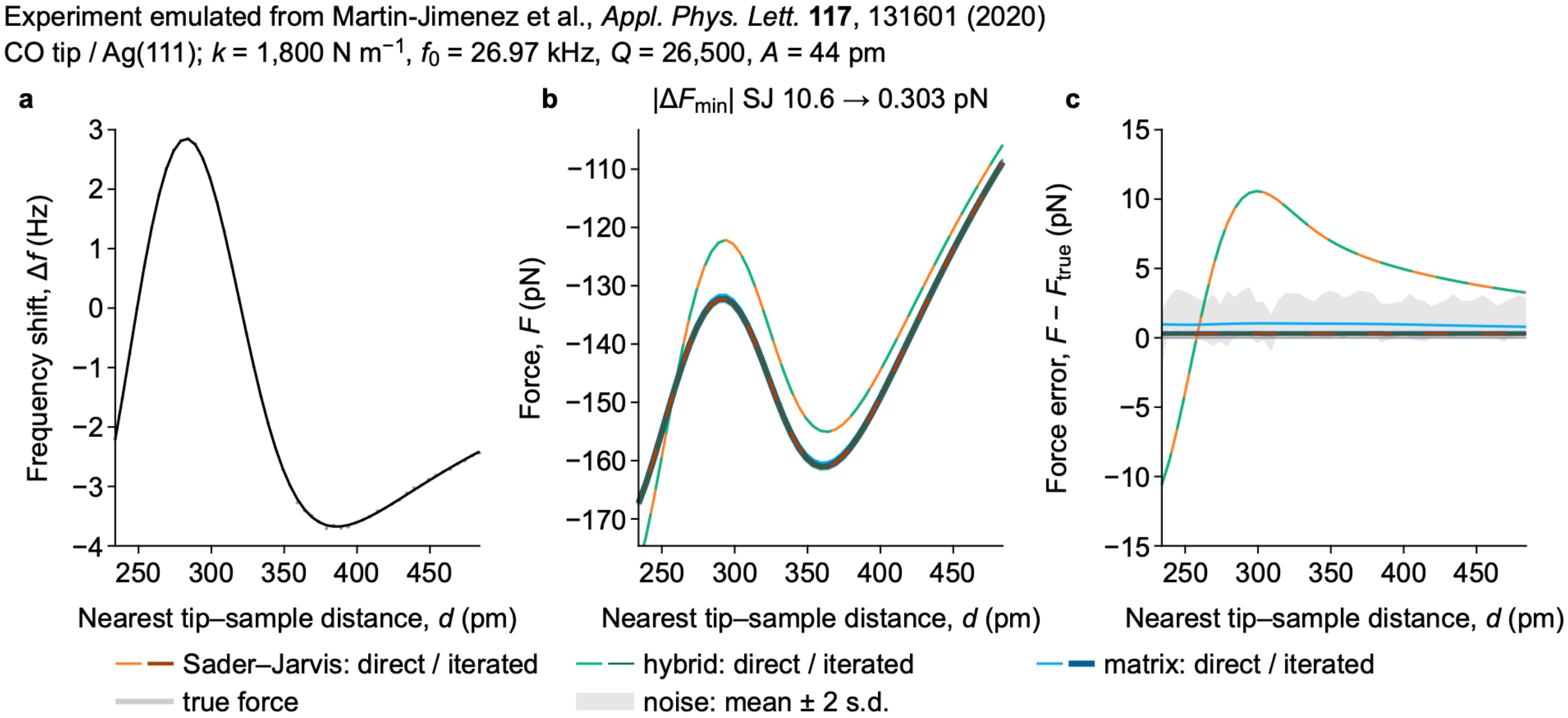

**Fig. R254 | CO tip / Ag(111).** Panels as in Fig. R184. Experiment emulated from [R38]; $k = 1{,}800$ N $m^{-1}$, $f_0 = 26.97$ kHz, $Q = 26{,}500$, $A = 44$ pm. Error of the force minimum without noise (SJ / hybrid / matrix): 10.6 / 10.6 / 0.97 pN direct, 0.3 / 0.3 / 0.3 pN iterated.

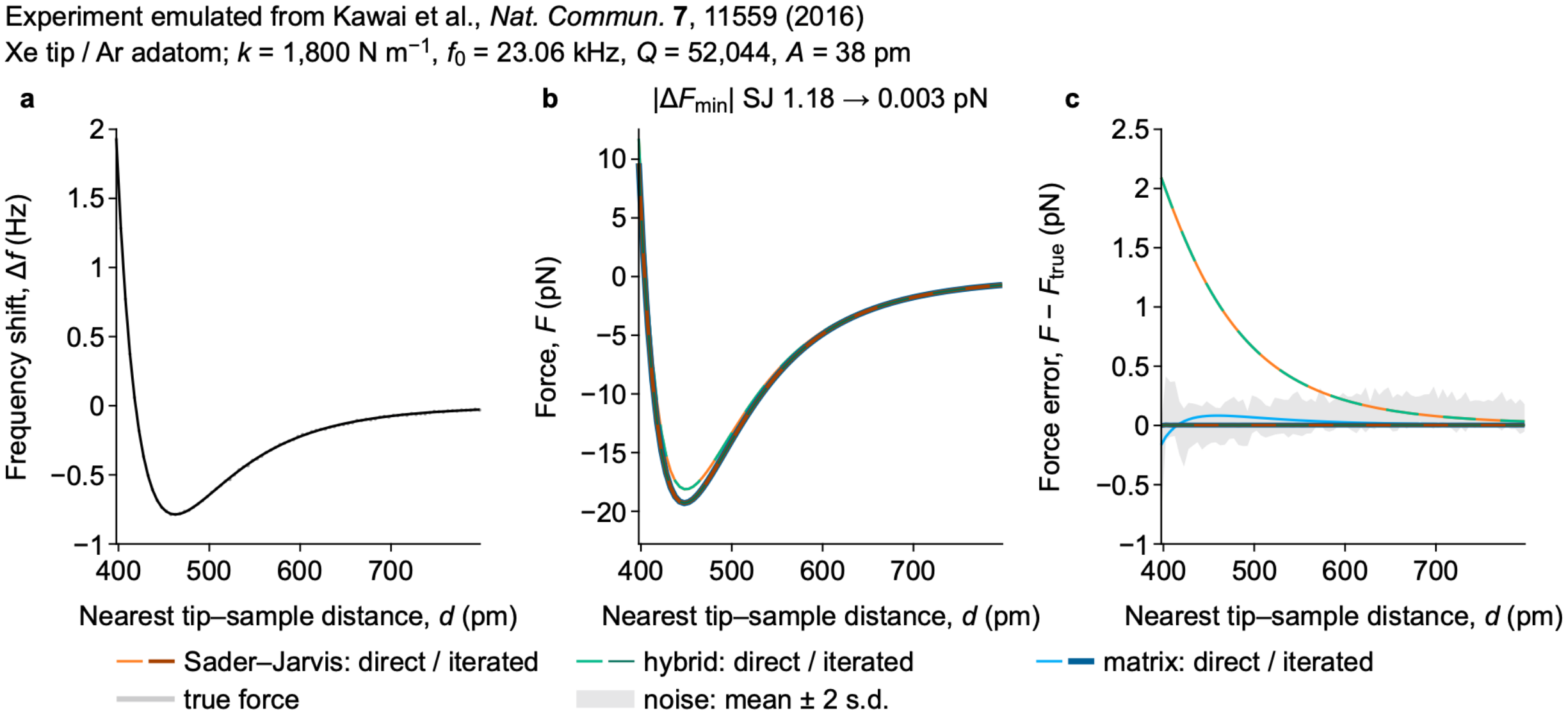

**Fig. R255 | Xe tip / Ar adatom.** Panels as in Fig. R184. Experiment emulated from [R6]; $k$ = 1,800 N $m^{-1}$, $f_0$ = 23.06 kHz, $Q$ = 52,044, $A$ = 38 pm. Error of the force minimum without noise (SJ / hybrid / matrix): 1.18 / 1.18 / 0.08 pN direct, 0.003 / 0.003 / 0.0029 pN iterated.

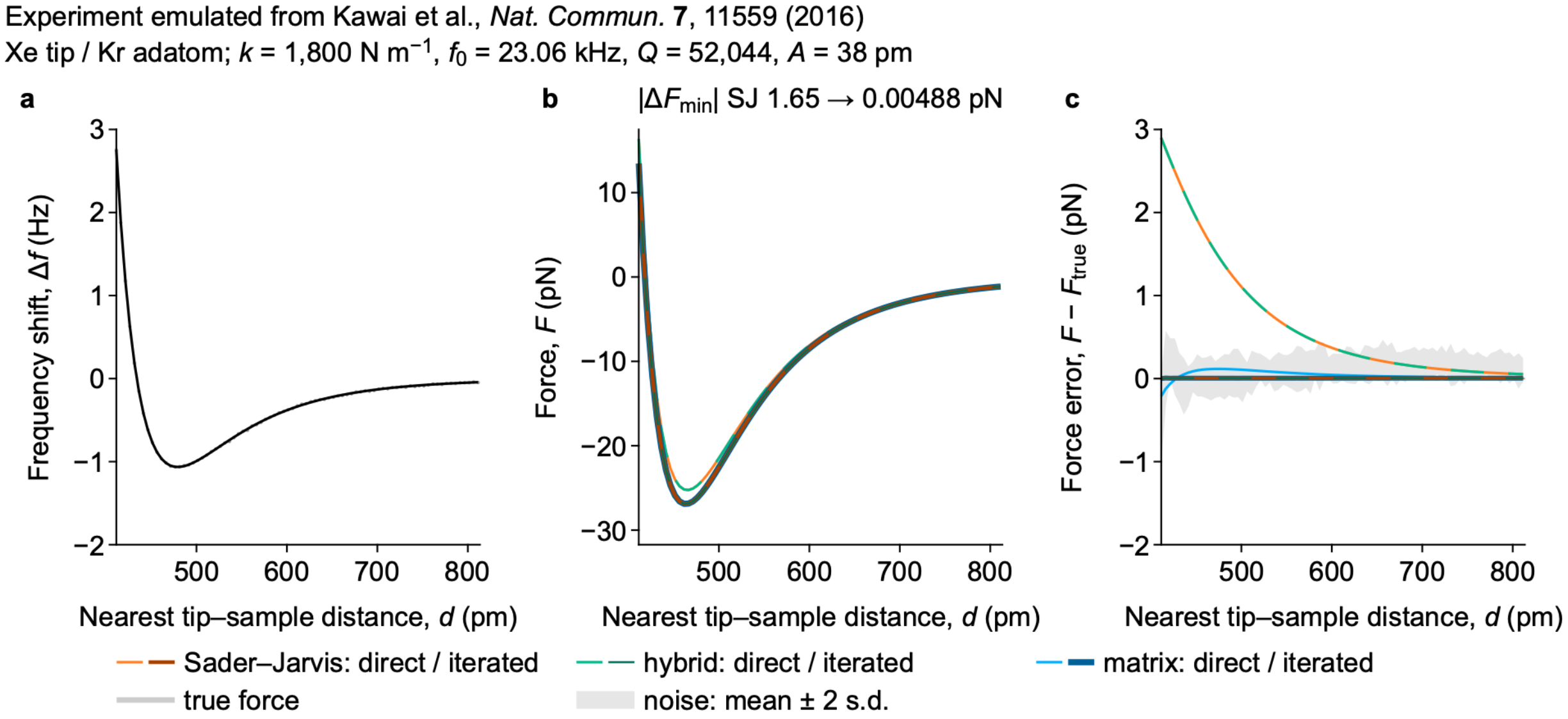

**Fig. R256 | Xe tip / Kr adatom.** Panels as in Fig. R184. Experiment emulated from [R6]; $k$ = 1,800 N $m^{-1}$, $f_0$ = 23.06 kHz, $Q$ = 52,044, $A$ = 38 pm. Error of the force minimum without noise (SJ / hybrid / matrix): 1.65 / 1.65 / 0.11 pN direct, 0.0049 / 0.0049 / 0.0048 pN iterated.

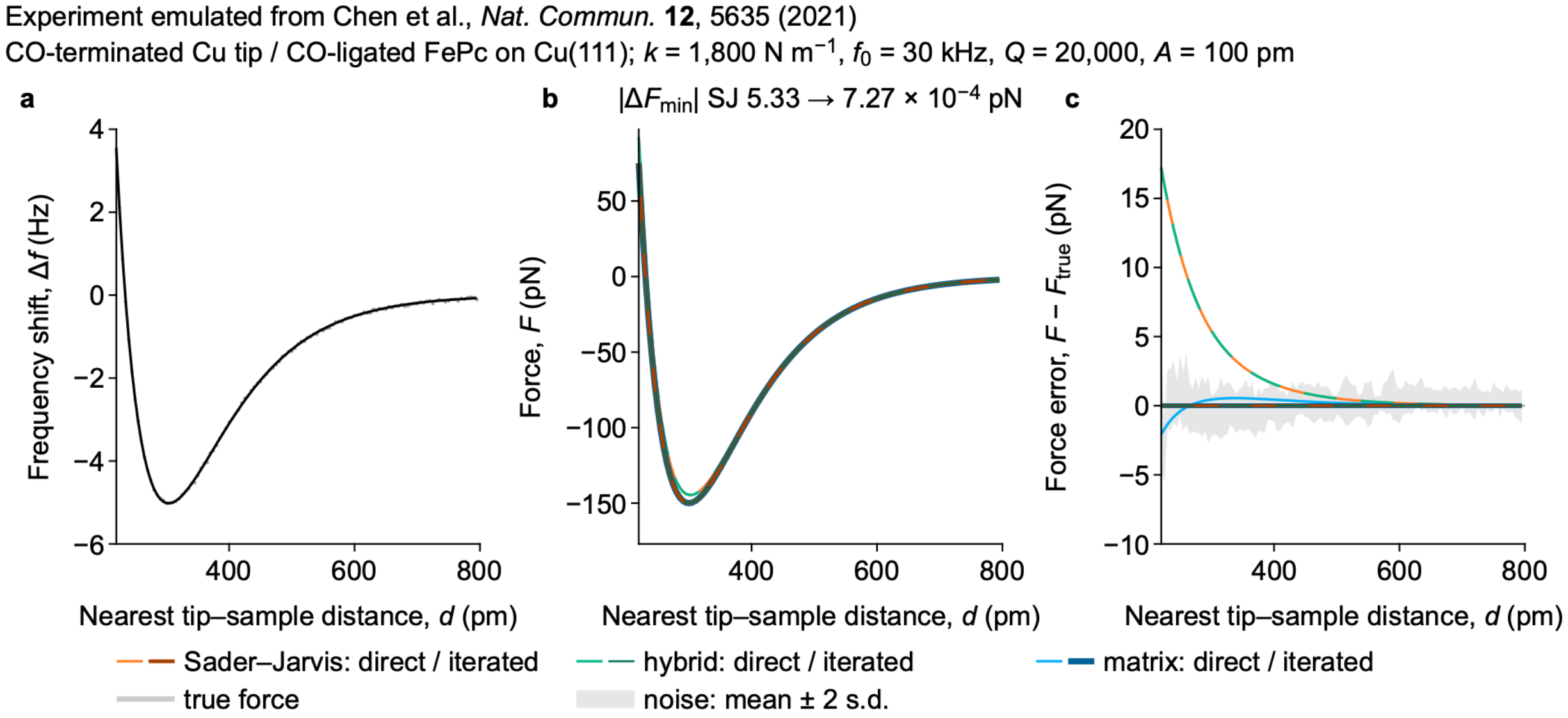

**Fig. R257 | CO-terminated Cu tip / CO-ligated FePc on Cu(111).** Panels as in Fig. R184. Experiment emulated from [R77]; $k$ = 1,800 N m$^{-1}$, $f_0$ = 30 kHz, $Q$ = 20,000, $A$ = 100 pm. Error of the force minimum without noise (SJ / hybrid / matrix): 5.33 / 5.34 / 0.45 pN direct, $7.3×10^{-4}$ / $7.3×10^{-4}$ / $3.1×10^{-5}$ pN iterated.

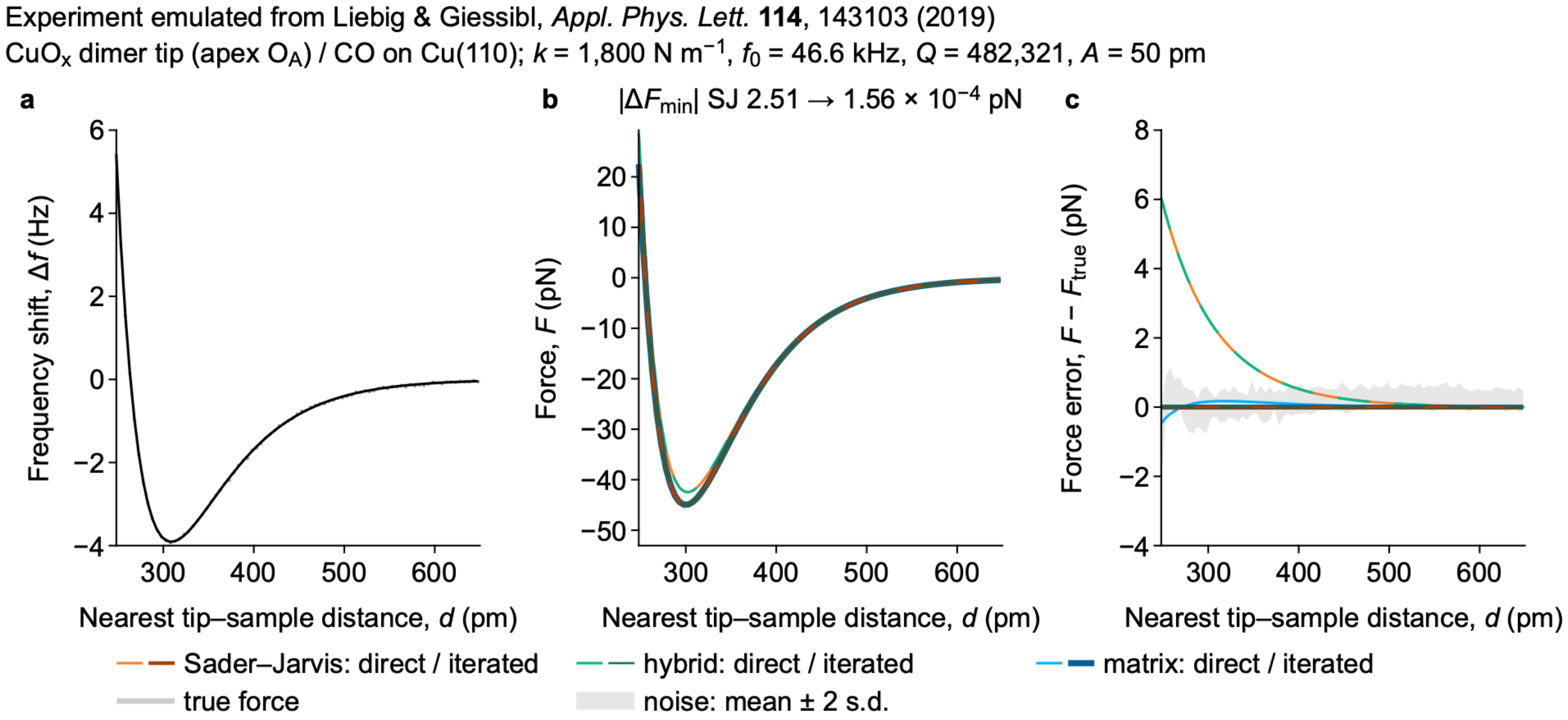

**Fig. R258 | $CuO_x$ dimer tip (apex $O_A$) / CO on Cu(110).** Panels as in Fig. R184. Experiment emulated from [R34]; $k$ = 1,800 N m$^{-1}$, $f_0$ = 46.6 kHz, $Q$ = 482,321, $A$ = 50 pm. Error of the force minimum without noise (SJ / hybrid / matrix): 2.51 / 2.51 / 0.16 pN direct, $1.6×10^{-4}$ / $1.5×10^{-4}$ / $2.0×10^{-5}$ pN iterated.

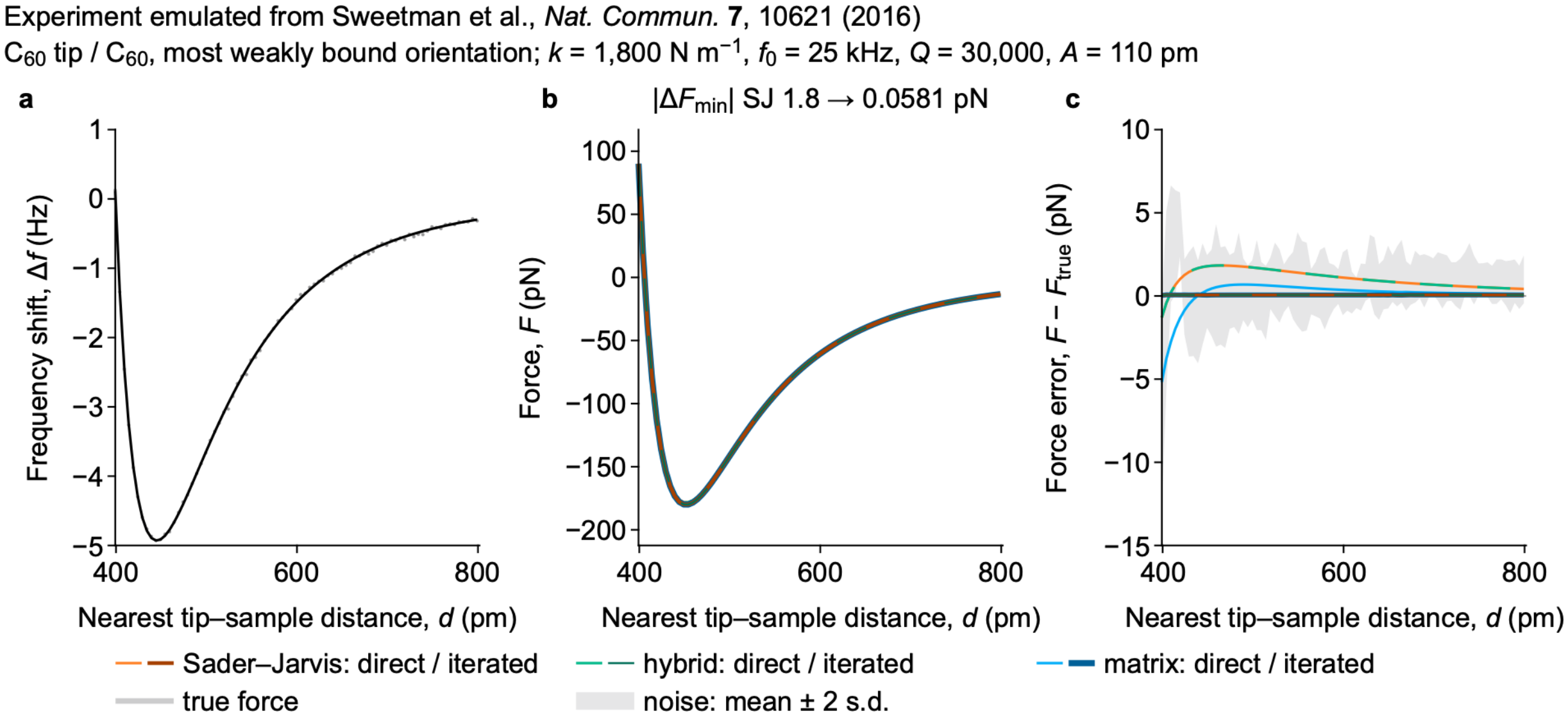

**Fig. R259 | $C_{60}$ tip / $C_{60}$, most weakly bound orientation.** Panels as in Fig. R184. Experiment emulated from [R14]; $k$ = 1,800 N m$^{-1}$, $f_0$ = 25 kHz, $Q$ = 30,000, $A$ = 110 pm. Error of the force minimum without noise (SJ / hybrid / matrix): 1.80 / 1.80 / 0.39 pN direct, 0.058 / 0.058 / 0.049 pN iterated.

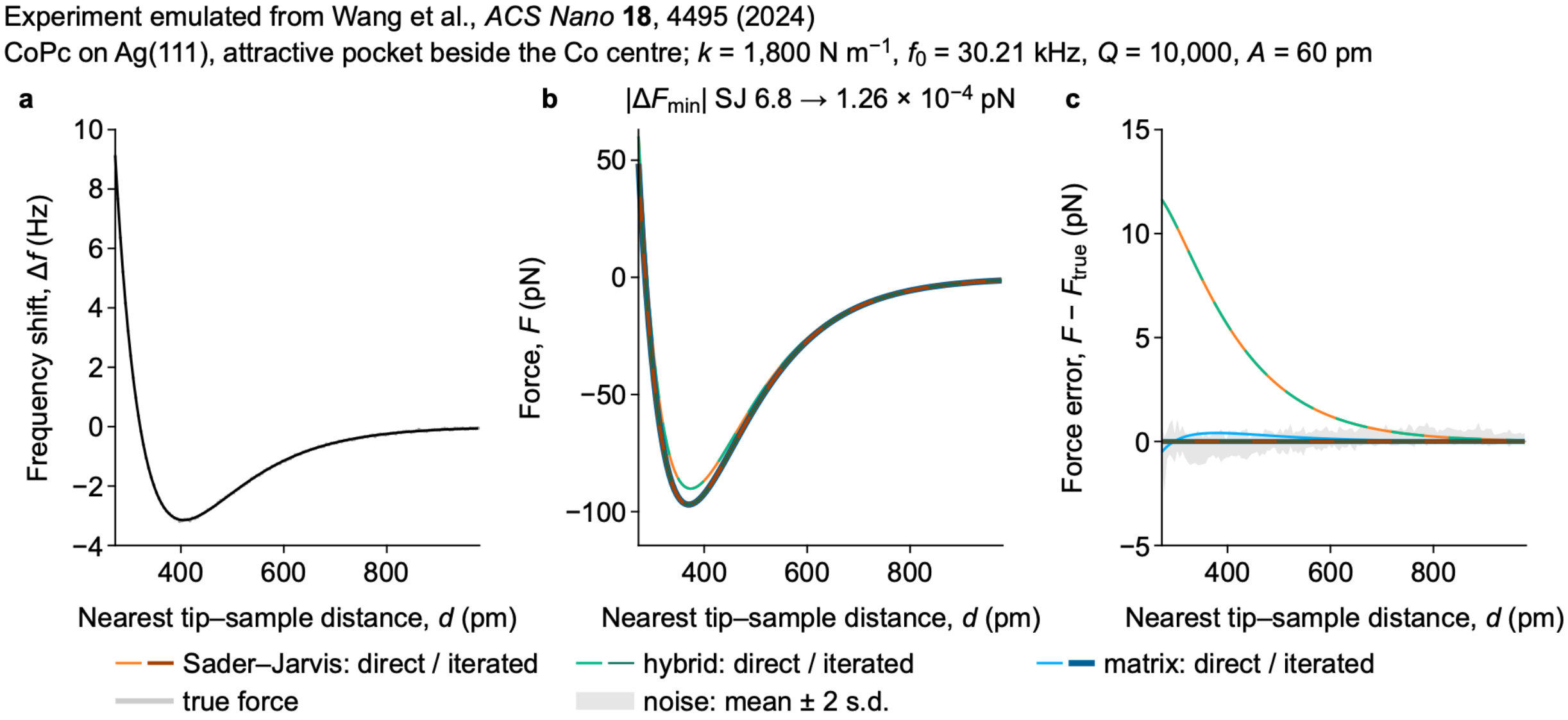

**Fig. R260 | CoPc on Ag(111), attractive pocket beside the Co centre.** Panels as in Fig. R184. Experiment emulated from [R40]; $k$ = 1,800 N m$^{-1}$, $f_0$ = 30.21 kHz, $Q$ = 10,000, $A$ = 60 pm. Error of the force minimum without noise (SJ / hybrid / matrix): 6.80 / 6.80 / 0.41 pN direct, $1.3×10^{-4}$ / $1.3×10^{-4}$ / $1.1×10^{-4}$ pN iterated.

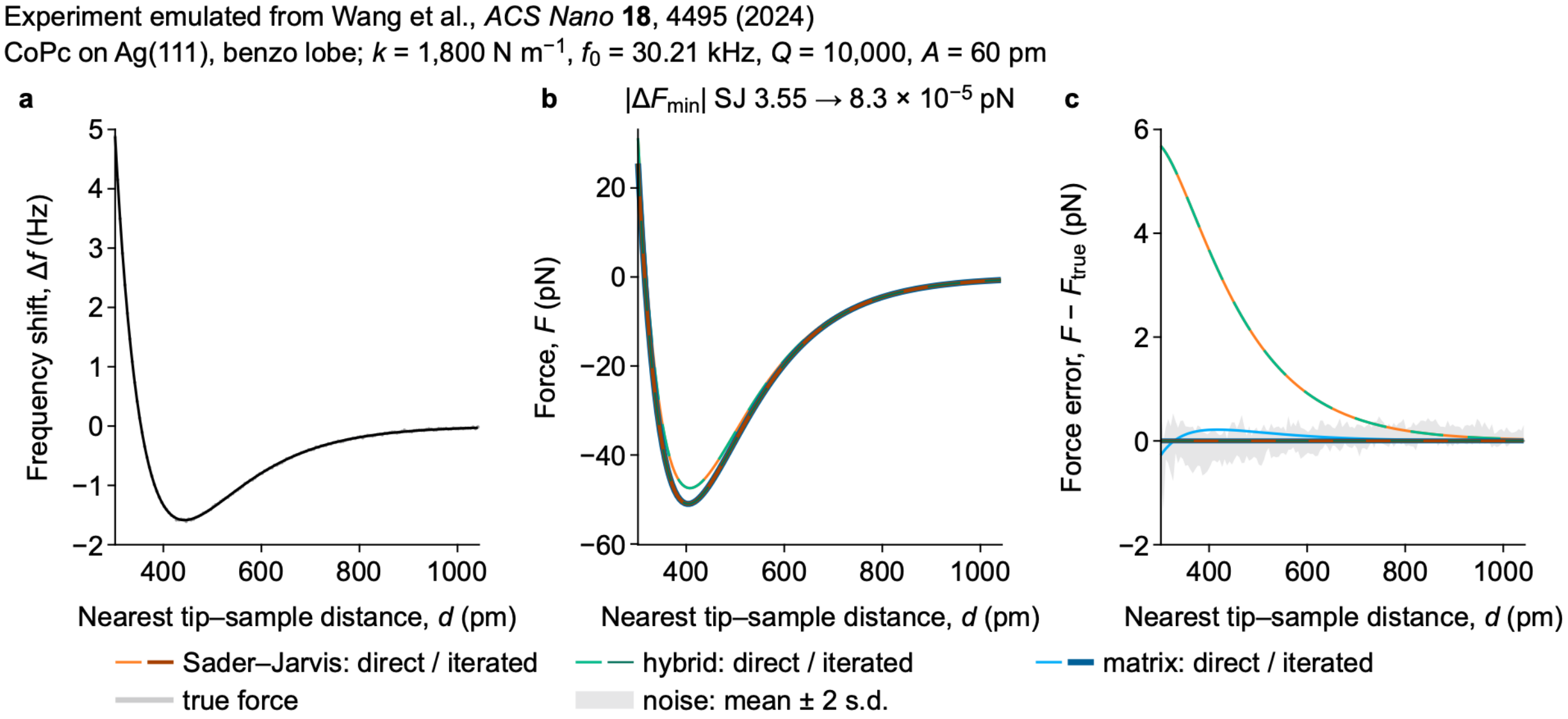

**Fig. R261 | CoPc on Ag(111), benzo lobe.** Panels as in Fig. R184. Experiment emulated from [R40]; $k$ = 1,800 N m$^{-1}$, $f_0$ = 30.21 kHz, $Q$ = 10,000, $A$ = 60 pm. Error of the force minimum without noise (SJ / hybrid / matrix): 3.55 / 3.55 / 0.21 pN direct, $8.3 \times 10^{-5}$ / $8.3 \times 10^{-5}$ / $2.0 \times 10^{-5}$ pN iterated.

## R4.6 Exchange and Difference

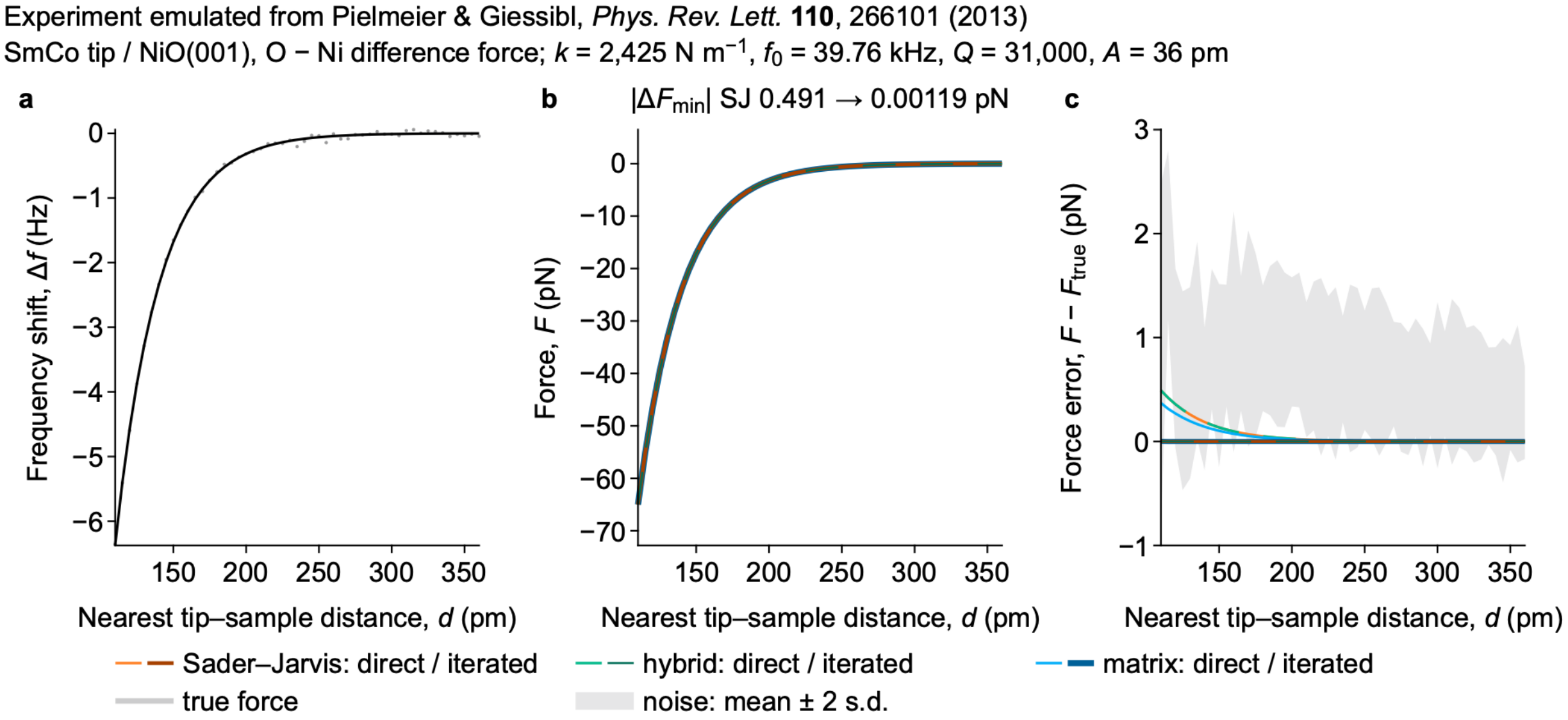

**Fig. R262 | SmCo tip / NiO(001), O − Ni difference force.** Panels as in Fig. R184. Experiment emulated from [R42]; $k$ = 2,425 N m$^{-1}$, $f_0$ = 39.76 kHz, $Q$ = 31,000, $A$ = 36 pm. Error of the force minimum without noise (SJ / hybrid / matrix): 0.49 / 0.49 / 0.37 pN direct, 0.0012 / 0.0012 / 0.0014 pN iterated.

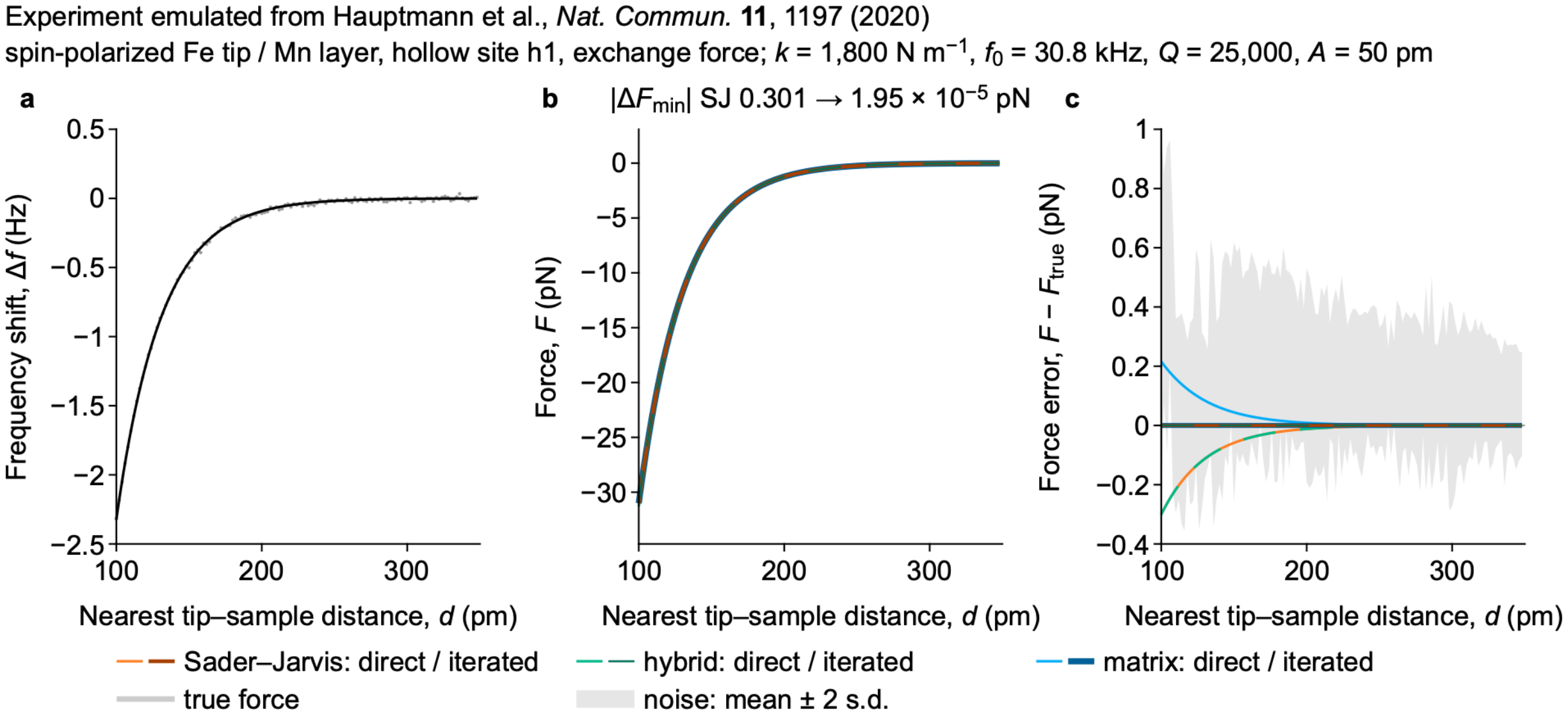

**Fig. R263 | Spin-polarized Fe tip / Mn layer, hollow site h1, exchange force.** Panels as in Fig. R184. Experiment emulated from [R41]; $k$ = 1,800 N m$^{-1}$, $f_0$ = 30.8 kHz, $Q$ = 25,000, $A$ = 50 pm. Error of the force minimum without noise (SJ / hybrid / matrix): 0.3 / 0.3 / 0.22 pN direct, $1.9×10^{-5}$ / $1.9×10^{-5}$ / $1.2×10^{-5}$ pN iterated.

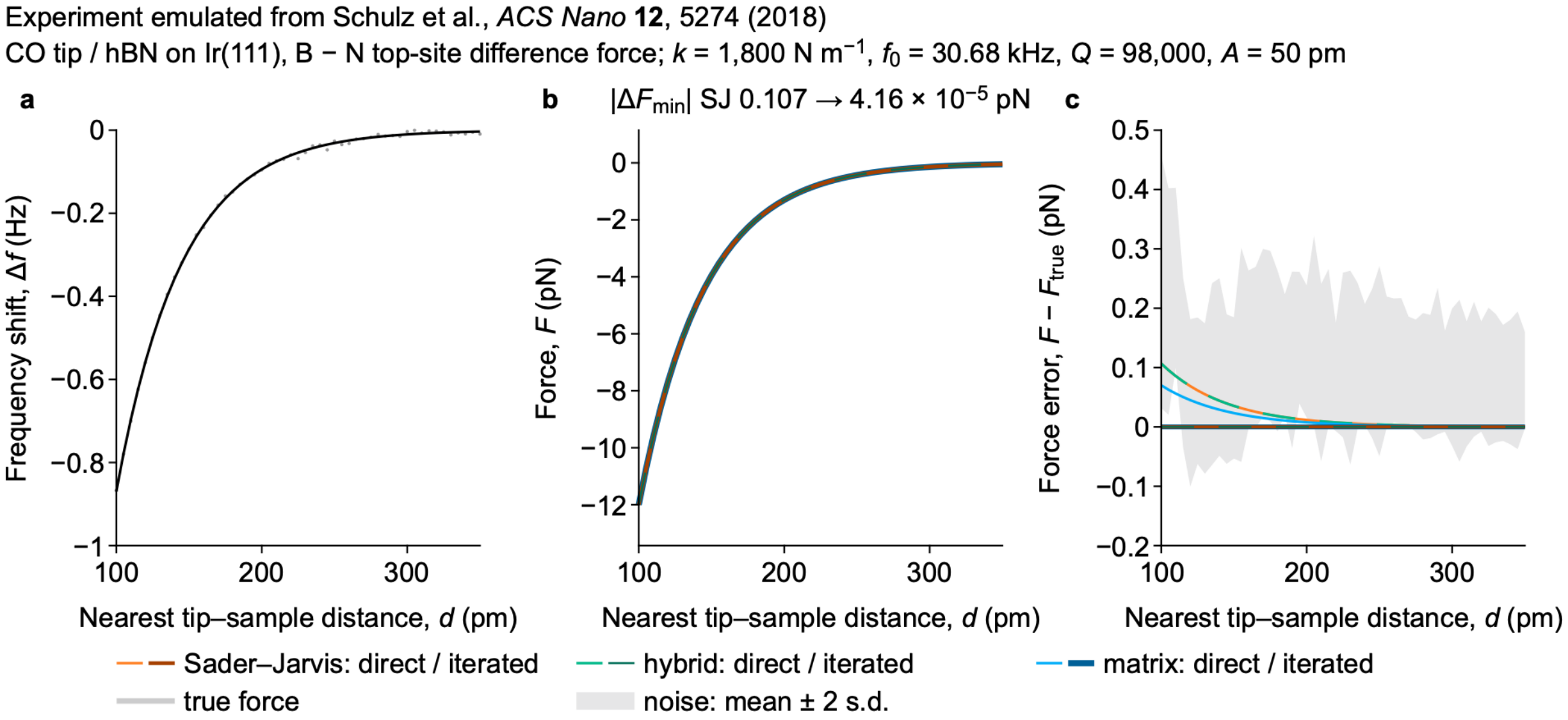

**Fig. R264 | CO tip / hBN on Ir(111), B − N top-site difference force.** Panels as in Fig. R184. Experiment emulated from [R39]; $k$ = 1,800 N m$^{-1}$, $f_0$ = 30.68 kHz, $Q$ = 98,000, $A$ = 50 pm. Error of the force minimum without noise (SJ / hybrid / matrix): 0.11 / 0.11 / 0.07 pN direct, $4.2×10^{-5}$ / $4.2×10^{-5}$ / $5.2×10^{-5}$ pN iterated.

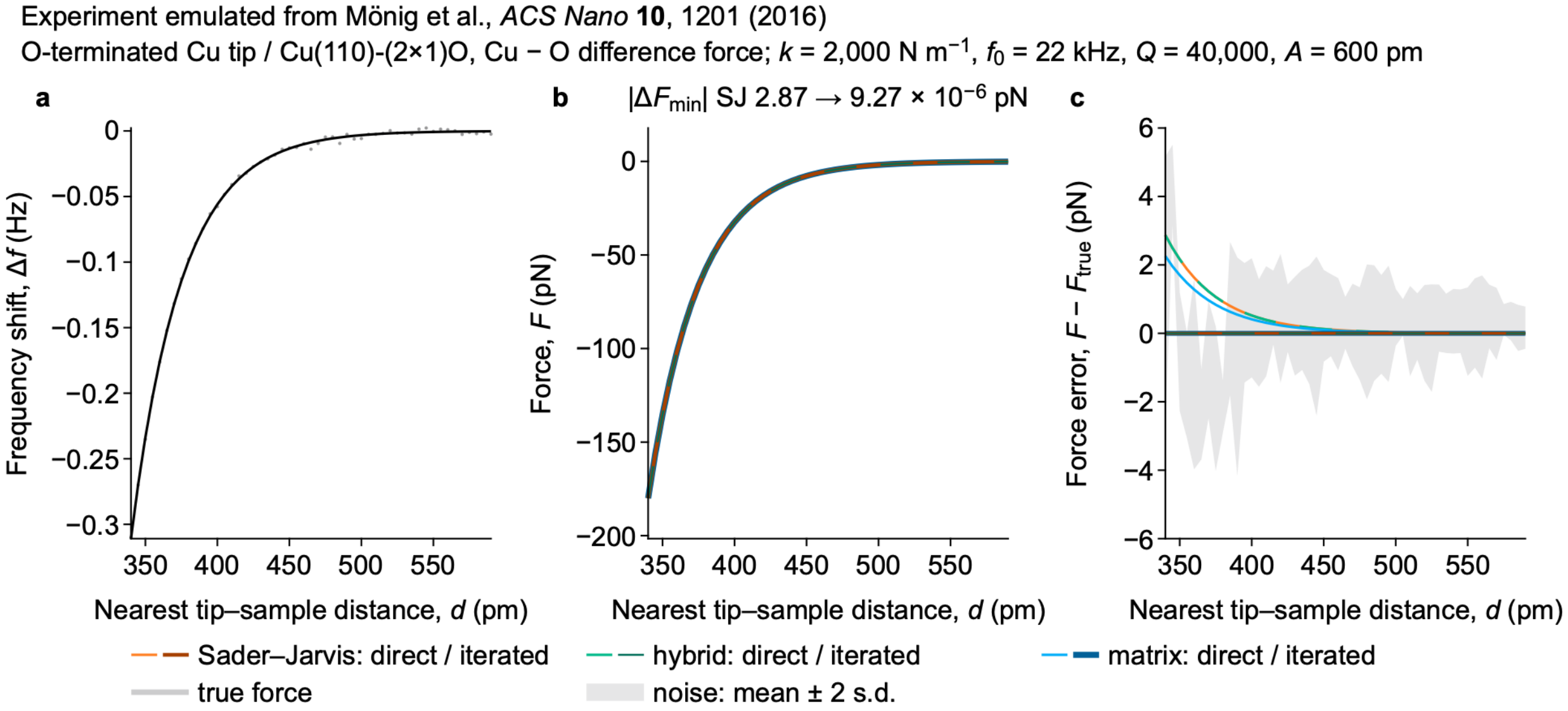

**Fig. R265 | O-terminated Cu tip / Cu(110)-(2×1)O, Cu − O difference force.** Panels as in Fig. R184. Experiment emulated from [R79]; $k$ = 2,000 N m$^{-1}$, $f_0$ = 22 kHz, $Q$ = 40,000, $A$ = 600 pm. Error of the force minimum without noise (SJ / hybrid / matrix): 2.87 / 2.87 / 2.26 pN direct, $9.3×10^{-6}$ / $9.3×10^{-6}$ / 0.001 pN iterated.

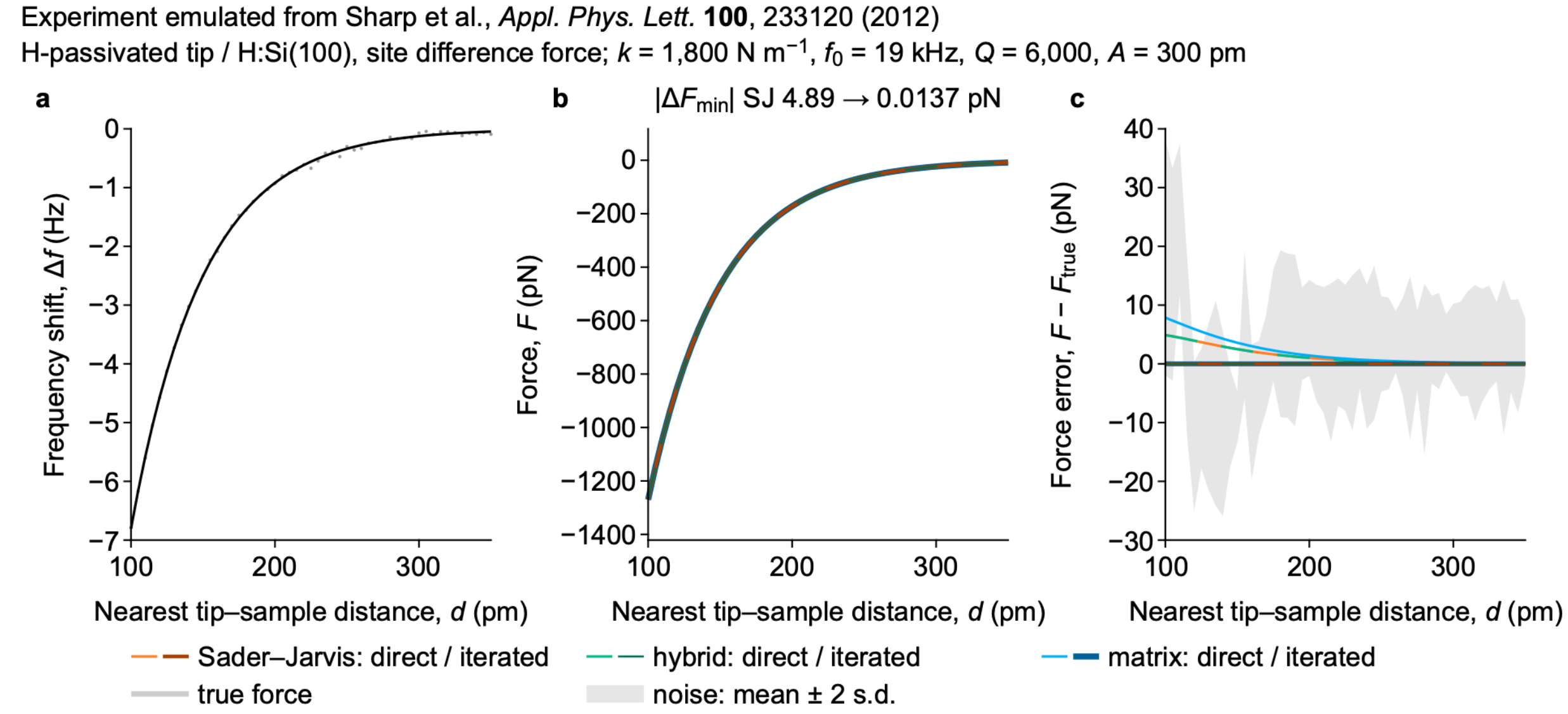

**Fig. R266 | H-passivated tip / H:Si(100), site difference force.** Panels as in Fig. R184. Experiment emulated from [R81]; $k$ = 1,800 N m$^{-1}$, $f_0$ = 19 kHz, $Q$ = 6,000, $A$ = 300 pm. Error of the force minimum without noise (SJ / hybrid / matrix): 4.89 / 4.89 / 7.86 pN direct, 0.014 / 0.014 / 0.014 pN iterated.

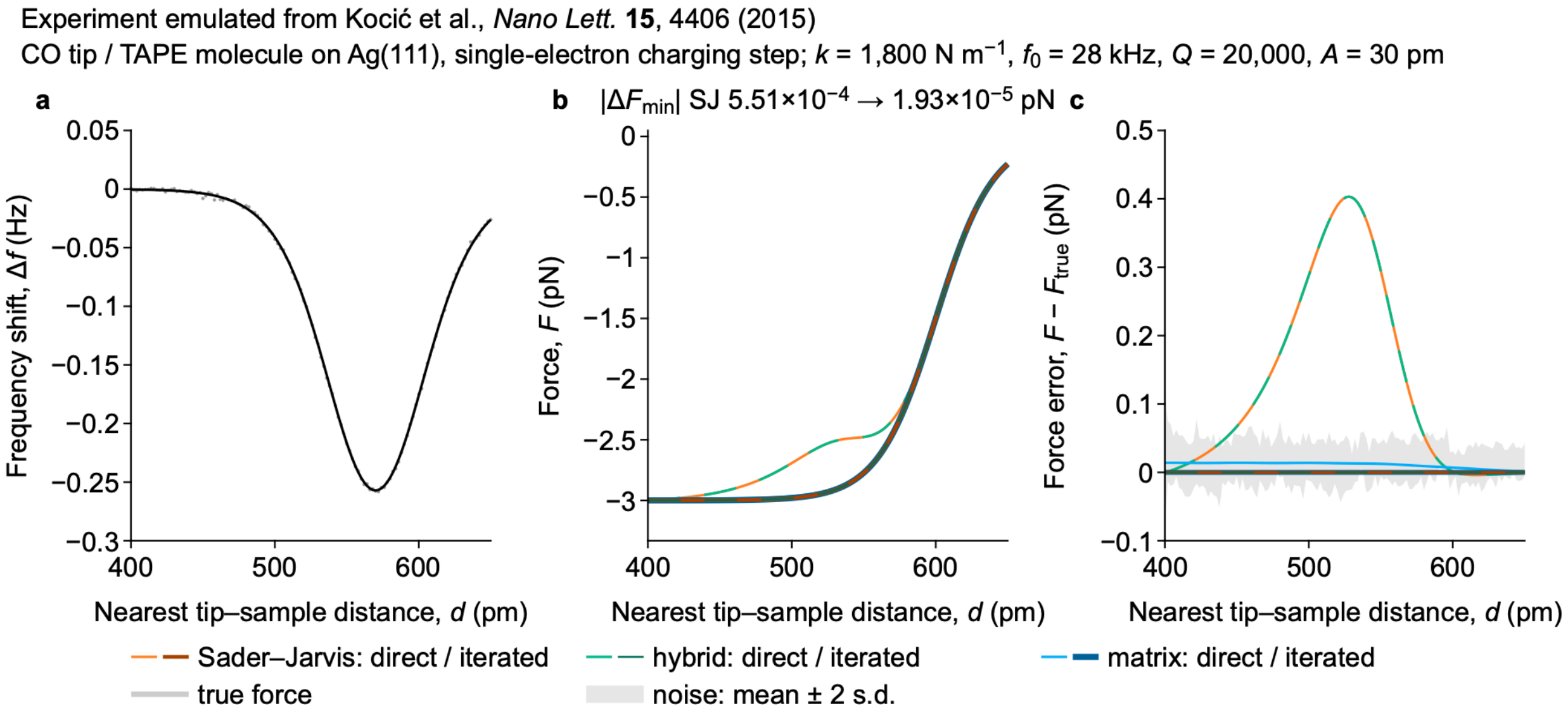

**Fig. R267 | CO tip / TAPE molecule on Ag(111), single-electron charging step.** Panels as in Fig. R184. Experiment emulated from [R36]; $k$ = 1,800 N m$^{-1}$, $f_0$ = 28 kHz, $Q$ = 20,000, $A$ = 30 pm. Error of the force minimum without noise (SJ / hybrid / matrix): $5.5×10^{-4}$ / $5.4×10^{-4}$ / 0.014 pN direct, $1.9×10^{-5}$ / $1.9×10^{-5}$ / $2.7×10^{-6}$ pN iterated.

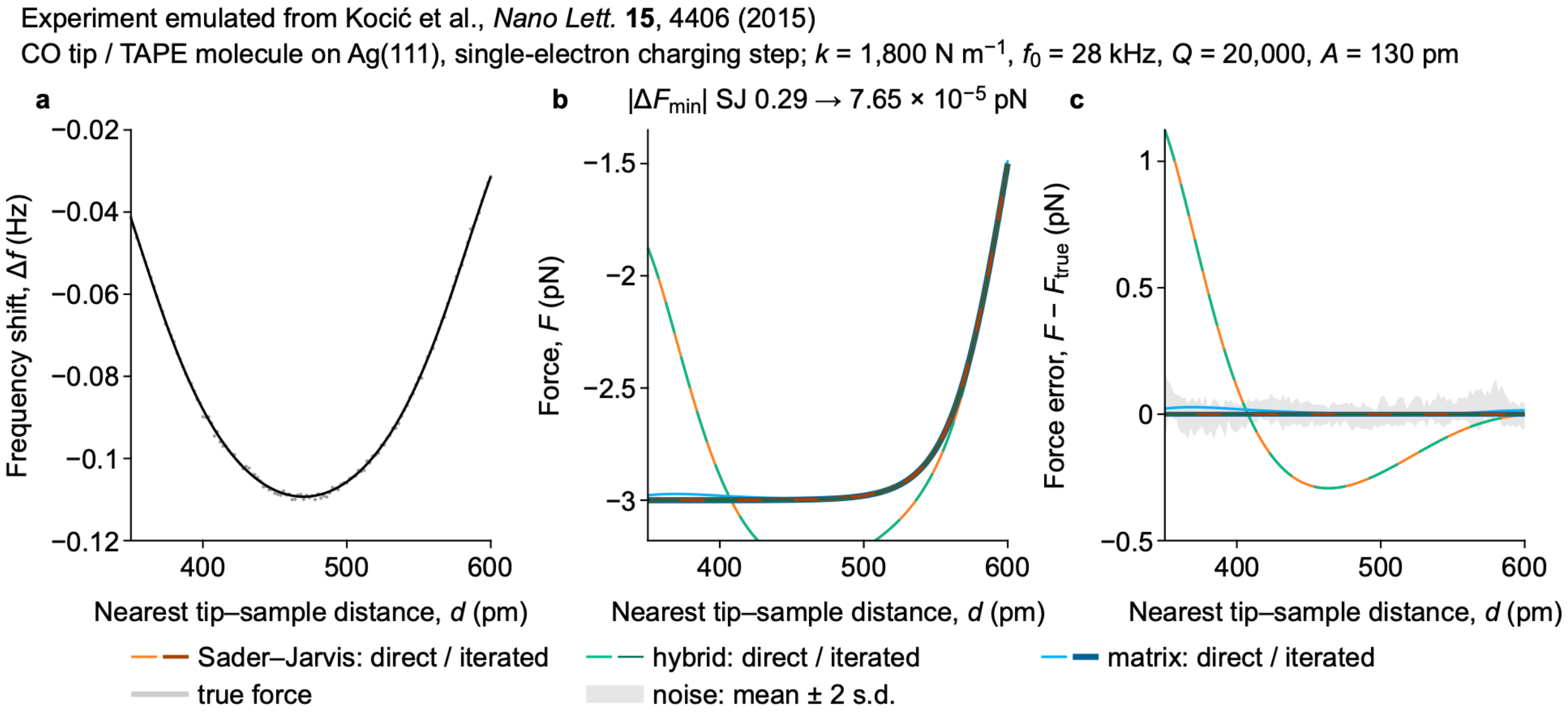

**Fig. R268 | CO tip / TAPE molecule on Ag(111), single-electron charging step.** Panels as in Fig. R184. Experiment emulated from [R36]; $k$ = 1,800 N m$^{-1}$, $f_0$ = 28 kHz, $Q$ = 20,000, $A$ = 130 pm. Error of the force minimum without noise (SJ / hybrid / matrix): 0.29 / 0.29 / 0.0075 pN direct, $7.6×10^{-5}$ / $7.6×10^{-5}$ / $1.5×10^{-5}$ pN iterated.

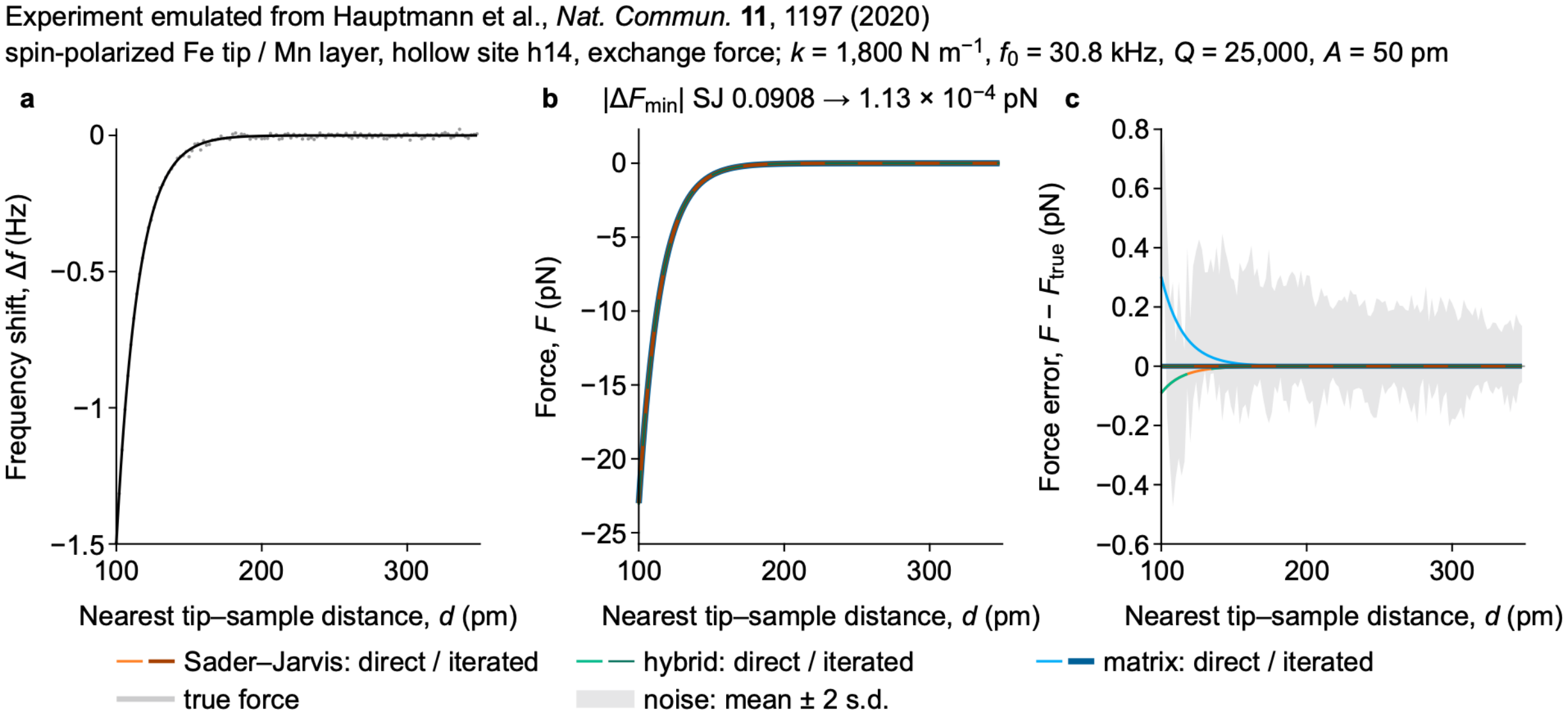

**Fig. R269 | Spin-polarized Fe tip / Mn layer, hollow site h14, exchange force.** Panels as in Fig. R184. Experiment emulated from [R41]; $k$ = 1,800 N m$^{-1}$, $f_0$ = 30.8 kHz, $Q$ = 25,000, $A$ = 50 pm. Error of the force minimum without noise (SJ / hybrid / matrix): 0.091 / 0.091 / 0.3 pN direct, $1.1×10^{-4}$ / $1.1×10^{-4}$ / $1.7×10^{-4}$ pN iterated.

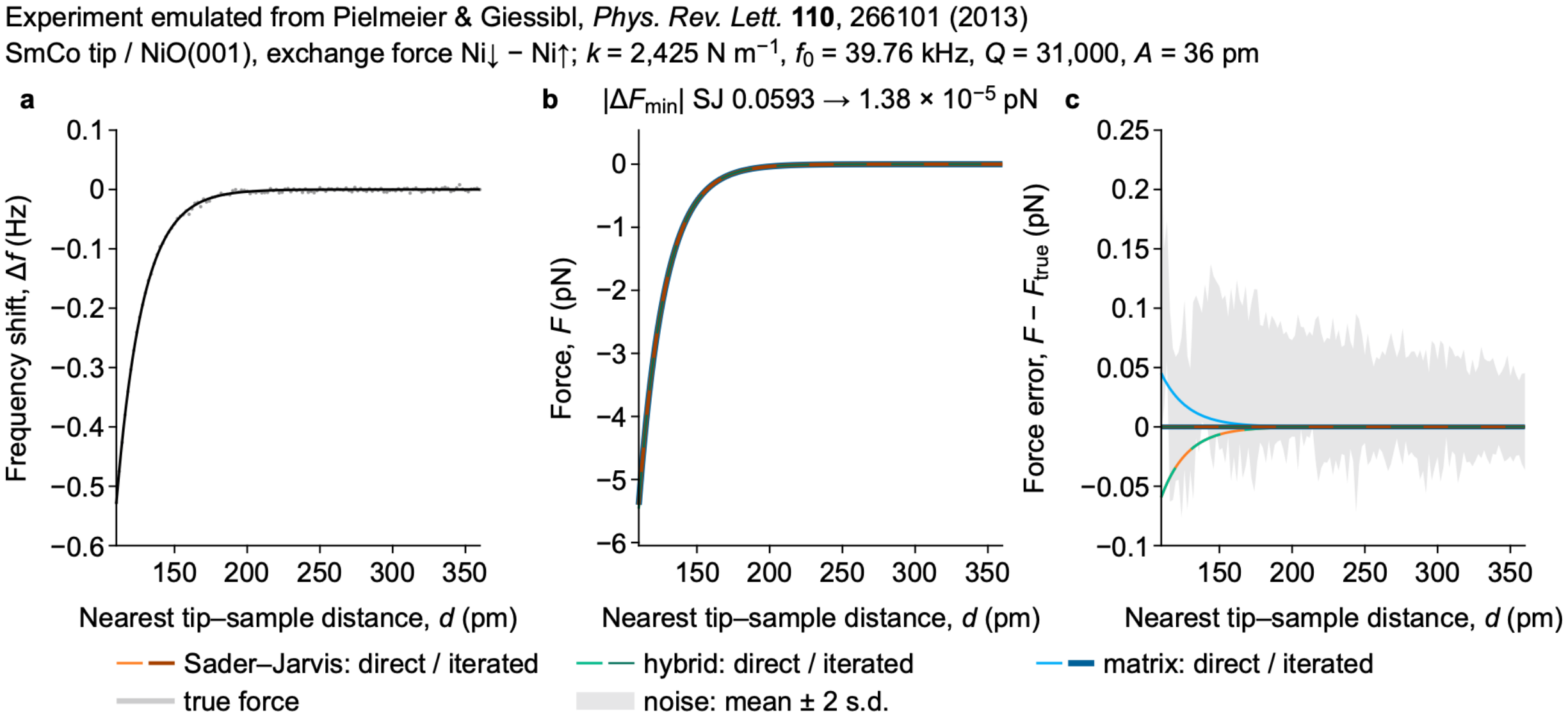

**Fig. R270 | SmCo tip / NiO(001), exchange force Ni↓ − Ni↑.** Panels as in Fig. R184. Experiment emulated from [R42]; $k$ = 2,425 N m$^{-1}$, $f_0$ = 39.76 kHz, $Q$ = 31,000, $A$ = 36 pm. Error of the force minimum without noise (SJ / hybrid / matrix): 0.059 / 0.059 / 0.045 pN direct, $1.4×10^{-5}$ / $1.4×10^{-5}$ / $4.8×10^{-5}$ pN iterated.

# R4.7 Liquid

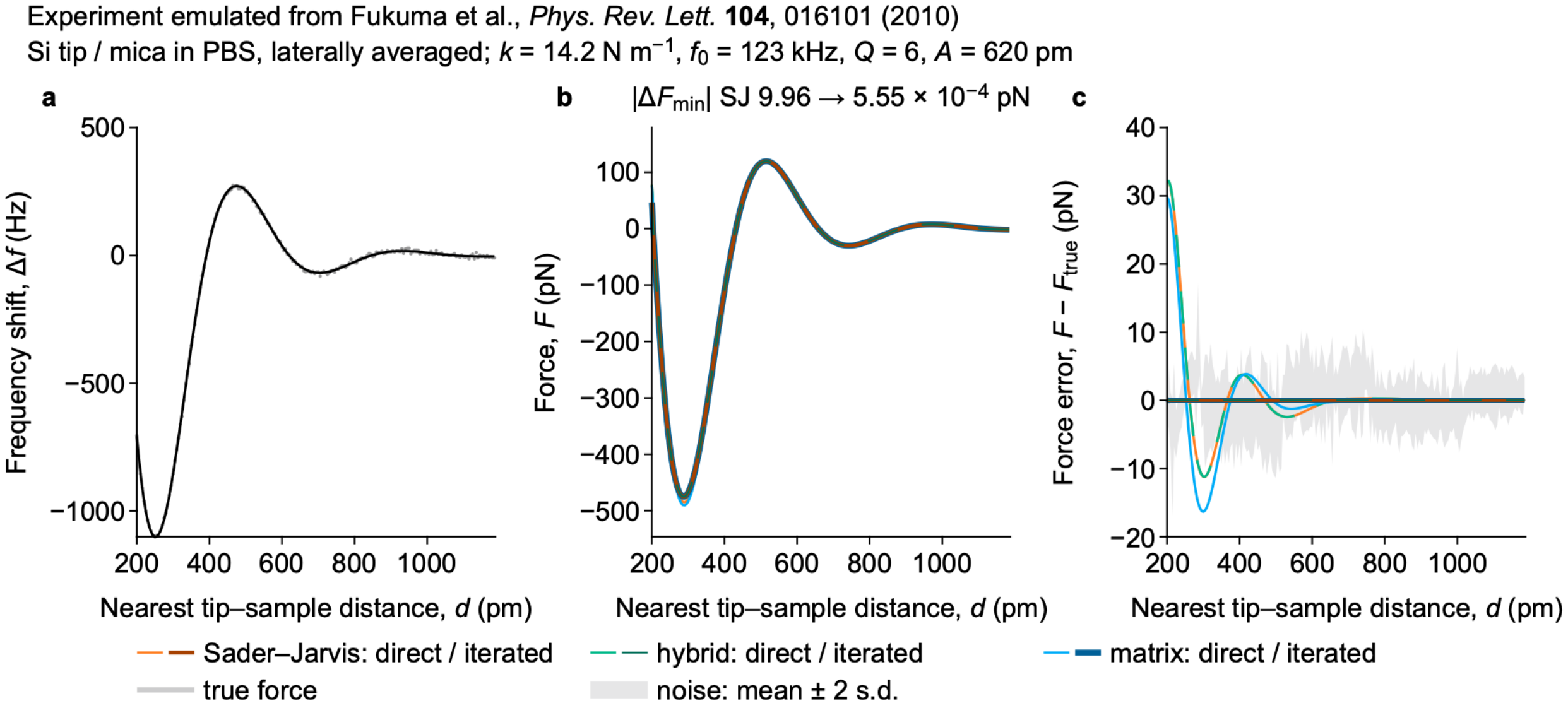

**Fig. R271 | Si tip / mica in PBS, laterally averaged.** Panels as in Fig. R184. Experiment emulated from [R7]; $k = 14.2$ N m$^{-1}$, $f_0 = 123$ kHz, $Q = 6$, $A = 620$ pm. Error of the force minimum without noise (SJ / hybrid / matrix): 9.96 / 9.92 / 15.4 pN direct, $5.5×10^{-4}$ / $5.5×10^{-4}$ / $6.5×10^{-4}$ pN iterated.

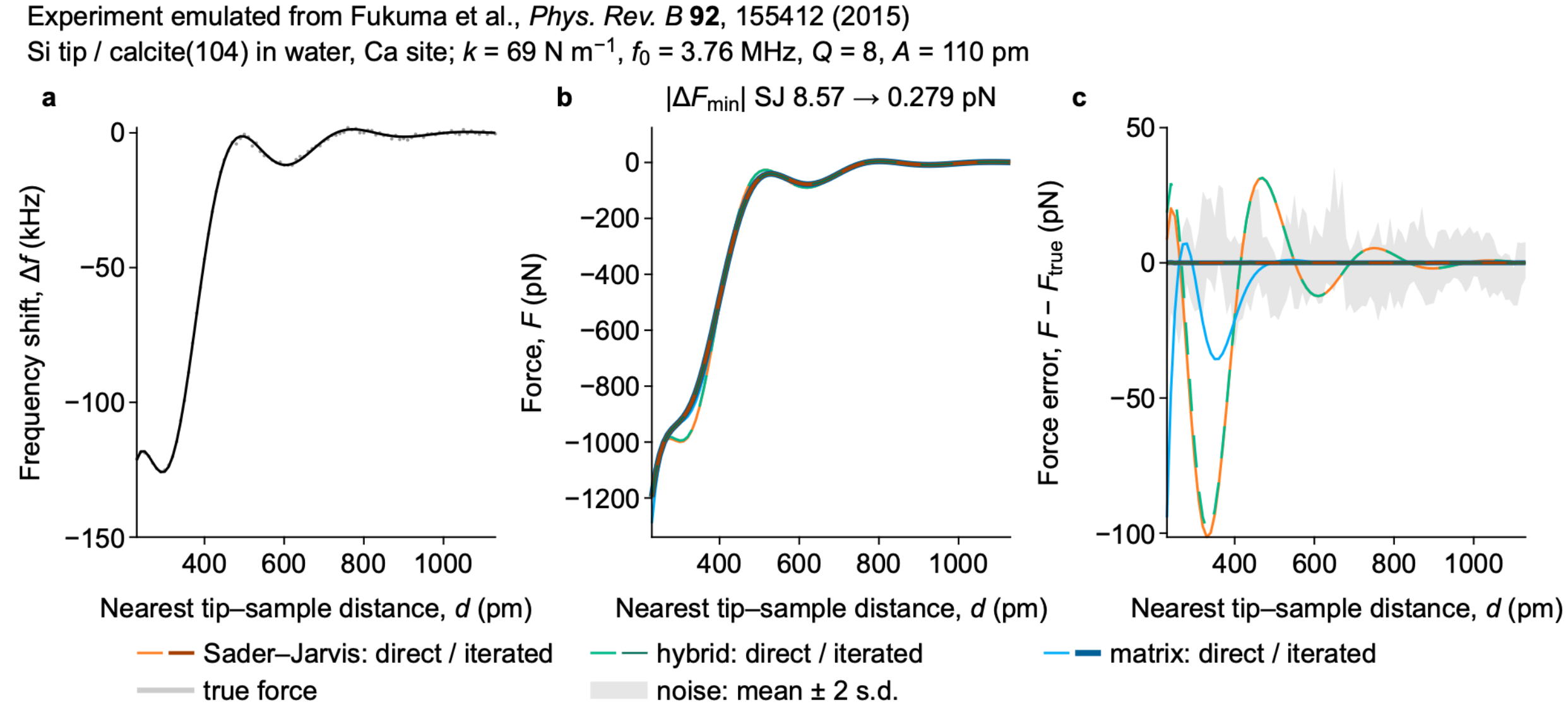

**Fig. R272 | Si tip / calcite(104) in water, Ca site.** Panels as in Fig. R184. Experiment emulated from [R11]; $k = 69$ N m$^{-1}$, $f_0 = 3.76$ MHz, $Q = 8$, $A = 110$ pm. Error of the force minimum without noise (SJ / hybrid / matrix): 8.57 / 18.6 / 94.2 pN direct, 0.28 / 0.28 / 0.018 pN iterated.

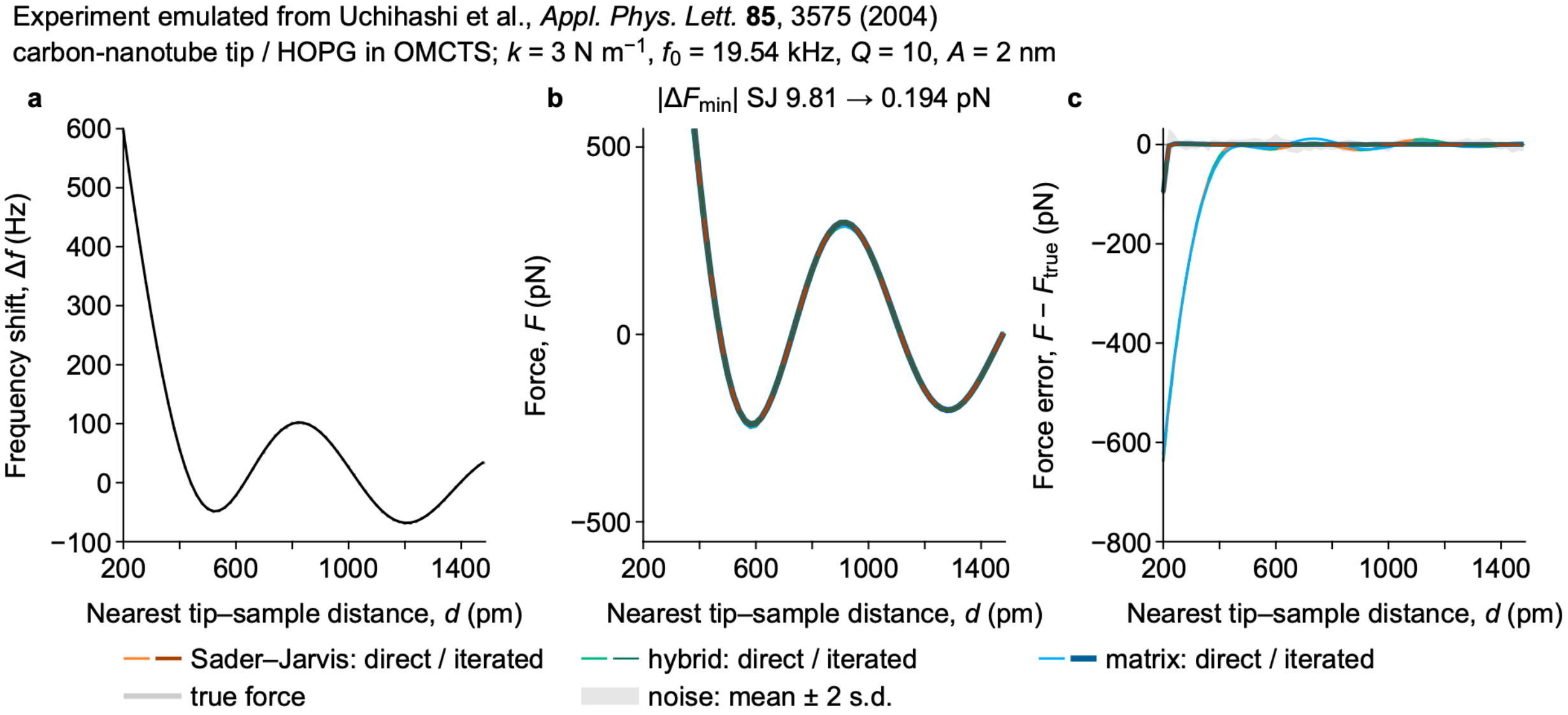

**Fig. R273 | Carbon-nanotube tip / HOPG in OMCTS.** Panels as in Fig. R184. Experiment emulated from [R12]; $k$ = 3 N m$^{-1}$, $f_0$ = 19.54 kHz, $Q$ = 10, $A$ = 2 nm. Error of the force minimum without noise (SJ / hybrid / matrix): 9.81 / 9.78 / 7.23 pN direct, 0.19 / 0.19 / 0.18 pN iterated.

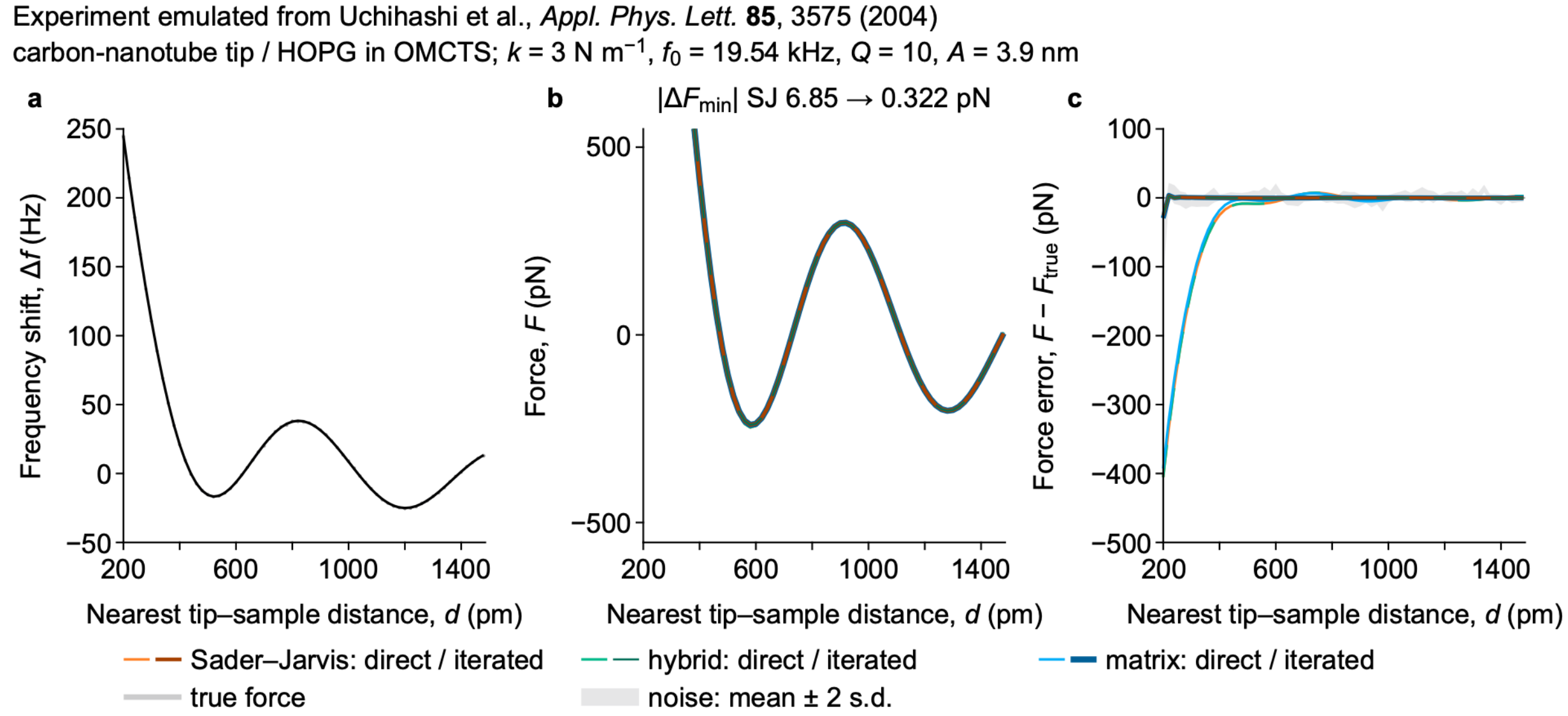

**Fig. R274 | Carbon-nanotube tip / HOPG in OMCTS.** Panels as in Fig. R184. Experiment emulated from [R12]; $k$ = 3 N m$^{-1}$, $f_0$ = 19.54 kHz, $Q$ = 10, $A$ = 3.9 nm. Error of the force minimum without noise (SJ / hybrid / matrix): 6.85 / 6.85 / 3.62 pN direct, 0.32 / 0.32 / 0.32 pN iterated.

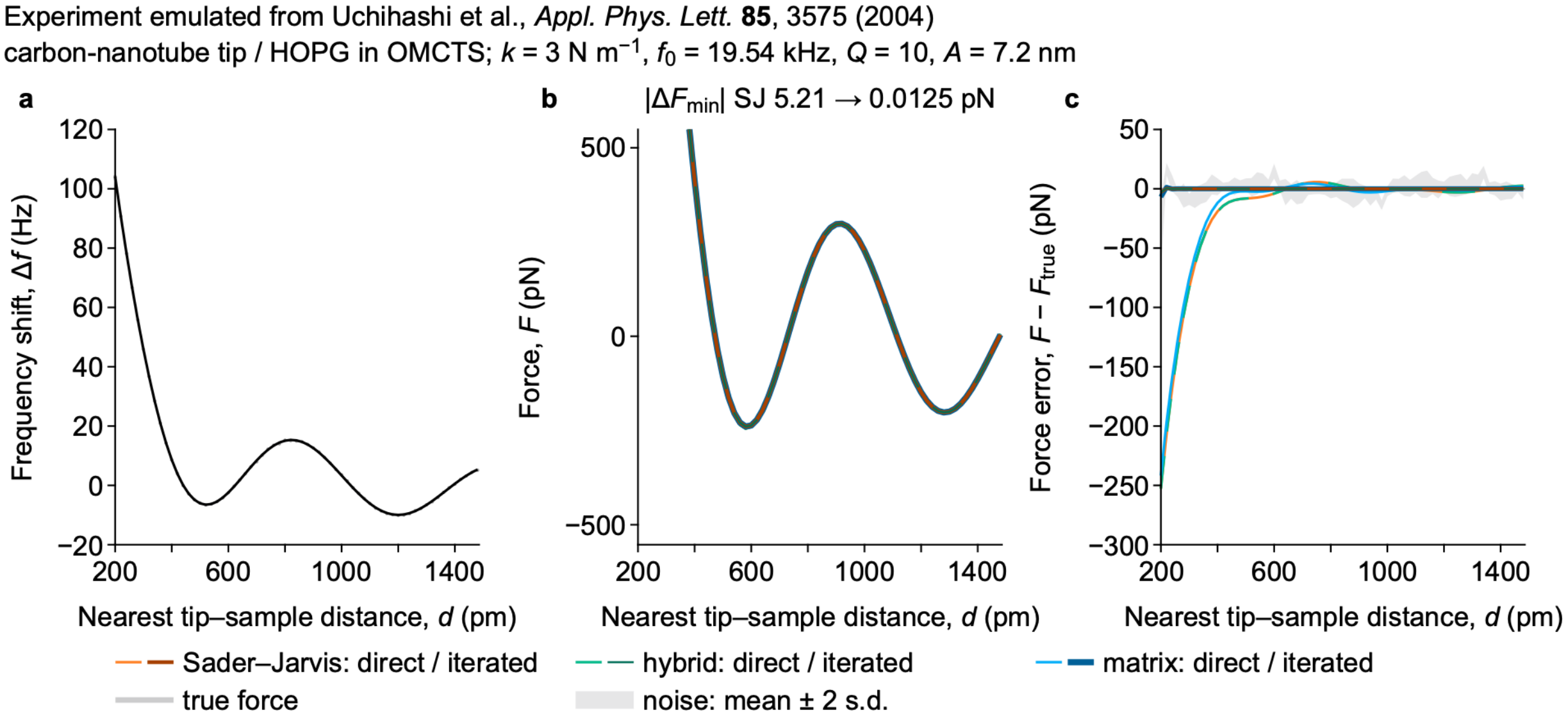

**Fig. R275 | Carbon-nanotube tip / HOPG in OMCTS.** Panels as in Fig. R184. Experiment emulated from [R12]; $k$ = 3 N m$^{-1}$, $f_0$ = 19.54 kHz, $Q$ = 10, $A$ = 7.2 nm. Error of the force minimum without noise (SJ / hybrid / matrix): 5.21 / 5.21 / 1.72 pN direct, 0.013 / 0.013 / 0.0082 pN iterated.

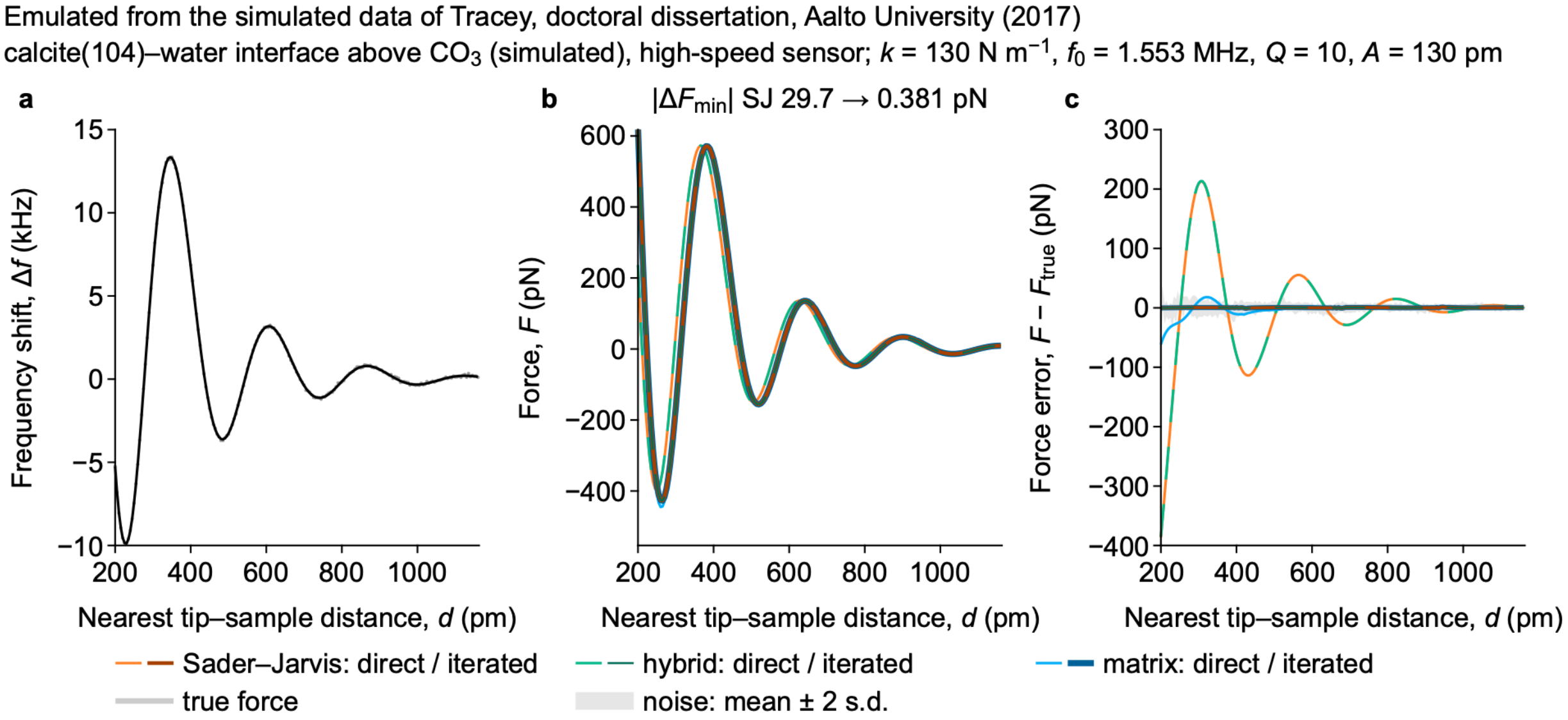

**Fig. R276 | Calcite(104)-water interface above $CO_3$ (simulated), high-speed sensor.** Panels as in Fig. R184. Emulated from the simulated data of [R82]; $k$ = 130 N m$^{-1}$, $f_0$ = 1.553 MHz, $Q$ = 10, $A$ = 130 pm. Error of the force minimum without noise (SJ / hybrid / matrix): 29.7 / 30.5 / 17.6 pN direct, 0.38 / 0.38 / 0.37 pN iterated.

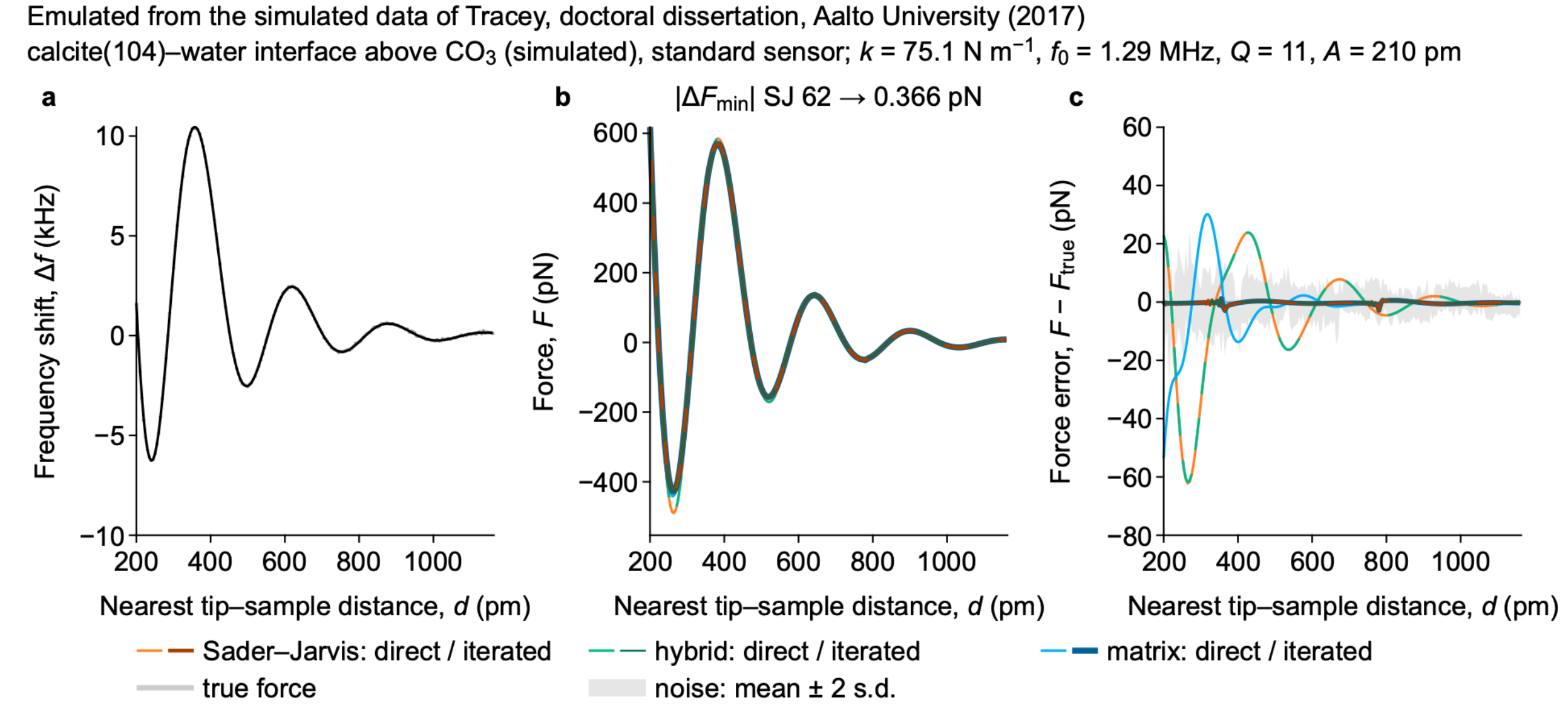

**Fig. R277 | Calcite(104)-water interface above $CO_3$ (simulated), standard sensor.** Panels as in Fig. R184. Emulated from the simulated data of [R82]; $k$ = 75.1 N m$^{-1}$, $f_0$ = 1.29 MHz, $Q$ = 11, $A$ = 210 pm. Error of the force minimum without noise (SJ / hybrid / matrix): 62.0 / 61.6 / 14.0 pN direct, 0.37 / 0.37 / 0.36 pN iterated.

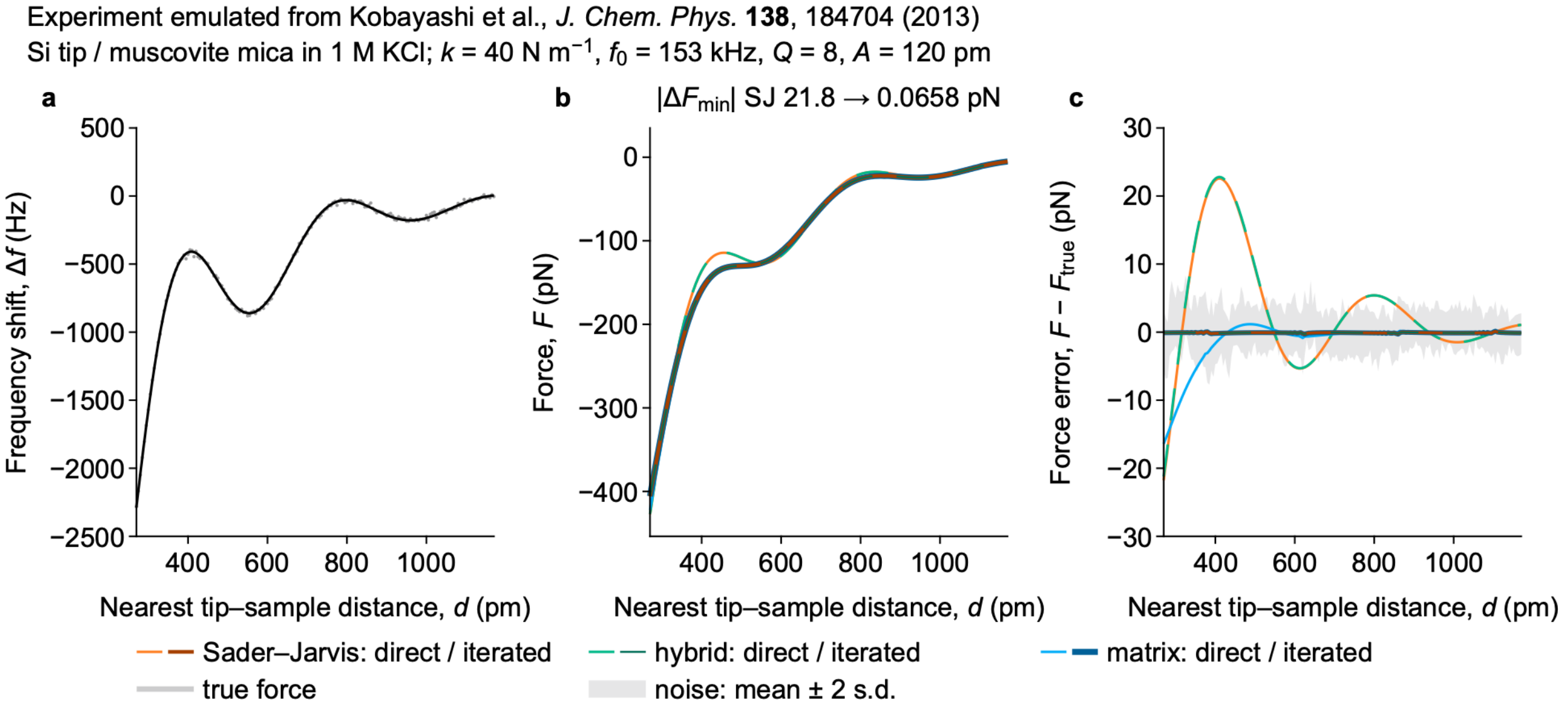

**Fig. R278 | Si tip / muscovite mica in 1 M KCl.** Panels as in Fig. R184. Experiment emulated from [R64]; $k$ = 40 N m$^{-1}$, $f_0$ = 153 kHz, $Q$ = 8, $A$ = 120 pm. Error of the force minimum without noise (SJ / hybrid / matrix): 21.8 / 21.2 / 16.4 pN direct, 0.066 / 0.066 / 0.086 pN iterated.

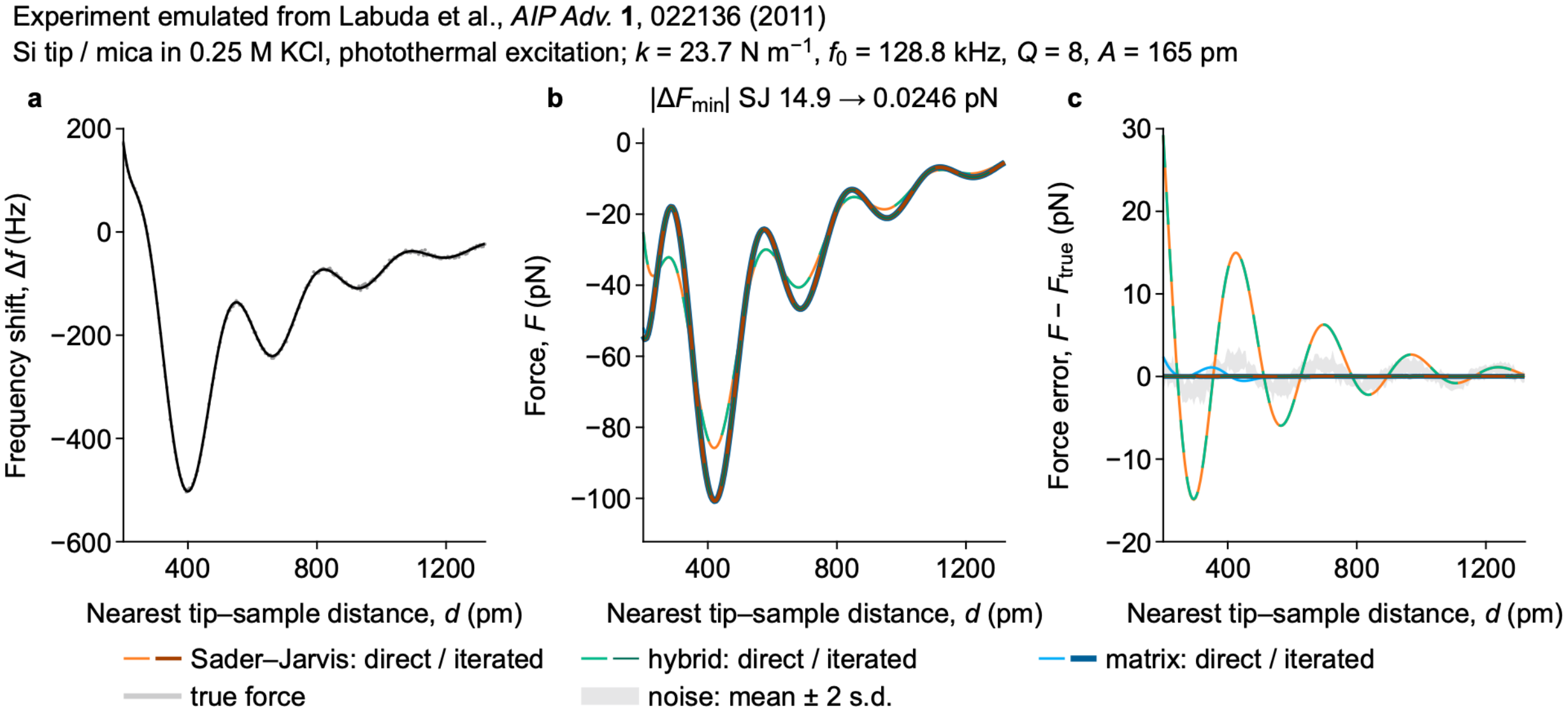

**Fig. R279 | Si tip / mica in 0.25 M KCl, photothermal excitation.** Panels as in Fig. R184. Experiment emulated from [R46]; $k = 23.7$ N m$^{-1}$, $f_0 = 128.8$ kHz, $Q = 8$, $A = 165$ pm. Error of the force minimum without noise (SJ / hybrid / matrix): 14.9 / 15.0 / 0.3 pN direct, 0.025 / 0.025 / 0.025 pN iterated.

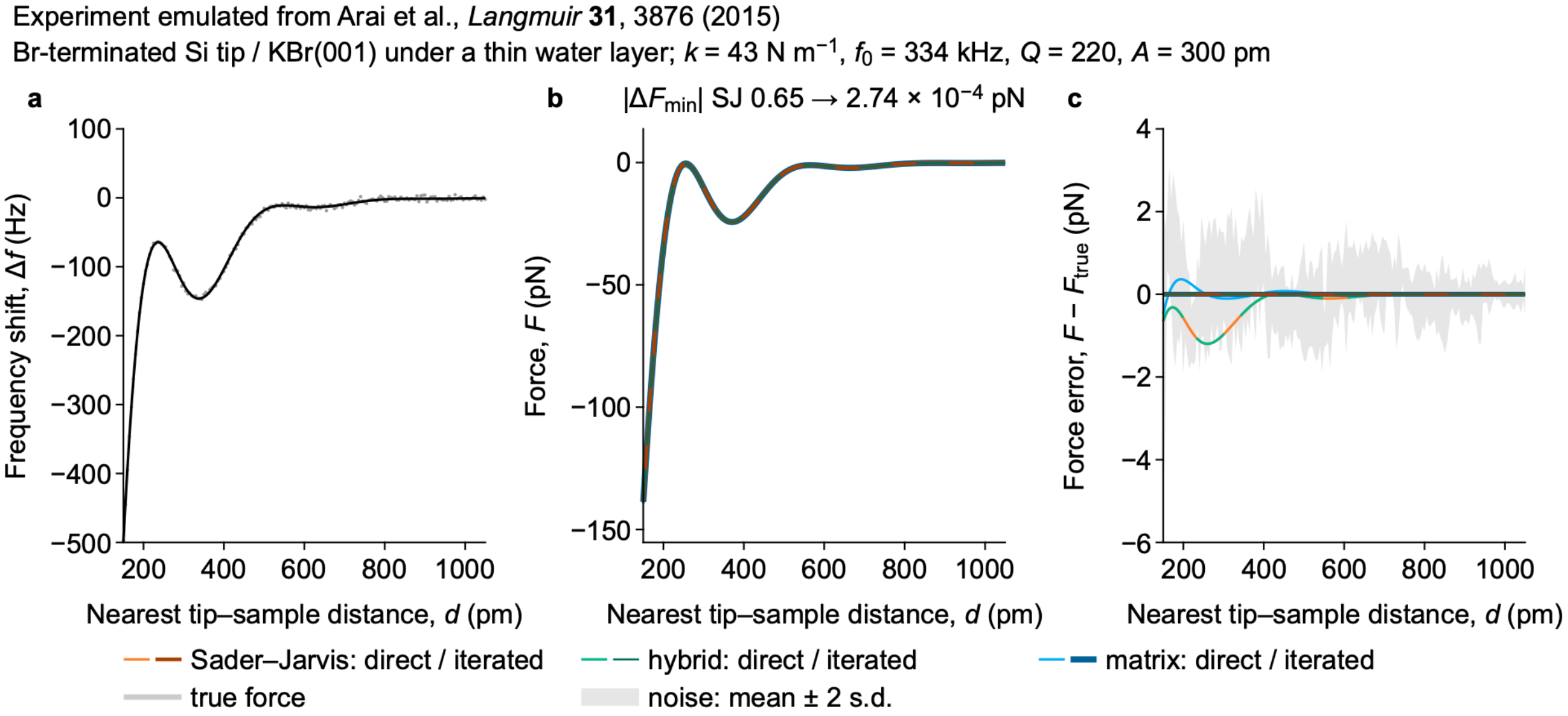

**Fig. R280 | Br-terminated Si tip / KBr(001) under a thin water layer.** Panels as in Fig. R184. Experiment emulated from [R43]; $k = 43$ N m$^{-1}$, $f_0 = 334$ kHz, $Q = 220$, $A = 300$ pm. Error of the force minimum without noise (SJ / hybrid / matrix): 0.65 / 0.65 / 0.47 pN direct, $2.7 \times 10^{-4}$ / $2.7 \times 10^{-4}$ / $1.8 \times 10^{-4}$ pN iterated.

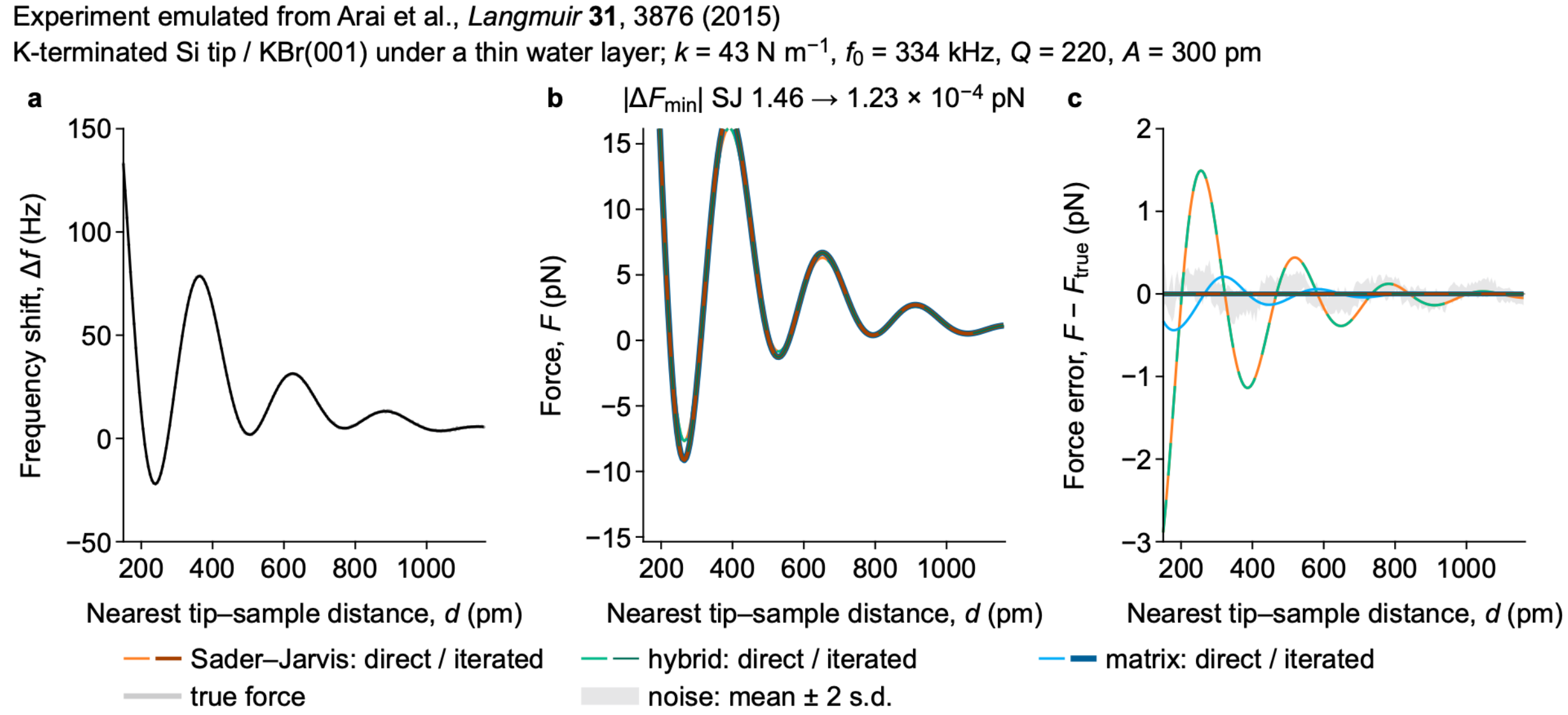

**Fig. R281 | K-terminated Si tip / KBr(001) under a thin water layer.** Panels as in Fig. R184. Experiment emulated from [R43]; $k = 43$ N m$^{-1}$, $f_0 = 334$ kHz, $Q = 220$, $A = 300$ pm. Error of the force minimum without noise (SJ / hybrid / matrix): 1.46 / 1.46 / 0.0086 pN direct, $1.2×10^{-4}$ / $1.2×10^{-4}$ / $1.0×10^{-4}$ pN iterated.

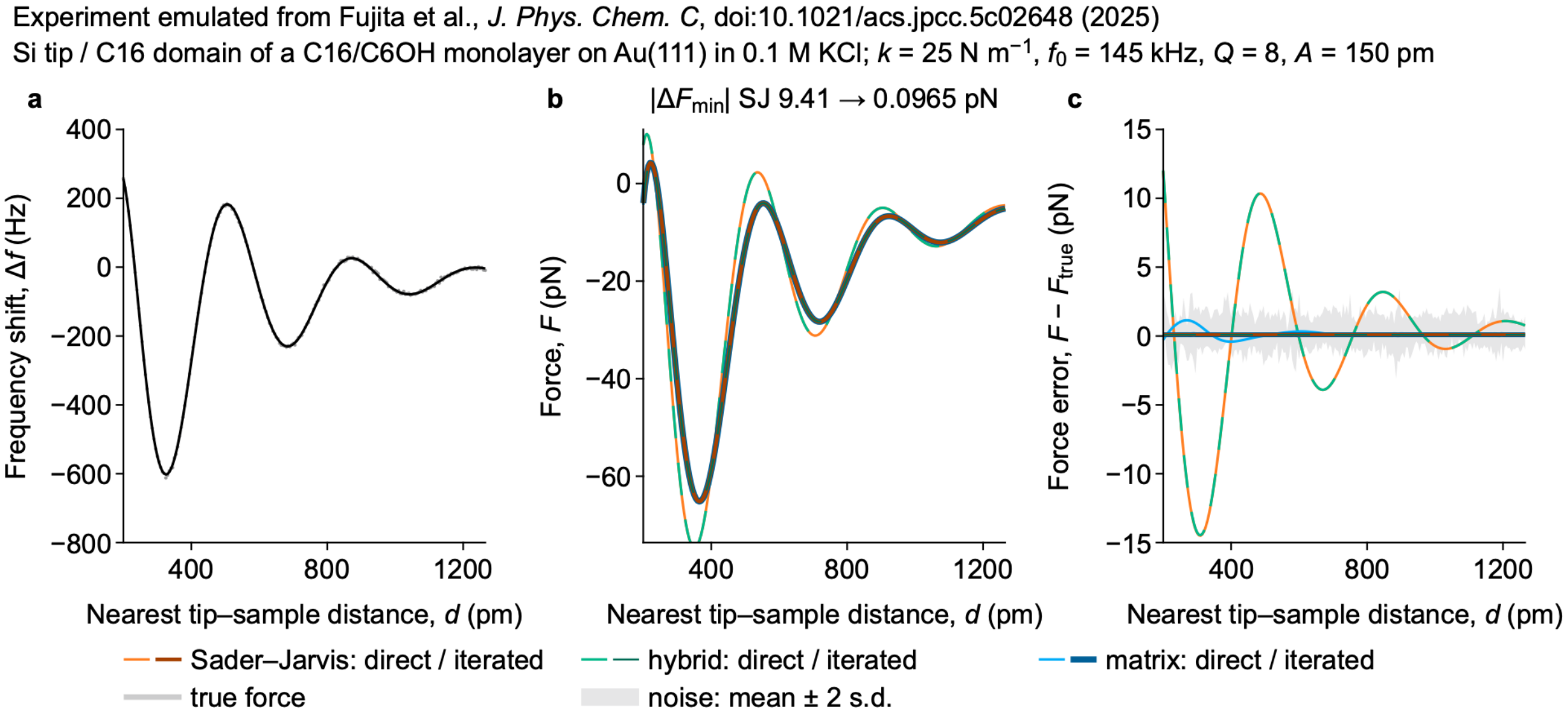

**Fig. R282 | Si tip / C16 domain of a C16/C6OH monolayer on Au(111) in 0.1 M KCl.** Panels as in Fig. R184. Experiment emulated from [R44]; $k = 25$ N m$^{-1}$, $f_0 = 145$ kHz, $Q = 8$, $A = 150$ pm. Error of the force minimum without noise (SJ / hybrid / matrix): 9.41 / 9.38 / 0.25 pN direct, 0.096 / 0.096 / 0.097 pN iterated.

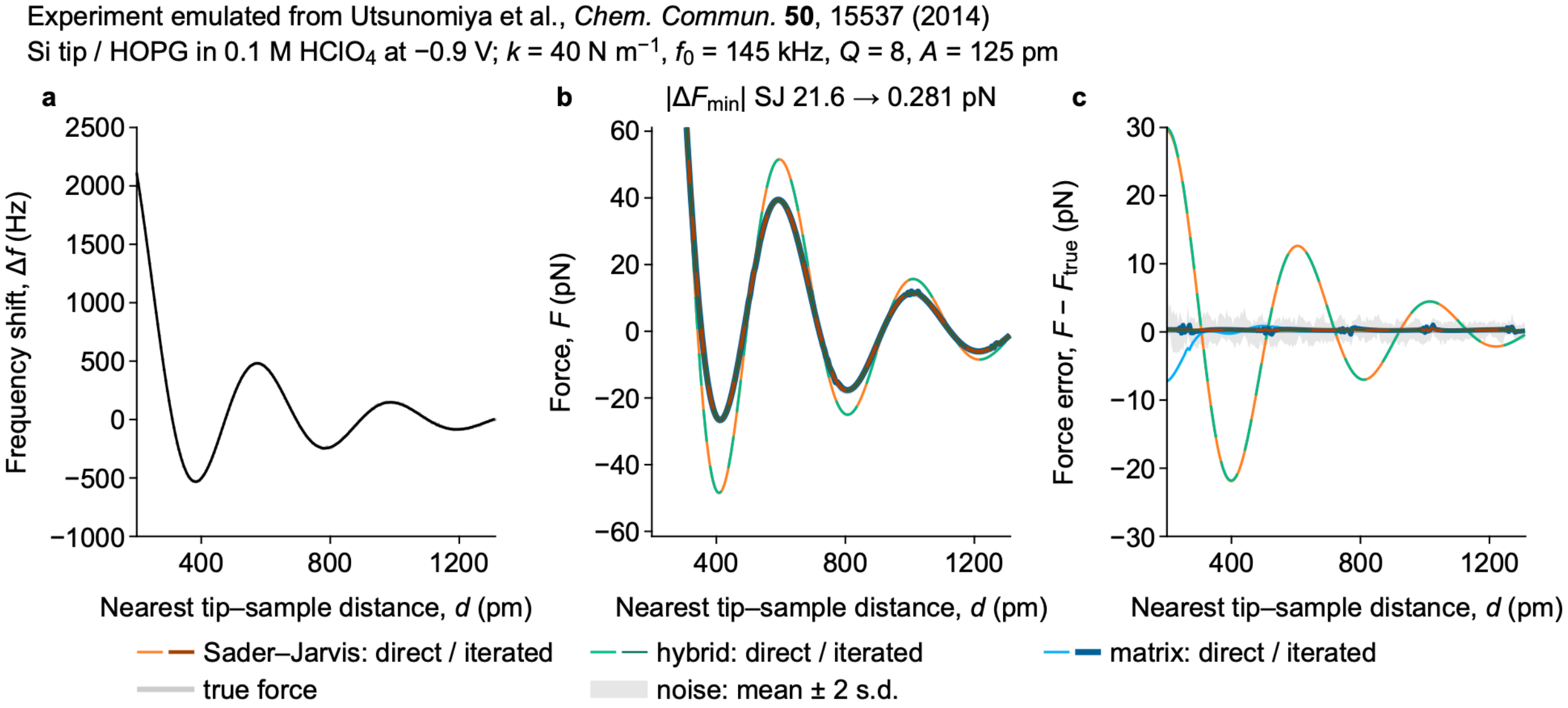

**Fig. R283 | Si tip / HOPG in 0.1 M $HClO_4$ at −0.9 V.** Panels as in Fig. R184. Experiment emulated from [R83]; $k = 40$ N $m^{-1}$, $f_0 = 145$ kHz, $Q = 8$, $A = 125$ pm. Error of the force minimum without noise (SJ / hybrid / matrix): 21.6 / 21.5 / 0.15 pN direct, 0.28 / 0.28 / 0.33 pN iterated.

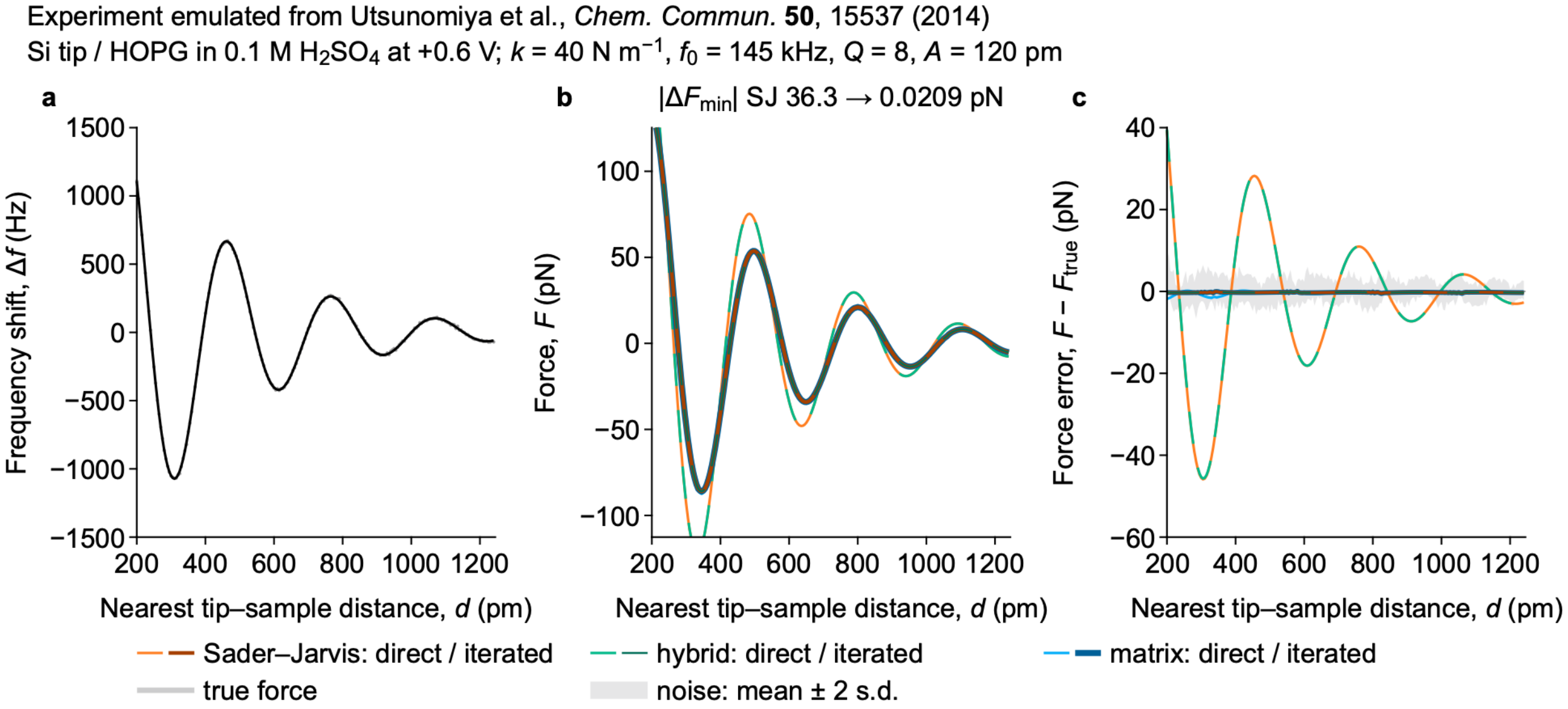

**Fig. R284 | Si tip / HOPG in 0.1 M $H_2SO_4$ at +0.6 V.** Panels as in Fig. R184. Experiment emulated from [R83]; $k = 40$ N $m^{-1}$, $f_0 = 145$ kHz, $Q = 8$, $A = 120$ pm. Error of the force minimum without noise (SJ / hybrid / matrix): 36.3 / 36.1 / 1.46 pN direct, 0.021 / 0.0027 / 0.02 pN iterated.

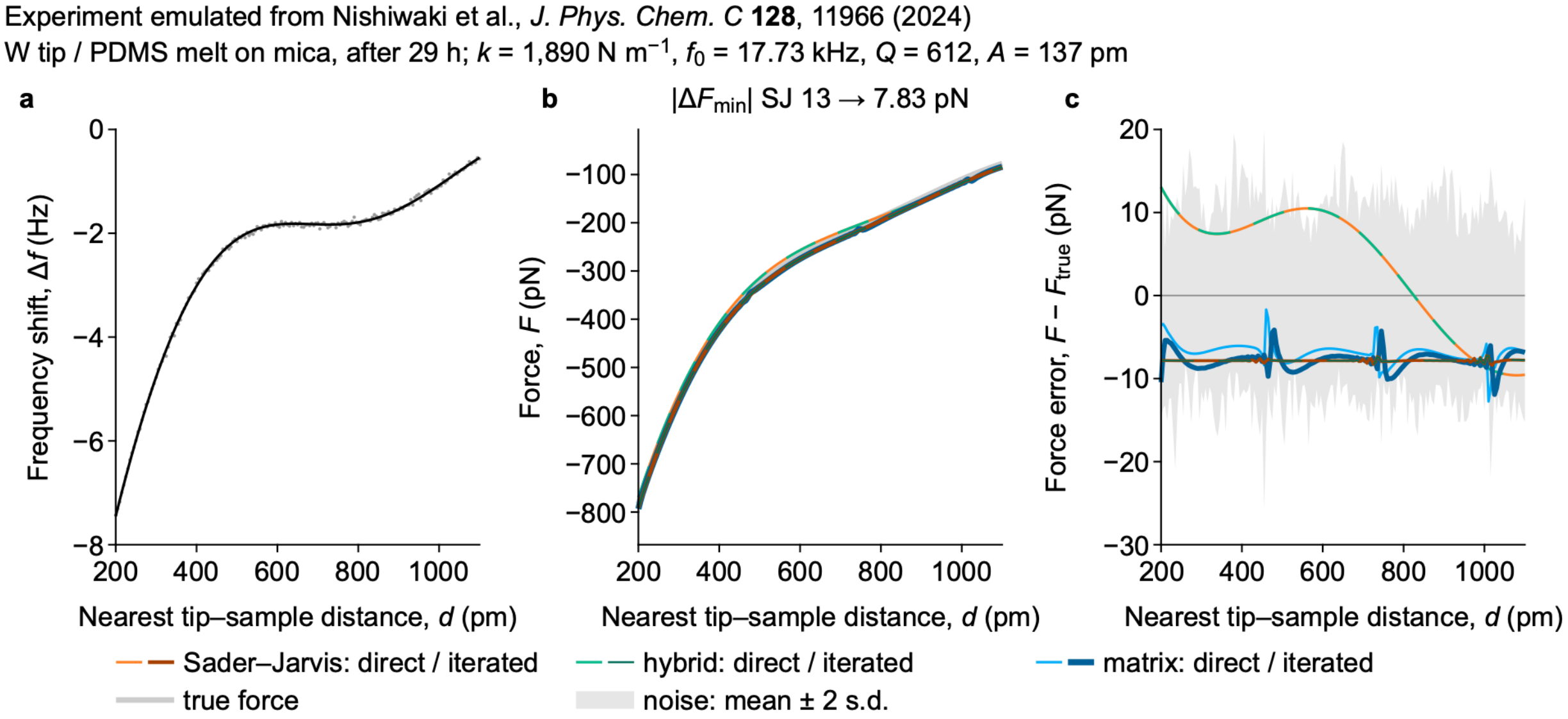

**Fig. R285 | W tip / PDMS melt on mica, after 29 h.** Panels as in Fig. R184. Experiment emulated from [R84]; $k$ = 1,890 N m$^{-1}$, $f_0$ = 17.73 kHz, $Q$ = 612, $A$ = 137 pm. Error of the force minimum without noise (SJ / hybrid / matrix): 13.0 / 13.1 / 3.58 pN direct, 7.83 / 7.83 / 10.4 pN iterated.

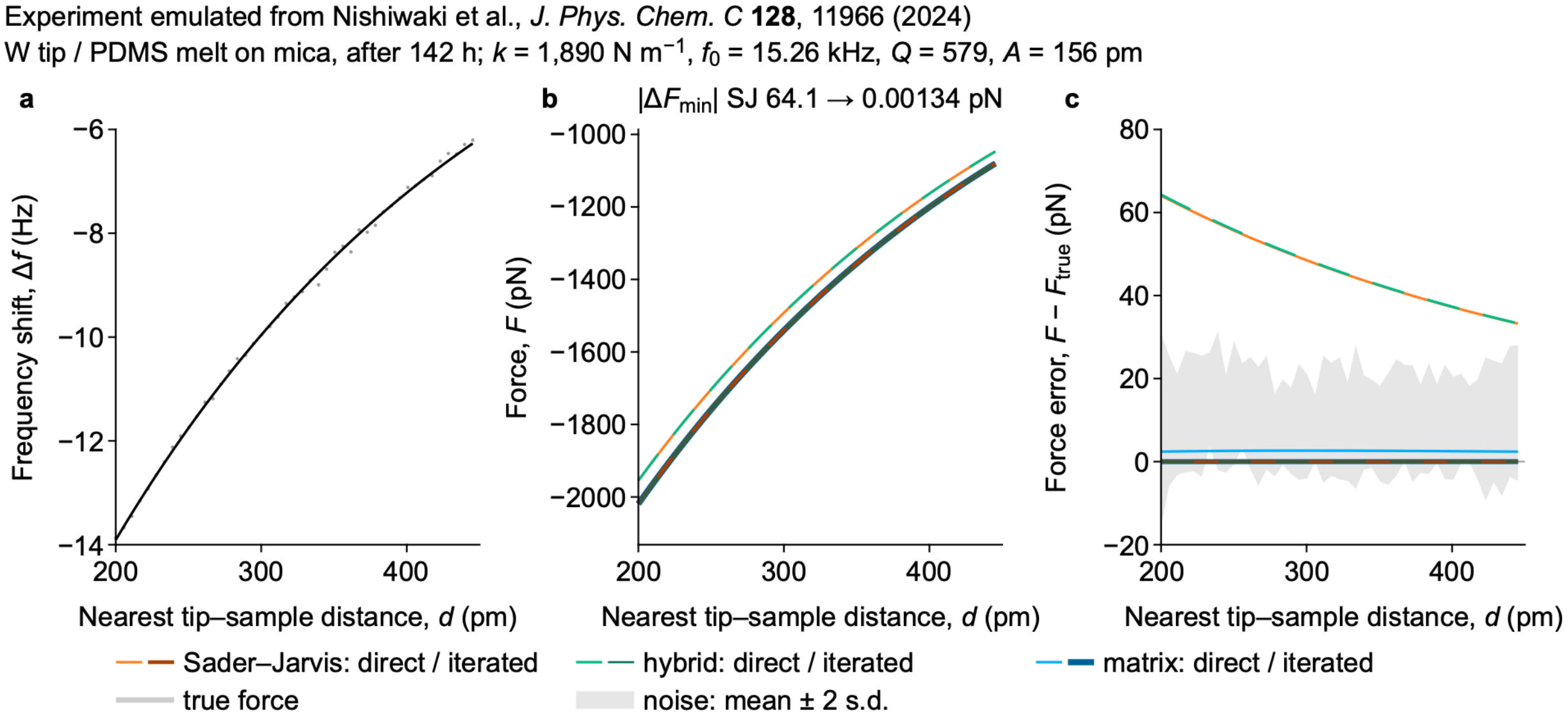

**Fig. R286 | W tip / PDMS melt on mica, after 142 h.** Panels as in Fig. R184. Experiment emulated from [R84]; $k$ = 1,890 N m$^{-1}$, $f_0$ = 15.26 kHz, $Q$ = 579, $A$ = 156 pm. Error of the force minimum without noise (SJ / hybrid / matrix): 64.1 / 64.3 / 2.41 pN direct, 0.0013 / 0.0015 / 0.0034 pN iterated.

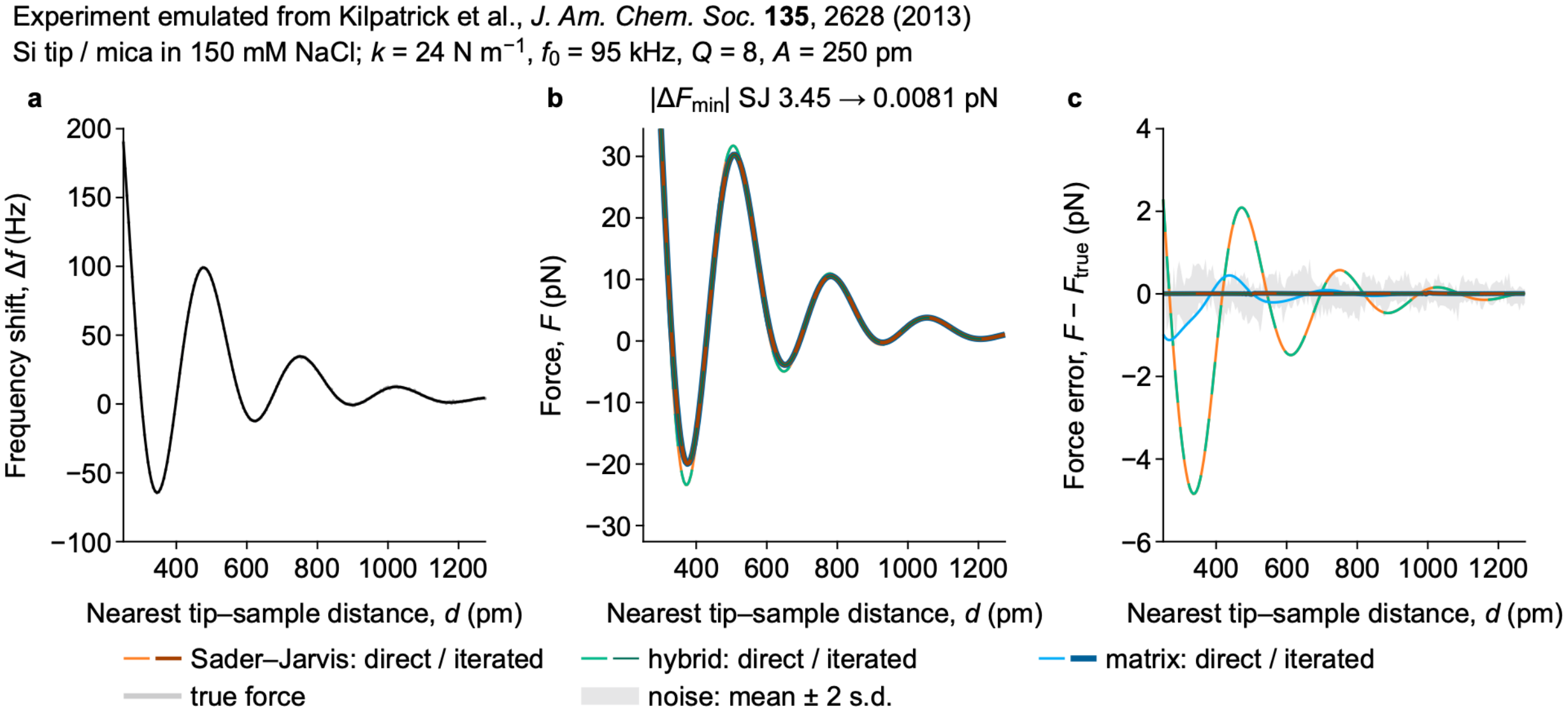

**Fig. R287 | Si tip / mica in 150 mM NaCl.** Panels as in Fig. R184. Experiment emulated from [R85]; $k$ = 24 N m$^{-1}$, $f_0$ = 95 kHz, $Q$ = 8, $A$ = 250 pm. Error of the force minimum without noise (SJ / hybrid / matrix): 3.45 / 3.45 / 0.13 pN direct, 0.0081 / 0.0081 / 0.0067 pN iterated.

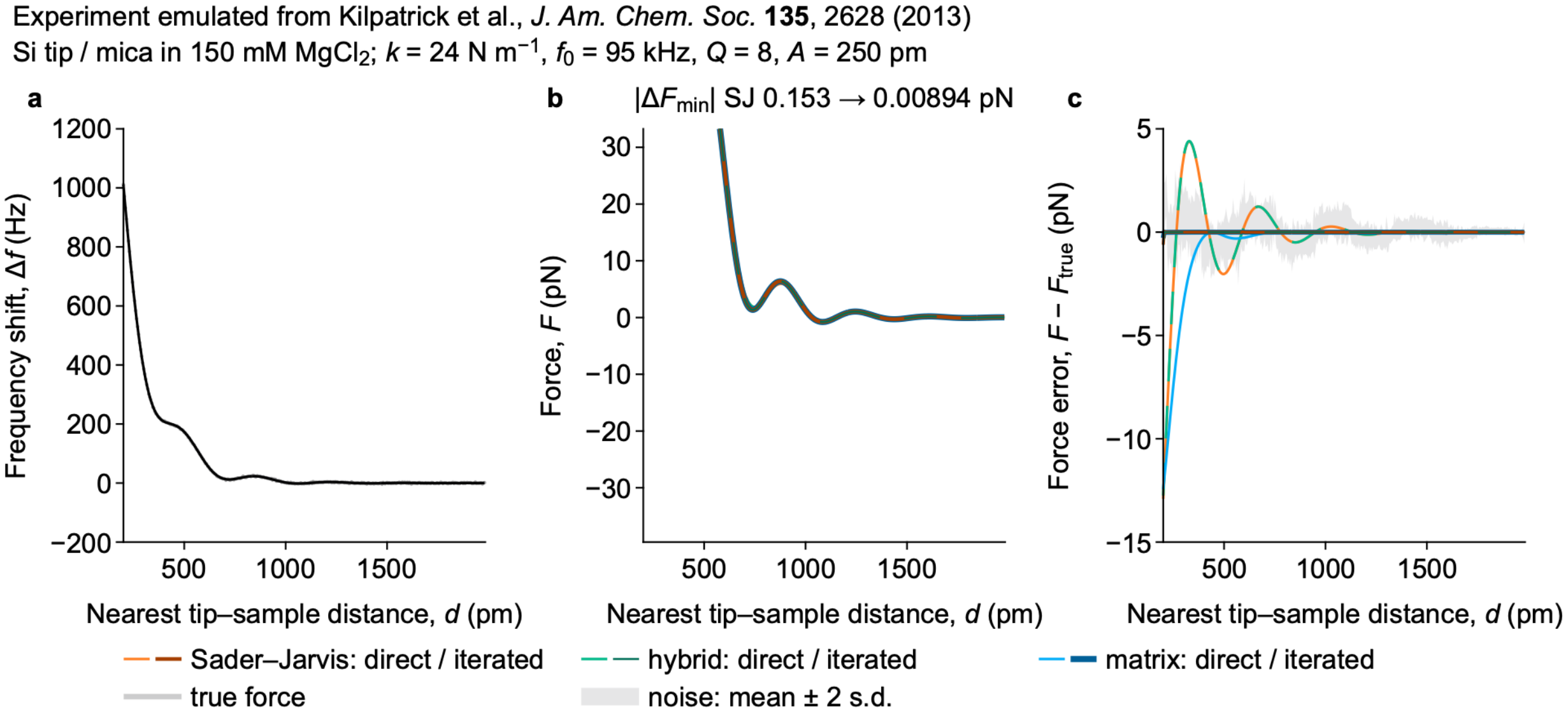

**Fig. R288 | Si tip / mica in 150 mM $MgCl_2$.** Panels as in Fig. R184. Experiment emulated from [R85]; $k$ = 24 N m$^{-1}$, $f_0$ = 95 kHz, $Q$ = 8, $A$ = 250 pm. Error of the force minimum without noise (SJ / hybrid / matrix): 0.15 / 0.15 / $1.0 \times 10^{-4}$ pN direct, 0.0089 / 0.0089 / 0.0052 pN iterated.

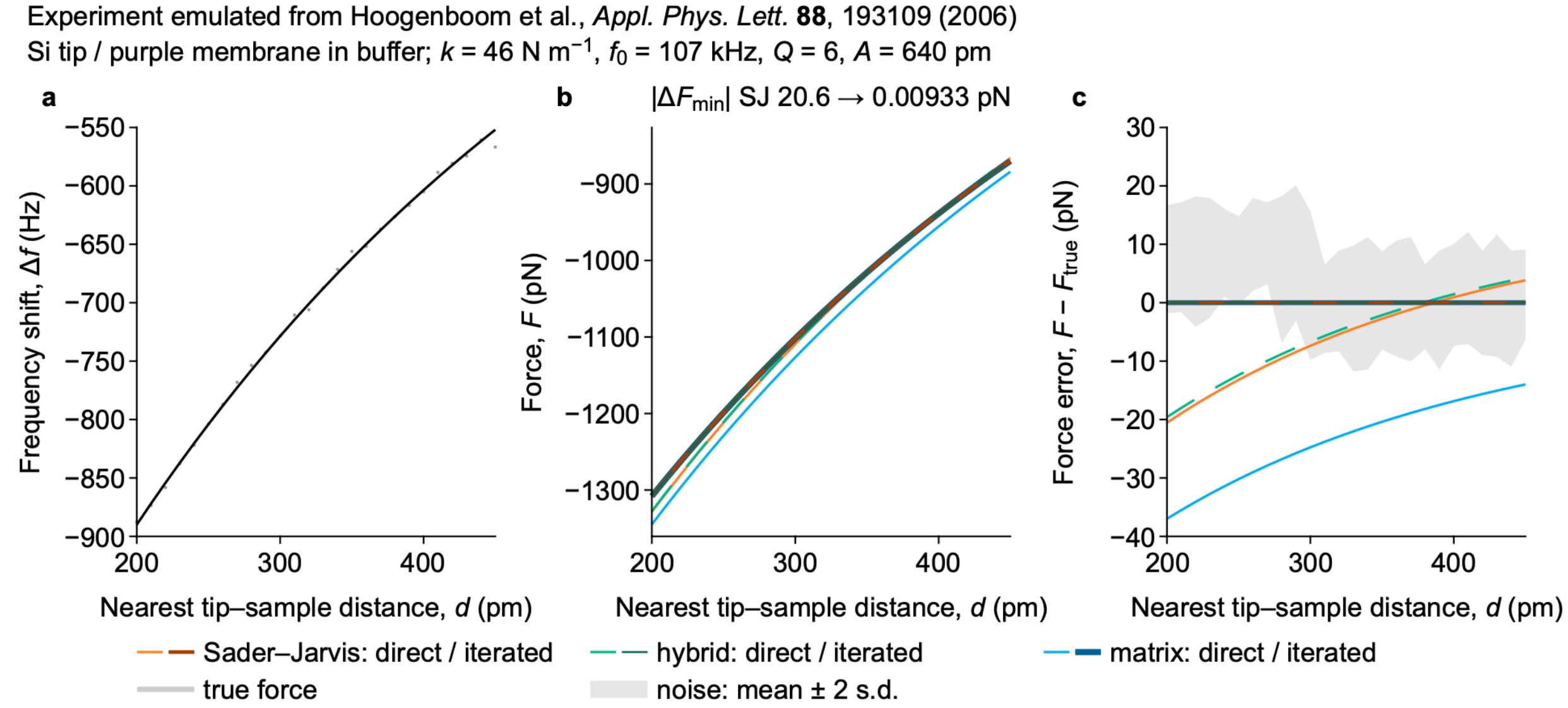

**Fig. R289 | Si tip / purple membrane in buffer.** Panels as in Fig. R184. Experiment emulated from [R45]; $k$ = 46 N m$^{-1}$, $f_0$ = 107 kHz, $Q$ = 6, $A$ = 640 pm. Error of the force minimum without noise (SJ / hybrid / matrix): 20.6 / 19.6 / 37.0 pN direct, 0.0093 / 0.009 / 0.0017 pN iterated.

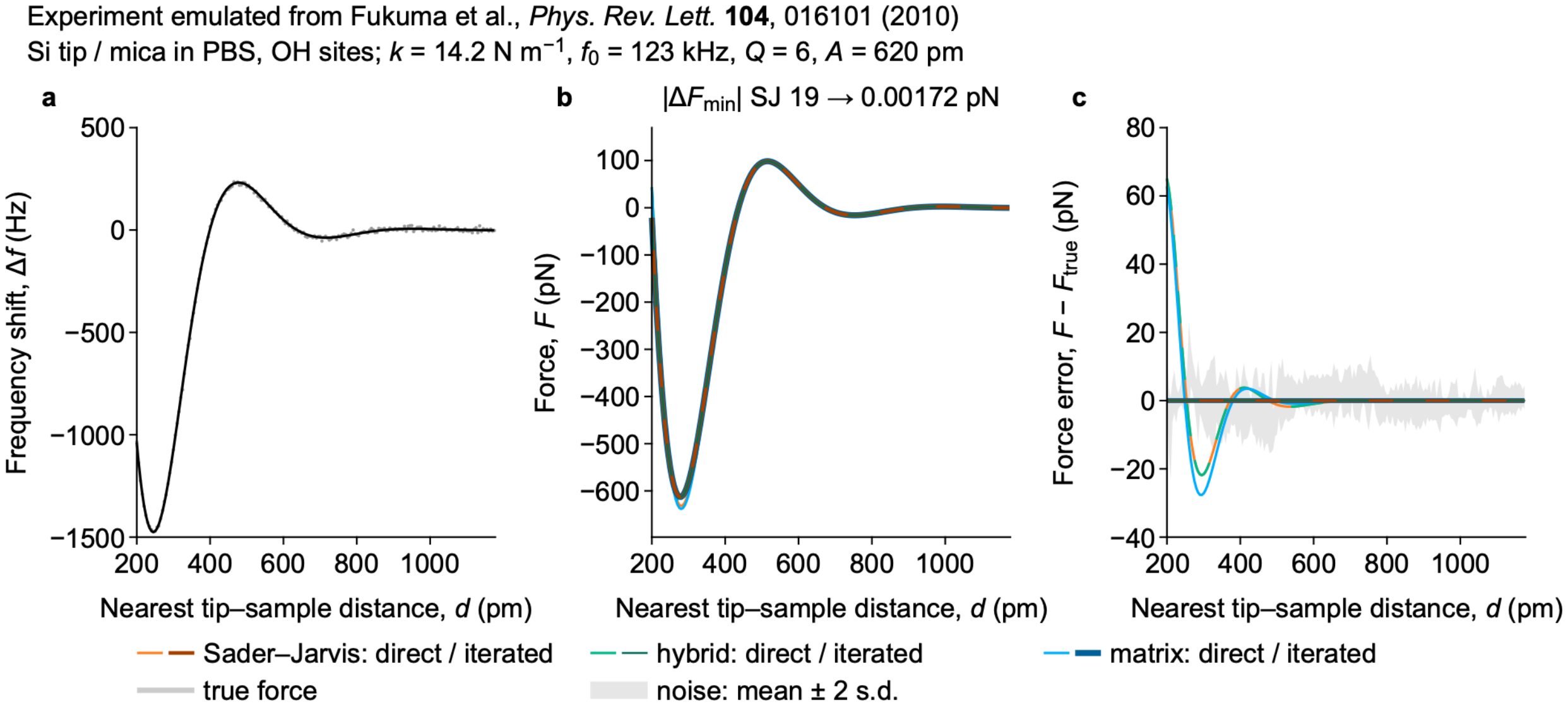

**Fig. R290 | Si tip / mica in PBS, OH sites.** Panels as in Fig. R184. Experiment emulated from [R7]; $k$ = 14.2 N m$^{-1}$, $f_0$ = 123 kHz, $Q$ = 6, $A$ = 620 pm. Error of the force minimum without noise (SJ / hybrid / matrix): 19.0 / 19.0 / 25.3 pN direct, 0.0017 / 0.0017 / 0.0016 pN iterated.

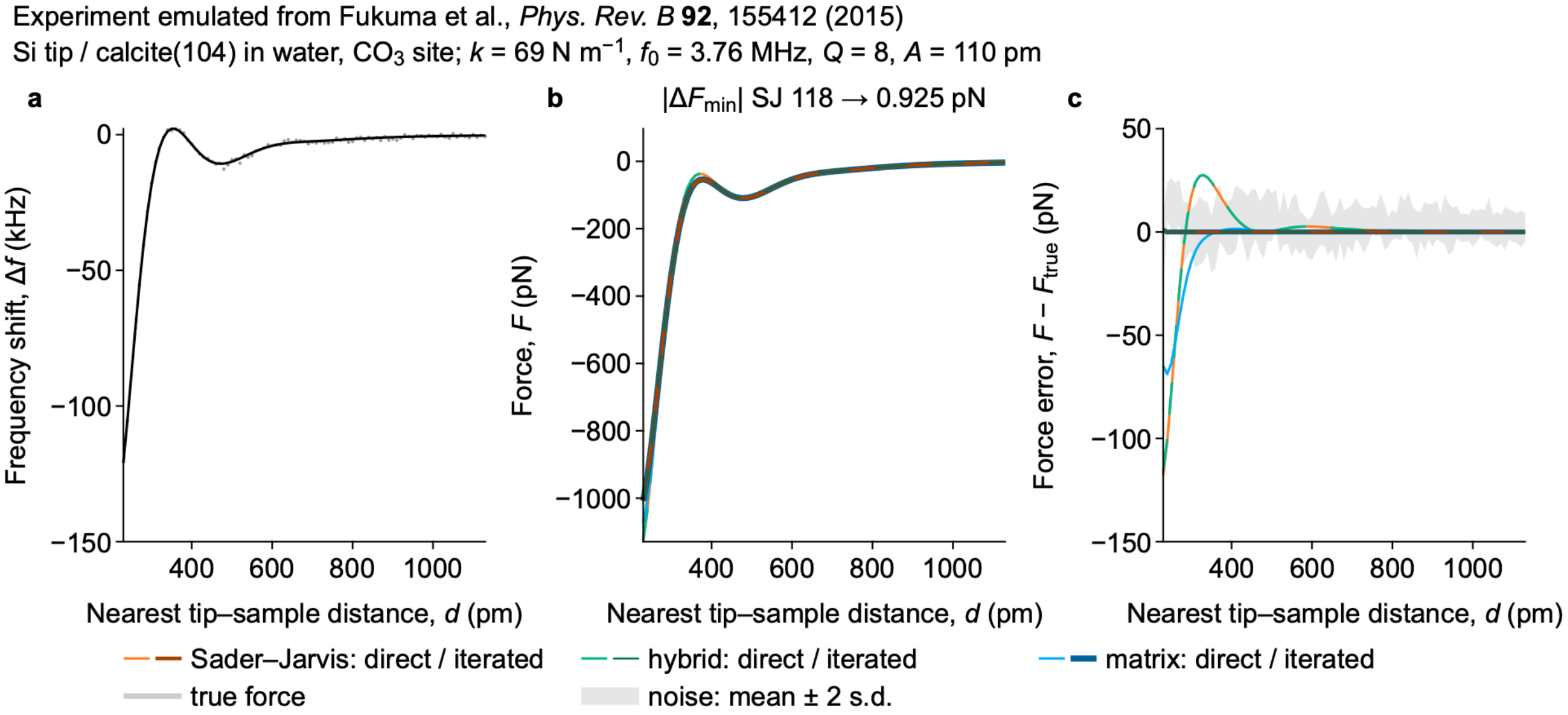

**Fig. R291 | Si tip / calcite(104) in water, $CO_3$ site.** Panels as in Fig. R184. Experiment emulated from [R11]; $k$ = 69 N $m^{-1}$, $f_0$ = 3.76 MHz, $Q$ = 8, $A$ = 110 pm. Error of the force minimum without noise (SJ / hybrid / matrix): 118 / 116 / 64.8 pN direct, 0.92 / 0.92 / 0.93 pN iterated.

## R4.8 Soft Cantilever

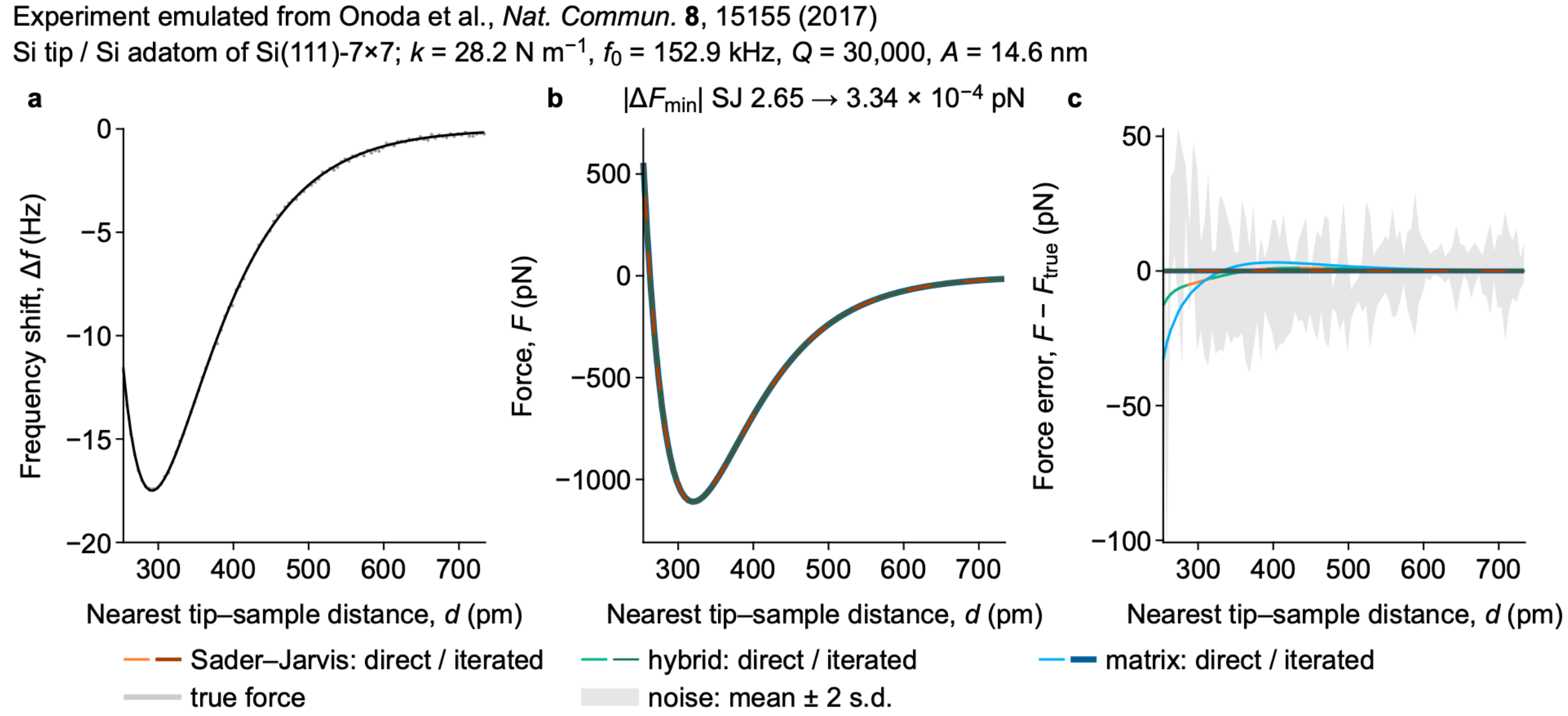

**Fig. R292 | Si tip / Si adatom of Si(111)-7×7.** Panels as in Fig. R184. Experiment emulated from [R13]; $k$ = 28.2 N $m^{-1}$, $f_0$ = 152.9 kHz, $Q$ = 30,000, $A$ = 14.6 nm. Error of the force minimum without noise (SJ / hybrid / matrix): 2.65 / 2.65 / 1.63 pN direct, $3.3 \times 10^{-4}$ / $3.3 \times 10^{-4}$ / $7.2 \times 10^{-4}$ pN iterated.

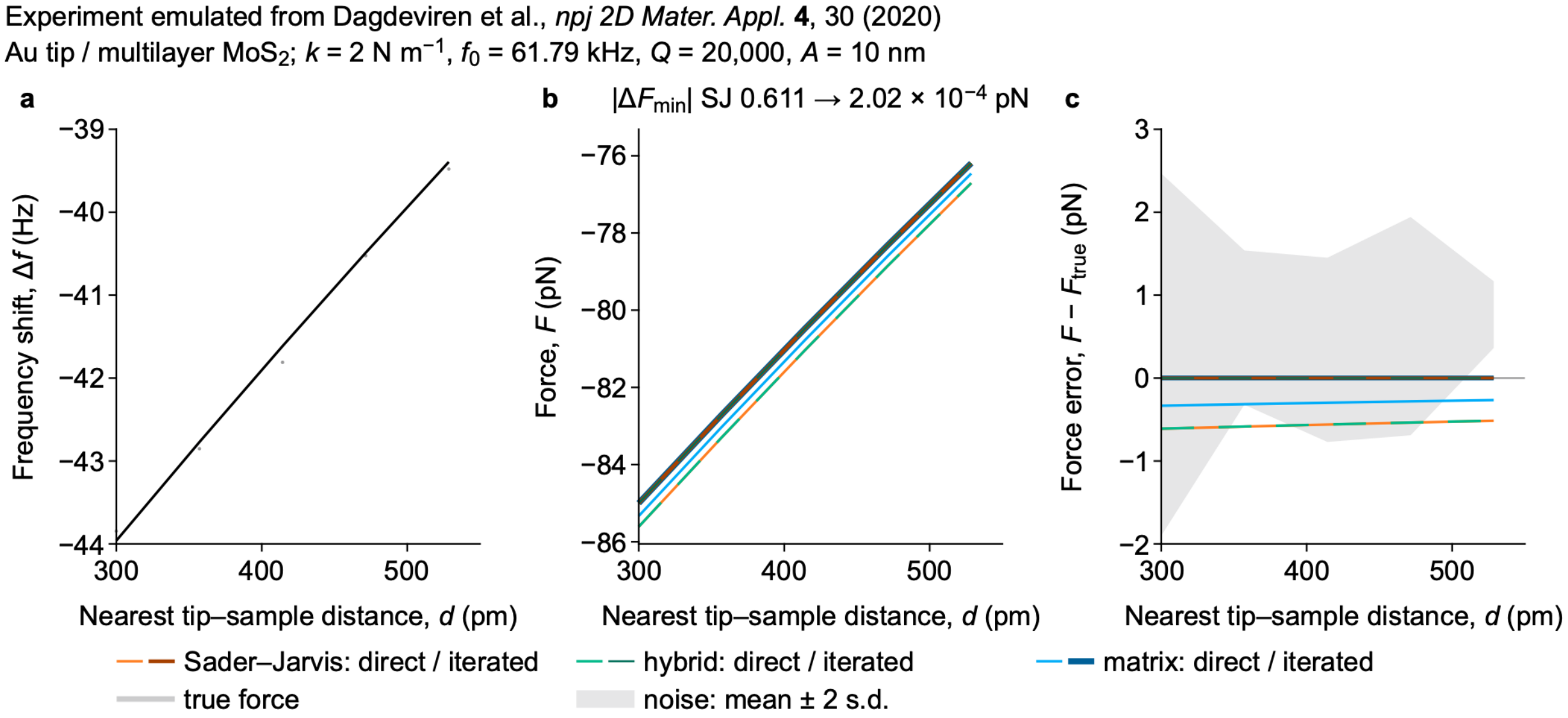

**Fig. R293 | Au tip / multilayer $MoS_2$.** Panels as in Fig. R184. Experiment emulated from [R8]; $k = 2$ N $m^{-1}$, $f_0 = 61.79$ kHz, $Q = 20,000$, $A = 10$ nm. Error of the force minimum without noise (SJ / hybrid / matrix): 0.61 / 0.61 / 0.33 pN direct, $2.0×10^{-4}$ / $2.0×10^{-4}$ / 0.0014 pN iterated.

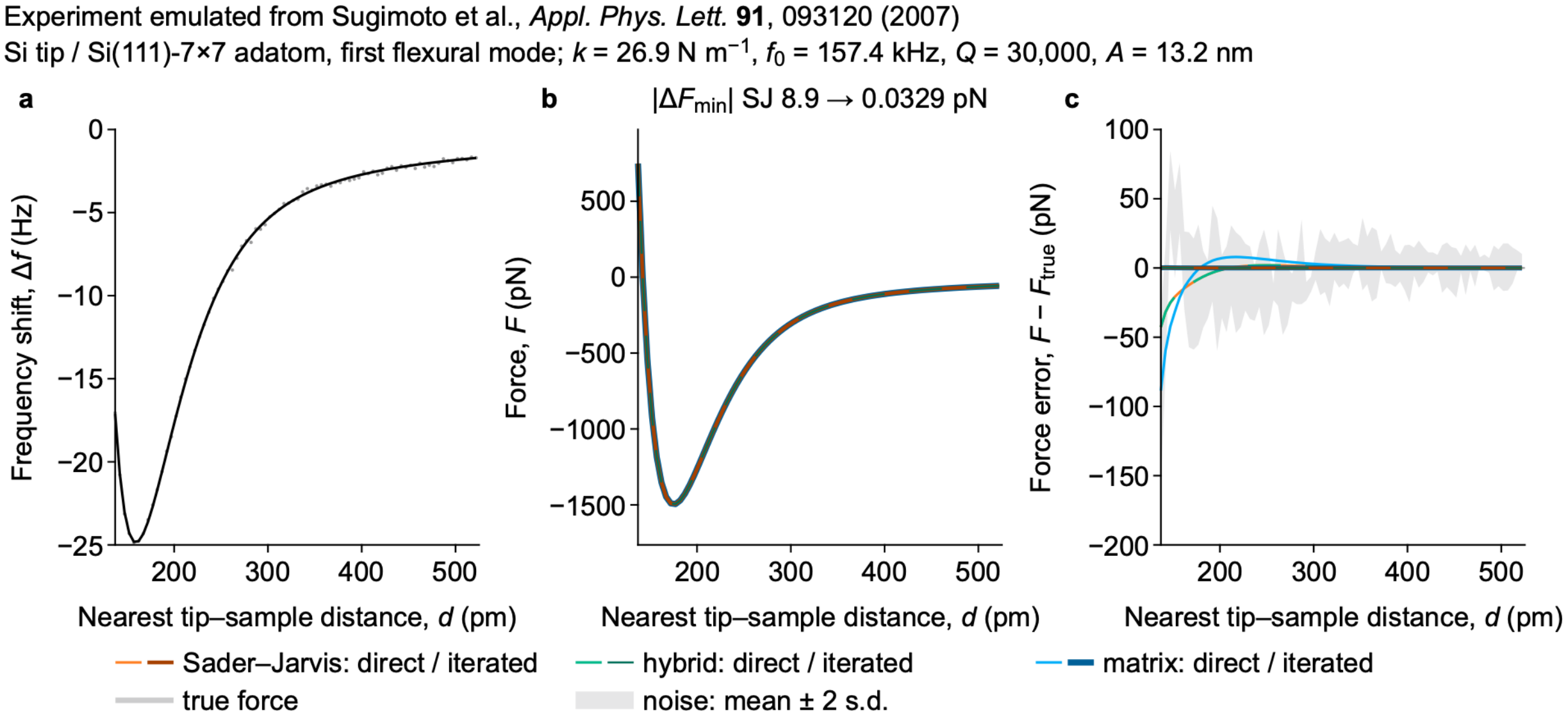

**Fig. R294 | Si tip / Si(111)-7×7 adatom, first flexural mode.** Panels as in Fig. R184. Experiment emulated from [R26]; $k = 26.9$ N $m^{-1}$, $f_0 = 157.4$ kHz, $Q = 30,000$, $A = 13.2$ nm. Error of the force minimum without noise (SJ / hybrid / matrix): 8.90 / 8.90 / 2.33 pN direct, 0.033 / 0.033 / 0.028 pN iterated.

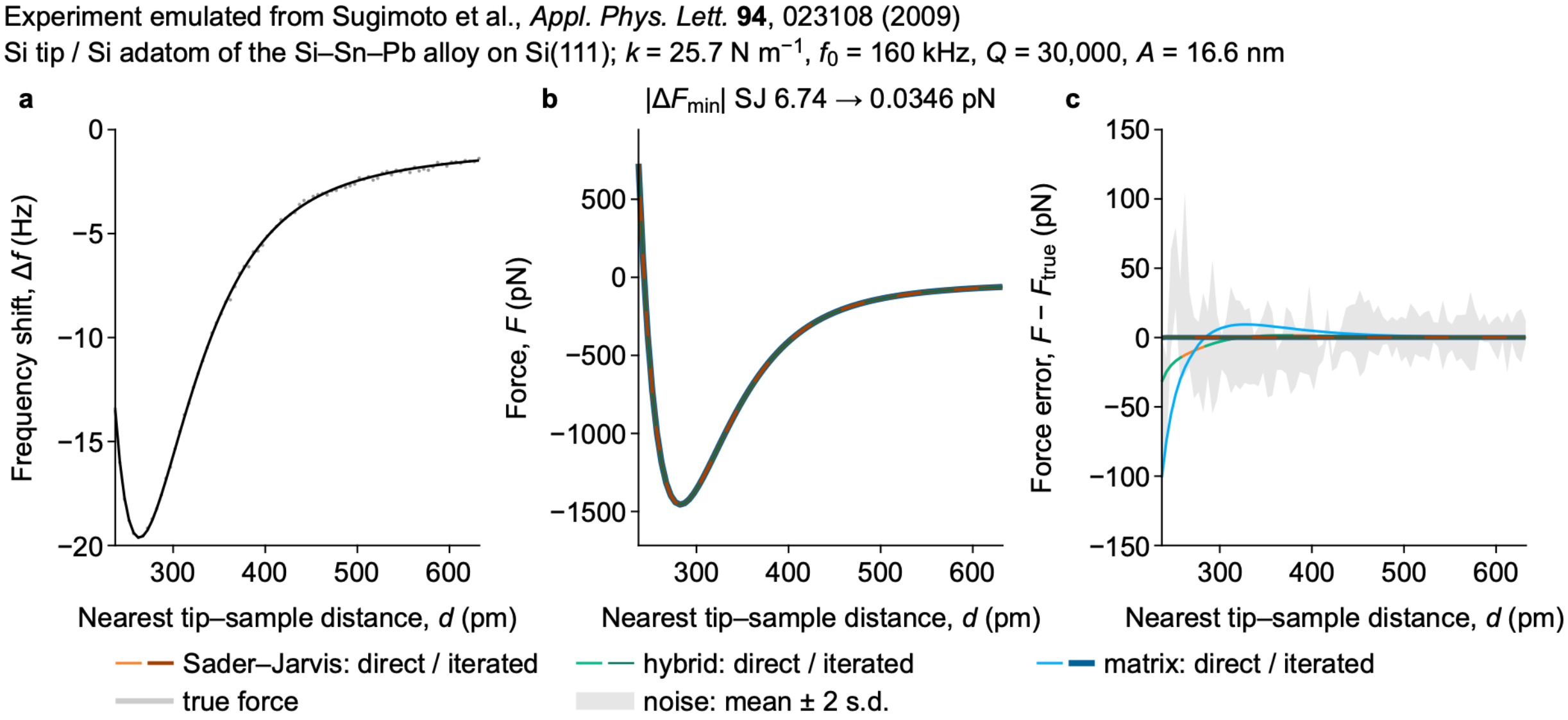

**Fig. R295 | Si tip / Si adatom of the Si-Sn-Pb alloy on Si(111).** Panels as in Fig. R184. Experiment emulated from [R59]; $k = 25.7$ N m$^{-1}$, $f_0 = 160$ kHz, $Q = 30,000$, $A = 16.6$ nm. Error of the force minimum without noise (SJ / hybrid / matrix): 6.74 / 6.74 / 1.15 pN direct, 0.035 / 0.035 / 0.03 pN iterated.

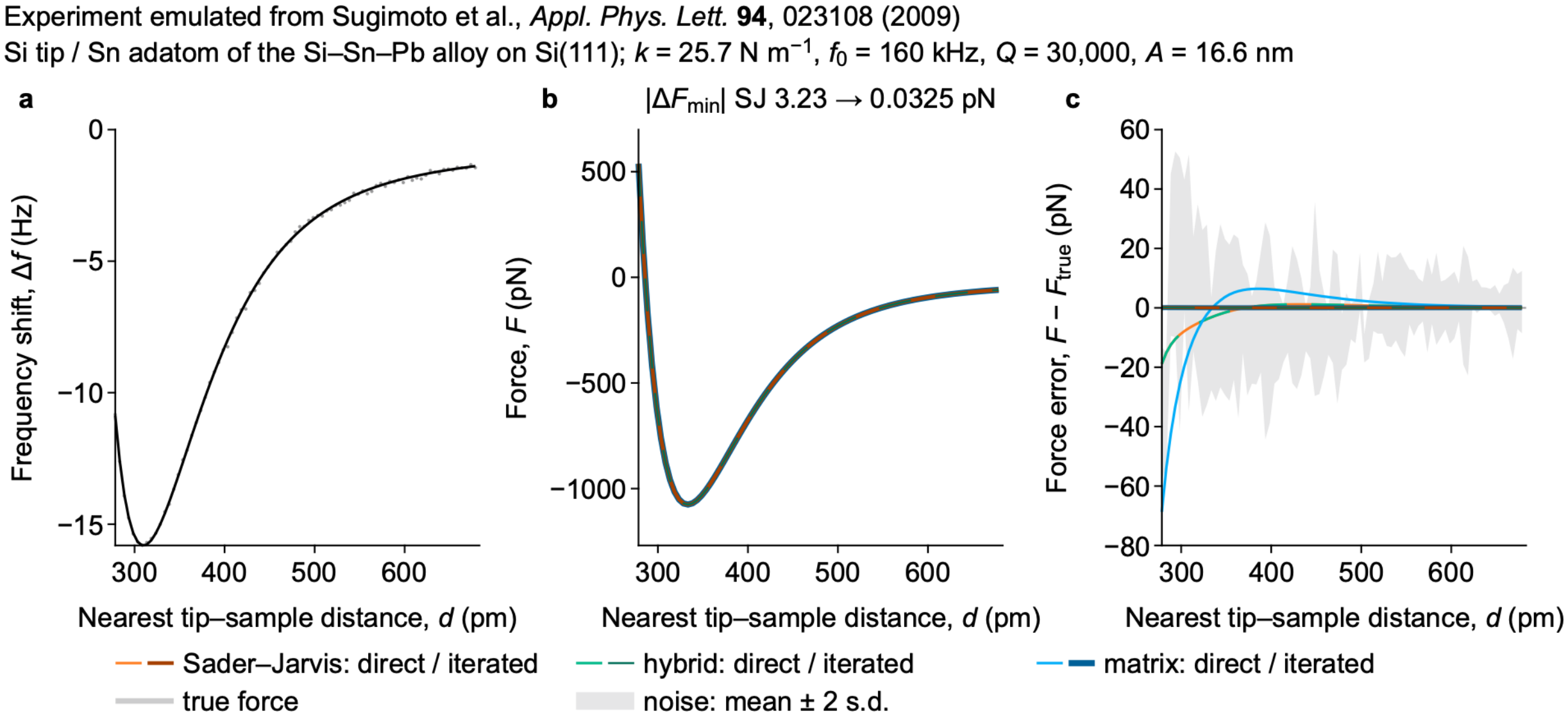

**Fig. R296 | Si tip / Sn adatom of the Si-Sn-Pb alloy on Si(111).** Panels as in Fig. R184. Experiment emulated from [R59]; $k = 25.7$ N m$^{-1}$, $f_0 = 160$ kHz, $Q = 30,000$, $A = 16.6$ nm. Error of the force minimum without noise (SJ / hybrid / matrix): 3.23 / 3.23 / 0.6 pN direct, 0.033 / 0.033 / 0.032 pN iterated.

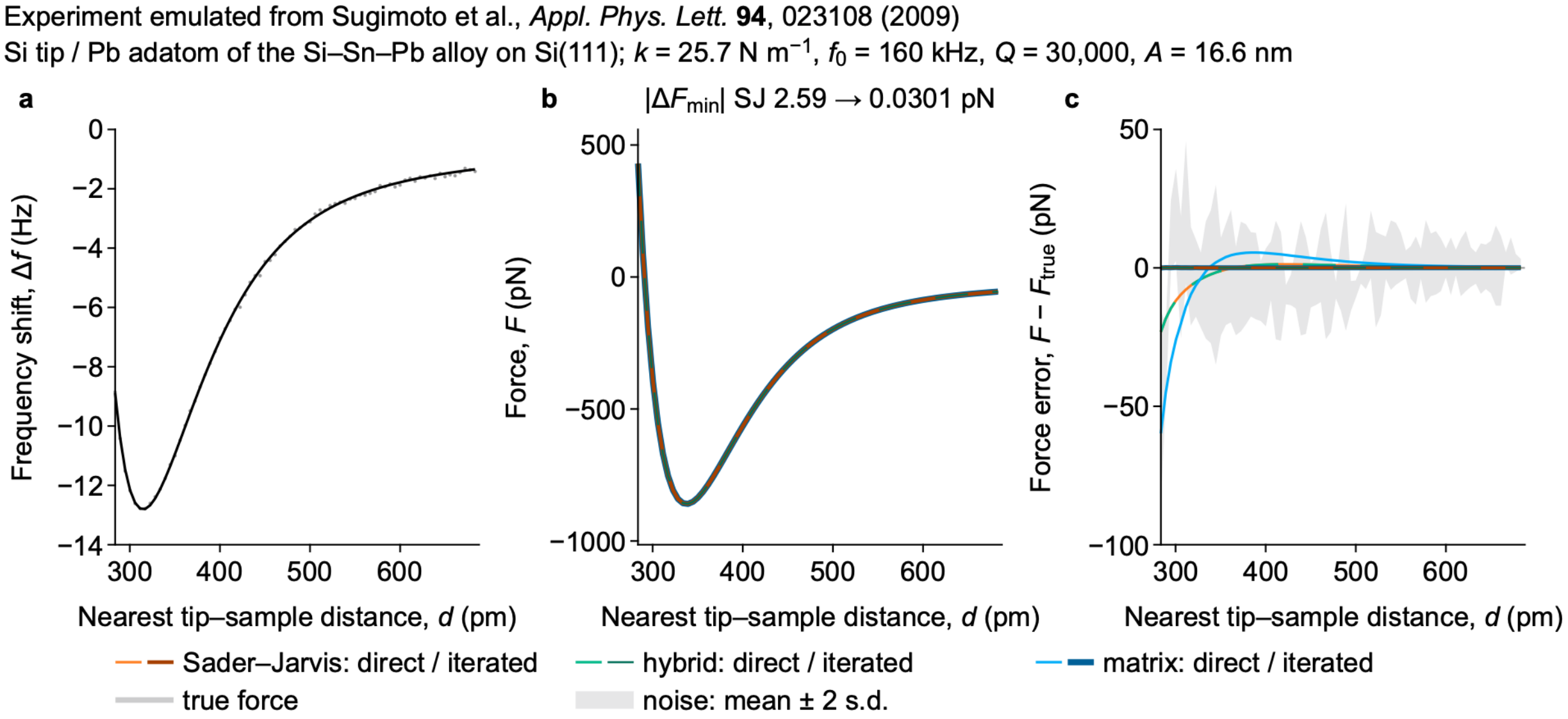

**Fig. R297 | Si tip / Pb adatom of the Si-Sn-Pb alloy on Si(111).** Panels as in Fig. R184. Experiment emulated from [R59]; $k$ = 25.7 N $m^{-1}$, $f_0$ = 160 kHz, $Q$ = 30,000, $A$ = 16.6 nm. Error of the force minimum without noise (SJ / hybrid / matrix): 2.59 / 2.59 / 0.017 pN direct, 0.03 / 0.03 / 0.024 pN iterated.

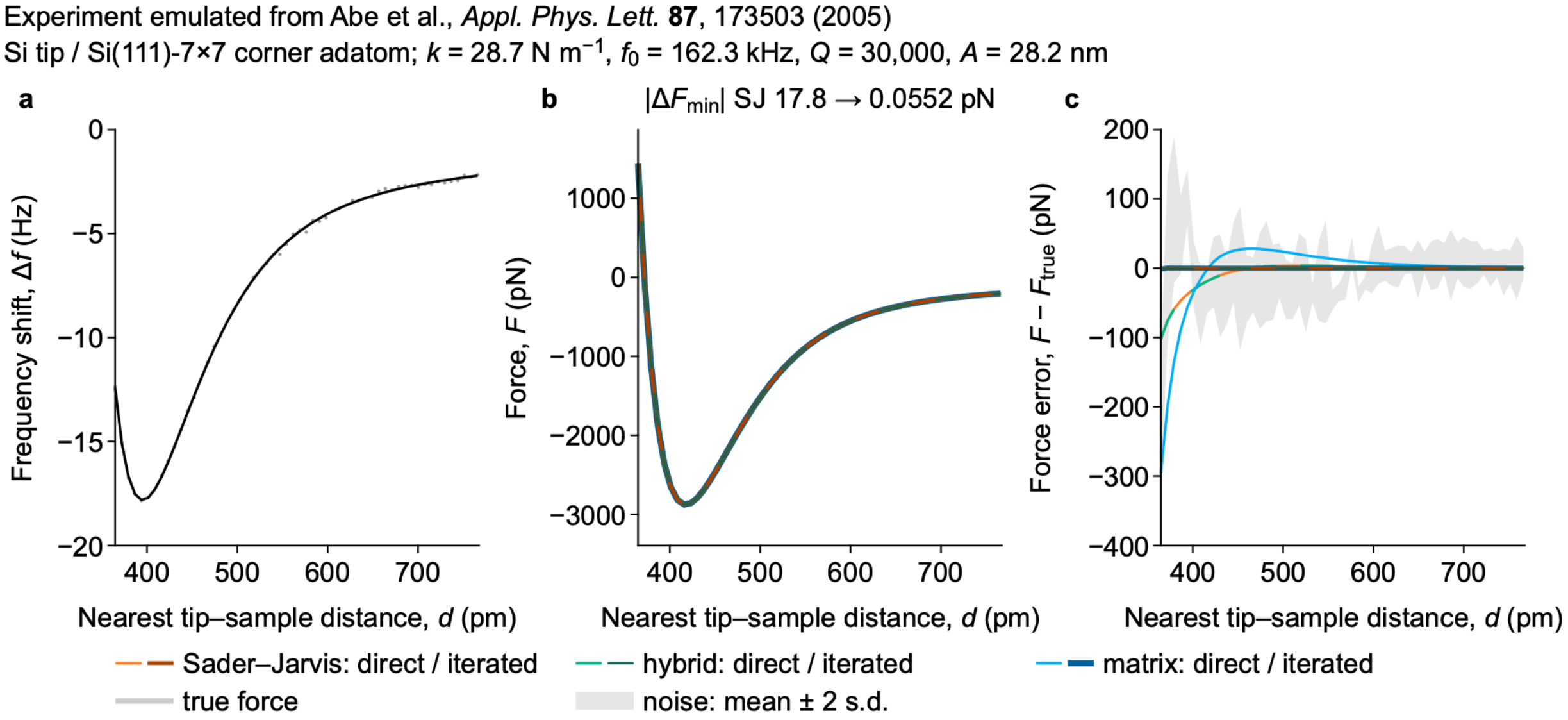

**Fig. R298 | Si tip / Si(111)-7×7 corner adatom.** Panels as in Fig. R184. Experiment emulated from [R50]; $k$ = 28.7 N $m^{-1}$, $f_0$ = 162.3 kHz, $Q$ = 30,000, $A$ = 28.2 nm. Error of the force minimum without noise (SJ / hybrid / matrix): 17.8 / 17.8 / 0.046 pN direct, 0.055 / 0.055 / 0.016 pN iterated.

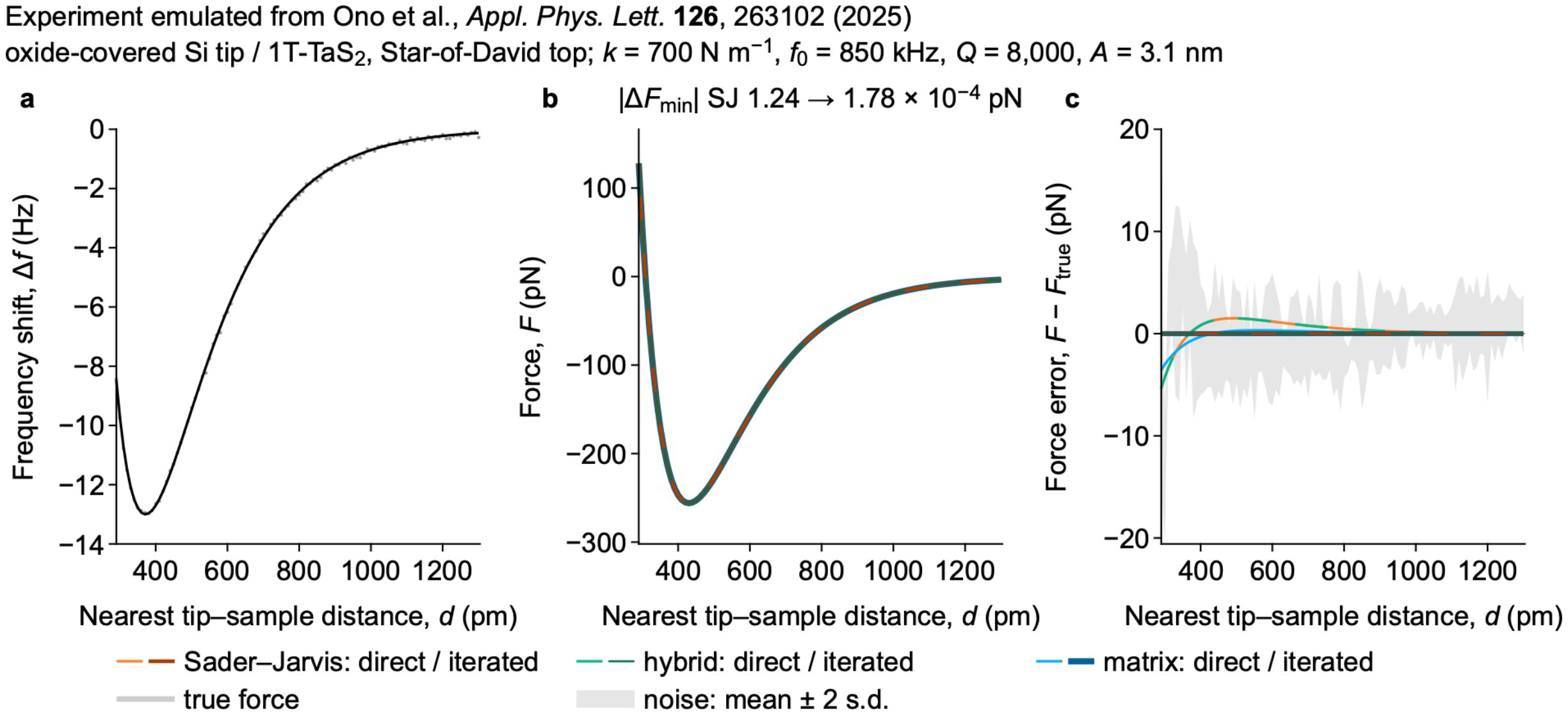

**Fig. R299 | Oxide-covered Si tip / 1T-$TaS_2$, Star-of-David top.** Panels as in Fig. R184. Experiment emulated from [R23]; $k$ = 700 N m$^{-1}$, $f_0$ = 850 kHz, $Q$ = 8,000, $A$ = 3.1 nm. Error of the force minimum without noise (SJ / hybrid / matrix): 1.24 / 1.24 / 0.017 pN direct, $1.8×10^{-4}$ / $1.8×10^{-4}$ / $5.5×10^{-5}$ pN iterated.

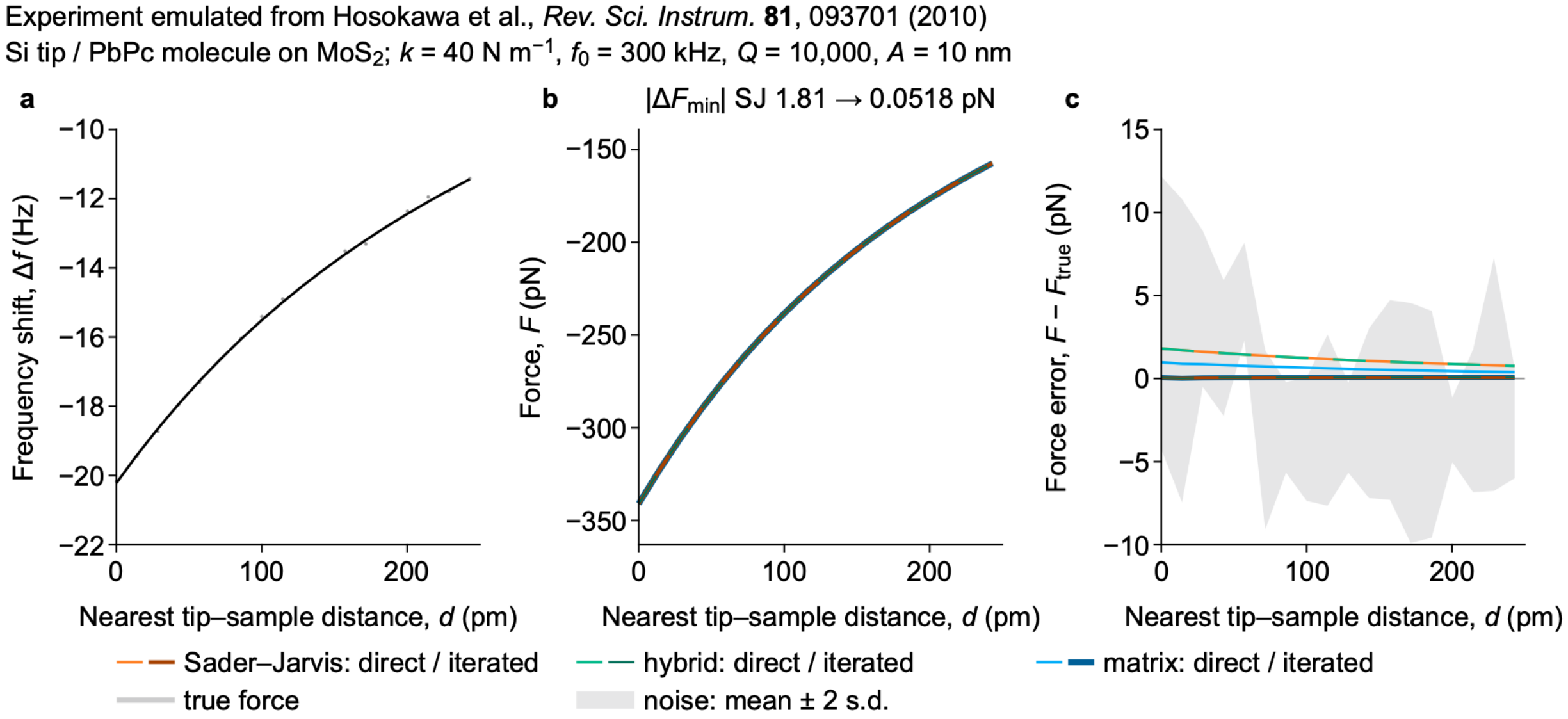

**Fig. R300 | Si tip / PbPc molecule on $MoS_2$.** Panels as in Fig. R184. Experiment emulated from [R57]; $k$ = 40 N m$^{-1}$, $f_0$ = 300 kHz, $Q$ = 10,000, $A$ = 10 nm. Error of the force minimum without noise (SJ / hybrid / matrix): 1.81 / 1.81 / 0.99 pN direct, 0.052 / 0.052 / 0.06 pN iterated.

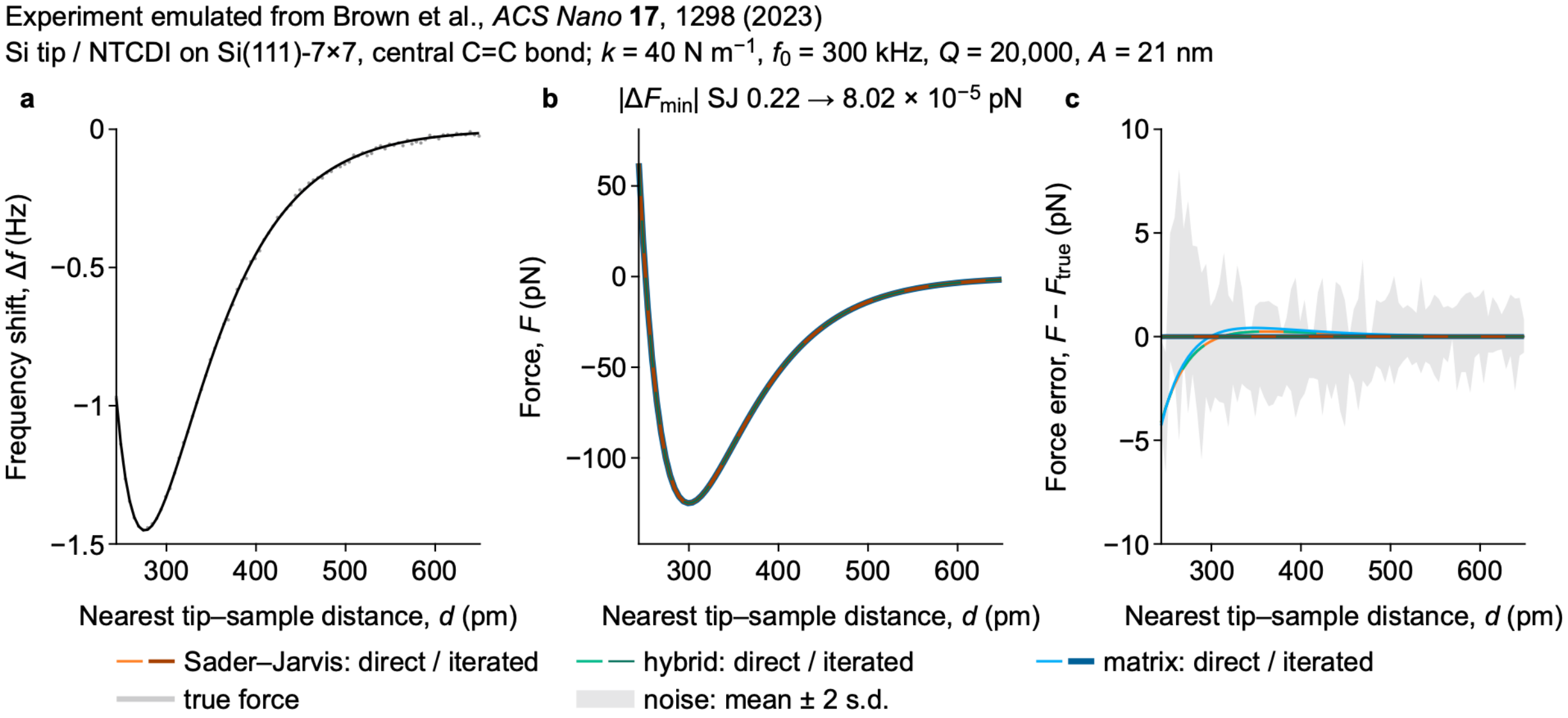

**Fig. R301 | Si tip / NTCDI on Si(111)-7×7, central C=C bond.** Panels as in Fig. R184. Experiment emulated from [R86]; $k$ = 40 N m$^{-1}$, $f_0$ = 300 kHz, $Q$ = 20,000, $A$ = 21 nm. Error of the force minimum without noise (SJ / hybrid / matrix): 0.22 / 0.22 / 0.024 pN direct, $8.0×10^{-5}$ / $8.0×10^{-5}$ / $1.7×10^{-4}$ pN iterated.

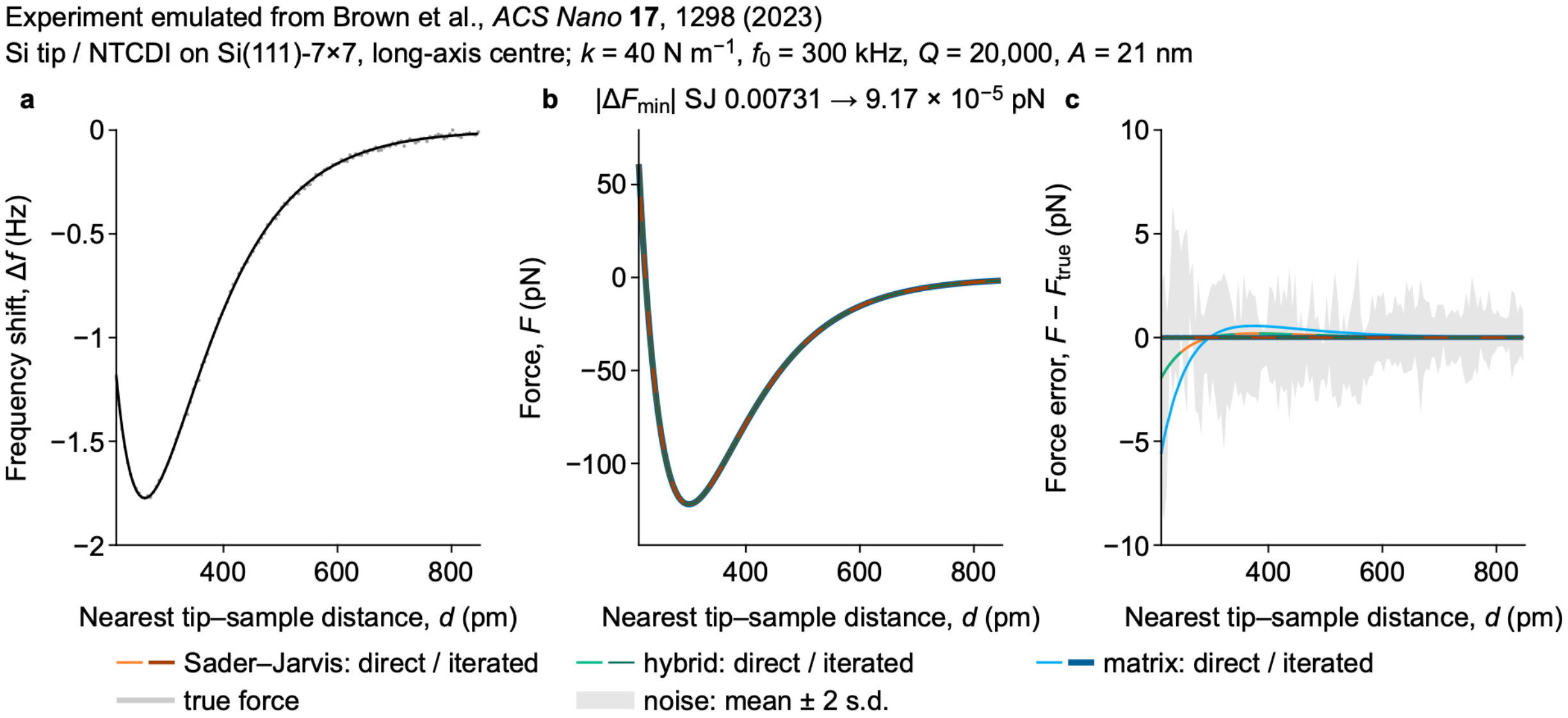

**Fig. R302 | Si tip / NTCDI on Si(111)-7×7, long-axis centre.** Panels as in Fig. R184. Experiment emulated from [R86]; $k$ = 40 N m$^{-1}$, $f_0$ = 300 kHz, $Q$ = 20,000, $A$ = 21 nm. Error of the force minimum without noise (SJ / hybrid / matrix): 0.0073 / 0.0073 / 0.053 pN direct, $9.2×10^{-5}$ / $9.2×10^{-5}$ / $2.1×10^{-4}$ pN iterated.

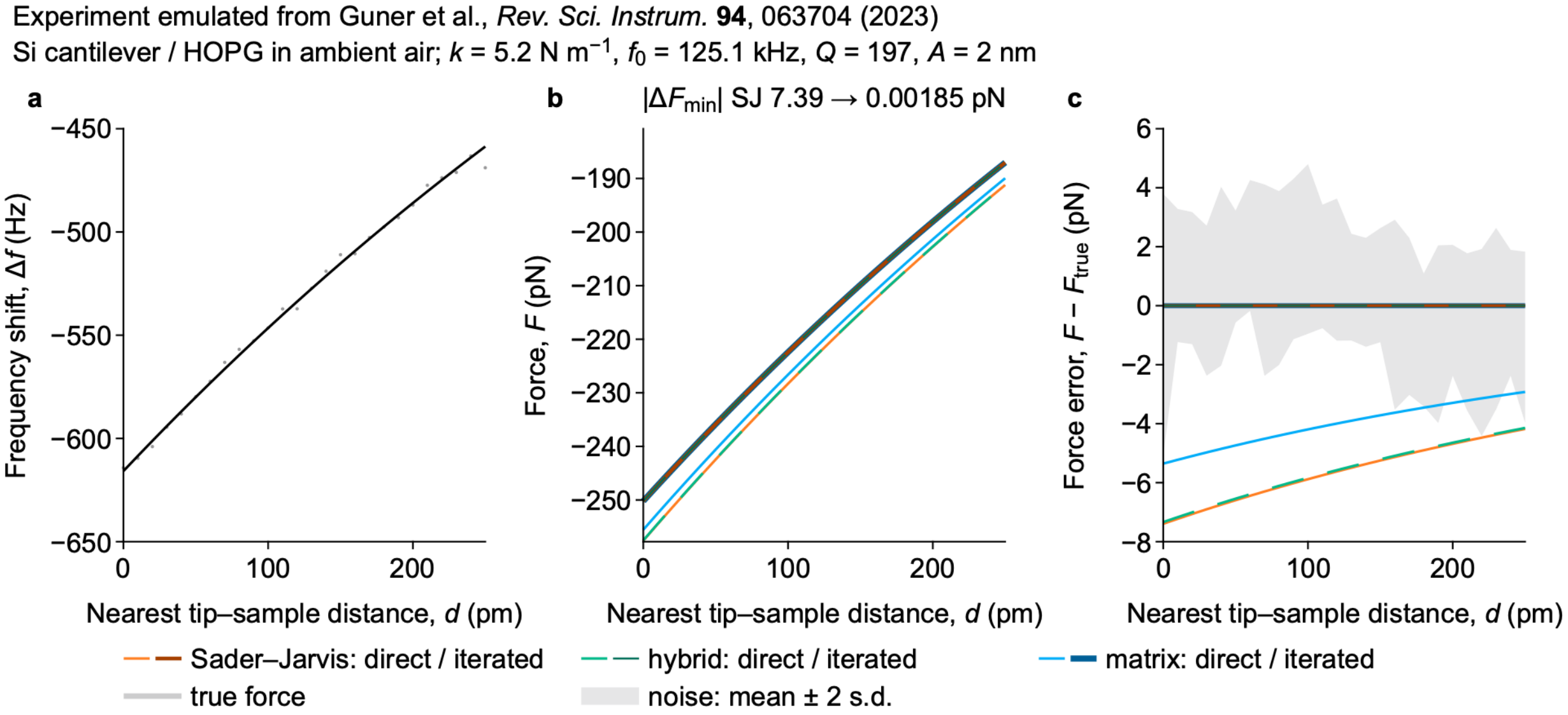

**Fig. R303 | Si cantilever / HOPG in ambient air.** Panels as in Fig. R184. Experiment emulated from [R54]; $k = 5.2$ N m$^{-1}$, $f_0 = 125.1$ kHz, $Q = 197$, $A = 2$ nm. Error of the force minimum without noise (SJ / hybrid / matrix): 7.39 / 7.34 / 5.35 pN direct, 0.0018 / 0.0018 / $2.7×10^{-4}$ pN iterated.

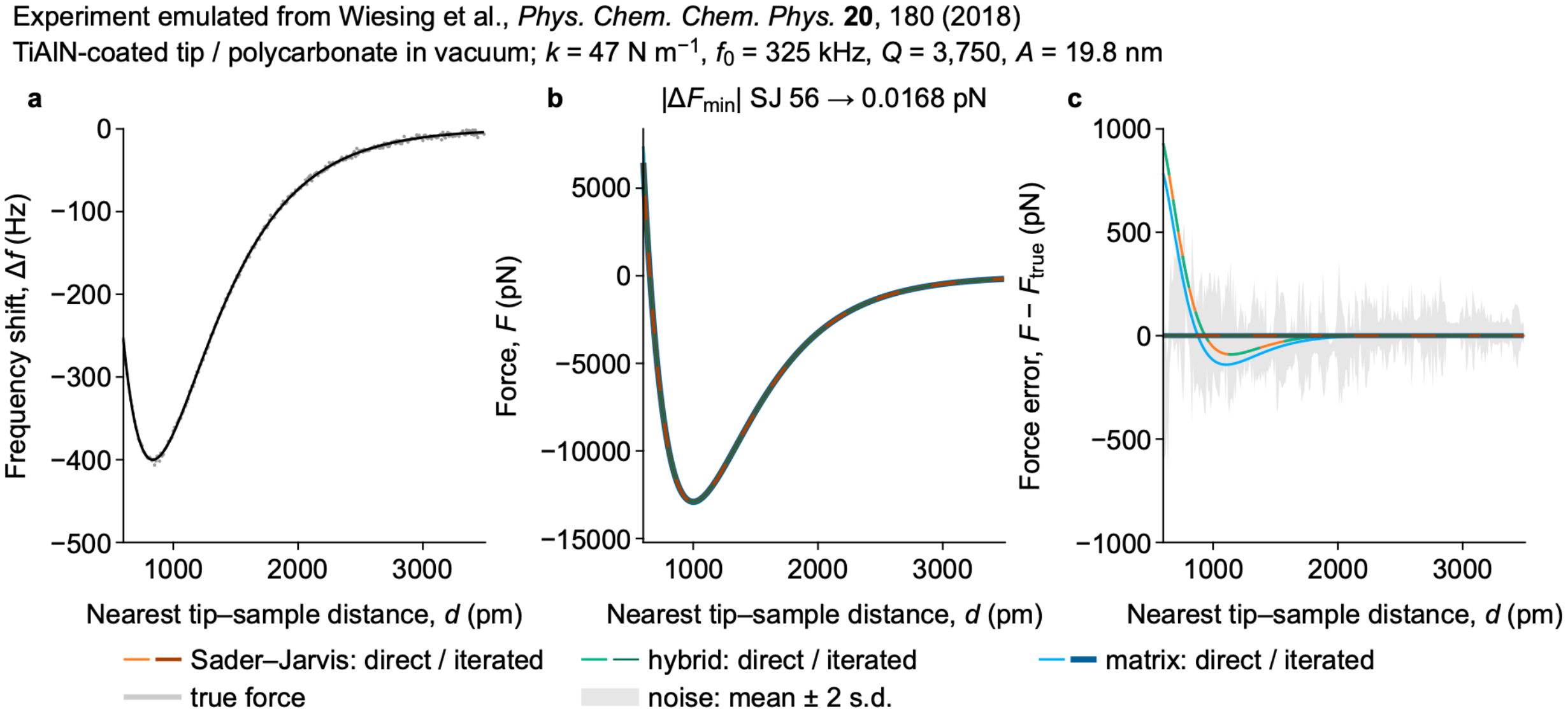

**Fig. R304 | TiAlN-coated tip / polycarbonate in vacuum.** Panels as in Fig. R184. Experiment emulated from [R87]; $k = 47$ N m$^{-1}$, $f_0 = 325$ kHz, $Q = 3,750$, $A = 19.8$ nm. Error of the force minimum without noise (SJ / hybrid / matrix): 56.0 / 56.0 / 119 pN direct, 0.017 / 0.017 / 0.0061 pN iterated.

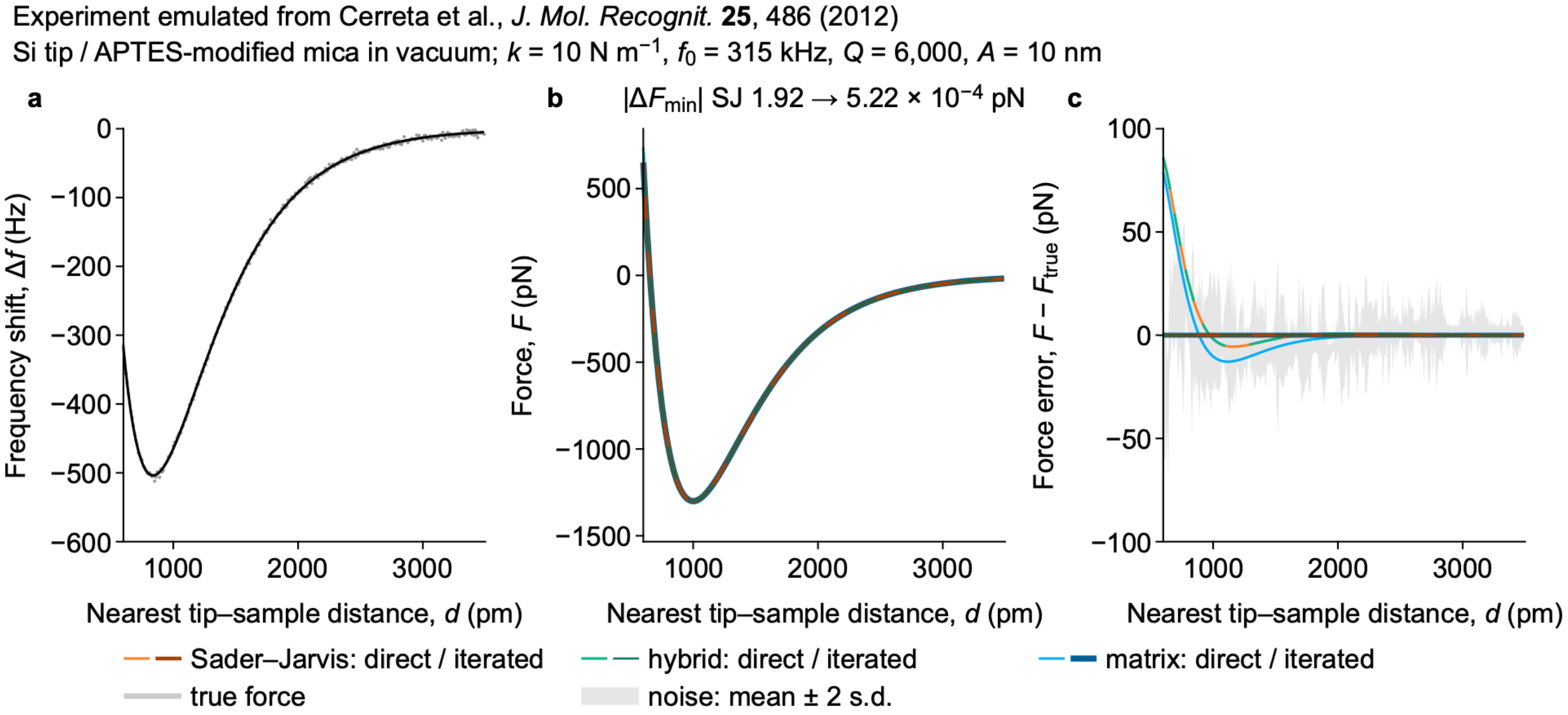

**Fig. R305 | Si tip / APTES-modified mica in vacuum.** Panels as in Fig. R184. Experiment emulated from [R52]; $k$ = 10 N m$^{-1}$, $f_0$ = 315 kHz, $Q$ = 6,000, $A$ = 10 nm. Error of the force minimum without noise (SJ / hybrid / matrix): 1.92 / 1.91 / 10.4 pN direct, $5.2×10^{-4}$ / $5.2×10^{-4}$ / 0.0022 pN iterated.

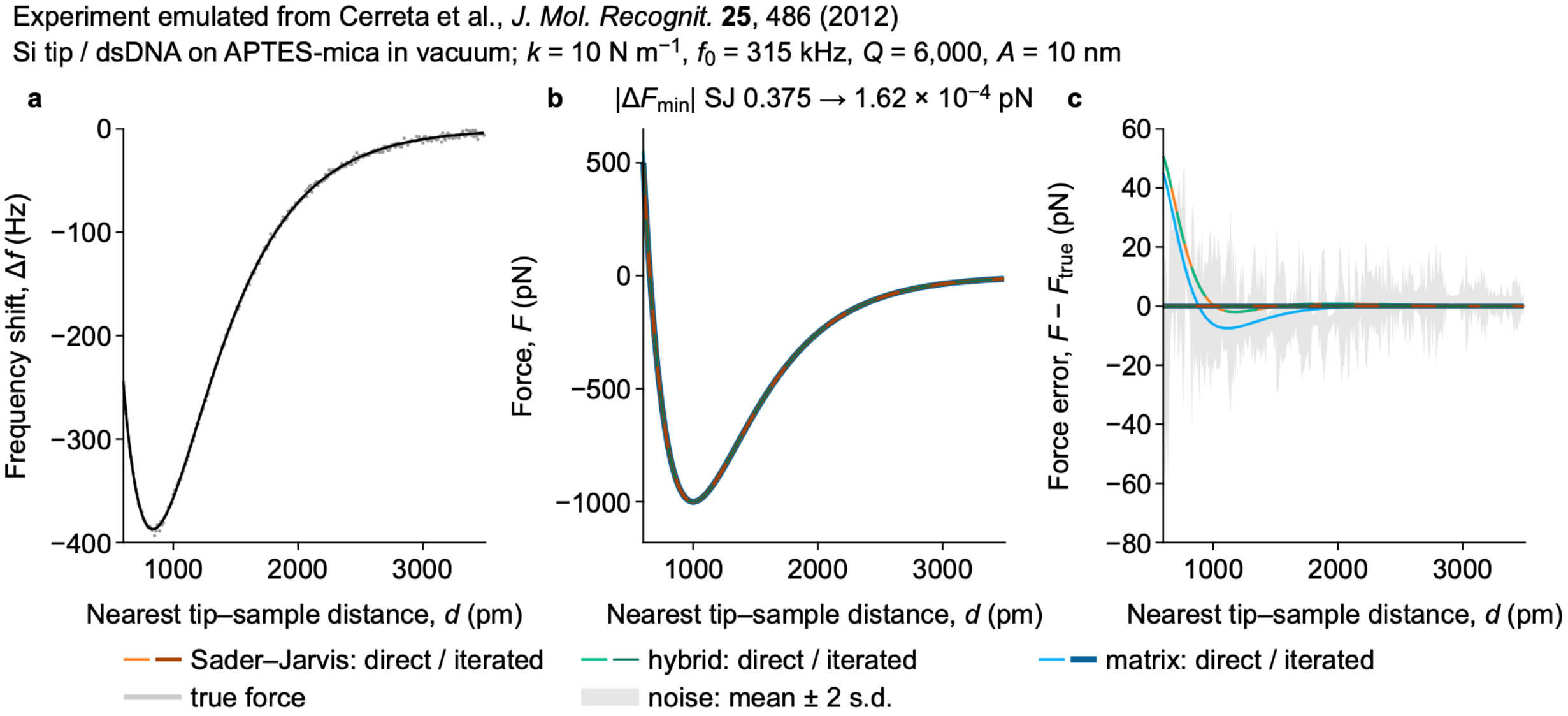

**Fig. R306 | Si tip / dsDNA on APTES-mica in vacuum.** Panels as in Fig. R184. Experiment emulated from [R52]; $k$ = 10 N m$^{-1}$, $f_0$ = 315 kHz, $Q$ = 6,000, $A$ = 10 nm. Error of the force minimum without noise (SJ / hybrid / matrix): 0.37 / 0.38 / 6.14 pN direct, $1.6×10^{-4}$ / $1.6×10^{-4}$ / $8.8×10^{-4}$ pN iterated.

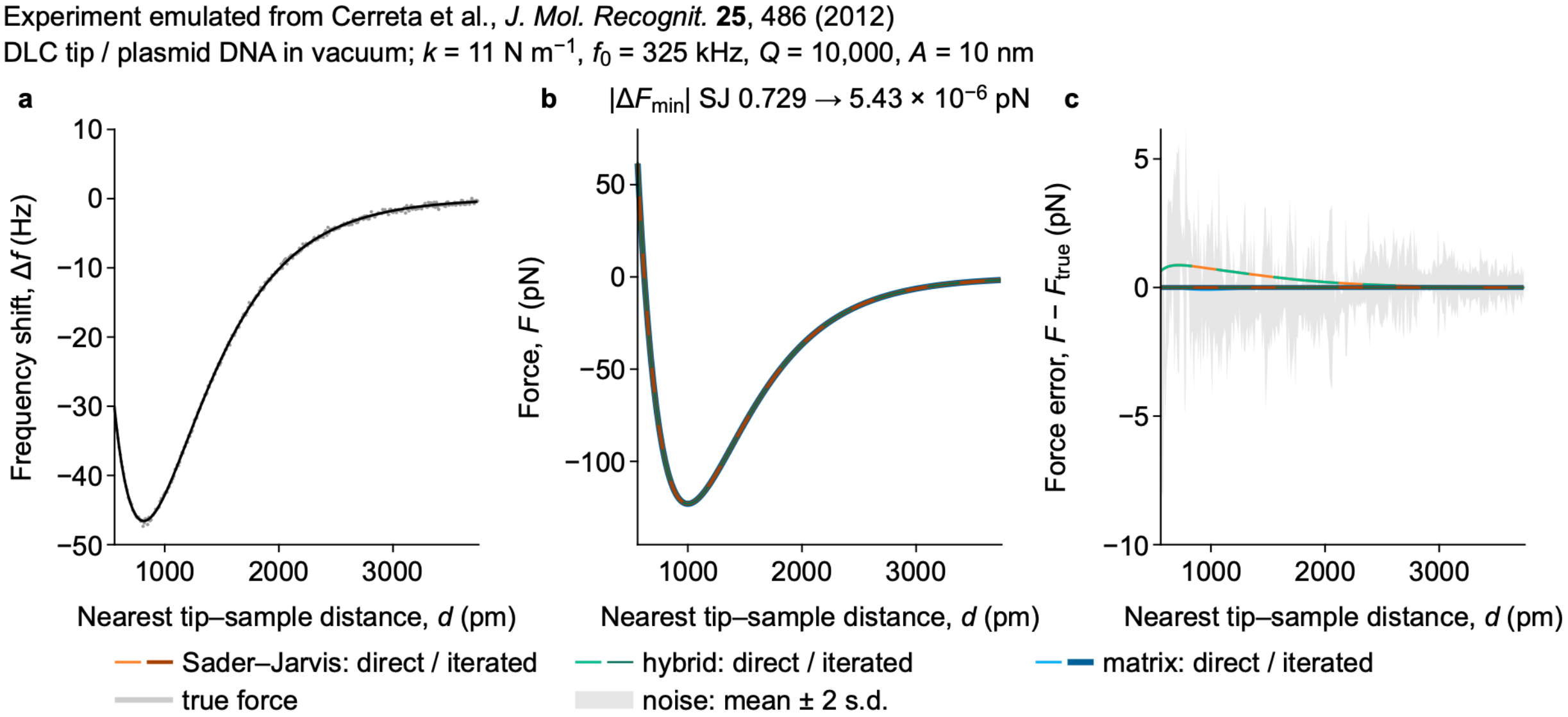

**Fig. R307 | DLC tip / plasmid DNA in vacuum.** Panels as in Fig. R184. Experiment emulated from [R52]; $k$ = 11 N m$^{-1}$, $f_0$ = 325 kHz, $Q$ = 10,000, $A$ = 10 nm. Error of the force minimum without noise (SJ / hybrid / matrix): 0.73 / 0.73 / 0.084 pN direct, $5.4 \times 10^{-6}$ / $5.4 \times 10^{-6}$ / $4.6 \times 10^{-5}$ pN iterated.

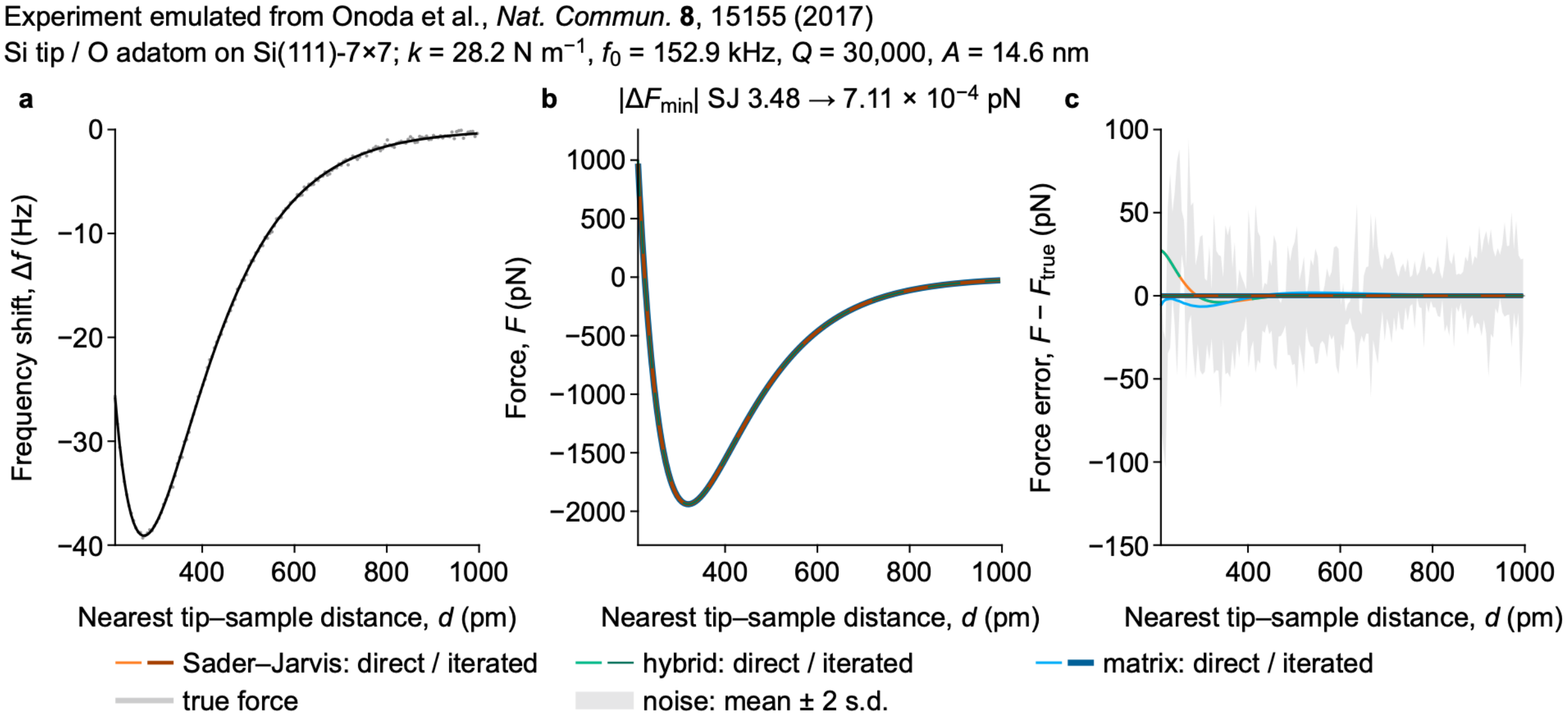

**Fig. R308 | Si tip / O adatom on Si(111)-7×7.** Panels as in Fig. R184. Experiment emulated from [R13]; $k$ = 28.2 N m$^{-1}$, $f_0$ = 152.9 kHz, $Q$ = 30,000, $A$ = 14.6 nm. Error of the force minimum without noise (SJ / hybrid / matrix): 3.48 / 3.48 / 6.07 pN direct, $7.1 \times 10^{-4}$ / $7.1 \times 10^{-4}$ / 0.0019 pN iterated.

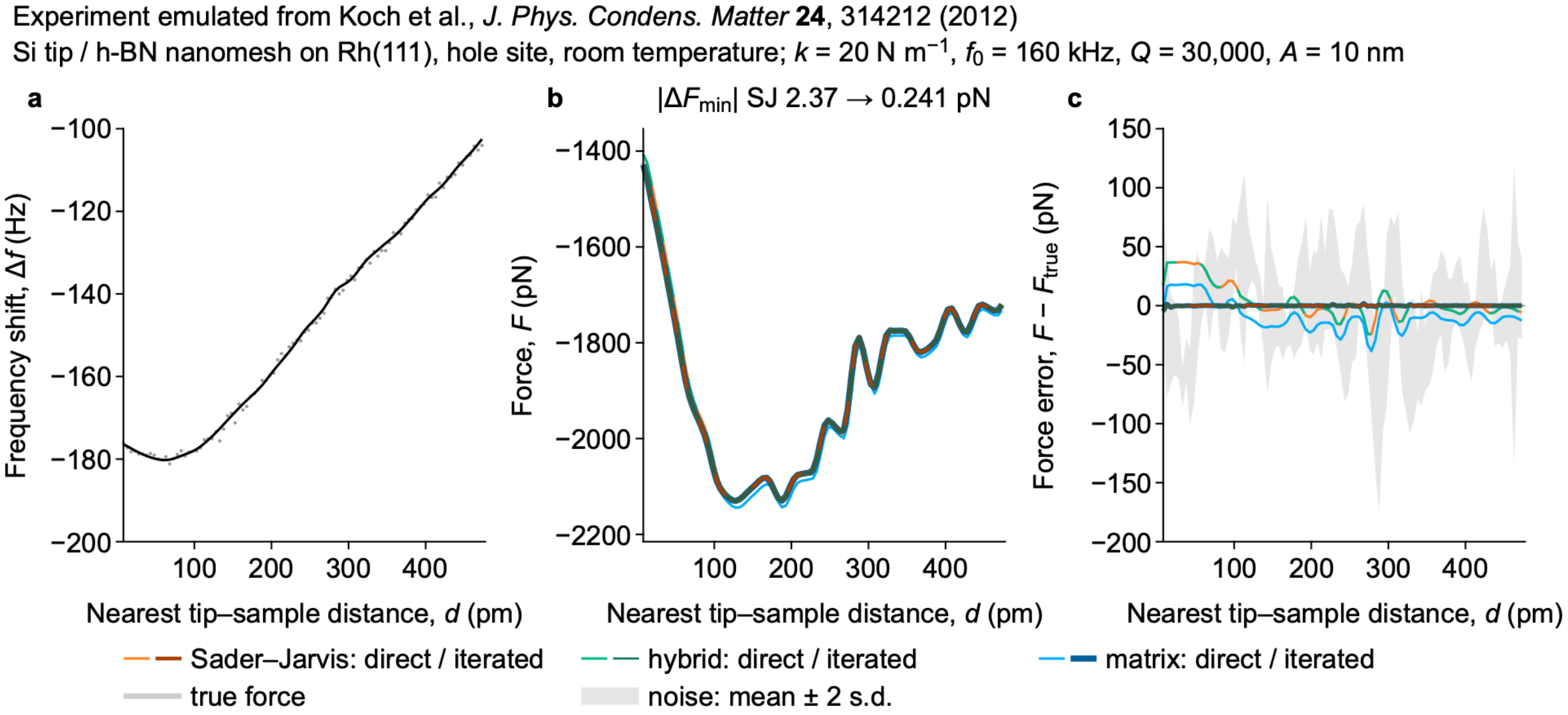

**Fig. R309 | Si tip / h-BN nanomesh on Rh(111), hole site, room temperature.** Panels as in Fig. R184. Experiment emulated from [R88]; $k$ = 20 N m$^{-1}$, $f_0$ = 160 kHz, $Q$ = 30,000, $A$ = 10 nm. Error of the force minimum without noise (SJ / hybrid / matrix): 2.37 / 2.37 / 14.2 pN direct, 0.24 / 0.24 / 0.29 pN iterated.

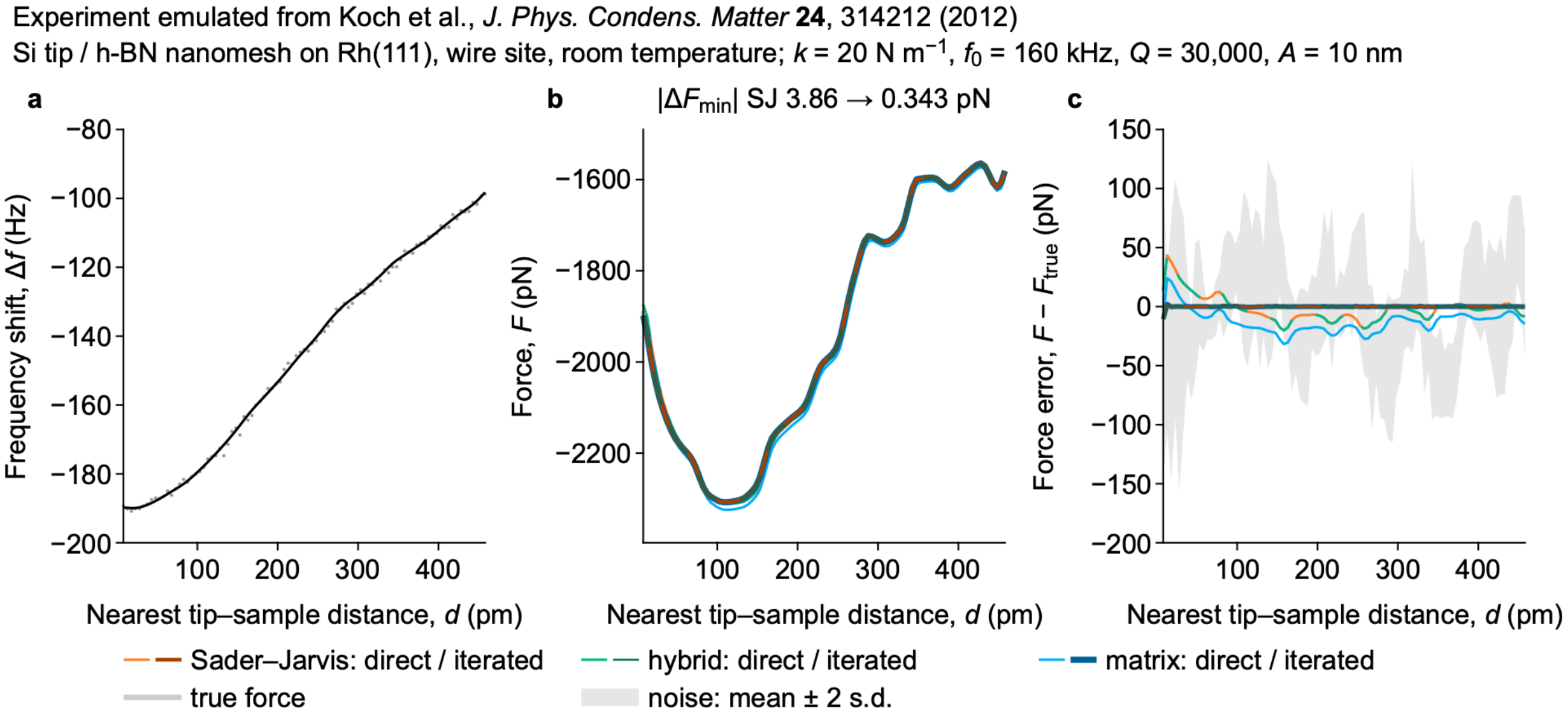

**Fig. R310 | Si tip / h-BN nanomesh on Rh(111), wire site, room temperature.** Panels as in Fig. R184. Experiment emulated from [R88]; $k$ = 20 N m$^{-1}$, $f_0$ = 160 kHz, $Q$ = 30,000, $A$ = 10 nm. Error of the force minimum without noise (SJ / hybrid / matrix): 3.86 / 3.86 / 17.1 pN direct, 0.34 / 0.34 / 0.25 pN iterated.

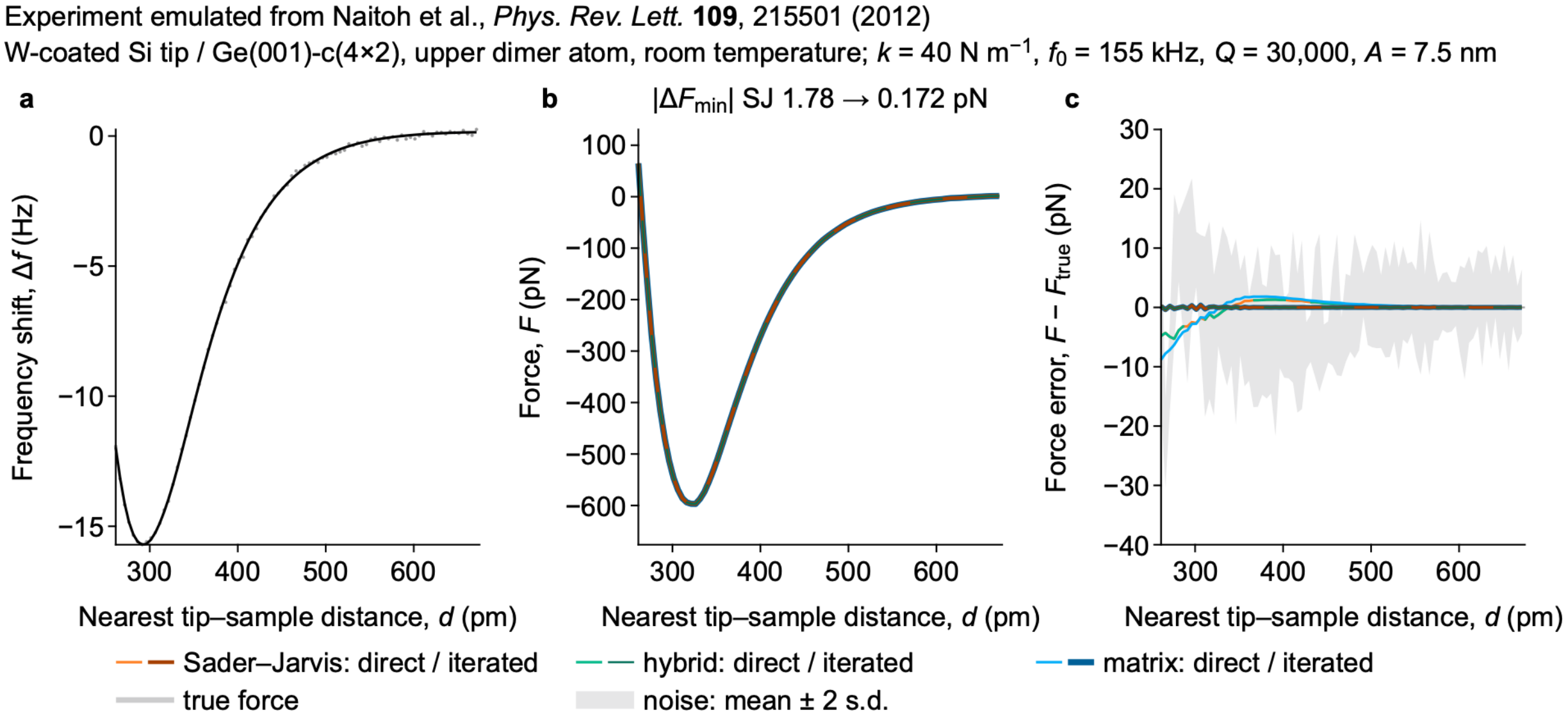

**Fig. R311 | W-coated Si tip / Ge(001)-c(4×2), upper dimer atom, room temperature.** Panels as in Fig. R184. Experiment emulated from [R89]; $k = 40$ N m$^{-1}$, $f_0 = 155$ kHz, $Q = 30,000$, $A = 7.5$ nm. Error of the force minimum without noise (SJ / hybrid / matrix): 1.78 / 1.78 / 0.68 pN direct, 0.17 / 0.17 / 0.17 pN iterated.

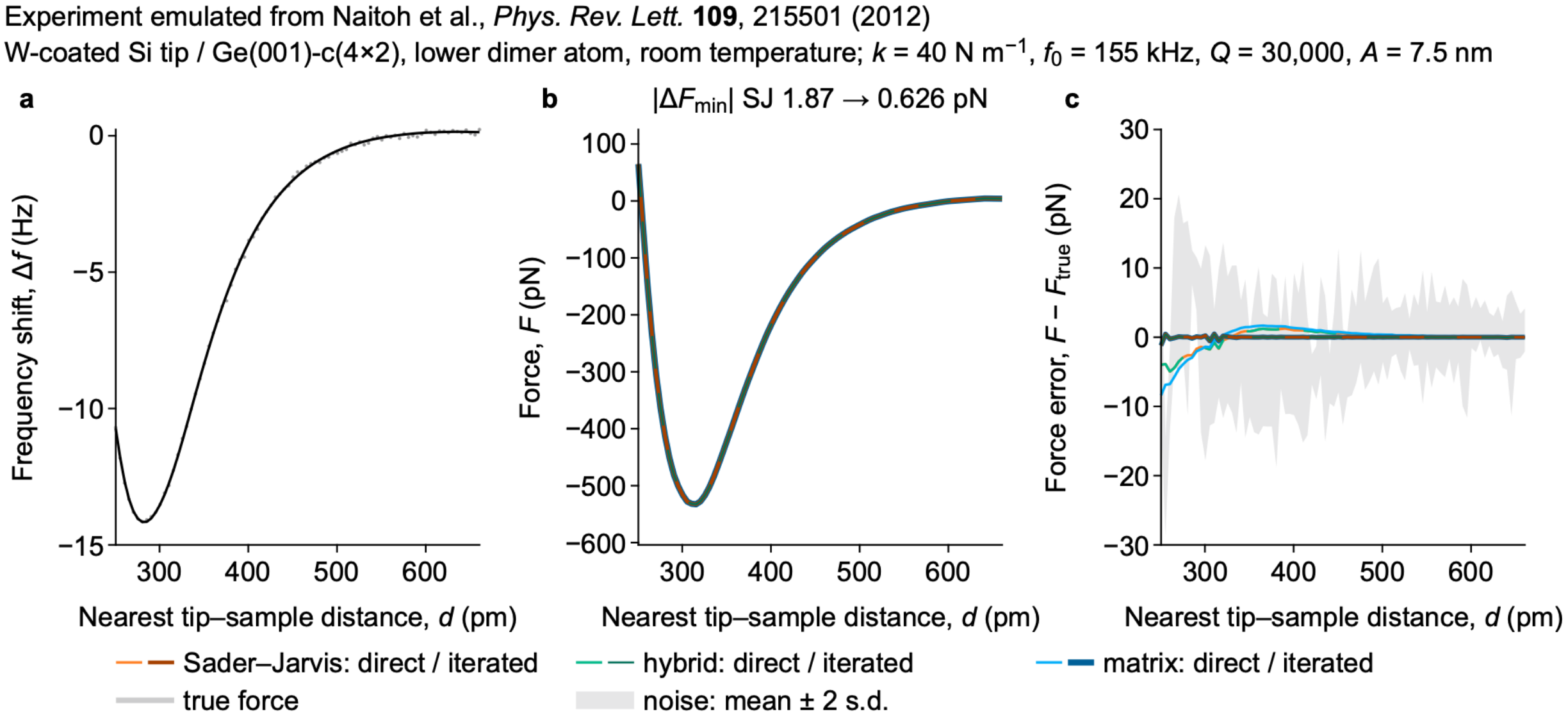

**Fig. R312 | W-coated Si tip / Ge(001)-c(4×2), lower dimer atom, room temperature.** Panels as in Fig. R184. Experiment emulated from [R89]; $k = 40$ N m$^{-1}$, $f_0 = 155$ kHz, $Q = 30,000$, $A = 7.5$ nm. Error of the force minimum without noise (SJ / hybrid / matrix): 1.87 / 1.87 / 1.10 pN direct, 0.63 / 0.63 / 0.64 pN iterated.

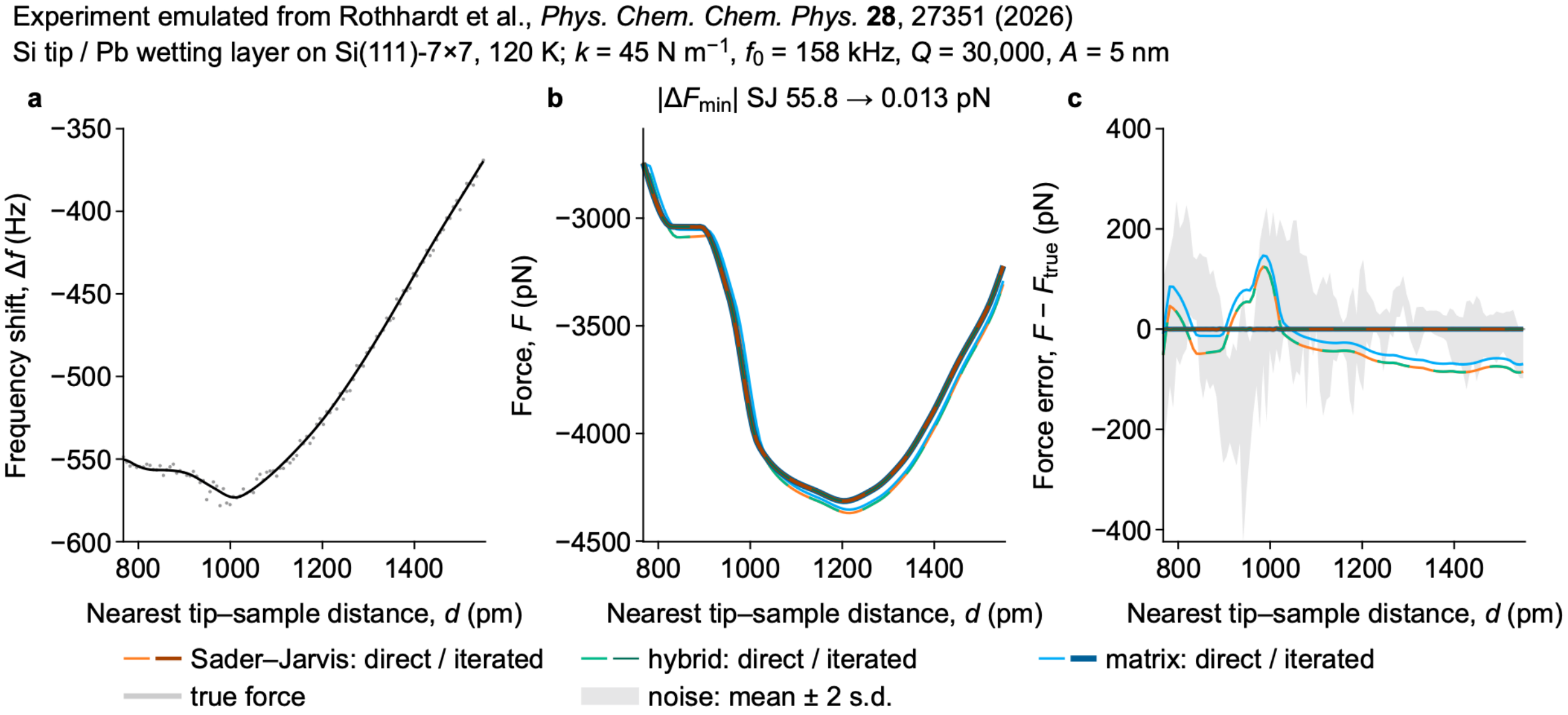

**Fig. R313 | Si tip / Pb wetting layer on Si(111)-7×7, 120 K.** Panels as in Fig. R184. Experiment emulated from [R90]; $k = 45$ N m$^{-1}$, $f_0 = 158$ kHz, $Q = 30,000$, $A = 5$ nm. Error of the force minimum without noise (SJ / hybrid / matrix): 55.8 / 55.6 / 39.8 pN direct, 0.013 / 0.013 / 0.015 pN iterated.

## R4.9 Simulated Benchmark Data

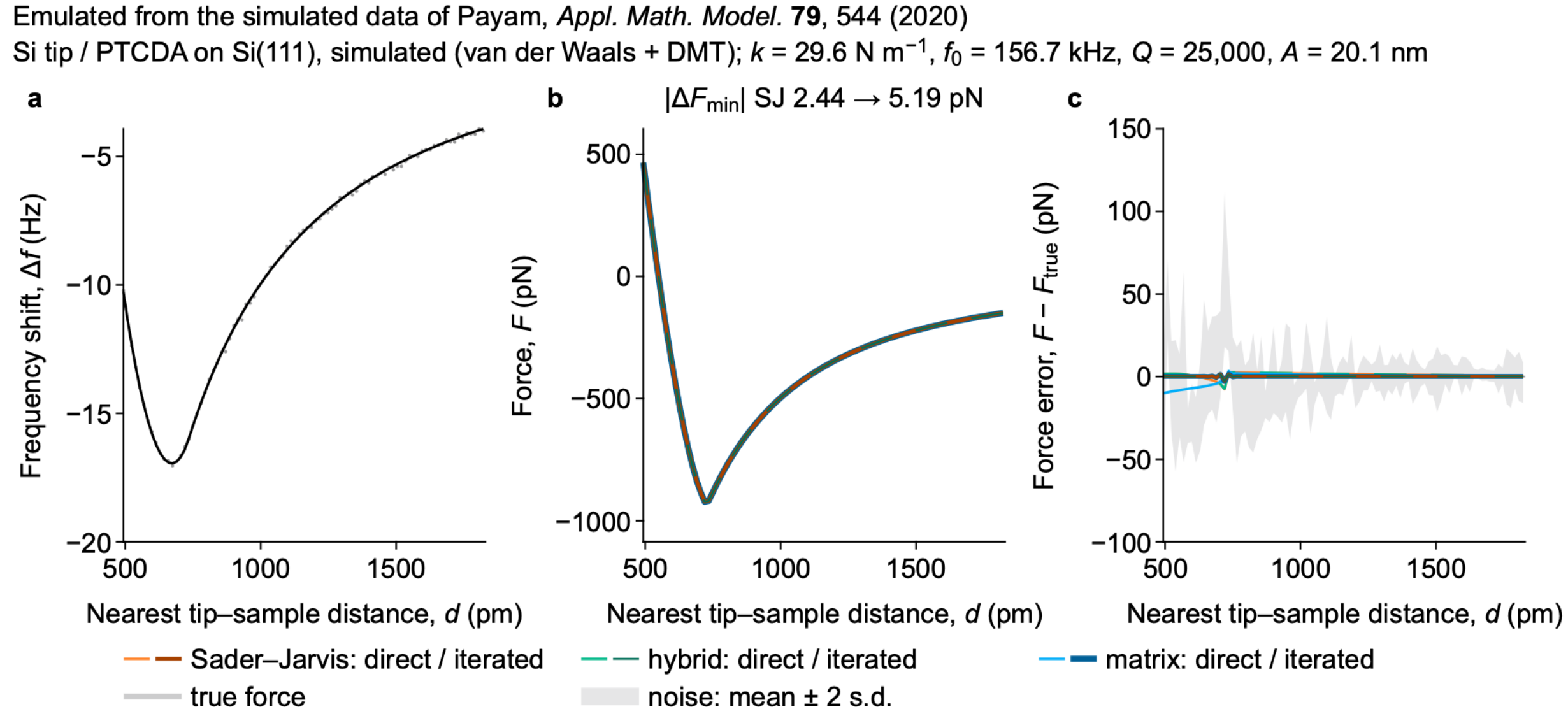

**Fig. R314 | Si tip / PTCDA on Si(111), simulated (van der Waals + DMT).** Panels as in Fig. R184. Emulated from the simulated data of [R91]; $k = 29.6$ N m$^{-1}$, $f_0 = 156.7$ kHz, $Q = 25,000$, $A = 20.1$ nm. Error of the force minimum without noise (SJ / hybrid / matrix): 2.44 / 2.44 / 5.83 pN direct, 5.19 / 5.19 / 5.18 pN iterated.

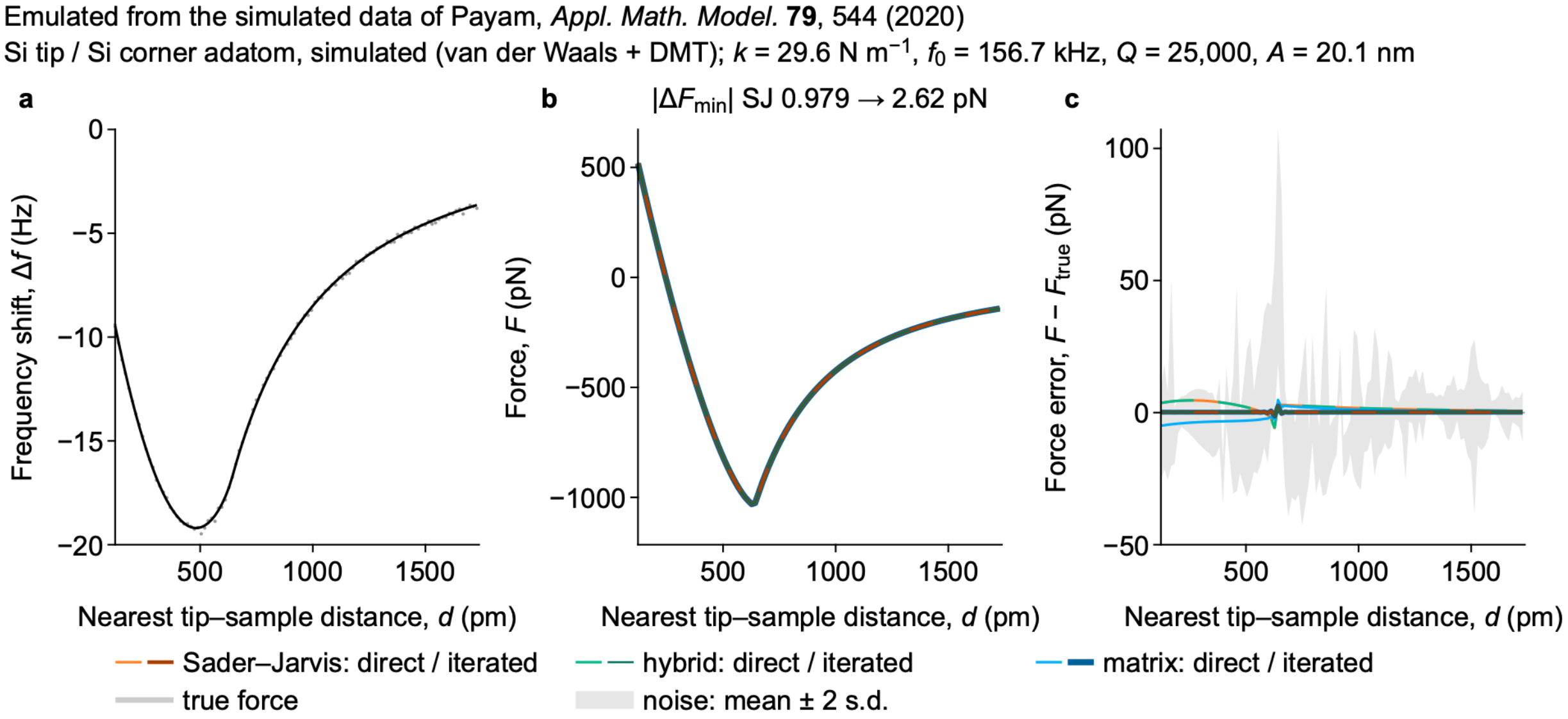

**Fig. R315 | Si tip / Si corner adatom, simulated (van der Waals + DMT).** Panels as in Fig. R184. Emulated from the simulated data of [R91]; $k$ = 29.6 N m$^{-1}$, $f_0$ = 156.7 kHz, $Q$ = 25,000, $A$ = 20.1 nm. Error of the force minimum without noise (SJ / hybrid / matrix): 0.98 / 0.98 / 2.33 pN direct, 2.62 / 2.62 / 2.48 pN iterated.

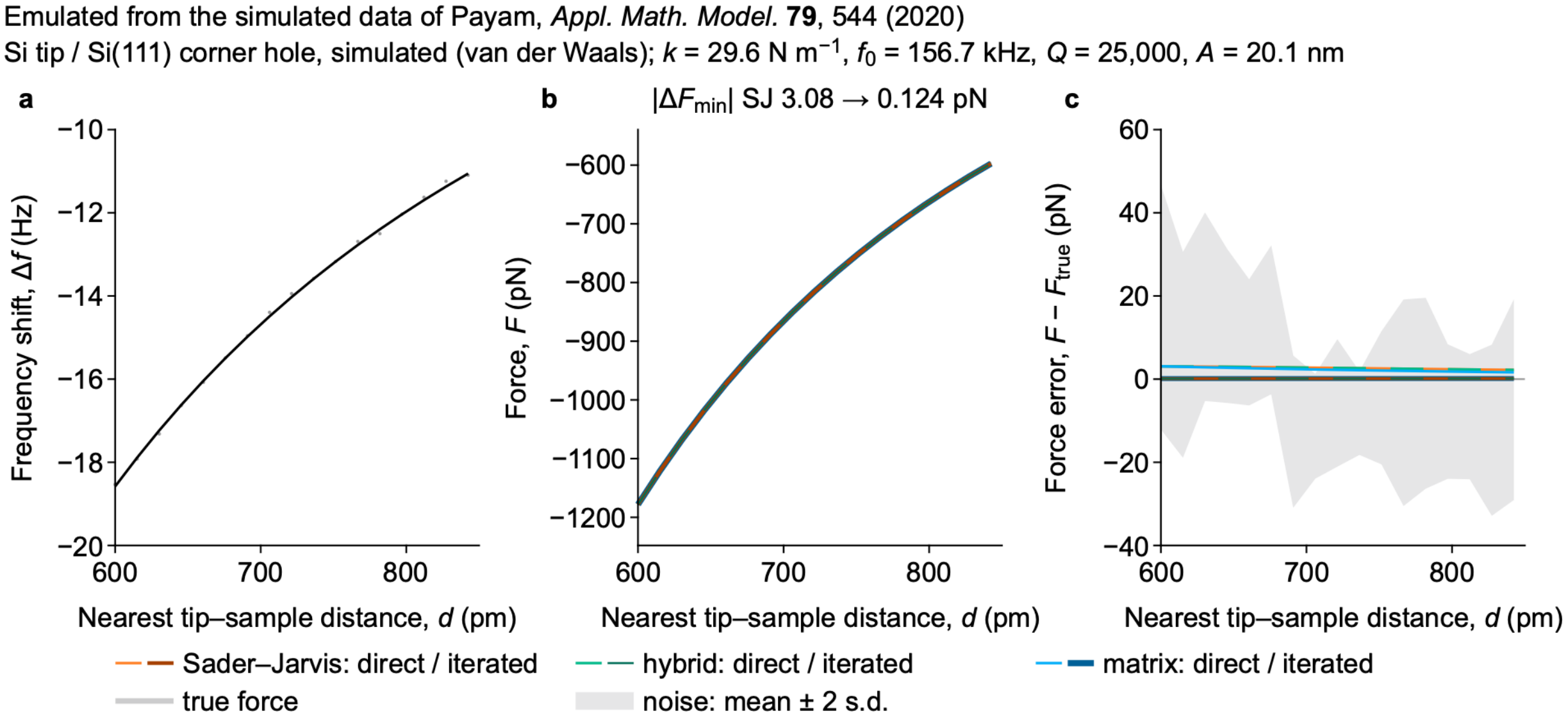

**Fig. R316 | Si tip / Si(111) corner hole, simulated (van der Waals).** Panels as in Fig. R184. Emulated from the simulated data of [R91]; $k$ = 29.6 N m$^{-1}$, $f_0$ = 156.7 kHz, $Q$ = 25,000, $A$ = 20.1 nm. Error of the force minimum without noise (SJ / hybrid / matrix): 3.08 / 3.08 / 3.08 pN direct, 0.12 / 0.12 / 0.13 pN iterated.

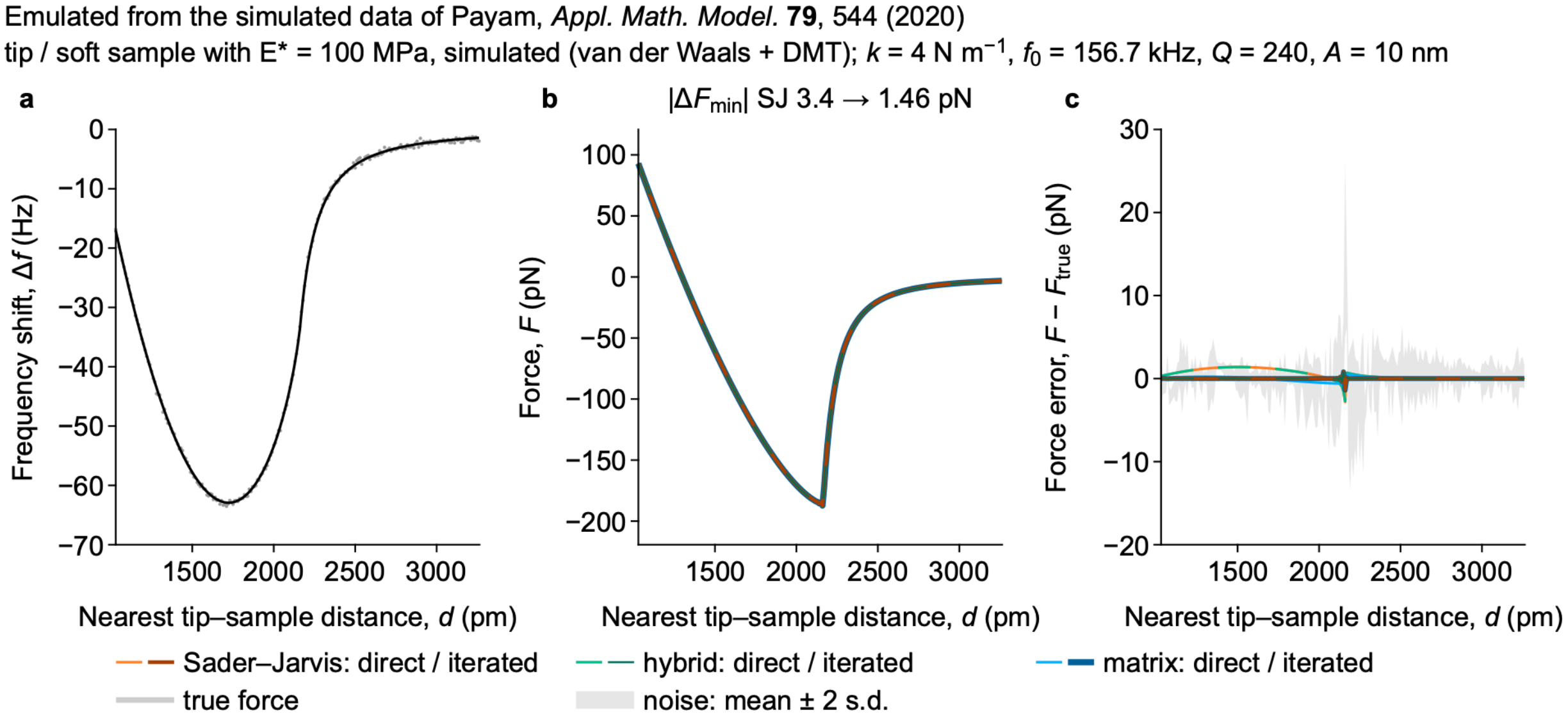

**Fig. R317 | Tip / soft sample with E* = 100 MPa, simulated (van der Waals + DMT).** Panels as in Fig. R184. Emulated from the simulated data of [R91]; $k = 4$ N m$^{-1}$, $f_0 = 156.7$ kHz, $Q = 240$, $A = 10$ nm. Error of the force minimum without noise (SJ / hybrid / matrix): 3.40 / 3.40 / 1.49 pN direct, 1.46 / 1.46 / 1.47 pN iterated.

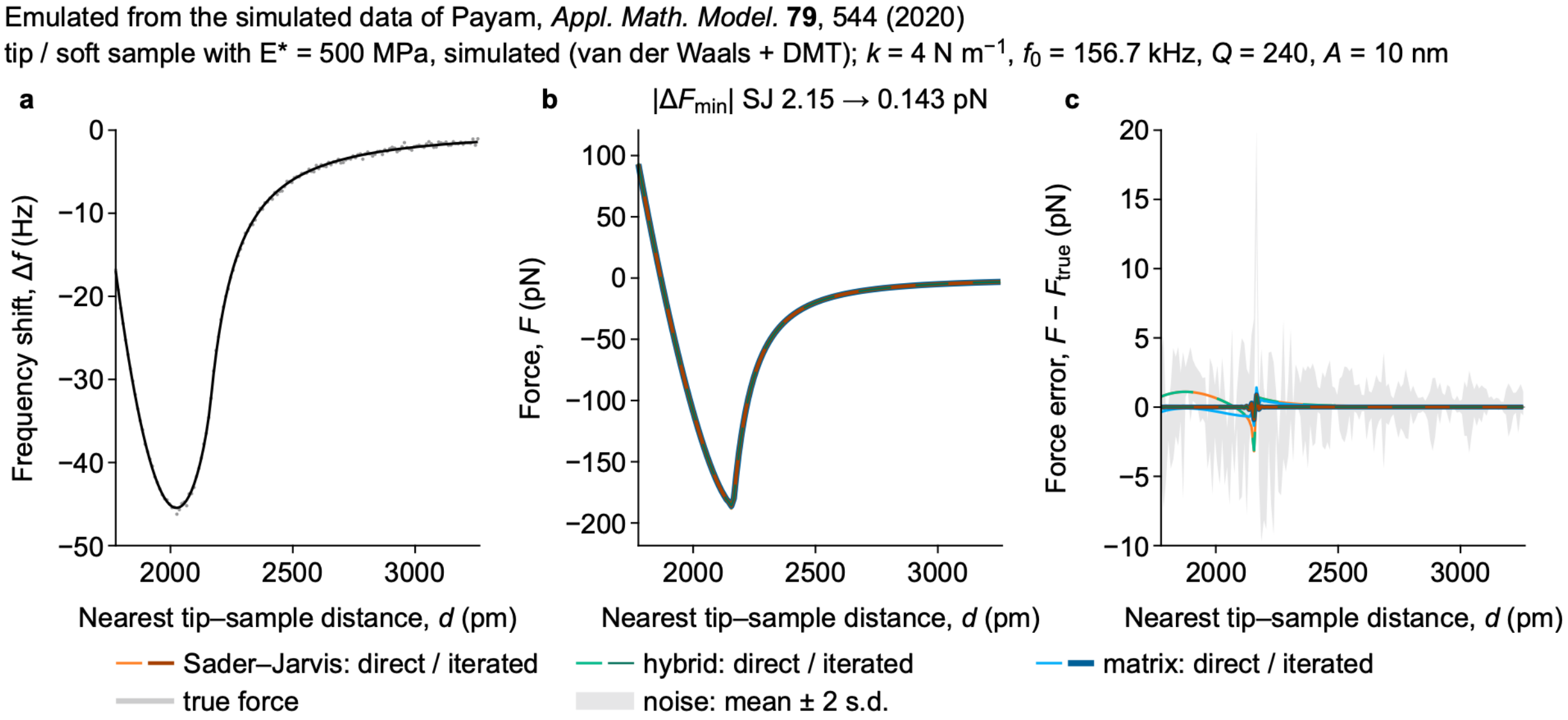

**Fig. R318 | Tip / soft sample with E* = 500 MPa, simulated (van der Waals + DMT).** Panels as in Fig. R184. Emulated from the simulated data of [R91]; $k = 4$ N m$^{-1}$, $f_0 = 156.7$ kHz, $Q = 240$, $A = 10$ nm. Error of the force minimum without noise (SJ / hybrid / matrix): 2.15 / 2.15 / 0.31 pN direct, 0.14 / 0.14 / 0.1 pN iterated.

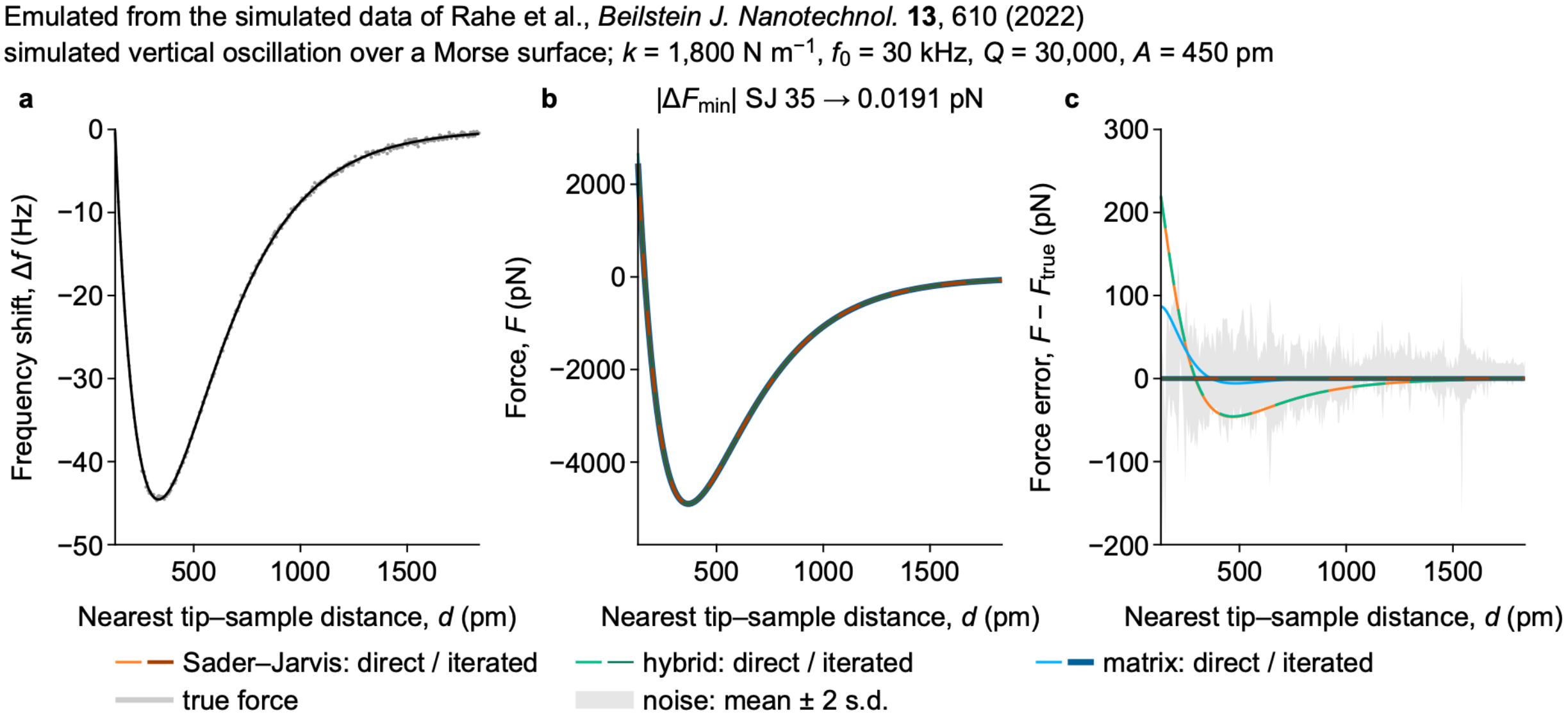

**Fig. R319 | Simulated vertical oscillation over a Morse surface.** Panels as in Fig. R184. Emulated from the simulated data of [R92]; $k$ = 1,800 N m$^{-1}$, $f_0$ = 30 kHz, $Q$ = 30,000, $A$ = 450 pm. Error of the force minimum without noise (SJ / hybrid / matrix): 35.0 / 34.1 / 0.14 pN direct, 0.019 / 0.018 / 0.023 pN iterated.

# Section R5. Software Documentation

This section documents the MATLAB software of this work. Section R5.1 describes the implementation, the analysis scripts, parallel computing and the validation of the code. Section R5.2 lists the diagnostics and options, Section R5.3 shows how to supply a forward model of one's own, and Section R5.4 lists common problems and their remedies.

## R5.1 Implementation, Parallel Computing and Validation

The method is implemented in MATLAB (Table R1). The function library `ncafm_iterative_force.m` contains the three direct methods, the virtual FM-AFM and first-order models, the iteration of every technique with its own method, the inflection-point test, the physical locations, diagnostics and noise replicas of Supplementary Note 13, a batch mode and the plots used in this work. The script `example_run_ncafm.m` reconstructs the force from a data file. The graphical app `NCAFM_ForceApp.m` (started with `ncafm_app`) offers every setting in five panels and shows the results in six tabs (Fig. R320). The Results tab holds summary values, the force with its direct and iterated results and the 95% interval of the noise replicas, the force residual relative to the iterated force at any iteration, the frequency-shift residual, the convergence and the inflection-point test. Every button can also be called from a script. Library and app run in MATLAB R2016b or newer, and a build script compiles the app into a stand-alone application (MATLAB Compiler).

The benchmark of Supplementary Note 5 was computed with the benchmark code, and the measured curves of Supplementary Note 14 and the force fields of Supplementary Note 16 were reconstructed with the library and the app. The test cases and the analyses of Supplementary Notes 3, 4, 6-11, 13 and 15 were computed with the following analysis scripts:

- `make_data.m` generates the synthetic measurements;
- `run_cases.m` reconstructs the test cases of Supplementary Notes 8 and 9;
- `si_runs.m` covers Supplementary Notes 6, 7, 10, 15 and the axis comparison of Fig. 2b;
- `si_ifp.m` covers Supplementary Note 11;
- `si_tutorial.m` covers Supplementary Notes 3 and 4;
- `si_v22.m` covers Supplementary Note 13.

All of them call the library as released. The analyses that need internal quantities use a copy of the library with three instrumentation hooks, `ncafm_paper.m`, generated by `make_paper_library.m`; with the hooks off its results equal those of the library. These analyses are the step-by-step replica, the classic discretization, the counting of model runs and the correction on the piezo axis. The noise of the synthetic measurements is read from files, so every run uses the same realization.

The oscillator runs dominate the cost. With a parallel pool (Parallel Computing Toolbox), every forward-model run is split into chunks of distances, and the models of the three direct forces run at the same time. Batch mode distributes curves over the workers, and the noise replicas of Supplementary Note 13 are distributed the same way. Because every oscillator is measured over the same number of cycles (Supplementary Note 3.3), parallel and serial runs give identical results. Without a parallel pool, the reconstructions of Supplementary Table 4 with all three techniques iterated took 17 s (qPlus), 5.3 min (soft cantilever), 23 s (step), 5.7 min (benchmark, 951 points at 512 steps per cycle) and 30 s (kink).

Table R1 lists the validation checks:

- Techniques are not mixed: every technique of a run that iterates all three is identical, bit for bit, to a run that starts with that method alone.
- An independent second implementation of every algorithm agrees with the library to a relative difference of $9 \times 10^{-13}$ or less, including the noise replicas. The comparison covers eight configurations: the raw-data target, the power-law tail, the matrix grid, and both kinds of replicas. The fitted power-law tail is the exception, at $9 \times 10^{-10}$, because its origin is found by a golden-section search.
- The step-by-step replica of the algorithm of Supplementary Fig. 4 used for the worked example reproduces the library call bit for bit, and so does the replica of the virtual FM-AFM used for Supplementary Fig. 1.

**Table R1 | Software and validation.**

| Item | Content | Requirement or result |
| --- | --- | --- |
| library `ncafm_iterative_force.m` | direct methods, forward models, iteration of every technique, inflection-point test, locations, diagnostics, noise replicas, batch mode, plots | MATLAB R2016b+; no toolbox required |
| graphical app `NCAFM_ForceApp.m` (`ncafm_app`) | five settings panels; tabs Results, Iterations, Table, Report & log, Batch, About; light and dark theme; scriptable | MATLAB R2016b+ |
| stand-alone application | `build_standalone.m` | MATLAB Compiler |
| parallel computing | forward models, batch mode, noise replicas | Parallel Computing Toolbox (optional); identical to serial runs |
| analysis scripts | `make_data.m`, `run_cases.m`, `si_runs.m`, `si_ifp.m`, `si_tutorial.m`, `si_v22.m` | MATLAB |
| independent re-implementation | 8 configurations, including noise replicas | $\leq 9 \times 10^{-13}$ (fitted power-law tail $9 \times 10^{-10}$) |
| no mixing of techniques | each technique of an “iterate all” run vs a run with that method alone | identical |
| replica of the algorithm of Supplementary Fig. 4 | worked example of Supplementary Note 4 | identical to the library call |

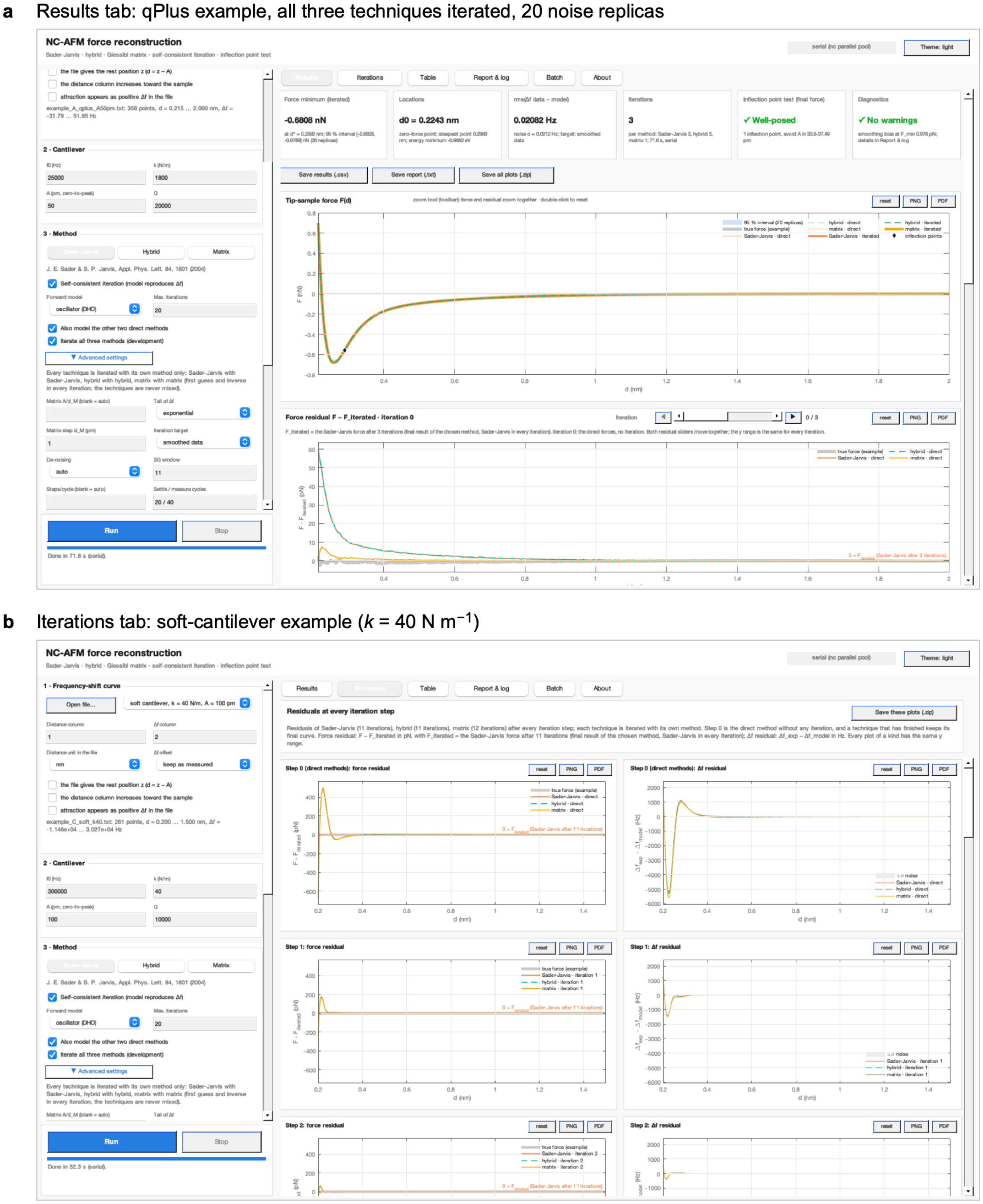

**Fig. R320 | Software.** The MATLAB app NCAFM_ForceApp. **a**, Results tab after a reconstruction of the qPlus example curve of the package with all three techniques iterated and 20 noise replicas. On the left, the settings column with the advanced settings (matrix step, tail, iteration target, noise replicas). Along the top, summary tiles: force minimum with its 95% interval, locations, closure residual, iterations, inflection-point test and diagnostics. Below them, the force with the direct and iterated results, and the force residual relative to the iterated force at the iteration chosen with the slider. **b**, Iterations tab for the soft-cantilever example curve ($k = 40$ N m$^{-1}$; not the soft cantilever of Fig. 2, for which $k = 2$ N m$^{-1}$), all three techniques iterated (11, 11 and 12 iterations): force residual (left) and $\Delta f$ residual (right) of every technique after each iteration step; step 0 shows the direct methods. In the code, the variable that holds the nearest tip-sample distance $d$ is named z, and the app labels the matrix step $\Delta d$ as $d_M$.

## R5.2 Diagnostics and Options

As diagnostics, the software warns in five situations:

- the grid step exceeds half the curvature length at the minimum, $\Delta z > l_{\mathrm{c}}/2$. $F_{\min}$ and $d^*$ are then limited by the sampling. The warning reports how much they change when every second point is dropped; the sampling error is typically 10-30% of that change;
- $\Delta f$ has not decayed at the end of the curve (Supplementary Note 2.4);
- $kA < 3|F_{\min}|$, close to the stability limit of constant-amplitude FM-AFM, $kA = |F_{\min}|$;
- $|\Delta f|/f_0 > 0.05$, which means strongly nonlinear dynamics;
- the loop has not converged.

In the test cases two of them fire. For the soft cantilever, $kA = 2.9|F_{\min}|$ and $|\Delta f|/f_0$ reaches 0.054. The warning also states that the loop converged, which Supplementary Note 8 confirms. For the step, the coarse-sampling warning fires. A discontinuous force has no smooth minimum: its curvature length (2.9 pm) is shorter than twice the grid step, and every second point alone moves $F_{\min}$ by 373 pN. No warning is issued for the other cases. The report also estimates the smoothing bias: the smoother is applied to the model $\Delta f$ of the result, the model is subtracted, and the difference is converted into a force with the Sader-Jarvis matrix. At the force minimum the estimate is 1.0 pN (qPlus), 1.1 pN (soft lever) and 9.1 pN (noisy kink). The observed errors of $F_{\min}$ are 0.07, −0.62 and 35 pN. The estimate flags the kink, whose minimum the smoothing rounds, but it is a warning, not a correction.

With `'Target', 'raw'` the residual is taken against the raw data instead of the smoothed target. It is smoothed only before it enters the inverse. The loop stops when $\mathrm{rms}\left(\Delta f_{\mathrm{exp}} - \Delta f_{\mathrm{model}}\right)$ reaches $\sigma\sqrt{1 - \bar{h}}$, the noise expected after a smoother with mean leverage $\bar{h}$ (discrepancy principle). For the qPlus curve the loop stops after 1 iteration instead of 3. The force error drops from 0.53 to 0.38 pN and the error of $F_{\min}$ from 0.075 to 0.031 pN, while $d^*$ moves by −0.46 pm. For the noisy kink the force error drops from 3.77 to 2.55 pN and the error of $F_{\min}$ from 35 to 24 pN. For the soft cantilever, whose loop converges slowly, the raw target is worse: the loop stops after 10 iterations at 1.39 Hz, above the discrepancy level (0.59 Hz), with 1.2 pN error instead of 0.39 pN. The smoothed target therefore stays the default. The raw target is an option for curves whose loop converges in a few iterations.

To test a truncated curve, we cut the benchmark curve at 2 nm, where its van der Waals attraction has not decayed. The truncation warning fires. With the default exponential tail the force error grows from 0.9 to 36 pN r.m.s., almost all of it beyond 1 nm, and $U_{\min}$ is 1.46 eV too shallow. The power-law tail does not help here: 42 pN, and $U_{\min}$ 1.75 eV too deep. Its origin $d_s$ is searched between 1.02 and 4 curve lengths below the last point, and this curve starts at −0.6 nm in contact, so the van der Waals origin $d = 0$ lies inside the data. For the attractive part of the same curve ($d$ = 0.3-2 nm), where the origin lies in the searched range, the power-law tail reduces the force error from 31.6 to 0.6 pN r.m.s. and the error of the energy at the first point from 1,175 to 3.6 meV (energy beyond the last point from the fitted tail law). The truncation warning fires in all four runs. A tail model is a fallback, not a substitute for data: the full benchmark curve, measured out to 20 nm, gives 0.9 pN.

With the option `'MatrixStep', 0` the matrix grid of the soft cantilever has $\Delta d$ = 5 pm ($A/\Delta d$ = 200). The direct matrix error is then 148.5 pN, and the matrix loop stops after 17 iterations at 1.03 Hz, above the noise, with 0.91 pN error. With the default limit of 1 pm ($A/\Delta d$ = 1,000) the direct error is 159.9 pN, but the loop reaches the noise (0.627 Hz) after 19 iterations, with 0.38 pN, like the other two techniques. For the step ($\Delta d = 2 \rightarrow 1$ pm) the direct matrix error falls from 7.89 to 5.22 pN; the iterated error stays at 7.9 pN (6 instead of 8 iterations). The other cases already had $\Delta d \leq 1$ pm.

With `'Uncertainty', N` the software reconstructs $N$ replicas of the measurement with the same settings. Each replica is the model $\Delta f$ of the result plus new noise. The noise is either white Gaussian noise of the estimated $\sigma$ (`'parametric'`, the default) or moving blocks of residuals as long as the cube root of the number of data points (`'bootstrap'`), which keeps correlated noise. The spread and the bias of the replicas give 95% intervals, value $\pm 1.96\sqrt{\mathrm{s.d.}^2 + \mathrm{bias}^2}$, for $F(d)$ and for every location. With 40 parametric replicas for the qPlus curve, $F_{\min} = -680.81$ [−682.85, −678.77] pN (true −680.88 pN), $d^* = 259.17$ [258.87, 259.47] pm (true 259.18 pm) and $d_0 = 224.32$ [224.24, 224.41] pm (true 224.31 pm). The pointwise band contains the true force at 93% of the points. The bootstrap gives almost the same intervals and 97% coverage. For the noisy kink the parametric replicas give $F_{\min} = -1965.1$ [−1993.2, −1937.0] pN (true −2000.1 pN), and the band covers 94% of the points. The interval misses the true minimum: the replicas inherit the rounding of the V-shaped minimum by the smoothing, so their bias is smaller than the actual one. The bootstrap gives −1965.1 [−1991.6, −1938.6] pN, again without the true value. Of the 16 interval checks (two curves, two kinds of replicas, $F_{\min}$, $d^*$, $d_0$ and $U_{\min}$), 13 contain the true value. The intervals describe the noise and the part of the bias that the replicas reproduce, not errors of the model or of the calibration. Each replica costs one reconstruction; with a parallel pool the replicas run on the workers.

## R5.3 Your Own Forward Model

Any function with the interface of Supplementary Note 3.1 can replace the built-in models. It is passed as `'Model', @fun` and called as `[df, d_closest] = fun(z, force, f0, k, A, Q)`; the package contains the template `my_forward_model_template.m`. Here `force` is a vectorized function handle that returns the current force estimate at any array of tip positions (in N, for positions in m, valid also beyond the data range), and `z` is the whole extended grid (data plus tail). In the code, `z` holds the closest approach $d$ of the unperturbed oscillation, and `d_closest` the true closest approach $d(z)$. The function returns the model frequency shift at every `z` and, optionally, the closest approach as a second output. If no closest approach is returned, $d(z) = d$ is assumed. Because the forward models of the three direct forces may run on parallel workers, the function must not depend on global state.

As an example, the model below adds the static deflection to first-order theory in a quasi-static way. It finds, at every set point, the closest approach $d(z)$ for which the deflection equals the cycle-averaged force divided by the stiffness, $d(z) - d = \langle F \rangle_{d(z)}/k$, by bisection, and evaluates equation (SE9) there:

```
function [df, d] = first_order_deflected(z, force, f0, k, A, Q)
T = ncafm_iterative_force('tools');
u = cos((2*(1:256) - 1)*pi/512);                 % 256 Chebyshev nodes (row)
mean_force = @(d) mean(force(d + A*(1 + u)), 2);
L = 5*max(max(abs(force(z + A*(1 + u)))))/k + 1e-12;
lo = z - L;  hi = z + L;
for it = 1:60                                    % bisection on h(d) = d - z - <F>(d)/k
    d = 0.5*(lo + hi);
    up = d - z - mean_force(d)/k > 0;
    hi(up) = d(up);  lo(~up) = d(~up);
end
d = 0.5*(lo + hi);
df = T.forward_first_order(d, force, f0, k, A);
end

res = ncafm_iterative_force(z, df, f0, k, A, Q, 'Model', @first_order_deflected);
```

For the stiff sensor this simple model captures most of what first-order theory misses. On data from the virtual FM-AFM it leaves a force error of 0.27 pN, against 1.67 pN for the first-order model and 0.007 pN for the virtual FM-AFM itself (Supplementary Note 4.7).

For the soft cantilever the quasi-static picture fails. It shifts the whole harmonic orbit by $\langle F \rangle / k$, up to −53 pm, whereas the lower turning point of the real oscillator moves by only −27 pm (Supplementary Fig. 1f). With forces of up to 0.7 nN against $kA$ = 2 nN the motion is strongly anharmonic. No force law makes this model reproduce the oscillator data, and the loop stops with a warning at a residual of 254 Hz. This is the intended behaviour: a model that cannot reproduce the data shows up as a closure residual well above the noise, not as a silently wrong force.

## R5.4 Troubleshooting

Table R2 lists common symptoms, their causes and remedies.

**Table R2 | Troubleshooting.**

| What you see | Likely cause | What to do |
| --- | --- | --- |
| Warning “model and data still differ by more than the noise”; closure stays far above $\sigma$ | wrong $k$, $f_0$ or $A$ ($A$ must be zero-to-peak); wrong sign of $\Delta f$; the distance axis is the centre of the oscillation, $z$, instead of its closest approach, $d$; frequency offset | check the parameters; use the loading options `z_is_centre`, `flip_df`, `df_offset = 'far'` |
| Warning “df(z) does not decay cleanly → no tail extension” | offset or drift of $\Delta f$ at large distance | remove the offset (`df_offset = 'far'`); measure further out |
| Warning “forward model failed at N points (oscillation collapsed?)” | the oscillation cannot be sustained there (force comparable to $kA$, jump to contact) | the first-order value is used at those points; increase $A$ or exclude them |
| Loop stops with “residual does not decrease any more” well above $\sigma$ | the model cannot reproduce the data (missing physics); features finer than the grid or the time step | compare the first-order and oscillator models; supply a model with the missing physics; refine the grid or set more steps per cycle (for example 512 for contact mechanics) |
| Closure at the noise level, but the force is doubtful near the surface | first points where the deflected tip probes forces below the data; an amplitude flagged by the inflection-point test makes the force there more sensitive to noise but does not limit the reconstruction (Supplementary Notes 5.6 and 16) | give little weight to the first points; read the inflection-point report as a diagnostic |
| Residual against the raw data far below $\sigma$ | smoothing switched off on noisy data: the loop fits the noise | use `smooth = 'auto'` or `'adaptive'` |

| What you see | Likely cause | What to do |
| --- | --- | --- |
| Very long run times | long curves with many steps per cycle | open a parallel pool (`parpool`, Parallel Computing Toolbox), which the software then uses; use the automatic number of steps per cycle for smooth forces |
| Warning “the z step exceeds half the curvature length of the force at its minimum” | the grid is too coarse for the force minimum: $F_{\min}$ and $d^*$ are limited by the sampling, not by the reconstruction | measure on a finer grid (a finer force grid in the iteration does not help) |
| Warning “df has not decayed at the end of the curve” | the curve ends too close to the surface (long-range attraction) | measure further out; or use the power-law tail (`'Tail', 'power'`) and check the energies with noise replicas |
| Warning “k*A … stability limit” | $kA$ is less than three times $\lvert F_{\min} \rvert$: near the jump to contact of constant-amplitude FM-AFM | check the convergence; increase $A$ or use a stiffer cantilever |

# References

R1 Sader, J. E. & Jarvis, S. P. Accurate formulas for interaction force and energy in frequency modulation force spectroscopy. *Appl. Phys. Lett.* **84**, 1801-1803 (2004).

R2 Dagdeviren, O. E. Confronting interatomic force measurements. *Rev. Sci. Instrum.* **92**, 063703 (2021).

R3 Giessibl, F. J. A direct method to calculate tip-sample forces from frequency shifts in frequency-modulation atomic force microscopy. *Appl. Phys. Lett.* **78**, 123-125 (2001).

R4 Ternes, M., Lutz, C. P., Hirjibehedin, C. F., Giessibl, F. J. & Heinrich, A. J. The force needed to move an atom on a surface. *Science* **319**, 1066-1069 (2008).

R5 Welker, J. & Giessibl, F. J. Revealing the angular symmetry of chemical bonds by atomic force microscopy. *Science* **336**, 444-449 (2012).

R6 Kawai, S. et al. Van der Waals interactions and the limits of isolated atom models at interfaces. *Nat. Commun.* **7**, 11559 (2016).

R7 Fukuma, T., Ueda, Y., Yoshioka, S. & Asakawa, H. Atomic-scale distribution of water molecules at the mica-water interface visualized by three-dimensional scanning force microscopy. *Phys. Rev. Lett.* **104**, 016101 (2010).

R8 Dagdeviren, O. E., Acikgoz, O., Grütter, P. & Baykara, M. Z. Direct imaging, three-dimensional interaction spectroscopy, and friction anisotropy of atomic-scale ripples on $MoS_2$. *npj 2D Mater. Appl.* **4**, 30 (2020).

R9 Savitzky, A. & Golay, M. J. E. Smoothing and differentiation of data by simplified least squares procedures. *Anal. Chem.* **36**, 1627-1639 (1964).

R10 Langewisch, G., Falter, J., Schirmeisen, A. & Fuchs, H. Influence of the adsorption geometry of PTCDA on Ag(111) on the tip-molecule forces in non-contact atomic force microscopy. *Beilstein J. Nanotechnol.* **5**, 98-104 (2014).

R11 Fukuma, T. et al. Mechanism of atomic force microscopy imaging of three-dimensional hydration structures at a solid-liquid interface. *Phys. Rev. B* **92**, 155412 (2015).

R12 Uchihashi, T. et al. Quantitative force measurements in liquid using frequency modulation atomic force microscopy. *Appl. Phys. Lett.* **85**, 3575-3577 (2004).

R13 Onoda, J., Ondráček, M., Jelínek, P. & Sugimoto, Y. Electronegativity determination of individual surface atoms by atomic force microscopy. *Nat. Commun.* **8**, 15155 (2017).

R14 Sweetman, A. et al. Visualizing the orientational dependence of an intermolecular potential. *Nat. Commun.* **7**, 10621 (2016).

R15 Majzik, Z. et al. Simultaneous current, force and dissipation measurements on the Si(111) 7×7 surface with an optimized qPlus AFM/STM technique. *Beilstein J. Nanotechnol.* **3**, 249-259 (2012).

R16 Jarvis, S. P. et al. Measuring the mechanical properties of molecular conformers. *Nat. Commun.* **6**, 8338 (2015).

R17 Albers, B. J. et al. Data acquisition and analysis procedures for high-resolution atomic force microscopy in three dimensions. *Nanotechnology* **20**, 264002 (2009).

R18 Giessibl, F. J. The qPlus sensor, a powerful core for the atomic force microscope. *Rev. Sci. Instrum.* **90**, 011101 (2019).

R19 Heyde, M., Kulawik, M., Rust, H.-P. & Freund, H.-J. Frequency-modulated atomic force spectroscopy on NiAl(110) partially covered with a thin alumina film. *Phys. Rev. B* **73**, 125320 (2006).

R20 Huber, F. & Giessibl, F. J. Experimental use of the inflection point test for force deconvolution in frequency-modulation atomic force microscopy to turn an ill-posed situation into a well-posed one by proper choice of amplitude. *J. Appl. Phys.* **127**, 184301 (2020).

R21 Lange, M., van Vörden, D. & Möller, R. Dynamic force microscopy study on Si(111)-$\sqrt{3}\times\sqrt{3}$-Ag using a tuning fork atomic force microscope. *e-J. Surf. Sci. Nanotechnol.* **9**, 26-29 (2011).

R22 Morita, K., Sugimoto, Y., Sasagawa, Y., Abe, M. & Morita, S. Small-amplitude dynamic force microscopy using a quartz cantilever with an optical interferometer. *Nanotechnology* **21**, 305704 (2010).

R23 Ono, T. et al. Frequency-modulation atomic force microscopy observation of 1T-$TaS_2$ in the nearly commensurate charge density wave phase. *Appl. Phys. Lett.* **126**, 263102 (2025).

R24 Pan, J. et al. Unidirectional alignment and orientation pinning mechanism of h-BN nucleation on Ir(111) via reactive probe atomic force microscopy. *Commun. Mater.* **4**, 107 (2023).

R25 Sader, J. E., Hughes, B. D., Huber, F. & Giessibl, F. J. Interatomic force laws that evade dynamic measurement. *Nat. Nanotechnol.* **13**, 1088-1091 (2018).

R26 Sugimoto, Y., Innami, S., Abe, M., Custance, Ó. & Morita, S. Dynamic force spectroscopy using cantilever higher flexural modes. *Appl. Phys. Lett.* **91**, 093120 (2007).

R27 Sugimoto, Y. & Onoda, J. Force spectroscopy using a quartz length-extension resonator. *Appl. Phys. Lett.* **115**, 173104 (2019).

R28 Sweetman, A. & Stannard, A. Uncertainties in forces extracted from non-contact atomic force microscopy measurements by fitting of long-range background forces. *Beilstein J. Nanotechnol.* **5**, 386-393 (2014).

R29 Ternes, M. et al. Interplay of conductance, force, and structural change in metallic point contacts. *Phys. Rev. Lett.* **106**, 016802 (2011).

R30 Fremy, S. et al. Three-dimensional dynamic force spectroscopy measurements on KBr(001): atomic deformations at small tip-sample separations. *Nanotechnology* **23**, 055401 (2012).

R31 Kawai, S. et al. Time-averaged cantilever deflection in dynamic force spectroscopy. *Phys. Rev. B* **80**, 085422 (2009).

R32 Kawai, S., Glatzel, T., Koch, S., Baratoff, A. & Meyer, E. Interaction-induced atomic displacements revealed by drift-corrected dynamic force spectroscopy. *Phys. Rev. B* **83**, 035421 (2011).

R33 König, T., Heinke, L., Simon, G. H. & Heyde, M. Three-dimensional electrostatic interactions in dynamic force microscopy: experiment and theory. *Phys. Rev. B* **83**, 195435 (2011).

R34 Liebig, A. & Giessibl, F. J. In-situ characterization of O-terminated Cu tips for high-resolution atomic force microscopy. *Appl. Phys. Lett.* **114**, 143103 (2019).

R35 Néel, N. & Kröger, J. Atomic force extrema induced by the bending of a CO-functionalized probe. *Nano Lett.* **21**, 2318-2323 (2021).

R36 Kocić, N. et al. Periodic charging of individual molecules coupled to the motion of an atomic force microscopy tip. *Nano Lett.* **15**, 4406-4411 (2015).

R37 Lange, M., van Vörden, D. & Möller, R. A measurement of the hysteresis loop in force-spectroscopy curves using a tuning-fork atomic force microscope. *Beilstein J. Nanotechnol.* **3**, 207-212 (2012).

R38 Martin-Jimenez, D. et al. Bond-level imaging of organic molecules using *Q*-controlled amplitude modulation atomic force microscopy. *Appl. Phys. Lett.* **117**, 131601 (2020).

R39 Schulz, F. et al. Elemental identification by combining atomic force microscopy and Kelvin probe force microscopy. *ACS Nano* **12**, 5274-5283 (2018).

R40 Wang, X., Zahl, P., Wang, H., Altman, E. I. & Schwarz, U. D. How precisely can individual molecules be analyzed? A case study on locally quantifying forces and energies using scanning probe microscopy. *ACS Nano* **18**, 4495-4506 (2024).

R41 Hauptmann, N. et al. Quantifying exchange forces of a spin spiral on the atomic scale. *Nat. Commun.* **11**, 1197 (2020).

R42 Pielmeier, F. & Giessibl, F. J. Spin resolution and evidence for superexchange on NiO(001) observed by force microscopy. *Phys. Rev. Lett.* **110**, 266101 (2013).

R43 Arai, T. et al. Atom-resolved analysis of an ionic KBr(001) crystal surface covered with a thin water layer by frequency modulation atomic force microscopy. *Langmuir* **31**, 3876-3883 (2015).

R44 Fujita, A., Kobayashi, K. & Yamada, H. Investigation of local hydration structures on hydrophobic self-assembled monolayers by frequency-modulation atomic force microscopy. *J. Phys. Chem. C* **129**, 11781-11789 (2025).

R45 Hoogenboom, B. W. et al. Quantitative dynamic-mode scanning force microscopy in liquid. *Appl. Phys. Lett.* **88**, 193109 (2006).

R46 Labuda, A. et al. Comparison of photothermal and piezoacoustic excitation methods for frequency and phase modulation atomic force microscopy in liquid environments. *AIP Adv.* **1**, 022136 (2011).

R47 Suzuki, K., Oyabu, N., Kobayashi, K., Matsushige, K. & Yamada, H. Atomic-resolution imaging of graphite-water interface by frequency modulation atomic force microscopy. *Appl. Phys. Express* **4**, 125102 (2011).

R48 Umeda, K., Kobayashi, K., Oyabu, N., Matsushige, K. & Yamada, H. Molecular-scale quantitative charge density measurement of biological molecule by frequency modulation atomic force microscopy in aqueous solutions. *Nanotechnology* **26**, 285103 (2015).

R49 Yokota, Y. et al. Molecularly clean ionic liquid/rubrene single-crystal interfaces revealed by frequency modulation atomic force microscopy. *Phys. Chem. Chem. Phys.* **17**, 6794-6800 (2015).

R50 Abe, M., Sugimoto, Y., Custance, Ó. & Morita, S. Room-temperature reproducible spatial force spectroscopy using atom-tracking technique. *Appl. Phys. Lett.* **87**, 173503 (2005).

R51 Abe, M., Sugimoto, Y., Custance, Ó. & Morita, S. Atom tracking for reproducible force spectroscopy at room temperature with non-contact atomic force microscopy. *Nanotechnology* **16**, 3029-3034 (2005).

R52 Cerreta, A. et al. FM-AFM constant height imaging and force curves: high resolution study of DNA-tip interactions. *J. Mol. Recognit.* **25**, 486-493 (2012).

R53 Farrell, A. A. et al. Conservative and dissipative force imaging of switchable rotaxanes with frequency-modulation atomic force microscopy. *Phys. Rev. B* **72**, 125430 (2005).

R54 Guner, B., Laflamme, S. & Dagdeviren, O. E. Customization of an atomic force microscope for multidimensional measurements under environmental conditions. *Rev. Sci. Instrum.* **94**, 063704 (2023).

R55 Hasan, M. M., Arai, T. & Tomitori, M. Mechanical energy dissipation of an oscillating cantilever close to a conductive substrate partly covered with thin mica films evaluated by frequency modulation atomic force microscopy. *Jpn. J. Appl. Phys.* **61**, 065006 (2022).

R56 Hosokawa, Y., Ichii, T., Kobayashi, K., Matsushige, K. & Yamada, H. Small amplitude frequency modulation atomic force microscopy of lead phthalocyanine molecules using cantilever with very high spring constant. *Jpn. J. Appl. Phys.* **47**, 6125-6127 (2008).

R57 Hosokawa, Y., Kobayashi, K., Oyabu, N., Matsushige, K. & Yamada, H. A procedure to determine the optimum imaging parameters for atomic/molecular resolution frequency modulation atomic force microscopy. *Rev. Sci. Instrum.* **81**, 093701 (2010).

R58 Sugimoto, Y., Namikawa, T., Miki, K., Abe, M. & Morita, S. Vertical and lateral force mapping on the Si(111)-(7×7) surface by dynamic force microscopy. *Phys. Rev. B* **77**, 195424 (2008).

R59 Sugimoto, Y., Namikawa, T., Abe, M. & Morita, S. Mapping and imaging for rapid atom discrimination: a study of frequency modulation atomic force microscopy. *Appl. Phys. Lett.* **94**, 023108 (2009).

R60 Yurtsever, A. et al. Force mapping on a partially H-covered Si(111)-(7×7) surface: influence of tip and surface reactivity. *Phys. Rev. B* **87**, 155403 (2013).

R61 Chen, P. et al. Observation of electron orbital signatures of single atoms within metal-phthalocyanines using atomic force microscopy. *Nat. Commun.* **14**, 1460 (2023).

R62 Pawlak, R., Kawai, S., Fremy, S., Glatzel, T. & Meyer, E. High-resolution imaging of $C_{60}$ molecules using tuning-fork-based non-contact atomic force microscopy. *J. Phys. Condens. Matter* **24**, 084005 (2012).

R63 Hiasa, T. et al. Solution-$TiO_2$ interface probed by frequency-modulation atomic force microscopy. *Jpn. J. Appl. Phys.* **48**, 08JB19 (2009).

R64 Kobayashi, K. et al. Visualization of hydration layers on muscovite mica in aqueous solution by frequency-modulation atomic force microscopy. *J. Chem. Phys.* **138**, 184704 (2013).

R65 Spadafora, E. J. et al. Identification of surface defects and subsurface dopants in a delta-doped system using simultaneous nc-AFM/STM and DFT. *J. Phys. Chem. C* **118**, 15744-15753 (2014).

R66 Setvín, M. et al. Chemical identification of single atoms in heterogeneous III-IV chains on Si(100) surface by means of nc-AFM and DFT calculations. *ACS Nano* **6**, 6969-6976 (2012).

R67 Albers, B. J. et al. Combined low-temperature scanning tunneling/atomic force microscope for atomic resolution imaging and site-specific force spectroscopy. *Rev. Sci. Instrum.* **79**, 033704 (2008).

R68 Heyde, M., Simon, G. H., Rust, H.-P. & Freund, H.-J. Probing adsorption sites on thin oxide films by dynamic force microscopy. *Appl. Phys. Lett.* **89**, 263107 (2006).

R69 Such, B., Glatzel, T., Kawai, S., Koch, S. & Meyer, E. Three-dimensional force spectroscopy of KBr(001) by tuning fork-based cryogenic noncontact atomic force microscopy. *J. Vac. Sci. Technol. B* **28**, C4B1-C4B5 (2010).

R70 Kawai, S. et al. Energy dissipation in dynamic force microscopy on KBr(001) correlated with atomic-scale adhesion phenomena. *Phys. Rev. B* **86**, 245419 (2012).

R71 Hofmann, T., Pielmeier, F. & Giessibl, F. J. Chemical and crystallographic characterization of the tip apex in scanning probe microscopy. *Phys. Rev. Lett.* **112**, 066101 (2014).

R72 Berwanger, J., Polesya, S., Mankovsky, S., Ebert, H. & Giessibl, F. J. Atomically resolved chemical reactivity of small Fe clusters. *Phys. Rev. Lett.* **124**, 096001 (2020).

R73 Huber, F. et al. Chemical bond formation showing a transition from physisorption to chemisorption. *Science* **366**, 235-238 (2019).

R74 Gross, L., Mohn, F., Moll, N., Liljeroth, P. & Meyer, G. The chemical structure of a molecule resolved by atomic force microscopy. *Science* **325**, 1110-1114 (2009).

R75 Sun, Z., Boneschanscher, M. P., Swart, I., Vanmaekelbergh, D. & Liljeroth, P. Quantitative atomic force microscopy with carbon monoxide terminated tips. *Phys. Rev. Lett.* **106**, 046104 (2011).

R76 Wagner, M., Meyer, B., Setvín, M., Schmid, M. & Diebold, U. Direct assessment of the acidity of individual surface hydroxyls. *Nature* **592**, 722-725 (2021).

R77 Chen, P. et al. Breaking a dative bond with mechanical forces. *Nat. Commun.* **12**, 5635 (2021).

R78 Chiutu, C. et al. Precise orientation of a single $C_{60}$ molecule on the tip of a scanning probe microscope. *Phys. Rev. Lett.* **108**, 268302 (2012).

R79 Mönig, H. et al. Submolecular imaging by noncontact atomic force microscopy with an oxygen atom rigidly connected to a metallic probe. *ACS Nano* **10**, 1201-1209 (2016).

R80 Pawlak, R., Kawai, S., Fremy, S., Glatzel, T. & Meyer, E. Atomic-scale mechanical properties of orientated $C_{60}$ molecules revealed by noncontact atomic force microscopy. *ACS Nano* **5**, 6349-6354 (2011).

R81 Sharp, P. et al. Identifying passivated dynamic force microscopy tips on H:Si(100). *Appl. Phys. Lett.* **100**, 233120 (2012).

R82 Tracey, J. Simulating atomic force microscopy at the solid-liquid interface. PhD thesis, Aalto Univ. (2017).

R83 Utsunomiya, T., Yokota, Y., Enoki, T. & Fukui, K.-I. Potential-dependent hydration structures at aqueous solution/graphite interfaces by electrochemical frequency modulation atomic force microscopy. *Chem. Commun.* **50**, 15537-15540 (2014).

R84 Nishiwaki, Y., Yamada, Y., Utsunomiya, T., Sugimura, H. & Ichii, T. Interfacial structures and mechanical response of highly viscous polymer melt on solid surfaces investigated by atomic force microscopy. *J. Phys. Chem. C* **128**, 11966-11976 (2024).

R85 Kilpatrick, J. I., Loh, S.-H. & Jarvis, S. P. Directly probing the effects of ions on hydration forces at interfaces. *J. Am. Chem. Soc.* **135**, 2628-2634 (2013).

R86 Brown, T., Blowey, P. J., Henry, J. & Sweetman, A. Intramolecular force mapping at room temperature. *ACS Nano* **17**, 1298-1304 (2023).

R87 Wiesing, M., de los Arcos, T., Gebhard, M., Devi, A. & Grundmeier, G. Analysis of dispersive interactions at polymer/TiAlN interfaces by means of dynamic force spectroscopy. *Phys. Chem. Chem. Phys.* **20**, 180-190 (2018).

R88 Koch, S., Langer, M., Kawai, S., Meyer, E. & Glatzel, T. Contrast inversion of the h-BN nanomesh investigated by nc-AFM and Kelvin probe force microscopy. *J. Phys. Condens. Matter* **24**, 314212 (2012).

R89 Naitoh, Y., Kamijo, T., Li, Y. J. & Sugawara, Y. Quantification of atomic-scale elasticity on Ge(001)-c(4×2) surfaces via noncontact atomic force microscopy with a tungsten-coated tip. *Phys. Rev. Lett.* **109**, 215501 (2012).

R90 Rothhardt, D., Späth, T., Schmidt, P. P., Metzler, R. & Hoffmann-Vogel, R. Tip-sample distance dependence of local work function in Kelvin probe force microscopy on Pb/Si(111) islands. *Phys. Chem. Chem. Phys.* **28**, 27351-27356 (2026).

R91 Payam, A. F. Modelling and nanoscale force spectroscopy of frequency modulation atomic force microscopy. *Appl. Math. Model.* **79**, 544-554 (2020).

R92 Rahe, P., Heile, D., Olbrich, R. & Reichling, M. Quantitative dynamic force microscopy with inclined tip oscillation. *Beilstein J. Nanotechnol.* **13**, 610-619 (2022).